\documentclass[12pt,fleqn]{ucithesis}

\usepackage{amsmath}
\usepackage{amsthm}
\usepackage{array}
\usepackage{graphicx}
\usepackage{natbib}
\usepackage{relsize}
\usepackage[titletoc]{appendix}
\usepackage{physics}
\usepackage{tensor}
\usepackage{mathtools}
\usepackage{bm}
\usepackage{csquotes}
\usepackage{pdfpages}
\usepackage{longtable}
\usepackage{pdflscape}
\usepackage{listings}
\usepackage{braket}
\usepackage{caption}
\usepackage{subcaption}  
\usepackage{multirow}
\usepackage{tabularx}
\usepackage{revsymb}

\definecolor{codegreen}{rgb}{0,0.6,0}
\definecolor{codegray}{rgb}{0.5,0.5,0.5}
\definecolor{codepurple}{rgb}{0.58,0,0.82}
\definecolor{backcolour}{rgb}{0.95,0.95,0.92}

\lstdefinestyle{mystyle}{
  backgroundcolor=\color{backcolour},   commentstyle=\color{codegreen},
  keywordstyle=\color{magenta},
  numberstyle=\tiny\color{codegray},
  stringstyle=\color{codepurple},
  basicstyle=\linespread{1.0}\ttfamily\footnotesize,
  breakatwhitespace=false,
  breaklines=true,
  captionpos=b,
  keepspaces=true,
  numbers=left,
  numbersep=5pt,
  showspaces=false,
  showstringspaces=false,
  showtabs=false,
  tabsize=2
}

\usepackage[T1]{fontenc} 

\usepackage[plainpages=false,pdfborder={0 0 0}]{hyperref}

\usepackage{algorithm}
\usepackage{algpseudocode}

\newcommand{\BB}{Behrens and Buhring~\cite{behrens1982electron} }
\newcommand{\nuc}[2]{$^{#1}$#2}
\newcommand{\h}[1]{\hat{#1}}
\newcommand{\we}{Weisskopf-Ewing } 

\newcommand{\hf}{Hauser-Feshbach } 

\newcommand{\cn}{compound nucleus }

\newcommand{\schro}{Schr\"{o}dinger }

\makeatletter
\newcommand{\ChapterisTopLevel}{%
   \def\toclevel@chapter{-1}\def\toclevel@section{0}\def\toclevel@subsection{1}}
\newcommand{\PartisTopLevel}{%
   \def\toclevel@chapter{0}\def\toclevel@section{1}\def\toclevel@subsection{2}}
\makeatother

\thesistitle{Shell Model Methods, Statistical Nuclear Reactions, and Beta-delayed Neutron Emission}

\documenttitle{Dissertation}

\degreename{Doctor of Philosophy}

\degreefield{Computational Science}

\authorname{Oliver C. Gorton}

\committeechair{Professor Calvin W. Johnson}
\othercommitteemembers
{
  Professor Filipp Furche, Co-chair\\
  Professor Daniel Whiteson\\
  Professor Steven White\\
  Professor Andrew Cooksy\\
  Dr. Jutta Escher, honorary member
}

\degreeyear{2024}

\copyrightdeclaration
{
  {\copyright} {\Degreeyear} \Authorname
}

\dedications
 {
   To Mom, Cole, August, and Elliot
 }

\acknowledgments
{ 
  
  To Prof. Calvin Johnson and Dr. Jutta Escher for teaching me how to be a
  physicist and all that entails;
  
  to the staff, postdocs, and students of the Nuclear Data and Theory Group at
  Lawrence Livermore National Laboratory, who for the last six years have
  welcomed me into their offices, meetings, and lunches, for their support and
  informal training which has been like a second graduate education;
  
  to my collaborators and coauthors, modern physics is an entirely collaborative effort:
  
  K.~Bergstrom, 
  E.~Chimanski, 
  E.~Churchman,
  N.~Cooper,
  A.~M.~Clark,
  J.~E.~Escher,
  C.~Harris, 
  S.~L.~Henderson, 
  E.~J.~In, 
  C.~Jiao, 
  C.~W.~Johnson,
  S.~E.~Kelly,
  R.~Kelmar,
  M.~Kruse, 
  P.~Millican,
  F.~Naqvi, 
  J.~Nikoleyczik, 
  O.~Olivas-Gomez, 
  A.~Palmisano, 
  S.~Perrotta,
  S.~Peru, 
  C.~Pruitt, 
  R.~Rahman, 
  C.~S.~Reingold,
  D.~Robertson, 
  E.~Shinkle, 
  A.~Simon, 
  A.~Spyrou, 
  E.~Stech, 
  W.~P.~Tan,
  A.~Thapa, 
  and
  W.~Younes;

  to my partner, family, and friends for their support and for tolerating my absences;

  to the Committee for taking the time to read this manuscript;

  and to my financial support$^\dagger$, 
  \textbf{thank you}.

  \vspace{\fill}

  $^\dagger$Part of this work was performed under the auspices of the U.S. Department of
  Energy by Lawrence Livermore National Laboratory (LLNL) under Contract No.
  DE-AC52-07NA27344 and with support from the LLNL’s Strategic Deterrence, Weapon Physics and Design
  (WPD) Academic Collaboration Team University Program (ACT-UP), the Defense
  Science and Technology Internship (DSTI) program (formerly the High-Energy
  Density Physics (HEDP) Internship program), the Glenn T. Seaborg Institute
  (GTSI) summer internship program, and the Laboratory Directed Research and
  Development (LDRD) Program Project No. 19-ERD-017.
  Document release number LLNL-TH-860390.
}

\newcommand{\mypubentry}[3]{
  \begin{tabular*}{1\textwidth}{@{\extracolsep{\fill}}p{5.5in}r}
    \textbf{#1} & \textbf{#2} \\ 
    \multicolumn{2}{@{\extracolsep{\fill}}p{.95\textwidth}}{#3}\vspace{6pt} \\
  \end{tabular*}
}

\curriculumvitae
{

\textbf{EDUCATION}
  
  \begin{tabular*}{1\textwidth}{@{\extracolsep{\fill}}lr}
    \textbf{Doctor of Philosophy in Computational Science} & \textbf{2024} \\
    University of California, Irvine  & \emph{Irvine, California} \\
    \vspace{6pt}
    San Diego State University  & \emph{San Diego, California} \\
    
    \textbf{Master of Science in Physics} & \textbf{2018} \\
    \vspace{6pt}
    San Diego State University & \emph{San Diego, California} \\
    
    \textbf{Bachelor of Arts in Physics} & \textbf{2016} \\
    \vspace{6pt}
    University of California, Berkeley & \emph{Berkeley, California} \\
  \end{tabular*}

\vspace{12pt}
\textbf{REFEREED JOURNAL PUBLICATIONS}

  \mypubentry{Proton-neutron entanglement in the nuclear shell model}{2023}{C. W. Johnson and O. C. Gorton.
  Journal of Physics G: Nuclear and Particle Physics 50 (4) 045110.}

  \mypubentry{{\tt dmscatter}: A Fast Program for WIMP-Nucleus Scattering}{2023}{O. C. Gorton, C. W. Johnson, C. Jiao, J. Nikoleyczik. Computer Physics Communications 284, 108597.}

  \mypubentry{Cross sections for neutron-induced reactions from surrogate data: Reexamining the Weisskopf-Ewing approximation for $(n,n^\prime)$ and $(n,2n)$ reactions}{2023}{O. C. Gorton and J. E. Escher. Physical Review C: Nuclear Physics 107 (4), 044612.}

  \mypubentry{Measurements of proton capture in the $A=100-110$ mass region: Constraints of the $^{111}$In$(\gamma,p)/(\gamma,n)$ branching point relevant to the gamma-process}{2020}{O. Olivas-Gomez, A. Simon, O. Gorton, J. E. Escher, E. Churchman, P. Millican, R. Kelmar, C. S. Reingold, A. M. Clark, N. Cooper, C. Harris, S. L. Henderson, S. E. Kelly, F. Naqvi, A. Palmisano, D. Robertson, E. Stech, A. Spyrou, and W. P. Tan. Physical Review C: Nuclear Physics 102 (5), 055806.}

\clearpage
\textbf{REFEREED CONFERENCE PUBLICATIONS}

  \mypubentry{A Problem in the Statistical Description of Beta-Delayed Neutron Emission}{2023}{O. C. Gorton, C. W. Johnson, and J. E. Escher. EPJ Web of Conferences 284, 03013}
  \mypubentry{Improving nuclear data evaluations with predictive reaction theory and indirect measurements}{2023}{J. Escher, K. Bergstrom, E. Chimanski, O. Gorton, E. J. In, M. Kruse, S. Peru, C. Pruitt, R. Rahman, E. Shinkle, A. Thapa, W. Younes. EPJ Web of Conferences 284, 03012}
  \mypubentry{Neutron capture cross sections from surrogate reaction data and theory: connecting the pieces with a Markov-Chain Monte Carlo approach}{2021}{O. C. Gorton and J. E. Escher. Springer Proceedings in Physics, vol 254, pages 229-231}

}

\thesisabstract
{

  An ongoing problem in nuclear physics is our ability to predict the rate of
  neutron and gamma emission of short-lived nuclei. This is especially true for
  beta-delayed neutron emission, an important but understudied reaction relevant
  to r-process nucleosynthesis and the decay of fission fragments. In this
  dissertation, I examine three hypotheses to explain this puzzling discrepancy
  between our models and experimental results. To improve our predictive
  capabilities, I have developed a suite of new computational tools which
  combine nuclear structure from the shell model with statistical reaction
  codes. Finally, I argue in favor of such a unified framework, and I use the
  beta-delayed neutron emission of $^{94}$Rb as a case study.  

}

\hypersetup{
	pdftitle={\Thesistitle},
	pdfauthor={\Authorname},
	pdfsubject={\Degreefield}}

\begin{document}

\ChapterisTopLevel
\preliminarypages

\chapter*{Prologue}
\addcontentsline{toc}{chapter}{Prologue}

When asked, ``what are you pursing a Ph.D. in?'', I say ``\textit{computational
science}, which is another way of saying scientific computing, and my chosen
science is nuclear physics''. 

The computational science doctoral program is an interdisciplinary science
department. In practice, this department is concerned with the application of
computing to the sciences. Its students take courses in mathematical modeling,
parallel computing, machine learning, statistics, and finally a number of
courses in their field of interest. I took courses in physics and statistics.
Ph.D. candidates inevitably fall into ranks with practicing scientists of some
field of physical, social, or applied science. I have been trained as a nuclear
physicist and this dissertation is about computational nuclear physics.  The
purpose of this dissertation is to demonstrate that I have developed expertise
in the application of computational science to nuclear physics.

Several chapters of this dissertation are based on journal papers or other
published works. In such cases, I include a paragraph beginning with
\textit{italics} to point to the original publication, and to say something
about what my contributions to the work were. I also omit material from those
publications when appropriate, e.g.  if I did not contribute to it.

This dissertation has three parts, reflecting the three domains of my research:
(I) Shell model Methods (and applications), (II) Statistical Nuclear Reactions,
and (III) Beta-delayed Neutron Emission.  Each part reports contributions I have
made that stand alone in their merit and interest to their sub-field. However,
throughout Parts I and II, I will reveal connections to and foreshadowing of
Part~\ref{part3}, which in many ways represents the unification of the methods
and tools I develop in the first two thirds of the dissertation. It is therefore
worth presenting the following overview of Parts I, II, and III in order to
prepare the reader for what to expect from each chapter, and for what
relationships to look for among the various chapters and parts.

In reverse, Part~\ref{part3}: Beta-delayed Neutron Emission attempts to resolve
a mystery in applied nuclear reaction theory. There has been a discrepancy
between measured and predicted particle counts in a process called beta-delayed
neutron emission. This process relies on the nuclear structure of the nuclei
involved, and is described in part by a statistical nuclear reaction. The
methods and tools I have developed are uniquely suited to address this.
Part~\ref{part2}: Statistical Nuclear Reactions covers my contributions to
statistical nuclear reactions and in particular uncertainty quantification tools
to improve our evaluation of and constraints on phenomenological models. These
underlying phenomenological models of nuclear structure, which feed our
understanding of statistical nuclear reactions, can in turn be informed by
microscopic models of nuclear structure. Thus Part~\ref{part3} and
Part~\ref{part2} draw crucial theoretical inputs from Part~\ref{part1}: Shell
Model Methods. This first part covers the foundational understanding of nuclear
structure from the shell model perspective, and covers new developments in
computational methods to improve its usefulness for nuclear reactions, and the
unified picture of nuclear structure and reactions presented in
Part~\ref{part3}.

\subsection*{Part~\ref{part1}: Shell Model Methods}

The main application of nuclear structure to other areas of nuclear physics is
the calculation of matrix elements of nuclear transition operators. What are the
bound states of systems of interacting nucleons and with what probability do
transitions occur between those bound states?

\textbf{Chapter~\ref{ch:intro}}: My work in nuclear structure has been both in
the development of tools for computing and in the application of calculations to
other questions in physics. I begin Part~\ref{part1} of the dissertation with a
brief introduction to the nuclear shell model in Chapter~\ref{ch:intro}. The
shell model will be used throughout Part~\ref{part1}, and again in
Part~\ref{part3}.

\textbf{Chapter~\ref{ch:darkmatter}}: In Chapter~\ref{ch:darkmatter}, I showcase
a project I undertook early in my studies on a modern application of nuclear
structure: the search for dark matter. This chapter also has significant
relevance to Part~\ref{part3}: the formalism of the electroweak theory of dark
matter is identical to that of the complete treatment of beta decay, and
especially relevant for higher order corrections to the usual first
approximations.

\textbf{Chapters~\ref{ch:entropy},~\ref{ch:panash}, and~\ref{ch:comp}}: Next, I
move on and discuss the main tool I developed with my advisor: a new approximate
shell model code, PANASh (proton and neutron approximate shell model). The
method behind this code was inspired by similar efforts, and motivated by
investigations into proton-neutron entanglement from my masters work. This is
reviewed along with more recent results in Chapter~\ref{ch:entropy}. Then in
Chapter~\ref{ch:panash} I discuss the method itself and demonstrate its
effectiveness with results. I conclude the discussion of PANASh in
Chapter~\ref{ch:comp} where I detail the computational methods and analysis that
went into its programming. 

\textbf{Chapter~\ref{ch:statistical}}: In the final chapter of Part~\ref{part1},
I cover developments I have made to use the shell model to calculate statistical
quantities relevant to the nuclear reaction theory covered in Part~\ref{part2}:
gamma-ray strength functions and nuclear level densities. This development,
combined with the new shell model truncation scheme described in
Chapter~\ref{ch:panash}, is the cornerstone for the structure calculations
required in Part~\ref{part3}. I also propose a new formula for shell-model gamma
ray strength functions which differs from the accepted definition.

\subsection*{Part~\ref{part2}: Statistical Nuclear Reactions}

The second part of the dissertation covers my contributions to statistical
nuclear reactions and in particular an uncertainty quantification (UQ) tool I
developed to improve evaluation of and constraints on phenomenological models.
This code, COMMCAS, is now in use by multiple staff members at LLNL. These
developments were first motivated by the work of Dr. Jutta Escher on surrogate
reaction theory, which enables indirect measurements to constrain our models of
nuclear reactions. I extended Escher's work showing the breakdown of certain
approximations which would otherwise bypass the need for a more involved
theoretical treatment of such measurements. I also demonstrate the application
of COMMCAS to a problem in nuclear astrophysics.

\textbf{Chapter~\ref{ch:reactions}}: The first chapter introduces the main
concepts of nuclear reaction theory relevant to my work. These are the concepts
of low-energy nuclear reaction theory, compound nuclear reactions, and the
underlying phenomenological nuclear structure models.

\textbf{Chapters~\ref{ch:weisskopfewing} and~\ref{ch:surrogates} }: Next I
report my contributions to the surrogate reaction theory. First, in a paper with
Escher which demonstrates that the Weisskopf-Ewing approximation is not valid
for fast-neutron reactions. This extends prior work by Escher and others who
showed the same for neutron-capture and fission reactions. The breakdown of this
approximation thus motivates the need for more advanced reaction theory, and the
need for more sophisticated statistical methods (parameter inference and
uncertainty quantification) for evaluating indirect experimental measurements.
Chapter~\ref{ch:surrogates} briefly presents an application of full surrogate
reaction method from a conference proceeding I published with Escher. This used
new parameter inference tools I developed.

\textbf{Chapters~\ref{ch:commcas} and~\ref{ch:photodisintegration}}: The need
for new parameter inference and uncertainty quantification tools brought about
by the surrogate reaction method led to my development of a new code for the
task. The code's fairly generic title, Computational Model Monte Carlo Sampler
(COMMCAS), indicates its applicability to a wide range of Monte Carlo sampling
tasks for a wide class of computational models. The code has evolved over
several years and has seen contributions from two other graduate students and
one postdoc. COMMCAS is discussed in Chapter~\ref{ch:commcas}.
Chapter~\ref{ch:photodisintegration} follows a direct application of COMMCAS: I
initiated a collaboration between Escher, myself, and a group of
experimentalists performing an inverse reaction measurement aimed at
constraining a certain process in the astrophysical production of proton-rich
nuclei. Using COMMCAS (or rather, an early version of its current form), I was
able to improve the model agreement with the data and provide quantified
uncertainties for their nucleosynthesis predictions.

\subsection*{Part~\ref{part3}: Beta-delayed Neutron Emission}

A subtitle for Part~\ref{part3} would be: ``where structure and reactions
meet'', because in fact this work was born out of an effort between my Ph.D.
advisor, my Livermore mentor, and myself to craft a project that combines our
expertise in nuclear structure and reactions.

\textbf{Chapter~\ref{ch:betaintro}}: The problem of the missing neutrons: I
introduce the main problem of the final part of the dissertation. This is a
discrepancy between the statistical description of beta-delayed neutron emission
and the measured ratio of gammas to neutrons emitted from the products of beta
decay. 

\textbf{Chapter~\ref{ch:betatheory}}: This chapter introduces the theory of beta
decay required for our description of beta-delayed neutron emission, including
treatment of the lepton (electron and antineutrino) phase space factor with
leading order Coulomb corrections.

\textbf{Chapters~\ref{ch:results},~\ref{ch:results2}, and~\ref{ch:conclusion}}:
These are the main results of the dissertation: a treatment of beta delayed
neutron emission by combining the nuclear shell model structure with
Hauser-Feshbach statistical reactions. Along the way, I introduce a new method
for treating Porter-Thomas width fluctuations, which to my knowledge has never
been done before. 

\textbf{Chapter~\ref{ch:forbidden}}: The last chapter of the dissertation lays
out the theory necessary for the next major development of this work: full
treatment of the electroweak theory of beta decay within the framework of the
nuclear shell model. 


\PartisTopLevel

\part{SHELL MODEL METHODS}\label{part1}
\chapter{Low-energy Nuclear Structure}\label{ch:intro}

What are the properties of a bound system of interacting nucleons?  What is the
probability for transitions between those states when subjected to an external
field?  These questions are the day job of nuclear structure.  I am interested
in the application of nuclear structure to fundamental physics, such as the
search for the dark matter or neutrinoless double-beta decay, as well as
applications to nuclear astrophysics through the calculation of nuclear reaction
rates.

To address most of these needs, it is sufficient to restrict our theories to a
low-energy regime where the nuclear transitions are weak compared to the energy
holding the nucleus together. This allows us to use the main results of
time-dependent perturbation theory: Fermi's Golden Rule number
2~\cite{schiff1968quantum} states that the probability for a transition from an
initial nuclear state $| \Psi_i \rangle$ to a final one $| \Psi_f \rangle$ is
proportional to the squared matrix-element of the external field
$\hat{{H}}_{\text{ext}}$:
\begin{equation}\label{eq:1}
    T_{i\to f} = \frac{2\pi}{\hbar}|\langle \Psi_f | \hat{H}_{\text{ext}} | \Psi_i \rangle | ^2.
\end{equation}
This introduction will review the methods used in this work to model realistic
wave functions $\ket{\Psi}$ by solving the time-independent \schro equation.

\section{Accounting of bound states}

\begin{figure}
  \centering
  \includegraphics[width=0.8\textwidth]{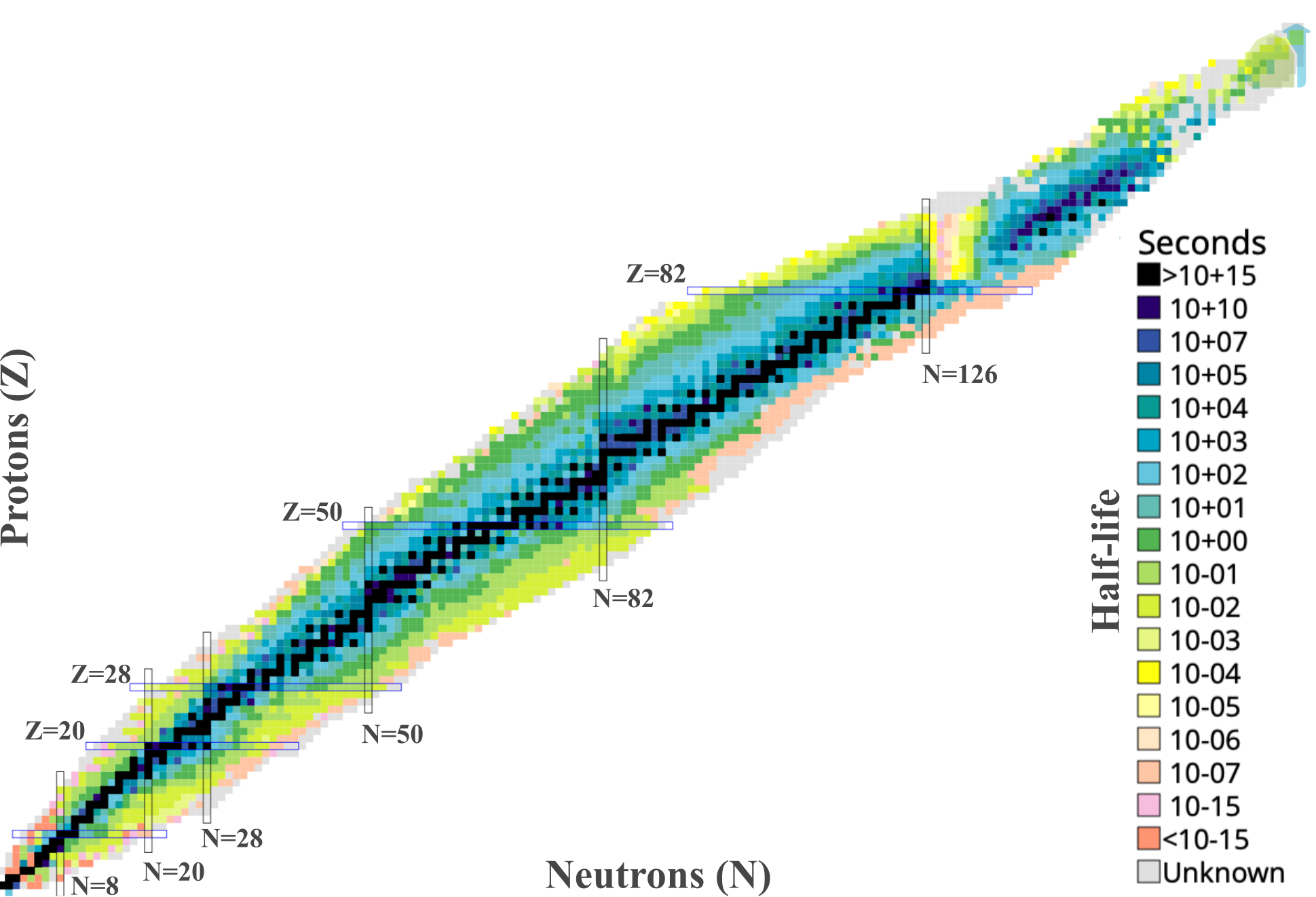}
  \caption[The chart of nuclei: ground state half-lives]{Chart of nuclei colored
    according to their ground state's half-life. Stable nuclei have an infinite half life (shown in black squares).}\label{fig:halflife}
\end{figure}

There are more than 3,300 known nuclei, each with a unique number of protons
($Z$) and neutrons ($N$). These are organized on the chart of nuclei in
Figure~\ref{fig:halflife}.  Only about 250 of these are stable in their ground
state configurations. These are the black squares in Figure~\ref{fig:halflife}
and they make up the center of the ``Valley of Stability''. Move away from this
valley and the half-life decreases rapidly until it vanishes and no bound states
can form.  Unstable nuclei decay spontaneously in any time between the life-time
of the universe and $10^{-20}$ seconds, although a more typical half-life is
perhaps $10^{-1}$ seconds for a nucleus not too far from stability.   

Most neutron rich nuclei ($N>Z$) decay when one of their neutrons turns into a
proton and emits an electron and an electron anti-neutrino:
\begin{equation}
  n \to p + e^- + \bar \nu_e.
\end{equation}
This process, $\beta^-$ decay, arises from the weak nuclear force and can also
be treated with equation~\eqref{eq:1}.  Other decay modes for ground-state
nuclei are $\alpha$ decay and spontaneous fission, which will not be covered
here.

So far, I have only discussed the properties of nuclear ground states. But
nuclei can absorb a large amount of energy before coming unbound, and meanwhile
can exist in a finite number of discrete internal configurations.  While very
light nuclei can have only a small number of bound configurations ($^1$H: 1,
$^{8}$B: 5), medium-mass nuclei such as $^{56}$Fe can have hundreds of bound
states. The lifetime of these states is measured in picoseconds ($10^{-12}$),
with decay modes being entirely dominated by electromagnetic transitions to
lower states via the emission of gamma photons.  The energy levels of these
excited states are typically millions of electron volts (MeVs).  Above the
threshold energy called the neutron separation energy, the nucleus has enough
average energy for a neutron to escape. This might not happen right away,
however. Quasi-bound states in this regime are called resonances, and they can
be studied in some approximation with the same methods as bound states.

\section{Observables}

In the previous section I discussed some basic facts about the bound states of
nuclei. These inform the kinds of observables we would like our nuclear
structure models to predict: nuclear binding energies (equivalently, the nuclear
masses), energies of excited states, and half-lives of those excited states. 

The basic approach of modern nuclear structure models is to use the language of
many-body quantum mechanics to define a Hamiltonian $\hat H_0$ operator whose
eigenstates $\ket{\Psi}$ are the bound states of the nucleus, and whose
eigenvalues are the binding energies of the ground state and excited states.  To
first order, this Hamiltonian contains only the effective nuclear strong force
and the repulsive proton Coulomb interaction. To compute transition
probabilities between those excited states, we assume that, for example, the
electromagnetic interaction is weak compared to the nuclear binding force, and
can be treated perturbatively: $\hat H = \hat H_0 + \hat H_{EM}$. In short, we
take the pure eigenstates $\ket{\Psi}$ of $\hat H_0$, and compute Fermi's Golden
Rule:
\begin{equation}
  T_{i\to f} = \frac{2\pi}{\hbar} |\langle \Psi_f | H_{EM} | \Psi_i \rangle|^2.
\end{equation}
Basic energy arguments restrict this approximation to transitions of energies
small compared to the nuclear binding energy. I will also sometimes write in
terms of decay widths which are inversely related to the half life of the
initial state:
\begin{equation}
    \Gamma_{i\to f} = \frac{\hbar}{t_{1/2}} = \hbar T_{i\to f}.
\end{equation}

The transition amplitude for a general operator $|\langle
f|\hat{\mathcal{O}}|i\rangle|^2$ is a squared matrix element. We will see later
that many of the operators we are interested in can be seen as one-body
operators (usually because we are assuming some sort of impulse approximation).
Such operators can be written:
\begin{equation}
  \hat{\mathcal{O}} = \sum_{ab} O_{ab} \hat c_a^\dagger \hat c_b,
\end{equation}
where $\hat c_a$, $\hat{c}_b^\dagger$ are one-body creation, annihilation
operators and $O_{ab}=\braket{a|O|b}$ are the matrix elements of $O$ in the
one-body basis. The matrix elements of one-body operators can be written as
\begin{equation}\label{eq:spop}
  \begin{split}
   \langle \Psi_f | \hat{\mathcal{O}} | \Psi_i \rangle 
   = \sum_{ab} O_{ab} \langle \Psi_f | \hat c_a^\dagger \hat c_b | \Psi_i
   \rangle 
   = \sum_{ab} O_{ab} \rho^{fi}_{ab}, 
 \end{split}
\end{equation}
where $\rho^{fi}_{ab} \equiv \langle \Psi_f | \hat c_a^\dagger \hat c_b | \Psi_i
\rangle$ are called one-body density matrices, or one-body transition density
(OBTD) matrices. They are a reduced and compact form of the information stored
in the wave functions. For this reason, the OBTD matrices are a key product of
nuclear structure models.

The two most important groups of transition operators for this text are the
electromagnetic (E1, E2, M1) and weak (Fermi and Gamow-Teller) transition
operators. In both cases, we rely on the long-wavelength (low-energy) limit to
use only the leading-order terms in a multipole expansion of the perturbing
external fields (electromagnetic or electroweak). Each will be defined in detail
as needed, but a summary following Suhonen's text~\cite{suhonen2007nucleons},
Brusssard and Glaudeman's text~\cite{brussard1977shellmodel}, and Fox's
dissertation~\cite{fox2020uncertainty} follows below.

The standard form for a multipole electromagnetic transition probability, for
$X=$ $M$agnetic or $E$lectric character of order $L$ from an initial state $i$
to a final state $f$ is 
\begin{equation}\label{TEM}
    T^{XL}_{fi} = \frac{8\pi}{\hbar}\frac{(L+1)}{ L[(2L+1)!!]^2}
    \left ( \frac{E_\gamma}{\hbar c} \right ) ^{2L+1} B(XL; i \to f),
\end{equation}
where $B$ is the reduced transition probability (B-value), 
\begin{align}\label{eq:bvalue}
    B(XL; i \to f) &\equiv \frac{1}{2J_i+1}|\bra{\Psi_f}|\mathcal{M}_{XL}|\ket{\Psi_i}|^2\\
    &= \frac{1}{2J_i+1}\sum_{m_fm_iM} |\bra{\Psi_f(m_f)}\mathcal{M}_{XLM}\ket{\Psi_i(m_i)}|^2.
\end{align}
This is a strength function which assumes orientation-independent operators and
has been summed over all final magnetic substates and averaged over all initial
magnetic substates. The double-bar $||$ denotes the reduced matrix elements
following the Wigner-Eckart theorem~\cite{edmonds1957angular}.  One computes the
reduced B-values in~\eqref{eq:bvalue} using the single-particle operator
expansion~\eqref{eq:spop}.

The electric one-body operators have the form:
\begin{align}
    \mathcal{M}_{ELM} = e_p M_{LM}(q\vec{x})&\equiv e_p j_L(qx)Y_{LM}(\Omega_x),
\end{align}
where $e_p$ is the proton charge, $j_L(qx)$ are spherical Bessel functions and
$Y_{LM}(\Omega_x)$ are spherical harmonics. Electromagnetic transitions can be
highly collective, involving many nucleons. Because we often work in a truncated
single-particle space (treating only single particle states near the Fermi
surface), this operator is often modified empirically to estimate the effects of
the truncated space. In particular,  one introduces effective charges, endowing
neutrons with a charge. For example, one might set $e_p=1.4$ and $e_n=0.4$
relative to the proton charge.

The magnetic one-body operators are:
\begin{align}
    \mathcal{M}_{MLM} = \frac{\mu_N}{\hbar c}\left[ \frac{2}{L+1}g_l \bm l + g_s \bm s \right] \cdot \nabla M_{JM},
\end{align}
where the gyromagnetic ratios $g_l$ and $g_s$ modify the couplings to orbital
angular momentum and spin relative to the nuclear magneton (in Gaussian units):
\begin{equation}
 \mu_N = \frac{e\hbar}{2m_p} = 0.10515\ ec \text{ fm}.   
\end{equation}
For protons $g_l=1$, $g_s=5.586$ and for neutrons $g_l=0$, $g_s=-3.826$.  The
matrix elements of these operators in a harmonic oscillator basis (the usual
choice for shell model theory) have standard integral forms that can be found in
many references~\cite{blatt1991theoretical, brussard1977shellmodel,
suhonen2007nucleons}. Some of these are given in later chapters.

\section{The nuclear shell model}

The nuclear shell model treats the nucleus as a many-body system of interacting
Fermions with two species: protons and neutrons. The original shell model
consisted of a mean-field model, approximating the $A$-body nuclear interaction
as a system of $A$ non-interacting particles in a mean-field potential produced
by the $A-1$ nucleons.  Today, the shell model refers to the interacting shell
model, or configuration interaction shell model. While the individual nucleons
are placed in a fixed set of single-particle configurations, these
configurations interact via 1- and 2-body matrix elements which account for the
residual, beyond the mean-field interactions.  In the interest of brevity, I
omit discussion of the many stepping stones between mean-field methods and the
full configuration interaction (FCI) shell model. These are the classic
beyond-mean field methods, still in widespread use today, such as the
Tamm-Dancoff and the random phase approximations. To summarize these methods,
they modify the mean field by including either real or quasi (non-particle
number conserving) excitations about the Fermi surface. They include mixtures of
Slater determinants, but only a handful of specially crafted particle-hole
states. FCI considers all possible configurations within a finite set of
single-particle states.  First I will discuss the form of the wave functions
composed of these configurations.

We will consider factorized wave functions for our nuclear basis: 
\begin{equation}
    \ket{\phi} = \ket{p}\ket{n},
\end{equation}
where $\ket{p}$ are many-proton wave functions, and $\ket{n}$ are many-neutron
wave functions. Each of these, in turn, is a product of properly normalized and
anti-symmetric products of single-proton(neutron) wave functions, otherwise
known as Slater determinants. As we work in second quantization, these are
represented by strings of fermion creation operators $a_i^\dagger$ acting on a
vaccuum state. A 3-proton wave function (Slater determinant) might be:
\begin{equation} 
  \ket{p} = \hat a_1^\dagger \hat a_2^\dagger \hat a_3^\dagger \ket{0}.  
\end{equation}
The vaccuum state may be either a true vaccuum (no particles), or a sea of
fully-occupied states representing an inert core.  The fermion nature of these
states is encoded the anti-commutation relations of the
operators~\cite{fetter2012quantum}:
\begin{equation}\begin{split}
    \{\hat{a}_i,\hat{a}^\dagger_j\}&\equiv\hat{a}_i\hat{a}^\dagger_j+\hat{a}^\dagger_j\hat{a}_i,
        =\delta_{ij}\\
    \{\hat{a}_j,\hat{a}_j\}&=\{\hat{a}^\dagger_i,\hat{a}^\dagger_j\}=0.
\end{split}\end{equation}
For example, two fermions cannot occupy the same state,
$(\hat{a}^\dagger_i)^2=0$, and therefore the maximum occupancy of a state
$\phi_i$ is one. 

The state created by $\hat a_i^\dagger$ is an arbitrary fermion wave function.
The most common choice is a harmonic oscillator (HO) state; in principle this is
the solution to the three-dimensional, single-particle Schrodinger equation for
the mean-field nuclear interaction.  These states carry the HO quantum numbers:
\begin{itemize}
    \item $n_i$: principle quantum number
    \item $l_i$: orbital angular momentum
    \item $j_i$: total angular momentum, $\bm{j}=\bm{l}+\bm{s}$
\end{itemize}
Each HO single-particle \textit{level} (or \textit{orbit}) $n_i l_j j_i$ has a
parity $-1^{l}$ and $2j+1$  degenerate \textit{states} with $j_z=m$ labels:
$m=-j, -j+1,...,j-1,j$. 

\begin{figure}[htb]
    \centering
    \includegraphics[width=0.8\textwidth]{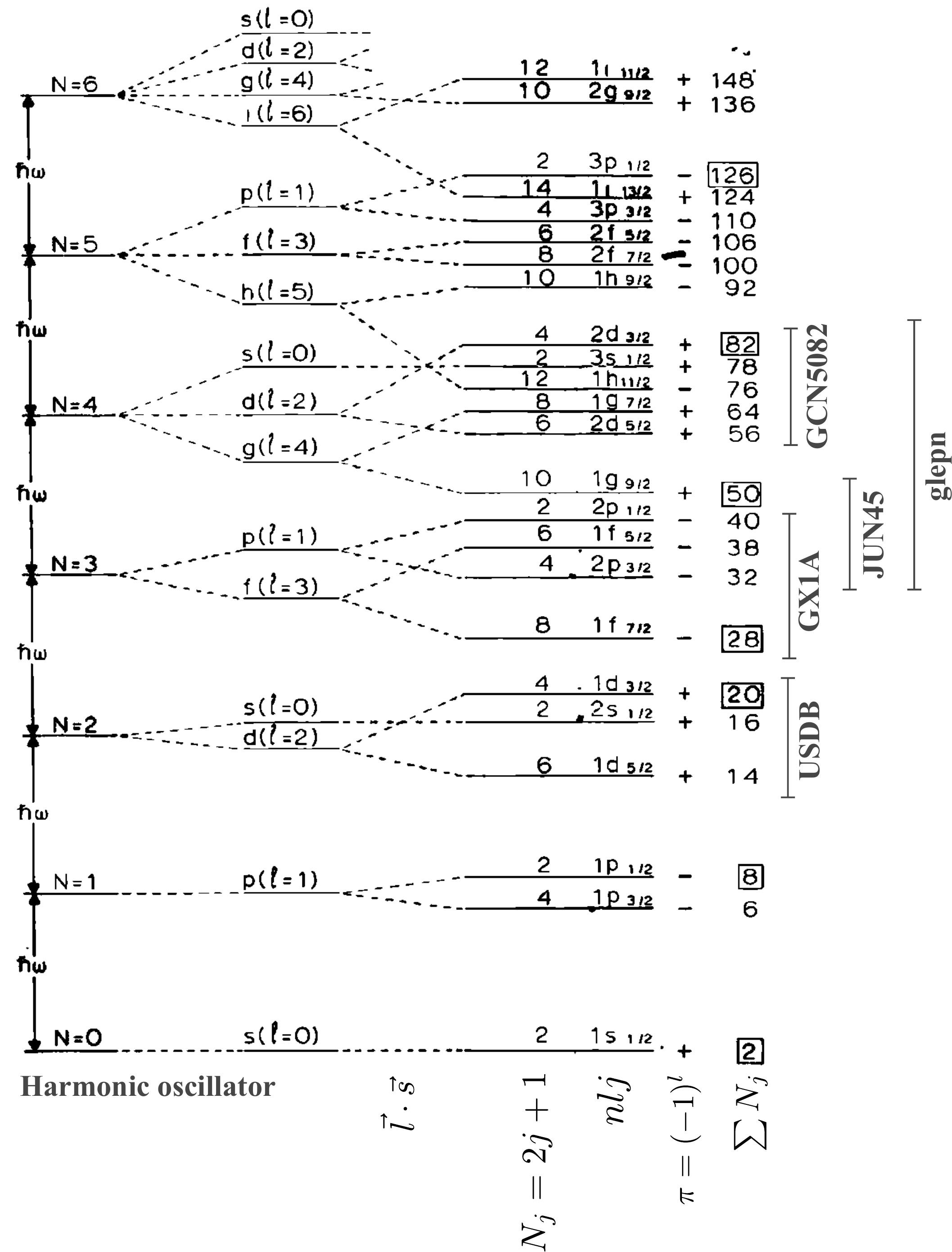}
    \caption[Shell model single particle levels]{Brussaard and Glaudeman's~\cite{brussard1977shellmodel} approximate ordering of the single-particle levels of a harmonic-oscillator potential, with annotations. The vertical lines right of the figure show the approximate location of the single-particle valence spaces of phenomenological interactions used in this work. The labels for cumulative maximum particle count, $\sum N_j$, are boxed at the magic numbers 2, 8, 20, 28, 50, 82, 126. }
    \label{fig:spslevels}
\end{figure}

The standard ordering of single particle levels and their quantum numbers are
shown in Figure~\ref{fig:spslevels}.
One difference from single particle states in atomic physics is that states with
higher-$j$ have lower energy; the nuclear spin-orbit term is attractive.  The
exact ordering of the single particle levels in terms of their energies depends
on the nature of the effective interaction used. Energy gaps between groups of
these levels result in \textit{magic quantum numbers} of nucleons: 2, 8, 20, 28,
50, 82, 126, which have special properties such as especially strong binding
energies. 

To construct a finite shell model basis, we must truncate the infinite
harmonic-oscillator space, for example, to some maximum oscillator quanta.
Furthermore, for medium to heavy-mass nuclei (let's say, $A>20$), we must resort
to a `frozen-core' shell model, hereafter referred to as the large-scale shell
model (LSSM): one assumes that sufficiently large energy gaps between
single-particle states allows for scale-separation of an active valence space
from an inert core of nucleons. See Figure~\ref{fig:spsvalence}. In such cases,
the interaction must be renormalized, and the description of highly-collective
states may be lost.

\subsection{The shell model Hamiltonian}

To find wave functions for nuclei, we find low-lying states of a nuclear
Hamiltonian by the configuration-interaction method in a shell-model
basis~\cite{brussard1977shellmodel,brown1988status,caurier1990full}.  Any
many-body Hamiltonian can be written in second quantization  formalism as a
polynomial in creation and annihilation operators~\cite{ring2004nuclear}:
\begin{equation}
        \hat{H} = \sum_{i}\epsilon_i \hat{a}_i^\dagger \hat{a}_i + \frac{1}{4} \sum_{ijkl}V_{ijkl}\hat{a}_i^\dagger \hat{a}_j^\dagger \hat{a}_l \hat{a}_k,
        \label{2ndquant}
\end{equation}
where $\epsilon_i$ are single particle energies and $V_{ijkl}$ are the two-body
interaction matrix elements. The single-particle operators $\hat{a}^\dagger_i$
create spin-1/2 nucleons in simple harmonic oscillator states with quantum
numbers: $n_i$ (radial quantum number), $l_i$ (orbital angular momentum), and
$j_i$ (total angular momentum). Many-body states are constructed as
antisymmetrized products of these single particle states.

The most general form of the solution to the shell model Hamiltonian is not a
pure Slater determinant, 
\begin{equation}
  \ket{\Phi} = \prod_{i=1}^N \hat a^\dagger_{\alpha_i}\ket{0},
\end{equation}
but a mixture:
\begin{equation}
  \ket{\Psi} = \sum_i \Psi_i \ket{\Phi_i}.
\end{equation}
In the full configuration interaction shell model, we begin with a finite list
of single-particle states and construct a basis consisting of all possible
Slater determinants.

To make calculations tractable, we limit the number of single particle valence
states. For example, one might assume a fixed $^{16}$O core and allow valence
nucleons in the $1s_{1/2}$-$0d_{3/2}$-$0d_{5/2}$ orbits, colloquially known as
the \textit{sd} shell; other examples are the $pf$-shell ($^{40}$Ca core with
valence orbits $1p_{1/2,3/2}$-$0f_{5/2,7/2}$) and the combined $sd$-$pf$ shells.
Starting from a finite single-particle valence space yields a finite many-body
basis~\cite{caurier2005shell}:
\begin{equation}
    | \Psi \rangle = \sum_\alpha c_\alpha | \alpha \rangle, \label{CI}
\end{equation}
where we use the occupation representation of Slater determinants, that is, of
the form $| \alpha \rangle = \prod_i \hat{a}_i^\dagger | 0 \rangle .$
Furthermore, we factorize the basis into proton ($p$) and neutron ($n$)
components, so that we can write:
\begin{equation}
| \alpha \rangle = | p \rangle \otimes | n \rangle. \label{bipartbasis}
\end{equation} 
Using Eq.~(\ref{2ndquant}) and the factorized basis (\ref{CI}) one can
compute~\cite{caurier2005shell,johnson2013factorization} the matrix elements of
the Hamiltonian in the many-body basis, $H_{\alpha, \beta} = \langle \alpha |
\hat{H} | \beta \rangle.$ Then the time-independent Schr\"odinger equation
becomes a simple matrix eigenvalue problem: $\mathbf{H} \vec{c} = E \vec{c}$.

\subsection{$M$-scheme versus $J$-scheme}

In this work we work in either the $M$-scheme or the $J$-scheme. These are names
for constraints we place on our basis states depending on which quantum numbers
we choose to be fixed (total angular momentum $J$, or $z$-component of angular
momentum $J_z\equiv M$). The Hamiltonian commutes with both of these operators:
\begin{align}
    \hat{J}^2\ket{\Psi} &= j(j+1)\hbar^2\ket{\Psi}\\
    \hat{J}_z\ket{\Psi} &= m\hbar\ket{\Psi},
\end{align}
and so neither quantum number will be changed by the action of the Hamiltonian.
One can therefore construct a smaller basis with either of these quantum numbers
fixed, but not both. Basis states will in general be in a superposition of the
other quantum number.  The advantage of the $M$-scheme is that the $M$ quantum
number is additive, which makes computing matrix elements simpler. This choice
is one factor that contributes to the efficiency of {\tt
BIGSTICK}~\cite{johnson2013factorization}.  The $J$-scheme has the advantage of
smaller basis dimensions than the $M$-scheme, but at the cost of more
complicated angular momentum couplings. However, the $J$-scheme is the only
choice when truncating in the many-body space, since a truncation in the
$M$-scheme may leave the many-body basis states in a linear combination of total
angular momenta. This will be important in Chapter~\ref{ch:panash}.

\subsection{Weight factor truncation in configuration space}\label{sec:wfactor}

\begin{figure}[htb]
    \centering
    \includegraphics[width=0.6\textwidth]{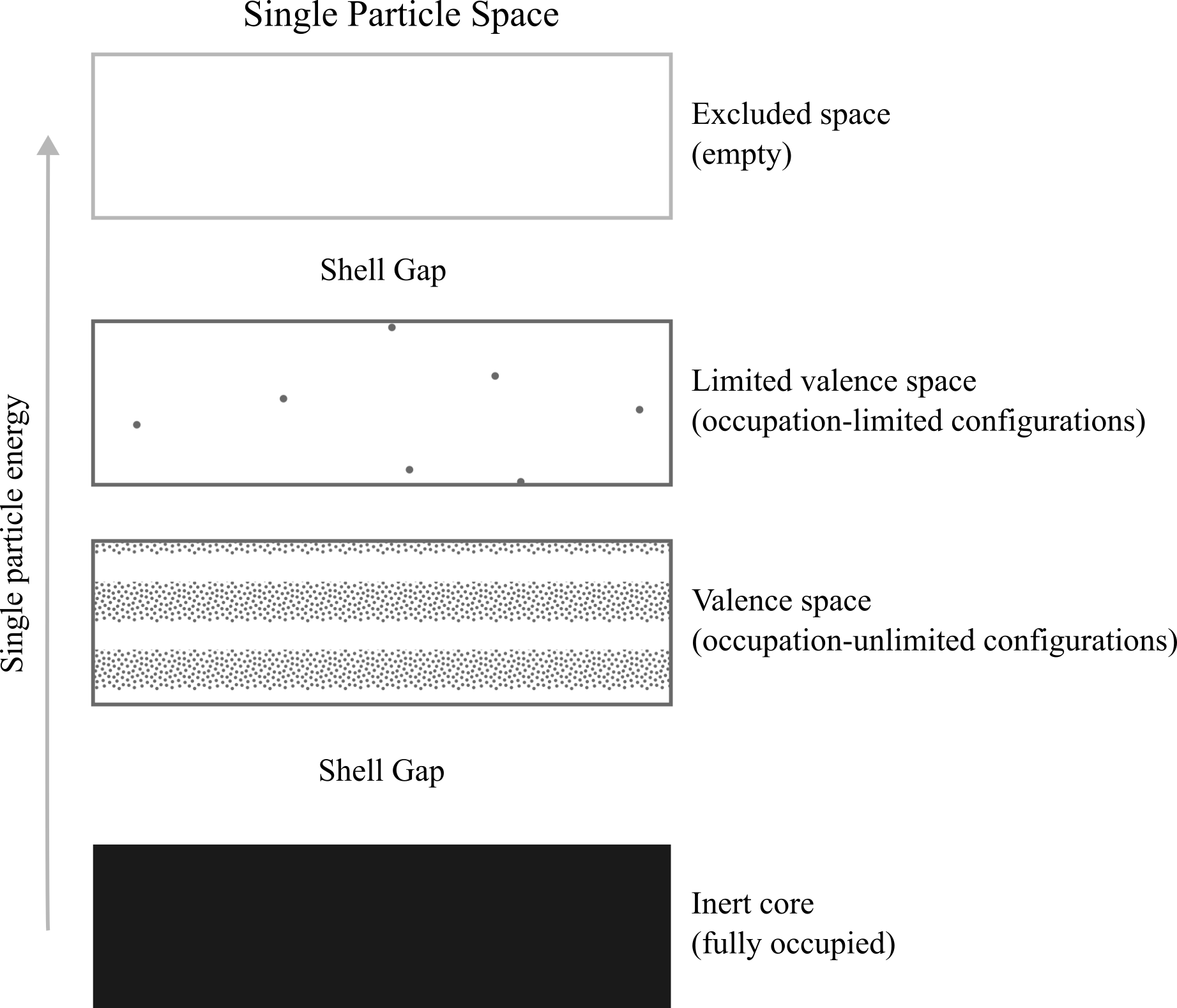}
    \caption[Shell model valence space]{Shell model valence space with an inert core, active valence space, a limited valence space, and an infinite set of excluded orbits above. }
    \label{fig:spsvalence}
\end{figure}

Even with the double truncation of the single-particle space (exclusion of an
infinite number of high-energy states and an inert core), one can easily reach
computationally inaccessible matrix dimensions above $10^{16}$, e.g., in the
$sdpf$ valence space. This is due to the combinatorial growth of possible
configurations for any given set of single-particle states (orbits).  Therefore,
additional truncation is often required. One such method is to define a limited
valence space by restricting the number of particles that can occupy some subset
of the single particle states. (See Figure~\ref{fig:spsvalence}.)
In the {\tt BIGSTICK} shell model code, a general class of truncation schemes
are implemented which encompasses both (1) the $n$-particle $n$-hole truncation
from atomic physics and (2) the $N_\text{max}$ truncation from the no-core shell
model. This is done with the ``weight-factor'' truncation
scheme~\cite{johnson2013factorization}: each single particle state is assigned
an artificial additive quantum number called the weight $w$. The many-body
configurations are limited by their total weight $W = \sum_i w_i$ across all
single particle states. For example all normal valence space orbits could be
assigned a weight of 0, and a limited valence space defined by a set of orbits
with a weight of $1$. A $W_\text{max}=1$ truncation would allow for all
configurations in the valence space, plus all configurations with one particle
excited into the limited valence space.

\subsection{Phenomenological interactions}

The parameters $\epsilon_i$ and $V_{ijkl}$ in Eq.~(\ref{2ndquant}) are input
parameters of the Hamiltonian.  In principle these matrix elements could be
obtained as integrals of an effective operator from some \textit{ab initio}
theory of the nuclear force. In fact, many of the phenomenological interactions
begin life as such, and are then adjusted to fit experimental data.  For our
calculations we use high-quality empirical interactions fitted separately in
each model space to experimental spectra.  For details see the reviews in
~\cite{brussard1977shellmodel,brown1988status,caurier2005shell}. 

Some of examples are the USDB, GX1A, JUN45, and glepn interactions used in this
work. Each of these corresponds to a particular choice of single particle
states, shown in Figure~\ref{fig:spslevels}. Details on these and other
interactions used in this work can be found in Appendix~\ref{sec:interactions}.

\subsection{Isospin}

Isotopic spin, or ``isospin'' was introduced in nuclear physics to recognize the
charge-independence of the nuclear force. These will become relevant when
describing the charge-violating transitions of beta decay. Despite the important
differences between protons and neutrons in other areas, including other areas
of nuclear physics, it is convenient to treat protons and neutrons as two
projections of a general nucleon particle of isospin-1/2. The isospin states are
labeled $\ket{T, T_z}$ (sometimes $\ket{T, M_T}$).  In the isospin Hilbert
space, we take the convention that a proton is isospin-up:
\begin{equation}
    \ket{p} = \ket{\frac{1}{2}, +\frac{1}{2}} =
    \begin{pmatrix}
        1\\0
    \end{pmatrix},
\end{equation}
while the neutron is isospin-down:
\begin{equation}
    \ket{n} = \ket{\frac{1}{2}, -\frac{1}{2}} =
    \begin{pmatrix}
        0\\1
    \end{pmatrix}.
\end{equation}
Analogously to normal spin, the isospin $T$ is an approximate quantum number. We
can add such states with the usual vector coupling arithmetic.  In this work we
won't concern ourselves with the modern definition in terms of quark states. We
have the usual Pauli matrices, now for isospin:
\begin{align}
    \bm \tau_x = \begin{pmatrix}
        0 & 1 \\
        1 & 0
    \end{pmatrix}, 
    \bm \tau_y = \begin{pmatrix}
        0 & -i \\
        i & 0
    \end{pmatrix}, 
    \bm \tau_z = \begin{pmatrix}
        1 & 0 \\
        0 & -1
    \end{pmatrix}
\end{align}
Later we will be interested in beta decay, which involves transitions between
neutron and proton states. We can define the following operators:
\begin{align}
    \bm \tau_+ &= \bm \tau_x+i\bm\tau_y = 
    \begin{pmatrix}
        0 & 1 \\
        0 & 0
    \end{pmatrix},\\
    \bm \tau_- &= \bm \tau_x - i \bm \tau_y =
    \begin{pmatrix}
        0 & 0 \\
        1 & 0
    \end{pmatrix},
\end{align}
which have the important effects: $\bm \tau_+\ket{n} = \ket{p}$, $\bm\tau_-\ket{p}=\ket{n}$.

\chapter{The Search for Dark Matter}\label{ch:darkmatter}

\textit{This chapter is based on a paper I co-authored as first author with my
  advisor Calvin Johnson, ``dmscatter: A fast program for WIMP-nucleus
  scattering'' by Oliver Gorton, Calvin Johnson, Changfeng Jiao, and Jonathan
Nikoleyczik''.}
I will start by pointing out what I did not do: I did not derive the effective
field theory which determines the electroweak expansion of nuclear form factors.
I took as established the formalism for the effective field theory of WIMPs; the
domain of this contribution is in the application of nuclear structure to
calculate the required electroweak responses of the nuclei.  I (1) designed and
developed the code starting from a set of subroutines written by then-postdoc
Changfeng Jiao for computing single-particle matrix elements of electroweak
operators and nuclear response functions, (2) derived a form of the dark matter
event rate integral which could be numerically integrated in one dimension, and
(3) optimized the algorithm and code for parallel performance, resulting in a
speedup of 2 to 3 orders of magnitude compared to the Mathematica equivalent. I
wrote the majority of the manuscript with edits from Johnson.

This chapter is a demonstration of the applications of low-energy nuclear
structure to other areas of physics, with ties to another topic in this
dissertation, beta decay.  One possible candidate for dark matter is a new type
of particle called weakly interacting massive particles (WIMPs). The `weak'
moniker here is not an insult to these elusive particles, but an indication that
they may interact via the weak force with ordinary nucleons. Attempts to
directly detect dark matter in the laboratory therefore rely on the electroweak
theory of the nucleus, the same theory governing beta decay.  The direct search
for dark matter is an application of nuclear structure theory, and in particular
the nuclear shell model which can provide microscopic descriptions of the nuclei
used in WIMP detectors.

\section{Introduction}

The composition of the universe remains a fundamental puzzle to science.
Astrophysical and cosmological evidence indirectly but strongly suggests that a
substantial fraction (roughly a quarter) of the universe's mass-energy is made
of some as-yet unidentified nonbaryonic
particles~\cite{blumenthal1984formation,bertone2018history}.  Substantial
experimental effort has been and continues to be expended to directly detect
this `dark matter'. Because dark matter interacts with baryonic matter weakly
and may be very massive compared to baryonic particles--WIMPs or \textit{weakly
interacting massive particles}--these experiments attempt to measure the recoil
of nuclei from unseen and (mostly) elastic
collisions~\cite{primack1988detection,feng2010dark}. 

Originally it was assumed  that dark matter particles would simply couple either
to the scalar or spin densities of
nucleons~\cite{goodman1985detectability,sadoulet1999deciphering}.  But a few
years ago Fitzpatrick \textit{et al.} used effective field theory (EFT)
calculations assuming Galilean invariance to identify upwards of 15 possible
independent couplings between nonrelativistic dark matter and
nucleons~\cite{fitzpatrick2013effective,anand2014weakly,vietze2015nuclear,hoferichter2020coherent}. 

The enlargement of the possible couplings motivates a variety of nuclear targets
used in the detectors. More targets better constrain the actual coupling, but
also complicate simulations of detector responses. To aid such simulations,
Anand, Fitzpatrick, and Haxton made available a script written in Mathematica
computing the dark matter event rate spectra~\cite{anand2014weakly};  this
script, \lstinline{dmformfactor}, embodied the nuclear structure in a shell
model framework and the user could choose the coupling to the EFT-derived
operators.  { An updated Mathematica script has been developed and
applied~\cite{xia2019pandaxii}.}
 
Not only did the EFT framework break new ground in the planning and analysis of
dark matter direct detection experiments, the Mathematica script made the new
framework widely accessible.  Like many scripts in interpreted languages,
however, {\tt dmformfactor} is not fast, and scanning through a large set of
parameters, such as exploring the effects of mixing two or more couplings or
carrying out uncertainty quantification~\cite{fox2020uncertainty}, ends up being
time-consuming.

Inspired by the Mathematica script {\tt dmformfactor}, we present here  a fast
modern Fortran code, {\tt dmscatter}, for computing WIMP-nucleus scattering
event rates using the previously proposed theoretical framework. The output is
designed to align with practices of current dark matter searches.  Intermediate
results such as nuclear form factors can be easily accessed.  With advanced
algorithmic and numerical implementation, including the ability to take
advantage of multi-core CPUs, our code opens up new areas of research: to
rapidly explore the EFT parameter space including interference terms, and to
conduct sensitivity studies to address the uncertainty introduced by the
underlying nuclear physics models.  Furthermore, we enhance the accessibility by
including Python wrapper and example scripts which can be used to call the
Fortran code from within a Python environment.

\section{Theoretical Background}

Although the formalism is fully developed and presented in the original papers
~\cite{fitzpatrick2013effective,anand2014weakly,vietze2015nuclear,hoferichter2020coherent},
for completeness and convenience we summarize the main ideas here.

The key product of the code is the differential event rate for WIMP-nucleus
scattering events in number of events per MeV. This is obtained by integrating
the differential WIMP-nucleus cross section over the velocity distribution of
the WIMP-halo in the galactic frame:
\begin{equation}\label{ER}
	\frac{dR}{dE_r}(E_r)
	 = N_T n_\chi \int \frac{d\sigma}{dE_r}(v,E_r)\ \tilde{f}(\vec{v})\ v\ d^3v,
\end{equation}
where $E_r$ is the recoil energy of the WIMP-nucleus scattering event, $N_T$ is
the number of target nuclei, $n_\chi = \rho_\chi/m_\chi$ is the local dark
matter number density, $\sigma$ is the WIMP-nucleus cross section.  The dark
matter velocity distribution in the lab frame, $\tilde{f}(\vec{v})$, is obtained
by boosting the Galactic-frame distribution $f(\vec{v})$: $\tilde{f}(\vec{v}) =
f(\vec{v} + \vec{v}_{earth})$, where $\vec{v}_{earth}$ is the velocity of the
earth in the galactic rest frame.

Next is the Halo model which describes the distribution of dark matter, encoded
in the function $\tilde f(\vec{v})$.  There are many models for the dark matter
distributions of galaxies. We provide the Simple Halo Model (SHM) with
smoothing, a truncated three-dimensional Maxwell-Boltzmann distribution:
\begin{equation}\label{eq: f}
    f(\vec{v}) = \frac{\Theta(v_{esc}-|\vec{v}|)}
        {N_{esc}\pi^{3/2}v_0^3}
        \left\{\exp[-(\vec{v}/v_0)^2] - \exp[-(v_{esc}/v_0)^2] \right\},
\end{equation}
where $v_0$ is some scaling factor (typically taken to be around $220\
\mathrm{km/s}$), and $N_{esc}$ re-normalizes due to the cutoff
\cite{drukier1986detecting, freese1988signal}. Halo distributions are not the
focus of this paper, and we leave the implementation of more sophisticated halo
models, such as SMH++ \cite{evans2018shm}, to future work.  The integral in
equation (\ref{ER}) is evaluated numerically. Details can be found in \ref{sec:
integral}.

The differential scattering cross section is directly related to the scattering
transition probabilities $T(v,q(E_r))$: 
\begin{align}
    \frac{d\sigma}{dE_r}(v,E_r) = 2m_t\frac{d\sigma}{dq^2}(v,q) = \frac{2m_T}{4\pi v^2} T(v,q).
\end{align}
The momentum transfer $q$ is directly related to the recoil energy by
$q^2=2m_tE_r$, where $m_t$ is the mass of the target nucleus in GeV$/c^2$.

The WIMP-nucleus scattering event probabilities are computed as a sum of squared
nuclear-matrix-elements: 
\begin{align}\label{eq:T1}
    T(v,q) = \frac{1}{2j_\chi +1}\frac{1}{2j_T+1} \sum_{M_i M_f} \left |\Braket{j_TM_f | \mathcal{H} | j_TM_i}\right |^2 \\
    = \frac{1}{2j_\chi +1}\frac{1}{2j_T+1} \left |\Braket{j_T || \mathcal{H} || j_T}\right |^2 
\end{align}
which we have rewritten in terms of reduced (via the Wigner-Eckart theorem)
matrix elements~\cite{edmonds1957angular}, as denoted by the double bars $||$.
Here $v$ is the speed of the WIMP in the lab frame, $q$ is the momentum
transferred in the collision, and $j_\chi$ and $j_T$ are the intrinsic spins of
the WIMP and target nucleus, respectively. $\mathcal{H}$ is the WIMP-nucleus
interaction.

The WIMP-nucleus interaction $\mathcal{H}$ is defined in terms of the effective
field theory Lagrangian constructed from all leading order combinations of the
following operators: 
\begin{equation}
    i\frac{\vec{q}}{m_N},\ \vec{v}^\perp,\ \vec{S}_\chi,\ \vec{S}_N.
\end{equation}
$\vec{v}^\perp$ is the relative WIMP-target velocity and $\vec{S}_\chi,
\vec{S}_N$ are the WIMP and nucleon spins, respectively. There are fifteen such
combinations, and $\mathcal{H}$ is specified
implicitly by corresponding coupling constants $c_i^x$, (for $i=1,...,15$),
where $x=p, n$ for coupling to protons or neutrons individually:
\begin{equation}
    \mathcal{H} = \sum_{x=p,n}\sum_{i=1,15} c^x_i \mathcal{O}_i^x,
\end{equation}
and the 15 momentum-dependent operators are:
\allowdisplaybreaks
\begin{align}
    \mathcal{O} _1 &= 1_\chi 1_N \\
    \mathcal{O} _2 &= (v^\perp)^2  \\
    \mathcal{O} _3 &= i\vec{S}_N \cdot \left(\frac{\vec{q}}{m_N}\times
        \vec{v}^\perp\right)\\
    \mathcal{O} _4 &= \vec{S}_\chi \cdot \vec{S}_N \\
    \mathcal{O} _5 &= i\vec{S}_\chi \cdot \left(\frac{\vec{q}}{m_N}\times
        \vec{v}^\perp\right) \\
    \mathcal{O} _6 &= \left(\vec{S}_\chi \cdot \frac{\vec{q}}{m_N} \right)
        \left(\vec{S}_N \cdot \frac{\vec{q}}{m_N} \right) \\
    \mathcal{O} _7 &= \vec{S}_N\cdot \vec{v}^\perp \\
    \mathcal{O} _8 &= \vec{S}_\chi\cdot \vec{v}^\perp \\
    \mathcal{O} _9 &= i\vec{S}_\chi \cdot \left(\vec{S}_N \times
        \frac{\vec{q}}{m_N}\right)\\
    \mathcal{O} _{10} &= i\vec{S}_N \cdot \frac{\vec{q}}{m_N}\\
    \mathcal{O} _{11} &= i\vec{S}_\chi \cdot \frac{\vec{q}}{m_N}\\
    \mathcal{O} _{12} &= \vec{S}_\chi \cdot \left( \vec{S}_N\times 
        \vec{v}^\perp\right)\\
    \mathcal{O} _{13} &= i\left( \vec{S}_\chi \cdot \vec{v}^\perp \right) 
        \left(\vec{S}_N\cdot \frac{\vec{q}}{m_N}\right )\\
    \mathcal{O} _{14} &= i\left( \vec{S}_\chi \cdot \frac{\vec{q}}{m_N} \right) 
        \left(\vec{S}_N\cdot \vec{v}^\perp \right )\\
    \mathcal{O} _{15} &= -\left(\vec{S}_\chi \cdot \frac{\vec{q}}{m_N} \right )
        \left( \left( \vec{S}_N\times \vec{v}^\perp\right)\cdot 
        \frac{\vec{q}}{m_N} \right)
\end{align}
Operator 2 is generally discarded because it is not a leading order
non-relativistic reduction of a manifestly relativistic operator
\cite{anand2014weakly}.  Operators 1 and 4 correspond to the naive density- and
spin-coupling, respectively.

The EFT coefficients $c_i^x$ can be expressed in terms of proton and neutron
couplings $x=p,n$, or, equivalently, isospin and isovector couplings $\tau=0,1$.
The relationship between the two is: \begin{align}
    c^{\tau=0}_i &= \frac{1}{2}(c^{x=p} + c^{x=n}_i) \\
    c^{\tau=1}_i &= \frac{1}{2}(c^{x=p} - c^{x=n}_i).
\end{align}
Our code accepts either specification and automatically converts between the
two. (Note: while \cite{anand2014weakly} specifies this same relationship, the
Mathematica script distributed in Supplementary Material, {\tt
dmform\-factor-prc.m}, also  {\tt dmformfactor-V6.m}, actually uses a different
transformation, namely that $c^{\tau=0,1}_i = c^{x=p}_i \pm c^{x=n}_i.$ Later
versions~\cite{xia2019pandaxii} however, are consistent
with the above relationship.)

The coefficients provided by the user should be in units of the weak interaction
mass scale, 
\begin{equation}
    m_v = 256.2 \mathrm{GeV}.
\end{equation}

\subsection{Response functions}

The summand of equation (\ref{eq:T1}) is ultimately factorized into two factors:
one containing the EFT content, labeled $R_i^{x,x'}$, and another containing the
nuclear response functions, labeled $W_i^{x,x'}$ for each of the $i=1,...,8$
allowed combinations of electro-weak-theory, discussed in the next section. The
former are listed in \ref{sec: wimpresponse}.

There are eight nuclear response functions $W_i^{x,x'}$ considered here. The
first six nuclear response functions have the following form: 
\begin{equation}
\label{responsefunctions}
    W_{X}^{x,x'} = \sum_{J}\bra{\Psi} | X^{x}_J | \ket{\Psi}\bra{\Psi} | X^{x'}_J |\ket{\Psi},
\end{equation}
with $X$ selecting one of the six electroweak operators:
\begin{equation}
    X_J=M_J, \Delta_J, \Sigma_J', \Sigma_J'', \tilde{\Phi}_J', \Phi_J''.
\end{equation} 
(further described in section \ref{sec: ops}) and $\Psi$ being the nuclear wave
function for the ground state of the target nucleus.  The sum over
operator-spins $J$ is restricted to even or odd values of $J$, depending on
restrictions from conservation of parity and charge conjugation parity (CP)
symmetry.

As a check of normalization, the $J=0$  contribution to $W^{xx^\prime}_{M}$ is
just the square of the Fourier transform of the rotationally invariant density.
(For even-even targets, this is the only contribution to ground state
densities.)  This means, at momentum transfer $q=0$, the $J=0$ contribution to
$W^{pp}_{M} = Z^2/4\pi$, $W^{nn}_{M} = N^2/4\pi$, and for isospin-format form
factors, the $J=0$ contribution to $W^{00}_{M} = \frac{1}{4\pi} \left
(\frac{A}{2} \right )^2$. Such limits are useful when comparing to other
calculations, to ensure agreement in normalizations.

Two additional response functions add interference-terms:
\begin{align}
    W_{M\Phi''}^{x,x'} = 
    \sum_{J}\bra{\Psi} | M_{J}^{x} |\ket{\Psi}\bra{\Psi} |\Phi_{J}^{''x'} |\ket{\Psi}
    ,\\
    W_{\Delta\Sigma'}^{x,x'} = \sum_{J}\bra{\Psi} |\Sigma_{J}^{'x} |\ket{\Psi}\bra{\Psi}  |\Delta_{J}^{x'} | \ket{\Psi} .
\end{align}
The transition probability is thus \cite{fitzpatrick2013effective,anand2014weakly}:
\begin{align}\label{eq:T2}
    T(v,q) =\frac{4\pi}{2j_T+1} \sum_{x=p,n}\sum_{x'=p,n}\sum_{i=1}^8 R_i^{x,x'}(v^2,q^2)W_i^{x,x'}(q),
\end{align}
where $i\to X$ for $i=1,..,6$, and $i=7 \to M\Phi''$, $i=8\to \Delta\Sigma'$.

\label{sec: ops}

There are six basic 
operators, $M_J, \Delta_J,
\Sigma_J', \Sigma_J'', \tilde{\Phi}_J', \Phi_J''$, describing the electro-weak
coupling of the WIMPs to the nucleon degrees of freedom.  These are constructed
from Bessel spherical and vector harmonics \cite{donnelly1979multipole}:
\begin{align}
    M_{JM}(q\vec{x})&\equiv j_J(qx)Y_{JM}(\Omega_x)\\
    \vec{M}_{JML}(q\vec{x}) &\equiv j_L(qx) \vec{Y}_{JLM}(\Omega_x),
\end{align}
where, using unit vectors $\vec{e}_{\lambda = -1, 0, +1}$, 
\begin{align}
    Y_{JLM}(\Omega_x) = \sum_{m\lambda} \bra{Lm1\lambda}\ket{(L1)JM_J} Y_{Lm}(\Omega_x)\vec{e}_\lambda.
\end{align}
The six multipole operators are defined as:
\begin{align}
    \label{oplist}
M_{JM}\ \ &\\
\Delta_{JM} \equiv& \vec{M}_{JJM}\cdot \frac{1}{q}\vec{\nabla}\\
\Sigma'_{JM} \equiv& -i \left \{\frac{1}{q}\vec{\nabla}\times \vec{M}_{JJM}  \right\}\cdot \vec{\sigma}\\
\Sigma''_{JM} \equiv& \left \{ \frac{1}{q}\vec{\nabla}M_{JM} \right \}\cdot \vec{\sigma}\\
\tilde{\Phi}'_{JM} \equiv& \left( \frac{1}{q} \vec{\nabla} \times \vec{M}_{JJM}\right)\cdot \left(\vec{\sigma}\times \frac{1}{q}\vec{\nabla} \right) + \frac{1}{2}\vec{M}_{JJM}\cdot \vec{\sigma}\\
\Phi''_{JM}\equiv& i\left(\frac{1}{q}\vec{\nabla}M_{JM} \right)\cdot \left(\vec{\sigma}\times \frac{1}{q}\vec{\nabla} \right)
\end{align}
The matrix elements of these operators can be calculated for standard wave
functions from second-quantized shell model calculations: 
\begin{equation}
    \bra{\Psi_f} | X_J| \ket{\Psi_i} 
 = \sum_{a,b}
     \bra{a} |X_J| \ket{b} 
     \rho^{fi}_J(ab),
\end{equation}
where single-particle orbital labels $a$ imply shell model quantum number $n_a,
l_a, j_a$, and the double-bar $||$ indicates reduced matrix
elements~\cite{edmonds1957angular}. For elastic collisions, only the ground
state is involved, i.e. $\Psi_f=\Psi_i=\Psi_{g.s.}$.

\subsection{WIMP response functions}\label{sec: wimpresponse}

In the following, the EFT coefficients $c_i^x$ are grouped according to how they
couple to each of the eight nuclear responses $W_i^{x,x'}$. As a shorthand,
$cl(j) \equiv 4j(j+1)/3$, and $v^{\perp 2}\equiv v^2 - (q/2\mu_t)^2$.
\begin{align}
   R_{M}^{xx'}(v,q) & = \frac{1}{4}cl(j_\chi) \Big[ v^{\perp 2} (c_5^{x}c_5^{x'}q^2 + c_8^{x}c_8^{x'}) + c_{11}^{x}c_{11}^{x'}q^2 \Big]\\
   & + (c_1^{x} + c_2^{x}v^{\perp 2} ) (c_1^{x'} + c_2^{x'}v^{\perp 2} ) \nonumber \\           
R_{\Sigma''}^{xx'}(v,q) &= \frac{1}{16}cl(j_\chi) \Big[c_6^{x}c_6^{x'}q^4 + (c_{13}^{x}c_{13}^{x'}q^2 + c_{12}^{x} c_{12}^{x'} ) v^{\perp 2}
    + 2c_4^xc_6^{x'}q^2 + c_4^xc_4^{x'}\Big] \\
    & \hfill + \frac{1}{4}c_{10}^xc_{10}^{x '}q^2 \nonumber  \\
R_{\Sigma'}^{xx'}(v,q) &= \frac{1}{32} cl(j_\chi) \Big[ 2c_{9}^{x}c_{9}^{x'}q^2 + ( c_{15}^{x}c_{15}^{x'}q^4 + c_{14}^{x}c_{14}^{x'}q^2 
    - 2c_{12}^{x}c_{15}^{x'} q^2 + c_{12}^{x}c_{12}^{x'}) v^{\perp 2} \\
    & + 2c_{4}^{x}c_{4}^{x'} \Big]
     +\frac{1}{8}(c_{3}^{x}c_3^{x'}q^2 + c_{7}^{x}c_{7}^{x'})v^{\perp 2} \\       
R_{\Phi''}^{xx'}(v,q) &= \frac{q^2}{16m_N^2}cl(j_\chi) (c_{12}^x - c_{15}^{x}q^2)(c_{12}^{x '}-c_{15}^{x '}q^2 ) 
    + \frac{q^4}{4m_N^2}c_3^x c_3^{x'} \\
R_{\tilde{\Phi}'}^{xx'}(v,q) &= \frac{q^2}{16m_N^2}cl(j_\chi)(c_{13}^xc_{13}^{x'}q^2 + c_{12}^x c_{12}^{x'}) \\    
R_{\Delta}^{xx'}(v,q) &= \frac{q^2}{4m_N^2}cl(j_\chi) (c_{5}^{x}c_{5}^{x'}q^2 + c_{8}^{x}c_{8}^{x'}) 
    + 2\frac{q^2}{m_N^2}c_{2}^{x}c_{2}^{x'}v^{\perp 2}\\     
R_{\Sigma' \Delta}^{xx'}(v,q) &= \frac{q^2}{4m_N}cl(j_\chi) (c_{4}^{x}c_{5}^{x'} - c_{8}^{x}c_{9}^{x'}) - \frac{q^2}{m_N} c_{2}^{x}c_{3}^{x'} v^{\perp 2}\\     
R_{M\Phi''}^{xx'}(v,q) &= \frac{q^2}{4m_N}cl(j_\chi)c_{11}^{x} (c_{12}^{x'} - c_{15}^{x'} q^2)
    + \frac{q^2}{m_N}c_{3}^{x'}  (c_{1}^{x} + c_{2}^{x} v^{\perp 2})
\end{align}        
It should be noted that the last two dark matter responses are composed entirely
of interference terms, which is to say, they do not come into play unless
certain combinations  of EFT coefficients are simultaneously active. These are
the coefficient pairs listed in Section \ref{validate}. For example, $c_4$ and
$c_5$ together will activate $R_{\Sigma' \Delta}$, but not alone.

\subsection{Nuclear structure}

We assume a harmonic oscillator single-particle basis, with the important
convention that the radial nodal quantum number $n_a$ starts at 0, that is, we
label the orbitals as $0s, 0p, 1s0d$, etc.., and \textit{not} starting with $1s,
1p,$ etc.  By default, the harmonic oscillator basis length
$b=\sqrt{\hbar/(m\omega)}$ is set to the Blomqvist and Molinari prescription
\cite{blomqvist1968collective}:
\begin{align}\label{bfm}
    b^2 = 41.467/( 45A^{-1/3} - 25A^{-2/3})\ \mathrm{fm}^2,
\end{align}
where $A=Z+N$ is the number of nucleons.
Other values can be set using the control words \lstinline{hofrequency} or
\lstinline{hoparameter}.  Then, the one-body matrix
elements for operators $ \bra{a} |X^{(f)}_J| \ket{b}$, built from spherical
Bessel functions and vector spherical harmonics,  have closed-form expressions
in terms of confluent hypergeometric functions~\cite{donnelly1979multipole}.

The nuclear structure input is in the form of one-body density matrices between
many-body eigenstates, 
\begin{equation}
\rho^{fi}_J(ab) = \frac{1}{\sqrt{2J+1} }\langle \Psi_f || [ \hat{c}^\dagger_a \otimes \tilde{c}_b ]_J 
|| \Psi_i \rangle, \label{eqn:denmat}
\end{equation}
where $\hat{c}^\dagger_a$ is the fermion creation operator (with good angular
momentum quantum numbers), $\tilde{c}_b$ is the
time-reversed~\cite{edmonds1957angular} fermion destruction operator.  Here the
matrix elements are reduced in angular momentum but not isospin, and so are in
proton-neutron format. These density matrices are the product of a many-body
code, in our case {\sc Bigstick }~\cite{johnson2013factorization,
johnson2018bigstick}, although one could use one-body density matrices,
appropriately formatted (see \ref{nuclides}), from any many-body code.

The theoretical formalism for computing the WIMP-nucleus form factors is largely
the same as in \cite{fitzpatrick2013effective,anand2014weakly}. In this paper we
will therefore only provide the basic formalism which is necessary to understand
the differences in our numerical and algorithmic approaches to the
implementation.

\subsection{Integrals}\label{sec: integral}

We use numerical quadrature to evaluate the integral in equation (\ref{ER}) for
the velocity distribution (\ref{eq: f}). While there are analytic solutions
\cite{lewin1996review, fitzpatrick2010dark, mccabe2010astrophysical} for
specific forms for the cross section, namely with $v^0$ and $v^2$ dependence, we
derive a general equation that can be used for any isotropic dark matter halo
model, which to our knowledge has not been presented in publication. The
integral has the form: 
\begin{equation} \label{I3}
\begin{split}
	I = \int_{\Omega} d^3v \frac{d\sigma(v,q)}{d{q}^2}\ v\ f(\vec{v}+\vec{v}_E),
\end{split}
\end{equation}
where the constraint $\Omega$ is that
$v_{min}^2<(\vec{v}+\vec{v}_E)^2<v_{esc}^2$ and $f(\vec{v})$ is equation
(\ref{eq: f}). Here we present only the result; the full derivation can be found
in the manual. Switching to spherical coordinates and taking special care for
the constraint $\Omega$, one obtains: 
\begin{align}
	I =  \frac{1}{N} \int_{v_{min}}^{v_{esc}+v_E} dv\ \frac{d\sigma(v,q)}{d{q}^2} v^2 (I_{MB} - I_{S}),
\end{align}
where,
\begin{align}
    I_{MB}&=\frac{\pi v_0^2}{v_E} 
    \begin{cases}
        g(v-v_E)-g(v+v_E), & v<v_{low}\\
        g(v-v_E)-g(v_{esc}), & otherwise 
    \end{cases},\\
	I_{S}&=2\pi g(v_{esc})
	\begin{cases}
	    2v, & v<v_{low} \\
	    [v_{esc}^2-(v-v_E)^2]/(2v_E), & otherwise
	\end{cases}.
\end{align}
with $v_{low}=v_{esc}-v_E$. $g(x)$ is a one-dimensional Gaussian form:
\begin{align}
	g(v) = e^{-v^2/v_0^2}.
\end{align}
The normalization factor is the same as previously derived \cite{lewin1996review,
fitzpatrick2010dark, mccabe2010astrophysical}: 
\begin{align}
    N_{sesc} = \pi^{3/2}v_0^3 \left [\erf(z) - \frac{2}{\sqrt{\pi}}z \left (1+\frac{2}{3}z^2 \right )e^{-z^2} \right ],
\end{align}
with $z=v_{esc}/v_0$.  $I$ is a one-dimensional definite integral. We evaluate
it with Gauss-Legendre quadrature.

The limits of the integral have physical constraints. The minimum speed is
defined by the minimum recoil energy of a WIMP-nucleus collision at a momentum
transfer $q$: $v_{min} = q/(2\mu_T)$, where $\mu_T$ is the reduced mass of the
WIMP-nucleus system.  In some approximations the upper limit is simply set to
infinity. (Numerically, we approximate $\infty \approx 12 \times v_{0}$.) One
can do slightly better by taking the maximum speed to be the galactic escape
velocity: $v_{max}=v_{escape} \approx 550\ \mathrm{km/s}$.

\subsection{Integrals in more detail}

We provide the simplest model, a three-dimensional Maxwell-Boltzmann
distribution,
\begin{align}
	f(\vec{v}) \propto e^{-\vec{v}^2/v_0^2},
\end{align}
where $v_0$ is some scaling factor (typically taken to be around $220$ km/s).
This is called the Simple Halo Model (SHM) when a maximum value of the speed,
due to the galactic escape velocity $v_{escape}$, is taken into account
\cite{drukier1986detecting, freese1988signal}:
\begin{align}
    f_{SHM}(\vec{v}) = \frac{\Theta(v_{esc}-|\vec{v}|)}{\pi^{3/2}v_0^3N_{esc}} 
    e^{-(\vec{v}/v_0)^2},
\end{align}
where $N_{esc}$ renormalizes due to the cutoff:
\begin{align}
    N_{esc} = \erf{(v_{esc}/v_0)} - \frac{2v_{esc}}{\sqrt{\pi}v_0}
    \exp{-(v_{esc}/v_0)^2}.
\end{align}
With this distribution, the integral in the differential event-rate has the
form: 
\begin{align}
    I_{MB} = \int_{\Omega} d^3v \frac{d\sigma(v,q)}{d{q}^2}\ v\ e^{-(\vec{v}+\vec{v}_E)^2/v_0^2},
\end{align}
where the constraint $\Omega$ is that
$v_{min}^2<(\vec{v}+\vec{v}_E)^2<v_{esc}^2$.

To reduce to a one-dimensional integral, we make the conversion to spherical
coordinates. Special care has to be taken to properly handle the truncated
domain.  Noting that $(\vec{v}+\vec{v}_{earth})^2 = \vec{v}^2 +
\vec{v}^2_{earth} + 2vv_{earth}\cos(\theta)$, with $\theta$ defining the angle
between the two vectors, we make the substitution $d^3v = d\phi d(\cos \theta)
v^2 dv$. 

Now we follow the geometrical argument: Imagine constructing
$\vec{v}_E+\vec{v}$. There are three cases to consider depending on the size of
$\vec{v}$, and the implications for the allowed angles $\theta$ between
$\vec{v}_E$ and $\vec{v}$ that satisfy the constraint
$(\vec{v}_E+\vec{v})^2<v_{esc}^2$. 

\begin{itemize}
\item \textbf{Case 1:} ``Small v'', which we define as
    $v<v_{esc}-v_E$. Here there are no restrictions on $\theta$ since by
    construction the magnitudes together cannot exceed $v_{esc}$, so $\cos\theta$
    is limited only by $-1$ and $+1$. 
    
\item \textbf{Case 2:} ``Medium v'', in which now 
    $v>v_{esc}-v_E$, so not all angles are allowed. To keep the sum from
    exceeding $v_{esc}$, the angle must be restricted such that 
    $\cos\theta<(v_{esc}^2-v_E^2-v^2)/2vv_E$. Case 2 also requires that
    $v<v_{esc}+v_E$ because we reach...
    
\item \textbf{Case 3:} ``Big v'': It becomes 
    impossible to satisfy the restriction once $v>v_{esc}+v_E$.
\end{itemize}
It follows that
\begin{align}
    \int_{(\vec{v}+\vec{v}_E)^2<v_{esc}^2} d^3v = \int_0^{2\pi}d\phi \Big[
    \int_0^{v_{esc}-v_E}v^2dv\int_{-1}^{+1}d\cos{\theta} \\
    + \int_{v_{esc}-v_E}^{v_{esc}+v_E}v^2dv\int_{-1}^{(v_{esc}^2-v_E^2-v^2)/2vv_E}d\cos{\theta}\Big ].
\end{align}
Making the physically justified assumption that $v_{esc}-v_E > v_{min}$, we can
simply shift the limit on the first integral from $0$ to $v_{min}$. Along the
way we will need to work out the angular integrals:
\begin{align}
\int_{-1}^{+1}d\cos{\theta} e^{-2vv_E\cos\theta/v_0^2}=
-\frac{v_0^2}{2vv_E}\left(e^{-2vv_E/v_0^2}-e^{2vv_E/v_0^2}\right);
\end{align}
\begin{align}
\int_{-1}^{(v_{esc}^2-v_E^2-v^2)/2vv_E}d\cos\theta e^{-2vv_E\cos\theta/v_0^2}=
-\frac{v_0^2}{2vv_E}\left(e^{-(v_{esc}^2-v^2-v_E^2)/v_0^2}-e^{2vv_e/v_0^2}\right).
\end{align}
Combining all of this together, and simplifying, we obtain a one-dimensional
integral which we can evaluate with quadrature:
\begin{align}
I_{MB} = \int_{v_{min}}^{v_{esc}+v_E} dv\ \frac{d\sigma(v,q)}{d{q}^2} v^2 \frac{\pi v_0^2}{v_e}\\ \left\{ \Theta_{v<v_{esc}-v_e}\left[g(v-v_E)-g(v+v_E)\right] + \Theta_{v>v_{esc}-v_E}\left[g(v-v_E)-g(v_{esc})\right]\right\},
\end{align}
where $g(v) = \exp(-v^2/v_0^2)$.

We then use Gauss-Legendre quadrature to evaluate $I$. There are analytic
solutions for this integral in the form of error functions; we use quadrature
since it makes easy to later modify the velocity distribution. For example,
adding a velocity cut-off is as easy as changing the limit on the quadrature,
with no need to write a whole new subroutine. While there are analytic solutions
for specific velocity-dependences of the cross section
\cite{lewin1996review,fitzpatrick2010dark,mccabe2010astrophysical}, our implementation
favors a model-independent framework without the need to lock-in a particular
form for the WIMP-nucleus cross section. 

The limits of the integral, $v_{min}$ and $v_{esc}$, have physical constraints.
The minimum speed is defined by the minimum recoil energy of a WIMP-nucleus
collision at a momentum transfer $q$: 
\begin{align} 
v_{min} = q/(2\mu_T),
\end{align} where
$\mu_T=m_Tm_\chi/(m_T+m_\chi)$ is the reduced mass of the WIMP-nucleus system.
To use the simple Maxwell-Bolztmann distribution approximation, the maximum
speed is taken to be $\infty \approx 12 \times v_{0}$. Otherwise, the maximum
speed is taken to be the galactic escape velocity: $v_{esc} \approx 550$ km/s.

Note that as a function of momentum $q$, the integral is guaranteed to go to
zero above some maximum momentum $q_{max}$. This happens when $v_{min} =
v_{max}+v_{earth}$, which corresponds to:
\begin{align}
q_{max} &= 2\mu_T (v_{max}+v_{earth}),\\
E_{R,max} &= q_{max}^2/2m_T = 2\mu_T^2v_{max}^2/m_T.
\end{align}
With 150 GeV WIMPs and $^{29}$Si, for example, $\mu_T=23.031916$ GeV,
$m_T=27.209888$ GeV, $v_{max}=550$ km/s $=0.001834602$ GeV/c:
$E_{R,max} = 265.2987$ keV.

\section{Description of the code}

\begin{figure}[htb]
    \centering
    \includegraphics[width=.75\textwidth]{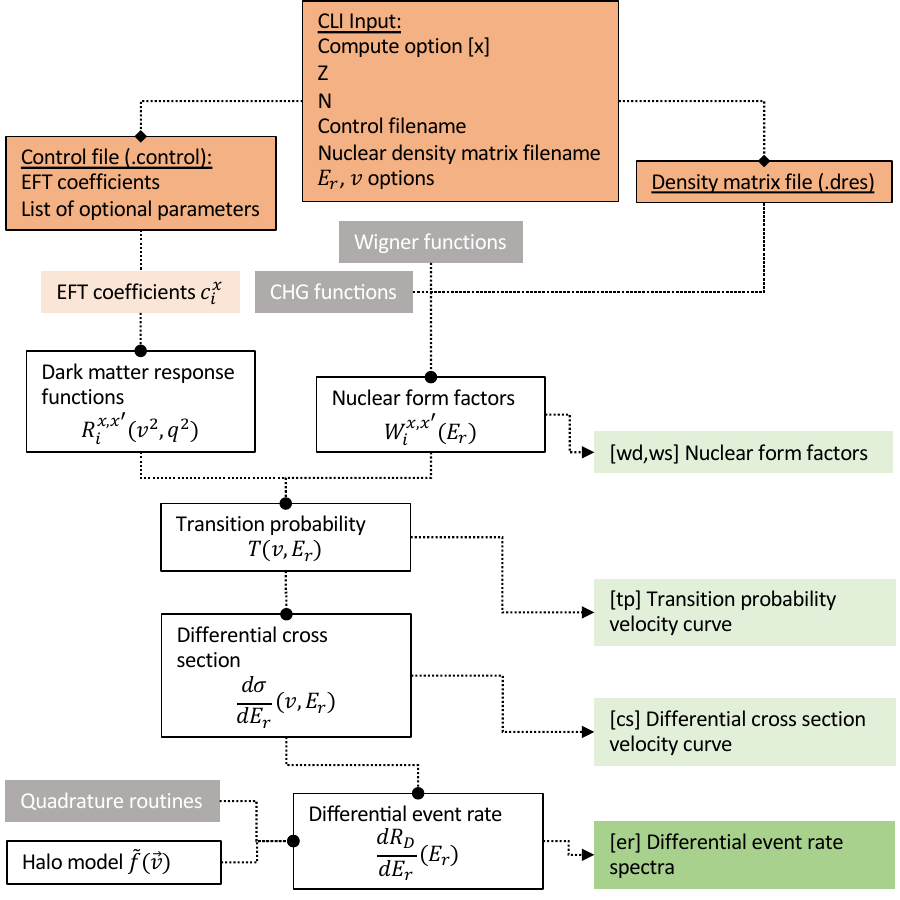}
    \caption[dmscatter code diagram]{Flow of {\tt dmscatter}. Orange boxes
    represent input files. Green boxes represent quantities the code can write
  to file. White boxes are important steps of interest and grey boxes are
libraries built into the code. The inputs are: (1) the nuclear target
information:  target nucleus mass, spin, and one-body density matrix elements;
(2) the non-relativistic EFT-specification of the WIMP-nucleon interaction; (3)
the velocity distribution of WIMP particles in the laboratory frame. }
    \label{fig:flow_chart}
\end{figure}

The structure of the code and its inputs are outlined in Figure
\ref{fig:flow_chart}. The Fortran code replicates the capabilities of the {
earlier Mathematica script}~\cite{anand2014weakly}.  Notably, one can compute
the differential WIMP-nucleon scattering event rate for a range of recoil
energies or transfer momenta, and any quantity required to determine those, such
as the tabulated nuclear response functions. 

We provide a detailed manual as part of the distribution package.  The central
engine, \texttt{dmscatter}, is written in standard modern Fortran and has OpenMP
for an easy and optional parallel speed-up.  While the distributed Makefile
assumes the GNU Fortran compiler \texttt{gfortran}, the code should be able to
be compiled by most recent Fortran compilers and does not require any special
compilation flags, aside from standard (and optional) optimization and parallel
OpenMP flags. 

\label{running}

To get started, one needs a modern Fortran  compiler, the \texttt{make} tool,
and, optionally, a Python interpreter (with NumPy, Matplotlib). We used the
widely available GNU Fortran (\texttt{gfortran}) compiler, but we use only
standard Fortran and our code should be able to be compiled by other Fortran
compilers as well; the user will have to modify the makefile.

\label{sec: wrappper}

We provide a Python interface (a wrapper) for the Fortran code and a number of
example scripts demonstrating its use. The wrapper comes with two Python
functions EventrateSpectra, and NucFormFactor which can be imported from
dmscatter.py in the Python directory.  Each function has three required
arguments: 
\begin{enumerate}
    \item number of protons Z in the target nucleus
    \item number of neutrons N in the target nucleus
    \item nuclear structure file name (.dres)
\end{enumerate}
If no other arguments are provided, default values will be used for all of the
remaining necessary parameters, including zero interaction strength. Default
values are specified in the control file keyword table.

To calculate an event rate with a nonzero interaction, the user should also
provide one or more of the optional EFT coupling coefficient arrays: \texttt{cp,
cn, cs, cv}. These set the couplings to protons, neutrons, isoscalar, and
isovector, respectively. The $0^{th}$ index sets the first operator coefficient:
\texttt{cp[0]}$= c_1^p$, etc.  Finally, the user can also pass a dictionary of
valid control keywords and values to the function in order to set any of the
control words.

To compute the event-rate spectra for $^{131}$Xe with a WIMP mass of 50 GeV and
a $c_3^v=0.0048$ coupling, one might call: 
\begin{lstlisting}[language=Python]
import dmscatter as dm
control_dict = {"wimpmass" : 50.0}
cv = np.zeros(15)
cv[2] = 0.0048 
Erkev, ER = dm.EventrateSpectra(
            Z = 54,
            N = 77,
            dres = "../targets/Xe/xe131gcn",
            controlwords = control_dict,
            cv = cv,
            exec_path = "../bin/dmscatter")
\end{lstlisting}
This will return the differential event rate spectra for recoil energies from 1
keV to 1 MeV in 1 keV steps. 

The file `xe131gcn.dres' must be accessible at the relative or absolute path
name specified (in this case `../targets/Xe/'), and contain a valid one-body
density matrix for $^{131}$Xe. Similarly, the {\tt dmscatter} executable
else the path to the executable should be specified, as in the above example
(\texttt{exec\_path =} \texttt{ "../bin/dmscatter"}).

We have provided an additional option in {\tt dmscatter} which computes these
nuclear form factors from the target density-matrix and exports the results to a
data file. This output may be useful for codes like WimPyDD
\cite{jeong2021wimpydd}, which compute the WIMP-nucleus event rate spectra
starting from nuclear form factors (equation (\ref{responsefunctions})) from an
external source. (The DDCalc dark matter direct detection phenomenology
package~\cite{bringmann2017darkbit,athron2019global} does have a fast Fortran90
central engine and  predicts  signal rates and likelihoods for ongoing dark
matter experiments, but, unlike {\tt dmscatter}, the nuclear structure input for
the current version of DDCalc is fixed.)

The Python wrapper-function \texttt{NucFormFactor} runs the dmscatter option to
export the nuclear response functions to file, and additionally creates and
returns an interpolation function $W(q)$ which can be called. In the following
code listing, the nuclear response function for $^{131}$Xe is generated for
transfer momentum from 0.001 to 10.0 GeV/c.  
\begin{lstlisting}[language=Python]
import dmscatter as dm
cwords = {"usemomentum": 1} 
Wfunc = dm.NucFormFactor(
        Z = 54,
        N = 77,
        dres = "../targets/Xe/xe131gcn",
        controlwords = cwords,
        epmin = 0.001,
        epmax = 10.0,
        epstep = 0.001)
Wfunc(0.001)
\end{lstlisting}
The final line returns an (8,2,2)-shaped array with the evaluate nuclear
response functions at $q=0.001$ GeV/c. Note that, had we not set the keyword
\texttt{usemomentum} to 1, the function input values would have been specified
in terms of recoil energy (the default) instead of transfer momentum.

\section{Nuclear structure input}\label{nuclides}

Users must provide nuclear one-body density matrix elements, either in isospin
format,
\begin{equation}
    \rho_{J,T}^{\Psi}(a,b) = (2J+1)^{-1/2}(2T+1)^{-1/2}  \langle \Psi||| [\hat{c}_a^\dagger \otimes \tilde{c}_b]_{J,T}|||\Psi \rangle ,
\end{equation}
or proton-neutron format, 
\begin{equation}
    \rho_{J}^{\Psi}(a,b) = (2J+1)^{-1/2}  \langle \Psi|| [\hat{c}_a^\dagger \otimes \tilde{c}_b]_{J}||\Psi \rangle ,
\end{equation}
where $\Psi$ is the nuclear-target wave function and $\hat{c}^\dagger$,
$\hat{c}$ are the one-body creation, destruction operators. For proton-neutron
format, the orbital indices $a$ are distinct for protons and neutrons. Each
label $a$ corresponds to a radial quantum number $n_a=0,1,2,...$, orbital
angular momentum $l_a$, and total angular momentum $j_a$. 

The matrix elements must be stored in a file in a standard format produced by
shell-model codes like {\sc Bigstick}.  The only assumption is that the
single-particle basis states are harmonic oscillator states.  If density
matrices are generated in some other single-particle basis, such as those from a
Woods-Saxon potential or a Hartree-Fock calculation, that basis must be expanded
into harmonic oscillator states.  By using harmonic oscillator basis states one
can efficiently compute the matrix elements.  One can use either
phenomenological or \textit{ab initio} model spaces and interactions; as an
example, we provide density matrices for $^{12}$C, both from the
phenomenological Cohen-Kurath shell model interaction~\cite{cohen1965effective},
and from two no-core shell model
interactions~\cite{entem2003accurate,shirokov2016n3lo}.  A detailed description
of the provenance of the supplied targets can be found in the included manual,
and will be updated as more density matrices become available.  We also include,
for purposes of validation, the `legacy' density matrices available in the
original {\tt dmscatter} script.

We supply a library of nuclear structure files (one-body density matrix files)
for many of the common expected targets, as listed in Table
\ref{tab:includednuclei}.  (We also include, for purposes of validation, some
density matrices included with the original public Mathematica script
~\cite{anand2014weakly}.) These density matrix files are written in plain ASCII,
using the format output by the nuclear configuration-interaction code {\sc
Bigstick}~\cite{johnson2013factorization, johnson2018bigstick}.  The only
assumption is that the single-particle basis states are harmonic oscillator
states; the user must supply the harmonic oscillator single particle basis
frequency $\Omega$, typically given in MeV as $\hbar \Omega$, or the related
length parameter $b= \sqrt{\hbar/M\Omega}$, where $M$ is the nucleon mass. 

\begin{table}[ht]
    \centering
    \caption[Table of nuclei included with dmscatter]{Table of nuclear data for
      targets we include with the program at time of publication. Each
      corresponds to a (.dres) density matrix file in the \lstinline{targets}
      directory. The source indicates the nuclear Hamiltonian that was used to
      generate the wave function data. See the manual and GitHub repository for
      updates and full information on provenance. New targets may be added in
      future releases. $^* =$ density matrix used in original Mathematica
    script~\cite{anand2014weakly}}
    \label{tab:includednuclei}
    \begin{tabular}{l | p{3cm} | c}
    \hline
    \hline
        Nuclei & Isotopes & Source \\
        \hline\hline
        He & 4 & \cite{entem2003accurate,shirokov2016n3lo}\\
        C  & 12 &  \cite{cohen1965effective,entem2003accurate,shirokov2016n3lo}\\
        F & 19 & \cite{wildenthal1984empirical,brown1988status}$^*$,\cite{brown2006new}\\
        Na & 23 & \cite{wildenthal1984empirical,brown1988status},\cite{brown2006new}\\
        Si & 28, 29 & \cite{wildenthal1984empirical,brown1988status}$^*$,\cite{brown2006new}\\
        Ar & 40 &  \cite{utsuno2012shape}\\
        Ge & 70, 72, 73, 74, 76 & \cite{honma2009new} \\
        I & 127 &  \cite{brown2005magnetic}; unpublished used in \cite{caurier2008influence,caurier2010collectivity}\\ 
        Xe & 128, 129, 130, 131, 132, 134, 136 & \cite{brown2005magnetic}; unpublished used in \cite{caurier2008influence,caurier2010collectivity} \\
    \end{tabular}
    
\end{table}

Since standard one-body density matrices in phenomenological model spaces
contain only matrix elements for orbitals in the valence space, it is necessary
to infer the matrix elements for the core orbitals. Our code does this by
default, but the user can disable this option using the
\lstinline{fillnuclearcore} control word.

For phenomenological interactions one typically has a `frozen' core of nucleons
which do not participate in the two-body forces of the Hamiltonian. In such
cases the single-particle space listed in the .dres file consists only of the
valence orbitals and the one-body density matrices are only specified for the
valence orbitals.

DMFormFactor reads the valence space orbitals from the .dres file and infers the
number of core nucleons by subtracting the number of valence protons and
neutrons from the number of nucleons in the target nucleus. The core orbitals
are assumed to be one of the standard shell model orbital sets associated with
possible cores: $^4$He, $^{16}$O, $^{40}$Ca,$^{56}$Ni, $^{100}$Sn. 

The one-body density matrix elements for the core orbitals are then determined
from the (full) occupation of the core orbitals. Because the orbitals are full
and here we assume both proton and neutron orbitals filled, the core can
contribute only to $J=0, T=0$ densities. Two formats are possible:
proton-neutron format:
\begin{equation}
    \rho_{J,x=p,n}^{\Psi}(a,b)_{(core)} = \delta_{a,b}\delta_{J,0} [j_a],
\end{equation}
where $[y] \equiv \sqrt{2y+1}$ and $j_a$ is the angular momentum of $a$-orbit,
$J$ is the total spin of the nuclear target state $\Psi$; and isospin format for
a target state with good total isospin $T$: \begin{align}
    \rho_{J,T=0}^{\Psi}(a,b)_{(core)} &= \delta_{a,b} \delta_{J,0} \delta_{T,0} [1/2][j_a], \\
    \rho_{J,T=1}^{\Psi}(a,b)_{(core)} &= 0.0.
\end{align}
Internally the code expands densities in isospin format into proton and neutron
densities.  Note that our libraries only include isoscalar cores; if one had
cores with $N > Z$ then one could also have $T=1$ contributions. 

When a density matrix is read in, \texttt{dmscatter} performs a test to validate
the number of particles in the valence orbitals matches the declared number of
valence particles at the top of the density matrix file. If this test fails, the
code will stop. This is an indication that the density matrices being used were
not fully converged, or have some other problem. The check is that 
\begin{align}
    n_p &= \sum_a \rho_{J=0,p}(a,a)[j_a]/[J_0]\\
    n_n &= \sum_a \rho_{J=0,n}(a,a)[j_a]/[J_0],
\end{align}
where $n_p$ is the number of valence protons, $j_a$ is the total angular
momentum of the $a$-th valence orbital, and $J_0$ is the total angular momentum
of the ground state of the nucleus. Similarly for the number of neutrons $n_n$.

\section{Validation and performance}\label{validate}

There are two sources of error in our calculation.  The first is from the model
uncertainty of the  nuclear wave functions. This source of error is therefore
also present in {\tt dmscatter}. While phenomenological calculations can get
energies within a few hundred keV~\cite{brown2006new}, other observables
often require significant renormalization of operators to agree with experiment,
see, e.g.,~\cite{richter2008sdshell}.  These errors in observables can have
complex origins, arising both from truncations of the model space and
higher-order corrections to the corresponding
operators~\cite{gysbers2019discrepancy}.  Errors in the numerical methods to
solve the many-body problem given a set of input parameters are, by comparison,
vanishingly small.  Nonetheless, experience suggests that in most cases the
renormalization is of order one.  We have qualitative support of this fact from
comparisons of event rate spectra from \textit{ab initio} calculations with
increasing model space dimension (scaling with $N_{max}$, the maximum
excitation in an non-interacting harmonic oscillator basis, sometimes written as
$N_{max} \, \hbar \omega$ excitations), and from different chiral
effective-field theoretical interactions.

The second source of error is from the numerical integration. By comparison, the
error from the numerical integration is expected to be many orders of magnitude
smaller. Using an adaptive quadrature routine from a standard source
\cite{davis1984appendix}, the code iteratively increases the complexity of the
estimator until it achieves a desired relative uncertainty.

We validated our Fortran program {\tt dmscatter} against the Mathematica script
{\tt dmformfactor} (version 6.0). We used $^{29}$Si as a validation case since
we have access to the same nuclear density matrix file provided in the {\tt
dmformfactor} package. With a $J=1/2$ ground state, $^{29}$Si also has non-zero
coupling to all 15 operators. 

\begin{figure}[htb]
    \centering
    \includegraphics[width=.495\columnwidth]{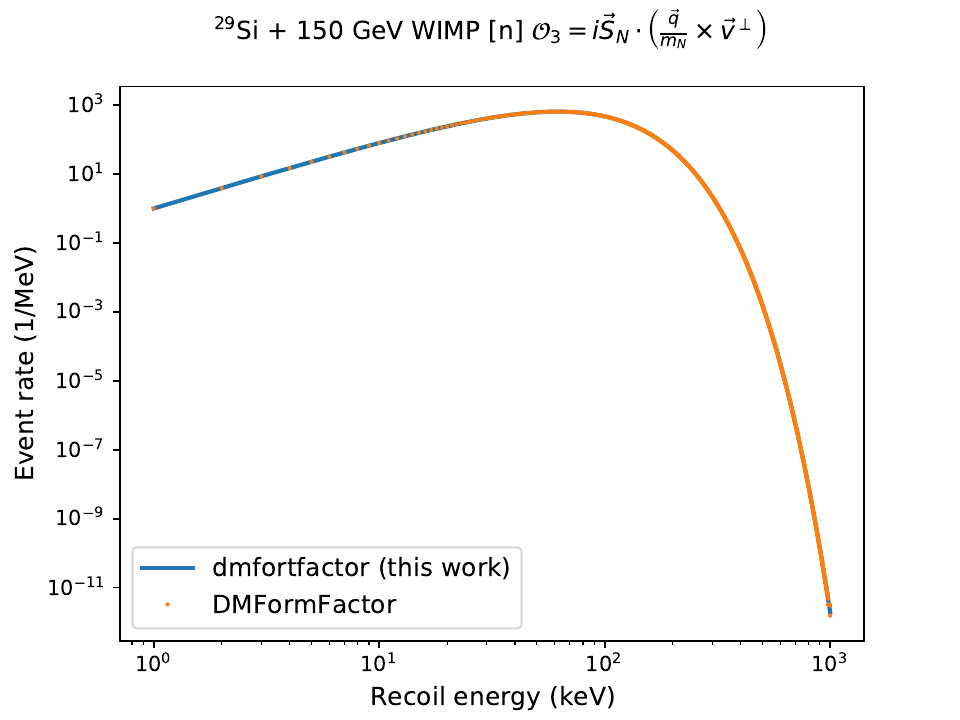}
    \includegraphics[width=.495\columnwidth]{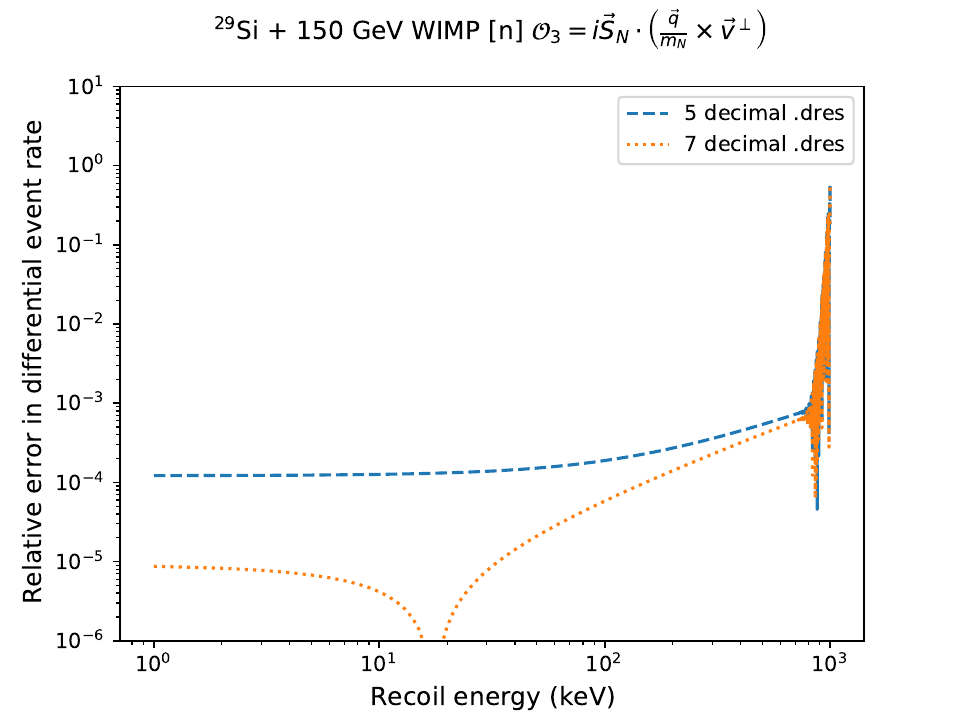}
    \caption[WIMP differential event rate on Si29]{Left: Example differential
      event rate spectra for $c_3^n=1$ with 150 GeV WIMPS on $^{29}$Si computed
      with {\tt dmscatter} (solid blue line) and with {\tt dmformfactor} (orange
      dots). Right: Relative error of {\tt dmscatter} with respect to the
      Mathematica
    script {\tt dmformfactor} for the same example. The spike near recoil energy
    $10^3$ keV is due to round-off error on zero; the event rate there is nearly
    zero. The (blue) dashed line was calculated with the {\tt BIGSTICK}-standard
    5 decimals of precision in the nuclear structure input (.dres file). The
    (orange) dotted line has 7 decimal places of precision, matching that used
    in the {\tt dmformfactor} calculation.}
    \label{fig: error}
\end{figure}

We evaluated the differential event rate for recoil energies from 1 keV to 1000
keV in 1 keV increments for each coefficient individually $c^x_i$; for
$i=1,3,4,5,...,15$;  for linearly independent coupling pairs $c_a\cdot c_b=1$
for $(a,b)=$ (1,2), (1,3), (2,3), (4, 5), (5,6), (8,9), (11,12), (11,15),
(12,15), and for both $x=p,n$. An example is shown in Figure \ref{fig:
error}. In each case we reproduce the results of {\tt dmformfactor}. Typical
`error' with respect to {\tt dmformfactor} is shown in Figure \ref{fig: error}.
A full suite of validation plots are attached at the end of the manual.

The Fortran code has been optimized for multi-processor CPUs with shared memory
architecture using OpenMP. As a result of this parallelism and the inherent
efficiency of a compiled language, our program sees an extreme speedup when
computing event-rate spectra compared to the Mathematica package {\tt
dmformfactor} version 6. 

We provide timing data for two benchmark cases: $^{29}$Si and $^{131}$Xe, shown
in Table \ref{tab:timing}. The compute time of our code depends primarily on two
sets of factors: the first is the number of elements in the nuclear densities
matrices (which depends on the complexity of the nuclear structure for a given
target nucleus), and the second is the number of nonzero EFT coefficients. We
include logic to skip compute cycles over zero EFT coefficients.

\begin{figure}[htb]
    \centering
    \includegraphics[width=.8\columnwidth]{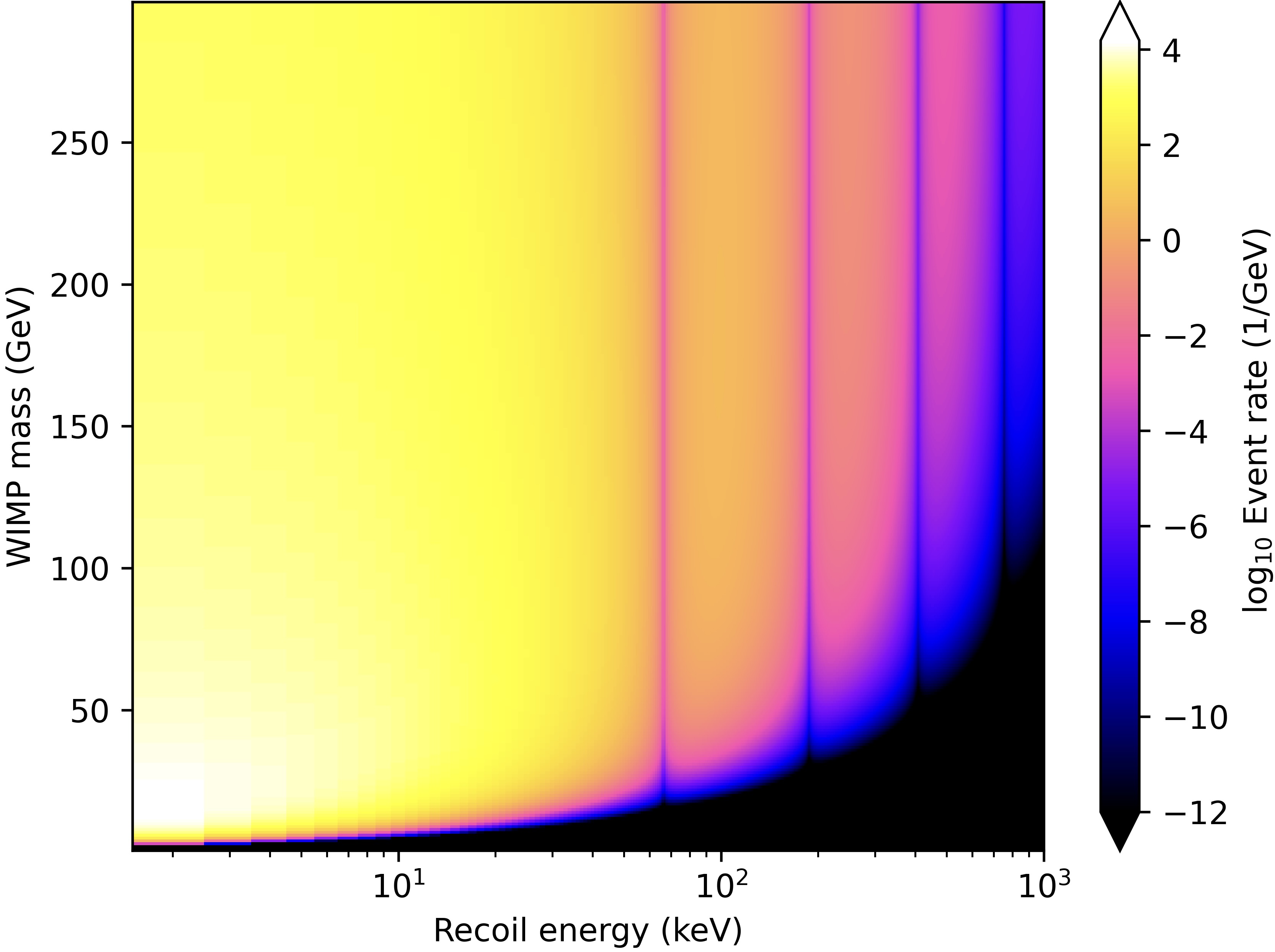}
    \caption[WIMP eventrate as a function of mass and recoil energy]{(Taken
    from~\cite{gorton2023dmscatter}.) Event rate as a function of WIMP mass and
  recoil energy for $^{131}$Xe. 300 masses are represented in this figure (1000
recoil energies each; a slice along the horizontal axis is analogous to the
calculation shown in Figure \ref{fig: error}). Using our code, this consumed
roughly 30 minutes of CPU time. We estimate that using {\tt dmformfactor} to
generate the same figure would take at least 70 days (300 curves, 20 000 seconds
each). The EFT interaction used was vector isospin-coupling to operator-1
($c_1^{\tau=1}=0.00048$).}
    \label{fig:wimp_mass}
\end{figure}

The timing data in Table \ref{tab:timing} provides a general indication of the
compute time for basic calculations. 
\begin{table}[htb]
    \centering
    \begin{tabular}{c | r | r  r}
        \hline
        \hline
        Coupling & {DMFormFactor}& 
        \multicolumn{2}{c}{{dmscatter}}\\
        \hline
        \hline
        & & Serial & Parallel\\
        \multicolumn{4}{c}{Nuclear target: $^{29}$Si}\\
        $c_1^n$ & 3,800 & 0.5 & 0.2 \\
        $c_3^n$ & 3,800 & 1.3 & 0.5 \\
        $c_4^n$ & 3,700 & 1.5 & 0.5 \\
        $c_5^n$ & 3,700 & 0.9 & 0.3 \\
        $c_6^n$ & 3,700 & 0.8 & 0.3\\
        \multicolumn{4}{c}{Nuclear target: $^{131}$Xe}\\
        $c_1^n$ & 20,000 & 1.7 & 0.5 \\
        $c_1^p$ &        & 1.7 & 0.5 \\
        $c_1^s$ & 20,000 & 5.8 & 1.6 \\
        $c_1^v$ &        & 5.8 & 1.6 \\
        $All\ nonzero$ & 20,000 & 75 & 20 \\
    \end{tabular}
    \caption[{\tt dmscatter} program execution times]{Program execution time in
    seconds for a sample event-rate calculation with 1000 recoil energies with
  $m_\chi=$ 150 GeV. The velocity distribution was taken to be Maxwellian with
$v_{escape}\approx \infty$. All calculations were done on the same machine
(Apple M1 processor, 2020). Multi-threaded execution was performed with 4
threads on the 8-core CPU. $^{29}$Si has 23 matrix elements in its one-body
density matrix, while $^{131}$Xe has 67.}
    \label{tab:timing}
\end{table}
We also ran a more complex benchmark calculation  to  represent the complexity
of a practical application. In this calculation, we compute the differential
event rate spectra for $^{131}$Xe over a range of recoil energies from 1 keV to
1000 keV, and for a range of WIMP masses from 1 GeV to 300 GeV, in 1 GeV
increments.  We provide the Python script \lstinline{exampleMassHeatPlot.py}
used to generate this plot in the \lstinline{python/} directory.  The result is
shown in the heat plot in Figure \ref{fig:wimp_mass}. This calculation
represents 300 calculations of the type in Table \ref{tab:timing}, and so we
estimate that generating the data for such a plot using the Mathematica package
{\tt dmformfactor} would require roughly 70 days of CPU time. Our calculation
takes only 20 minutes of CPU time with serial execution (including overhead from
the Python script running the code), and with parallel execution across 4
threads the wall time is 7 minutes.

\chapter{Proton-neutron Entanglement Entropy}\label{ch:entropy}

\textit{This chapter is based on a paper I co-authored with my advisor Calvin
Johnson \cite{johnson2023protonneutron}, as well as work from my master's
thesis~\cite{gorton2018efficient}.} Johnson conceived of the idea and I ran the
calculations. Eventually, I contributed by designing my own toy-model
interactions in our attempts to understand the trends we saw in our
calculations, although, none of these resulted in satisfying resolution.
Johnson was the first author of the publication, writing the majority of the
manuscript and also provided the final figures, with some edits from myself.

The interest of this chapter is twofold. First, many fields have recently seen
fruitful results by applying quantum information theory to their respective
complex systems. Concepts such as entropy and temperature can tell us about how
a quantum system transitions from order to chaos, or from quantum to
statistical.  These are interests in their own right which can also be
investigated for the nuclear many-body problem. The second interest is more
practical: insights from quantum information may improve our computational
methods.  This chapter's second purpose is to serve as a justification for the
new computational technique I have developed in the following two chapters: the
weak entanglement approximation.

The entanglement entropy of a bipartite system measures the complexity of the
coupling between the two subsystems: an entropy of zero means we can factorize
the wave function.  We compute the proton-neutron entanglement entropy in the
interacting nuclear shell model for a variety of nuclides and interactions.
Some results make intuitive sense. For example, that the shell structure as
governed by  single-particle and monopole energies strongly affects the
energetically available space and thus the entanglement entropy.  We also find a
surprising result: that the entanglement entropy at low excitation energy tends
to decrease for nuclides when $N \neq Z$. While we provide evidence this arises
from the physical nuclear force by contrasting with random two-body interactions
which show no such decrease, the exact mechanism is unclear. Nonetheless, the
low entanglement suggests that in models of neutron-rich nuclides, the coupling
between protons and neutrons may be less computationally demanding than one
might otherwise expect.

\section{Introduction}

The structure of atomic nuclei exhibits a mixture of simple and complex
behaviors.  What is meant by `simple' can be subtle, but typically it means the
behavior can be described by far fewer degrees of freedom than required by
modeling the nucleus as a collection of $A$ interacting nucleons; examples of
simplicity include  algebraic models~\cite{talmi1993simple} and mean-field
pictures~\cite{ring2004nuclear}.  Of course, one must acknowledge that models
themselves are not physical observables. Furthermore, complex models can mimic
simpler ones, for example quasidynamic
symmetries~\cite{bahri1998phase,rowe2000quasidynamical,bahri2000su}, where a
Hamiltonian mixes symmetries yet observables such as spectra and ratios of
transition strengths are consistent with `simpler' symmetry-respecting models.

Entanglement is a concept describing whether the observable coordinates of a
quantum system are independent; whether measurement of one generalized
coordinate $q_1$ influences future measurements of another coordinate $q_2$ of a
system
$\psi(q_1,q_2,...)$\cite{amico2008entanglement,schroeder2017entanglement}. Such
correlations can be described by the entanglement entropy, a concept which has
become popular in recent years due to increasing interest in quantum information
and the potential of quantum
computing~\cite{horodecki2009quantum,strauch2016resource}. It is trivial to
write down states which are either separable (not entangled) or in a
superposition of separable states (entangled), but the creation of entangled
states in nature relies on the existence of an interaction that mixes the
relevant degrees of freedom.

Here we consider the entanglement between the proton components and neutron
components of configuration-interaction models of nuclei. Other recent work in
entanglement entropy in nuclei addressed single-particle and seniority-mode
entanglement~\cite{robin2021entanglement,kruppa2022entanglement} as well as orbital
entanglement revealing shell closures~\cite{tichai2022combining}; we note the
first two papers reference unpublished versions of the research reported here.

A persistent phenomenon, however, is not so easily explained: realistic ground
states of nuclides with $N \neq Z$ tend to have significantly smaller
entanglement entropies than those with $N=Z$.  We also show trends for entropies
for all states.  We can show this is related to some components of realistic
nuclear forces by contrasting them with results using  random interactions.
While the mechanism for suppressing the entanglement eludes us, it is
nonetheless worth reporting, not only as an apparently robust yet unexplained
phenomenon, but also because it has a practical consequence: the low-lying
states of neutron-rich nuclides have fewer nontrivial correlations between the
proton and neutron components.  This, in turn, suggests a practical approach for
such nuclides, one which we are currently developing.

\section{Entanglement entropy}
\label{ee}

The entanglement entropy is a fundamental tool in quantum information
science~\cite{amico2008entanglement,horodecki2009quantum,strauch2016resource}.  Here we
briefly review  {the development found in those sources.}

For a pure quantum state $| \Psi \rangle$, the density operator is $\hat{\rho} =
| \Psi \rangle \langle \Psi |$; in a basis $\{ | \alpha \rangle \}$, i.e.,
Eq.~(\ref{CI}), the density matrix elements are $\rho_{\alpha^\prime \alpha} =
c_\alpha^\prime c_\alpha^*$. Because this is idempotent, {$\rho^2 = \rho$}, and
thus has either 0 or 1 as eigenvalues, the  von Neumann entropy,
$S=-\tr(\rho\log\rho)$ vanishes. 

Suppose we work in a bipartite Hilbert space, e.g. $\mathcal{H}  =
\mathcal{H}_\pi \oplus \mathcal{H}_\nu$. We can then write 
Eq.~(\ref{CI}) explicitly as
\begin{equation}
    | \Psi \rangle = \sum_{\mu,\sigma} c_{\mu, \sigma} | \mu_\pi \rangle \otimes | \sigma_\nu \rangle. \label{pnbasis}
\end{equation} 
An unentangled state is one where one can transform to a basis where the
amplitudes are separable, that is $c_{\mu, \sigma} = a_\mu b_\sigma;$ in this
case the state could be written as a simple product: $| \Psi\rangle = \left(
\sum_\mu a_\mu | \mu_\pi \rangle \right ) \otimes \left( \sum_\sigma b_\sigma |
\sigma_\nu \rangle \right ).  $ {States which do not satisfy this are
entangled.}

In the basis (\ref{pnbasis}) the density matrix is $\rho_{\mu^\prime
\sigma^\prime, \mu \sigma} = c_ {\mu^\prime \sigma^\prime} c_{\mu \sigma}^*$.
{This density matrix is idempotent.} To get the \textit{reduced} density matrix,
one traces over one of the subspace indices: 
\begin{equation}
    \rho^\mathrm{red}_{\mu^\prime, \mu} = \sum_\sigma 
    c_ {\mu^\prime \sigma} c_{\mu \sigma}^*.
\end{equation}
If the state is unentangled, the reduced density matrix will also be idempotent.
{For a general state} the reduced density matrix need not be idempotent, {and
its eigenvalues can be between 0 and 1.} Then the entanglement
entropy~\cite{amico2008entanglement}  
\begin{equation}
S_\mathrm{entangled} = - \mathrm{tr} \, \rho^\mathrm{red} \ln \rho^\mathrm{red}
\end{equation}
can be nonzero. {Because unentangled states must have zero entanglement entropy,
non-zero entropy is a measure of entanglement~\cite{amico2008entanglement}.} The
fact that the eigenvalues of $ \rho^\mathrm{red}$ are real and non-negative, and
independent of which subspace index we trace over, is a result of the singular
value decomposition theorem; this is also called the Schmidt decomposition.  The
maximum entropy possible is the natural logarithm of the smaller subspace
dimensions, 
\begin{equation}
 S_{max} = \ln (\min ( \mathrm{dim}_\pi, \mathrm{dim}_\nu)).
\end{equation}
Because our codes are written using  an explicit proton-neutron basis, it is
easy to extract $c_{\mu, \sigma}$ for any calculated state and then compute the
entanglement entropy. 

To illustrate, let's consider a bipartite spin system
$\mathcal{H}_{12}=\mathcal{H}_1\otimes \mathcal{H}_2$. We can
represent any wave function in this space as
\begin{equation}\label{matrepres}
    \ket{\Psi}=\sum_{ab}\Psi_{ab}\ket{a}\otimes\ket{b}
    \to \Psi =
    \begin{bmatrix} \Psi_{\uparrow\uparrow}&\Psi_{\uparrow\downarrow}\\ 
    \Psi_{\downarrow\uparrow}&\Psi_{\downarrow\downarrow}\end{bmatrix},
\end{equation}
where the basis vectors $\ket{a}$ and $\ket{b}$ are either $\ket{\uparrow}$ or
$\ket{\downarrow}$, and where the elements of the matrix ${\Psi}$ are
the coefficients for the four possible bipartite basis states.  Let's compute
the entanglement entropy for two spin-1/2 particles which are not entangled: 
\begin{equation}\label{noentangle}
    \ket{\Psi}=\ket{\uparrow\downarrow}
    \to \Psi=\begin{bmatrix}0&1\\0&0\end{bmatrix}.
\end{equation}
The reduced density matrix of this wave function can be computed as the matrix
product $ \Psi\Psi^\dagger$:
\begin{equation}
    {\rho}^{\text{red}} = \begin{bmatrix}0&1\\0&0\end{bmatrix}
    \begin{bmatrix}0&0\\1&0\end{bmatrix}=\begin{bmatrix}1&0\\0&0\end{bmatrix}.
  \end{equation}
This density matrix is already diagonal, so we can compute its von Neummann
entropy as
\begin{equation}
    S_{\text{entangled}} =S(\rho^{\text{red}}) = -(1\ln(1)+0\ln(0)) = 0.
\end{equation}
Thus a non-entangled pair of spin-1/2 particles has zero entanglement entropy.

We can follow the same procedure for an entangled pair:
\begin{equation}\label{maxentangle}
    \ket{\Psi'}=\frac{1}{\sqrt{2}}(\ket{\uparrow\downarrow}-\ket{\downarrow\uparrow}),
\end{equation} 
which can be represented as a matrix using (\ref{matrepres}):
\begin{equation}
    {\Psi'} = \frac{1}{\sqrt{2}}\begin{bmatrix}0&1\\-1&0\end{bmatrix}.
\end{equation}
The reduced density matrix is
\begin{equation}
    {\rho'}={\Psi'}{\Psi'}^\dagger=\frac{1}{2}\begin{bmatrix}1&0\\0&1\end{bmatrix}.
\end{equation}
Thus this entangled pair has an entanglement entropy 
\begin{equation}
    S_{\text{entangled}}'=S(\rho')=-(\frac{1}{2}\ln(1/2)+\frac{1}{2}\ln(1/2))=\ln 2,
\end{equation}
which is the maximum entanglement entropy for a bipartite system with
two-dimensional subspaces.

\subsection{The calculations}

We work in three different model spaces and with several different shell model
interactions. All of our calculations are in the $M$-scheme, that is, a basis
with fixed total $J_z$.  We start with several studies of $N=Z$ nuclides in the
$sd$-shell, where our results can be easily understood. We then look at cases in
the $sd$, $pf$, and $sd$-$pf$ spaces with $N \neq Z$, which leads to a surprise:
ground states with $N \neq Z$ have significantly lower entanglement entropies
than those with $N=Z$. By comparing with randomly generated interactions we
provide evidence that this phenomenon has its origin in physical forces; but
beyond that, we have yet to understand the specific mechanism.  Finally, we look
at the behavior of the entropy over the entire spectrum.

\subsection{Examples with $N=Z$ and the role of the shell structure}

In this subsection we discuss some introductory results, focusing on $N=Z$
nuclides.  

\begin{figure}[htb]
  \centering
\includegraphics[scale=0.45,clip]{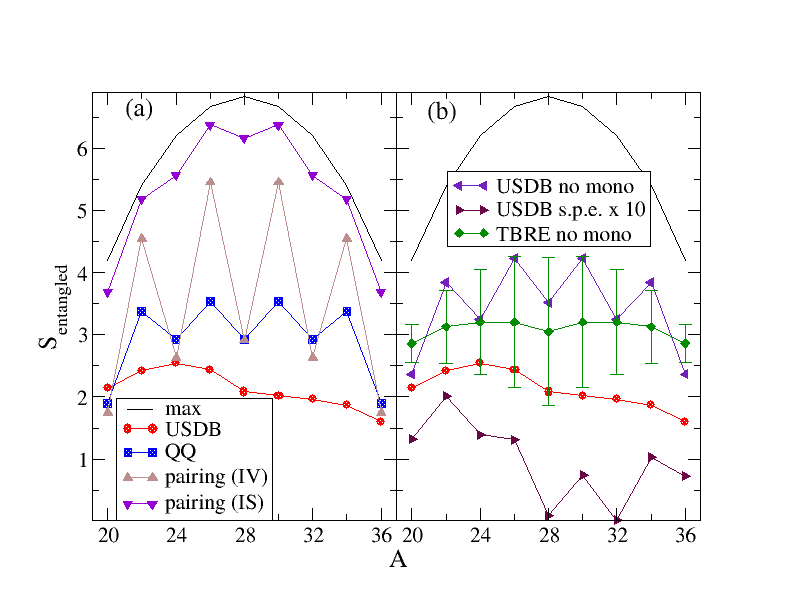}
\caption[Ground state entanglement entropy for $N=Z$ nuclides]{(Taken from~\cite{johnson2023protonneutron}.) Ground state entanglement entropy for $N=Z$ nuclides in the $sd$-shell.
  Both panels show results for USDB~\cite{brown2006new}, a high-quality
  empirical interaction, and the maximum possible entanglement entropy. {In
  panel (a) } we show results  for an attractive isoscalar quadrupole-quadrupole
  (`QQ') interaction; isovector (IV) and isoscalar (IS) pairing. {In panel (b)
  we show results for}  USDB with single-particle energies and monopole
  interactions which have been set to zero, eliminating shell structure (`no
  mono'), and with  single-particle energies were inflated by a factor of ten,
  amplifying shell structure (`s.p.e. x 10'){. Additionally, panel (b)} gives
  the average and standard deviation for calculations drawn from a two-body
  random ensemble~\cite{johnson1998orderly}, also with shell structure
  eliminated (`TBRE no mono').  See text for discussion.}
\label{sdNeqZ}
\end{figure}

Our first examples in Fig.~\ref{sdNeqZ} are the ground state entanglement
entropies for $N=Z$ nuclides in the so-called $sd$-shell, which has a fixed
$^{16}$O core and valence particles in the $1s_{1/2}$-$0d_{3/2}$-$0d_{5/2}$
orbitals. 
{For convenience we give the $M=0$ dimensions in
Table~\ref{tab:dimensions}.} 
\begin{table}[ht!]
    \centering
    \caption[Dimensions for the $N=Z$ nuclides]{(Taken from~\cite{johnson2023protonneutron}.) $M=0$ dimensions for the $N=Z$ nuclides in Fig.~\ref{sdNeqZ} with
      valence nucleons in the $sd$-shell.  Because there are a maximum of 12
      valence nucleons of either species, the dimensions have a particle-hole
      symmetry around $N,Z=14$.}
    \label{tab:dimensions}
    \begin{tabular}{c c}
    \hline
    Nuclide     &  dimension  \\
    \hline
     $^{20}$Ne, $^{36}$Ar    &      640 \\
     $^{22}$Na, $^{34}$Cl    &    6,116 \\
     $^{24}$Mg, $^{32}$S     &   28,503 \\
     $^{26}$Al, $^{30}$P     &   69,784 \\
     $^{28}$Si               &   93,710 \\
     \hline
    \end{tabular}
\end{table}
Here the proton and neutron many-body spaces have
equal dimensions. We use a high-quality empirical interaction, the universal
$sd$-shell interaction, version B or USDB, {which, like all similar empirical
interactions, is represented as a list of single-particle energies and two-body
matrix elements fitted to data}~\cite{brown2006new}.  

We also show in Fig.~\ref{sdNeqZ}(a) the entropies for ground states of the
attractive isoscalar quadrupole-quadrupole (QQ) interaction, the attractive
isovector (IV) pairing, that is, nucleons paired up to isospin $T=1$, and the
attractive isoscalar (IS) pairing, or nucleons paired up to $T=0$. These
schematic interactions are well-known in nuclear structure
physics~\cite{brussard1977shellmodel,ring2004nuclear,bohr1998nucleara}; we give
their exact definitions:

\subsubsection{Quadrupole-Quadrupole (QQ)}

We construct a quadrupole operator
\begin{equation}
    \hat{Q}_{2M,TM_T}
    = \sum_{ab} Q_{ab} [ \hat{c}^\dagger_a \otimes \tilde{c}_b]_{2M, TM_T}
\end{equation}
where $a,b$ are indices for single-particle orbits defined by $n, l, j$; $[
\cdot \otimes \cdot ]_{JM,TM_T}$ indicates coupling by Clebsch-Gordan
coefficients up to total angular momentum $J$ (here $J=2$) and $z$-component $M$
and total isospin $T$ and third component $M_T$; $\hat{c}^\dagger_{a}$ creates a
particle in orbit $a$, $\tilde{c}_b$ is a time-reversed destruction
operator~\cite{edmonds1957angular} for a particle in orbit $b$; and finally the
reduced matrix elements~\cite{edmonds1957angular} of the quadrupole operator
(which we compute in a harmonic-oscillator basis)
\begin{equation}
Q_{ab} = \langle a || r^2 Y_2 || b \rangle,
\end{equation}
where $Y_{lm}(\theta,\phi)$ is a spherical harmonic.  The quadrupole-quadrupole
Hamiltonian is
\begin{equation}
  V_{QQ}  \left [ \hat{Q} \otimes \hat{Q} \right ]_{00,00},
\end{equation}
where $V_{QQ}$ is the strength of the interaction and is taken $< 0$ to make it
attractive; because we only focus on the wave functions and not the energies,
the magnitude of $V_{QQ}$ is unimportant here. For our calculations we
considered only the isoscalar (T=0) QQ interaction.

\subsubsection{Pairing}

The pairing operator is
\begin{equation}
    \hat{P}^\dagger_{T M_T} = \sum_a \sqrt{2j_a+1} [\hat{c}^\dagger_a
    \otimes \hat{c}^\dagger_a]_{00,T M_T},
\end{equation}
where $j_a$ is the angular momentum of orbital $a$.  The pairing Hamiltonian is
\begin{equation}
    G \sum_{M_T} (-1)^{T-M_T} \hat{P}^\dagger_{T M_T}
    \hat{P}_{T M_T},
\end{equation}
where $G$ is the strength of the pairing Hamiltonian, and is taken $< 0$ to make
attractive. Here $T=1$ yields isovector pairing and $T=0$ isoscalar pairing.

Unsurprisingly, isoscalar pairing, which forces
protons to pair with neutrons, has nearly maximal entanglement entropy.
Isovector pairing shows a strong odd-even effect: odd-odd nuclides, where at
least one proton and at least one neutron must pair up, has much higher entropy
than the even-even cases. Ground states of the QQ interaction have a much weaker
odd-even staggering, while USDB ground states have the lowest entropies of all
and exhibit no odd-even staggering.

In Fig.~\ref{sdNeqZ}(b), we further investigate the origin of some of these
behaviors. The shell structure of nuclei is governed by the single-particle
energies and the so-called monopole terms~\cite{caurier2005shell}, that is, terms in the
interaction of the form $\hat{n}_a \hat{n}_b$ where $\hat{n}_a$ is the number
operator for orbital $a$. By setting the single-particle energies and monopole
terms to zero, the ground state entanglement entropy increases, and shows an
odd-even staggering comparable to QQ.  Conversely, by inflating the {standard
USDB values of the} single-particle energies {($\epsilon(1s_{1/2}) = -3.2079$
MeV, $\epsilon(0d_{3/2}) =  2.1117$ MeV, and $\epsilon(0d_{5/2}) =   -3.9257$
MeV)} by a factor of $\times 10$, we restrict the space energetically available
and dramatically decrease the ground state entanglement entropy, reaching zero
at shell closures.  Finally, we considered two-body interactions drawn from a
random ensemble (TBRE~\cite{johnson1998orderly}), also removing single-particle
energies and monopole terms. We used results from ten different members of the
ensemble to get average entropies and corresponding standard deviations.  From
this we learn that, first, the shell structure, as encoded in single-particle
energies and monopole terms, has a strong effect {on the entanglement entropy},
by energetically restricting the available model space {and thus reducing the
effective dimension}. While the `no mono' USDB results appear consistent with a
randomly drawn interaction, it does show a nontrivial odd-even staggering.
Later, we will see additional behaviors that strongly differ between USDB and
randomly generated interactions.

From these numerical experiments we conclude the lower entanglement of the full
USDB wave functions is due to the shell structure, i.e., the monopole terms and
single-particle energies. We speculate the lack of odd-even staggering in the
entropies of full USDB calculations may be due to many small, quasi-random
components in the interaction beyond pairing and QQ.

\subsection{Away from $N=Z$}

In the previous subsection we considered exclusively nuclides with $N=Z$. Here
we compare entropies for nuclides with $N \neq Z$, and find systematically lower
entropies--albeit when using physical forces. Because we use interactions which
respect isospin as a good symmetry, we only consider here $N > Z$.

\begin{figure}[htb]
  \centering
\includegraphics[width=0.6\textwidth,trim=0 2cm 0 2cm,clip]{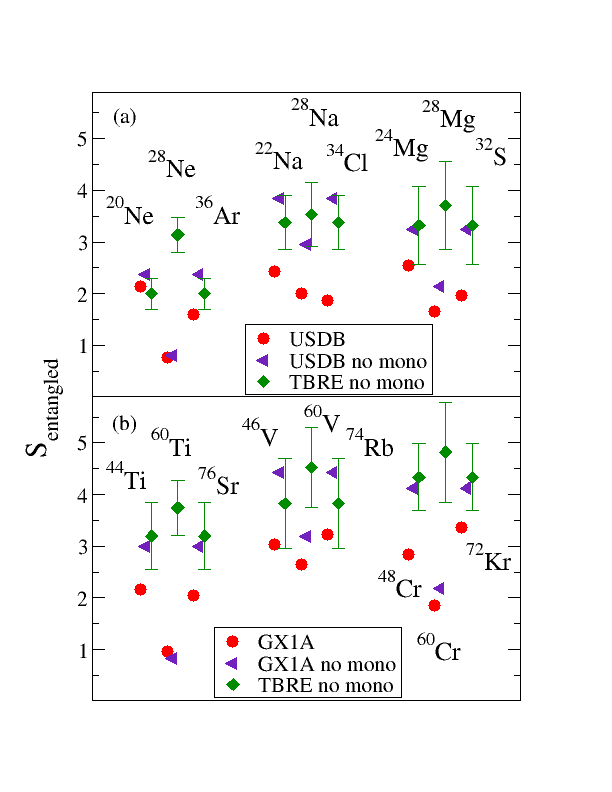}
\caption[Ground state entanglement beyond $N=Z$]{(Taken from~\cite{johnson2023protonneutron}.) Ground state entanglement beyond $N=Z$. We compare nuclide triplets with the same dimensionalities (same maximum
  entanglement entropy), with the same number of protons/proton holes and
  neutrons/neutron holes; not all cases correspond to physical nuclides. Panel
  (a) is for $sd$-shell nuclides, while panel (b) is for $pf$-shell nuclides.
  Here USDB~\cite{brown2006new} is an empirical interaction for the
  $sd$-shell while GX1A~\cite{honma2002effective,honma2004new,honma2005shellmodel} is for the
  $pf$-shell. We also show the average and standard deviation for  interactions
  drawn from the two-body random ensemble (TBRE). Finally, `no mono' means the
  single-particle energies and monopole interaction terms have been set to zero,
  thus eliminating any shell structure~\cite{caurier2005shell}.}
\label{fig:conj}
\end{figure}

In Fig.~\ref{fig:conj} we compare the ground state entropies for `triplets' of
nuclides. 
These triplets are set in the same valence space, either $sd$ or
$pf$, and all members of a triplet have the same number of valence protons or
proton holes, and the same number of valence neutrons or neutron holes. For
example, we have $^{20}$Ne, with 2 valence protons and 2 valence neutrons;
$^{36}$Ar, with 2 proton holes and 2 neutron holes (since the filled $sd$
valence orbitals contain 12 particles of a given nuclear species); and
$^{28}$Ne, with 2 valence protons and 2 neutron holes. By this construction all
members of a triplet have exactly the same dimensionalities.  For the $sd$-shell
cases in Fig.~\ref{fig:conj}(a), following Fig.~\ref{sdNeqZ}, we compare
entanglement entropies from ground states computed with the full USDB
interaction, USDB with monopole terms and single-particle energies set to zero,
and finally entropies of ground states calculated from the two-body random
ensemble (with monopole terms zeroed out).  For the $pf$-shell cases in
Fig.~\ref{fig:conj}(b), we do the same but replace USDB with the GX1A
interaction~\cite{honma2005shellmodel}. 

We see a strong and persistent trend: ground states of nuclides with $N \neq Z$
computed with realistic interactions have significantly lower entanglement than
those with $N=Z$, a result we have replicated in other shell model spaces we do
not show.  To put this in perspective, an entropy difference of 1 corresponds to
a difference in effective dimensionality of $e=2.71\ldots$.  This trend is
stronger for even-even nuclides and when the shell structure is removed.  For
ground states computed under the TBRE, however, that trend disappears and is
even slightly reversed.  {While we have made attempts to devise a plausible
model for these behaviors, for example why the $N\neq Z$ entropy is lower for
realistic interactions but is higher for the TBRE, we have not succeeded.}

\begin{figure}[ht!]
  \centering
\includegraphics[width=0.7\textwidth,trim=0 1.5cm 0 2cm,clip]{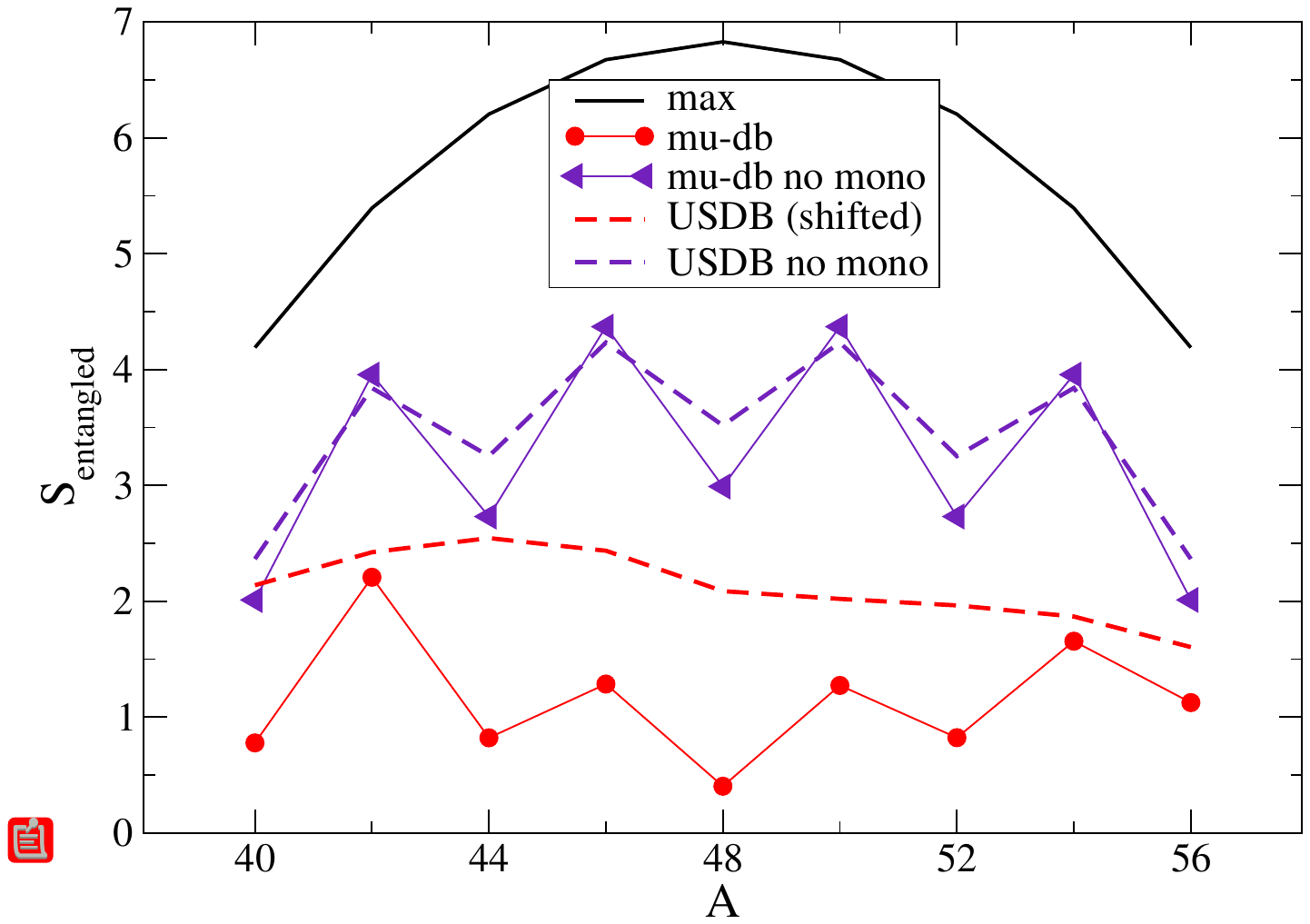}
\caption[Entanglement for nuclides in the $sd$-$pf$ space]{(Taken from~\cite{johnson2023protonneutron}.) Entanglement entropies for nuclides in the $sd$-$pf$ space, from
  $^{40}$Ne through $^{56}$Ar. See text for a detailed description of the model
  space, which is truncated so that the dimensionalities are the same as for
  $N=Z$ $sd$-shell nuclides in Fig.~\ref{sdNeqZ}. Here `mu-db' is the
  interaction of Ref.~\cite{iwata2016largescale}, while `max' and `no mono'
  mean the same as in Fig.~\ref{sdNeqZ}. We also include  for comparison
  $sd$-shell results from Fig.~\ref{sdNeqZ} (dashed lines), shifted by $A=20$} 
\label{sdpf}
\end{figure}

Because this trend suggests a lower entanglement for neutron-rich nuclides (or,
because of isospin symmetry for these interactions, proton-rich as well), we
continue our investigation in Fig.~\ref{sdpf}, where we consider cross-shell
examples in the $sd$-$pf$ space using the `mu-db'
interaction~~\cite{iwata2016largescale}.  
In order to compare with past
results, we restrict the space so as to follow the dimensionalities of
Fig.~\ref{sdNeqZ}. Thus we restrict protons to the $sd$-shell, while  for
neutrons the $sd$-shell and the $0f_{7/2}$ orbitals are filled and frozen,
leaving only $0f_{5/2}$-$1p_{3/2}$-$1p_{1/2}$ as the active space for neutrons.
Finally, we restrict ourselves to the same number of active protons and
neutrons.  Thus the nuclides correspond to $^{40}$Ne, $^{42}$Na, $^{44}$Mg, and
so on, through $^{56}$Ar. These restrictions are chosen so that the
dimensionalities are the same as in Fig.~\ref{sdNeqZ}.  While somewhat
artificial--we do not claim all these correspond to physical nuclides--this
nonetheless allows us to make a clean investigation into the entanglement.  For
ease of comparison, we include the USDB and USDB monopole-subtracted (`no mono')
results for $N=Z$ nuclides, shifted over by $A=20$ (so that $^{20,40}$Ne are
superimposed, etc.).  Again we see a low entanglement entropy, even lower than
for the $sd$-shell examples in Fig.~\ref{sdNeqZ}, although the `no monopole'
case shows much of this is driven by shell structure.  Nonetheless this provides
evidence that the low-entanglement for $N \neq Z$ nuclides persists for
cross-shell spaces.

It is important to note that this is not simply isospin. Although we do not show
it, for a given $N$ and $Z$, states of different $J$ and $T$ nonetheless show
very similar trends. In other words, this behavior is related to $T_z$, not
$T$. In the next section we investigate further.

\subsection{Entanglement entropies of excited levels}

In the previous results we focused on ground state entanglement.  Here we look
at systems where we can fully diagonalize and compute the entanglement entropy
across the spectrum.  

\begin{figure}[htb]
  \centering
\includegraphics[width=0.7\textwidth,trim=0 1.5cm 0 2cm,clip]{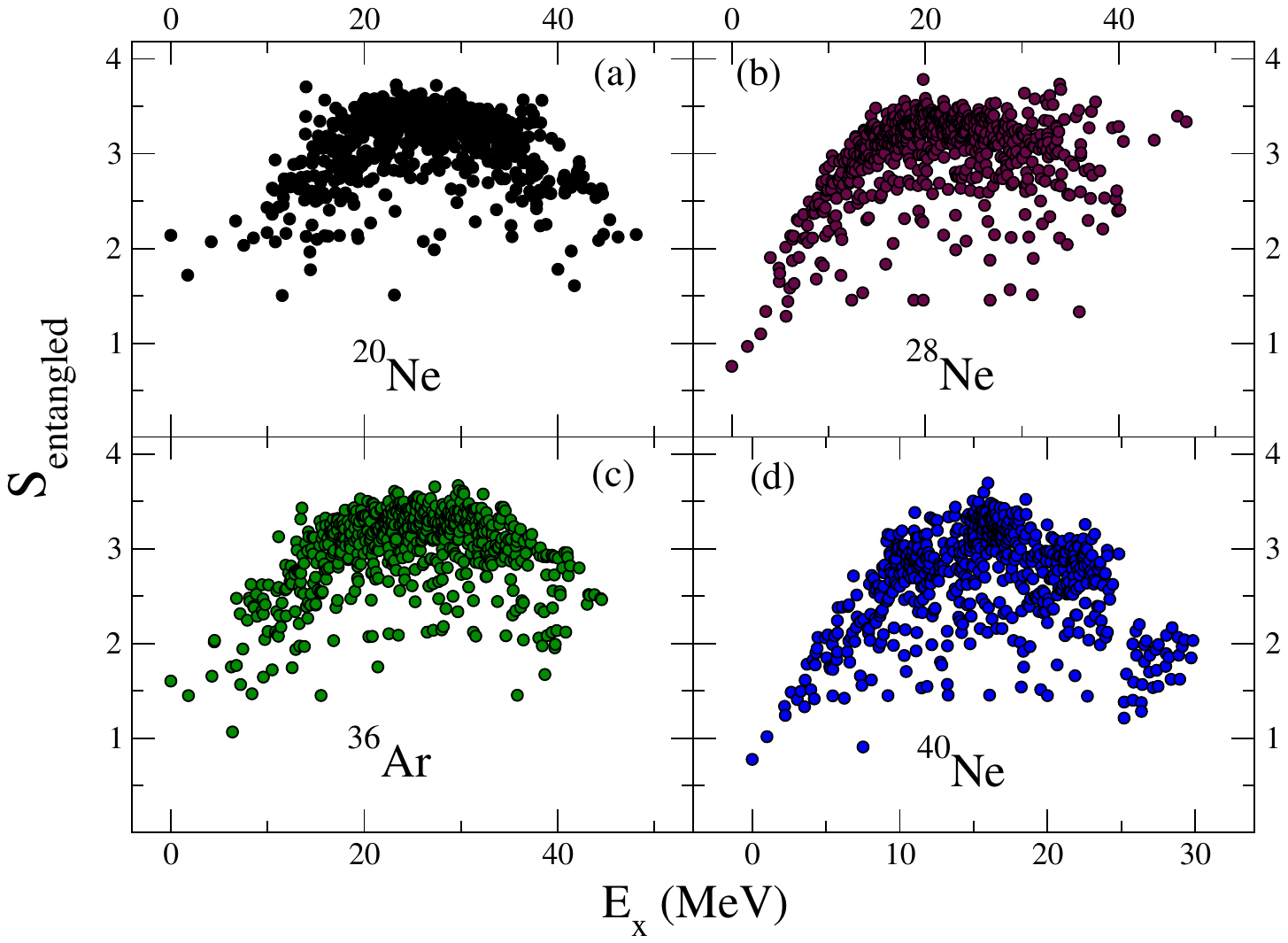}
\caption[Entanglement for excited levels]{(Taken from~\cite{johnson2023protonneutron}.) Entanglement entropies for all levels as a function of excitation
  energy {$E_x$}.  Panels (a), (b), and (c) are computed in the $sd$-shell using
  the USDB interaction~\cite{brown2006new}.  Panel (d) is computed in the
  $sd$-$pf$ space, using the `mu-db' interaction~\cite{iwata2016largescale};
  certain orbits are frozen in order to make the dimensions for this case the
  same as the other three cases.  The maximum entanglement entropy is at the top
  of each plot. \label{sdspectrum}}
\end{figure}

In Fig.~\ref{sdspectrum} we present the entanglement entropy for all levels for
several nuclides computed with empirical interactions that give a good
description of the data. 
Specifically we consider $^{20,28}$Ne and $^{36}$Ar,
computed in the $sd$-shell with the USDB interaction~\cite{brown2006new},
and $^{40}$Ne computed in a truncated $sd$-$pf$ space, computed with a
cross-shell interaction~\cite{iwata2016largescale}; for the latter, we
restricted the valence protons to the $sd$-shell, and froze all neutrons in the
$sd$-shell and in the $0f_{7/2}$ orbital, so that we have only two valence
neutrons in the $0f_{5/2}$-$1p_{3/2}$-$1p_{1/2}$ orbitals.  These choices are
made so that all four cases have exactly the same dimensionalities.  While each
plot has considerable scatter, there are a couple of noticeable features.  The
first is an overall curvature: on average, the entropy rises and then falls.
The second feature is that the isospin-asymmetric nuclides, $^{28,40}$Ne, are
noticeably more asymmetric in the distribution of entropies compared to the isospin-symmetric nuclides, in particular the
low entropy of the ground state as pointed out in the previous section.

\begin{figure}[htb]
  \centering
\includegraphics[width=0.7\textwidth,trim=0 1.4cm 0 2cm,clip]{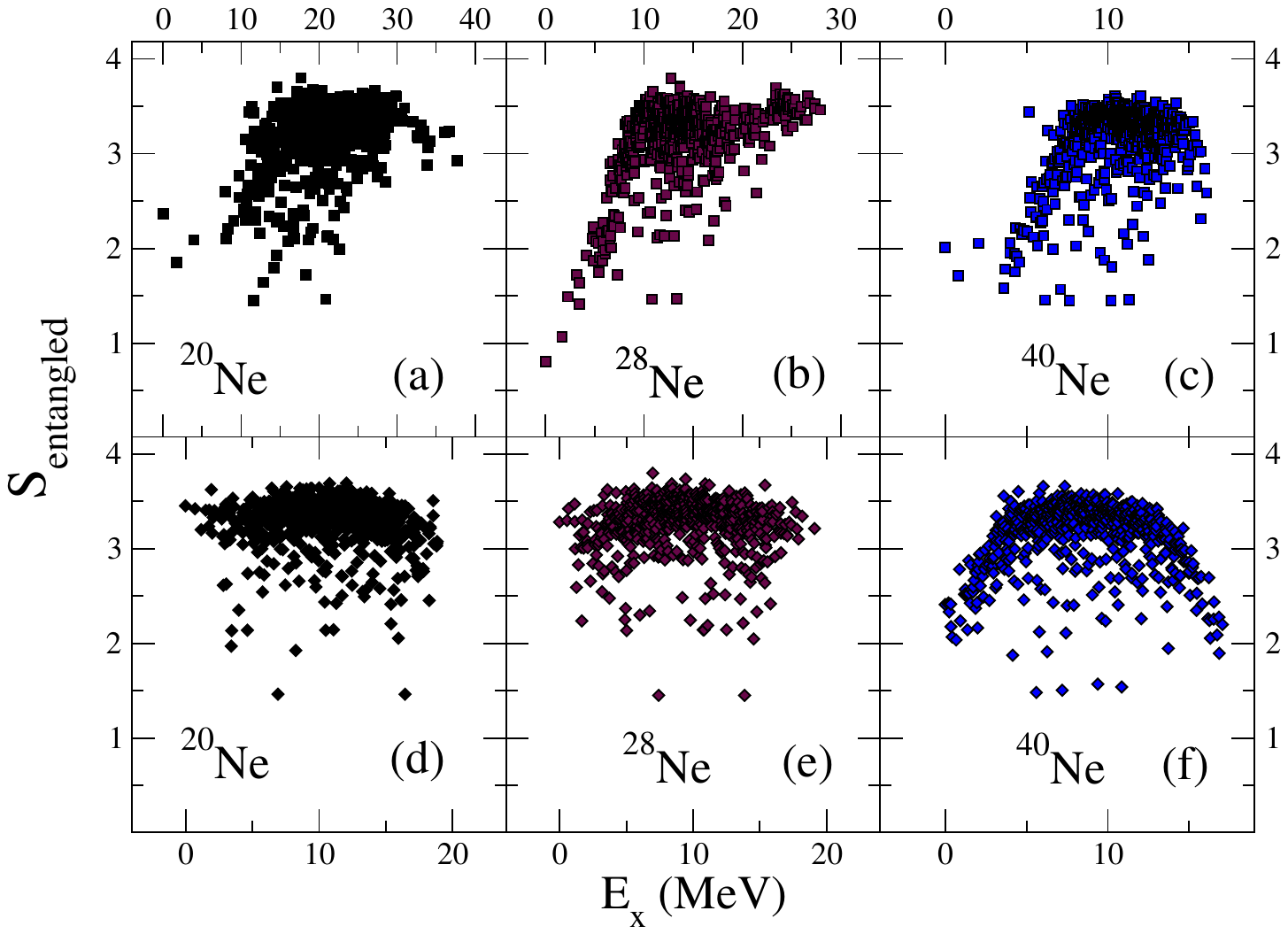}
\caption[Entanglement for excited levels with random interactions]{(Taken from~\cite{johnson2023protonneutron}.) Entanglement entropies for all levels as a function of excitation
  energy {$E_x$}.  The top panels, (a)-(c), are computed with realistic
  interactions (USDB for panels (a) and (b), and `mu-db' for panel (c)) but with
  all single-particle energies and monopole interaction terms set to zero, so as
  to remove shell effects. The bottom panels, (d)-(f), correspond to the same
  nuclides, but with a random two-body interaction.  The maximum entanglement
  entropy is the top of each plot.}
\label{trless}
\end{figure}

To probe the origin of these behaviors, in Fig.~\ref{trless} we recomputed the
entropies for $^{20,28,40}$Ne. 
In the top panels, Fig.~\ref{trless}(a)-(c), we
set the single-particle energies and monopole interaction terms to zero. (Note
that in such a scenario, there is a particle-hole symmetry, so that $^{36}$Ar
would be exactly the same as $^{20}$Ne.)  This has the effect of amplifying the
asymmetry in all three cases.  In the bottom panels, Fig.~\ref{trless}(d)-(f),
we instead generated a random set of two-body matrix elements, and also removed
the monopole interaction terms.  Here the asymmetry vanishes, and the curvature
for $^{20,28}$Ne is much reduced. An important lesson we learn is that the $T_z$
dependence of the entropy appears to come out of the physical nuclear force, as
it does not appear when using a randomly generated interaction.

\subsection{Conclusion and outlook on entanglement}

We have found that both schematic and realistic nuclear shell model Hamiltonians
have low entanglement between the proton and neutron components of the wave
function.  This is particularly pronounced for states with high isospin.  Part
of the behavior is governed by the shell structure, which reduces the effective
dimensionality, but, by using  random two-body matrix elements, we can establish
that the low entropy also is a feature of typical nuclear forces. While we have
spent considerable effort to construct toy models to understand this behavior,
so far none of them have provided convincing illumination.

A low entanglement means that one can get a good approximation to a wave
function using a much smaller subset of basis states. This is the driving idea
between the density matrix renormalization group
methods~\cite{white1992density,white1993densitymatrix,schollwock2005densitymatrix},
which have only been used sporadically in nuclear structure
physics~\cite{tichai2022combining,dukelsky2004density,rotureau2006density,thakur2008density,legeza2015advanced},
partitioning on orbitals rather than between protons and neutrons. Closer to the
present work is the proton-neutron singular-value decomposition analysis of
shell model wave
functions~\cite{papenbrock2003factorization,papenbrock2004solution}; ironically,
the latter studies focused on $N \approx Z$ nuclides.  One happy conclusion from
our work presented here is that reduced basis methods, justified by low
entanglement~\cite{weinstein2011reducing}, may be even more effective for
high-isospin nuclides, such as heavy nuclei, where the need for dimensional
reduction is greatest.  We have made progress in a systematic implementation of
this idea in the following chapter.

\section{Optimal factors and entropies}

Suppose that the division of the Hilbert space is fixed, but we consider
transformations within each subspace. Is there an optimal choice of such a
transformation? By optimal I mean one that efficiently represents $\Psi$ with
the fewest number of nonzero elements.  Let's assume a general bipartite wave
function with a set of basis factors $\ket{a}$ and $\ket{b}$:
\begin{equation}
    \Psi = \sum_{ab} \psi_{ab} \ket{a}\ket{b}.
\end{equation}
Let $\ket{a}$ form the columns of a unitary matrix $A$ and $\ket{b}$ form the
columns of the unitary matrix $B$.  It turns out that an optimal basis occurs
when $\ket{a}$ and $\ket{b}$ are eigenstates of the reduced density matrices of
${\Psi}$, in which case:
\begin{align}
    \rho_a = \Psi\Psi^\dagger = A DD^\dagger A^\dagger \\
    \rho_b = \Psi^\dagger\Psi= B DD^\dagger B^\dagger,
\end{align}
where $DD^\dagger=D^\dagger D$ is a diagonal matrix with the eigenvalues of the
reduced density matrices $\rho_a$ and $\rho_b$.  For the wave function matrix
$\psi_{ab}$ this defines a transformation of each subspace that results in the
so-called singular value decomposition:
\begin{equation}
    \Psi = ADB^\dagger,
\end{equation}
where $D$ is diagonal with elements equal to the roots of the eigenvalues of the
reduced density matrices. These are called the singular values of $\Psi$.  In
this basis we therefore have diagonal coefficient matrix elements: 
\begin{equation}
    \psi_{ab} = \psi_{ab}\delta_{ab},
\end{equation}
And a diagonal reduced density matrix: 
\begin{equation}
    \rho^{\text{red}}_{aa'} = \delta_{aa'}|\psi_{aa}|^2.
\end{equation}
The entanglement entropy for the state in the optimal basis is therefore:
\begin{align}
    S_{\text{entangle}} 
    &= -\Tr\left(\rho^{\text{red.}} \ln \rho^{\text{red.}}\right)\\
    &= -\sum_{aa'}\delta_{aa'}
    (\delta_{aa'}|\psi_{aa}|^2)\ln(\delta_{aa'}|\psi_{aa}|^2) \\
    &= -\sum_a |\psi_{aa}|^2\ln |\psi_{aa}|^2 \\
    &= -\sum_\alpha W_\alpha \ln W_\alpha,
\end{align}
where $W_\alpha \equiv |\psi_{aa}|^2$.
This turns out to be exactly the von Neumann entropy~\cite{zelevinsky1996nuclear}:
\begin{equation}
    S_{\text{VN}} = -\sum_\alpha W_\alpha \ln W_\alpha,
\end{equation}
where for a general set of wave function coefficients $W_\alpha \equiv
|\psi_{ab}|^2$. This entropy measures the localization of the wave function in
the basis. It is zero in the eigenbasis of the Hamiltonian that generates $\Psi$
(one coefficient would be 1 and the rest 0). Its maximum is $\ln(\dim(\Psi))$.

We can conclude that the entanglement entropy is bounded by the von Neumann
entropy. If the coefficient matrix has nonzero off-diagonal elements, then the
entanglement entropy will be reduced relative to the von Neumann entropy.

\begin{figure}[htb]
    \centering
    \includegraphics[width=0.7\textwidth]{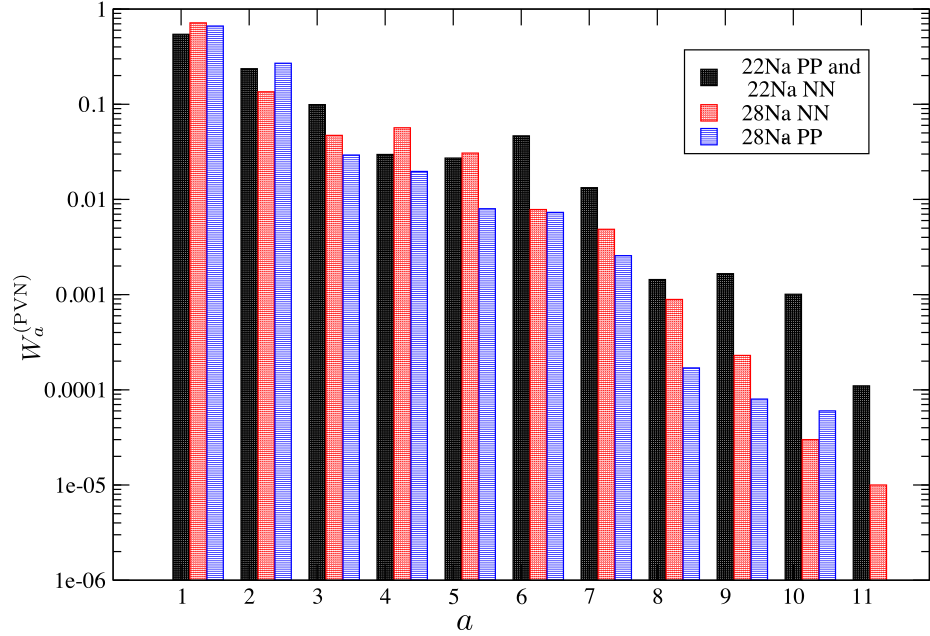}
    \caption[Distribution of projected wave function coefficients]{(Taken from~\cite{gorton2018efficient}.) Distribution of the amplitudes $W_a=\sum_b|\psi_{ab}|^2$ which are related to the projected von Neumann entropy given in equation~\eqref{eq:pvn}. The specific examples here are proton-neutron decompositions of $^{22, 28}$Na computed with the USDB~\cite{brown2006new} interaction. In the case of $^{22}$Na, both subspaces are identical, while for $^{28}$Na they are unique. }
    \label{fig:napndecomp}
\end{figure}

We can also define another type of entropy, the projected von Neumann entropy:
\begin{align}\label{eq:pvn}
    S_{\text{PVN}}^a 
    &= -\sum_a  W_{a} \ln W_{a},
\end{align}
where $W_{a} \equiv \sum_b |\psi_{ab}|^2$. $W_x$ is the projection of $\Psi$
into the subspace labeled $x$. I showed in earlier
work~\cite{gorton2018efficient} how these projections are exponentially
distributed for realistic shell model wave functions when the basis factors are
chosen to be eigenstates of the projected Hamiltonian. For example, see
Figure~\ref{fig:napndecomp}. 

Unlike the entanglement entropy, this projected von Neumann entropy is not
symmetric: $S_{\text{PVN}}^a\neq S_{\text{PVN}}^b$, so we must be sure to label
which subspace we have projected into. This entropy also reduces to the full von
Neumann entropy in the optimal basis. 

We now have three types of entropy to characterize our wave function
coefficients. Some special cases are laid out in Table~\ref{tab:entropies}.
There, I introduced the term `singular' to describe a situation where a
$\delta$-function appears in desribing some aspect of the wave function. If the
wave function is singular in some subspace, then I mean that all of its elements
are zero except for one. In other words, it is an eigenvector expressed in its
own eigenbasis within that subspace. If a wave function is singular in both
spaces, it is an eigenvector in its own eigenbasis in the composite space.
Correspondingly, its von Neumann entropy is zero.

\begin{table}[htb]
    \centering
    \caption[Some special wave functions and their entropies]{Some relations between bipartite wave function coefficients and their entropies. All entries with $s_{\text{VN}}$ reduce to the form of the unprojected von Neumann entropy for some undetermined positive value that are equal within a given row.}
    \label{tab:entropies}
    \begin{tabular}{p{4.5cm} r r r r r c}
    \hline
Description & coefficients & $S_{\text{VN}}$ & $S_{\text{PVN}}^a$ & $S_{\text{PVN}}^b$ & $S_{\text{entangle}}$ & Wave function \\
       \hline

Singular in both spaces & $\delta_{ai}\delta_{bi}\psi_{ab}$ & 0 & 0 & 0 & 0 & $\psi_{ii}\ket{i}\otimes\ket{i}$\\

Singular in $a$-space only & $\delta_{ai}\psi_{ab}$ & $s_{\text{VN}}$ & $0$ &$s_{\text{VN}}$& 0 & $\ket{i}\otimes(\sum_b\psi_{ib}\ket{b})$ \\

Singular in $b$-space only & $\delta_{ib}\psi_{ab}$ & $s_{\text{VN}}$ & $s_{\text{VN}}$ & 0& 0 & $(\sum_a\psi_{ai}\ket{a})\otimes\ket{i}$ \\
        
Jointly singular (SVD basis) & $\delta_{ab}\psi_{ab}$ & $s_{\text{VN}}$ & $s_{\text{VN}}$ & $s_{\text{VN}}$& $s_{\text{VN}}$ & $\sum_{aa}\psi_{aa}\ket{a}\otimes\ket{a}$ \\
    \end{tabular}
\end{table}

\chapter{Weak Entanglement Approximation}\label{ch:panash}

\section{Motivation}

The current limit of exact diagonalization for low-lying states of sparse
matrices, which is how we solve the nuclear many-body problem in the shell model
framework, is dimension $10^{10}$~\cite{forssen2018large}. For applications to
nuclear reaction theory it is useful to solve for thousands of eigenstates,
which would naturally bring this dimensional limit even lower. There are
numerous interesting cases which easily exceed dimension $10^{16}$. This drives
our need for basis-reduction methods that retain the physics we care about,
including the collectivity needed for many observables.

Shell model calculations use a harmonic-oscillator-like single-particle basis to
represent the single-particle states from which the many-nucleon states are
constructed. Without any extra steps, this leads to an infinite basis. One must
therefore truncate the single particle space to include only up to some maximum
harmonic oscillator quanta. Calculations in such a basis are the no-core shell
model (NCSM). This no-compromises basis includes the maximum number of
correlated many-particle states but quickly exceeds the limits of sparse matrix
solvers around the $p$-shell. 

To make shell model calculations of medium-to-heavy mass nuclei possible, we
must resort to a `frozen-core' shell model, hereafter referred to as the
large-scale shell model (LSSM): one assumes that the energy gaps between major
shells allow separation of an active valence space from an inert core of
nucleons. See Figure~\ref{fig:spsvalence}. The interaction must be renormalized
within the limited space, and the description of highly-collective states may be
lost. In practice, an empirical interaction that has been fitted to experimental
spectra and transition strengths is used.

In the LSSM, each many-body basis state is a product of anti-symmetrized
creation operators (Slater determinants) acting on the frozen core. All possible
configurations in the valence space are included so that the maximum number of
Slater determinants is 
\begin{equation}
    \begin{pmatrix}\label{growth}
        \sum_{n=1}^{N_o} 2j_n + 1 \\
        N_{p/n}
    \end{pmatrix},
\end{equation}
where $N_o$ is the number of single-particle orbits (labeled $n_i$, $l_i$,
$j_i$) and $N_{p/n}$ is the number of protons/neutrons in the nucleus.

Even with this double truncation of the single-particle space, one can easily
reach computationally inaccessible matrix dimensions above $10^{16}$, e.g., in
the $sdpf$ valence space. This is due to the combinatorial \eqref{growth} growth
of possible configurations for any given set of single-particle states (orbits).
We therefore seek additional means of basis reduction. Rather than continue to
reduce the single particle space, inducing further re-normalization and loss of
collectivity, we will seek an importance truncation in the many-body
configuration space. That is, we will try to use properties of many-body
configurations themselves to perform an importance truncation within a fixed set
of single-particle states.

In the previous decade, two sets of promising methods for truncating LSSM
calculations were developed and tested: various density matrix renormalization
group (DMRG) approaches \cite{papenbrock2005density, thakur2008density,
legeza2015advanced} based on the original method developed for spin-chains
\cite{white1992density, white1993densitymatrix} and variational wavefunction
factorization (VWF) truncations \cite{papenbrock2003factorization,
papenbrock2004solution, papenbrock2005density}.  DMRG and VWF take insights from
information theory \cite{legeza2003optimizing}. As will be discussed in a later
section, the truncation presented in this chapter is closely related to each of
these, and builds upon a long history of related shell model truncation schemes.

\section{Related shell model truncation methods}

In addition to VWF and DMRG, there are some related methods to acknowledge from
the long history of shell model truncation schemes.  This is not meant to be a
comprehensive review, rather the following list is meant to provide context for
the present set of methods without an exhaustive comparison.  This list is also
specifically focused on methods which attempt to select the most important basis
states based on some computed metric. These are built on top of either an
$N_{max}$ truncation in an \textit{ab initio} framework, or on top of a
truncation to a particular valence space in a phenomenological framework.

\begin{itemize}

    \item \textbf{Hasper (1979)}: Diagonal percentage truncation (DPT) improves the diagonal energy truncation (DET); in both methods the diagonal elements of the Hamiltonian are used to reorder the basis states based on their energy~\cite{hasper1979large}.

    \item \textbf{Horoi et al. (1994-2003)}:  Truncation based on moments of the
Hamiltonian: extension of diagonal energy truncation (DET), taking into account
the width of the diagonal matrix element distribution~\cite{horoi1994truncation}.

``Chaotic Wave Functions and Exponential Convergence of Low-Lying Energy
Eigenvalues'' (1999) \cite{horoi1999chaotic}.

``Exponential convergence method: Nonyrast states, occupation numbers, and a
shell-model description of the superdeformed band in ${}^{56}\mathrm{Ni}$'' (2003)
\cite{horoi2003exponential}.

    \item \textbf{Andreozzi et al. (1999-2003)}: The single particle space is partitioned and the Hamiltonian is solved within each partition. The basis for the full space is constructed from these subspace solutions:

``Truncation of Large Shell-Model Eigenproblems by Model Space Partitioning'' (1999)~\cite{andreozzi1999truncation}.

``A redundancy-free approach to the use of correlated bases in the truncation of
large shell-model eigenproblems'' (2001)~\cite{andreozzi2001redundancyfree}.

A subblock of the Hamiltonian is diagonalized. Then, in an iterative procedure, the matrix is expanded by incorporating new matrix elements with the already diagonalized subblock:

``A simple iterative algorithm for generating selected eigenspaces of large
matrices'' (2002)~\cite{andreozzi2002simple}.

``An importance sampling algorithm for generating exact eigenstates of the nuclear
Hamiltonian'' (2003)~\cite{andreozzi2003importance}.

    \item \textbf{Papenbrock et al. (2003-2005)}: SVD-themed truncation of the
proton-neutron-factorized basis leads to coupled set of nonlinear equations for optimal basis components, which is solved iteratively~\cite{papenbrock2003factorization, papenbrock2004solution}.

``Density matrix renormalization group and wavefunction factorization for nuclei''
(2005)~\cite{papenbrock2005density}.

    \item \textbf{Thakur et al. (2008)}: ``Density matrix renormalization group study of $^{48}\mathrm{Cr}$ and
$^{56}\mathrm{Ni}$'' (2008)~\cite{thakur2008density}.

    \item \textbf{Roth et al. (2009)}: A reference state is iteratively/perturbatively improved by
adding $n$p-$n$h configurations to the basis and tracking convergence with a
perturbation theory importance measure. Importance truncation for large-scale configuration interaction approaches~\cite{roth2009importance}.

    \item \textbf{Weinstein et al. (2011)}: Lanczos-SVD for lattice Hamiltonians, motivated by
entanglement entropy~\cite{weinstein2011reducing}.

    \item \textbf{Kruse et al. (2013)}: Important truncation of the no-core shell model based on the Hamiltonian matrix element between an approximate solution and each expanded basis state~\cite{kruse2013no}.

    \item \textbf{Qi et al. (2014-2018)}: Particle number
partitions are solved independently and then re-coupled to form a
correlated-basis, and keeping only the lowest energy states. In this case,
``partitions'' are a set of configurations with the same number of particles in
each involved orbit~\cite{jiao2014correlatedbasis}. Implemented in a version of NuShellX~\cite{qichong2018shell}.

\end{itemize}

A key takeaway from this list is that there have been many attempts over the
years to create importance truncation schemes for the shell model. However, none
of them have become standard for carrying out large scale calculations - many
are published as a proof of concept and not taken further. Our goal is to go
beyond proof of concept and normalize the use of our truncation scheme. We are
encouraged by the simplicity of our approach which is not iterative and our
expectation that its efficiency will increase for $N>Z$ nuclei. A recent
paper~\cite{perez-obiol2023quantum} citing our work on proton neutron
entanglement entropy has shed additional light on this matter. The authors
of~\cite{perez-obiol2023quantum} demonstrated that proton and neutron orbitals
have the lowest entanglement entropy among all possible equipartitions of the
valence space.

\section{Weak entanglement limit}

Suppose we have a Hamiltonian $\h H$ acting on a bipartite space $\mathcal{H} =
\mathcal{A} \oplus \mathcal{B}$ such that
\begin{equation}\label{eq:hab}
    \hat H(\lambda) = \hat A + \hat B + \lambda \hat H^{(AB)},
\end{equation}
where $\h A: \mathcal{A} \to \mathcal{A}$ and $\h B: \mathcal{B} \to
\mathcal{B}$ are operators acting within each subspace only, and $\lambda \h
H^{(AB)}$ is an operator acting on both subspaces. We define the \textit{weak
entanglement limit} as the fact that as $\lambda \to 0$, the subspace
entanglement of eigenstates of $\hat H$ must also go to zero:
\begin{equation}
    \lim_{\lambda\to0} S_{AB}(\hat H(\lambda)) = 0.
\end{equation}
The great use of this fact is that if we identify a bipartite system with low
entanglement entropy, then we can use equation~\eqref{eq:hab} as a recipe for a
sort of perturbative expansion. This is what we have found is the case for the
proton-neutron bipartite representation of realistic nuclear
Hamiltonians~\cite{johnson2023protonneutron} (see Chapter~\ref{ch:entropy});
this does lead to an effective method for basis
reduction~\cite{gorton2018efficient}. Furthermore, recent
work~\cite{perez-obiol2023quantum} demonstrated that proton and neutron orbitals
have the lowest entanglement entropy among all equipartitions of the nuclear
valence space. 

In the rest of this chapter, I discuss the application of this weak entanglement
limit to the development and results of the proton and neutron approximate shell
model code (PANASh) that I have co-developed with Johnson.

\section{Proton and neutron approximate shell model}

I now explain how the weak entanglement limit is used with a proton-neutron
factorization to approximate exact shell model states.

The shell model Hamiltonian represents a system of interacting single-particle
harmonic oscillator states with a mean-field (one-body) and effective two-body
interaction:
\begin{align}\label{eq:hsingle}
    \h H = \sum_{i} \epsilon_i \h a^\dagger_i \h a_i
    + \frac{1}{4} \sum_{ijkl} V_{ijkl} \h a^\dagger_i \h a^\dagger_j \h a_k \h a_l.
\end{align}
The creation/destruction operators $\h a_i^\dagger$/$\h a_i$ create/destroy
particles in the valence space orbital $i$, which has harmonic oscillator labels
$n_i$, $l_i$, $j_i$. 

\begin{figure}[htb]
    \centering
    \includegraphics[width=0.45\textwidth]{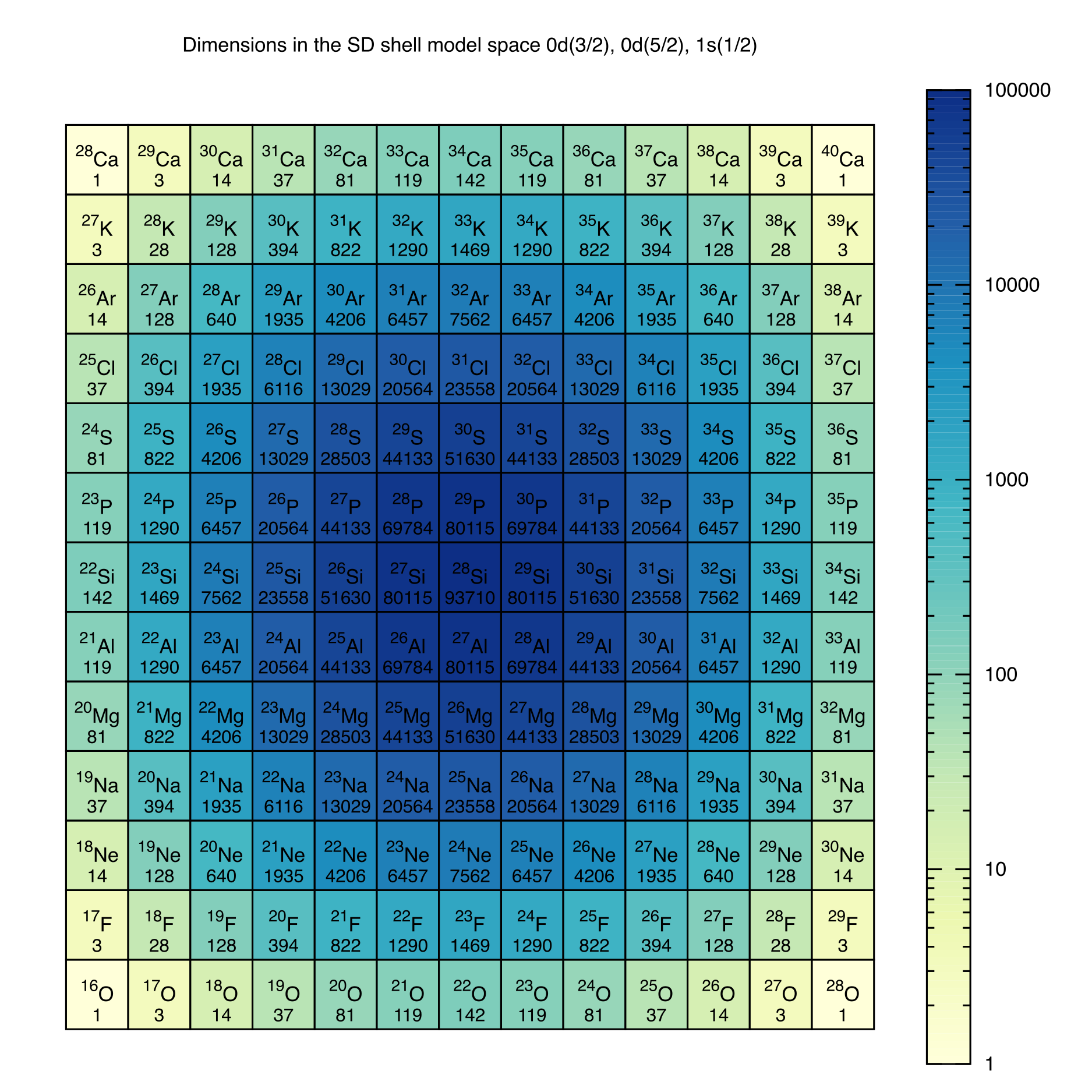}
    \includegraphics[width=0.45\textwidth]{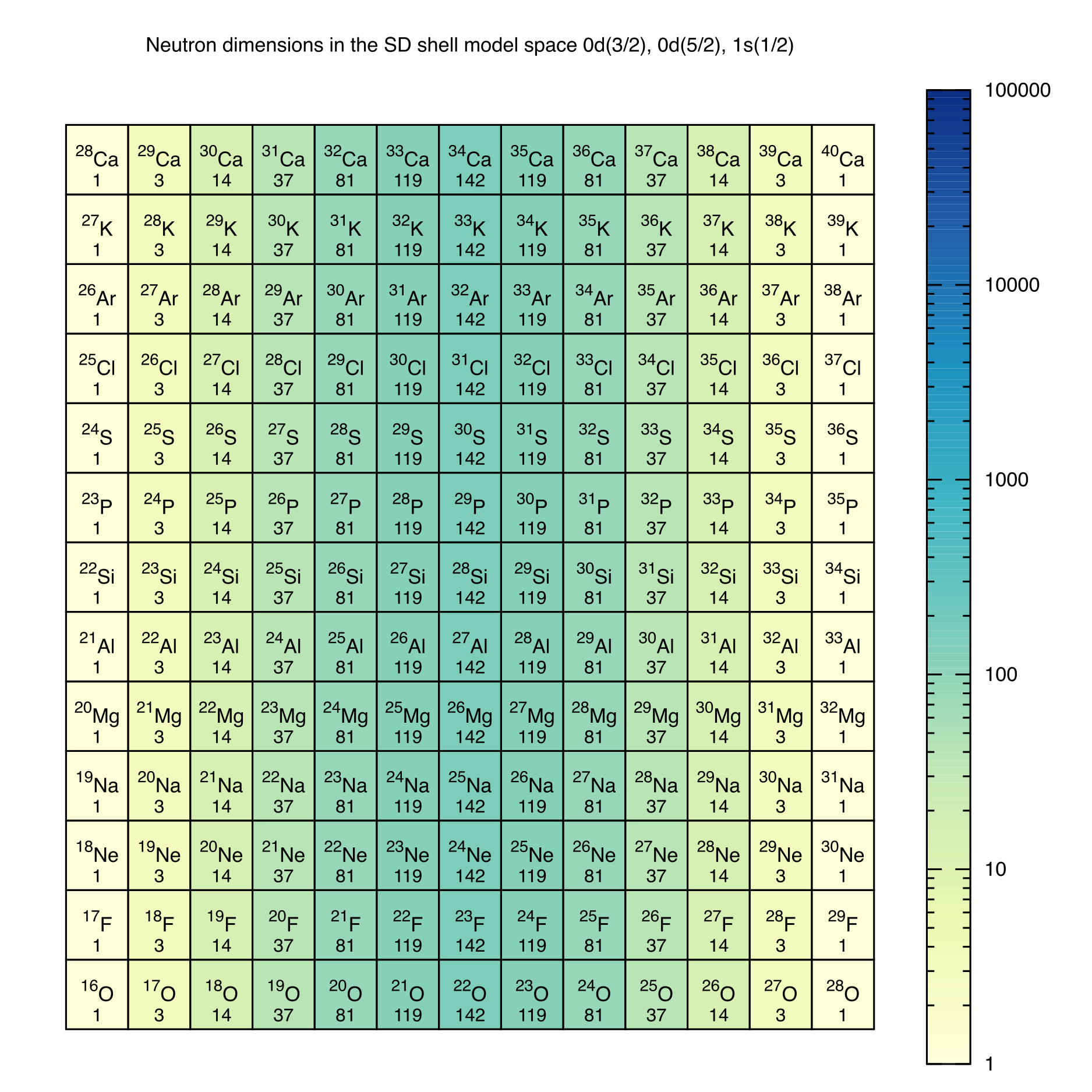}
    \caption[sd-shell M-scheme dimensions]{(Left:) Basis dimensions of the M-scheme, full configuration interaction model in the \textit{sd}-shell model space. (Right:) Basis dimensions of the neutron-only part of the Hamiltonian, $\dim(\h N)$, with the same single particle space.}
    \label{fig:weakdims}
\end{figure}

With two species of particles, protons and neutrons, we have the following
Hamiltonian:
\begin{align}\label{nucham}
    \h H = \h H^{(p)} + \h H^{(pp)} + \h H^{(n)} + \h H^{(nn)} + \h H^{(pn)},
\end{align}
where the superscript in parenthesis indicates the type of operator: $(p)$ is a
one-body proton operator, $(pp)$ is a two-body proton operator, equivalently for
neutrons $(n)$, $(nn)$, and finally there is the remaining proton-neutron
two-body interaction $(pn)$.  The proton-only and neutron-only operators,
\begin{align}
    \hat{{P}} &\equiv \h H^{(p)} + \h H^{(pp)}\\
    \hat{{N}} &\equiv \h H^{(n)} + \h H^{(nn)},
\end{align}
each have the form of~\eqref{eq:hsingle}. Furthermore, each is an operator
constrained to its own subspace: $\h P: \mathcal{P} \to \mathcal{P}$ and $\h N:
\mathcal{N} \to \mathcal{N}$. The direct-product of these two subspaces is the
bipartite proton-neutron space $\mathcal{H} = \mathcal{P} \otimes \mathcal{N}$,
which is where the total Hamiltonian acts:
\begin{equation}
    \h H = \h P + \h N + \h H^{(pn)}.
\end{equation}
Each subspace operator has its own eigenstates and eigenenergies:
\begin{align}\label{peig}
    \h P |p \rangle &= E_p |p\rangle \\
    \label{neig}
    \h N |n\rangle &= E_n |n\rangle.
\end{align}
The dimensions of these subspaces are orders of magnitude smaller than the full
space, and in general can be solved without any truncation. See
Figure~\ref{fig:weakdims} for an example of the \textit{sd}-space.  In the weak
entanglement limit, these subspace eigenstates approximate the optimal basis
factors $\ket{\tilde p_j}, \ket{\tilde n_j}$, i.e. eigenstates of the exact
reduced density matrix. This motivates a basis of products of these subspace
eigenstates:
\begin{align}\label{base}
    [|p\rangle \otimes  |n\rangle]_{J^\pi} = |pn; J^\pi\rangle.
\end{align}
We choose the J-scheme, rather than the usual M-scheme, so that any truncation
of this basis will produce wave functions with well-defined $J$. 

We can write the matrix elements of the Hamiltonian in this basis as
\begin{equation}\label{eq:panashham}
\begin{split}
    \bra{p_f n_f; J,\pi} \hat H \ket{ p_i n_i ; J,\pi}
    = \delta_{n_f n_i} E_p + \delta_{p_fp_i} E_n
     + \bra{p_f n_f; J,\pi} \hat H^{(pn)} \ket{ p_i n_i ; J,\pi},
\end{split}     
\end{equation}
where the matrix elements of $\hat H^{(pn)}$ are expressed in terms of one-body
density matrices computed from the $\ket{p}$ and $\ket{n}$ eigenstates. The
details for computing the proton-neutron matrix elements are given in
section~\ref{sec:hpnme}. By diagonalizing in a truncated basis set, we obtain
approximate solutions of the form:
\begin{align}\label{approxsol}
     |\tilde{\Psi}\rangle = \sum_{pn}^{m_n,m_p} \psi_{pn} |pn; J^\pi\rangle \approx |\Psi\rangle,
\end{align}
where $|\Psi\rangle$ is an exact eigenstate of $\hat H$.
Before truncation, $m_p = d_p\equiv \dim(\h P) $ and $m_n = d_n\equiv \dim(\h
N)$, with additional constraints for conservation laws, not shown.  Because the
only approximation we are performing is in leaving out certain basis states, our
ground state solutions follow a variational principle. Consider the true ground
state $|\Psi_0\rangle$ of $\hat H$ with energy $E_0 < E_i$ for all other
eigenpairs $E_i, |\Psi_i\rangle$. In a complete and normalized basis for any
other state $| \tilde \Psi_0 \rangle = \sum_i \psi_i|\Psi_i\rangle$:
\begin{equation}
    \langle \tilde \Psi_0 | \hat H | \tilde \Psi_0 \rangle = 
    \sum_{i} |\psi_{i}|^2 E_{i} \geq E_0 \sum_{i} |\psi_{i}|^2 \geq E_0.
\end{equation}
Meaning that leaving out basis factors can only increase the energy of the
approximate ground state. While such a rigorous statement cannot be made for the
excited states, the same result is found in practice: the first approximation of
$\langle \tilde \Psi | \hat H | \tilde \Psi \rangle$ always improves by adding
more terms. Some insight can be had by examining the expectation value of the
Hamiltonian for a truncated wave function in this basis:
\begin{equation}
    \langle \tilde \Psi | \hat H | \tilde \Psi \rangle = 
    \sum_{pn}^{m_n,m_p} |\psi_{pn}|^2 (E_p + E_n + E_{pn}),
\end{equation}
where $E_{pn}$ is the residual energy from the proton-neutron interaction given
by the last term in equation~\eqref{eq:panashham}. In general, the $E_n$ and
$E_p$ are all negative energy (bound) states and so $E_{p=1} < E_{p=2} < ... <
E_{p=m_p}$ by construction (and also for $E_{n=1,...,m_n}$). It follows that as
long as 
\begin{equation}
    |E_p + E_n| > |E_{pn}|,
\end{equation}
that is, as long as the residual energy $E_{pn}$ is a lesser contribution than
the subspace energies, the energy will decrease with each additional term, even
if $E_{pn}$ is positive (repulsive).  This is by no means guaranteed, but it is
approximately true under the weak entanglement limit. As the proton-neutron
entanglement entropy goes to zero, so too must the residual proton-neutron
interaction.

Our code for performing shell model calculations in this truncated basis of
proton and neutron states is called the Proton and Neutron Approximation (Sh)ell
model, or PANASh.

\subsection{Basis construction}

In this section I will explain in more detail how the basis for PANASh is
constructed. It will be shown that there are choices to be made about how
factors are combined to create the coupled basis. I also discuss different
choices for basis construction.

The PANASh basis is a set of coupled proton and neutron wave functions:
\begin{align}
    \{ \ket{i} \} 
    = \{ [|p\rangle \otimes |n\rangle]_{J^\pi} \}
    = \{|pn; J^\pi\rangle\},
\end{align}
where the proton $\ket{p}$ and neutron $\ket{n}$ states, called the subspace
factors, are each a complete set of orthonormal many-body states. In particular,
$\{\ket{p}\}$ and $\{\ket{n}\}$ are sets of eigenvectors of Hamiltonian
operators. 

The first step in basis construction is to generate the basis factors.  Given
the proton-neutron decomposition of the Hamiltonian as
\begin{equation}
    \h H = \h P + \h N + \h H^{(pn)},
\end{equation}
we first diagonalize $\h P$ and $\h N$ to obtain its eigenpairs:
\begin{align}
    \h P |p \rangle &= E_p |p\rangle \\
    \h N |n\rangle &= E_n |n\rangle.
\end{align}
We use {\tt BIGSTICK}~\cite{johnson2018bigstick} for this, although any shell
model code with agreeable output formats could be used. Each of these states has
wave function coefficients in the basis $\ket{\Phi_i}$ used by the generating
shell model code:
\begin{equation}\label{eq:factorlabels}
    \ket{p} = \sum_i \psi_i^{(p)} \ket{\Phi_i}.
\end{equation}
In the construction of the PANASh basis we do not use these wave function
coefficients. In fact, we never use the $\psi_i^{(p)}$ directly. (To compute
matrix elements in the coupled basis, we require only the one-body density
matrices derived from $\psi_i^{(p)}$. This is discussed in section
\ref{sec:residual}.) The basis is constructed using only information about the
quantum numbers of each basis factor, and assuming that the factors are
orthonormal. {\tt BIGSTICK} produces eigenstates with well defined total angular
momentum $J$, parity $\pi$, angular momentum projection $M=J_z$, energy $E_p$.
We may label each state as:
\begin{equation}\label{eq:protonfactor}
    \ket{p} = \ket{p: E_p, j_p, m_p, \pi_p}
\end{equation}
However, we do not use the $m_p$ quantum numbers of the factors.

Given two basis factors,
\begin{align}
    \ket{p} &= \ket{j_p, \pi_p} \\
    \ket{n} &= \ket{j_n, \pi_n},
\end{align}
a number of basis states can be constructed. The parity of the coupled state is
fixed: $\pi = \pi_p \pi_n$, and the angular momentum couple in the usual way:
$|J_p-J_n| \leq J \leq J_p +J_n$. We can therefore generate a set of coupled
states for each pair:
\begin{equation}
\begin{split}
    || j_p-j_n|,   &\pi_p \pi_n \rangle , \\
    | |j_p-j_n|+1, &\pi_p \pi_n \rangle,\\
    ... &\\
    | j_p+j_n-1, &\pi_p \pi_n\rangle,\\
    | j_p+j_n,   &\pi_p \pi_n\rangle.
\end{split}
\end{equation}

The Hamiltonian conserves both parity and total angular momentum $J^\pi$, and
our basis states have definite $J^\pi$. This will make the Hamiltonian matrix
block-diagonal. Each block can be diagonalized independently. We therefore can
construct a separate basis for each $J^\pi$ corresponding to each block of the
Hamiltonian:
\begin{equation}
    \{ \ket{i} = \ket{pn; J^\pi} \}_{J^\pi}.
\end{equation}

\subsubsection{Algorithms for combining $m_p$, $m_n$ factors}\label{sec: choice}

Given a set of $m_p$ states $\ket{p}$ and $m_n$ states $\ket{n}$, basis
construction proceeds by looping over all $m_pm_n$ combinations of the basis
factors and selecting the pairs which meet the requirements of each $J^\pi$
basis, plus any other constraints one might like to apply. The maximum basis $J$
value is twice the largest $J$ of the basis factor states. To improve data
locality when accessing vector coupling coefficients, the basis factors are
first ordered by their quantum numbers: all factors with the same $J_x, \pi_x$
are grouped together. So in actuality, first the set of unique quantum numbers
are iterated, then all factors within that group are iterated.

\begin{figure}[ht]
    \centering
    \includegraphics[width=0.8\textwidth]{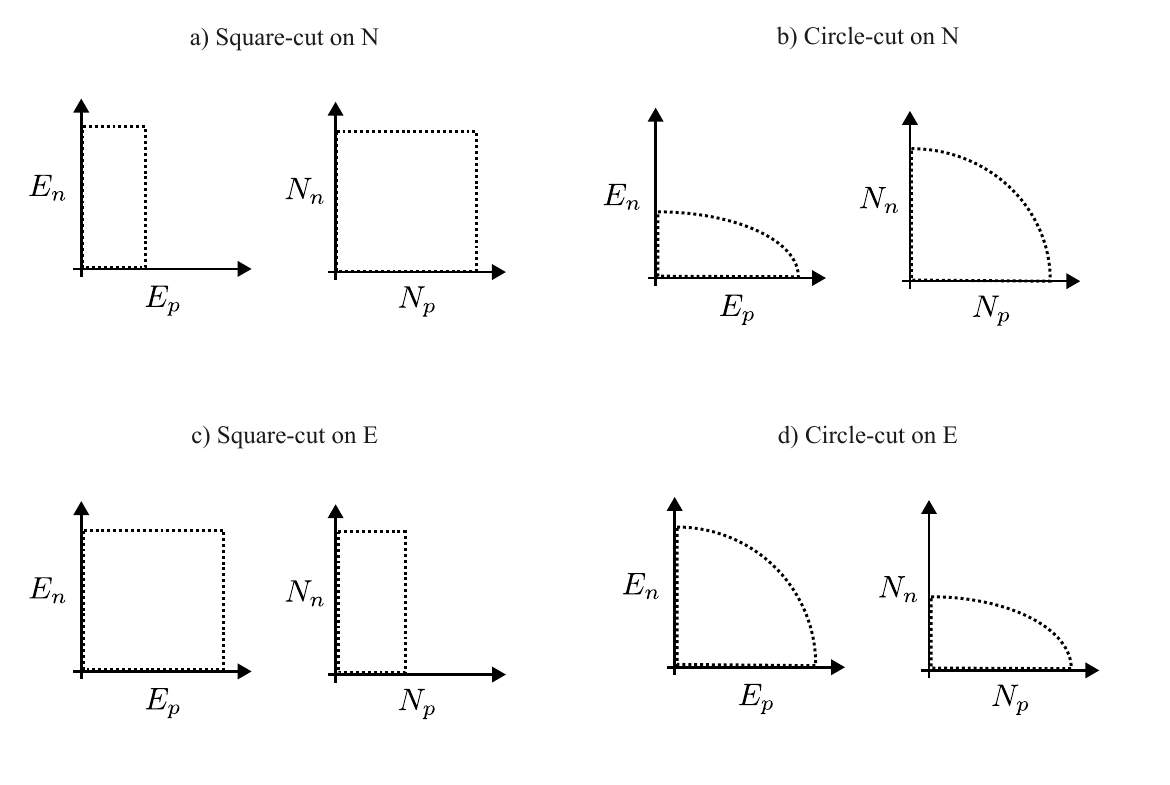}
    \caption[PANASh basis cuts]{Four basic ways to truncate the many-body basis on the selection of proton and neutron factors. See text for discussion. Similar diagrams are found in~\cite{kruse2013no}.}
    \label{fig:basiscuts}
\end{figure}

Each factor $|p\rangle$ has four essential labels: its eigenstate index $p$,
energy $E_p$, angular momentum $j_p$, and parity $\pi_p$. If we keep $m_p$
$|p\rangle$ factors and $m_n$ $|n\rangle$ factors, and consider only
combinations consistent with the conservation of angular momentum and parity, we
are still left with a choice of which combinations to keep, and which to
discard.  We can visualize this choice with the help of the diagrams in
Figure~\ref{fig:basiscuts} which depicts four basic ways to select the proton
and neutron factors to be used in the basis. Each horizontal axis indicates
increasing either the cutoff in the maximum number $N_p$ or energy $E_p$ of
proton factors used to construct the basis. The vertical axis indicates the same
but for neutron factors. In each case, the area inside the dotted line indicates
the combinations selected. Generally speaking, the number of states $N_p$
available increases exponentially with the excitation energy $E_p$. Therefore,
an area in $N$-space is transformed to a different area in $E$-space with the
same number of factors.

We considered only two of the algorithms from Figure~\ref{fig:basiscuts}:
\begin{enumerate}
    \item[a)] \textit{Square-cut on N}: Take a fixed number of factors
      of each type and take every combination consistent with the conservation
      of angular momentum and parity. In cases with unequal dimension, we actually take a fixed fraction of factors from each subspace.
    \item[d)] \textit{Circle-cut on E}: Take all factors with $E^{(x)} <
      \epsilon$ and construct every combination consistent with $E_p^2 +
      E_n^2 < E_{\text{cut}}^2$, and angular momentum and parity.
\end{enumerate}
The first of these is the simplest conceivable truncation scheme. The second is
inspired by perturbation theory; since the terms closest to the energy of the
ground state are expected to have the largest contribution, one may hypothesise
that those terms outside some circle of energy radius $E_\text{cut}$ are
significantly less important and can be dropped.

\begin{figure}
    \centering
    \includegraphics[width=0.495\textwidth]{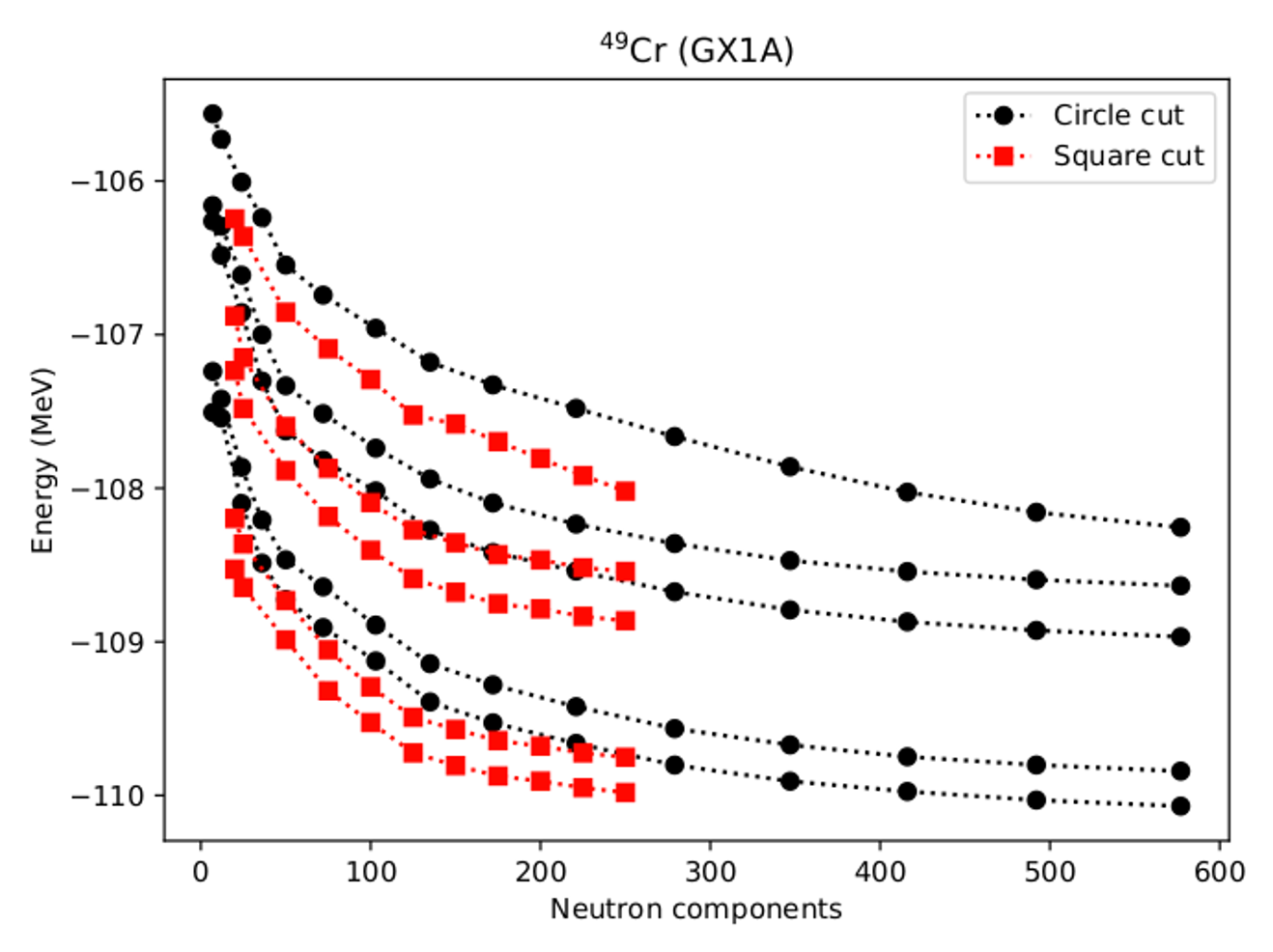}
    \includegraphics[width=0.495\textwidth]{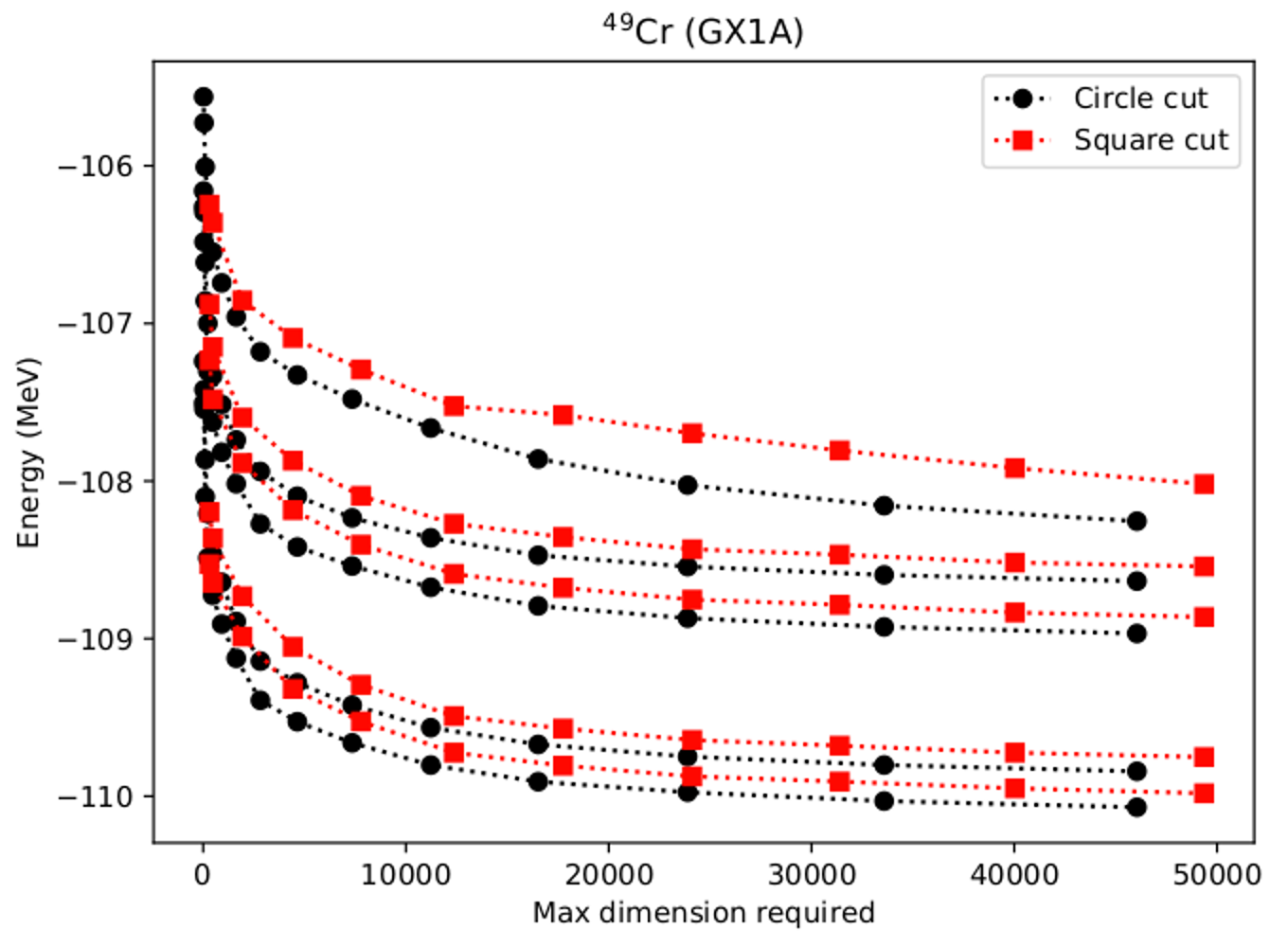}
    \caption[Circle cut versus square cut basis construction]{I compare two methods of constructing the coupled basis: fixed
    maximum excitation energy (circle cut) and fixed number of factors (square cut).
  Eigenvalues of the first five levels in $^{49}$Cr as a function of (left)
number of neutron factors used to construct the basis and (right) the dimension
of the resulting eigenvalue problem. If factor generation is the limiting
factor, then square-cut construction is most efficient. If diagonalizing in the
truncated basis is the limiting factor, then circle-cut construction is more
efficient.}
    \label{fig: cut}
\end{figure}

We compared the two schemes on two different metrics: Convergence of low-lying
spectra as a function of (a) the number of basis factors, or (b) the dimension
of the truncated basis. We found that the square-cut on factor number method
optimizes metric (a), while the circle-cut on factor energy optimizes metric
(b).  An example with $^{49}$Cr in the pf space is shown in Fig. \ref{fig: cut}.
In this case, $d_p = 565$ and $d_n = 1651$. In the square-cut calculations, the
same number of proton and neutron factors are used. 

Which method one chooses thus depends on whether most of the computational cost
comes from generating the factor wave functions, or from diagonalizing the
Hamiltonian in the truncated basis. While the dimension of the coupled basis $D$
is proportional to the product of $m_p$ and $m_n$, we often only require a small
number of solutions $N_{sol}$. Considering only the cost of a power-iteration
type algorithm, the minimum cost scaling for obtaining $N_{sol}$ solutions in
the truncated space is $S \equiv N_{sol}(m_pm_n)^2$. On the other hand,
obtaining the $m_p$ and $m_n$ factors has a minimum cost scaling $F\equiv
m_pd_p^2+m_nd_n^2$.  Let's assume that $m_n \sim m_p$ and suppose $m_n^2 \sim
d_n$. In this case, $S\sim N_{sol}d_n^2$ and $F\sim d_n^{2.5}$. For large $d_n$,
the cost of factor generation increases faster. 

Taking a more concrete example, let $m_n = d_n/10$ and $N_{sol} = 10^2$. Then,
$F_{10\%} = d_n^3/10$ and $S_{10\%} = 10^2 (d_n/10)^4 = d_n^4/10^2$.

In conclusion, in most applications where a significant truncation is required
(for very large dimensional problems), the cost of generating the basis factors
is greater than the cost of diagonalization in the truncated basis. Therefore,
the square-cut basis construction method is preferred, since it maximizes the
convergence per total compute cost.

\section{Residual Hamiltonian matrix elements}\label{sec:hpnme}

In this section I derive the main results required to implement the weak
entanglement approximation as a reduced-basis method: the residual
proton-neutron Hamiltonian matrix elements.

\subsection{Two-body operators}

It is useful to define the two-body creation operator with fixed angular
momentum \cite{ring2004nuclear}:
\begin{equation}
    \hat{A}_{ab;KM}^\dagger \equiv [c_a^\dagger \otimes c_b ^\dagger]_{KM}
\end{equation}
Here, the angular momentum $K$ and the azimuthal or magnetic quantum number
$M=K_z$ are needed for the coupling of the two one-body creation operators, via
Clebsch-Gordan coefficients \cite{edmonds1957angular}:
\begin{equation}
    [c_a^\dagger \otimes c_b ^\dagger]_{KM} = 
        \sum_{m_am_b} (j_am_a, j_bm_b|KM)\hat{c}^\dagger_{j_am_a}
        \hat{c}^\dagger_{j_bm_b}.
\end{equation}
The two-body creation and annihilation operator with fixed $K$ and $M$ are thus,
respectively:
\begin{equation}\begin{split}\label{pairs}
    & A^\dagger_{ab;KM} 
    = \sum_{m_am_b} (j_a m_a, j_b m_b | KM )  
    c^\dagger_{j_am_a}
    c^\dagger_{j_bm_b},  \\
    & A_{cd;KM} = -[c_c\otimes c_d]_{KM} =\sum_{m_cm_d} (j_c m_c, j_d m_d | KM )  c_{j_dm_d}c_{j_cm_c}.
\end{split}\end{equation}
These will be used later in the derivation of the proton-neutron interaction
matrix elements.  With these definitions, two-body states with proper
normalization are \cite{brussard1977shellmodel}
\begin{equation}
    \ket{ab; KM} \equiv \frac{1}{\sqrt{1+\delta_{ab}}}
       \hat{A}^\dagger_{KM}(ab)\ket{0}.
\end{equation}
The two-body (pn) part of the Hamiltonian is thus expressed as
\begin{equation}\begin{split}\label{eqn: hpn}
    \hat{H}^{(pn)} 
    = \sum_{abcd} V_{abcd} {\pi}^\dagger_a{\nu}^\dagger_b \hat{\pi}_c\hat{\nu}_d 
    = \sum_{abcd}\zeta_{ab}\zeta_{cd}
    \sum_{KM}V_{abcd;KM}{A}^\dagger_{ab;KM}{A}_{cd;KM},
\end{split}\end{equation}
where $\zeta_{ab}\equiv\sqrt{(1+\delta_{ab})}$ and $a, c$ correspond to protons orbits and $b, d$ correspond to neutron orbits.

\subsection{Residual proton-neutron operator}\label{sec:residual}

To diagonalize the nuclear Hamiltonian $\h H = \h P + \h N + \h H^{(pn)}$ in the
basis \eqref{base}, we seek an explicit form in terms of proton and neutron
one-body density matrices since these are a byproduct of the diagonalization of
the subspace Hamiltonians \eqref{peig}.

The $\h P$ and $\h N$ operators will naturally be diagonal in our basis. The
diagonal terms are $E^{(p)}$ and $E^{(n)}$. All that remains is to find the
matrix elements of $\h H^{(pn)}$ in terms of the original FCI single particle
basis and matrix elements.

To calculate the matrix elements of $H^{(pn)}$, we refactor equation (\ref{eqn: hpn})
into one-body density-like operators whose matrix elements can be computed from the density 
matrices found from solving the single-species terms
of the full Hamiltonian. Equation (\ref{eqn: hpn}) is written
as a product of pair creation and annihilation operators. These can be reordered
into one-body density operators. Doing so will introduce a nontrivial phase and
a number of identities involving vector coupling coefficients will be applied.

We start with the general proton-neutron Hamiltonian in terms of two-body
interaction matrix elements:
\begin{align}
    \hat{H}^{(pn)} 
    = \sum_{abcd; K} V_{abcd;K}^{(pn)} 
        \sum_{M} {A}^\dagger_{ab;KM}{A}_{cd;KM}\notag\\
    = \sum_{abcd; K} V_{abcd;K}^{(pn)} 
        \sum_{M} 
        \sum_{m_am_b} (j_a m_a, j_b m_b | KM )  
        c^\dagger_{j_am_a}
        c^\dagger_{j_bm_b} 
        \sum_{m_cm_d} 
        (j_c m_c, j_d m_d | KM )  
        c_{j_dm_d}c_{j_cm_c},
\end{align}
where $M' = m_a-m_c=-(m_b-m_d)$. We want to write this in terms of the the
generalized one-body density operators:
\begin{align}
    \hat \rho_{a\tilde{c}; K'\mu}^{(p)} \equiv \sum_{m_a m_c} (j_a m_a, j_c -m_c | K'\mu) 
    \pi^\dagger_{j_am_a} \tilde{\pi}_{j_c-m_c},\\
    \hat \rho_{b\tilde{d}; K'\mu}^{(n)} \equiv \sum_{m_b m_d} (j_b m_b, j_d -m_d | K'\mu) 
    \nu^\dagger_{j_bm_b} \tilde{\nu}_{j_d-m_d}.
\end{align}
The two-body operators will need to be re-ordered and the coupling coefficients
re-written.  Using fermion relations:
\begin{equation}\begin{split}\label{usecom}
\pi^\dagger_{j_am_a}\nu^\dagger_{j_bm_b}
\nu_{j_dm_d}\pi_{j_cm_c} &= 
        \pi^\dagger_{j_am_a}\nu^\dagger_{j_bm_b}
        (\delta_{j_cm_c,j_dm_d} - \pi_{j_cm_c}\nu_{j_dm_d})\\
        &= -\pi^\dagger_{j_am_a}\nu^\dagger_{j_bm_b}\pi_{j_cm_c}\nu_{j_dm_d} \text{ (drop charge-changing term)} \\
        &= -\pi^\dagger_{j_am_a} 
        (\delta_{j_bm_b,j_dm_d}- \pi_{j_cm_c}\nu^\dagger_{j_bm_b})
        \nu_{j_dm_d}\\
        &= \pi^\dagger_{j_am_a}\pi_{j_cm_c}
        \nu^\dagger_{j_bm_b} \pi_{j_dm_d}, \text{ (drop charge-changing term)}
\end{split}\end{equation}
and time-reversal relations (cf.~\cite{brussard1977shellmodel}, eq. (14.56a)),
\begin{align}
    \pi_{j_cm_c} &= (-1)^{j_c-m_c}\tilde \pi_{j_c-m_c},\\
    \nu_{j_dm_d} &= (-1)^{j_d-m_d}\tilde \nu_{j_d-m_d},
\end{align}
we can then write the two-body operators as:
\begin{align}\label{a2bi}
   \sum_M  A^\dagger_{ab;KM}\ A_{cd;KM}
    = \sum_M  \sum_{m_am_bm_cm_d} 
    (j_am_a,j_bm_b|KM)(j_cm_c,j_dm_d|KM) \notag\\
    (-1)^{j_c-m_c}
    (-1)^{j_d-m_d}
    \pi^\dagger_{j_am_a}\tilde\pi_{j_c-m_c}
    \nu^\dagger_{j_bm_b}\tilde\nu_{j_d-m_d}.
\end{align}
To write this in the form of the density operators, a few coupling coefficient
transformations are required. I will start from the identity
(cf.~\cite{brussard1977shellmodel} eq. (A.1.b13)):
\begin{align}
    \sum_M(j_a m_a, j_c -m_c | KM )(j_d m_d, j_b -m_b | KM ) 
    (-1)^{j_c-m_c}(-1)^{j_b-m_b}= \notag\\
    (-1)^{j_a+j_b+j_c+j_d}(2K+1)\sum_{K'M'}
    \begin{Bmatrix}
        j_a & j_b & K'\\
        j_d & j_c & K
    \end{Bmatrix}
    (j_b m_b j_a m_a | K' M')
    (j_cm_c j_dm_d | K' M').
\end{align}
First, I relabel the states $\ket{j_c -m_c}\to\ket{j_bm_b}$ and
$\ket{j_b-m_b}\to\ket{j_cm_c}$ to bring the left-hand side (LHS) of the above
closer to our original expression.
\begin{align}
    \sum_M(j_a m_a, j_b m_b | KM )(j_d m_d, j_c m_c | KM ) 
    (-1)^{j_b+m_b}(-1)^{j_c+m_c}= \notag\\
    (-1)^{j_a+j_c+j_b+j_d}(2K+1)\sum_{K'M'}
    \begin{Bmatrix}
        j_a & j_c & K'\\
        j_d & j_b & K
    \end{Bmatrix}
    (j_c -m_c j_a m_a | K' M')
    (j_b-m_b j_dm_d | K' M').
\end{align}
Second, I use the symmetry relations $(j_d m_d, j_c m_c | KM
)=(-1)^{-j_d-j_c+K}(j_c m_c, j_d m_d | KM )$ and $(j_c-m_c j_am_a|K'M') =
(-1)^{j_c+j_a-K'}(j_am_aj_c-m_c|K'M')$: 
\begin{align}
    \sum_M(j_a m_a, j_b m_b | KM )(j_c m_c, j_d m_d | KM ) 
    (-1)^{j_d+j_c-K}(-1)^{j_b+m_b}(-1)^{j_c+m_c}= \notag\\
    (-1)^{j_a+j_c+j_b+j_d}(2K+1)\sum_{K'M'}
    \begin{Bmatrix}
        j_a & j_c & K'\\
        j_d & j_b & K
    \end{Bmatrix}\notag\\
    \times(-1)^{j_c+j_a-K'}(j_am_aj_c-m_c|K'M')
    (j_b-m_b j_dm_d | K' M').
\end{align}
Third, I use the symmetry $(j_b-m_b j_dm_d | K'
M')=(-1)^{j_b+j_d-K'}(j_bm_bj_d-m_d|K'-M')$ and the interchange of rows in two
columns of the six-J symbol:
\begin{align}
    \sum_M(j_a m_a, j_b m_b | KM )(j_c m_c, j_d m_d | KM ) 
    (-1)^{j_d+j_c-K}(-1)^{j_b+m_b}(-1)^{j_c+m_c}= \notag\\
    (-1)^{j_a+j_c+j_b+j_d}(2K+1)\sum_{K'M'}
    \begin{Bmatrix}
        j_a & j_b & K\\
        j_d & j_c & K'
    \end{Bmatrix}\notag\\
    \times(-1)^{j_c+j_a-K'}(j_am_aj_c-m_c|K'M')
    (-1)^{j_b+j_d-K'}(j_bm_bj_d-m_d|K'-M').
\end{align}
Finally, rearranging, cancelling certain phases and using properties such as
$(-1)^{2n}=1$ and $(-1)^n=(-1)^{-n}$ for integer $n$,
\begin{align}
    \sum_M(j_a m_a, j_b m_b | KM )(j_c m_c, j_d m_d | KM ) 
    = (2K+1)\sum_{K'M'}(-1)^{K+j_b-j_d+m_b+m_c} \notag\\
    \times 
    \begin{Bmatrix}
        j_a & j_b & K\\
        j_d & j_c & K'
    \end{Bmatrix}
    (j_am_aj_c-m_c|K'M')
    (j_bm_bj_d-m_d|K'-M').
\end{align}
With this identity, the definitions of the density operators, and $-M' =
m_b-m_d$ (and again $(-1)^n = (-1)^{-n}$ for integer $n$) we can write
\eqref{a2bi} as:
\begin{align}\label{derivation}
   \sum_M  A^\dagger_{ab;KM}\ A_{cd;KM} =
    \sum_{K'M'}
    (-1)^{K+j_b+j_c-M'} 
    \begin{Bmatrix}
        j_a & j_b & K\\
        j_d & j_c & K'
    \end{Bmatrix}
    \hat \rho_{a\tilde{c}; K'M'}^{(p)}
    \hat \rho_{b\tilde{d}; K'-M'}^{(n)}
\end{align}
The one-body density operators are proper spherical tensors, and we can
recognize through some rearrangement that the above expression contains a scalar
product of two such tensors~\cite{edmonds1957angular}:
\begin{align}
    \rho_{ac;K'}^{(p)} \cdot \rho_{bd;K'}^{(n)} = 
	&= \sum_{M'} (-1)^{-M'} 
        \rho_{a\tilde{c};K'M'}^{(p)}
        \rho_{b\tilde{d};K'-M'}^{(n)}.
\end{align}
The (pn) Hamiltonian can thus be written:
\begin{equation}
H^{(pn)} = \sum_{abcd}\sum_K (-1)^{K+j_b+j_c}(2K+1) V_{ab,cd;K}^{(pn)}
\sum_{K'}
\begin{Bmatrix} 
j_a & j_b & K \\ 
j_d & j_c & K' 
\end{Bmatrix}
\rho_{a\tilde cK'}\cdot \rho_{b\tilde d K'}.
\end{equation}
This representation can be further simplified if we define recoupled two-body
interaction matrix elements (note the order of the indices):
\begin{equation} \label{eqn: wmat}
    W_{acbd;K'} \equiv \sum_K (-1)^{K+j_b+j_c}(2K+1)
    \begin{Bmatrix} 
    j_a & j_b & K \\ 
    j_d & j_c & K' 
    \end{Bmatrix}
    V_{abcd;K}^{(pn)}.
\end{equation}
In terms of these new matrix elements, the final expression for the
proton-neutron residual matrix elements are:
\begin{equation}\label{hpn}
    \hat H^{(pn)} =
    \sum_{abcd}\sum_{K'}
    W_{acbd;K'}
    \hat{\rho}_{a\tilde c; K'}^{(p)} 
    \cdot 
    \hat{\rho}_{b\tilde d; K'}^{(n)}.
\end{equation}

\subsection{Residual proton neutron interaction matrix elements}

The expression \eqref{hpn} reveals that the (pn) part of the interaction is the
scalar-product of two independent operators: $\hat{\rho}^{(p)}_{ac;K} \cdot
\hat{\rho}^{(n)}_{bd;K}$.  Standard vector-coupling relations tell us that
matrix elements of this operator in a $j$-$j$-coupled basis can be expressed as
products of matrix elements in the uncoupled basis:
\begin{equation}
\begin{split}
    &\langle f | \hat{\rho}^{(p)}_{ac;K} \cdot \hat{\rho}^{(n)}_{bd;K} | i \rangle  = 
    (-1)^{j_{pi}+j_{nf}+J} 
     \begin{Bmatrix}
    J & j_{nf} & j_{pf} \\
    K & j_{pi} & j_{ni} 
    \end{Bmatrix}
    \langle {p_f} || \hat{\rho}^{(p)}_{ac;K} || p_i \rangle 
    \langle {n_f} || \hat{\rho}^{(n)}_{bd;K} || n_i \rangle,
\end{split}
\end{equation}
where $| i \rangle = | p_in_i;J\pi \rangle$ and $(J\pi)_i=(J\pi)_f=J\pi$.
Finally, the pn matrix elements are:
\begin{equation}\label{eq:hpnme}
\begin{split}
    \langle f | \h H^{(pn)}_J | i \rangle  
    &=(-1)^{j_{pi}+j_{nf}+J} 
     \sum_{K} 
     \begin{Bmatrix}
    J & j_{nf} & j_{pf} \\
    K & j_{pi} & j_{ni} 
    \end{Bmatrix} 
    \sum_{bd}
    (2K+1)
     \sum_{ac} 
    \rho^{p_fp_i}_{ac;K} W^{(pn)}_{ac,bd;K} \rho^{n_fn_i}_{bd;K}.
\end{split}
\end{equation}

\section{Spectral calculations}\label{sec: benchmark}

First, we show how the low-lying spectra obtained from the weak entanglement
factorization compare to the un-truncated, full configuration-interaction (FCI)
calculations.  Given specifications from the phenomenological interactions used,
we can also compute the total binding energies of the states.  We compare the
most-bound levels for four benchmark nuclei. In each case, multiple calculations
are performed. Each uses an increasing fraction of the proton and neutron
subspace factors and therefore an increasing computational cost which scales
like the cube of the model space dimension.  All calculations were performed
with the square-cut algorithm, using all allowed combinations of the $(m_p,
m_n)$ basis factors.

We perform calculations in two model spaces. The first is the $0f_{7/2},
1p_{3/2}, 0f_{5/2}, 1p_{1/2}$ space with the GX1A
interaction~\cite{honma2004new}, and the second is the $0f_{5/2}, 1p_{3/2},
1p_{1/2}, 0g_{9/2}$ space with the JUN45 interaction~\cite{honma2009new}. The
nuclei modeling in each space and their dimensions are shown in
Table~\ref{tab:panashcalcs}.
\begin{table}[htb]
    \centering
    \caption[PANASh benchmark calculations]{PANASh benchmark calculations and their: interaction used (Int.), $M$-scheme FCI dimension in millions (Mdim), number of protons ($Z$), number of valence protons ($Z_\text{val.}$), proton subspace $M$-scheme dimension (Zdim), (the equivalent for neutrons), and properties for which the nucleus was selected as a benchmark.}
    \label{tab:panashcalcs}
    \begin{tabular}{c c r l r l r l}
    \hline
        Nucleus   & Int. & Mdim. $10^6$ & $Z(Z_\text{val.})$ & Zdim. & $N(N_\text{val.})$ & Ndim. & Properties \\
    \hline
        $^{78}$Ge & JUN45 & 3.7 & 32(4)& 701    & 46(18) & 701    & even-even, deformed \\
        $^{70}$As & JUN45 & 760 & 33(5)& 2,293  & 37(9)  & 36,998 & odd-odd, deformed \\
        $^{60}$Ni & GX1A  & 1090 &28(8)& 12,022 & 32(12) & 12,022 & even-even, spherical \\
        $^{79}$Rb & JUN45 & 8600 &37(9)& 36,998 & 42(14) & 24,426 & odd-A, spherical \\
    \end{tabular}
\end{table}
These nuclei were selected to span a large range of $M$-scheme model space
dimensions (from $10^6$ to $10^9$), as well as breath of properties which affect
the difficulty of capturing the many-body physics. Even-even nuclei tend to be
simpler than odd-A ($^{79}$Rb) or odd-odd ($^{70}$As) nuclei, since the unpaired
nucleon in the latter two cases lead to stronger mixing of the proton and
neutron subspaces. We also have two even-even cases: one more spherical
($^{60}$Ni) which is expected to exhibit vibrational spectra, and one more
deformed ($^{78}$Ge) which is expected to exhibit rotational spectra. (In a very
simplistic liquid drop model, spherical nuclei can be thought of as perfect
Harmonic oscillators yielding bands of equally spaced levels with
$E=n\hbar\omega$, while deformed nuclei are like symmetric rotors with spacing
as $E=\hbar^2J(J+1)/2I_0$; for reference see Ring and
Schuck~\cite{ring2004nuclear}, Fig. 1.12). The theoretical deformation of these
nuclei can be estimated from beyond mean-field calculations tabulated in a
database described in~\cite{hilaire2008amedee}.

The binding energies are calculated using the formula:
\begin{equation}
    BE(Z,N) = E_{\mathrm{val}} + E_{\mathrm{core}} + E_C(Z,N),
\end{equation}
where $E_{\mathrm{val}}$ is the binding energy amongst the valence particles,
determined by the eigenenergies of the model space Hamiltonian.
$E_{\mathrm{core}}$ is the binding energy of the core nucleons, taken to be the
experimental binding energy of the core nucleus. Finally, $E_C(Z,N)$ takes into
account the binding energy correction due to the Coulomb interaction. For
interaction JUN45 we use the empirical formula \cite{honma2009new,
cole1999predicted},
\begin{equation}
    E_C(Z_v,N_v) = \epsilon_C Z_v 
    + \frac{1}{2}V_C Z_v(Z_v-1)
    + \frac{1}{2}b_C Z_v + \Delta_{np} Z_vN_v,
\end{equation}
where $Z_v$ and $N_v$ are the number of valence protons and neutrons, and
$\epsilon_C=9504$, $V_C=228$, $b_C=30$, and $\Delta_{np}=-36$ are parameters in
keV taken from \cite{cole1999predicted}, as in \cite{honma2009new}.  The Coulomb
term for the GX1A interaction is calculated using the formula and parameters
from \cite{honma2004new}.

Since PANASh uses a $J$-scheme basis, each $J^\pi$ block of the Hamiltonian can
be solved independently with a much smaller basis, typically an order of
magnitude or more smaller than the equivalent $M$-scheme basis The $J$-scheme
matrix elements have a much higher cost per element, however, and the {\tt
BIGSTICK} code is far more efficient for a fixed basis-size. For this reason we
use {\tt BIGSTICK} to compute the FCI results for the un-truncated basis where
the advantages of the weak-entanglement approximation are lost.

\begin{figure}[htb]
    \centering
    \includegraphics[width=.9\textwidth]{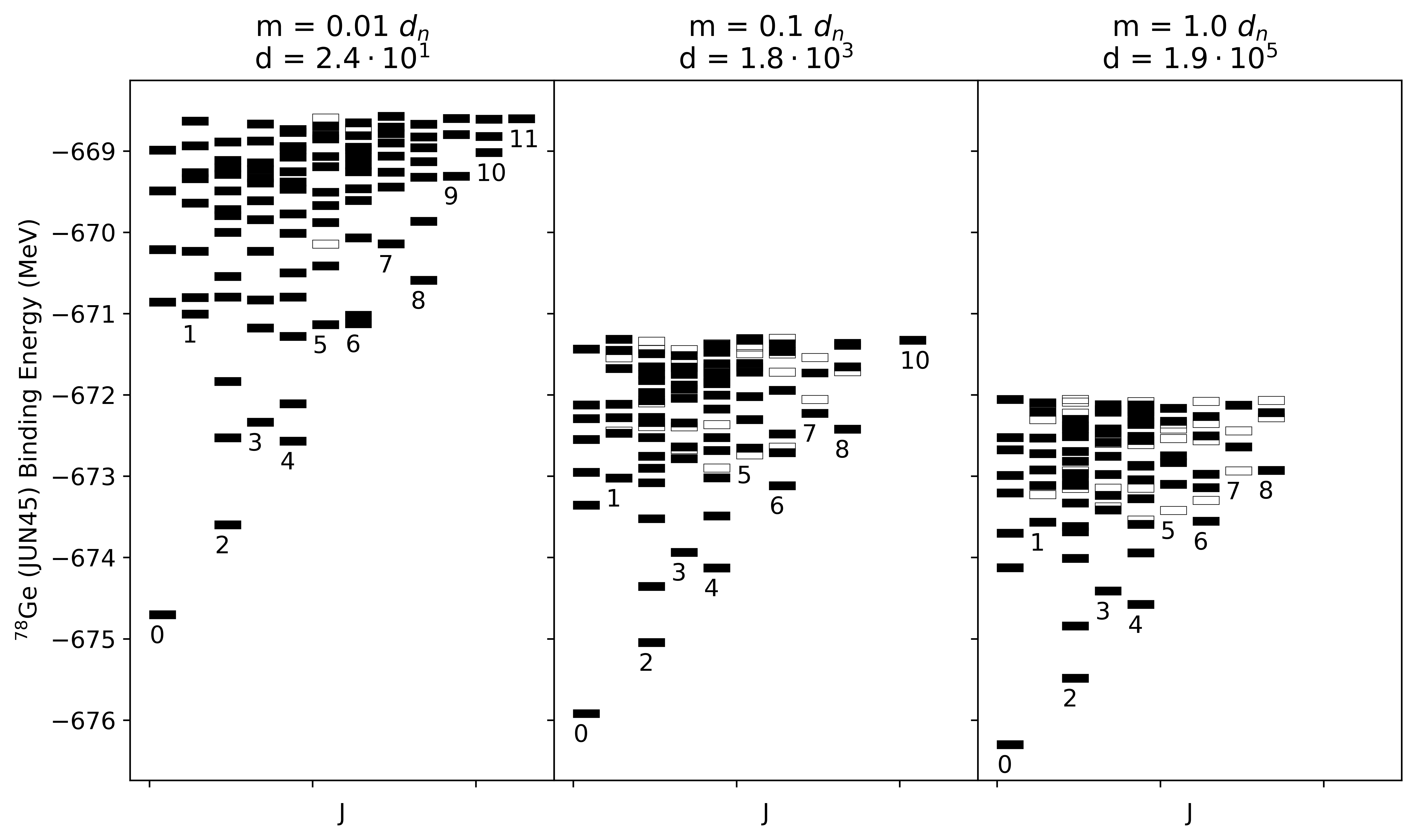}
    \caption[$^{78}$Ge binding energy]{Binding energies of 100 levels of $^{78}$Ge computed with the weak
    entanglement factorization approximation. Each panel has two labels: the
  number of components used as a fraction of the neutron subspace dimension, and
the largest basis dimension required (across all spins). Each stack of bars is a
set of levels with a given total angular momentum $J$; full bars are positive
parity and empty bars are negative parity. All calculations are done with the
square-cut basis method.} \label{fig: ge}
\end{figure}

The results for $^{78}$Ge, an even-even deformed nucleus, are shown in
Figure~\ref{fig: ge}. 
In each panel the PANASh basis is constructed with $m$ proton and neutron
factors with as an increasing fraction of the available subspace factors
$d_n=d_p=701$ (see also Table~\ref{tab:panashcalcs}).  Below each $m$ is the
$d$, the maximum $J$-scheme dimension which had to be solved to obtain the
results in that panel. In the first panel, with $1\%$ of the basis factors
resulting in four orders of magnitude reduction in the dimension of the model
space, we reproduce the spectral structure characteristic of a deformed,
rotational nucleus: non-degenerate low-lying $0^+, 2^+, 4^+$ states. We also get
the ground state binding energy well within the 1-percent level (1.6 MeV / 676
MeV). The last panel, $m=1.0 d_n$, has no basis factors left out of the basis
and is equivalent to the full configuration interaction (FCI) calculation.
Unlike the next three benchmark cases, it is practical to compute the FCI
results with PANASh, since the dimensions are relatively modest ($10^5$).

\begin{figure}[htb]
    \centering
    \includegraphics[width=.9\textwidth]{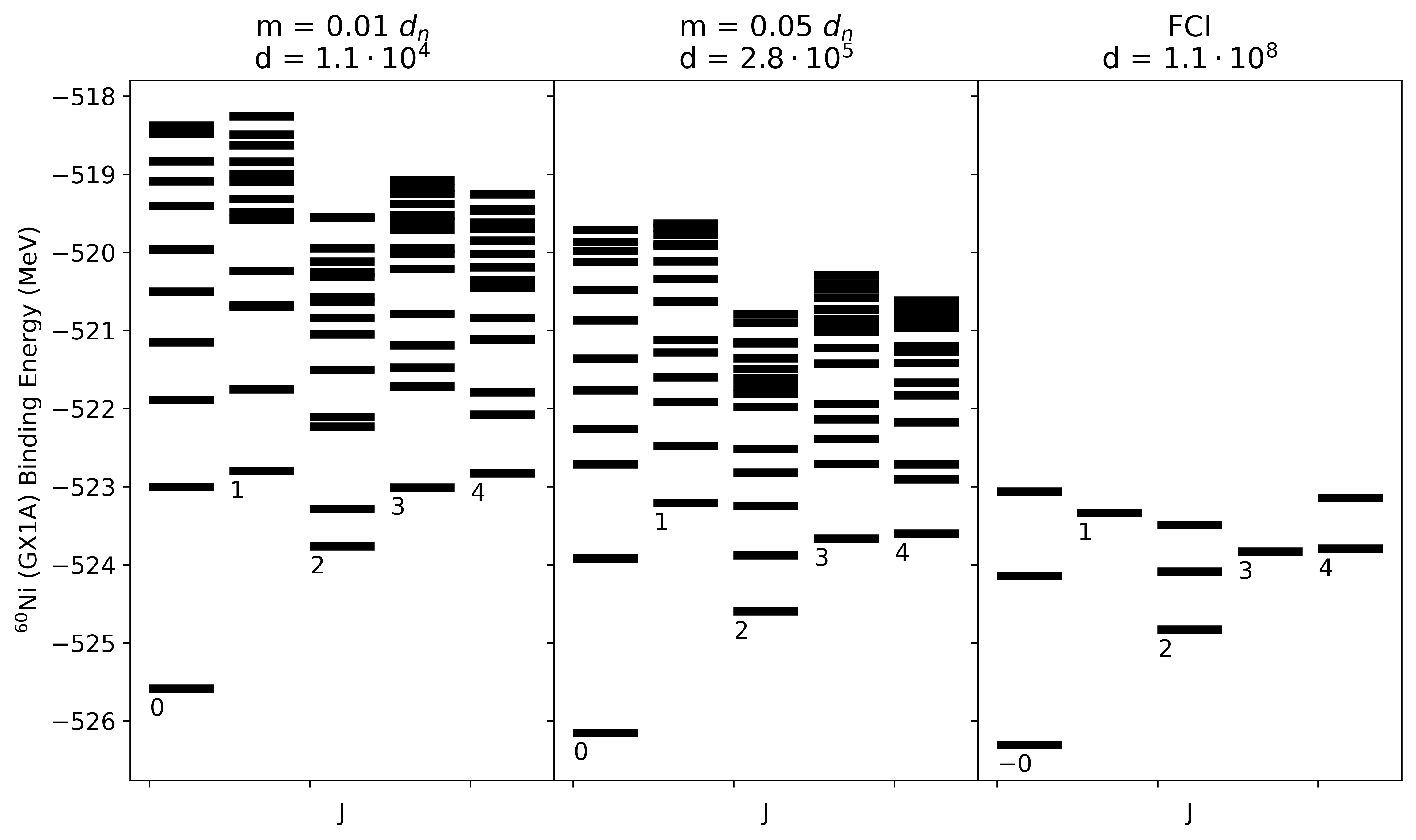}
    \caption[$^{60}$Ni Spectra]{Same as figure \ref{fig: ge} but for $^{60}$Ni. The final panel, labeled FCI, was performed with the $M$-scheme code {\tt BIGSTICK} at a dimension of $1.1\cdot 10^9$, but lists the equivalent $J$-scheme dimension. See text for a full discussion.}
    \label{fig: ni}
\end{figure}

The results for $^{60}$Ni, an even-even spherical nucleus, are shown in
Figure~\ref{fig: ni}. The format of the figure is the same as in
Figure~\ref{fig: ge}, except for the last panel showing the FCI calculation.
Here it was not practical to get the FCI results using PANASh due to the large
dimensions, and instead the FCI code {\tt BIGSTICK} was used. Therefore, the
dimension indicated is in the $M$-scheme rather than the $J$-scheme (which would
have been about an order of magnitude smaller).
The spectral structure here is not so different from $^{78}$Ge, but we do see
the indicator for a spherical nucleus~\cite{ring2004nuclear}: $0^+$ ground
state, $2^+$ first excited state, and a triplet $0^+, 2^+, 4^+$ degeneracy
approximately twice the energy of the first $2^+$ state. (Whereas in a deformed
nucleus the degeneracy is broken with the $2^+$ and $4^+$ brought down in
energy.) The ground state binding energies obtained using only $1\%$ of the
basis factors (4 orders of magnitude reduction in dimension) is within 1 MeV,
and the excitation energy of the first $2^+$ state is about 350 keV too high,
about twice the typical shell model uncertainty. Using $5\%$ of the basis
factors (still 3 orders of magnitude reduction), the ground state binding energy
is within 160 keV of FCI, and the first $2^+$ is within 81 keV.

\begin{figure}[htb]
    \centering
    \includegraphics[width=.9\textwidth]{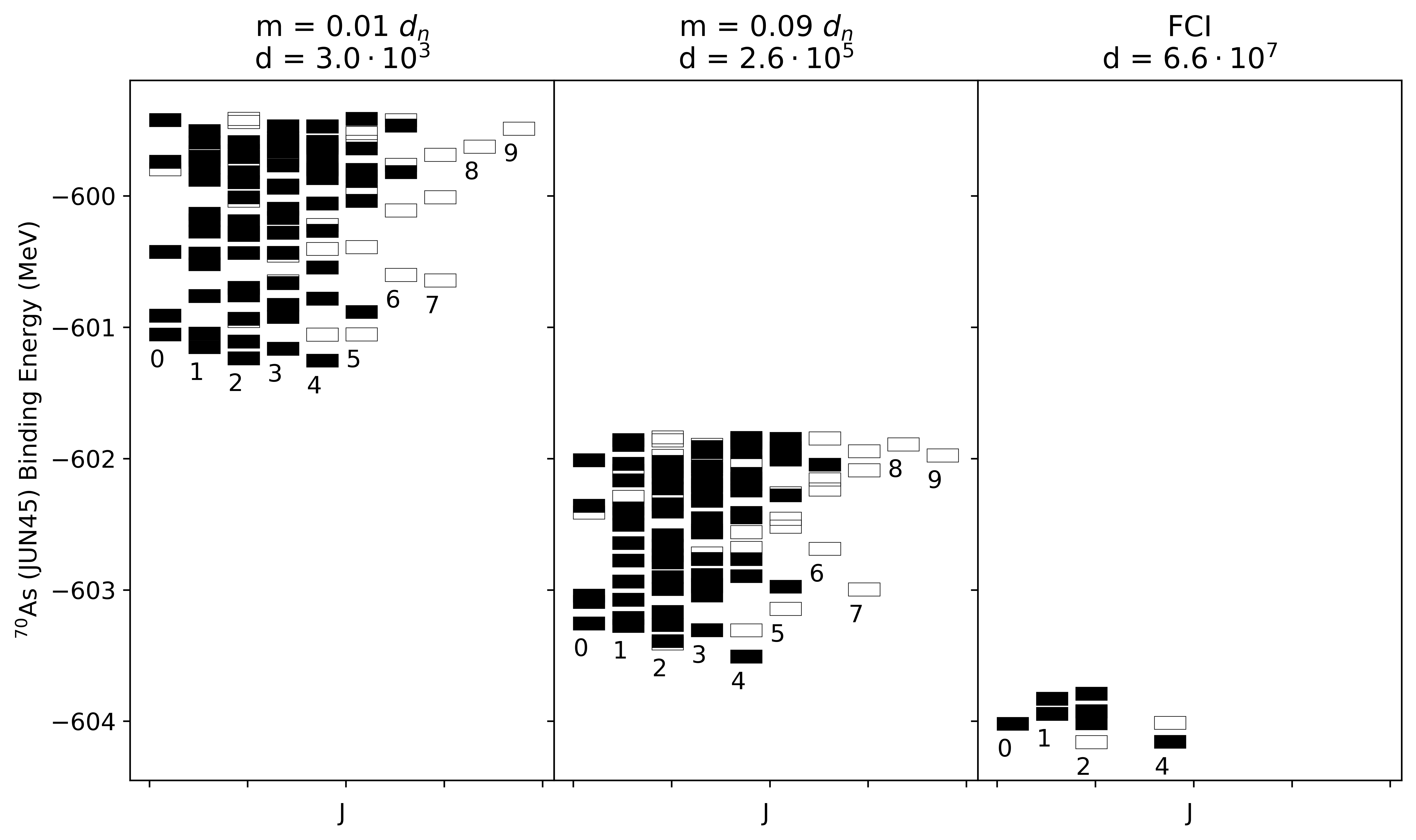}
    \caption[$^{70}$As spectra]{Same as figure \ref{fig: ge} but for $^{70}$As. The final panel, labeled FCI, was performed with the $M$-scheme code {\tt BIGSTICK} at a dimension of $7.1\cdot 10^8$, but lists the equivalent $J$-scheme dimension.}
    \label{fig: as}
\end{figure}

The results for $^{70}$As, an odd-odd, deformed nucleus, are shown in
Figure~\ref{fig: as}. 
Unlike the even-even nuclei with a $0^+$ ground state and orderly low-lying
excitations, the spectra for the odd-odd $^{70}$As is dense with a $4^+$ ground
state. The $1\%$ calculation which in the previous two cases came very close to
the final ground state binding energy, here the error is almost 3 MeV. This
comports with our expectation that the odd proton and neutron are forced to
couple, increasing the proton neutron entanglement entropy and reducing the
effectiveness of the PANASh method. Despite this, we are still able to obtain
the approximate ordering of the low-lying states and obtain hundreds of states
where FCI can only manage a few with significant resources. For the $9\%$
calculation, the $2^-$ ground state is off by 0.75 MeV and resolves above the
first $4^+$ MeV state which is nearly degenerate.

\begin{figure}[htb]
    \centering
    \includegraphics[width=.9\textwidth]{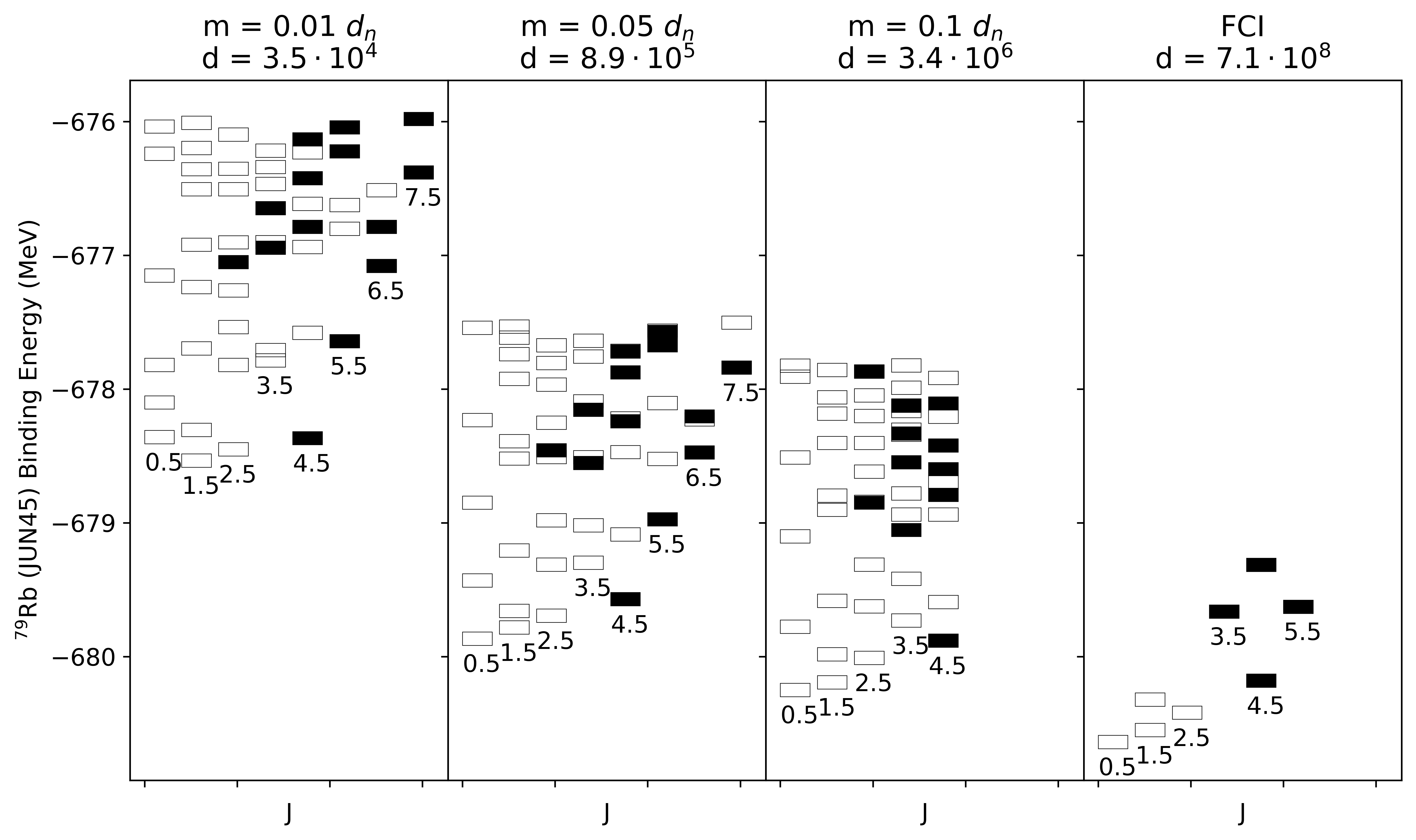}
    \caption[$^{79}$Rb spectra]{Same as figure \ref{fig: ge} but for $^{79}$Rb. The right-most panel was computed with the FCI code {\tt BIGSTICK} at a dimension of $8.6 \cdot 10^9$, but lists the equivalent $J$-scheme dimension.}
    \label{fig: rb}
\end{figure}

The results for $^{79}$Rb, an odd-A, spherical nucleus, are shown in
Figure~\ref{fig: rb}. As an odd-A nucleus, there will be one unpaired nucleon
leading to half-integer spins (represented in the figure in decimal values).
The $M$-scheme dimension for this nucleus is $8.6\cdot 10^9$, which is
approaching the limits of our computing capabilities. Using {\tt BIGSTICK}, we
could only obtain the lowest four states of each parity in a reasonable amount
of time. In the $J$-scheme it would have been $7.1\cdot 10^8$. Using $1\%$ of
the basis factors, four orders of magnitude basis reduction, the ground state
binding energy is too weak by 2.1 MeV, and the ordering of the first few states
does not match the converged results. This is not too surprising given the high
level density. Furthermore, this truncation error is comparable to the error of
FCI compared to the experimental binding energy: $BE_{exp}=-679.5$ MeV,
$BE_{FCI}=-680.7$ MeV (error $=1.2$ MeV). Increasing to $5\%$ of the basis
factors and an order of magnitude increase in dimension, we get the right
ordering of at least the first 5 states compared to FCI. The error in the ground
state binding energy is 770 keV. Doubling the basis factors to $10\%$ does not
significantly improve convergence despite quadrupling the basis dimension. This
is evidence that we can extract most of the physics from the lowest energy basis
factors.

The significant basis reduction achieved by the weak entanglement approximation
is useful in two extremes. The first, is that it makes possible calculations
which cannot be attempted in FCI - we will be able to study the structure of a
few low-lying states in model spaces that were previously computationally
impossible. The second extreme can already be seen by the small number of levels
in the FCI panel of last three figures: using this basis reduction method we can
obtain a far greater number of states for a comparable computational cost. We
can choose to sacrifice some quality for a larger quantity of states. This might
not sound desirable, but for statistical quantities like average electromagnetic
properties of highly excited states, it is exactly the right trade-off.

\section{Transitions}

Obtaining the eigenenergies and wave functions of the Hamiltonian is not enough.
We are interested in the transition probabilities we can compute with the wave
function solutions. The most common types of transitions can be cast as one-body
operators and computed using the one-body transition density matrices computed
from the original wave functions. This greatly speeds up the computations. The
next two subsections present the main results required to compute one-body
transitions using PANASh.

\subsection{One-body transition density matrices}

To compute basic observables, e.g. E$\lambda$ and $M\lambda$ multipole
transition rates, we use one-body density matrices ($\bm \rho^{fi}_{K}$). These
are efficient representations of the wave function content needed for computing
one-body operator ($\h O_{1b}$) matrix elements:
\begin{align}
    \langle \Psi^f| \h O_{1b}|\Psi^i \rangle = \Tr{\h O_{1b} \bm \rho^{fi}_{K} }.
\end{align}
The trace is over all single-particle orbits in the single-particle model space.
Once we have solutions $\Psi$ for the Hamiltonian \eqref{nucham}, the one-body
density (1BD) matrices can be computed in a fashion similar to the matrix
elements of the Hamiltonian: expressed in terms of the factor wave function 1BD
matrices.

The proton and neutron 1BD operators are:
\begin{align}
    \h \rho^{(p)}_{ab,K} &= [\h \pi^\dagger_a  \h \pi_b]_K \otimes 1 \\
    \h \rho^{(n)}_{ab,K} &= 1 \otimes [ \h \nu^\dagger_a  \h \nu_b]_K,
\end{align}
where $\h \pi_a$ and $\h \nu_a$ are proton and neutron one-body operators,
respectively.  The matrix elements of these operators for the eigenstates of the
Hamiltonian in the coupled basis are:
\begin{align}
    &\rho^{fi(p)}_{ac;K} 
    = \langle \Psi^f || \h \rho^{(p)}_{ac,K}||\Psi^i \rangle 
    = \sum_{p_fn_fp_in_i}\psi^f_{p_fn_f}\psi^i_{p_in_i} 
    \langle p_f n_f;J_f\pi | \h \rho^{(p)}_{ac,K} | p_in_i;J_i \pi\rangle
\end{align}
Using the identity for a tensor-product of a single-species operator with the
identity, we obtain the matrix elements of the proton/neutron 1BD operators in
terms of the 1BD matrices of the factor wave functions:
\begin{equation}
    \begin{split}
    \langle f | \h \rho^{(p)}_{ac,K} | i \rangle 
    = (-1)^{J_i+K+j_{pf}+j_{ni}} 
    \delta_{j_{nf}j_{ni}} [J_f][J_i]
    \begin{Bmatrix}
    j_{pf} & J_f & j_{ni} \\
    J_i & j_{pi} & K 
    \end{Bmatrix}
    \langle {p_f} || \hat{\rho}^{(p)}_{ac;K} || p_i \rangle 
    \end{split}
\end{equation}
The Kronecker-delta acts to create a trace over the `spectator' subspace.
Combining, we obtain:
\begin{align}
\rho_{acK}^{fi(p)} = (-1)^{J_i+K}[J_f][J_i]
  \sum_{p_fp_i} 
  \sum_{n_f} (-1)^{j_{pf}+j_{nf}}
  \begin{Bmatrix}
  j_{pf} & J_f & j_{nf} \\ 
  J_i & j_{pi} & K 
  \end{Bmatrix}
  \psi^{(f)}_{p_fn_f}\psi^{(i)}_{p_in_f}
  \rho_{acK}^{p_fp_i(p)}
\end{align}  
We can rewrite to obtain:
\begin{align}
\rho_{acK}^{fi(p)} = (-1)^{J_i+K}[J_f][J_i]
  \sum_{p_fp_i} P_{(K)}^{p_fp_i(fi)} 
  \rho_{acK}^{p_fp_i(p)}
\end{align}  
where, for efficiency, we pre-compute the sum
\begin{align}
\label{tprec}
P_{(K)}^{p_fp_i(fi)} = 
  \sum_{n_f} (-1)^{j_{pf}+j_{nf}}
  \begin{Bmatrix}
  j_{pf} & J_f & j_{nf} \\ 
  J_i & j_{pi} & K 
  \end{Bmatrix}
  \psi^{(f)}_{p_fn_f}\psi^{(i)}_{p_in_f}.
\end{align}  
This is done at each combination of $f, i, K$, and so $m_p^2$ memory is
required. The total compute scaling is 
\begin{equation}
S_p'=N_kN_s^2m_p^2(N_o^2+m_n),
\end{equation}
where $N_s$ is the number of solution wave functions between which transitions
are computed. An equivalent expression holds for $S'_n$. The speedup as a result
of pre-computing \eqref{tprec} is 
\begin{equation}
\frac{S}{S'}
=\frac{N_kN_s^2N_o^2m_p^2m_n}{N_kN_s^2m_p^2(N_o^2+m_n)} 
=\frac{N_o^2m_n}{N_o^2+m_n}. 
\end{equation}

\subsection{Charge-changing matrix elements}\label{sec:ccme}

To compute the charge-changing one-body density matrices, one generalizes the
expressions from the previous section to evaluate the reduced matrix elements of
the tensor operator $\h \rho^{(pn)}_{ab,K} = [\h \pi^\dagger_a \otimes
\tilde{\nu}_b]_K$:
\begin{equation}
\begin{split}
\langle \Psi^f||[\h \pi^\dagger_a \otimes \tilde{\nu}_b]_K||\Psi^i\rangle = 
[J_f][K][J_i]
\sum_{p_fn_fp_in_i}
\psi^f_{p_fn_f}\psi^i_{p_in_i}
 \begin{Bmatrix}
      j_{p_f} & j_{p_i} & j_a \\
      j_{n_f} & j_{n_i} & j_b \\
      J_f         & J_i        & K
    \end{Bmatrix}
    \langle p_f || \hat\pi_a^\dagger || p_i \rangle
    \langle n_f || \tilde\nu_b || n_{i} \rangle.
\end{split}
\end{equation}
The proton one-body matrix element can be identified as the spectroscopic
factor:
\begin{equation}
S_{p_fp_i;a} \equiv [j_{p_f}]^{-1}\langle p_f || \hat\pi_a^\dagger || p_i \rangle.
\end{equation}
In this convention, a spectroscopic factor is the matrix element of a creation
operator. To write the neutron one-body matrix element in the same way, we first
apply the time-reversal identity:
\begin{align}
    \langle n_f || \tilde\nu_b || n_{i} \rangle = 
    (-1)^{j_{n_f}-j_b-j_{n_i}} 
    \langle n_i || \hat\nu_b^\dagger || n_{f} \rangle 
    = (-1)^{j_{n_f}-j_b-j_{n_i}} [j_{n_i}] S_{n_in_f;b}.
\end{align}
This means one has to compute the spectroscopic factor as a transition from the
final neutron state to the initial neutron state. The complete expression is:
\begin{equation}
\begin{split}
\langle \Psi^f||[\h \pi^\dagger_a \otimes \tilde{\nu}_b]_K||\Psi^i\rangle = 
(-1)^{j_{n_f}-j_b-j_{n_i}}[J_f][K][J_i]
    \sum_{p_fn_fp_in_i}
    \psi^f_{p_fn_f}\psi^i_{p_in_i}\\
    \times
    [j_{p_f}][j_{n_i}]
    \begin{Bmatrix}
      j_{p_f} & j_{p_i} & j_a \\
      j_{n_f} & j_{n_i} & j_b \\
      J_f     & J_i     & K
    \end{Bmatrix}
    S_{p_fn_i; a}
    S_{n_in_f; b}.
\end{split}
\end{equation}

\section{Discussion of density matrix methods}

We will briefly review the density matrix renormalization group (DMRG) and
variational wavefunction factorization (VWF) methods to clarify how the weak
entanglement limit compares. All three methods are based on a bipartite
decomposition of the Hilbert space, followed by some sort of truncation, and can
also be directly or indirectly related to a singular-value decomposition of the
bipartite representation of the wave function.

\subsection{DMRG}

In a density matrix renormalization group (DMRG) approach to the nuclear shell
model, one splits the single-particle space into subspaces, which are either
iteratively increased in size (infinite algorithm), or swept through `left and
right' (finite algorithm) as information from distant orbitals is integrated
into the truncated states. In either case, a product state representation of the
true ground state is realized, 
\begin{equation}\label{dmrgpsi} 
  \ket{\Psi}
        \approx \sum_{l r}^m \psi_{lr} \ket{l} \ket{r}, 
\end{equation} 
where $\ket{l}$ and $\ket{r}$ are many-body states constructed from the left and
right subsets of orbitals. In~\cite{papenbrock2005density} these were chosen to
be conjugate pairs of proton and neutron orbits, ordered such that the orbits
near the Fermi surface were in the middle of the chain. $m$ is the truncation
parameter which is ideally much smaller than the dimensions of the $l$ and $r$
subspaces.

At each iteration of the method, the ground state of the subspaces are found by
exact diagonalization. The factors $\ket{l}$ and $\ket{r}$ approach their
optimal values, which are the eigenstates of the reduced density matrices of
each subspace: 
\begin{align}\label{dmrgrho}
    \rho_L &= \Tr_R{\ket{\Psi} \bra{\Psi}} \\
    \rho_R &= \Tr_L{\ket{\Psi} \bra{\Psi}}.
\end{align}
This is related to the fact that the optimal representation of \eqref{dmrgpsi}
is given by its singular value decomposition (SVD): $\psi = usv^T$,
\begin{equation}\label{dmrgsvd}
    \psi_{lr} = \sum_{j}^m u_{lj} s_j v_{jr},
\end{equation}
where $s_j$ are the singular values, and $u_{ll'}$ and $v_{rr'}$ are unitary
matrices.  If we insert \eqref{dmrgsvd} into \eqref{dmrgrho}, we see that the
eigenvalues of the density matrix are the squares of the singular values of
$\Psi$, and $u_{ll'}$ contain its eigenvectors. This is a key point that will
come up again: the eigenvectors of the reduced density matrices diagonalize the
wave function coefficient matrix.

To summarize, in each step of DMRG, (1) the effective interaction in a given
subspace is diagonalized, (2) the approximate ground state's SVD is used to
inform which states to keep in a truncation to $m$ factors from that subspace,
and (3) the solution to the full space is taken as a product state of the
subspace solutions. Various flavors of DMRG deal with how to select the sites
which define the subspaces, and how to change the subspaces at each iteration.

\subsection{VWF}

Variational wavefunction factorization (VWF), or simply wavefunction
factorization (as called by its creators \cite{papenbrock2003factorization,
papenbrock2004solution}) is a method which seeks to find the optimal set of
proton and neutron factors $\ket{\tilde p}$ and $\ket{\tilde n}$ which for $m <<
\min (d_p,d_n)$ yield a good approximation,
\begin{equation}
    \ket{\Psi} \approx \sum_j^m \ket{\tilde p_j} \ket{\tilde n_j}.
\end{equation}
Again, it is known that the optimal representation is given by an SVD, but it is
generally too expensive to solve even the ground state of the systems.  In VWF,
the optimal factors are instead found by an iterative, variational procedure.
One starts with an ansatz state comprised of random proton and neutron many-body
wavefunctions. Next, a variational condition minimizing the Hamiltonian leads to
a coupled set of nonlinear equations. These are solved as a generalized
eigenvalue problem. A SVD of the updated matrix of factor coefficients $C_{ij} =
\braket{i|p_j}$ restores orthonormality of the factors within each subspace:
$C=UDV^T \to \ket{p'_j}=\sum_iU_{ij}\ket{i}$.  After each iteration, the number
of basis factors $m$ is increased until satisfactory convergence is reached.

Like DMRG, VWF relies on the fact that the singular values of realistic shell
model ground states fall off rapidly so that an accurate approximation can be
achieved with only a small number of factors \cite{papenbrock2005density}. In
practice, the spectra (including excited states \cite{papenbrock2005density})
tend to converge exponentially with the number of states $m$ retained.

\subsection{Weak entanglement approximation}

We showed in previous work that projections of ground state wave functions onto
the eigenstates of proton and neutron subspace Hamiltonians fall off
exponentially with the eigenstate number \cite{gorton2018efficient}. This mimics
the behavior of singular values and indicates that a basis constructed from such
factors would provide an efficient representation, without the need for
iterative optimizers. Building upon this initial investigation, it has been
shown that the entanglement between the proton and neutron subspaces is weak
\cite{johnson2023protonneutron}.  In a bipartite system $\mathcal{H} =
\mathcal{P} \oplus \mathcal{N}$ with weak entanglement, there is a natural
connection between the eigenstates of the subspace operators and the reduced
density matrices. Namely, a state with zero entanglement entropy is a pure
product of the eigenstates of the subspace operators:
\begin{equation}
    \ket{\Psi_{S_{\text{entangle}}=0}} = \ket{ p} \ket{ n}.
\end{equation}
The reduced density matrix of such a state is $\rho_\mathcal{P} = \ket{p}
\bra{p}$.  For this special case, $\ket{p}$ and $\ket{n}$ are the optimal
factors. It follows that for weak entanglement entropy, eigenstates of the
proton and neutron subspace operators approximate the optimal basis factors.

\subsection{Comparison}

A major cost of both DMRG and VWF is the variational approach to finding the
optimal basis factors, which has limited the widespread application of the
methods beyond proof-of-concept calculations. We tackle this problem by making
the following ansatz: that eigenstates of the proton and neutron subspaces are
`good-enough' approximations of the optimal factors. 

We combine two ideas, one from DMRG and the other from VWF. First, as in DMRG,
we solve each subspace to obtain a partial solution of the full space. However,
rather than iteratively expanding (or sweeping) the single-particle subspaces,
we maintain constant partitions. Second, as in VWF, our partitions are the
proton and neutron bi-partitions with unaltered single-particle spaces, and the
truncation deals with which many-proton and many-neutron configurations to use.
We take the first $m$ (or $(m_p,m_n)$) factors from each subspace, and in some
cases add further restrictions to the construction of the basis (see section
\ref{sec: choice}). However, unlike VWF, we do not attempt to optimize a random
ansatz. Instead, we assume that the eigenstates of the subspaces are good enough
and that the lowest energy eigenstates are the most important.

Interestingly, our choice of metric for selecting the proton and neutron basis
factors is reminiscent of Wilson's numerical renormalization group (NRG)
\cite{wilson1975renormalization, dukelsky2004density}, the precursor to DMRG.
The downfall of NRG (which DMRG overcame) is that its truncation is based only
on the energy of the subspace solutions and ignores the coupling of the subspace
to the rest of the system. It fails when long-range correlations exist. PANASh
does not have this problem, since within each bipartition we include all
orbitals, and it is known that the entanglement between the proton and neutron
subspaces is weak \cite{johnson2023protonneutron}.

\section{\label{sec: outlook}Outlook}

Future work should investigate the behavior of other important observables
including electromagnetic transitions and weak transitions. We expect that these
observables will not converge as easily as the eigenstates of the Hamiltonian.
We therefore propose a modified proton and neutron approximation scheme where
the basis factors are transformed by the operators $\hat T$ whose matrix
elements we are trying to obtain: 
\begin{align}
    \ket{p'} &= \hat T \ket{p} \\
    \ket{n'} &= \hat T \ket{n}.
\end{align}
In general, $\hat T$ will act in $\mathcal{H}$, not only $\mathcal{P}$ or
$\mathcal{N}$. This means that the matrix elements of the Hamiltonian will need
to be modified since the proton and neutron subspace Hamiltonians will no longer
be diagonal. This work is left for future work.


\chapter{Computational Methods}\label{ch:comp}

This chapter describes algorithms I have implemented in the PANASh shell model
code, unless otherwise indicated.

\section{Solving the Hamiltonian matrix equation}

By selecting a basis, we can turn the many-body \schro equation, a linear
partial differential equation, into an eigenvalue problem. Therefore, finding
the solutions to the \schro equation reduces to finding the eigenvalues and
eigenvectors of a Hermitian matrix $\bm H$:
\begin{equation}
  \bm H \bm \psi = E \bm \psi,
\end{equation}
where $(\bm \psi, E)$ are the eigenpairs which solve the matrix eigenvalue
problem. The straightforward way to do this is to find the unitary
transformation which diagonalizes the Hamiltonian matrix $\bm H$:
\begin{equation}
  \bm D = \bm U \bm H \bm U^T,
\end{equation}
where $\bm D$ is diagonal and $\bm U$ is unitary.  In this form, the diagonal
elements of $\bm D$ contain all eigenvalues $E$, and the columns of $\bm U$
contain all eigenvectors of $\bm H$. This is only possible for a diagonalizable
matrix, but all Hermitian matrices are diagonalizable.

There are numerous algorithms for diagonalizing matrices, but I will consider
them in two categories: those which provide all eigensolutions, and those which
provide only extremal eigensolutions.

The most important non-extremal method, that is, used for obtaining all
eigenpairs, is the QR algorithm~\cite{golub2013matrix}. In modern
implementations, the QR algorithm has two steps. First, $\bm  H$ is made
tridiagonal using Householder transformations. Then, the tridiagonal matrix is
diagonalized by successive QR factorizations, that is to factorize it into an
orthogonal matrix $\bm Q$ and an upper triangular matrix $\bm R$. At each
successive iteration, one reverses the product of $\bm R$ and $\bm Q$, which is
equivalent to a unitary transformation of $\bm Q \bm R$ by $\bm Q$. This is
roughly how the LAPACK routines SSYEV and DSYEV work \cite{anderson1999lapack}.

Extremal eigenpair solvers can all be thought of as extensions of power
iteration methods. Starting from some initial vector $\bm x_0$, at each
iteration a matrix-vector multiplication is applied so that
\begin{equation}
  \bm x_{i+1} = \frac{\bm H \bm x_{i}}{||\bm H \bm x_i||},
\end{equation}
gives the next best approximation in the sequence. Ideally, the initial vector
would be some approximation of the true eigenvector, otherwise a random
initialization is used. The rate of convergence of power methods depends on the
spectral distribution of the eigenvalues. Spectra with nearly degenerate
eigenvalues will converge more slowly, and the rate of convergence of the
dominant eigenvalue goes like its ratio to the next largest eigenvalue:
$|\lambda_2/\lambda_1|$. The most important power iteration type method used in
nuclear many-body problems are variations of the Lanczos algorithm, which will
be explained in depth in the next section.

\subsection{Lanczos}

There are many introductory texts covering this class of algorithm, see for
example~\cite{golub2013matrix}, or for the first application to nuclear physics
see~\cite{whitehead1978lanczos}.  The idea behind the Lanczos algorithm is very
similar to the humble power iteration
method. In this case, a so-called Krylov subspace is constructed:
\begin{equation}
  \mathcal{K}(\bm H, \bm v) = 
  \mathrm{span}\{\bm v, \bm H \bm v, \bm H^2 \bm v, ..., \bm
 H^{m-1}\bm v\},
\end{equation}
where $\bm v$ is the initial Lanczos vector (Krylov subspace basis state), and
the rest of the Lanczos vectors are defined as
\begin{equation}
  \bm v_k \equiv \bm H^k \bm v,
\end{equation}
with $k=0,...,m-1$. Projection of $\bm H$ into $\mathcal{K}$ by the
transformation $\bm V^T \bm H \bm V$ is a tridiagonal matrix, where $\bm V$ has
orthonormal columns $\bm v$.  The dimensional check of this projection looks
like this:
\begin{equation}
  \bm T_{m \times m} = \bm V^T_{m \times n} \bm H_{n \times n} \bm V_{n \times
  m}.
\end{equation}

The Lanczos algorithm allows us, with a few extra steps, to find the lowest $m$
eigenpairs of the $n\times n$ matrix $\bm H$.  In particular, If $(\lambda, \bm
x)$ is an eigenpair for $\bm T$, then $(\lambda, \bm V x)$ is an eigenpair for
$H$, since
\begin{align}
  \bm T \bm x = \lambda \bm x\\
  \bm V^T \bm H \bm V \bm x = \lambda \bm x \\
  \bm V \bm V^T \bm H (\bm V \bm x) = \lambda (\bm V \bm x)\\
  \bm H (\bm V \bm x) = \lambda (\bm V \bm x).
\end{align}

The general approach is to use Lanczos iterations (Algorithm \ref{alg: lanczos})
to find the tridiagonal matrix $\bm T$, and then to fully diagonalize $\bm T$
using something like the QR algorithm in a standard library like LAPACK.  

A key step in practical implementations of the Lanczos algorithm is
re-orthogonalization. Due to finite numerical precision and the large number of
matrix-vector prodcuts, round-off errors eventually accumulate and the Lanczos
vectors lose their orthogonality. The remedy is to simply reorthogonalize.
Although more sophisticated approaches have been studied in the literature, we
simply reorthogonalize at each iteration. The additional cost is justified since
the number of vectors tends to be very small compared to the cost of the
matrix-vector product (and computation of the matrix elements themselves).

\begin{algorithm}
  \caption[Lanczos iterator]{Lanczos iterator: This algorithm requires a method to generate the
    matrix-vector product $\bm H_{n\times n}\bm v_n$. The result of the
    algorithm are $m$ Lanczos vectors $\bm v_k$, and the diagonal ($\alpha_k$)
    and super-diagonal ($\beta_k$) elements of the tridiagonal matrix $\bm T$.}
  \label{alg: lanczos}
  \begin{algorithmic}
    \State $\bm v_1$ $\sim$ U$^n$ \Comment{i.e. random initialization}
    \For {k = 1, m}\Comment{Important: reversing the order leads to
    instability.}
  \State $\bm{w} = \bm H \bm v_k$ \Comment{OPS: $2mn^2$}
      \For {j = 1, k}\Comment{Reorthogonalization step}
        \State R $ = \bm{w^T v_j}$ \Comment{OPS: $m^2n$}
        \If {$k == j$}
          \State $\alpha_k = R$
        \EndIf
        \State $\bm{w} = \bm{w} - R \bm{v_j}$ \Comment{OPS: $m^2n$}
      \EndFor
      \State $\beta_k = ||w||_2$ \Comment{OPS: $2mn$}
      \State $\bm{v_{k+1}} = \bm{w}/\beta_k$ \Comment{OPS: $mn$}
    \EndFor
  \end{algorithmic}
\end{algorithm}

The computational complexity of the Lanczos algorithm scales like $2mn^2 + 2m^2n
+ 3mn$, where $n$ is the dimension of the Hilbert space of $\bm H$ and $m$ is
the number of Lanczos iterations. The number of Lanczos iterations needed to
converge $l$ extremal eigenstates is at least $l$, and the exact number will
depend on the density of the eigenvalues. The cost of reorthogonalization
approximated here as $2m^2n$ comes from $2( m(m+1)/2 * 2n)$.  When $m \ll n$,
the $mn^2$ term of matrix-vector multiplication dominates. However, as $m$ grows
large, the cost of reorthogonalization grows quickly. For example, suppose $m =
n/10$, then MatVec scales as $n^3/10$, and reorthogonalization scales as
$n^3/50$, up to a fifth of the total compute.  If one is seeking a large number
of solutions, i.e. several hundred or several thousand, the advantage of Lanczos
can be diminished. Complete diagonalization algorithms like the QR algorithm
have compute complexity scaling of order $n^3$. To obtain $m$ solutions, a
minimum of $m$ Lanczos iterations will need to be performed, resulting in order
$m^2n + m^2n$ operations. If the number of desired states $m$ is much less than
the dimension $n$, then clearly Lanczos is superior. However, if $m$ is similar
in magnitude to $n$, Lanczos becomes less efficient than complete
diagonalization. 

Lanczos iterations are usually applied in sets, starting with at least $q$
iterations where $q$ is the number of desired eigenpairs of $\bm H$. After $q$
iterations, several (perhaps 1-10) iterations are applied, after which some
convergence criterion is checked. A simplistic criterion would check the change
in the eigenvalues since the last check and continue until a criterion is
reached, such as:
\begin{equation}
  \frac{1}{q+\mathrm{buffer}}\sum_{i=1}^{q+\mathrm{buffer}} | E_i - E_i^{\mathrm{prev}} | <
  \mathrm{tolerance},
\end{equation}
where typical values are $\mathrm{buffer} = 10$ and $\mathrm{tolerance} = 1
\cdot 10^{-3}$.

A more sophisticated convergence check might track the overlap of the
eigenvectors, but this is computationally more expensive.

\subsection{Block Lanczos}

The Block Lanczos \cite{golub1977block} algorithm (Algorithm~\ref{alg: blanczos}) takes advantage of data locality and memory
hierarchy to improve the performance of the Lanczos algorithm by using a block
with $b$ Lanczos vectors in place of a single Lanczos vector. It also
supposedly improves performance for near-degenerate eigenspectra
\cite{shimizu2019thickrestart}, which all power iteration methods suffer upon. 
\begin{algorithm}
  \caption[Block Lanczos iterator]{Block Lanczos iterator: This algorithm requires a method to generate the
    matrix-matrix product $\bm H_{n\times n}\ket{V}_{n\times b}$. The result of the
    algorithm are $m$ Lanczos block vectors $\ket{V_k}$, and the diagonal ($\bm
    \alpha_k$) and super-diagonal ($\bm \beta_k$) blocks of the block-tridiagonal
    matrix $\bm T$.}
  \label{alg: blanczos}
  \begin{algorithmic}
    \State $\bm V_1$ $\sim$ U$^{nb}$ \Comment{i.e. b random orthonormal $n$-dim vectors}
    \For {k = 1, m}\Comment{Important: reversing the order leads to
    instability.}
  \State $\bm{W} = \bm H \bm{V_k}$ \Comment{OPS: $2bmn^2$}
      \For {j = 1, k}
        \State $\bm R  = \bm W^T \bm V_j$ \Comment{OPS: $bm^2n$}
        \If {$k == j$}
          \State $\bm \alpha_k = \bm R$
        \EndIf
        \State $\bm{W} = \bm{W} - \bm R^T \bm{V_j}$ \Comment{OPS: $bm^2n$}
      \EndFor
      \State $\bm \beta_k = \sqrt{\bm W^T \bm W}$ \Comment{OPS: $2bmn$}
      \State $\bm{V_{k+1}} = \bm{W}/\bm\beta_k$ \Comment{OPS: $bmn$}
    \EndFor
  \end{algorithmic}
\end{algorithm}

Just as the Lanczos algorithm can be thought of as a generalization of the power
iteration method (by keeping all vectors generated at each power of
matrix-vector multiplication), Block Lanczos can be thought of as a
generalization of standard Lanczos. Block Lanczos, at each iteration, acts as
the matrix $\bm H$ on a set (block) of initial vectors. At each subsequent
iteration, another block $\bm H^k \bm V_0$ is obtained, where $\bm V_0$ is a
matrix with the $b$ initial vectors $\bm v_0$.

Because the basic operation is now matrix-matrix multiplication, rather than
matrix-vector multiplication, a given matrix element of $\hm H$ is applied $b$
times at each matrix-matrix multiplication. This leads to a significant
performance increase, especially in the case of on-the-fly algorithms, since a
matrix element is reused $b$ times before it is destroyed. It also improves
cache performance if the Lanczos Block is organized to apply the matrix element
to sequential block elements in memory.

\subsection{Even more variations on Lanczos}

There are even more sophisticated and efficient versions of Lanczos which can be
implemented, but I have not yet implemented them in PANASh.

Thick-Restart Block Lanczos \cite{shimizu2019thickrestart} improves efficiency
for obtaining a large number of eigenvalues by occasionally pausing the
iterations, dropping all but the most recent Lanczos Blocks, and restarting
using the kept Block as a new pivot (starting vector). This reduces the maximum
number of Lanczos vectors stored in memory. 

Bootstrapped Block Lanczos \cite{zbikowski2023bootstrapped} is an extension of
Thick-Restart Block Lanczos' principle of starting from a partially converged
result. In this case, an improved starting block is obtained by first finding an
approximate solution in a highly truncated space. The overlap with the exact
wave function is what grants a speedup of two or more over a random pivot. This
method will be especially useful for methods like PANASh where an iterative
procedure could bootstrap a truncated solution with $m$ basis factors to the
next solution with $m + dm$ basis factors.

Block Lanczos tends to be more sensitive to numerical instability than standard
Lanczos, due to the increased number of Lanczos vectors.

\section{Memory management and data structures}

This section deals with trade-offs between memory and time resources.

\subsection{On-the-fly Matrix-Vector Products}

Computers have two basic types of resources: time and memory. The types of
computational problems we are dealing with push the bounds of both. Matrices
take memory to store with a scaling of $\order{n^2}$, and obtaining $m$
solutions takes time with a scaling of $\order{mn^2}$. (In fact, as I'll discuss
in the next section, another important time cost for us is obtaining the matrix
in the first place.) 

While both time and memory are finite, our contemporary resource limits make
memory the harder boundary. Often we can simply wait longer to get around time
constraints, even when we are bound by a hardware-defined number of operations
per second. To push our calculations beyond these in-memory constraints, we
implement `on-the-fly' matrix-vector products. This means that rather than
computing all matrix elements at once and storing them in memory, we compute
each matrix element only when it is called in our iterative solver, for example,
when we need to multiply a Lanczos vector. 
\begin{table}[ht]
    \centering
    \begin{tabular}{cccc}
        \hline
         $J^\pi$ & Dimension & Hamiltonian (GB)  & Lanczos vectors (GB) \\
         \hline
         $1/2^+$ & $8.9 \cdot 10^5$ &  3,100 &  9 \\
         $3/2^+$ & $1.7 \cdot 10^6$ & 12,000 & 17 \\
         $5/2^+$ & $2.4 \cdot 10^6$ & 24,000 & 24 \\
         $7/2^+$ & $3.0 \cdot 10^6$ & 36,000 & 30 \\
    \end{tabular}
    \caption[J-scheme basis dimensions]{Example J-scheme dimensions and potential memory usage of a PANASh
    calculation. We avoid memory cost of the Hamiltonian by computing its matrix
  elements on-the-fly. This example is for $^{79}$Rb in the pfg space using
$r=3699$ proton factors and $s=2442$ neutron factors (10\% of each subspace).
Space was allocated for up to $2500$ Lanczos vectors.} \label{tab: rb79dim}
\end{table}

The main advantage of the no-the-fly approach is that our dominant memory
constraint drops from $\order{n^2}$ to $\order{n}$, since we now only need to
store a constant number of $n$-dimensional Lanczos vectors. A moderately large
example is shown in Table~\ref{tab: rb79dim}. The main disadvantage is that now
we must recompute the entire Hamiltonian at each Lanczos iteration.

\subsection{Perils of derived types}

Like all aspects of computational science, the choice of data structures comes
down to a trade-off between time and memory. Many of the irreducible data
structures of shell model calculations are very sparse. This makes custom data
types attractive, but sometimes this can go awry.

The most extreme example I encountered came out of trying to store one-body
transition densities more efficiently. These operator matrix elements have a
minimum of 5 labels:
\begin{equation}
  \bm \rho_{f,i,a,b,k} : \bra{\psi_f} [\hat c^\dagger_a \otimes \hat c_b ]_K
  \ket{\psi_i},
\end{equation}
where $f$ and $i$ label the initial and final state wavefunctions, $a$ and $b$
label the orbits each operator acts on, and $k$ labels the angular momentum of
the operator. The most memory-inefficient way to store this object would be in a
rank-5 array. Due to symmetries (most significantly conservation of angular
momentum) this array is extremely sparse. One is tempted to create a Fortran
derived type with this sort of structure:
\begin{verbatim}
  rho%states(i,f)%operator(a,b)%coupling(k)
\end{verbatim}
since at each substructure, one could work out exactly how many objects to
allocate based on the indices of the parent substructure. I.e. fixing $i, f$
determines a subset of allowed $a, b$, and fixing $i, f, a, b$ determines an an
even smaller subset of allowed $k$. 

The problem with this data structure is that it implicitly creates a very large
number of small allocatable arrays, and each of those arrays has a small memory
overhead in the form of metadata. That metadata can be thought of as storing the
data type and array bounds. Table \ref{tab: smallarrays} shows a minimal example
using the code snippet shown below.

\begin{lstlisting}[language=Fortran]
  type manyarrays
    real, allocatable, dimension(:) :: array
  end type
  type(manyarrays), allocatable, dimension(:) :: mymanyarrays

  n = 2e8 ! number of arrays
  m = 5   ! size of arrays
  
  allocate(manyarrayobj(n))
  do i = 1, n
    allocate(mymanyarrays(i)%array(m))
    manyarrayobj(i)%arr = i
  end do
\end{lstlisting}

\begin{table}[ht]
  \caption[Memory usage of many small arrays]{Memory usage of many small allocatable arrays. Nominal memory usage
  is what would be expected if only the $mn$ real (single precision) values were
stored. System memory usage is the amount of memory used as reported by the
operating system. }
  \label{tab: smallarrays}
  \centering
  \begin{tabular}{ r r r r}
    \hline
    $n$ arrays & $m$ array size & Nom. (GB) & Sys. (GB)  \\
    \hline
    1 & $10^9$ & 4.0 & 4.0 \\
     $10^3$ & $10^6$ & 4.0 & 4.0 \\
    $10^8$ & $10$ & 4.0 & 11.1 \\
    $2\cdot 10^8$ & $5$ & 4.0 & 19.2 \\
    $1\cdot 10^9$ & $1$ & 4.0 & 95.7 \\
  \end{tabular}
\end{table}

In conclusion, storing sparse data structures as a very large number of small
arrays is not necessarily a good idea. The data structure still used in PANASh
for OBTD matrices is: 
\begin{verbatim}
  rho%states(i,f)%coupling(k)%operator(a,b)
\end{verbatim}
The operator array in this case is typically $3 \times 3$ in size, with order
$100 \times 100 \times 10 = 10^5$ total number of such arrays. However, these
data structures \textit{are not} used in the core calculations, but are spooled
into simple arrays. This is discussed in detail in section~\ref{sec: precache}.

\section{Precomputation and caching}\label{sec: precache}

\subsection{Vector coupling coefficient caching}

Profiling PANASh at run-time with tools like gprof reveals that the
vector-coupling coefficients dominate the compute cost. This is because each
matrix element requires many vector coupling coefficients, each taking many
operations to compute. But there is a finite number of inputs, and by the
organization of the nested loops, we can predict which subsets of inputs will be
called within some fixed block of time. This leads to two general strategies,
both involving the precomputation of vector coupling coefficients.

\subsubsection{Large agnostic cache}

First is the general approach of computing a large number of coefficients. This
functionality is built into the Wigner library I wrote. One can initialize a
large array of vector coupling coefficients and keep them in memory. There is
then a lookup function for accessing the values, and a fallback to computation
if the requested value falls outside of the available stored values. This method
can still significantly slow down calculations since the check of the array
bounds is expensive and hard for the compiler to optimize.

The Hamiltonian matrix elements are computed by coupling proton wave functions
to neutron wave functions. This requires Wigner 6-j symbols and no other
explicit vector coupling. These appear in both the transformed $pn$-interaction
and in the coupling of the $pn$ OBTD operators. The latter couples the angular
momentum of the component wave functions and therefore requires larger angular
momentum values. The 6-j symbol is
\begin{equation}\label{eq:6jneed}
  \begin{Bmatrix}
    J & j_{nf} & j_{pf} \\
    K & j_{pi} & j_{ni} 
  \end{Bmatrix}
\end{equation}
where $\bm J = \bm j_{nf} + \bm j_{pf}$.  Once the basis has been constructed, I
determine the exact maximum angular momentum couplings that will be required.
The maximum symbol is therefore set by $M = \text{max}(j_{n}, j_{p})$:
\begin{equation}\label{eq: max6j}
    \begin{Bmatrix}
    2M & M & M \\
    2M & M & M 
  \end{Bmatrix}.
\end{equation}
For large calculations, storing all symbols up to the symbol \eqref{eq: max6j}
requires $S=8(M+1)^6$ floating point (4) numbers. For $M=20$ that is
approximately $2.7$ GB of memory. Doubling to $M=40$ requires $152$ GB of
memory. Somewhat arbitrarily I chose $M=20$ as an upper limit for the pre-cached
symbols, and so: 
\begin{equation}
    M = \text{max}(j_{n}, j_{p}, 20).
\end{equation}

\subsubsection{Loop-optimized spooling}

The second strategy follows the general theme of this section, which is to be
clever about when each piece of data will be needed for the computation. Since
PANASh is a J-scheme code, the matrix eigenvalue problem is solved independently
for each $J$. This reduces the number of indices by one, so already the storage
requirement is reduced to $S=8(M+1)^5$. For $M=20$ that's 0.13 GB, already a
significant reduction from the $2.7$ GB before.

We can also improve the computational efficiency of accessing the cached data by
improving data locality. In other words, I will arrange the data in an array so
that values which are expected to be used sequentially are nearby in physical
memory. Computing the matrix elements of the Hamiltonian is the most expensive
operator in PANASh. I can examine the loop structure of this part of the
calculation to determine what order the 6-j symbols should be arranged in
memory. I call this process \textit{spooling} (see Appendix~\ref{sec:spooling}),
which is a more specific version of array flattening in computer science.

For the Hamiltonian matrix elements we need the symbols shown in
equation~\eqref{eq:6jneed}. In the general cache the 6-j symbols are stored in a
rank-6 array.  I construct a new flattened (rank-1) array called `sixjspool',
and loop over all its 5+1 arguments: $J$, $K$, $j_{pf}$, $j_{nf}$, $j_{pi}$,
$j_{ni}$. The loops are nested in order corresponding to the computation of the
Hamiltonian matrix elements. The order is
\begin{equation}
  j_{pf} < j_{nf} < j_{pi} < j_{ni} < K,
\end{equation}
where $j_{pf} < j_{nf}$ means that $j_{nf}$ is nested under $j_{pf}$; $j_{nf}$
will increment more frequently than $j_{pf}$. I therefore spool the rank-6 array
into the rank-1 array with the above index ordering.

\subsection{Solution transition densities}

In this section, I discuss the efficient calculation of the one-body transition
densities for the solutions wave functions obtained by PANASh. To be clear,
these are not the OBTD matrices used to compute the Hamiltonian matrix elements
but are the OBTD matrices of the solutions of the Hamiltonian. These are used to
compute the expectation values of operators on the solution wave functions.

The expressions for the one-body transition density (OBTD) matrices using PANASh
formalism are: 
\begin{align}\label{densities}
\rho_{ack}^{fi(p)} = (-1)^{J_i+k}[J_f][J_i]
  \sum_{p_fp_in_f} (-1)^{j_{pf}+j_{nf}}
  \begin{Bmatrix} j_{pf} & J_f & j_{nf} \\ J_i & j_{pi} & k \end{Bmatrix}
  \psi^f_{p_fn_f}\psi^i_{p_in_f}
  \rho_{ack}^{p_fp_i(p)}\\
\rho_{ack}^{fi(n)} = (-1)^{J_f+k}[J_f][J_i]
  \sum_{n_fn_ip_f} (-1)^{j_{pf}+j_{ni}}
  \begin{Bmatrix} j_{nf} & J_f & j_{pf} \\ J_i & j_{ni} & k \end{Bmatrix}
  \psi^f_{p_fn_f}\psi^i_{p_fn_i}
  \rho_{ack}^{p_fp_i(n)}.
\end{align} In these, we have already applied factors of
\(\delta_{nf,ni}\) in the first equation and \(\delta_{pf,pi}\) in the
second equation.

The scaling of this calculation can be understood by counting the orders of the
indices. There is an implicit loop on \(a, c, k, f\), and \(i\). See Table
\ref{tab: scaling1}.
\begin{table}[ht]
    \centering
    \caption[Scaling factors of shell model matrix elements]{Scaling of each index appearing in equations \eqref{densities} and
    typical values for their order-of-magnitude. The scaling parameters are: $n
  =$ number of single-particle levels, $N_k=$ number of couplings allowed by
angular momentum conservation, $N=$ number of wave functions for which
transitions are calculated, $m_p=$ number of proton basis factors, $m_n=$ number
of neutron basis factors.} \label{tab: scaling1}
    \begin{tabular}{l l l}
    \hline
    Index & Scaling & Order \\
    \hline
    a & n  & 10 \\
    c & n & 10 \\
    k & $N_k$ & 10 \\
    f & N  & \(10^2\) - \(10^3\) \\
    i & N & \(10^2\) - \(10^3\) \\
    \(p_f\) & $m_p$  & \(10^2\) - \(10^3\) \\
    \(p_f\) & $m_p$ & \(10^2\) - \(10^3\) \\
    \(n_f\) & $m_n$  & \(10^2\) - \(10^3\) \\
    \end{tabular}
\end{table}

The nominal compute complexity for the proton OBTD matrices is 
\begin{equation}
    C^{(p)} = N_kN^2m_p^2m_nn^2,
\end{equation}
where each symbol is explained in Table~\ref{tab: scaling1}. I will work with
the proton density explicitly. Equivalent arguments can be made for the neutron
OBTD by exchanging $p$ and $n$.  Assuming \(m_p\approx m_n\) (i.e. a similar
number of proton and neutron factors), then the complexity \(C = N_KN^2m^3n^2\).

Complexity is conserved, but we can often make some trade between compute
complexity and memory complexity. In this case, I see a way to reduce the
compute complexity at the cost of pre-computing one of the three sums: the
\(n_f\) sum occurs less frequently than the other two summed indices. I define: 
\begin{align}
P^{fi}_{kp_fp_i} = (-1)^{j_{pf}} \sum_{n_f} (-1)^{j_{nf}}
  \begin{Bmatrix}j_{pf} & J_f & j_{nf} \\ J_i & j_{pi} & k \end{Bmatrix}
  \psi^f_{p_fn_f}\psi^i_{p_in_f} \\
N^{fi}_{kn_fn_i} = (-1)^{j_{ni}} \sum_{p_f} (-1)^{j_{pf}}
  \begin{Bmatrix}j_{nf} & J_f & j_{pf} \\ J_i & j_{ni} & k \end{Bmatrix}
  \psi^f_{p_fn_f}\psi^i_{p_fn_i},
\end{align} 
where $\psi^i_{p_in_i}$ are the coefficients of the solution wave functions in
the PANASh basis $\{\ket{p}\ket{n}\}$.  From these, we obtain the much simpler
expression for the densities in terms of these factors: 
\begin{align}
\rho_{ack}^{fi(p)} = (-1)^{J_i+k}[J_f][J_i]
  \sum_{p_fp_i} P^{fi}_{kp_fp_i}
  \rho_{ack}^{p_fp_i(p)}\\
\rho_{ack}^{fi(n)} = (-1)^{J_f+k}[J_f][J_i]
  \sum_{n_fn_i} N^{fi}_{kn_fn_i}
  \rho_{ack}^{p_fp_i(n)}.
\end{align} 
The compute complexity of this calculation is reduced by a factor of \(m_{p}\)
or $m_n$, so that the new complexity is:
\begin{align}
    C^{(p)'} = N_kN^2m_p^2n^2,\\
    C^{(n)'} = N_kN^2m_n^2n^2.
\end{align}

\subsubsection{Overall speedup}

The compute complexity for \(N\) and \(P\) is spent ``upfront'', i.e.
beforehand and stored in memory. Each has a compute complexity of
\begin{equation}
    C^{(x)}_{\text{Upfront}} = N_kN^2m_x^3,
\end{equation}
where $x=n, p$.

To estimate the upfront cost of storing $P$ and $N$, we compare it as a fraction
of \(C'\): 
\begin{equation}
    \frac{C_{\text{Upfront}}}{C'} = \frac{m_x}{n^2}.
\end{equation} 
If \(m_x=1000\) and \(n=10\), then the upfront cost is about $10\times$ the density
compute cost.  The benefit of this large upfront cost comes from the overall
complexity decrease: 
\begin{align}
\frac{1}{\text{Speedup}^{(x)}} 
= \frac{C^{(x)'}+C_{\text{Upfront}}^{(x)}}{C^{(x)}} 
= \frac{N_kN^2m_x^2n^2 + N_kN^2m_x^3}{N_KN^2m_x^2m_{x'}n^2}
= \frac{n^2+m_x}{n^2m_{x'}}.
\end{align} 
For typical values of \(n\approx 10\) and \(m_x\approx100\), this is a
complexity reduction of 0.02. Under `ideal conditions' this means a speedup of
50. In general, if \(n\) dominates, the speedup goes like \(m_x'\); if \(m_x\)
dominates, the speedup goes like \(n^2\).

\subsubsection{Induced memory cost}

Whether this is a practical method also depends on the memory requirements of
storing \(P\) and \(N\). Storing all indices for \(P^{fi}_{kp_fp_i}\) would
require memory that scales like
\begin{equation}
    S = N_kN^2m_p^2.
\end{equation} 
For typical values, this could easily exceed \((10)(100^2)(1000^2)(4\cdot
10^{-9})\) GB \(\approx 400\) GB. This is way too much. But we can get around
this by computing subsets of \(P^{fi}_{kp_fp_i}\) on-the-fly/\textit{in-situ} in
a loop nest with the density calculation. If we share the loops $f$, $i$, and $k$,
then we are now dealing with 
\begin{align}
P^{(fik)}_{p_fp_i} = (-1)^{j_{pf}} \sum_{n_f} (-1)^{j_{nf}}
  \begin{Bmatrix}j_{pf} & J_f & j_{nf} \\ J_i & j_{pi} & k \end{Bmatrix}
  \psi^{(f)}_{p_fn_f}\psi^{(i)}_{p_in_f} \\
N^{(fik)}_{n_fn_i} = (-1)^{j_{ni}} \sum_{p_f} (-1)^{j_{pf}}
  \begin{Bmatrix}j_{nf} & J_f & j_{pf} \\ J_i & j_{ni} & k \end{Bmatrix}
  \psi^{(f)}_{p_fn_f}\psi^{(i)}_{p_fn_i} \\
\end{align} 
where the indices in parenthesis $(fik)$ are implicit based on the loop 
iteration and not stored. The storage scaling is now only \(m_x^2\),
e.g. something like $(1000^2)(4\cdot 10^{-9})$ GB $\approx 4$ kB.

\subsection{Improved computation of residual p-n interaction}

The preceding section explained in detail how we drastically improve the
efficiency of computing the OBTD matrices of our solution wave functions.  The
same approach is also applied to improve the efficiency of the Hamiltonian
matrix elements. This section explains the basic details but the principles are
the same as above.

The matrix elements of the pn-part of the Hamiltonian \eqref{eq:hpnme} can be
written in the simplified form:
\begin{equation}
\begin{split}
    \langle f | \h H^{(pn)}_J | i \rangle  
    &=(-1)^{j_{pi}+j_{nf}+J} 
     \sum_{K} 
     \begin{Bmatrix}
    J & j_{nf} & j_{pf} \\
    K & j_{pi} & j_{ni} 
    \end{Bmatrix} 
    \sum_{bd}
    (2K+1)
     \sum_{ac} 
    \rho^{p_fp_i}_{ac;K} W^{(pn)}_{ac,bd;K} \rho^{n_fn_i}_{bd;K} \\
    &=(-1)^{j_{pi}+j_{nf}+J} 
     \sum_{K} 
     \begin{Bmatrix}
    J & j_{nf} & j_{pf} \\
    K & j_{pi} & j_{ni} 
    \end{Bmatrix} 
    \sum_{bd}
    P_{bd;K}^{p_fp_i} \rho^{n_fn_i}_{bd;K}
\end{split}
\end{equation}
where the reduced one-body density matrix elements of the factor wave functions
$| x_\chi\rangle$ are defined as \begin{align}
     \rho_{ij;K}^{\chi'\chi(x)} \equiv \langle x_\chi' || \hat{\rho}^{(x)}_{ij;K} || x_\chi \rangle/\sqrt{2K+1},
\end{align}
and where the partial sum $P_{bd;K}^{p_fp_i}$ is defined as:
\begin{equation}\label{pstore}
\begin{split}
    P_{bd;K}^{p_fp_i} = (2K+1)
     \sum_{ac} 
    \rho^{p_fp_i}_{ac;K} W^{(pn)}_{ac,bd;K}.
\end{split}
\end{equation}
The compute cost of all Hamiltonian matrix elements $\langle f | \h H^{(pn)}_J |
i \rangle$ scales like \begin{equation}
    C=N_Km_p^2m_n^2n^4,
\end{equation} 
where $n$ is the number of single-particle orbits, $m_{(p/n)}$ is the number of
proton/neutron-subspace factors, and $N_K$ is the number of allowed angular
momentum combinations.  We pre-compute \eqref{pstore} at a compute cost of 
\begin{equation}
    C_{\text{Upfront}}=N_Km_p^2n^4,
\end{equation}
and memory cost
\begin{equation}
    S=N_km_p^2n^2.
\end{equation}
The remaining cost of the Hamiltonian matrix elements is 
\begin{equation}
    C' = N_K m_p^2 m_n^2 n^2.
\end{equation}
The total compute scaling is then 
\begin{equation}
    C_{\text{Upfront}}+C'=N_km_p^2n^2(n^2+m_n^2),
\end{equation}
which results in an overall speedup of
\begin{equation}
    \text{Speedup} = \frac{C}{C_{\text{Upfront}}+C'} = \frac{m_n^2n^2}{n^2+m_n^2}.
\end{equation}

\section{Joining one-body transition density matrices}

A key ingredient of the proton-neutron approximate shell model is the set of
one-body transition density (OBTD) matrices of the component wave functions.
OBTD matrices are used to calculate the interaction matrix elements of the
proton-neutron part of the Hamiltonian. It is common to read the density
matrices from multiple sources. There are both practical and physics-based
reasons for this. First, it is sometimes not practical to obtain \textit{all}
matrix elements in one calculation due to resource restrictions. Sometimes they
must be broken up into separate, smaller calculations. Second, for reasons
discussed in the following subsection~\ref{sec: accidentalzeros} it is sometimes
not possible to obtain all OBTD matrix elements from a fixed-M calculation.

We have an established a need to combine sets of OBTD matrix elements from
different sources, and so I have developed algorithms to do this in PANASh.  We
use another shell model code, {\tt BIGSTICK}, to calculate the reduced matrix elements
of the OBTD operators.  A reduced matrix element of a tensor operator is a way
to represent the matrix element of an operator without regard to the orientation
in space. This is accomplished with the Wigner-Eckart theorem
\cite{edmonds1957angular}. For a tensor operator $\hat{O}_{KM}$,
\begin{equation}\begin{split}\label{eqn: wigner}
    \bra{J_fM_f}\hat{O}_{KM}\ket{J_iM_i} &= 
        [J_f]^{-1}(J_iM_iKM|J_fM_f)\bra{J_f}|\hat{O}_k|\ket{J_i} \\
    &= (-1)^{J_f-M_f}\begin{Bmatrix} J_f & K & J_i \\ -M_f & M_K & M_i \end{Bmatrix}
        \bra{J_f}|\hat{O}_k|\ket{J_i},
\end{split}\end{equation}
where $[j] \equiv \sqrt{2j+1}$ and the six-argument array is the six-J symbol.
In the case of OBTD operators,
\begin{equation}\begin{split}
    \bra{J_f}| [\hat c^\dagger_a \otimes \tilde c_b]_K |\ket{J_i}
        = [J_f] (J_iM_iKM|J_fM_f)^{-1} \bra{J_fM_f}[\hat c^\dagger_a \otimes \tilde c_b]_{KM}\ket{J_iM_i},
\end{split}\end{equation}
where the fermion operators $\hat c$ create either proton or neutrons in pure or
mixed isospin states.  {\tt BIGSTICK} prints these matrix elements to file in a
plain text format described in Appendix~\ref{sec:obtdfmt}:
\begin{equation}
\rho^{fi}_{abK} = \frac{1}{\sqrt{2K+1} }\langle J_f || [ \hat{c}^\dagger_a \otimes \tilde{c}_b ]_K 
|| J_i \rangle.
\end{equation}

If we use multiple sources of OBTD matrix elements, we seek to find the joint
set of those matrix elements to provide all required combinations of $i, f, a,
c, k$:
\begin{equation}
  \{ \rho^{fi}_{ac; K} \}  = \{ \bra{\Psi_1^f} | \hat \rho_{ac; K} |
  \ket{\Psi_1^i} \} \cup \{ \bra{\Psi_2^f} | \hat \rho_{ac; K} | 
  \ket{\Psi_2^i} \}.
\end{equation}

\subsubsection{Level matching}

When PANASh is run, the user first provides a list of single particles orbits
$\{a: n_a, l_a, j_a\}$ and wave functions $\{i: E_i, J_i, \pi_i \}$. When the
OBTD files are read in, the wave functions may have slightly different values of
$E_i$, and in poorly converged solutions, slightly different $J_i$. PANASh first
performs a level matching routine which tries to identify each level in the OBTD
file to the reference levels. Some tolerance is set for the allowed difference
in energy levels: $5\cdot 10^{-6}\times E_i$. The level spins $J_i$ are forced
to be their nearest integer or half-integer values, and must match the reference
level. The parity of the states must also match.

\subsubsection{Read-in precedence}

Currently, as PANASh reads in new OBTD files, logic is applied to find matrix
elements which are missing and fill them in. Elements are `missing' if their
value is less than some tolerance $\epsilon = 5\cdot 10^{-6}$. The pseudo code
each time a new OBTD is read-in is:
\begin{equation}
    \{ \rho^{fi}_{ac; K} \} = 
    \begin{cases}
        \rho^{fi}_{ac; K}(\text{new}), & 
                \rho^{fi}_{ac; K}(\text{old}) < \epsilon < \rho^{fi}_{ac; K}(\text{new}) \\
        \rho^{fi}_{ac; K}(\text{old}), & \text{elsewhere}.
    \end{cases}
\end{equation}
All values less than $\epsilon$ are also forced to be zero.  The code for this
logic is something like:
\begin{lstlisting}[language=Fortran]
! Where data is missing, fill it in
where (abs(rho_old) < density_tol .and. abs(rho_new) > density_tol)
    !rho_new = rho_new
elsewhere
    rho_new = rho_old
end where    
\end{lstlisting}

In some cases which are fairly common, a phase difference exists between the old
and new matrix elements. This must be corrected for. This is discussed later in
section \ref{sec: phaseproblems}.

\subsection{Accidental zeros in the Wigner-Eckart formula}
\label{sec: accidentalzeros}

This section describes a symmetry of vector coupling coefficients which causes
the Wigner-Eckart theorem to lead us astray. This leads to the necessity to read
in multiple OBTD matrices from different solutions of the \schro equation.

A basic time-reversal symmetry of vector coupling coefficients
is~\cite{edmonds1957angular}:
\begin{equation}
    (j_a m_a j_b m_b | J M) = (-1)^{j_a+j_b-J}(j_a -m_a j_b -m_b | J -M).
\end{equation}
Consider the special case $m_a=m_b=M=0$. Then,
\begin{equation}
    (j_a 0 j_b 0 | J 0) = (-1)^{j_a+j_b-J}(j_a 0 j_b 0 | J 0),
\end{equation}
and we are restricted to
\begin{equation}
  (j_a 0 j_b 0 | J 0) = 
  \begin{cases}
    (j_a 0 j_b 0 | J 0), & j_a+j_b-J \text{ is even}\\
    0, & j_a+j_b-J \text{ is odd},
  \end{cases}
\end{equation}
since if $j_a+j_b-J$ is odd we have $X=-X$. This means that computing the
reduced density matrix element $\bra{J_f}|\hat{O}_k|\ket{J_i}$ with the
Wigner-Eckart theorem in an $M=0$ basis may give what is called an `accidental
zero'. In such cases, we must recalculate the reduced density matrix element in
the $M=1$ basis (since any $M$ will satisfy the theorem). (We cannot compute
only in the $M=1$ basis, since then we would be missing all states with $J=0$.)

Importantly, these accidental zeros only occur with even-A systems. This is
clear when considering that $J_i$ and $J_f$ are the total angular momenta of the
initial and final states of the system. An even number of particles always
couple up to an integer total angular momentum, while an odd number of particles
always couple up to a half-integer total angular momentum.

Our coupled-basis shell model calculations rely on the one-body transition
densities of the basis factors. The preceding argument implies that for even
numbers of protons or neutrons only, we must supply reduced density matrices
with both $M=0$ and $M=1$ wave functions. For odd numbers of protons or
neutrons, $M=1/2$ is sufficient.

\subsection{Phases inconsistencies between component wave functions}
\label{sec: phaseproblems}

We must carefully consider the phases of the wave functions used to compute the
component OBTD matrix elements. The overall sign of a solution to the \schro
equation is undetermined: if $\ket{\Psi_1}$ is an eigenstate of $\hat H$, then
so is $\ket{\Psi_2} = -\ket{\Psi_1}$. This phase carries over into the OBTD
matrix elements. If we use only one set of solutions of $\hat H$ to obtain the
OBTD matrix elements, then there is no problem. 

Dealing with phase differences is nontrivial since for two different sets of
matrix elements,
\begin{equation}
    \{ \rho_{ac; K}^{fi(1)}  \} 
    = \{ \bra{\Psi_1^f} | \hat \rho_{ac; K} | \ket{\Psi_1^i} \}
\end{equation}
and
\begin{equation}
    \{ \rho_{ac; K}^{fi(2)}  \} 
    =\{ \bra{\Psi_2^f} | \hat \rho_{ac; K} | \ket{\Psi_2^i} \},
\end{equation}
we can have three distinct possible phase signatures. First, note that each of
the four wave functions in a given comparison ($\Psi^f_1, \Psi^f_2, \Psi^i_1,
\Psi^i_2$) has an independent and essentially random sign, but only the signs of
the products $\Psi^f_1\Psi^i_1$ and $\Psi^f_2\Psi^i_2$ determine the overall
phase of a set of matrix elements determine by $f, i, a, c, K$. We can therefore
consider the matrix elements as belonging to blocks of fixed $i, f$, which I
will denote $(fi1)$ and $(fi2)$. Matrix elements from block $(fi1)$ must have
the same phase as block $(fi2)$. If solutions 1 and 2 are in phase or out of
phase, then
\begin{equation}
    \text{sign}(\rho_{ac; K}^{(fi1)} \cdot \rho_{ac; K}^{(fi2)}) = \pm 1.
\end{equation}
In the case of a negative phase signature, we simply substitute $\rho_{ac;
K}^{fi(2)} \to - \rho_{ac; K}^{fi(2)}$.  However, if one of the matrix elements
is missing due to accidental zeros (section \ref{sec: accidentalzeros}), then we
can have the situation that
\begin{equation}
    (\rho_{ac; K}^{fi(1)} \cdot \rho_{ac; K}^{fi(2)}) = 0.
\end{equation}

I construct a third array called the phase mask which is defined as:
\begin{equation}
    M^{(fi)}_{acK} = 
    \begin{cases}
        +1, & \rho_{ac K}^{(fi1)} \rho_{ac K}^{(fi2)} > \epsilon\\
        -1, & \rho_{ac K}^{(fi1)} \rho_{ac K}^{(fi2)} < -\epsilon\\
        0, & |\rho_{ac K}^{(fi1)} \rho_{ac K}^{(fi2)}| < \epsilon.
    \end{cases}
\end{equation}
A ``+1'' is found in cases where both matrix elements are present and in phase.
A ``-1'' is found in cases where both matrix elements are present and out of
phase. And importantly, a ``0'' is found in cases where one of the matrix
elements is missing (zero) from the one of the data sets but is present in the
other.

The phase mask array serves two purposes. The first is the trivial
identification of phase mismatches. If $M$ contains -1's, then the sign is
opposite between the two density matrix blocks, and the newer one is updated to
match the existing data. If $M$ contains +1's, no change is needed.

Under ideal conditions, entries would be either all 1's and 0's (signs match and
some missing matrix elements are filled in), or all -1's and 0's (signs must be
corrected for the missing matrix elements that are filled in). However, due to
rounding errors of very small matrix elements, it is routine to encounter a
third case: \textit{most} entries of $M$ are all the same sign and zeros, but a
few are of opposite signs: both 1's and -1's appear. I call this a phase
inconsistency.

Phase inconsistencies indicate some sort of problem with the density matrices
being analyzed. One possibility is that the density matrix results being read
in are not fully converged. Another possibility is that levels in the file have
been incorrectly identified. This is more likely for nearly degenerate states in
a region of high level density. In some cases, highly excited states with large
model spaces simply have such small amplitudes that rounding errors dominate.

When phase inconsistencies are encountered, it's best to reevaluate the data and
check for signs of non-convergence. PANASh will continue running despite the
presence of phase inconsistencies after printing appropriate warnings.
To continue, a phase must be selected. To choose a phase, I simply compute the
sum of the phase mask $M$, taking the phase of the majority of matrix elements:
\begin{equation}
\phi_{\text{inconsistent}} = \text{sign}(\sum_{acK}M_{acK}).
\end{equation}

Phase inconsistency or not, the phase $\phi$ simply multiplies the new density
matrix block before it is used to fill in the missing matrix elements in the
existing data.

\subsection{Binary format for one-body density matrices}

In this section, I describe the new format I designed for storing OBTD matrix
elements, and benchmark the results using code I wrote to convert between the
old and the new format. 

The number of OBTD matrix elements scales like $N^2n^2k$, where $N$ is the
number of wave functions, $n$ is the number of one-body orbits, and $k$ is the
number of allowed couplings. In a typical case, we might have $N=10^3$, $n=10$,
and $k=10$. This results in something like $10^9$ numbers or 4 GB of memory. The
standard format for storing the OBTD matrices was designed to be human-readable
and is therefore not very compact. It is also not very efficient to read and
write these files. I found this particularly hindering when running on a large
machine with a 24-hour runtime limit. I discovered that over an hour of that
time was being used just to read in the component OBTDs for the calculation. I was
motivated to find a more efficient data structure.

Tables \ref{tab:binsize} and \ref{tab:bintime} show some example times for a
fairly large OBTD matrix.  The examples are for the proton (matrices A and B)
and neutron (matrix C) component wave functions used for a PANASh calculation of
$^{79}$Rb in the $pfg$ valence space. There are $r=3,700$ of each type and $n=4$
one-body orbits (single-particle states). The cumulative time to read in these
three sets of density matrices from plain text format is roughly 58 minutes. By
switching to the binary density format, the time is only 5 minutes. Most of this
time is actually not reading the file, but parsing the sparse array into the
data structure used within PANASh. The raw IO time is only about 20 seconds for
all three files. The long IO time of the plain text file is in large part due to
the complexity of the parsing required.

\begin{table}[ht]
  \centering
  \caption[Binary density filesize]{Comparison of OBTD matrix file sizes using
  the standard human-readable format versus the simple binary format. The three
cases A, B, and C are three different OBTD densities. All three are in the pfg
model space. A and B are both $Z=0$, $N=14$ systems with $M=0,1$, respectively.
C is $Z=9$, $N=0$ with $M=1/2$. The columns are number of matrix elements in
millions (\#ME), Nominal storage for the matrix elements as kind=4 floats in
gigabytes (Nom.), the actual storage used by the plain-text formatted file
(Plain), the actual storage used by the binary formatted file (Plain), and the
reduction factor for using the binary format over the plain-text format
(reduction).}\label{tab:binsize}
  \begin{tabular}{*{6}{c}}
    \hline
    Density matrix & \#ME ($\times10^6$)& Nom. (GB) & Plain (GB) & Binary (GB) & Reduction \\
    \hline
    A              & 132  & 0.53     & 12.9       &    3.75     &   3.5\\
    B              & 244  & 1.95     & 22.5       &    3.90     &   5.8\\
    C              & 246  & 1.97     & 22.4       &    3.93     &   5.7
  \end{tabular}
\end{table}
\begin{table}[ht]
  \centering
  \caption[Binary density IO time]{Comparison of OBTD matrix I/O times using
  the standard human-readable format versus the simple binary format. The three
cases A, B, and C are three different OBTD densities. All three are in the pfg
model space. A and B are both $Z=0$, $N=14$ systems with $M=0,1$, respectively.
C is $Z=9$, $N=0$ with $M=1/2$.}\label{tab:bintime}
  \begin{tabular}{*{6}{c}}
    \hline
    Density matrix & \#ME ($\times10^6$)& Plain (s) & Binary (s) & Reduction \\
    \hline
    A              & 132  &     810      &   100  & 7.8 \\
    B              & 244  &     1400     &   110  & 13\\
    C              & 246  &     1300     &   100  & 13
  \end{tabular}
\end{table}

The plain-text format for OBTD as produced by the {\tt BIGSTICK} shell model code is
described in Appendix \ref{sec:obtdfmt}. It can be noted that a significant
number of characters are used to make the file easily readable. This comes at
the cost of significant storage cost for the files, as well as significant time
to read and write the files. 
The main source of improvement is simply using a binary-format (in Fortran,
`unformatted' files) and writing entire arrays with one command. In fact, these
two features are so efficient that it becomes faster to store all of the
nontrivial zeros in the sparse OBTD matrix which are omitted from the plain-text
format.

The conversion tool I wrote works by first reading in the the necessary inputs.
These are (1) labels of the states involved, (2) labels of the single-particle
orbits, and (3) the plain text density matrix. These are all read from the
(.dres) file in the usual way with a plain-text parsing code. Then, the number
of allowed matrix elements is counted. That is, the number of matrix elements
after conservation of angular momentum and parity are taken into account. For a
density matrix element
\begin{equation}
\rho^{if}_{ac; K}   = \bra{\Psi^f} | \hat \rho_{ac; K} |
  \ket{\Psi^i},
\end{equation}
that is all matrix elements which satisfy the triangle rules
$\Delta(J_i,K,J_f)$, $\Delta(j_a,j_c,K)$, and parity conservation
$\pi_i\pi_f=\pi_a\pi_c$.  Next, one-index arrays are allocated to hold this
number of elements for both the proton and neutron densities, and the matrix
elements are transferred using nested loops. The order of the nested loops and the
enforcement of the conservation rules takes this form:
\begin{lstlisting}[language=Fortran]
m = 0
do i = 1, N
  do f = 1, N
    do a = 1, n
      do b = 1, n
        check_parity(i, f, a, b)
        do K = kmin, kmax
          check_triangle(i, f, k)
          check_triangle(a, b, k)
          m = m + 1
          rec_p(m) = rho_p%states(i,f)%coupling(K)%operator(a,b)
          rec_n(m) = rho_n%states(i,f)%coupling(K)%operator(a,b)
        end do
      end do
    end do
  end do
end do
\end{lstlisting}     
Where `rec\_p' and `rec\_n' are the one-index arrays, previously allocated.  In
practice, the `kmin' and `kmax' are chosen to automatically satisfy the triangle
rules, so the `check\_triangle` subroutines are not needed.  Finally, four sets
of unformatted write statements are made. The pseudo code looks something like
this: 
\begin{lstlisting}[language=Fortran]
write(binfile) nstates, norbits, ncombo
do state = 1, nstates
  write(binfile) states(state)%E, states(state)%Ex, states(state)%J, states(state)%T
end do
do state = 1, norbits
  write(binfile) orbits(state)%i, orbits(state)%n, orbits(state)%l, orbits(state)%jx2
end do
write(binfile)rec_p
write(binfile)rec_n
\end{lstlisting}       
The read statement is equivalent. `rec\_p` and `rec\_n` contain the OBTD matrix
elements with `ncombo' number of kind=4 reals.  `states' and `orbits' are
Fortran derived types used to store the `nstates' wave function and `norbits'
single-particle orbits labels.

\section{Hybrid parallel implementation and performance}

I parallelized PANASh from its original serial version using a hybrid approach.
openMP is a shared memory specification for parallel programming that
automatically handles thread creation and work sharing. Generally, core
components of a code can be parallelized with openMP simply by placing directive
statements around do loops. The Message Passing Interface (MPI) is a distributed
memory framework that requires more careful implementation. It relies on
independent copies of the program communicating with each other to distribute
the work. By implementing both, a variety of architecture can be used more
efficiently.

\subsection{openMP}

I implemented a fairly crude parallelization of the matrix-matrix product in the
block-Lanczos algorithm of PANASh. The core operation which is parallelized is:
\begin{equation}
    \bm W = \bm H \bm V,
\end{equation}
where $\bm H$ is the Hamiltonian matrix and $\bm V$ is the block of Lanczos
vectors. The code for this operation (the in-memory-Hamiltonian version) is the
following:
\begin{lstlisting}[language=Fortran]
        !$OMP parallel do schedule(guided, 5)&
        !$OMP private(bra,pf,nf,pfj,nfj,sector2) &
        !$OMP private(ket,pi,pij,ni,sector4,phase,hij,a) &
        !$OMP private(thread_id) 
        do bra = brastart, brastop, 1
#ifdef _openMP
          thread_id = omp_get_thread_num()
#endif
          do ket = 1, bra - 1
            hij = ham(ket,bra)
            ! bra, ket: w(a,bra) = sum_ket H(ket, bra) * vk(a, ket) 
            do a = 1, blocksize
              w_dist(a, bra, thread_id) = w_dist(a, bra, thread_id) &
                    + hij * blvecs(a, ket, k)
            end do
            ! ket, bra: w(a, ket) = sum_bra H(ket, bra) * vk(a, bra)
            do a = 1, blocksize
              w_dist(a, ket, thread_id) = w_dist(a, ket, thread_id) &
                    + hij * blvecs(a, bra, k)
            end do
          end do ! ket
          hij = ham(bra,bra)
          do a = 1, blocksize
            w_dist(a, bra, thread_id) = w_dist(a, bra, thread_id) &
                    + hij * blvecs(a, bra,k)
          end do
        end do ! bra    
\end{lstlisting}
There are several things to note. First, the transpose of the Hamiltonian is
stored, so that the inner loop iterates consecutively through the row-major
array in memory. This significantly improves cache performance. Second, the $\bm
W$ array is fragmented into \lstinline{omp_num_threads()} pieces, indicated by
the final index of the rank-3 array. This allows each openMP thread to work on
its own partial sum without interfering with the others. Normally this could
more efficiently be accomplished with openMP's built-in sum-reduction directive,
but this tends to fail for very large arrays (more than $2^{31}$ elements).
Third, the bra-ket nested loops are upper triangular, taking advantage of the
Hermitian symmetry of the Hamiltonian.

Other sections of the code are also openMP parallel, such as the pre-computed
partial sums discussed in previous section, as well as computation of the
solution-OBTD matrices.

I provide some sample parallel scaling data to demonstrate typical parallel
performance of PANASh. The following calculations were done on a workstation
with 1TB of shared memory and two AMD EPYC 7643 48-Core Processors.  For a
benchmark case, I calculated the first 5 $J^\pi = 3^+$ states of Ce-132 with the
GCN5082 model.  The dimension is 128k and the block size is 10, iterating until
5 states are converged.  Time total includes reorthogonalization steps and
convergence checks. The total time depends on the total number of iterations
performed, which has some randomness depending on the initial pivot block. Thus,
the average time per iteration is a more reliable metric. Efficiency is the
ratio of MatMat speedup to thread count. 

\begin{table}[ht]
    \centering
    \caption[PANASh openMP scaling]{Performance of PANASh on a workstation computer with shared-memory architecture using openMP. }
    \label{tab:openmpscaling}
    \begin{tabular}{c c c c}
        \hline
        \multicolumn{4}{c}{Hamiltonian stored in-memory. Peak memory: 67 GB}\\
        openMP threads & Time total (s) & Time/Iter (s) & Efficiency  \\
        \hline
        1              & 2200           & 67              & 1.0   \\
        2              & 1200           & 36              & 0.93  \\
        4              & 740            & 24              & 0.70   \\
        8              & 380            & 12              & 0.70   \\
        16             & 210            & 6.8             & 0.62   \\
        32             & 130            & 3.9             & 0.54   \\
        64             & 88             & 2.9             & 0.36   \\
        96             & 75             & 2.3             & 0.30   \\
        \hline
        \multicolumn{4}{c}{Hamiltonian computed on-the-fly. Peak memory: 5 GB}\\
        openMP threads & Time total (s) & Time/Iter (s) & Efficiency  \\
        \hline
        64             &  470           &  11             &  -  \\
        96             &  340           &  14             &  -  \\
    \end{tabular}
\end{table}

\subsection{MPI}

I use MPI to distribute the top-level loop of the matrix-matrix product
previously discussed. The algorithm is currently designed assuming on-the-fly
matrix elements which does not require much memory compared to storing the
entire Hamiltonian. To make MPI practical for the in-memory solver, the
Hamiltonian would need to be scattered amongst the ranks rather than replicated
(broadcast) across all ranks, as is currently done. The benefit of this less
sophisticated parallel algorithm (besides ease of implementation) is that we can
take advantage of the Hermiticity of the Hamiltonian matrix, yields a nearly
factor 2 speedup.

As mentioned, the top level loop is broken up amongst the MPI ranks. Each rank
is responsible for a range of loop iterations. Hermiticity means we can skip
almost half of the total iterations, but this makes load balancing is less
straightforward. The approach I have adopted is to compute the a work-scaling
factor for each outer-loop iteration as:
\begin{equation}
    \text{nme}(\text{bra}) = \text{bra}(\text{bra} + 1)/2,
\end{equation}
which is the number of upper-triangular matrix elements in the bra$^{\text{th}}$
row. I compute the desired work per rank as
$(1/nranks)\sum_{\text{bra}=1}^{\text{dim.}}\text{nme}(\text{bra})$. Then for
each MPI rank, I add assigned rows (bra's) to the rank until the desired amount
of work is assigned. An example of this algorithm distributing the work of a
dimension 128,277 problem with 16 MPI ranks:
\begin{verbatim}
                   begin - end    (toal nme)
Rank   1 assigned      1 -  32069 (514226415)
Rank   2 assigned  32070 -  45353 (514243566)
Rank   3 assigned  45354 -  55546 (514236850)
Rank   4 assigned  55547 -  64139 (514230899)
Rank   5 assigned  64140 -  71710 (514260175)
Rank   6 assigned  71711 -  78555 (514285385)
Rank   7 assigned  78556 -  84849 (514235535)
Rank   8 assigned  84850 -  90708 (514297161)
Rank   9 assigned  90709 -  96211 (514310380)
Rank  10 assigned  96212 - 101415 (514225454)
Rank  11 assigned 101416 - 106365 (514257975)
Rank  12 assigned 106366 - 111095 (514295265)
Rank  13 assigned 111096 - 115632 (514332468)
Rank  14 assigned 115633 - 119997 (514262475)
Rank  15 assigned 119998 - 124209 (514299942)
Rank  16 assigned 124210 - 128277 (513558558)
\end{verbatim}

The memory scaling of this MPI algorithm for this example is roughly 4.5 + 1.4 N
(GB), where N is the number of MPI ranks. Of this 1.4 GB, about half are the
Lanczos vectors. The rest are pre-computed factors such as vector coupling
coefficients and OBTDs of the factor wave functions.

\begin{table}[ht]
    \centering
    \caption[PANASh MPI scaling]{Performance of PANASh on a workstation computer with shared-memory architecture using MPI. }
    \label{tab:mpiscaling}
    \begin{tabular}{c c c c c}
        \hline
        \multicolumn{5}{c}{Hamiltonian computed on-the-fly.}\\
        MPI ranks & Time total (s) & Time/Iter (s)    & Efficiency & Peak memory (GB) \\
        \hline
        1          &  15000         & 450             & 1.0  & 4.5\\
        16         &  1000          &  34             & 0.83  & 26 \\
        32         &  580           &  20             & 0.70  & 48 \\
        64         &  310           &  11             & 0.64  & 94 \\
        96         &  280           &  8.5            & 0.55  & 130 \\
    \end{tabular}
\end{table}

While the advantages of the PANASh code lie in its physics-based approximation
scheme, this chapter has shown how the computational aspects and implementation
details be a deciding factor for the success of a shell model method. The
performance effects of data structures, algorithms, and parallel programming can
easily add up to the total gains of the approximation itself. This concludes the
discussion of the computational aspects of PANASh.

\chapter{Statistical Properties of Nuclei}\label{ch:statistical}

This chapter is concerned with nuclear level densities and gamma-ray strength
functions, the two most important statistical properties of nuclei for the
subject of the next part of this dissertation: statistical nuclear reactions.
Nuclear level densities are the average number of levels available for a nucleus
to occupy per unit MeV. Gamma-ray strength functions are a more complicated
topic, but they are related to the average electromagnetic decay width, or
probability, as a function of the energy of the transition. In this context
``statistical'' means we are dealing with energy-averaged quantities that
describe typical behaviour of a nucleus without attention to specific states or
transitions. 

As will be discussed at length in Part~\ref{part2}, statistical nuclear
reactions fall under the theoretical umbrella of Hauser-Feshbach (HF) theory.
What we need to know for this chapter on statistical properties of nuclei is
that HF theory requires as input both nuclear level densities and gamma-ray
strength functions. In the absence of experimental data, broad studies of
nuclear reactions rely on systematic trends in these statistical quantities
which are fit to data for nuclei near stability. To improve such models, we look
to microscopic models like the shell model to provide theory predictions for
these reaction model inputs, especially where data are unavailable.

Both nuclear level densities (NLDs) and gamma-ray strength functions (GSFs) can
be directly calculated starting from a complete list of the nuclear wave
functions and their transition probabilities up to some maximum excitation
energy. This means a sufficiently large shell model calculation can provide
these statistical quantities by simply computing statistics on its solutions.

\section{Nuclear level densities}

Level densities can be thought of as a probability density function (PDF) for
the number of levels (bound states or resonances) of a nucleus between two
energies. For example, the cumulative number of levels as a function of
excitation energy $E_{ex}$, spin (total angular momentum) $J$, and parity $\pi$
of the levels is given by the cumulative level density (CLD):
\begin{equation}
  \text{CLD}(E_{ex}, J^\pi) = \int_0^{E_{ex}} \rho(E, J^\pi) dE,
\end{equation}
in terms of the level density $\rho(E, J^\pi)$. I say approximately because the
nuclear level density is a continuous approximation of the integer number of
levels. 

In energy regimes and for nuclei where we can count levels (experimentally or
from the shell model), the nuclear level density can itself be `approximated' as
the number of levels per energy bin of width $\Delta E$.  If each bin$(i)$ has a
domain $(E_i, E_i + \Delta)$, then we count the levels with energies $\tilde
E_j$ in each bin:
\begin{equation}
  \rho(E_i, J^\pi) \approx
  \frac{1}{\Delta E}\sum_{\tilde E_j \in \text{bin}(i)} 1.
\end{equation}
This will only work well where the level density is sufficiently high as to have
a statistically significant number of levels in each bin.

\begin{figure}[htb]
  \centering
  \includegraphics[width=0.6\textwidth]{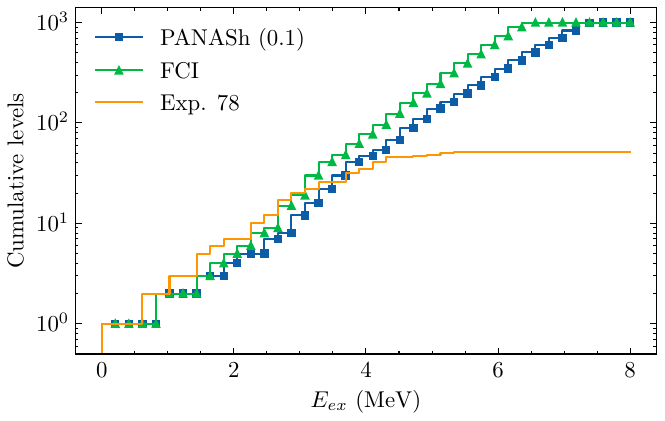}
  \caption[Cumulative level density of $^{78}$Ge]{Cumulative level density for $^{78}$Ge from experimentally reported
    levels \cite{capote2009ripl}, and using full configuration interaction (FCI)
    shell model, and our proton and neutron approximate shell model (PANASh)
    using 10\% of the proton and neutron subspaces.}
  \label{fig:smcld}
\end{figure}

In this section I present an example calculation of nuclear level densities
using both a full configuration interaction (FCI) shell model calculation and
using PANASh. The main figure to note is Figure~\ref{fig:smcld}. The case is
$^{78}$Ge, which has 51 experimentally measured levels \cite{capote2009ripl}. Of
these, only 12 have a complete level scheme, and 5 have assigned spin and
parity.  This highlights the need for theoretical predictions of the nuclear
level densities, which often have limited experimental data. 

The model space used is the $pfg$ model space ($f_{5/2},p_{3/2},p_{1/2},g_{9/2}$
valence orbitals above a $^{56}$Ni core) with the JUN45 interaction
\cite{honma2009new}. The FCI calculation includes all possible many-body
configurations in the model space. The $M^\pi=0^+$ calculation has dimension
$1,831,531$ and the $M^\pi = 0^-$ has dimension $1,828,324$. Each were solved
with Block Lanczos to obtain the 500 lowest states of each parity. The results
are shown in Figure~\ref{fig:smcld}. 

The same model and interaction was applied using our PANASh shell model code.
The proton and neutron subspace dimensions are both 701. This is trivially
solved even with an exact solver. The PANASh calculation presented uses 10\% of
each subspace: 70 proton and 70 neutron basis factors to compute the basis. All
allowed combinations of these factors are used. Again, the results are shown in
Figure~\ref{fig:smcld}. 

For both methods, the model reproduces the cumulative level density (CLD) below
about 3 MeV. Above this, the slope of the experimental CLD falls off. This
indicates above this many of the states have not been observed. Above about 6
MeV, both models run out of levels: each calculation targeted the lowest ~500
levels only.
The PANASh method systematically underestimates the FCI level density. The
missing states can be understood to be systematically shifted upward in energy;
the ground state converges most quickly, and, due to the variational principle,
the approximation of each state's energy is guaranteed to be greater than its
un-truncated value.

\section{Gamma-ray strength functions}

A gamma-ray strength function is a particular form of a simple quantity: the
probability for a highly excited nucleus to de-excite by emitting a photon of a
particular energy $E_\gamma$. In the shell model, this should be straightforward
to calculate since one can compute the transition probability between any two
states. Obtaining a gamma ray strength function needed by a reaction code should
therefore be a simple matter of knowing what averages to take and what
particular definition is needed. In this section I will tell a more complicated
story.

For statistical reaction codes the standard is to use a simple function
$f(E_\gamma)$ that describes the average, statistical probability for a nucleus
to decay by emitting a gamma photon with $E_\gamma$. The form of these functions
ignores the specific structure of individual states and resonances, and in
factor often ignores everything except $E_\gamma$. These functions have simple
parametric forms which are typically fit to systematic trends in measurable
quantities like the photo-absorption cross section, or the average total
radiative width in a given mass range. 

The goal of this section is to be able to compute gamma-ray strength functions
using the shell model which are suitable as inputs for statistical reaction
codes. As it will be shown, there is more than one definition or interpretation
of what exactly a gamma-ray strength function is and how it should be related to
measurements. I review the various definitions, then give my own derivation of
one of these definitions. I then compare various interpretations and argue for a
specific definition to be used as input for statistical reaction calculations
which is not the one used in recent literature. If my argument holds, it points
towards a significant increase in the the low-energy region of the gamma-ray
strength function as compared to the currently accepted prescription.

\subsection{Definitions}

I claim that so far there are at least three distinct definitions of gamma-ray
strength functions, which have been grouped together and often confused. The
most important definition for this work is the definition in terms of
\textit{transmission coefficients}, to be defined below implicitly in terms of a
photoabsorption cross section, and more fully explained later in
Chapter~\ref{ch:reactions}. This is the definition I will continually refer back
to because the purpose of gamma-ray strength functions (GSFs) in this work are
as inputs for modeling statistical nuclear reactions.

The second definition comes from efforts to relate the transmission coefficient
definition to some measurable observable. This was first done in terms of
photo-absorption or Coulomb excitation of a nucleus - in either case, a nucleus
in its ground state is excited by electromagnetic perturbation into a highly
excited state, by perhaps tens of MeV. The GSF can then be related directly to
the probability that the nucleus absorbs a fixed quanta of energy. It is then
assumed that this is related by time-reversal symmetry and the principle of
detailed balance to the probability for the same system to emit a photon of the
same energy. The problem with this approach is that it may ignore transitions
from the excited state to states other than the ground state. This is a
significant omission since the number of possible final states will grow
exponentially with the level density near the final state.

The third definition arises from efforts to relate the GSF to yet another
measurable observable. The class of experimental techniques known as the Oslo
method extracts gamma strength functions from coincidence measurements of
nuclear excitation energy and emitted gamma energy. This method improves over
ground-state excitation methods because it allows not only for decays to the
ground state, but decays to any energy lower than the excitation energy of the
initial state. This method also has its limitations. While the decay
probabilities obtained from Oslo-type measurements include proportionality to
the final state level density, they are normalized to one at each excitation
energy~\cite{larsen2019novel} and so are not sensitive to the level density near
the initial state. The raw results of the method yield a GSF with undetermined
overall normalization~\cite{midtb2021new}.

\subsubsection{Transmission coefficients}\label{sec:implicit}

Gamma-ray strength functions find their use in modeling of compound nuclear
reactions. I will postpone complete introduction of nuclear reactions until
Chapter~\ref{ch:reactions}, and present only the relevant definitions here.  The
(energy averaged) photoabsorption cross section $\sigma$ can be expressed in
terms of a transmission coefficient $\mathcal{T}_\gamma$ as:
\begin{equation}\label{cs}
  \langle \sigma^{XL}_\gamma \rangle = g \pi \lambdabar^2 \mathcal
  T^{XL}_\gamma,
\end{equation}
where $g$ is a (spin) statistical weight, and $XL$ is the multipole type and
order of the electromagnetic radiation. $\lambdabar = \lambda/2\pi = 1/k_\gamma$
is the reduced wavelength, which is related to the energy as $k_\gamma =
E_\gamma/(\hbar c)$.  For massive particles like neutrons, transmission
coefficients are directly related to average total-widths of the neutron
resonances $\Gamma_n$, and the average resonance spacing
$D$~\cite{thompson2006theory}:
\begin{equation}
    \mathcal T_n = \frac{2\pi\langle \Gamma_n \rangle}{D}.
\end{equation}
This comes from Hauser-Feshbach theory which averages over many resonances. The
probability of absorbing the particle into one of these resonances is
approximately the average total resonance width times the number of resonances
($1/D$).  For photons, the transmission coefficients are expressed in terms of
the \textit{gamma-ray strength function} $f$:
\begin{equation}\label{eq:tcoef}
  \mathcal{T}^{XL}_\gamma(E_\gamma) = 2\pi E_\gamma^{2L+1} f^{XL}(E_\gamma),
\end{equation}
which factors out a systemic energy dependence of the gamma widths. The origin
of this expression can be traced to the theory of photo-absorption of a nucleus
in terms of transition probabilities between individual levels which carry this
energy dependence.

\subsubsection{Formal strength functions and photo-absorption}

The implicit definition of the gamma-ray strength function (GSF) differs from
the more formal definition of a strength function~\cite{johnson2015systematics}:
\begin{equation}
  S(E_i,E_x) = \sum_f \delta(E_x-E_f+E_i) | \langle f | \hat{\mathcal{O}} | i
  \rangle | ^2,
\end{equation}
where $E_i$ and $E_f$ are the energies of the initial and final stats, and
$E_x=E_f-E_i$ is the energy of the excitation\footnote{This definition comes
from the study of \textit{sum rules}, which place physical limits on the maximum
value of these strength functions for certain
operators~\cite{blatt1991theoretical}.}. Instead, the GSF can be thought of as
related to the energy averaged strength function:
\begin{equation}
  E_\gamma^{2L+1}f^{XL}(E_\gamma) \propto \frac{1}{\Delta E}\int_{E_i-\Delta E/2}^{E_i+\Delta E/2} dE_i S(E_i,E_\gamma),
\end{equation}
where $\Delta E$ is the energy region of interest accessible by the transitions.
The Brink-Axel hypothesis implicit in the energy-independent definition of the
GSF requires that $S(E_i,E_\gamma)$ be independent of $E_i$.

We can compare these expressions to Ring and Schuck's
expression~\cite{ring2004nuclear,utsuno2015photonuclear} for photoabsorption of
dipole radiation:
\begin{equation}
    \sigma_{\text{abs}}(E_\gamma)=\frac{16\pi^3E_\gamma}{9\hbar c}S(E_i=0,E_\gamma).
\end{equation}

\subsubsection{The definition of Bartholomew}

Modern applications of the nuclear shell model to calculation of gamma-ray
strength functions
\cite{frauendorf2022evolution,naqvi2019nuclear,larsen2018enhanced,brown2014shellmodel,schwengner2013lowenergy}
nearly all refer to Bartholomew's 1973 definition
\cite{bartholomew1973gammaray}. Bartholomew's perspective is from that of an
experimentalist trying to measure GSF's, in a time where photo-excitation was
the main way to do so. The definitions therein are not derived, but stated as:
``the distribution, as a function of $\gamma$-ray energy, of the average reduced
width for transitions of a particular multipole type $XL$'':
\begin{equation}\label{bartup}
  \overrightarrow{f}^{XL}_{fiJ}(E_\gamma) = E_\gamma^{-(2L+1)} \bar{\Gamma}^{XL}_{fiJ}(E_\gamma)\rho_J(E_f),
\end{equation}
where the transition is upward from $i\to f$ ($E_f > E_i$), absorbing a gamma
energy of $E_\gamma$. Usually $i$ is the ground state.  The average radiative
width $\bar \Gamma_{fiJ}$ is averaged over large numbers of levels of the same
spin and parity near $E_f$.
\begin{figure}
  \centering
  \includegraphics[width=0.4\textwidth]{part1/figures/gsf/gsf_up}
  \includegraphics[width=0.4\textwidth]{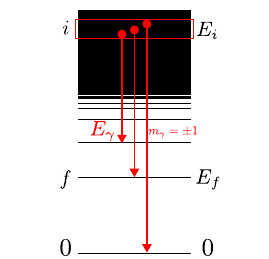}
  \caption[Nuclear photo-absorption and emission]{Photo-absorption (left) of an unpolarized beam of photons with energy
    $E_\gamma \pm \Delta E$ by a nucleus in its ground state. Photo-emission
    (right) of a nucleus shortly after absorbing an unpolarized beam of photons.}
  \label{gsf_both}
\end{figure}

For compound nuclear reactions we need not the upward GSF, but the downward one,
which can be used to describe the decay of a compound nucleus.  Modern works
have cited Bartholomew's definition for \textit{the strength function for decay
  of levels of spin $J$ within unit energy interval at $E_i$ to a state $E_f$ by
emission of radiation type $XL$}\cite{bartholomew1973gammaray}:
\begin{equation}\label{bartdown}
  \overleftarrow{f}^{XL}_{fiJ}(E_\gamma) = E_\gamma^{-(2L+1)} \bar{\Gamma}^{XL}_{fiJ}(E_\gamma)\rho_J(E_i),
\end{equation}
where now the transition is $E_i > E_f$. The average is over a large number of
initial states near $E_i$; $E_i$ is fixed and $E_f$ describes a variable state.
To obtain an energy-independent strength function, one needs to either sum or
average over final states. 

In his PhD thesis, Zeiser points out \cite{zeiser2021uncertainty}(pp.9-11) that
\eqref{bartdown} can be explained by applying the \textit{principle of detailed
balance}, which says that:
\begin{equation}\label{pdb}
  T_{i\to f} = \frac{\rho_f}{\rho_i}T_{f \to i}.
\end{equation}
Zeiser thusly argues that Bartholomew's two definitions are linked.  Equation
\eqref{pdb} comes from time-dependent perturbation theory, in particular Fermi's
Golden rule. So I will briefly introduce it here. Fermi's Golden
Rule\footnote{Actually, he called it ``Golden Rule No. 2''
\cite{orear1950nuclear}}, as it is commonly called\footnote{Although, Fermi
cites the rule from Schiff's textbook \cite{schiff1968quantum} on quantum
mechanics.} plays an important role in the description of nuclear decay. It
describes the transition probability per unit time of a quantum system from an
initial state $i$ to some closely spaced group of final states
$f$\cite{schiff1968quantum}:
\begin{equation}\label{gr1}
  T_{i\to f} = \frac{2\pi}{\hbar} |H'_{fi}|^2\rho_f,
\end{equation}
where $H'$ is the perturbative operator leading to the transition, and $\rho_f$
is the density of states near $f$. This approximation comes directly from
time-dependent perturbation theory, with the following assumptions: (1) there is
a group of states $f$ that have nearly degenerate energies, and for which the
matrix element is roughly constant; (2) the level density $\rho(f)$ is also
sufficiently independent of $f$.

\subsubsection{Oslo-measurement formula}

The following expression is an interpretation of~\eqref{bartdown}, which I will
call the Oslo-measurement formula, since it was introduced to account for
measurements made with the Oslo method in recent shell model calculations of the
gamma-ray strength
function~\cite{frauendorf2022evolution,naqvi2019nuclear,larsen2018enhanced,brown2014large,schwengner2013lowenergy}:
\begin{align}
    {f}^{(M1)}_{\text{Oslo}}(E_i,E_\gamma) = 
    \frac{16\pi}{9(\hbar c)^{-3}}\langle B(E_\gamma) \rangle_i \rho(E_i),
\end{align}
where $\langle B(E_\gamma)\rangle_i$ is the average B-value (reduced matrix
elements) and can be related to the average radiative width (the details will be
explained later).  Because this formula has been used in the context of the Oslo
method of measuring gamma-ray strength functions, it has been interpreted in a
particular way.  Midtbo provides a derivation of this GSF in his
dissertation~\cite{midtbo2019lowenergy} (Appendix A, pp. 147-150), starting from
Bartholomew's expression of the average total radiative width as an integral of
the gamma-ray strength function and the level densities at both the initial and
final states. That is,
\begin{align}
  \langle \Gamma(E_i,J,\pi)^{XL} \rangle
  &= \int_0^{E_i} \frac{E_\gamma^{2L+1}f^{XL}(E_i,E_\gamma,J,\pi)}
  {\rho(E_i,J,\pi)}\sum_{J_f=J-L}^{J+L}\rho(E_f,J_f,\pi_f)dE_\gamma.
\end{align}

In the Oslo method, gamma energies $E_\gamma$ are measured in coincidence with
the nuclear excitation energy $E_x=E_i$ and binned into a large matrix of decay
probabilities $P(E_i, E_\gamma)$:
\begin{equation}
    P(E_i, E_\gamma) \propto \mathcal{T}(E_\gamma)\rho(E_f)
\end{equation}
Importantly, the matrix is normalized for each
$E_i$~\cite{schiller2000extraction}:
\begin{equation}
    \sum_{E_\gamma} P(E_i, E_\gamma) = 1.
\end{equation}
This decay matrix is in turn convoluted into a product of the final state
nuclear level density and a gamma-ray strength function.  The average B-value is
computed by sorting the transitions into 100 keV bins on the initial energy
$E_i=E_x$ and the transition energy $E_\gamma = E_i-E_f$, analogous to the
probability matrix $P(E_i,E_\gamma)$, and dividing by the number of transitions
in each two-dimensional bin, or `pixel'~\cite{brown2014large}.

\subsection{Derivation of the upward strength function}

To understand the origin of Bartholomew's expression (at least the
\textit{upward} definition), I follow Blatt and Weisskopf's (BW) text
\cite{blatt1991theoretical}.  The following argument roughly follows chapter
XII, sec. 7 discussing the nuclear photoeffect, and leads to the derivation of
the photo-absorption cross section. To obtain the definition of Bartholomew
\eqref{bartup}, I then relate the cross section back to the strength function
defined in Section \ref{sec:implicit}.

First, BW restate that the probability for excitation of a nucleus from the
ground state to some definite state $f$ is given by the beam intensity
$S(E_\gamma)$ times the spontaneous emission probabilities $T$, given in
equations BW(3.25) and BW(3.21), respectively.  It is assumed that the photon
beam is not monochromatic. It has an intensity $S(E_\gamma)$ exciting many
states in a region $\Delta E$ around $E_\gamma=E_f$.  The
unpolarized\footnote{By this we mean that the photons have random spin
alignment.} light will have $m=\pm1$.  The probability of excitation by
multipole radiation type $XL$ is (BW(3.25)) then:
\begin{equation}
  A^{XL} = \frac{\pi^2}{2k_\gamma^2}(2L+1)S(E_\gamma) [T^{XL}(m=-1) +
  T^{XL}(m=+1)],
\end{equation}
where $k_\gamma = E_\gamma/(\hbar c)$. The constant factor is from normalizing
the flux to the particular flux corresponding to one photon per vibration of the
field at order $L$ (see BW pp. 809-811). In our notation the reduced transition
probability is (equivalent of BW(3.21)): 
\begin{equation}\label{eq:emtransprob}
    T^{XL}_{fi} = \frac{8\pi}{\hbar}\frac{(L+1)}{ L[(2L+1)!!]^2}
    \left ( \frac{E_\gamma}{\hbar c} \right ) ^{2L+1} B(XL; i \to f),
\end{equation}
where $B$ is the reduced matrix element (B-value), averaging over all
orientations:
\begin{equation}
    B(XL; i \to f) = \frac{1}{2J_i+1}|\bra{\Psi_f}|\mathcal{M}_{XL}|\ket{\Psi_i}|^2.
\end{equation}

Second, BW elaborate that with an incident gamma beam with a spread of energies,
many states $f$ will be excited. Then, the total excitation probability is a sum
over those states, which can be approximated as an ensemble average:
\begin{align}\label{theapprox}
  A^{XL}_{tot} = \sum_{E_f=E_\gamma}^{E_\gamma+\Delta E} A^{XL}_{0\to f}
  \approx \langle A^{XL}_{0\to f} \rangle_{av} \rho_J(E_f) \Delta E,
\end{align}
where $\Delta E$ is the beam width and $\rho_J = D_J^{-1}$ is the level density
of states near $f$ which are populated by the photo-excitation. The average is
over the final states $f$.
\begin{figure}
  \centering
  \includegraphics[width=0.4\textwidth]{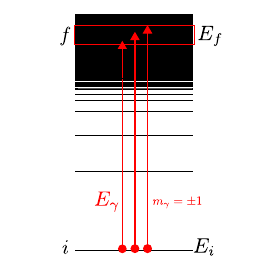}
  \caption[Nuclear photoabsorption]{Photo-absorption of an unpolarized beam of
    photons with energy $E_\gamma \pm \Delta E$ by a nucleus in its ground
    state. The total probability of absorption is a sum over transition
    probabilities to states in the energy bin near $E_f$.}
  \label{gsf_up}
\end{figure}

The approximation~\eqref{theapprox} is only valid if the average transition
probability to the group of states $f$ has low variance, and the level density
does not vary too rapidly. (I.e. law of large numbers; the sum is the average
times the number in the sum, not valid for  `long-tailed` distributions.)
Similar arguments take place to arrive at Fermi's golden rule~\eqref{gr1} from
time-dependent pertubation theory~\cite{schiff1968quantum}, with similar
constraints. In this context, however, we do not \textit{need} this
approximation if in fact we know all of the states $f$. In deriving a modern
definition of the GSF, I will drop this approximation.

Finally, to find the photo-absorption cross section, BW divide the excitation
probability by the flux: number of photons in the beam per area per second,
$S(E_\gamma)(\Delta E/\hbar)$.
\begin{align}\label{avgderive}
 \langle \sigma^{XL}_{abs} \rangle (E_\gamma)
 = \frac{A^{XL}_{tot}}{S(E_\gamma)(\Delta E/\hbar)}
 \approx \frac{\pi^2}{k_\gamma^2}(2L+1)\hbar \langle T^{XL}_{0\to f}
 \rangle_{av} \rho_J(E_\gamma).
\end{align}
The factor 1/2 was combined with the sum over both values of $m$.  This matches
equation (49) of Carpenter \cite{carpenter1962electricdipole}, p.23, up to a
statistical factor $g$. Note also that $E_f=E_\gamma$.

To relate \eqref{avgderive} to the GSF, we take the definition \eqref{cs}, while
summing over the final states spins $J_f$ and averaging over the photon spins
$s$ to get the absorption cross section:
\begin{equation}\label{csabs}
  \langle \sigma^{XL}_{abs} \rangle(E_\gamma)
  = \frac{1}{w(s)}\sum_s\sum_{J_f} g(J_f,s) \frac{\pi}{k_\gamma^2}
  2\pi E_\gamma^{2L+1} f^{XL}(E_\gamma),
\end{equation}
where $w(j)$ is the number of states accessible by the spin (angular momentum)
$j$. Only the spin factor $g$ depends on $J_f$ and $s$.  This spin factor is
proportional to the number of accessible states of the final level $J_f$, and
inversely to the number states formed by coupling $s$ and $J_i$
\cite{blatt1991theoretical}:
\begin{align}\label{gdef}
  g = \frac{w(J_f)}{w(s)w(J_i)}.
\end{align}
(A nice trick for counting angular momentum couplings is to remember that the
number of states, i.e. the dimension, is conserved between the coupled and
uncoupled basis. This is why the denominator of \eqref{gdef} is the product of
$w(s)$ and $w(J_i)$.) We have the constraint $\bf J_f = \bf J_i + \bf s +\bf L$,
where $L$ is the orbital angular momentum of the projectile. Generally
$w(j)=2j+1$, counting up the magnetic substates $m$ in the usual way. In our
case, $s=1$, but for massless photons only $m=\pm1$ are allowed, so $w(s)=2$.
Evaluating the average and sum in \eqref{csabs} for \eqref{gdef}, we obtain:
\begin{equation}
  \frac{1}{2}\sum_s\sum_{J_f} g = \frac{1}{2}\sum_s\sum_{J_f} \frac{2J_f+1}{2(2J_i+1)}
  = \frac{1}{2}(2L+1);
\end{equation}
This required $\sum_{J_f}(2J_f+1)=(2L+1)(2S+1)$ from \cite{blatt1991theoretical}
where $\bf S=L+s$. Thus, the photoabsorption cross section for unpolarized
radiation of multipole type $XL$ is:
\begin{equation}\label{defavg}
  \langle \sigma^{XL}_{abs} \rangle(E_\gamma)
  = (2L+1) \frac{\pi^2}{k_\gamma^2} E_\gamma^{2L+1}
  \overrightarrow{f}^{XL}(E_\gamma).
\end{equation}
Using $\hbar T = \Gamma$ and equations \eqref{avgderive} and \eqref{defavg}, we
have derived Bartholomew's gamma-ray strength function for absorption:
\begin{equation}\label{bart2}
  \overrightarrow{f}_{0\to f}^{XL}(E_\gamma)
  = E_\gamma^{-(2L+1)} \langle \Gamma^{XL}_{0\to f}
  \rangle_{av} \rho_J(E_\gamma).
\end{equation}

Undoing the approximation as an ensemble average, this can also be written more
explicitly as:
\begin{align}\label{eq:gsfupsum}
  \overrightarrow{f}_{0\to f}^{XL}(E_\gamma)
  &= E_\gamma^{-(2L+1)} 
  \frac{1}{\Delta E} \sum_{E_f=E_\gamma}^{E_\gamma+\Delta} \Gamma^{XL}_{0\to f}\\
  &=  \frac{8\pi(L+1)}{ L[(2L+1)!!]^2}
    \left ( \frac{1}{\hbar c} \right ) ^{2L+1}
  \frac{1}{\Delta E} \sum_{E_f=E_\gamma}^{E_\gamma+\Delta}
   B(XL; 0 \to f).
\end{align}
This form avoids any possible confusion about the definition of the level
density in equation~\eqref{bart2}.

In summary, the photo-absorption strength function describes the total width
from the ground state to an excitation energy near $E_f=E_\gamma$, assuming
there are many nearby partial widths contributing. This is a quantity that is
proportional to the level density near the final state. That is clear from the
form~\eqref{bart2}. The only energy dependence is from the energy dependence of
the level density, and any residual energy dependence in the reduced $B$ values.
The former grows exponentially, while the $B$-values are often assumed to be
energy-independent according to the Brink-Axel
hypothesis~\cite{brink1955aspects, axel1962electric}. However, shell model
studies have shown that the Brink-Axel hypothesis is not quite
true~\cite{johnson2015systematics, herrera2022modified}.

\subsection{Return to strength functions}

Equation~\eqref{eq:gsfupsum} is consistent with the form of the strength
function expression for the photoabsorption cross section~\cite{ring2004nuclear,
utsuno2012shape}:
\begin{equation}
  \sigma_{\text{abs}}(E_\gamma) = \frac{16\pi^3E_\gamma}{9\hbar c}\sum_f B(E1;
  0\to f)\delta(E_\gamma-E_f+E_0),
\end{equation}
since if we select $L=1$ and substitute $k_\gamma = E_\gamma/(\hbar c)$
into~\eqref{defavg} and using~\eqref{eq:gsfupsum} we get:
\begin{equation}
  \langle \sigma^{E1}_{abs} \rangle(E_\gamma)
  = 3  
  \frac{16\pi^3E_\gamma}{ 9\hbar c}
  \frac{1}{\Delta E} \sum_{E_f=E_\gamma}^{E_\gamma+\Delta}
   B^{E1}(0 \to f).
\end{equation}
The factor of 3 comes from the assumption of unpolarized photons.

\subsection{Photo-emission from an excited state}

\begin{figure}[htb]
  \centering
  \includegraphics[width=0.3\textwidth]{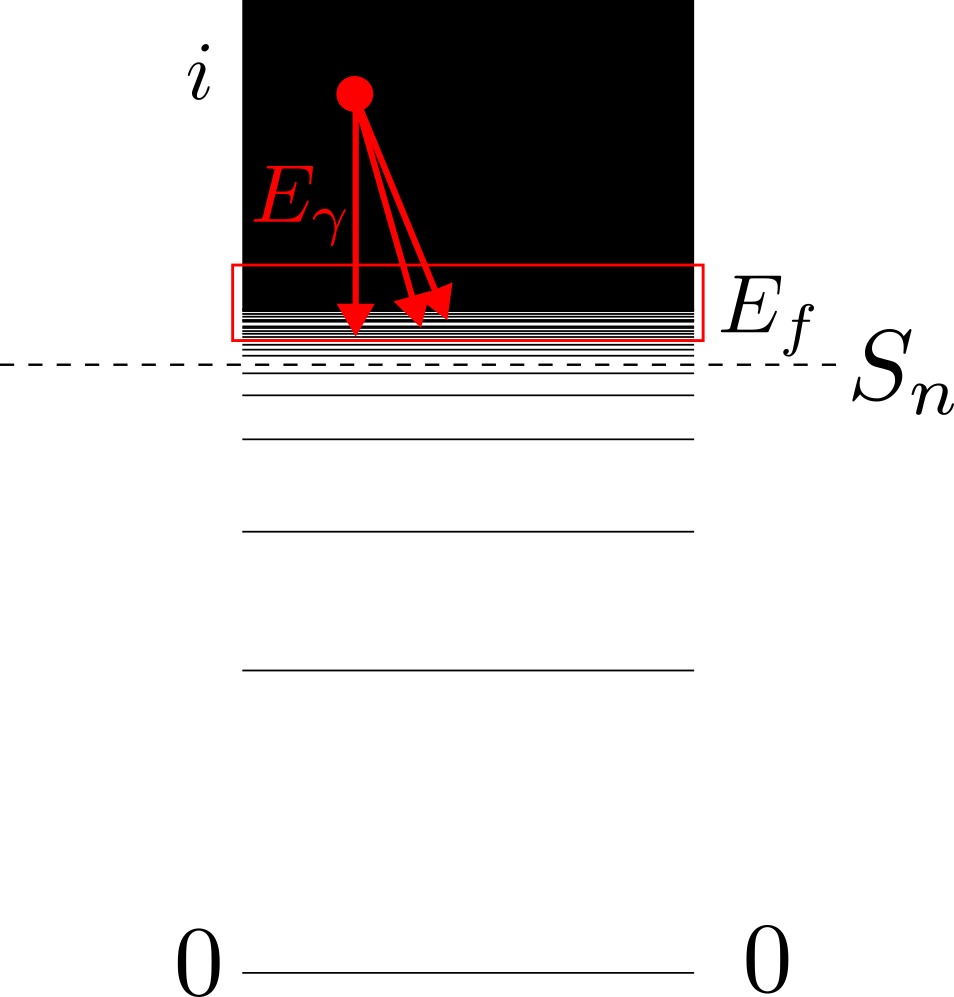}
  \caption[Decay of a single state]{Photo-emission from a single
    state $i$ to a bin near $E_f$. The total probability of decay is a sum over transition
    probabilities to states in the energy bin near $E_f$. $S_n$ is the neutron separation energy around which the level density is usually high enough for a statistical description.}
  \label{fig:statedown}
\end{figure}

So far we have only discussed photo-absorption. What about photo-emission from a
compound nucleus? In particular, what is the gamma-ray strength function used to
calculate a transmission coefficient for decay from an initial state $i$? See
Figure~\ref{fig:statedown}.
If we are in the continuum description of statistical decay, then the HF
gamma-decay probability (to be defined in the next chapter) is proportional to
the transmission coefficient times the level density near the final state.
Recalling that the gamma-ray transmission coefficient should be written in terms
of the gamma-ray strength function, we can write:
\begin{equation}\label{eq:hfdecay}
    \mathcal{T}^{XL}_\gamma(E_\gamma=E_i-E_f)\rho(E_f)\Delta E
    = 2\pi E_\gamma^{2L+1} f^{XL}(E_\gamma)\rho(E_f)\Delta E.
\end{equation}
From a microscopic perspective, the gamma-decay probability for a state $i$ is
proportional to the total decay width:
\begin{equation}\label{eq:statewidth}
    2\pi\Gamma_i = 2\pi\sum_{f\in E_f} \Gamma^{XL}_{i\to f}
    = 2\pi\langle \Gamma_{i\to f}\rangle_f\rho(E_f)\Delta E.,
\end{equation}
where $f\in E_f$ means all final states $f$ within $\Delta E/2$ of $E_f$.  And
so we can write down an expression for the photo-emission gamma-ray strength
function by equating the two numerators:
\begin{align}\label{eq:bavg}
    {f}^{XL}(i,E_\gamma) &= 
    E_\gamma^{-(2L+1)} \langle \Gamma_{i\to f}\rangle \\
    &=  \frac{8\pi(L+1)}{ L[(2L+1)!!]^2}
    \left ( \frac{1}{\hbar c} \right ) ^{2L+1}
    \frac{1}{N_f}\sum_{f\in E_f}
   B^{XL}(i \to f)\delta_{\Delta E}(E_f - E_i+E_\gamma),
\end{align}
where the `softened' delta function $\delta_{\Delta E}(x)$ enforces the relation
$x = 0 \pm \Delta E/2$, and $N_f$ is the number of final states accessible.
Finally, to compute a `Brink-Axel' gamma-ray strength
function~\cite{brink1955aspects,axel1962electric} independent of the initial
energy, I average over all initial states above some minimum for the sum to have
good statistics, e.g. $i>100$.  This type of gamma-ray strength function is
illustrated in Figure~\ref{fig:statedown}.

To calculate what is measured in photo-absorption experiments (i.e. proportional
to the total level width), we must multiply~\eqref{eq:bavg} by the number of
accessible final states $\rho(E_f)$ to get a new function $F(i,E_\gamma)$:
\begin{align}\label{eq:firestone}
    {F}^{XL}(i,E_\gamma) &=
        {f}^{XL}(i,E_\gamma)\rho(E_f)\\
        &= \frac{8\pi(L+1)}{ L[(2L+1)!!]^2}
            \left ( \frac{1}{\hbar c} \right ) ^{2L+1}
            \frac{1}{\Delta E}
            \sum_{f\in E_f}
   B^{XL}(i \to f)\delta_{\Delta E}(E_f - E_i+E_\gamma) \label{eq:firestone2}
\end{align}
Some regard ${F}^{XL}(i,E_\gamma)$ as the `photon-strength function' and
${f}^{XL}(i,E_\gamma)$ as the `gamma-ray strength
function'~\cite{firestone2020deconvolution}, but this is not widespread.

Physically, equation~\eqref{eq:firestone2} is expected to have a giant dipole
resonance when the transition is of $E1$ type~\cite{utsuno2015photonuclear,
brink1955aspects, axel1962electric} and $i$ is the ground state, which is often
modeled with a Lorentzian shape.  However, it is common practice in
Hauser-Feshbach codes to instead model ${f}^{XL}$ with Lorentzian type
functions, fit to experimental data like average total radiative
widths~\cite{ormand2021monte, koning2017talys1}.

\subsection{Photo-emission to a final state}

\begin{figure}[htb]
    \centering
    \includegraphics[width=0.8\textwidth]{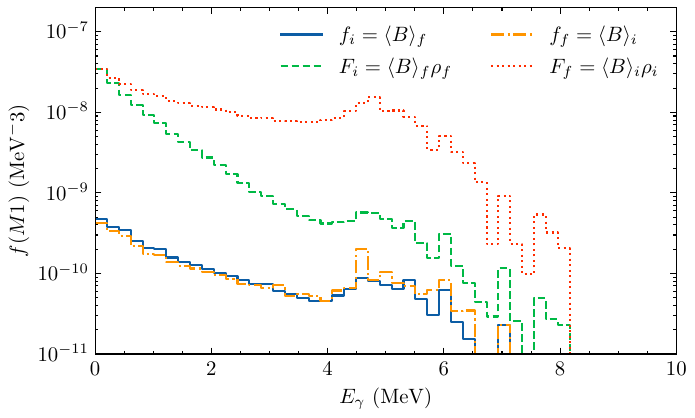}
    \caption[Comparison of photon strength function methods]{Calculated M1 gamma-ray strength function for $^{94}$Sr computed using an approximate shell model with the \textit{glepn} interaction~\cite{mach1990mesonexchange}: a comparison of gamma-ray strength functions between a single state and an energy bin, depending on the direction of the decay. $F_i$ is a decay from a state $i$ to a bin $E_f$ yielding a $E_\gamma$ transition. $F_f$ is the reverse: decay from a bin near $E_i$, downward $E_\gamma$, to state $f$.}
    \label{fig:sr94updown}
\end{figure}

What about Bartholomew's formula for decay of levels near $E_i$ to a final state
$f$? That is, $\overleftarrow{f}^{XL}(f,E_\gamma) = E_\gamma^{-(2L+1)}\langle
\Gamma_{i\to f}^{XL}(E_\gamma)\rangle_i \rho(E_i)$, which corresponds to the
situation depicted in the right side of Figure~\ref{gsf_both}.  I propose the
following interpretation of the Bartholomew formula:
\begin{align}\label{eq:bartdownnew}
  {F}^{XL}(f, E_\gamma) 
  &= E_\gamma^{-(2L+1)} \langle \Gamma^{XL}_{i\to f}\rangle_i\rho_J(E_i)\\
  &= \frac{8\pi(L+1)}{ L[(2L+1)!!]^2}
            \left ( \frac{1}{\hbar c} \right ) ^{2L+1}
            \frac{1}{\Delta E}
            \sum_{i\in E_i}
            B^{XL}(i \to f)\delta_{\Delta E}(E_f - E_i+E_\gamma).
\end{align}
This is the total strength from many states near $E_i$ to a final state $f$.
This is in contrast to equation~\eqref{eq:firestone2}, which is a decay from a
specific state $i$ to a bin near $E_f$, shown in Figure~\ref{fig:statedown}. The
state-independent GSF $F(E_\gamma)$ is obtained by an average over all final
states. I have now defined four gamma-ray strength functions in this $f_x,
F_x=f_x/\rho$ notation. To obtain a function which depends only on the gamma
energy, we need to take one final average over the remaining free variable.
These are given in Table~\ref{tab:defgsf}.
\begin{table}[htb]
\centering
\caption[GSF definitions]{The various gamma-ray strength functions defined to far and the final average that must be taken to give the Brink-Axel equivalent GSF. $F_i$ is the upward Bartholomew formula if $i=0$ which can be related to the photoabsorption cross section. $F_f$ is the downward Bartholomew formula.}
\label{tab:defgsf}
\begin{tabular}{r r l c}
\hline
    Formula & GSF & Physical description & Final average \\
    \hline
    \eqref{eq:bavg} & $f_i = f(i, E_\gamma) $ & Average B-value from initial states & All initial states $i$ \\
    \eqref{eq:firestone} & $F_i \equiv F(i, E_\gamma)$ & Total strength from initial state & All nonempty bins $E_i$\\
    - & $f_f\equiv f(f,E_\gamma)$ & Average B-value to final states & All final states $f$\\
    \eqref{eq:bartdownnew} & $F_f\equiv F(f,E_\gamma)$ & Total strength to final state & All nonempty bins $E_f$
\end{tabular}
\end{table}
A comparison of the two expressions for both $f_x$ and $F_x=f_x\rho$ is given in
Figure~\ref{fig:sr94updown}. 

Unsurprisingly, both $f_i$ and $f_f$ give similar values. In the end, we are
averaging over both initial and final states. $F_i$ and $F_f$ give very
different results. $F_i$ has an exponential `up-turn' at low energy. This is
explained by the multiplication by the final state density: a single decaying
state has many more low-energy transitions available to it. $F_f$ is nearly
flat. Here, the decaying strength $f_f$ is countered by the exponentially
growing number of initial states near $E_i$.

\subsection{The Oslo GSF and the Bartholomew formula}

How do expressions~\eqref{eq:firestone} and~\eqref{eq:bavg} compare to the
literature? The following expression is an interpretation of~\eqref{bartdown},
which I will call the Oslo formula, since it was introduced to account for
measurements made with the Oslo method in recent shell model calculations of the
gamma-ray strength
function~\cite{frauendorf2022evolution,naqvi2019nuclear,larsen2018enhanced,brown2014large,schwengner2013lowenergy}:
\begin{align}\label{eq:gsfbrown}
    {f}^{(M1)}_{\text{Oslo}}(E_i,E_\gamma) = 
    \frac{16\pi}{9(\hbar c)^{-3}}\langle B(E_\gamma) \rangle_i \rho(E_i).
\end{align}
Because this formula has been used in the context of the Oslo method of
measuring gamma-ray strength functions, it has been interpreted in a particular
way. 

In the Oslo method, gamma energies $E_\gamma$ are measured in coincidence with
the nuclear excitation energy $E_x=E_i$ and binned into a large matrix of decay
probabilities $P(E_i, E_\gamma)$:
\begin{equation}\label{eq:oslomatrix}
    P(E_i, E_\gamma) \propto \mathcal{T}(E_\gamma)\rho(E_f).
\end{equation}
Importantly, the matrix is normalized for each
$E_i$~\cite{schiller2000extraction}:
\begin{equation}
    \sum_{E_\gamma} P(E_i, E_\gamma) = 1.
\end{equation}
This decay matrix is in turn convoluted into a product of the final state
nuclear level density and a gamma-ray strength function. Equation
~\eqref{eq:gsfbrown} is then used to calculate an equivalent shell model GSF.
The average B-value is computed by sorting the transitions into 100 keV bins on
the initial energy $E_i=E_x$ and the transition energy $E_\gamma = E_i-E_f$,
analogous to the probability matrix $P(E_i,E_\gamma)$, and dividing by the
number of transitions in each two-dimensional bin, or
`pixel'~\cite{brown2014large}. In terms of the B-values, this translates to:
\begin{equation}
    \langle B(E_i,J_i,\pi_i,E_\gamma) \rangle = \frac{1}{N_{if}}\sum_{if\in E_i,E_\gamma} B^{M1}(i\to f)\delta_{100\text{ kev}}(E_\gamma-(E_i-E_f)),
\end{equation}
where $N_{if}$ is the number of transitions in each pixel and the sum is over
all transitions $i\to f$ satisfying $E_f=E_i-E_\gamma$ (all transitions in the
pixel ($E_i,E_\gamma)$). This is equivalent to satisfying the `softened' delta
function. Next, one is to multiply by the initial state level density
$\rho(E_i,J_i,\pi_i)$, which is the number of states in one row of fixed $E_i$
in the ($E_i$, $E_\gamma$) matrix:
\begin{align}\label{eq:oslo}
   {f}^{(M1)}_{\text{Oslo}}(E_i,E_\gamma) &= 
   \frac{16\pi}{9(\hbar c)^{-3}} \langle B(E_\gamma) \rangle_{if}\rho(E_i) \\
   &=\frac{16\pi}{9(\hbar c)^{-3}}\rho(E_i,J_i,\pi_i)\frac{1}{N_{if}}
        \sum_{if\in E_i,E_\gamma} B^{M1}(i\to f)\delta_{100\text{ kev}}(E_\gamma-(E_i-E_f)) \\
   &= \frac{16\pi}{9(\hbar c)^{-3}}\frac{N_i}{\Delta E}\frac{1}{N_{if}}
        \sum_{if\in E_i,E_\gamma} B^{M1}(i\to f)\delta_{100\text{ kev}}(E_\gamma-(E_i-E_f)),
\end{align}
In the second equation, I have made the definition of the level density explicit
in terms of the number of transitions $N_i$ out of the bin with $E_i$. This
number is counted by the number of nonzero B-values. This avoids the need to
track the spins and parities of the `level density' since the number of nonzero
B-values automatically respect the appropriate selection rules.  The
$i$-independent function is obtained by a simple average over nonempty bins
$(E_i,J_i,\pi_i)$.

\begin{figure}[htb]
    \centering
    \includegraphics[width=0.8\textwidth]{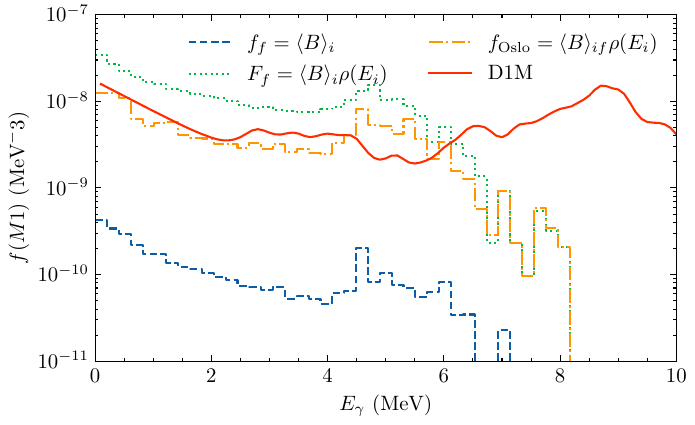}
    \caption[Comparison of photon strength function and gamma ray strength function]{M1 gamma-ray strength function for $^{94}$Sr computed using an approximate shell model with the \textit{glepn} interaction~\cite{mach1990mesonexchange}. The blue dashed line shows the decay strength from an initial bin $E_i$ to a state $f$. The green dotted line shows the equivalent $F=f\rho$. The orange dash-dotted line shows the Oslo GSF formula~\eqref{eq:oslo} from recent literature~\cite{frauendorf2022evolution,naqvi2019nuclear,larsen2018enhanced,brown2014large,schwengner2013lowenergy}. The red solid line shows a composite model based on D1M+QRPA calculations~\cite{goriely2018gognyhfb,goriely2019reference}, which uses a mean field approach with realistic forces plus an empirical low-energy `up-bend' fit to shell model calculations and low-energy data.}
    \label{fig:sr94psfgsf}
\end{figure}

Figure~\ref{fig:sr94psfgsf} provides a numerical example comparing this
Oslo-experiment formulation of the gamma-ray strength function to the average
GSF for the decay states near $E_i$ to a single state $f$, $F(f, E_\gamma)$.

\subsection{Hauser-Feshbach (bin to bin) decays}\label{sec:newgsf}

\begin{figure}[htb]
  \centering
  \includegraphics[width=0.3\textwidth]{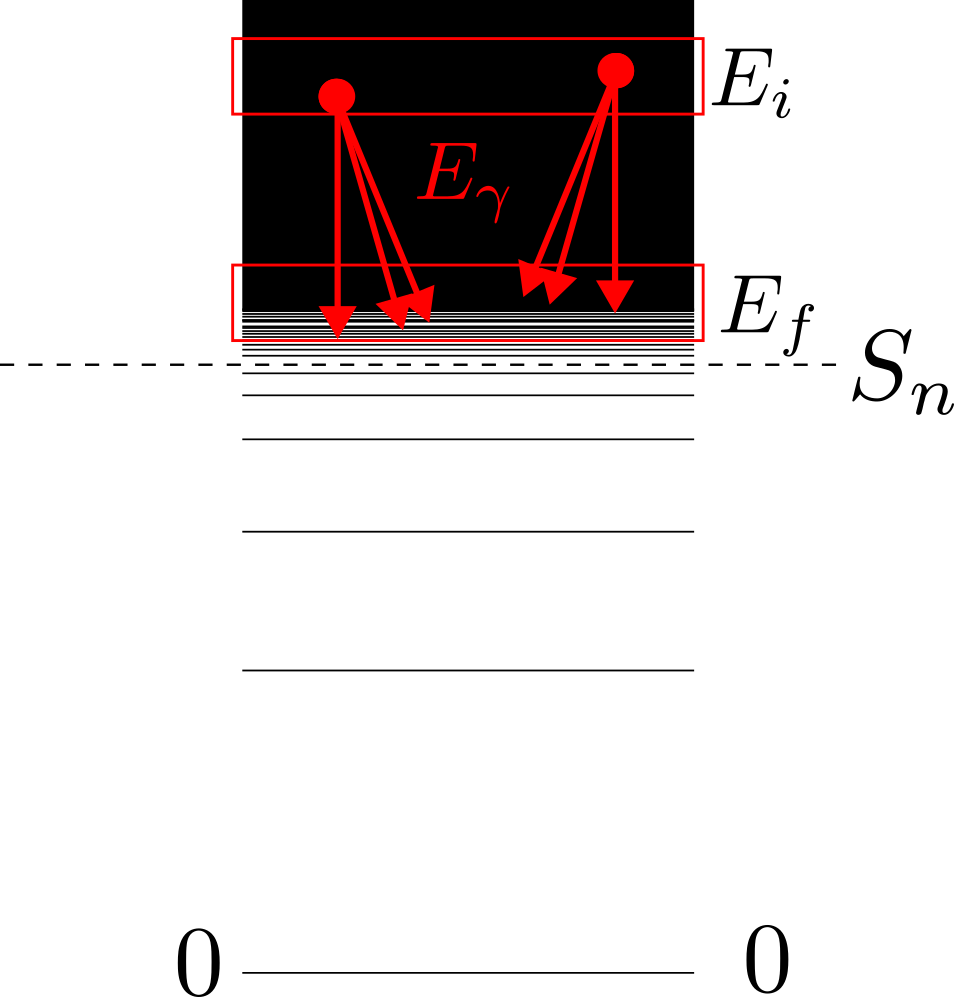}
  \caption[Decay from one bin to another]{Photo-emission from a bin near $E_i$ to a bin near $E_f$. The total probability of this decay is a sum over all states in the initial bin and over all transition probabilities to states in the energy bin near $E_f$.}
  \label{fig:bintobin}
\end{figure}

So far we have explored (1) decays from an initial state $i$ to an energy bin
$E_f$, (2) decays from an initial energy bin $E_i$ to a final state $f$, and (3)
decays from an initial energy bin $E_i$ with a decay energy of $E_\gamma$
simulating an Oslo-type measurement.  So which expression should be used as
inputs for a Hauser-Feshbach calculation? Hauser-Feshbach codes calculate the
probability for decay from one energy bin to a lower energy bin. This is shown
in Figure~\ref{fig:bintobin}.
To model a bin-to-bin transition, level densities in both the initial bins and
the final bins will influence the total decay probability. 

The expression for the decay probability from the initial bin near $E_i$ can be
obtained by summing the total decay widths for all levels in the initial energy
bin:
\begin{align}\label{eq:pbinbin}
    P(E_i, E_\gamma) &= 2\pi \frac{1}{\Delta E}\sum_{i\in E_i} \Gamma_i^{XL}(E_\gamma) \\
        &= 2\pi\frac{1}{\Delta E}\sum_{i\in E_i} 
            \langle \Gamma_{i\to f} \rangle_f \rho(E_f=E_i-E_\gamma)\Delta E\\
        &\approx 2\pi \rho(E_i) \langle \Gamma_{i\to f} \rangle_f \rho(E_f)\Delta E\label{eq:pbinbinapprox},
\end{align}
where the approximate equality shows the proportionality to both initial and
final state densities. It is approximate because it relies on the local
Brink-Axel hypothesis for the total gamma decay widths: that all total widths
near $E_i$ are similar and thus the sum can be approximated by the average times
the number of states. 

There is an important difference between~\eqref{eq:pbinbin} and the
Oslo-experiment formula presented in equation~\eqref{eq:oslomatrix}. The Oslo
gamma matrix $P_{\text{Oslo}}(E_i,E_\gamma)$ is normalized to one at each $E_i$.
In our case, it may be that $\sum_{E_\gamma}P(E_i,E_\gamma)$ depends on $E_i$.
In fact, we can see from equation~\eqref{eq:pbinbinapprox} that the HF decay
probability depends on $\rho(E_i)$, which has an exponential $E_i$ dependence.
At higher excitation energy, there are more states per MeV, and thus more
chances per MeV for the nucleus to decay out of that bin. Because the Oslo
matrix is normalized to 1 at each $E_i$, this effect cannot be extracted from
Oslo measurements.

Recall that the Hauser-Feshbach decay probability is defined as:
\begin{equation}\label{eq:hfdecay2}
    \mathcal{T}^{XL}_\gamma(E_\gamma=E_i-E_f)\rho(E_f)\Delta E
    = 2\pi E_\gamma^{2L+1} f^{XL}(E_\gamma)\rho(E_f)\Delta E.
\end{equation}
We obtain the Hauser-Feshbach gamma-ray strength function by equating the two
probabilities~\eqref{eq:pbinbin} and~\eqref{eq:hfdecay2}.  The densities near
$E_f$ will cancel, along with a factor of $2\pi\Delta E$, leaving a dependence
proportional to the density near $\rho(E_i)$.  We therefore must accept the
following definition of the Hauser-Feshbach gamma-ray strength function:
\begin{align}\label{eq:gsfhf}
    f^{XL}_{\text{HF}}(E_i, E_\gamma) 
    &= E_\gamma^{-(2L+1)} \frac{1}{\Delta E}\sum_{i\in E_i} \langle \Gamma_{i\to f} \rangle_f  \\
    & =\frac{1}{\Delta E}\sum_{i\in E_i}\frac{8\pi(L+1)}{ L[(2L+1)!!]^2}
            \left ( \frac{1}{\hbar c} \right ) ^{2L+1}
             \frac{1}{N_f}
            \sum_{f}
            B^{XL}(i \to f)\delta_{\Delta E}(E_f - E_i+E_\gamma)\\
    &= \frac{1}{\Delta E}\sum_{i\in E_i} \overleftarrow{f}^{XL}(i,E_\gamma).
\end{align}
An equivalent expression holds for $F_{HF}^{XL}$ in terms of
$\overleftarrow{F}^{XL}(i, E_\gamma)$ using equation~\eqref{eq:firestone2}.  The
last equality relates the HF gamma-ray strength function to the gamma-ray
strength function for photo-emission from a single state, given in
equation~\eqref{eq:bavg}.  It is important to note that the average of the final
states, and therefore the value of $N_f$, is determined by all final states
accessible to a particular initial state $i$ and transition energy
$E_\gamma\pm\Delta E/2$. 

If we were to use the Brink-Axel hypothesis, we would have the form: 
\begin{equation}
    f_{HF}^{XL}\approx E_\gamma^{-(2L+1)}\langle \Gamma_{i\to f} \rangle_f \rho(E_i),
\end{equation}
which is different than equation~\eqref{eq:gsfbrown} from recent
literature~\cite{frauendorf2022evolution,naqvi2019nuclear,larsen2018enhanced,brown2014large,schwengner2013lowenergy}. 

\begin{figure}[htb]
    \centering
    \includegraphics[width=0.8\textwidth]{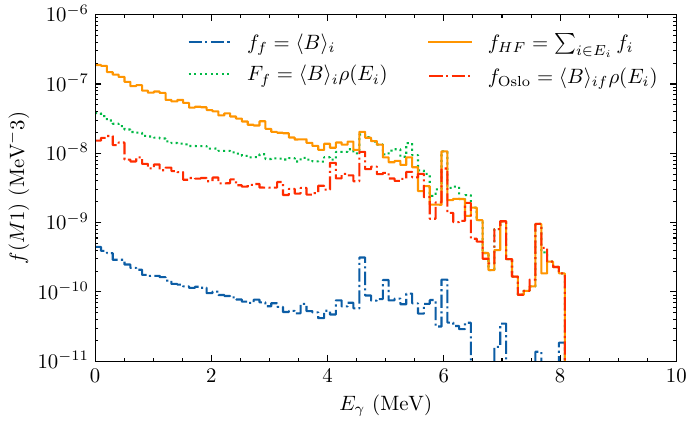}
    \caption[Hauser-Feshbach gamma-ray strength function]{M1 gamma-ray strength function for $^{94}$Sr computed using an approximate shell model with the \textit{glepn} interaction~\cite{mach1990mesonexchange}: A comparison of the Oslo formulation~\eqref{eq:oslo} of the gamma-ray strength function (GSF) and the Hauser-Feshbach (HF) GSF proposed in equation~\eqref{eq:gsfhf}.}
    \label{fig:hfgsf}
\end{figure}

Figure~\ref{fig:hfgsf} shows this new expression for the HF gamma-ray strength
function and compares it to the Bartholomew expression $F(f,E_\gamma)$ from
equation~\eqref{eq:bartdownnew}. 
$f_{HF}$ is significantly enhanced with respect to the Bartholomew expression
(which treats each final state as independent). The HF expression $f_{HF}$ first
computes the average partial width of each initial state $i$ to a local set of
states near $E_f$, then sums over all initial states in the bin. The Bartholomew
expression sums all strength from states near $E_i$ to one final state $f$, then
averages over all final states.

\subsection{Conclusion}

Our goal in computing gamma-ray strength functions is the generation of inputs
for statistical reaction models. There have been multiple attempts to constrain
GSF's using different experimental techniques: electromagnetic excitation of the
ground state, Oslo-type measurements, and the surrogate reaction method, which
has yet to be discussed (see Chapters~\ref{ch:weisskopfewing}
and~\ref{ch:surrogates}).  Relating these measurements to the theoretical
formulation of the gamma-ray strength function has also been affected by
confusion about the definitions~\cite{midtbo2018consolidating}. In this chapter,
I have paid special attention to the microscopic significance of the gamma-ray
strength function, and studied how different approaches for averaging transition
probabilities can result in different definitions of the gamma-ray strength
function.  Finally, I have made an argument for a new microscopic definition of
the gamma-ray strength function which differs from those used to analyze both
ground-state excitation and Oslo-type measurements. 

It is left to future work to make rigorous tests of this new definition and
explore its consequences for reactions, especially those sensitive to the
gamma-ray strength function like neutron capture reactions.  One should compare
these various GSF definitions, computed with a microscopic model, to the
non-statistical method of computing nuclear decay. Since the microscopic model
like the shell model provide the individual levels and their branching ratios,
an \textit{ab initio} model of the random decay can be carried out with the same
methods as in~\cite{becvar1998simulation}. The same calculation can then be
carried out with a Hauser-Feshbach code, and the GSF definition which best
reproduces the \textit{ab initio} model should be considered. In parallel,
experimental methods such as the surrogate method (see
Chapter~\ref{ch:surrogates}) can be used to cross-validate.

\subsection{Supplemental tests}

\subsubsection{Results from PANASh compared to FCI}

\textit{These results have appeared in a conference
proceeding~\cite{gorton2023problem} from the 15th International Conference on
Nuclear Data for Science and Technology (ND2022).}

For demonstration of gamma-ray strength functions, we show preliminary results
for $^{78}$Ge in the pf-shell ($f_{5/2},p_{3/2},p_{1/2},g_{9/2}$ valence
orbitals above a $^{56}$Ni core) with the JUN45 interaction \cite{honma2009new}.
To compute the M1 strength function, we follow the methods described in recent
literature
\cite{frauendorf2022evolution,naqvi2019nuclear,larsen2018enhanced,brown2014large,schwengner2013lowenergy}.

In this case, we take 20 percent of the proton and neutron eigenstates to
construct the basis, yielding a maximum basis dimension 7,000, only 4-percent
relative to the un-truncated dimension of 170,000.  (This is the dimension of
the largest $J$-basis, $J=6$.) To calculate the M1 strength functions involved
in the GSF, we use the standard magnetic moment operator with proton spin and
orbital couplings $g_s=5.586$, $g_l=1$; and neutron couplings $g_s=-3.826$,
$g_l=0$.  We used the usual quenching factor of $q=0.7$ \cite{honma2009new}.

\begin{figure}[ht]
    \centering
    \includegraphics[width=.8\columnwidth]{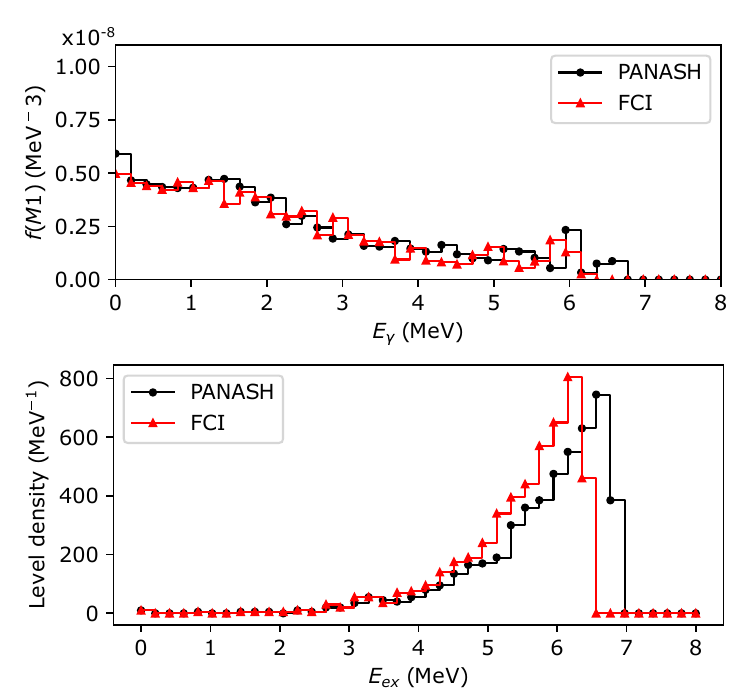}
    \caption[Gamma-ray strength functions for $^{78}$Ge]{Preliminary calculations of gamma-ray strength functions (GSFs) (top
      panel) and nuclear level densities (NLDs) (bottom panel) using the PANASh
      code, with comparison to the full configuration interaction (FCI), untruncated
      model. In both cases, the first 500 positive-parity states were computed;
      the sudden drop of the level density above 6 MeV is a direct result of
      this. Energy bins are 0.2 MeV.} 
    \label{figgsfld} 
\end{figure}

We compute the first 500 positive-parity states for use in the calculation, for
$J=0-10\ \hbar$. The resulting level density and M1 photon strength function are
shown in Figure \ref{figgsfld}. We find good agreement with recent results from
\cite{frauendorf2022evolution}, which used a similar interaction with the same
single particle space. Although that calculation also included negative parity
states, we find that these only slightly alter the GSF.

An important conclusion we can draw from Figure~\ref{figgsfld} is that the GSF
converges far better than the nuclear level density. This can be understood in
terms of the variational principle: the energy levels from a PANASh calculation
are guarenteed to be larger than their converged results, and the ground state
converges fastest. This explains why the PANASh level density is ``shifted'' to
the right of the FCI level density: all the energies are larger than their
converged values, and more so for higher energies. The GSF, on the other hand,
does not follow a variational principle. It is the result of averaging over many
incoherently perturbed matrix elements. The result, we can conclude from the
figure, is a much better agreement with the un-truncated calculation.

\subsubsection{Brink-Axel hypothesis}

The Brink-Axel hypothesis~\cite{brink1955aspects, axel1962electric} claims that
the gamma-ray strength function should be independent of the initial state
excitation energy. It should be noted that this specifically refers to the
photo-excitation energy from the ground state or low excited states. However, it
is important to examine the more broadly defined BA hypothesis as it is applied
in Hauser-Feshbach theory: that the gamma ray strength function is completely
independent of the initial excitation energy. We can easily test this with the
shell model. 

\begin{figure}[ht]
    \centering
    \includegraphics[width=.8\columnwidth]{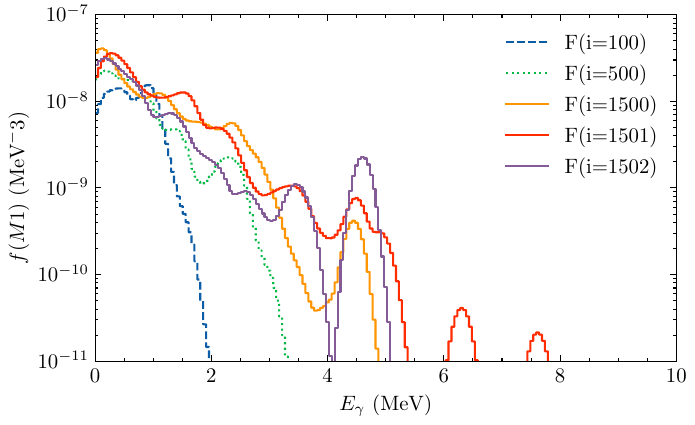}
    \caption[Shell model test of the M1 Brink-Axel hypothesis]{M1 gamma-ray strength function for $^{94}$Sr computed using an approximate shell model with the \textit{glepn} interaction~\cite{mach1990mesonexchange} for different initial excitation states. In this model, $i=100$ has $E_x=4.69$ MeV, $i=500$ has $E_x=6.23$ MeV, and $i=1500$ has $E_x=7.55$ MeV. Levels 1500, 1501, and 1502 are degenerate in energy within 0.001 MeV, but have $J^\pi=5^+, 1^+3^-$, respectively.} 
    \label{fig:srgsfi} 
\end{figure}

Figure~\ref{fig:srgsfi} shows the same gamma ray strength function $F(i,
E_\gamma)$ calculations shown in Figure~\ref{fig:sr94psfgsf}, but for individual
initial states $i=100, 500, 1500, 1501, 15002$. The functions have also been
smoothed by convolution with a Gaussian kernel with a width of $3\Delta E$, with
$\Delta E=0.05$ MeV being the bin width. We see evidence for the local BA
hypothesis~\cite{herrera2022modified}: only states nearby in energy have similar
strength functions. Even still, there is significant variation from one level to
the next.


\part{STATISTICAL NUCLEAR REACTIONS}\label{part2}

\chapter{Introduction to Reaction Theory}\label{ch:reactions}

Modeling nuclear reaction networks for nuclear science applications and for
simulations of astrophysical environments relies on cross section data for a
vast number of reactions, many of which have never been measured. Cross sections
for neutron-induced reactions on unstable nuclei are particularly scarce, since
they are the most difficult to measure. Consequently, we must rely on
theoretical predictions or indirect measurements to obtain the requisite
reaction data. For compound nuclear reactions, the surrogate reaction method can
be used to determine many cross sections of interest.

\section{Basic concepts and terminology}

Since nuclei are composed of protons and neutrons, we account for reactants and
products in terms of their number of protons (Z) and neutrons (N). When labeling
nuclei we name both their elemental symbol, e.g. U (Uranium, $Z=92$), which
uniquely specifies Z, and their atomic mass A ($\equiv Z + N$). Thus, $^{238}$U
uniquely identifies the nucleus Uranium-238, which is $Z=92$ and $N=A-Z=146$.

This notation is augmented to describe reactions among nuclei. For example, we
can describe reaction in which (1) a neutron collides with a Uranium nucleus to
(2) form a compound-nucleus with one additional neutron, (3) which then decays
by emitting two neutrons, in the notation: 
\begin{equation}
    n + ^{238}U \to ^{239}U^* \to 2n + ^{237}U.
\end{equation}
This can be written compactly as: $^{238}U(n,2n)$, since we can work out the
other isotopes of $U$ involved by conservation of $Z$ and $N$. In this example,
the neutron is the projectile and the uranium nucleus is the target. What nuclei
are left over after the reaction are called the reaction products.

The rate at which a reaction will take place per unit volume may be written:
\begin{equation}\label{eq:rrate}
    r_{A(a,b)} = \Phi_a n_A \sigma_{A(a,b)},
\end{equation}
where $\Phi_a$ is the incoming flux (particles/area/second) of projectile
particles $a$, $n_A$ is the density of target nuclei in the target
(particles/volume), and $\sigma_{A(a,b)}$ is the microscopic cross section
(units of area) of the target nucleus, which in general is simply called the
cross section. 

This chapter is primarily concerned with the acquisition of nuclear cross
sections. Equation~\eqref{eq:rrate} alludes to experimental measurements of
nuclear cross sections. But for many reactions of interest, it is not possible
or practical to carry out the reaction in a laboratory setting. Theoretical
calculations of these cross sections is possible, but proves insufficient, as
will be discussed later. An intermediate option is to conduct what are called
indirect measurements. These are measurements which when combined with a
theoretical description of nuclear reactions, yield the desired cross section.

\section{Types of reactions}

Nuclear reactions fall into a number of categories depending on the relevant
degrees of freedom of the nucleons involved. I will restrict the discussion to a
limited number of these. First, we will deal mostly with neutron-induced
reactions, with some exceptions, and mostly with nuclei with a relatively high
level density near the neutron separation energy. Within these constraints, the
main consideration for which mechanism will dominate is the energy of the
projectile. \textit{Inelastic} reactions transition one of the reacting nuclei
to an excited state. So, below some threshold energy corresponding to the first
excited state, all reactions will be \textit{elastic}. 

In this work we will focus on reactions from several hundred keV to several MeV
incident energy. This roughly coincides with where the \textit{compound nuclear
reaction} mechanism is dominant. The other important mechanism is the
\textit{direct reaction} mechanism. These two mechanisms are on opposite ends of
a spectrum. Direct reactions are fast, taking place in a time small compared to
the mean-free-path of a nucleon within a nucleus, $\approx 10^{-22}$ seconds.
They involve single-particle excitations in the target nucleus. Conversely,
compound reactions take place over a much longer timescale $10^{-15}-10^{-16}$
seconds and involve many-particle excitations. These can be thought of as
reactions which form long-lived resonance states. 

An essential aspect of modeling compound nuclear reactions is the Bohr
Hypothesis. This is the idea that the compound nuclear reaction can be described
by two independent processes: first, the absorption of the projectile by the
target to form the intermediate resonance, the compound nucleus, and second, the
decay of the compound nucleus. The Bohr hypothesis, roughly speaking, says that
the compound nucleus forgets how it was formed, `remembering' only its energy,
spin, and parity. The second process, the decay, can therefore be described in
purely statistical way, without regard to the specific nuclear states excited in
the first step. This approximation is far from perfect, and corrections are
required.

\section{Hauser-Feshbach theory}

The Hauser-Feshbach (HF) statistical reaction formalism properly accounts for
conservation of angular momentum and parity in compound-nuclear reactions.  For
a reaction with entrance channel $\alpha = a+A$ that forms the compound nucleus
(CN) $B^*$, which subsequently decays into the exit channel $\chi = c+C$, 
\begin{equation*}
    a + A \to B^* \to c + C,
\end{equation*} 
the HF cross section can be written as
\begin{equation}\label{eq: hf}
	\sigma_{\alpha\chi}(E_a) = \sum_{J,\pi}
	\sigma_{\alpha}^{CN}(E_{ex},J^\pi)G_{\chi}^{CN}(E_{ex},J^\pi).
\end{equation}
Here $E_a$ and $E_{ex}$ are the kinetic energy of the projectile a and the
excitation energy of the compound nucleus $B^*$, respectively.  They are related
to each other via $E_{a}=\frac{m_A}{m_a+m_A}(E_{ex}-S_{a})$, where $S_a$ is the
energy needed to separate the particle $a$ from the nucleus $B^*$.  $m_a$ and
$m_A$ are the masses of the projectile and target, respectively.  $J$ and $\pi$
are the spin and parity of the compound nucleus and
$\sigma_{\alpha}^{CN}(E_{ex},J^\pi)$ is the cross section for the forming the
\cn $B^*$ with spin and parity $J^\pi$ at energy $E_{ex}$.  The
$\sigma_{\alpha}^{CN}(E_{ex},J^\pi)$ and their sum, the compound-formation cross
section $\sigma_{\alpha}^{CN} (E_{ex}) =$ $ \sum_{J,\pi}
\sigma_{\alpha}^{CN}(E_{ex},J^\pi)$, can be determined using an appropriate
optical model for the $a$-nucleus interaction.  Width fluctuation corrections
have been omitted to simplify the notation in Equation~\ref{eq: hf}, but are
included in the calculations.
 
Equation \eqref{eq: hf} expressed the idea introduced earlier that a compound
nucleus `forgets' how it was formed. If in fact there were no correlation
between the incoming and out-going particles, the total cross section (a
probability-like quantity) would be the simple product of the formation cross
section and decay probabilities. Being good physicists, we at least have to
conserve angular momentum and parity, hence equation~\eqref{eq: hf}. As we will
see later on, the essence of the \we approximation is to give up even this.

\begin{figure}[ht]
    \centering
    \includegraphics[width=0.6\textwidth]{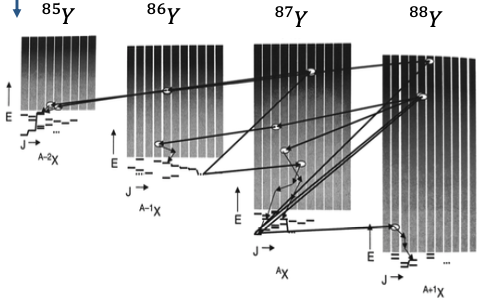}
    \caption[Hauser-Feshbach decay]{Figure of Hauser-Feshbach decay from ``Nuclear Reactions for Astrophysics'' Thompson and Nunes \cite{thompson2009nuclear}, originally attributed to Erich Ormand. In this case, a neutron captures on $^{87}$Y to form the compound nucleus $^{88}$Y, which subsequently decays statistically.}
    \label{fig:hf}
\end{figure}

$G_{\chi}^{CN}(E_{ex},J^\pi)$ is the probability that the CN decays via the exit
channel $\chi$.  It depends on the convolution of the transmission coefficient
$T^J_{\chi l_c j_\chi}$ with the level density $\rho_{j_C}(U) $ for the residual
nucleus, divided by analogous terms for all competing decay modes $\chi'$:
\begin{flalign} G_{\chi}^{CN}(E_{ex},J^\pi) = \frac{
  \sum_{l_c j_\chi j_C} \int T^J_{\chi l_c j_\chi} \rho_{j_C}(U) dE_{\chi}
} {
  \sum_{\chi' l_c' j_\chi'
  j_C'} \int
      T^J_{\chi' l_c' j_\chi'} (E_{\chi'}) \rho_{j_C'} (U') dE_{\chi'}
}.  \label{decayprob} 
\end{flalign} 
The quantities $l_c$ and $l_c'$ are the relative orbital angular momenta in the
exit channels.  $\vec{j_\chi} = \vec{j_c} + \vec{j_C}$ is the exit channel spin,
related to the total spin $\vec{J} = \vec{l_a} + \vec{j_\alpha} = \vec{l_c} +
\vec{j_\chi}$ by conservation of momentum with the entrance channel spin,
$\vec{j_\alpha} = \vec{j_a}+\vec{j_A}$.  $\rho_C(U,j_C)$ is the density of
levels of spin $j_C$ at energy $U$ in the residual nucleus.  Contributions from
decays to discrete levels and to regions described by a level density have to be
accounted for, as shown in the denominator of (\ref{decayprob}).  All sums over
quantum numbers must respect parity conservation, although this is not
explicitly expressed here. A graphical representation of the decay of a compound
nucleus is shown in Figure~\ref{fig:hf}.
In this example, the compound nucleus is $^{88}$Y which is formed by neutron
capture on $^{87}$Y. The vertical gray bands represent the various sets of
levels for different $J$. The dashes below are known discrete levels. The arrows
represent various possible realizatons of decays, e.g. by gamma emission between
excited states, or neutron emission to the neighboring nucleus. In a monte carlo
HF code, decays continue until there are no more energetically favorable
transitions.

We focus on neutron-induced reactions, i.e. $\alpha = n+A$.  For such reactions,
the optical model potential, used to calculate the first factor in (\ref{eq:
hf}), is well approximated by a one-body
potential~\cite{gadioli1992preequilibrium}. By far the greatest source of
uncertainty comes from the decay probabilities, a fact that can be attributed to
uncertainties in the nuclear structure inputs. \textit{Ab initio} shell-model
calculations can provide nuclear structure information for nuclei with only a
dozen or so nucleons, and traditional shell-model calculations cover a limited
number of nuclei, primarily near closed shells, containing up to around 100
nucleons.  Mean-field and beyond-mean field approaches cover a wider range of
nuclei, but calculating the relevant structure quantities (level densities and
gamma-ray strength functions) is nontrivial.  While much progress has been made
toward achieving microscopic nuclear structure inputs for HF calculations of
medium-mass and heavy nuclei, many isotopes needed for applications and for
simulating stellar environments are currently out of reach.

A greatly simplified \hf formula might be expressed in terms of a wave-number
$k_\alpha$ and transmission coefficients $T$ for the incoming and outgoing
channels as: 
\begin{equation}
    \sigma_{\alpha\chi}=\frac{\pi}{k_\alpha}T_\alpha\frac{ T_\chi}{\sum_{\chi'} T_{\chi'}}.
\end{equation}
The right-most factor involving $T_\chi$, when generalized to account for spins
and continuous level density models yields equation (\ref{decayprob}).  The
transmission coefficients $T_\chi$ are related to S-matrix elements connecting
the incoming and outgoing particles:
\begin{equation}
    T_\chi = 1 - |\left< S_{\chi\chi} \right> |^2.
\end{equation}
These must be available for all possible decay-channels.  For nucleon emissions,
these are assumed to be identical to the absorption transmission coefficients
calculated using the optical model - again, these are well-constrained.  A
significant uncertainty enters, however, for the photon-transmission
coefficients, which are especially relevant when the neutron-capture channel
competes. In these reactions, the \cn does not emit a nucleon, but is left in a
highly excited state which must decay by electromagnetic transitions until it
reaches its ground state.

\subsection{Nuclear level density model}

The level density model $\rho(E_x,J,\pi)$ is a mean description of the number of
levels per unit energy available in the nucleus at excitation energy $E_x$ and
spin $J$. There are several models available for the description of the nuclear
level density, but all are comparable to the model we will discuss here, the
Gilbert-Cameron model~\cite{gilbert1965composite}, which combines the constant
temperature model at low excitation with the back-shift Fermi-gas model at high
temperature. 

Closely paraphrasing the presentation of~\cite{ormand2021monte}, the
back-shifted Fermi gas model is
\begin{equation}
\rho_{FG}(E_x,J^\pi) = \frac{1}{12\sqrt{2}\sigma}\frac{\exp\left[2\sqrt{aU}\right ]}{a^{1/4}U^{5/4}} P_J(E_x) P_\pi(E_x),
\label{eq:rho_BFM}
\end{equation}
where $U=E_x - \Delta$, with $\Delta$ being the pairing parameter, $\sigma$ is
the spin cutoff parameter, and $a$ is the single-particle, level-density
parameter. The angular momentum distribution is given by
\begin{equation}
P_J(E_x) = \frac{2J+1}{2\sigma^2}\exp \left [ - \frac{(J+\frac{1}{2})^2}{2\sigma^2} \right ],
\end{equation}
while the parity fraction is generally taken to be $\frac{1}{2}$ for $\pi = \pm
1$.  Both $\sigma$ and $a$ are functions of the excitation energy $E_x$. The
energy dependence of the level-density parameter is
\begin{equation}
a(E_x) = \tilde a \left ( 1+\delta W\frac{1-\exp(-\gamma U)}{U}\right),
\end{equation}
where $\tilde a$ is the asymptotic level density parameter, $\delta W$ is the
shell correction parameter, and $\gamma$ is the shell damping factor. The spin
cutoff parameter is taken to be of the form
\begin{align}
\label{eq:sig_0}
\sigma^2(E_x) = & \lambda A^{5/3}\sqrt{\frac{U}{a(E_x)}},
\end{align}
where the constant is taken to be $\lambda=0.01389$.

At low excitation energy, the level density is assumed to have the
constant-temperature form:
\begin{equation}
\rho_{\text{CT}}(E_x,J^\pi) = \frac{1}{T}\exp\left [ \frac{E_x - E_0}{T}\right ] P_J(E_x) P_\pi(E_x),
\label{eq:rho_T}
\end{equation}
where $E_0$ and $T$ are fit to known low-lying discrete levels.

\subsection{Gamma ray strength function model}

For gamma transitions of a CN from relatively low-excitation energy, there are
often gamma-ray transition probabilities available based on experimental
measurements. For gamma transitions from highly excited states - far into the
continuum description of the level density - no such measurements are available,
and so phenomenological gamma-ray strength functions (GSFs) are used.  These
functions were first understood in terms of photo-absorption and the observed
giant dipole resonance. That phenomenon can be explained by strength functions
which take modifications of the Lorentzian form:
\begin{equation}
f^{XL}(E_\gamma ) = \frac{K_L}{E_\gamma^{2L-2} }\sum_i \frac{\sigma_{XL,i} E_\gamma\Gamma^2_{XL,i}}{(E_\gamma^2 - E^2_{XL,i})^2+E^2_\gamma\Gamma^2_{XL,i}},
\label{eq:Lor}
\end{equation} 
where $K_L = 1/[(2L+1)\pi^2\hbar^2c^2]$ and $\sigma_{XL,i}$, $E_{XL,i}$, and
$\Gamma_{XL,i}$ are the strength, energy, and width for each resonance. $X$ and
$L$ define the type (electric or magnetic) and polarity of the transition.

\begin{figure}[htb]
    \centering
    \includegraphics[width=0.8\textwidth]{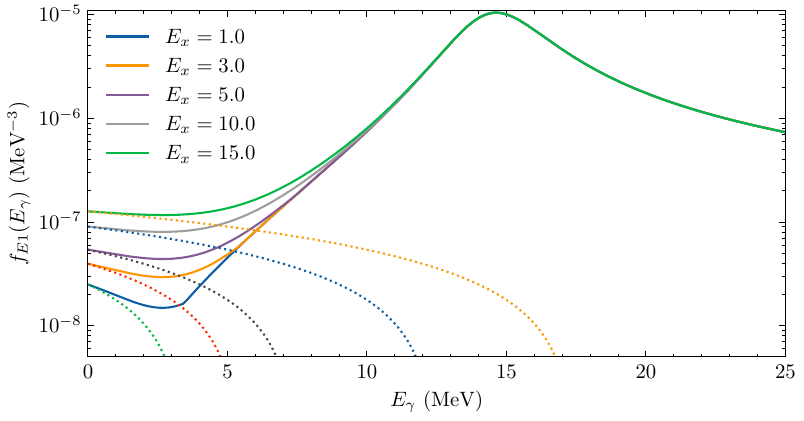}
    \caption[Kopecky-Uhl gamma-ray strength function]{Kopecky-Uhl gamma-ray strength function: a standard Lorentzian centered at 15 MeV with a width of 4 MeV and the low-energy enhancement term (dotted lines) at various excitation energies $E_x$. The other parameters are $\Delta=-2.44$ MeV, $a(S_n)=12.5$, $\sigma_{E1}=180$ mb.}
    \label{fig:kopeckyuhl}
\end{figure}

For the E1 GSF, it is standard to add an additional energy-dependent term to the
Lorentzians due to the work of Kopecky and Uhl~\cite{kopecky1990test} (again,
closely paraphrasing the presentation in~\cite{ormand2021monte}):
\begin{align}
f^{E1}(E_\gamma ) = K_1 \sum_i  \Bigl[ \frac{E_\gamma\Gamma_{E1,i}(E_\gamma)}{(E_\gamma^2 - E^2_{E1,i})^2+E^2_\gamma\Gamma^2_{E1,i}(E_\gamma)} +
\frac{0.7\Gamma_{E1}4\pi^2 T^2}{E_{E1,i}^5}\Bigr ]\sigma_{E1,i}\Gamma_{E1,i},
\end{align}
(note that both~\cite{ormand2021monte} and~\cite{koning2005talys} have a typo in
the second term, raising the denominator $E_{E1}$ to the third power instead of
the fifth, as it should be~\cite{kopecky1990test}) where the energy dependent
width is given by
\begin{equation}
\Gamma_{E1,i}(E_\gamma) = \Gamma_{E1,i}\frac{ E_\gamma^2+4\pi^2T^2} {E^2_{E1,i}},
\end{equation} 
and $T$ is a nuclear temperature depending on the nuclear level density
parameters and defined as
\begin{equation}
T = \sqrt{\frac{ E_x -\Delta - E\gamma} {a(S_n)}},
\end{equation}
where $E_x$ is the excitation energy of the compound nucleus, $\Delta$ is the
pairing gap, the $a(S_n)$ is the level-density parameter evaluated at the
neutron separation energy $S_n$. An example of this form is shown in
Figure~\ref{fig:kopeckyuhl}.
This low energy enhancement of the E1 GSF represents a break from the Brink-Axel
hypothesis. The Kopecky-Uhl work~\cite{kopecky1990test} only included such a
term in the E1 resonance because the energy regime they studied would not have
been affected by additional terms in, e.g. the M1 GSF, which peaks between 5 -
10 MeV.

It is also common to include a second and weaker peak in the E1 somewhere around
5-10 MeV to model what is called the pygmy resonance (for a review,
see~\cite{savran2013experimental}). This will not be considered in detail in
this work.

Both the nuclear level densities and the gamma-ray strength functions follow
systematic trends: nuclei which are neighbors on the nuclear chart are likely to
have similar nuclear structures.  Furthermore, there are databases such as the
Reference Input Parameter Library (RIPL)~\cite{capote2009ripl} which store
evaluated parameters, some of which are based on targeted studies of specific
regions of the nuclear chart, and others based purely on global systematics.

However, these trends are not absolute, and since most global fits are based on
measurements for nuclei near the valley of stability, it's expected that these
models require special tuning for any detailed study of particular nuclear
reactions.

\section{Hauser-Feshbach codes}

Today's Hauser-Feshbach (HF) codes for reactions have evolved into multi-physics
packages that go beyond purely statistical \cite{hauser1952inelastic} decay
models.  It's now routine to have an integrated software package that computes
coupled-channel optical models, pre-equilibrium decays, width-fluctuation
corrections, multi-chance fission, decays between hundreds of discrete states,
and more \cite{ormand2021monte, koning2005talys, herman2007empire}.

Some examples of HF codes are {\sc
TALYS}~\cite{koning2005talys,koning2008global}, {\sc
EMPIRE}~\cite{herman2007empire}, {\sc CoH}~\cite{kawano2020coh3}, {\sc
NON-SMOKER}~\cite{rauscher2000astrophysical, rauscher2001tables}, {\sc
Stapre}~\cite{uhl1976stapre} and {\sc YAHFC}~\cite{ormand2021monte}. Each has
different advantages, includes or omits certain approximations, and has favor
with certain communities interested in statistical nuclear reactions.  Some of
the work presented in this part of the dissertation will use {\sc TALYS}, {\sc
Stapre} and {\sc YAHFC}, while all calculations performed in Part~\ref{part3}
are performed with {\sc YAHFC}. 

{\sc YAHFC} is a relatively new code developed at Lawrence Livermore National
Laboratory by Erich Ormand (one of the original developers of the shell model
code {\sc Bigstick}). I have been able to participate in some of the development
of {\sc YAHFC} (mostly bug fixes). This has allowed me to extend its feature set
when necessary for my applications. {\sc YAHFC} is a Monte Carlo code, which
means that the statistical decay calculations are carried out using random event
generation with millions of events. This enables correlation and spectral
analysis not possible with deterministic codes. For these reasons it is favored
in this work.

\chapter{Surrogate Reactions I: Weisskopf-Ewing Approximation}
\label{ch:weisskopfewing}

\textit{This chapter is based on a paper I co-authored, ``Cross sections for
  neutron-induced reactions from surrogate data: Reexamining the Weisskopf-Ewing
  approximation for $(n, n')$ and $(n, 2n)$ reactions'', by Oliver Gorton and
  Jutta Escher~\cite{gorton2023cross}.} 
This is my first first-author journal paper. I did the majority of the work and
writing, while my supervisor Jutta Escher designed the study (which was based on
her previous studies of the Weisskopf-Ewing approximation for other reaction
mechanisms), provided generous guidance and support, edited and helped write the
manuscript, especially the introduction and discussion.

\section{Surrogate reaction method}

Nuclear reaction data are required for many applications in both basic and
applied science, whether it be for modeling the origin of elements in the
universe, the safe operation of a next-generation reactors, or for
national-security applications \cite{arcones2017white,hayes2017applications}.
Nuclear reaction libraries provide evaluated reaction data for many such
applications \cite{capote2009ripl}. These evaluations are based on nuclear
reaction calculations anchored to experimental data and state-of-the-art nuclear
theory. As many reaction cross sections of interest cannot be measured directly,
due to short lifetimes or high radioactivity of the target nuclei involved,
indirect methods are being
developed~\cite{baur1996coulomb,typel2003theory,escher2012compoundnucleara,larsen2019novel}
to address the gaps and shortcomings in present databases.

In this chapter we focus on the ``surrogate reaction method''
\cite{escher2012compoundnucleara,escher201687y}, an indirect approach for
determining cross sections for compound-nuclear reactions. Compound-nuclear, or
``statistical'' reactions, proceed through the formation of an intermediate
``compound'' nucleus $n+A \to B^*$, followed by a decay into reaction products
$B^*$ $\rightarrow$ $c + C$. The appropriate formalism for calculating cross
sections for these reactions is the Hauser-Feshbach
formalism~\cite{hauser1952inelastic,frobrich1996theory}. Hauser-Feshbach
calculations are often quite limited in accuracy due to uncertainties in the
nuclear physics inputs needed, in particular the nuclear structure inputs
associated with the decay of the compound nucleus (CN).

\begin{figure}[ht!] \begin{center}
\includegraphics[width=.7\columnwidth]{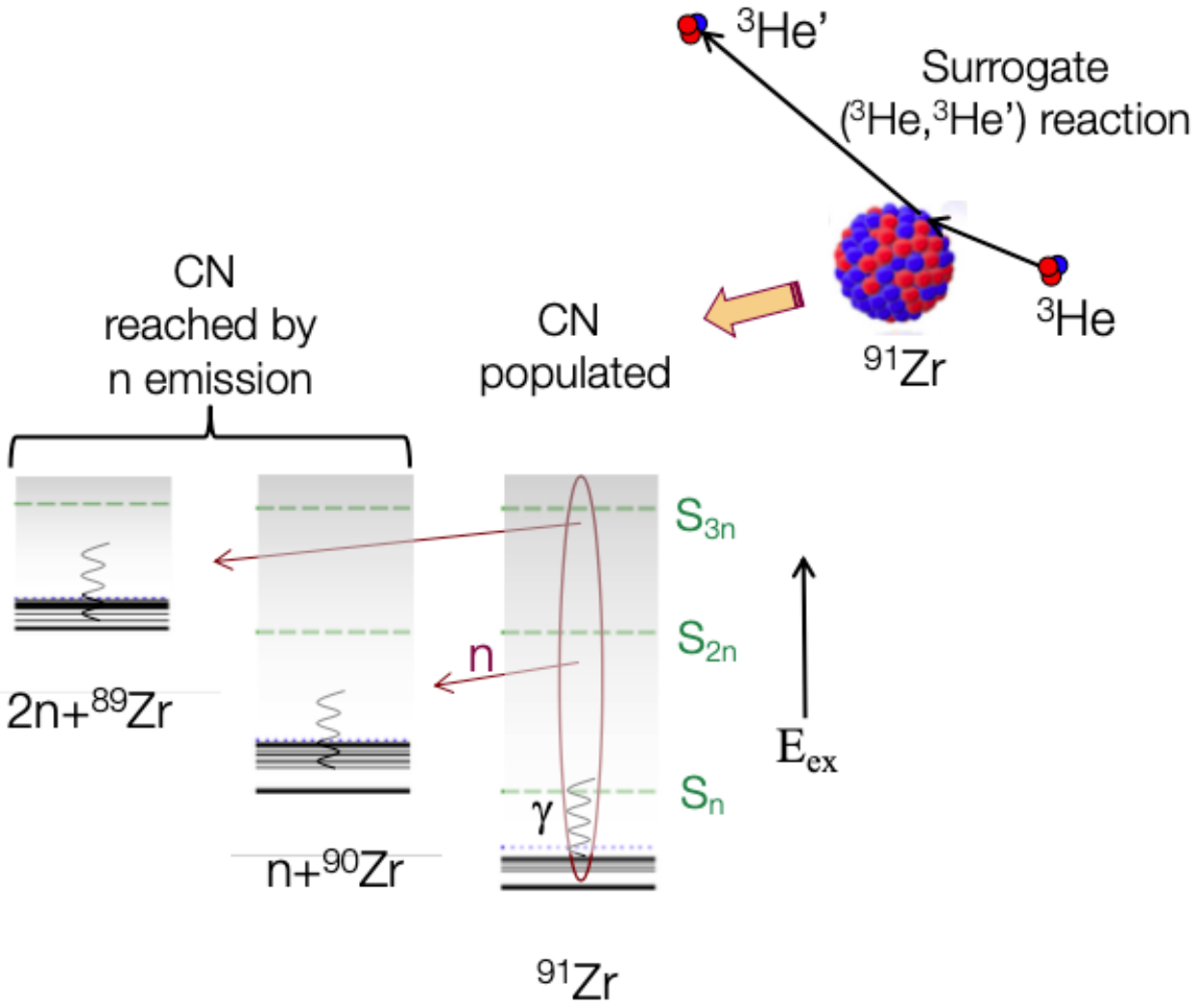} 
\end{center} 
\caption[Surrogate reaction using He3 scattering]{Surrogate reactions approach
  for the simultaneous measurement of $^{90}$Zr$(n,\gamma)$,
  $^{90}$Zr$(n,n^{\prime})$, and $^{90}$Zr$(n,2n)$ cross sections. A recent
  inelastic scattering experiment produced the CN up to about 30 MeV, i.e. above
  the two-neutron threshold.  Subsequent decay via emission
  of $\gamma$s, one neutron, and two neutrons, produces final $^{91}$Zr,
  $^{90}$Zr, and $^{89}$Zr nuclei, respectively. The example here displays a
  situation in which discrete $\gamma$ transitions between low-lying states in
  three nuclei are used to determine the decay channel probabilities. A
  complementary decay measurement that focuses on the detection of neutrons is
  under development as well~\cite{hughes20202n}. The $^{90}$Zr experiment serves as
  a benchmark, since multiple neutron-induced reactions for the stable $^{90}$Zr
  nucleus are known from direct measurements \cite{semkova2010neutron}.}
  \label{Fig_n2nSurrogate} 
\end{figure}

In a surrogate reaction experiment, the CN of interest is produced via an
alternative, experimentally accessible reaction, and the probability of decay
into the reaction channel of interest is measured. From this data, constraints
for the Hauser-Feshbach calculations can be obtained.

The surrogate method has some significant advantages over alternative indirect
approaches: 1) the method does not require measurement of auxiliary nuclear
properties that are not available for unstable nuclei and for which
interpolation or extrapolation procedures are associated with uncontrolled
uncertainties~\cite{escher2018constraining,ratkiewicz2019neutron}, and 2) The
method can be used for reactions that populate energies well above particle
separation thresholds in the CN, i.e. it is applicable not only to $(n,\gamma)$,
but also to $(n,n^{\prime})$, $(n,2n)$, $(n,p)$, $(n,f)$ reactions (and
similarly to charged-particle-induced reactions).

Alternative indirect approaches, in particular the Oslo and $\beta$-Oslo methods
\cite{larsen2019novel}, aim at extracting level densities and $\gamma$-ray
strength functions by populating a CN below the neutron separation energy via a
transfer reaction or $\beta$ decay, respectively, and measuring the resulting
gamma emission. To separate the level density from the gamma-ray strength
function, the Oslo-type analyses require the use of additional information;
typically, this includes average neutron resonance spacings ($D_0$) and the
average radiative widths, $\langle \Gamma_\gamma \rangle$. For neutron-induced
reactions on unstable nuclei, however, these quantities are not available and
are difficult to estimate reliably. In addition, the $(n,n^\prime)$ and $(n,2n)$
reactions of interest here require CN decay information for excitation energies
well above the neutron separation energy.

Both the surrogate method and the Oslo/$\beta$-Oslo methods require the
calculation of the formation of the CN in the desired reaction. This involves,
for neutron-induced reactions, knowledge of a neutron-nucleus optical model
potential. For target nuclei near stability, global nucleon-nucleus optical
models exist \cite{koning2003local,varner1991global}, which are expected to be
reliable at least a few isotopes away from stability. While these optical models
are often applied far from stability, little is known about how well they work
in these areas of the isotopic chart
\cite{johnson2020white,pruitt2023uncertaintyquantified,hebborn2023optical}. More
theoretical work is needed to develop the next generation of optical model
potentials. These need to display the proper dispersive properties and reflect
the correct isospin dependence, and are ideally based on microscopic theories
\cite{dickhoff2019recent,pruitt2020isotopically,whitehead2021global,blanchon2015prospective}.
In addition, new experiments at radioactive beam facilities are needed to
constrain and test the optical models. 

Applications of the surrogate method to $(n,f)$ reactions have a long history
\cite{escher2012compoundnucleara} and in recent years scientists successfully
used the approach to obtain neutron capture cross sections
~\cite{escher2018constraining,ratkiewicz2019neutron,perezsanchez2020simultaneous}.
In this chapter, we focus on possible applications to $(n,n^{\prime})$ and
$(n,2n)$ reactions.

Figure~\ref{Fig_n2nSurrogate} illustrates how the surrogate approach can be used
to determine $^{90}$Zr$(n,\gamma)$, $^{90}$Zr$(n,n^{\prime})$, and
$^{90}$Zr$(n,2n)$ cross sections from a surrogate inelastic scattering
experiment. For incident neutron energies below a few MeV, neutron capture and
inelastic neutron scattering compete with each other, above $E_n \approx $ 10
MeV, one- and two-neutron emission compete with each other. Proton and $\alpha$
emission compete only weakly and have to be accounted for, but are not shown
here. In actinides, fission may compete at all energies. If the surrogate
reaction measurement is designed to cover a broad energy range, it becomes
possible to determine cross sections for all three neutron-induced reactions in
{\em one} experiment. The decay channel of interest is determined either by
measuring $\gamma$ transitions specific to one of the three decay products, or
by detecting outgoing neutrons, in coincidence with the scattered $^{3}$He
particle. Experimentalists conducting these measurements have utilized discrete
$\gamma$ rays and are currently developing the capability to use neutron
measurements.

\section{The Weisskopf Ewing approximation}

\newcommand{\be}{\begin{equation}}
\newcommand{\ee}{\end{equation}} 
\newcommand{\bea}{\begin{eqnarray}}
\newcommand{\eea}{\end{eqnarray}} 
\newcommand{\bitz}{\begin{itemize}}
\newcommand{\eitz}{\end{itemize}}
\newcommand{\ben}{\begin{enumerate}}
\newcommand{\een}{\end{enumerate}} 
\newcommand{\bdesc}{\begin{description}}
\newcommand{\edesc}{\end{description}} 
\newcommand{\idest}{{\it i.e.\ }}
\newcommand{\etal}{{\it et al.\ }} 
\newcommand{\etalx}{{\it et al.}}
\newcommand{\smallfrac}[2]{{\textstyle{\frac{#1}{#2}}}}
\newcommand{\nn}{\nonumber} 
\newcommand{\jpi}{$J\pi$ }
\newcommand{\jpix}{$J\pi$}

In principle, a careful description of the surrogate reaction mechanism is
required to obtain the cross section of the desired reaction. This is because
one must account for the differences in the decay of the CN due to the
angular-momentum and parity differences in the surrogate and desired reactions
(the spin-parity mismatch). Indeed, $(n,\gamma)$ reactions are very sensitive to
spin effects, particularly in nuclei with low level density
\cite{chiba2010verification,escher2010cross,forssen2007determining}. On the
other hand, sensitivity studies for surrogate $(n,f)$ applications have shown
that neglecting the spin-parity mismatch yields reasonable results, except at
low neutron
energies~\cite{younes2003neutron,younes2003simulated,escher2006determining}.
Neglecting the spin-parity mismatch between the surrogate and desired reactions
is known as the Weisskopf-Ewing approximation, and it greatly simplifies the
extraction of the cross sections from surrogate data, as only a simple
theoretical treatment is required.

It is the purpose of this chapter to investigate what is required to determine
reliable cross sections for $(n,n^{\prime})$ and $(n,2n)$ reactions from
surrogate data. Specifically, we carry out sensitivity studies that examine the
validity of the \we approximation for these two reactions for several regions of
the nuclear chart.

In the next section, we review the surrogate reaction formalism and provide
details on the Weisskopf-Ewing approximation. In Section~\ref{sec_method}, we
describe our procedure for testing the assumption of the approximation, and for
investigating the consequences of applying the approximation in situations where
its assumptions are not strictly valid. In Section~\ref{sec_results}, we present
results for zirconium, gadolinium and uranium nuclei, which are representative
of spherical and deformed nuclei, respectively. We summarize our findings and
make recommendations in Section~\ref{sec_outlook}.

\section{Weisskopf-Ewing formalism} \label{sec_formalism}

Here we summarize the Hauser-Feshbach formalism for calculating the cross
section of a compound-nuclear reaction and its relationship to the description
of a surrogate reaction. This clarifies how surrogate reaction data can be used
to constrain calculations for unknown cross sections. We outline the
circumstances under which the Weisskopf-Ewing approximation can be used to
simplify the analysis used to obtain the desired compound cross section.

\subsection{Full modeling of the surrogate reaction}\label{sec_formalism_full}

In a surrogate experiment, such as the one schematically shown in
Figure~\ref{Fig_n2nSurrogate}, the compound nucleus $B^*$ is produced by an
inelastic scattering or transfer reaction $d+D$ $\rightarrow$ $b$ + $B^*$, and
the desired decay channel is observed in coincidence with the outgoing particle
$b$ at angle $\theta_b$.

The probability for forming $B^*$ in the surrogate reaction (with specific
values for $E_{ex}$, $J$, $\pi$) is $F_{\delta}^{CN}(E_{ex},J,\pi,\theta_b)$,
where $\delta$ refers to the surrogate reaction $d+D$ $\rightarrow$ $b$ + $B^*$.
The quantity 
\begin{equation} 
  P_{\delta\chi}(E_{ex},\theta_b) = \sum_{J,\pi}
  F_{\delta}^{CN}(E_{ex},J^\pi,\theta_b) \;\; G_{\chi}^{CN}(E_{ex},J^\pi) \; ,
\label{Eq:SurReact} 
\end{equation} 
which gives the probability that the CN $B^*$ was formed with energy $E_{ex}$
and decayed into channel $\chi$, can be obtained experimentally by detecting a
discrete $\gamma$-ray transition characteristic of the residual nucleus (or some
other suitable observable).

The distribution $F_{\delta}^{CN}(E_{ex},J,\pi,\theta_b)$, which may be very
different from the CN spin-parity populations following the absorption of a
neutron in the desired reaction, has to be determined theoretically, so that the
branching ratios $G_{\chi}^{CN}(E_{ex},J^\pi)$ can be extracted from the
measurements.

In practice, the decay of the CN is modeled using a Hauser-Feshbach-type decay
model and the $G_{\chi}^{CN}(E_{ex},J^\pi)$ are obtained by adjusting parameters
in the model to reproduce the measured probabilities
$P_{\delta\chi}(E_{ex},\theta_b)$. Subsequently, the sought-after cross section
for the desired (neutron-induced) reaction can be obtained by combining the
calculated cross sections $\sigma_{n+A}^{CN}(E_{ex},J^\pi)$ for the formation of
$B^*$ (from $n$+$A$) with the extracted decay probabilities
$G_{\chi}^{CN}(E_{ex},J^\pi)$, see Eq.~\eqref{eq:DesReact}. Modeling the CN
decay begins with an initial (``prior'') description of structural properties of
the reaction products (level densities, branching ratios, internal conversion
rates), plus a fission model for cases which involve that decay mode. Finally, a
procedure for fitting the parameters of the decay models, e.g. via a Bayesian
approach as introduced in Ref.~\cite{escher2018constraining}, needs to be
implemented to determine the desired cross section, along with uncertainties.

This procedure was recently employed to determine cross sections for neutron
capture on the stable $^{90}$Zr and $^{95}$Mo isotopes (for benchmark purposes),
as well as for neutron capture on the unstable $^{87}$Y nucleus
~\cite{escher2018constraining,ratkiewicz2019neutron}.  It was also used to
simultaneously infer the $(n,\gamma)$ and low-energy (n,f) cross sections for
$^{239}$Pu~\cite{perezsanchez2020simultaneous}

Such a full treatment of a surrogate experiment is challenging: It involves
taking into account differences in the angular momentum $J$ and parity $\pi$
distributions between the compound nuclei produced in the desired and surrogate
reactions, as well as their effect on the decay of the compound nucleus.
Predicting the spin-parity distribution $F_{\delta}^{CN}(E_{ex},J,\pi,\theta_b)$
resulting from a surrogate reaction is a nontrivial task since a proper
treatment of direct reactions leading to highly excited states in the
intermediate nucleus $B^*$ involves a description of particle transfers, and
inelastic scattering, to unbound states. In addition, a complete treatment
should include consideration of width fluctuation corrections and the possible
decay prior to reaching equilibrium.

For capture cross sections, it was shown that this type of approach is needed to
account for the spin-parity mismatch in the surrogate
experiment~\cite{escher2010cross,chiba2010verification}, while for fission
applications it often suffices to employ the much simpler \we or ratio
approximations~\cite{escher2006determining}.

\subsection{Weisskopf-Ewing approximation for neutron-nucleus reactions and
surrogate coincidence probabilities} \label{sec_formalism_we}

The Hauser-Feshbach expression for the cross section of the desired
neutron-induced reaction, Eq. \eqref{eq:DesReact}, conserves total angular
momentum $J$ and parity $\pi$. Under certain conditions the branching ratios
$G_{\chi}^{CN}(E_{ex},J^\pi)$ can be treated as independent of $J$ and $\pi$ and
the cross section for the desired reaction simplifies to 
\begin{eqnarray}
\sigma^{WE}_{n+A,\chi}(E_a) &=& 
\sigma^{CN}_{n+A}(E_{ex}) \;
\mathcal{G}^{CN}_{\chi}(E_{ex}) 
\label{Eq:WELimit} 
\end{eqnarray} 
where $\sigma^{CN}_{n+A}(E_{ex}) =\sum_{J\pi} \sigma^{CN}_{n+A} (E_{ex},J^\pi)$
is the cross section describing the formation of the compound nucleus at energy
$E_{ex}$ and $\mathcal G^{CN}_{\chi}(E_{ex})$ denotes the $J\pi$-independent
branching ratio for the exit channel $\chi$. This is the Weisskopf-Ewing limit
of the Hauser-Feshbach theory~\cite{gadioli1992preequilibrium}. 

The \we limit provides a simple and powerful approximate way of calculating
cross sections for compound-nucleus reactions. In the context of surrogate
reactions, it greatly simplifies the application of the method. In section
\ref{sec_formalism_full} we described the process required to obtain the
$J\pi$-dependent branching ratios ${G}^{CN}_{\chi}$ from measurements of
$P_{\delta\chi}(E_{ex})$. In the \we limit, and because $\sum_{J\pi}
F_{\delta}^{CN}(E_{ex},J^\pi)=1$,
\begin{equation}\label{Eq:WElimit2}
P_{\delta\chi}(E_{ex}) = {\mathcal G}^{CN}_{\chi}(E_{ex}). 
\end{equation}
Calculating the direct-reaction probabilities
$F_{\delta}^{CN}(E_{ex},J,\pi,\theta_b)$ and modeling the decay of the compound
nucleus are no longer required in this approximation. (In actual applications,
experimental efficiencies have to be included when determining
$P_{\delta\chi}(E_{ex})$; these are omitted for simplicity here, but are
accounted for in the analysis of surrogate experiments.)

The conditions under which the approximate expressions \eqref{Eq:WELimit}) and
\eqref{Eq:WElimit2} are obtained from equations \eqref{eq:DesReact} and
\eqref{Eq:SurReact} are discussed in the appendix.

In addition, the Weisskopf-Ewing approximation can be used in situations in
which the surrogate reaction produces a spin distribution that is very similar
to that of the desired reaction, i.e. 
\begin{align}\label{equalspins}
	F_\delta^{CN}(E_{ex},J^\pi) &\approx F_{n+A}^{CN}(E_{ex},J^\pi)
 \equiv
	\frac{ \sigma_{n+A}^{CN}(E_{ex},J^\pi) } {\sum_{J\pi'}
	\sigma_{n+A}^{CN}(E_{ex},J^{\pi'}) },
\end{align}
since the weighting of the $J^\pi$-dependent decay probabilities in
the measured $P_{\delta\chi}(E_{ex})$ is the same as the weighting relevant to
the desired reaction. While some intuitive arguments have been forwarded in
favor of specific surrogate reaction mechanisms that might satisfy the condition
\eqref{equalspins}, not much is actually known about what spin-parity
distributions $F_\delta^{CN}$ are obtained when producing a CN at high
excitation energies ($E_{ex} >$ 5 MeV) via inelastic scattering or a transfer
reaction. We therefore investigate both the dependence of realistic decay
probabilities $G_{\chi}^{CN}(E_{ex},J^\pi)$ on spin and parity
(Section~\ref{sec_method_strategy}) and the impact of using the \we
approximation in situations in which $G_{\chi}^{CN}(E_{ex},J^\pi)$ depends on
spin and parity (Section~\ref{sec_method_surrogateJPi}).

\subsection{Conditions of the Weisskopf-Ewing limit} \label{sec_appendix}

As discussed in Section~\ref{sec_formalism_we}, if the decay probabilities
$G_{\chi}^{CN}(E_{ex},J^\pi)$ are independent of spin and parity, or the
surrogate reaction produces a \cn spin distribution which is very similar to
that produced by the neutron-induced reaction, the cross section for the desired
reaction can be obtained very simply as: 
\begin{align} 
 \sigma_{n+A,\chi}(E_{n})
= \sigma_{n+A}^{CN}
	(E_{ex}) P_{\delta\chi}^{CN} (E_{ex}),
\end{align} 
where $P_{\delta\chi}^{CN} (E_{ex})$ is the coincidence probability determined
from the surrogate measurement.

The latter of these options, the `serendipitous' or `matching' condition
requires that $F_\delta^{CN}(J^\pi) \approx$ $F_{n+A}^{CN}(E_{ex},J^\pi)$ holds.
A comparison of $F_{n+A}^{CN}(E_{ex},J^\pi)$ for representative nuclei and
energies $E_{ex}$, shown in Figure~\ref{Fig_nInducedSpins} of this chapter and
in Figure 3 of Ref.~\cite{escher2010cross}, with realistic surrogate spin-parity
distributions, such as those shown in Figure~\ref{Fig_SurrSpins}, indicates that
it is difficult to identify and carry out a surrogate reaction experiment that
can achieve this condition.

Here, we briefly review the conditions in which the decay probabilities become
approximately independent of $J^\pi$, \idest $G_{\chi}^{CN}(E_{ex},J^\pi)$
$\rightarrow {\cal G}_{\chi}^{CN}(E_{ex})$ (see also
Refs.~\cite{gadioli1992preequilibrium,escher2006determining}):

First, the energy of the compound nucleus has to be sufficiently high, so that
almost all channels into which the nucleus can decay are dominated by integrals
over the level density. In that case, the denominator in Eq.
\eqref{Eq:DecayBranching} does not include decays to discrete levels.

Second, correlations between the incident and outgoing reaction channels, which
can be formally accounted for by including width fluctuation
corrections~\cite{hilaire2003comparisons}, have to be negligible. These
correlations enhance elastic scattering, at the expense of the inelastic and
reaction cross sections, and are most prominent at the low energies relevant to
capture reactions. Width fluctuations are negligible if the first condition
(above) is satisfied.

Third, the transmission coefficients $T^{J}_{\chi' l'_c j'_\chi}$ associated
with the available exit channels have to be independent of the spin of the
states reached in these channels. This condition is sufficiently well satisfied
since the dependence of transmission coefficients on target spin is very weak
and, in fact, is ignored in many Hauser-Feshbach codes.

Fourth, the level densities $\rho_{j_C}$ in the available channels have to be
independent of parity and their dependence on the spin of the relevant nuclei
has to be of the form $\rho_{j_C} \propto (2{j_C} + 1)$. While level densities
are known to depend on parity, that dependence becomes weaker with increasing
excitation energy and is often ignored in statistical reaction calculations. In
addition, many successful applications use level densities that are parametrized
in a form that is factorized (for each parity) as: 
\begin{align} 
 \rho_{j_C}(U_C) = w(U_C)\frac{(2j_C+1)}{2\sigma_C^2}
  \exp\left(\frac{-j_C(j_C+1)}{2\sigma_C^2}\right), 
\end{align}
where $w(U_C)$ contains the energy dependence of the level density and
$\sigma_C$ is the spin cut-off factor. At low energies ($E_{ex} \leq 3$ MeV),
typical values for $\sigma_C^2$ are 7-10 in the Zr region and 12-16 in the Gd
region~\cite{vonegidy2008spin}. As $E_{ex}$ increases from a few MeV to about 20
MeV, $\sigma_C^2$ can increase by a factor of 4 or more for these mass
regions~\cite{vonegidy2009experimental}. If we then assume that the spins
populated in the residual nucleus are small compared to the $\sigma_C$, the
level density can be written as 
\begin{align} 
  \rho_{j_C}(U_C) \approx \frac{w_{C}(U_C)}{2\sigma_C^2}(2j_C+1).
\end{align}

When the above conditions are satisfied, the decay probabilities from Eq.
\eqref{Eq:DecayBranching} take the form: 
\begin{equation}\label{Gapprox}
G_{\chi}^{CN}(E_{ex},J^\pi) =  \frac{
  \sum_{l_c j_\chi j_C} \int T^J_{\chi l_c j_\chi} w_{C}(U_C)(2j_C+1) dE_{\chi}
} {
 \sum_{\chi' l_c' j_\chi' j_C'} \int
      T^J_{\chi' l_c' j_\chi'} (E_{\chi'}) w_{C'}(U_C')(2j_C'+1) dE_{\chi'}
}. 
\end{equation}
We can carry out the sum over $j_C$ if we use the triangle rule
$|j_{\chi}-j_c|<j_C<|j_{\chi}+j_c|$ to obtain the identity 
\begin{align}
	\sum_{j_{C}}(2j_C+1) = (2j_{\chi}+1)(2j_c+1),
\end{align} 
analogously for the $j_\chi$: 
\begin{align}
	\sum_{j_{\chi}}(2j_\chi+1) = (2J+1)(2l_c+1), 
\end{align} 
to obtain the spin-independent decay probabilities:
\begin{equation}\label{Gapprox2} 
\mathcal{G}_{\chi}^{CN}(E_{ex}) =   \frac{
  \left( \sum_{l_c} (2l_c+1) T_{\chi l_c } \right) \int (2j_c+1) w_{C}(U_C)
  dE_{\chi}
} {
 \left(\sum_{\chi' l_c' }
      (2l_c+1)T_{\chi' l_c'} (E_{\chi'}) \right) \int (2j_c'+1)w_{C'}(U_C')
      dE_{\chi'}
}.  
\end{equation}

In summary, in order for the $G_{\chi}^{CN}(E_{ex},J^\pi)$ to become
independent of spin and parity, the energy $E_{ex}$ of the \cn must be high
enough so that decays to the continuum of residual nuclei dominate, and the
reaction must populate spins that are small relative to the spin cutoff
parameter. Since neutron-induced reactions and surrogate reactions can produce
different spin distributions, it is possible that the conditions for the
validity of the \we approximation are satisfied for one type of reaction, but
not the other.

\section{Assessing the validity of the Weisskopf-Ewing approximation}
\label{sec_method}

As discussed in the previous section, there are two scenarios in which it is
clearly valid to employ the \we approximation in the analysis of a surrogate
experiment: (a) The decay probabilities $G_{\chi}^{CN}(E_{ex},J^\pi)$ are
independent of \jpi for the decay channel $\chi$ of interest; or (b) The
surrogate and desired reactions produce identical spin distributions
(``serendipitous'' or ``matching'' approach~\cite{escher2012compoundnucleara}).
In addition, there are some intermediate situations in which a \we analysis can
give a good approximation to the true cross section. For instance, it is
possible that the decay probabilities $G_{\chi}^{CN}(E_{ex},J^\pi)$ are only
moderately sensitive to $J\pi$, and that the surrogate and desired reactions
populate somewhat similar \cn spins and parities, so that violations of the \we
limit may have little impact on the extracted cross section. Investigations into
the possibility of using the \we approximation must therefore consider {\em
both} the behavior of the decay probabilities $G_{\chi}^{CN}(E_{ex},J^\pi)$ for
the decay channel $\chi$ of interest {\em and} their influence in typical
surrogate reaction analyses.

Earlier studies, which have done that, demonstrated that it is not {\em a
priori} clear whether the \we limit applies to a particular reaction in a given
energy
regime~\cite{escher2006determining,forssen2007determining,escher2010cross,chiba2010verification}.
For fission applications, it was found that using the \we approximation gives
reasonable cross sections, with violations of the \we limit occurring primarily
at low energies ($E_n$ below 1-2 MeV) and at the onset of first and
second-chance fission~\cite{escher2006determining}. For neutron capture
reactions, however, the $G_{\gamma}^{CN}(E_{ex},J^\pi)$ were found to be very
sensitive to the \jpi and no circumstances have been identified so far in which
the \we limit can be used to obtain capture cross
sections~\cite{escher2010cross}.

In the present study we focus on the proposed use of the surrogate method to
determine $(n,n^{\prime})$ and $(n,2n)$ cross sections. To study the validity of
the \we approximation, we proceed in two steps:

\ben \item Investigation of the \jpi dependence of the decay probabilities
$G_{\chi}^{CN}(E_{ex},J^\pi)$ for $\chi = $ $1n$ and $2n$, \idest for one- and
two-neutron emission. \item Assessment of the impact of the \jpi dependence of
the $G_{\chi}^{CN}(E_{ex},J^\pi)$ on cross sections extracted by using the \we
approximation. \een

\subsection{Method for determining spin-parity dependence}
\label{sec_method_strategy}

In the first step, we obtain the $G_{\chi}^{CN}(E_{ex},J^\pi)$ from
well-calibrated Hauser-Feshbach calculations that involve the relevant decay
channels. We selected $n + ^{90}$Zr, $n + ^{157}$Gd, and $n + ^{238}$U as
representative cases for neutron reactions on spherical and deformed nuclei,
with the uranium case representing a nucleus for which fission competes with
particle evaporation and $\gamma$ emission.

For each nucleus, we carried out a full Hauser-Feshbach calculation of the
neutron-induced reaction and calibrated the model parameters to give an overall
good fit of the known neutron cross sections. This local optimization of model
parameters allows us to isolate the spin-parity effects from model
uncertainties. Our optimization procedure accounted for pre-equilibrium effects
using the two-exciton model \cite{koning2004global}, and other competing decay
channels.  This is necessary to accurately and realistically reproduce the data
without biasing the model-space parameters. In contrast, the calculations
described in this and the following section include only contributions from \cn
decay. This is consistent with the goal of investigating the ability to
determine the compound cross section from a \we analysis of surrogate data. 

The calculations were carried out with Hauser-Feshbach codes {\sc
Stapre}~\cite{uhl1976stapre} and {\sc YAHFC}~\cite{ormand2021monte}. The results
discussed here are obtained using the latter. We extracted the branching ratios
$G_{xn}^{CN}(E,J^\pi)$ for one- and two-neutron emission ($x=1$ and 2,
respectively) for a range of spin and parity values of the initially formed
compound nuclei $^{91}$Zr$^*$, $^{158}$Gd$^*$, and $^{238}$U$^*$, and
investigated their behavior as a function of the excitation energy $E_{ex}$ of
the CN. Our findings are discussed in Section~\ref{subsec_results_decayProbs}.

\subsection{Method for demonstrating impact of spin-parity dependence}
\label{sec_method_surrogateJPi}

In the second step, we employ the decay probabilities
$G_{xn}^{CN}(E_{ex},J^\pi)$ extracted above to simulate the results of possible
surrogate measurements. This is done by calculating the coincidence
probabilities given by equation \eqref{Eq:SurReact}, which are ordinarily
measured in a surrogate experiment, by multiplying the
$G_{xn}^{CN}(E_{ex},J^\pi)$ with several schematic spin-parity distributions
$F^{CN}_{\delta}(E_{ex},J^\pi)$, summed over all relevant spins and parities:
\bea P_{xn}^{sim}(E_{ex}) &=& \sum_{J\pi} F^{CN}_{\delta}(E_{ex},J^\pi)
G_{xn}^{CN}(E_{ex},J^\pi). \eea We normalized the distributions $\sum_{J\pi}
F^{CN}_{\delta}(E_{ex},J^\pi) = 1$ and did not consider angle dependencies.
Multiplication of these simulated coincidence probabilities
$P_{xn}^{sim}(E_{ex})$ by the CN-formation cross section
$\sigma^{CN}_{n+A}(E_{ex})$ then yields cross sections
$\sigma^{WE}_{(n,n^{\prime})}(E_n)$ and $\sigma^{WE}_{(n,2n)}(E_n)$ that
correspond to a \we analysis of the simulated surrogate measurement: 
\begin{equation}
   \sigma^{WE}_{(n, xn)}(E_n) = \sigma^{CN}_{n+A}(E_{ex}) P^{sim}_{xn}(E_{ex})
\end{equation} 
for $x=1,2$. In Section~\ref{subsec_results_WE}, we compare the so extracted
cross sections for various spin-parity distributions $F^{CN}_{\delta}$ to each
other and to the known desired cross sections.

To select relevant \jpi distributions for our study, we briefly summarize what
is known about \jpi distributions that typically occur in neutron-induced as
well as surrogate reactions.

\subsubsection{Spin-parity distributions in neutron-induced reactions.}

\begin{figure}[ht!] \begin{center}
\includegraphics[width=.6\columnwidth]{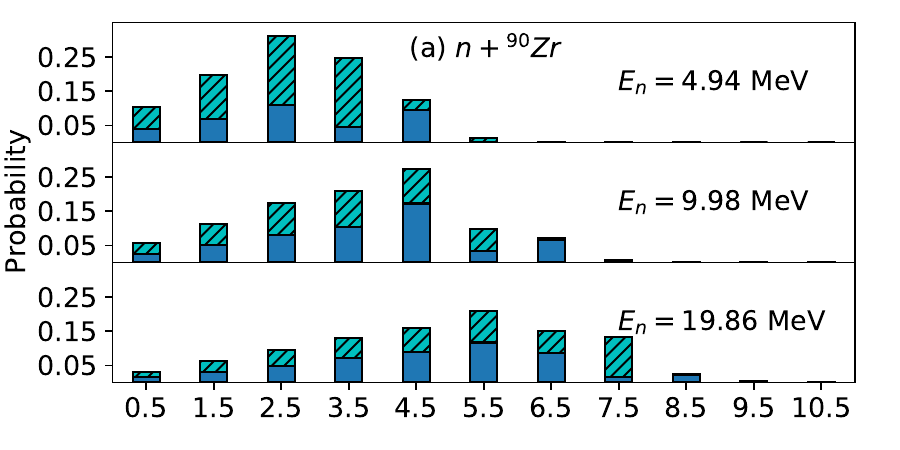}
\includegraphics[width=.6\columnwidth]{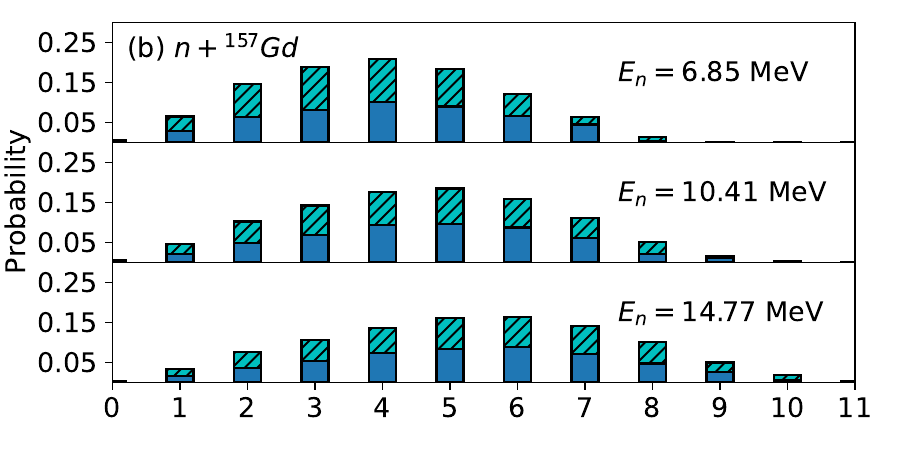}
\includegraphics[width=.6\columnwidth]{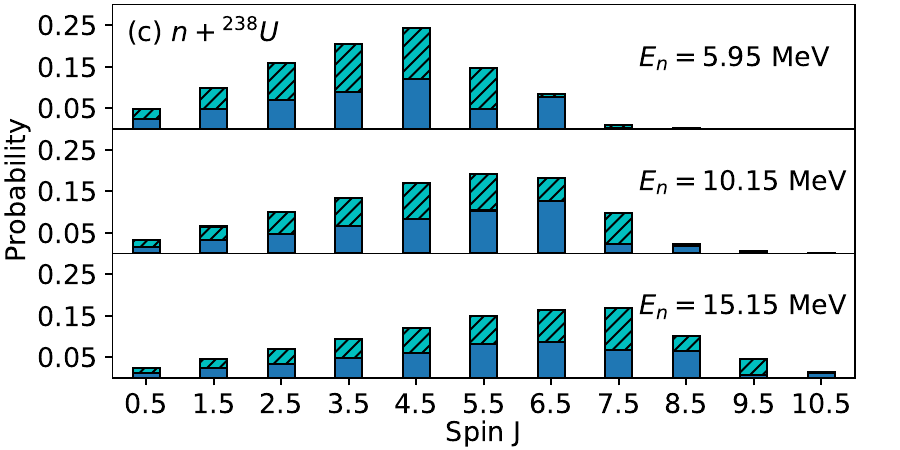}
\end{center} 
\caption[Realistic neutron-capture spin-parity distributions]{(Published in~\cite{gorton2023cross}.) Spin-parity
  distributions for compound nuclei produced in neutron-induced reactions, for
  several neutron energies $E_n$.  Solid bars are positive- and hatched bars are
  negative-parity probabilities.  Panels (b) n+$^{157}$Gd and (c) n+$^{238}$U
  are representative of deformed rare-earth and actinide nuclei, respectively,
  while panel (a) presents the case of a near-closed shell nucleus, n+$^{90}$Zr.
  Neutron energies below 1 MeV are important for neutron capture
reactions~\cite{escher2010cross}. For the $(n,n^{\prime})$ and $(n,2n)$
applications considered in this chapter, neutron energies between about 5 and 20
MeV are relevant.} \label{Fig_nInducedSpins} \end{figure}

Figure~\ref{Fig_nInducedSpins} shows spin-parity distributions relevant to
neutron-induced reactions, as predicted by calculating the compound-formation
cross sections for various spins and parities, at the energies indicated. For
Zr, a spherical optical-model calculation is sufficient, while rare earths and
actinides require coupled-channels treatments, which can be carried out by
suitably deforming a spherical optical model, see
Ref.~\cite{nobre2014coupledchannel,nobre2015derivation}, or by using a
coupled-channels scheme that is specifically adjusted for the nucleus or nuclear
region of interest, see
Refs.~\cite{soukhovitskii2016nucleon,soukhovitskii2020erratum,maslov2004238u,dietrich2012targetstate,escher2010cross}.
We have used the Koning-Delaroche optical model \cite{koning2003local} for Zr
and Gd, and
Soukhovitskii~\cite{soukhovitskii2016nucleon,soukhovitskii2020erratum} for U.

For the $(n,n^{\prime})$ and $(n,2n)$ applications considered here, neutron
energies between about 5 and 20 MeV are relevant. The examples selected here
involve target nuclei with low spins ($3/2^-$ for $^{157}$Gd and $0^+$ for the
even-even $^{90}$Zr and $^{238}$U nuclei), so the spin-distributions are closely
connected to the angular-momentum transferred in the reaction.

Panel (a) shows the population of positive and negative parity states for the
n+$^{90}$Zr example, for several neutron energies $E_n$. At $E_n \approx$ 1 MeV,
p-wave capture dominates~\cite{forssen2007determining} and produces a
distribution that favors negative-parity states within a narrow range of spins.
As the energy increases, contributions from higher partial waves result in
smoother distributions, centered at larger angular momentum values, and with a
more equal partition between positive and negative spins.

Panels (b), for n+$^{157}$Gd, and (c), for n+$^{238}$U, are representative of
the situations one encounters for deformed rare-earth and actinide nuclei,
respectively. Overall, the distributions are smoother for the deformed nuclei
than for the Zr case and involve larger values of angular momentum. With
increasing $E_n$, the positive and negative parity distributions become similar,
while at low energies, $E_n < $ 1 MeV, the distributions can look quite
different from each other~\cite{escher2010cross}.

\subsubsection{Spin-parity distributions in surrogate reactions.}

The findings of the following illustrate that it is {\em not} correct to assume
that the spin-parity distribution of a \cn produced in a surrogate reaction is
given by the spin and parity behavior of the level density for that nucleus.
The reaction mechanism plays a critical role in selecting which states act as
doorways into the compound nucleus. The population of these doorway states
determines the \jpi distribution for the surrogate reaction.

Figure~\ref{Fig_n2nSurrogate} illustrates schematically the excitation energies
that a surrogate reaction has to populate in order to produce decay information
relevant to $(n,\gamma)$, $(n,n^{\prime})$ and $(n,2n)$ reactions. For neutron
capture, $E_{ex}$ values between about 5 and 10 MeV have to be reached, for
inelastic scattering, energies between approximately 10 and 20 MeV are relevant,
and for $(n,2n)$ reactions, $E_{ex} =$ 20-30 MeV are important. These energy
regimes exhibit high level densities, and transfer reactions aiming to populate
these energy ranges are very different from those used for traditional nuclear
structure studies. It should therefore not surprise that standard DWBA or even
coupled-channels calculations cannot be used to reliably calculate the direct
(surrogate) reactions that produce such states.

\begin{figure}[ht!] \begin{center}
\includegraphics[width=.7\columnwidth]{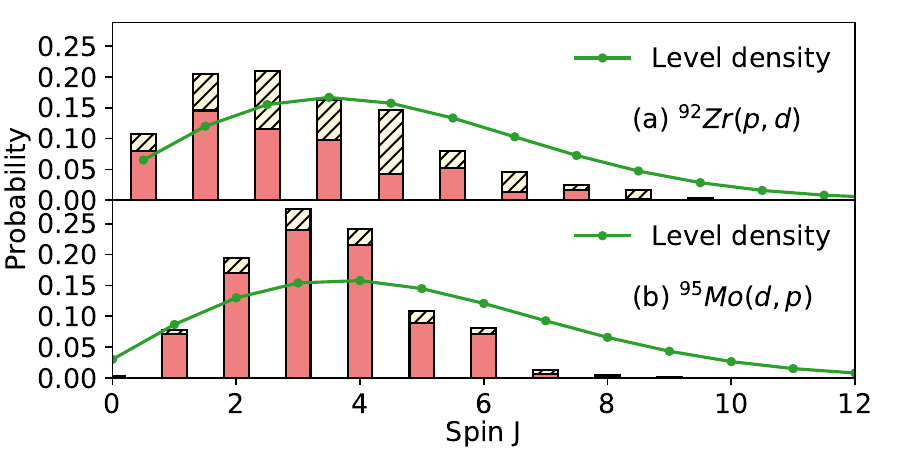}
\end{center} 
\caption[Realistic surrogate spin-parity distributions]{
(Published in~\cite{gorton2023cross}.) Spin-parity distributions (bars) near the neutron separation energy, as
predicted for use with specific surrogate experiments. Solid bars are
positive-parity and hatched bars are negative-parity probabilities. Panel (a)
shows the half-integer J distribution in the compound nucleus $^{91}$Zr$^*$
resulting from a $^{92}$Zr(p,d) reaction with $E_p$ = 28.5 MeV at $E_{ex}$ =
7.25 MeV \cite{escher2018constraining}. Panel (b) shows the integer valued
result for $^{95}$Mo$(d,p)$ surrogate reaction with $E_d$ = 12.4 MeV at $E_{ex}$
= 9.18 MeV \cite{ratkiewicz2019neutron}. In both cases, the predicted
spin-parity distributions were used in combination with models for the decay of
the respective compound nuclei, leading to the successful determination of
(benchmark) neutron capture cross sections. For comparison, the spin
distribution calculated from an energy-dependent level density model, which
assumes equal parity distribution, is given by the green solid curve
\cite{vonegidy2009experimental}.} \label{Fig_SurrSpins} \end{figure}

Predicting the spin-parity distributions for these higher excitation energies
requires taking into account both the surrogate reaction mechanism and the
nuclear structure at these higher energies. For instance, to calculate the \jpi
population in the \cn $^{91}$Zr$^*$ that was produced via the $^{92}$Zr(p,d)
pickup reaction in a recent surrogate experiment with $E_p$ = 28.5
MeV~\cite{escher2018constraining}, it was necessary to consider the structure of
deep neutron hole states, which exhibit considerable spreading
\cite{duhamel1981neutron,escher2012compoundnucleara}. Furthermore, two-step
mechanisms involving $(p,d^{\prime})(d^{\prime},d)$ and
$(p,p^{\prime})(p^{\prime},d)$ combinations of inelastic scattering and pickup
contribute significantly to the reaction. These have a strong influence on the
final spin-parity distribution in $^{91}$Zr$^*$~\cite{escher2018constraining},
which is shown for $E_{ex}$ = 7.25 MeV in Figure~\ref{Fig_SurrSpins}(a).  The
influence of the reaction mechanism is reflected in the differences between the
predicted spin-parity population (bars) and the spin distribution in a
representative level density model at the same excitation energy (green curve). 

Around the neutron separation energy, \idest in the energy region of interest to
neutron capture, the angular behavior of the (p,d) cross section was found to be
fairly structureless, and the \jpi distribution was seen to vary little over
several MeV around $E_{ex}$ = $S_n(^{91}$Zr$)=$ 7.195
MeV~\cite{escher2018onenucleon}.  These observations reflect the fact that the
surrogate reaction does not produce a simple single-particle excitation, but
populates specific {\em doorway} states which mix with neighboring complex
many-body states to form the compound nucleus.

The $(d,p)$ transfer reaction, which -- at first glance -- seems to be a
well-matched surrogate for neutron-induced reactions, turns out to involve
non-trivial reaction mechanisms as well. The case of interest is that in which
the deuteron breaks up in the combined Coulomb-plus-nuclear field, and the
neutron is absorbed while the proton escapes and is observed in a
charged-particle detector. Calculating the resulting \cn \jpi distribution
requires a theoretical description that separates elastic from nonelastic
breakup and, in principle, one also needs to separate out inelastic breakup,
rearrangement, and absorption. This challenge has generated strong interest in
developing a more detailed formalism for inclusive $(d,p)$
reactions~\cite{lei2015numerical,lei2015reexamining,potel2015establishing,carlson2016inclusive,potel2017complete}.
This formalism was used to calculate the \jpi distribution relevant to the
$^{95}$Mo$(d,p)$ surrogate reaction described in
Ref.~\cite{ratkiewicz2019neutron}.  The calculated \jpi distribution, for
excitation energies near the neutron separation energy in $^{95}$Mo is shown in
Figure~\ref{Fig_SurrSpins}(b).  Here, again, the predicted spin-parity
distribution (bars) does not follow the distribution of spins that are expected
to be available at this energy, based on a representative level density model
(green curve).

Inelastic scattering with charged light ions is a third type of reaction that
has been employed in surrogate reaction
measurements~\cite{scielzo2010measurement,ressler2011surrogate,hughes2014pu,ota2015spin,perezsanchez2020simultaneous}.
From these experiments, as well as from traditional studies of giant
resonances~\cite{bertrand1980giant,bonetti1984inelastic,martin1979excitation},
it is known that inelastic scattering can produce a compound nucleus at a wide
range of excitation energies. There is evidence that this type of reaction is
also likely to produce \jpi distributions that are broad and may be centered at
angular momentum values of 5-10 $\hbar$
\cite{scielzo2010measurement,perezsanchez2020simultaneous}.  Furthermore, for
inelastic $\alpha$ scattering, a staggering of even and odd parity populations
is expected, since the reaction populates predominantly natural-parity states.

\subsubsection{Schematic spin-parity distributions}
\label{sec_method_schematicSpins}

\begin{figure}[ht!] \begin{center}
\includegraphics[width=.7\columnwidth]{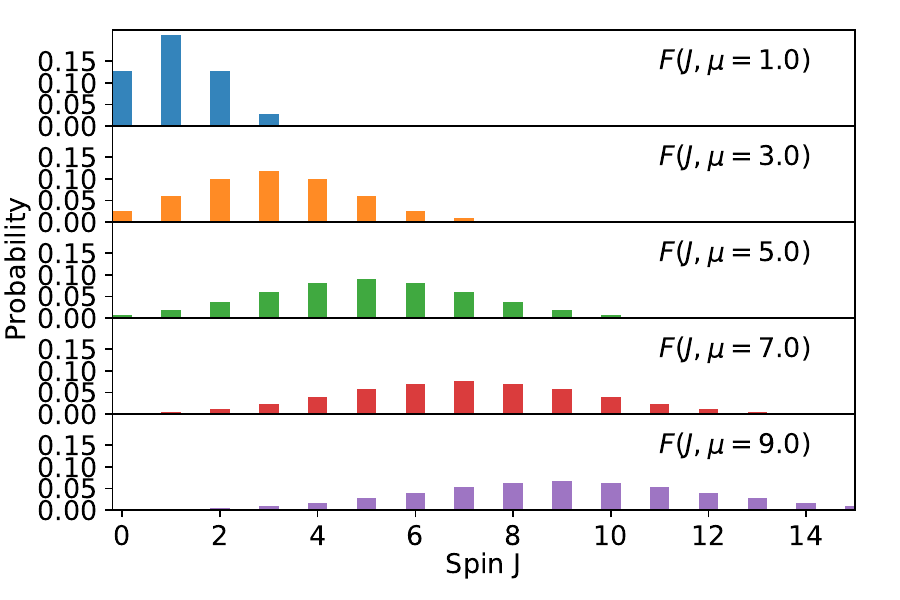}
\end{center} 
\caption[Schematic surrogate spin-parity distributions]{(Published in~\cite{gorton2023cross}.) Schematic spin distributions
employed in the current study. Each is of the form $F(J,\mu) \propto {\cal N}
(m=\mu, sd=\sqrt{\mu})$, where $\cal N$ is a normal distribution and mean spin
$\mu$ is indicated in the legend. The spin values $J$ are either integer or
half-integer, for even-$A$ and odd-$A$ nuclei, respectively, and equal probability
is assigned to positive and negative parity states.}
\label{Fig_SchematicSurrSpins} \end{figure}

In order to investigate the impact of a spin-parity mismatch between the desired
and surrogate reaction on the cross section obtained from a \we analysis, we
employ the schematic distributions $F_{\delta}^{CN}(J^\pi)$ shown in
Figure~\ref{Fig_SchematicSurrSpins}. We include distributions that are centered
at both low and high angular-momentum values and allow for more spread-out
distributions in the latter case. The distributions centered at low $J$ values
allow us to investigate situations in which the surrogate reaction populates
lower spins than the desired reaction. Variations in parity are not explicitly
considered for this part of the sensitivity study, as we found the decay
probabilities to be less sensitive to parity than to variations in spin.

The distributions shown will be combined with the decay probabilities
$G_{\chi}^{CN}(E_{ex},J^\pi)$ extracted from our calibrated Hauser-Feshbach
calculations (see Section~\ref{subsec_results_decayProbs}) to simulate a range
of possible surrogate data $P_{\delta\chi}(E_{ex},\theta)$ using
Eq.~\eqref{Eq:SurReact}. For simplicity, we will neglect the energy dependence
of the \jpi distributions. This should be a reasonable approach for our
sensitivity studies, as recent results indicate that these distributions vary
slowly with energy \cite{ratkiewicz2019neutron,escher2018constraining}.

\section{Results} \label{sec_results}

We first demonstrate that the one- and two-neutron decay probabilities depend on
the spin, and to a lesser extent, the parity of the compound nucleus. The
dependence is strongest at low energies and for spherical nuclei, and lesser at
higher energies and for deformed nuclei. Then, we show the impact of the \we
approximation on the outcome of simulated surrogate experiments, giving insight
into the effect that the spin dependence has on predicted cross sections.

\subsection{Decay probabilities for representative nuclei}
\label{subsec_results_decayProbs}

\begin{figure}[ht!]
\begin{center}
\includegraphics[width=.6\columnwidth]{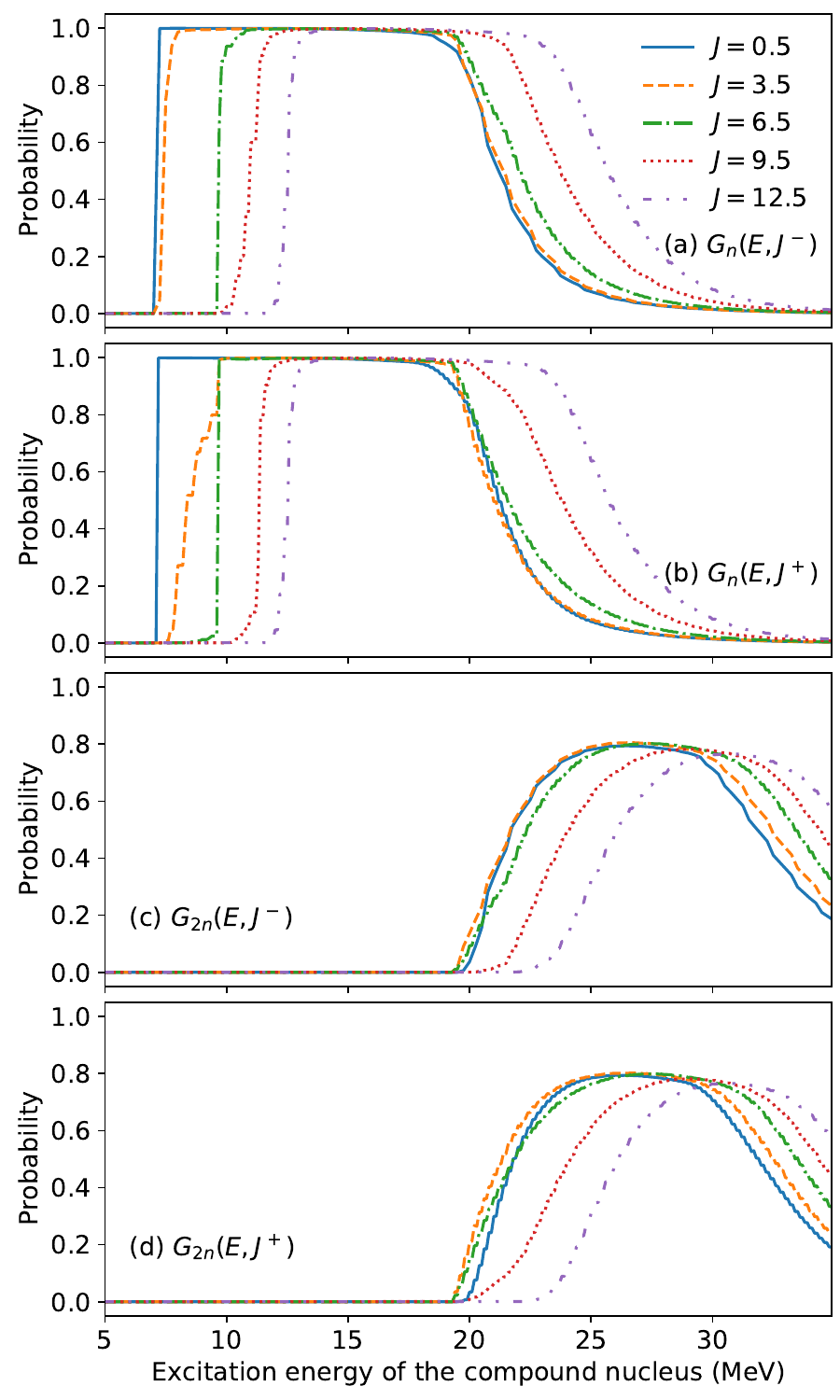}
\end{center}
\caption[Simulated surrogate decay probabilities of Zr91]{ (Published in~\cite{gorton2023cross}.) robabilities for
  neutron emission from the $^{91}$Zr$^*$ nucleus, as function of excitation
  energy, for various \jpi values of the compound nucleus. Both decay channels
  exhibit a strong dependence on the spin of the compound nucleus. The variance
is seen to be greatest at the onset of one-neutron emission, near
$E_{ex}=S_n(^{91}$Zr$)=7.194$ MeV. } \label{Fig_decayProbs_zirconium}
\end{figure}

$G_{xn}^{CN}(E_{ex},J^\pi)$ for one- and two-neutron emission from the compound
nucleus $^{91}$Zr$^*$ are shown in Figure~\ref{Fig_decayProbs_zirconium}, for
both positive and negative parities and a variety of spins. The behavior of
$G_{xn}^{CN}(E_{ex},J^\pi)$ just above the CN separation energy, corresponding
to $E_{ex}=S_n(^{91}$Zr$)$ $=7.194$ MeV, is governed by the interplay of the
neutron-transmission coefficients and the low-energy structure of the residual
nucleus $^{90}$Zr which is reached by one-neutron emission. The situation is
schematically illustrated in Figure~\ref{Fig_n2nSurrogate}. Due to the shell
structure of the nucleus, the low-energy spectrum of $^{90}$Zr is very sparse,
with the first excited state occurring at 1.76 MeV. Since both the ground state
and the first excited state have $J^{\pi} = 0^+$ and s- and p-wave neutron
emission dominates at low energies, the residual nucleus can only be reached
from low-spin states in the compound nucleus $^{91}$Zr$^*$. This suppression of
neutron emission from all but the lowest spin states in $^{91}$Zr$^*$ is well
known from earlier studies of neutron capture reactions, and a dependence on
parity is observed as well
~\cite{forssen2007determining,escher2012compoundnucleara,boutoux2012study}.

As the excitation energy in $^{91}$Zr$^*$ increases, additional states in the
residual nucleus become accessible and the decay probabilities
$G_{xn}^{CN}(E_{ex},J^\pi)$ for higher $J$ values take on non-zero values. In
the region between $E_{ex} = 15 - 20$ MeV, the one-neutron emission probability
is essentially unity, because of the weakness of competing decay channels.

In the energy region between 20 and 27 MeV, we observe the transition from
predominantly one-neutron emission to two-neutron emission. We see significant
dependence of the branching ratio on the spins of the compound nucleus for $J\ge
6.5$, while there is much weaker dependence for $J\le 6.5$. The decay
probabilities are not very sensitive to parity. 

\begin{figure}[ht!] \begin{center}
\includegraphics[width=.6\columnwidth]{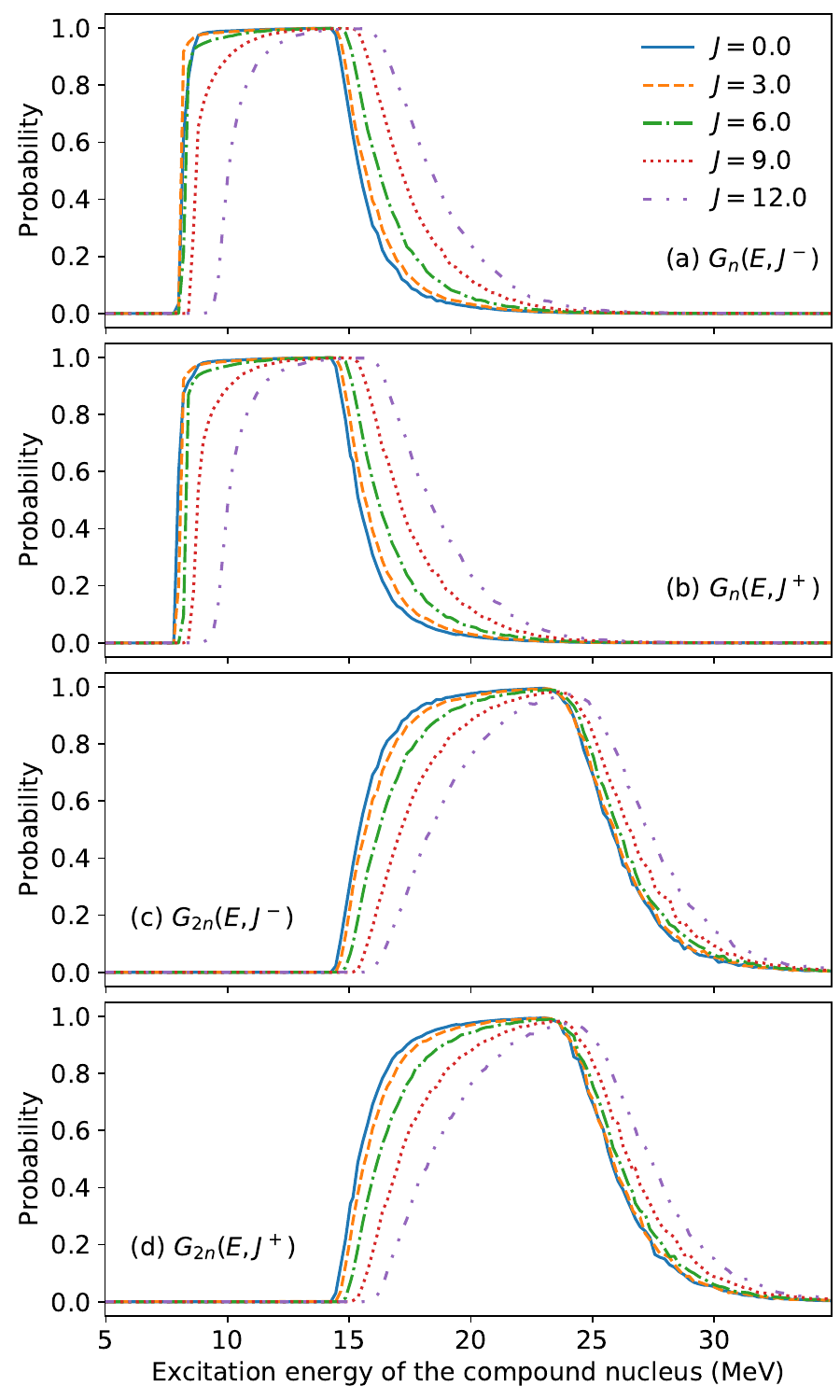}
\end{center}
\caption[Simulated surrogate decay probabilities of Gd158]{ (Published in~\cite{gorton2023cross}.) Probabilities for
  one-and two-neutron emission from the $^{158}$Gd$^*$ nucleus, as function of
  excitation energy, for various \jpi values of the compound nucleus. The decay
  probabilities for both channels are seen to depend on the angular-momentum
states populated in the compound nucleus, at the onset of one-neutron emission
near $E_{ex}=S_n(^{158}$Gd$)=7.937$ MeV and in the transition region where the
two-neutron channel opens. } \label{Fig_decayProbs_gadolinium} \end{figure}

Figure~\ref{Fig_decayProbs_gadolinium} shows the analogous one- and two-neutron
emission probabilities for the decay of the rare-earth nucleus $^{158}$Gd.
Here, the dependence on spin is weaker than in the Zr case, especially near the
one-neutron separation energy of the compound nucleus. This is primarily due to
the significantly higher level density in the gadolinium nuclei: While the first
excited state in $^{90}$Zr is at 1.76 MeV, there are 15 levels below 0.5 MeV in
$^{157}$Gd. In general, the level densities in deformed nuclei are much higher,
and the sensitivity of the \cn decays to spin and parity is reduced. This is
also true at higher energies: The competition between one- and two-neutron
emission shows significant dependence on the compound-nuclear spins, although
the sensitivity is not as strong as in the zirconium case. 

\begin{figure}[ht!] \begin{center}
\includegraphics[width=.6\columnwidth]{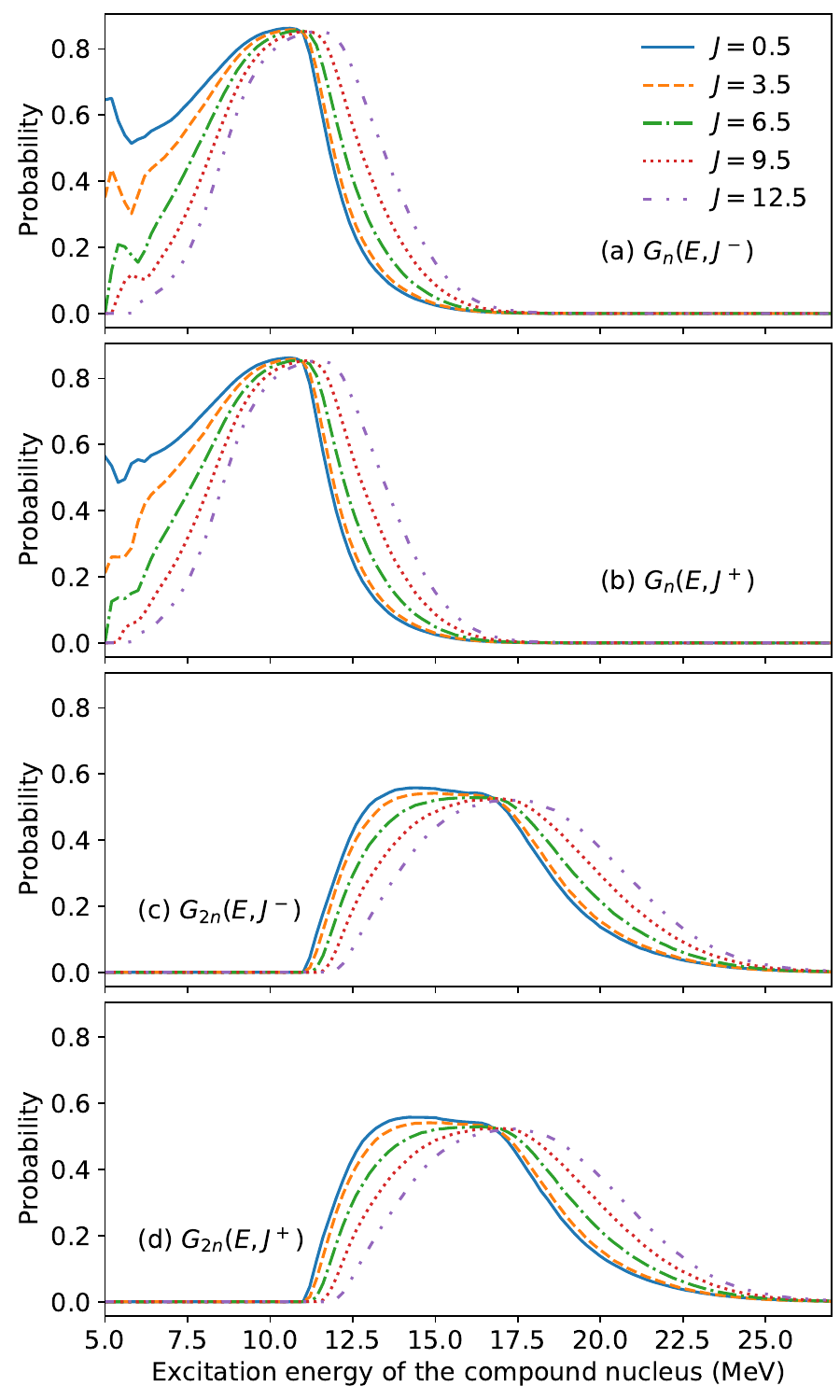}
\end{center} 
\caption[Simulated surrogate decay probabilities of U239]{
(Published in~\cite{gorton2023cross}.) Probabilities for one-and two-neutron emission from the
$^{239}$U$^*$ nucleus, as function of excitation energy, for various \jpi values
of the compound nucleus. We observe a strong spin- and parity-dependence of
$G_{1n}^{CN}(E_{ex},J^\pi)$ near $E_{ex}=$ $S_n(^{239}$U$)$ = 4.806 MeV, which
lies just below the threshold for fission. } \label{Fig_decayProbs_uranium}
\end{figure}

Figure~\ref{Fig_decayProbs_uranium} shows the one- and two-neutron emission
probabilities for the $^{239}$U nucleus. Like the gadolinium case discussed, the
uranium nuclei are deformed and have a much higher level density than the
zirconium nuclei: $^{238}$U has 16 levels below 1 MeV. The transition from
one-neutron to two-neutron emission, which lies near the threshold for
second-chance fission, is also sensitive to the angular momentum population of
the compound nucleus. Multiple channels compete at all energies considered and
no clear plateaus for the probabilities emerge, unlike in the other cases
considered. 

For all three cases discussed, we have observed that there is enhanced
sensitivity of the neutron emission probabilities near the thresholds. It can
therefore be expected that a failure to account for the spin-parity mismatch in
the analysis of surrogate reaction will result in extracted $(n,n^{\prime})$ and
$(n,2n)$ cross sections that do not reflect the true threshold behavior. This
will be investigated in more detail in the next subsection.

\subsection{Impact of spin dependence of 1n and 2n decay probabilities} 
\label{subsec_results_WE}

In the previous section, we observed that the one- and two-neutron decay
probabilities show a significant dependence on the spin of the compound nucleus
and a lesser dependence on parity. Here we study the impact of this dependence
on cross sections obtained under the assumption of the validity of the \we
approximation. We use the schematic spin distributions
$F_{\delta}^{CN}(E_{ex},J^\pi)$ discussed in
Section~\ref{sec_method_schematicSpins}. They are conveniently parameterized as
discretized normal distributions with mean $\mu$ and variance $\sigma^2 = \mu$: \bea
F_{\delta}^{CN}(E_{ex},J^\pi) \propto {\cal N} (m=\mu, sd = \sqrt{\mu}).\eea 
The distributions are cut off above $J=50$ and normalized to unity. For
the even-even compound nucleus $^{158}$Gd$^*$, we consider the five
distributions, $\mu = 1, 3, 5, 7, 9$, shown in
Figure~\ref{Fig_SchematicSurrSpins}; for the odd nuclei $^{91}$Zr$^*$ and
$^{239}$U$^*$ we use $\mu = 1.5, 3.5, 5.5, 7.5$, and $9.5$.

\begin{figure}[ht!] \begin{center}
\includegraphics[width=.6\columnwidth]{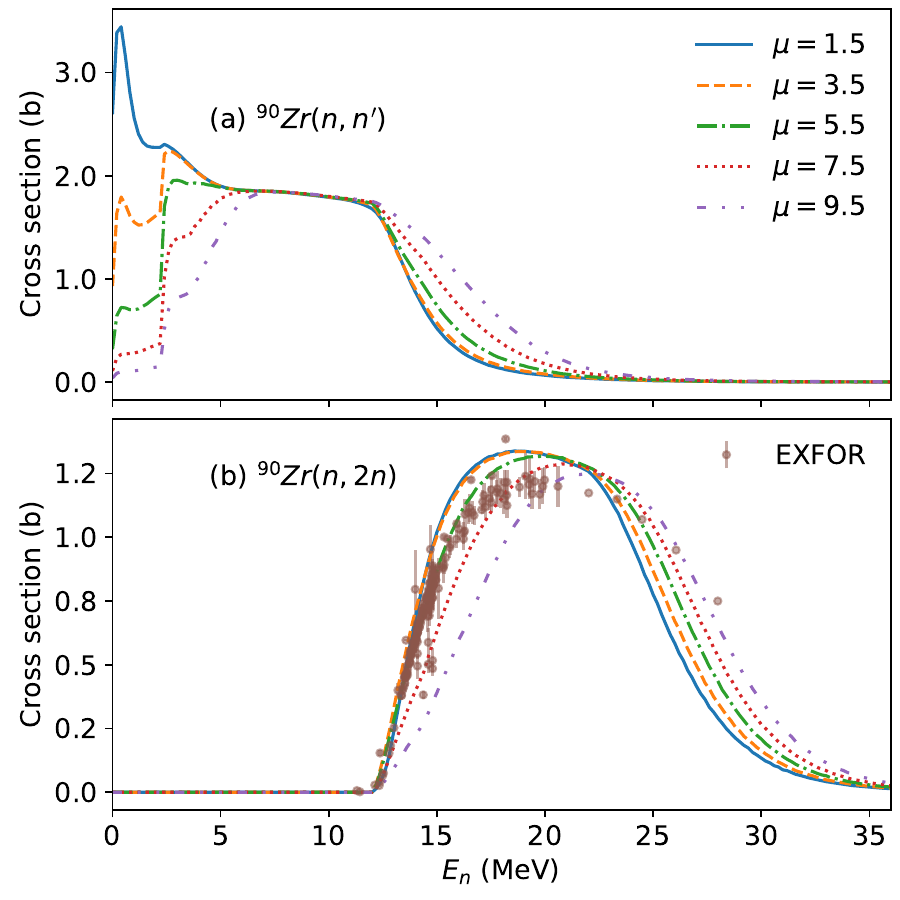}
\end{center} 
\caption[Simulated WE cross sections on Zr90]{(Published in~\cite{gorton2023cross}.) Cross sections for (a)
  $^{90}$Zr$(n,n^{\prime})$ and (b) $^{90}$Zr$(n,2n)$, obtained from simulated
  surrogate data, using the \we assumption. The underlying schematic spin-parity
  distributions used are indicated in the legend.  The shape of the transition
  depends clearly on which simulated surrogate data is used, with the cross
  sections varying by $\pm 30\%$ at about $E_{n} = 15$ MeV.  The
  $^{90}$Zr$(n,2n)$ cross section varies by $\pm 4\%$ near its maximum, which is
located at about $E_{n} = 20$ MeV. For comparison, experimental
data~\cite{zerkin2018experimental} for $^{90}$Zr$(n,2n)$ is shown in panel (b).
The only data for the inelastic scattering case is for scattering to an isomeric
state. } \label{Fig_WE_zirconium} \end{figure}

Results for $^{90}$Zr$(n,n^{\prime})$ and $^{90}$Zr$(n,2n)$ cross sections
obtained from a \we analysis of the simulated surrogate data are shown in
Figure~\ref{Fig_WE_zirconium}. As expected, the threshold regions for both
reactions are particularly sensitive to spin effects. At the onset of inelastic
scattering, it is not possible to obtain a reliable $(n,n^{\prime})$ cross
section; both shape and magnitude show a very large variance. Different spin
distributions give the same magnitude of this cross section in the region of the
plateau, but there is again significant uncertainty in the region where the
two-neutron channel opens up.

\begin{figure}[ht!] \begin{center}
\includegraphics[width=.6\columnwidth]{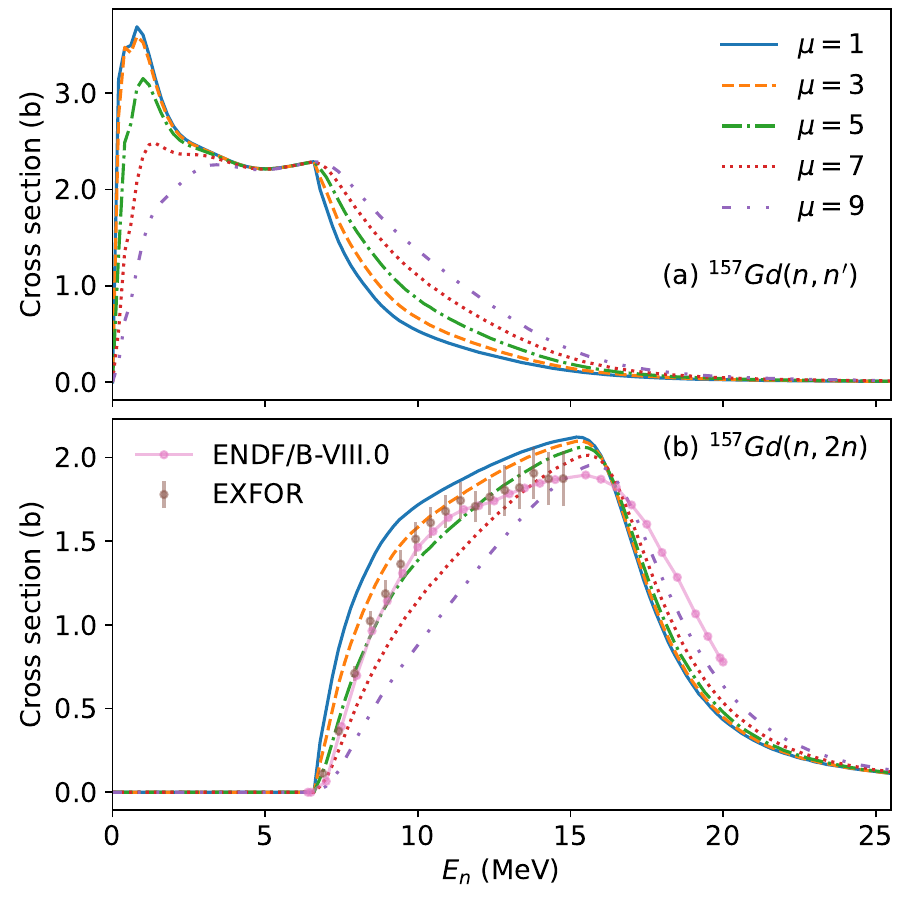}
\end{center} 
\caption[Simulated WE cross sections on Gd157]{(Published in~\cite{gorton2023cross}.) Cross sections for
  $^{157}$Gd$(n,n^{\prime})$ and $^{157}$Gd$(n,2n)$, obtained from simulated
  surrogate data, using the \we assumption and several schematic spin-parity
  distributions. In the energy region where the transition from one- to
  two-neutron emission occurs, the cross sections exhibit greater uncertainty,
  varying by $\pm 57\%$ for $(n,n')$ and $\pm 13\%$ for $(n,2n)$ at $E_n = 10$
  MeV. The maximum for $(n,2n)$ near $E_n=15$ MeV, the variation is $\pm 62\%$
  for $(n,n')$ and $\pm 1\%$ for $(n,2n)$. For comparison, directly measured
  data ~\cite{zerkin2018experimental} is shown for the $^{157}$Gd$(n,2n)$ cross
  section; no data are available for the inelastic cross section. }
\label{Fig_WE_gadolinium} \end{figure}

Given the findings in the previous section, we expect the situation to be better
for the gadolinium case, shown in Figure~\ref{Fig_WE_gadolinium}. While the
$^{157}$Gd$(n,n^{\prime})$ cross section near the onset of inelastic scattering
varies less than the analogous zirconium cross section, it is still quite
unreliable. The value of the $^{157}$Gd$(n,n^{\prime})$ cross section shows no
dependence on the simulated spin-parity distribution in a region around $E_n=5$
MeV. Not surprisingly, the \we approximation for different sets of simulated
surrogate data yields results that are consistent with each other in an energy
regime where there is little to no competition from other decay channels. The
maximum for the $^{157}$Gd$(n,2n)$ cross section occurs near $E_n=15$ MeV, where
the different sets of surrogate data differ from each other by about $4 \%$,
which is an uncertainty that is similar to the error bands obtained from direct
measurements. Overall, it appears that the \we approximation might provide a
very rough estimate of the $(n,2n)$ cross section of a rare earth nucleus.

\begin{figure}[ht!] \begin{center}
\includegraphics[width=.6\columnwidth]{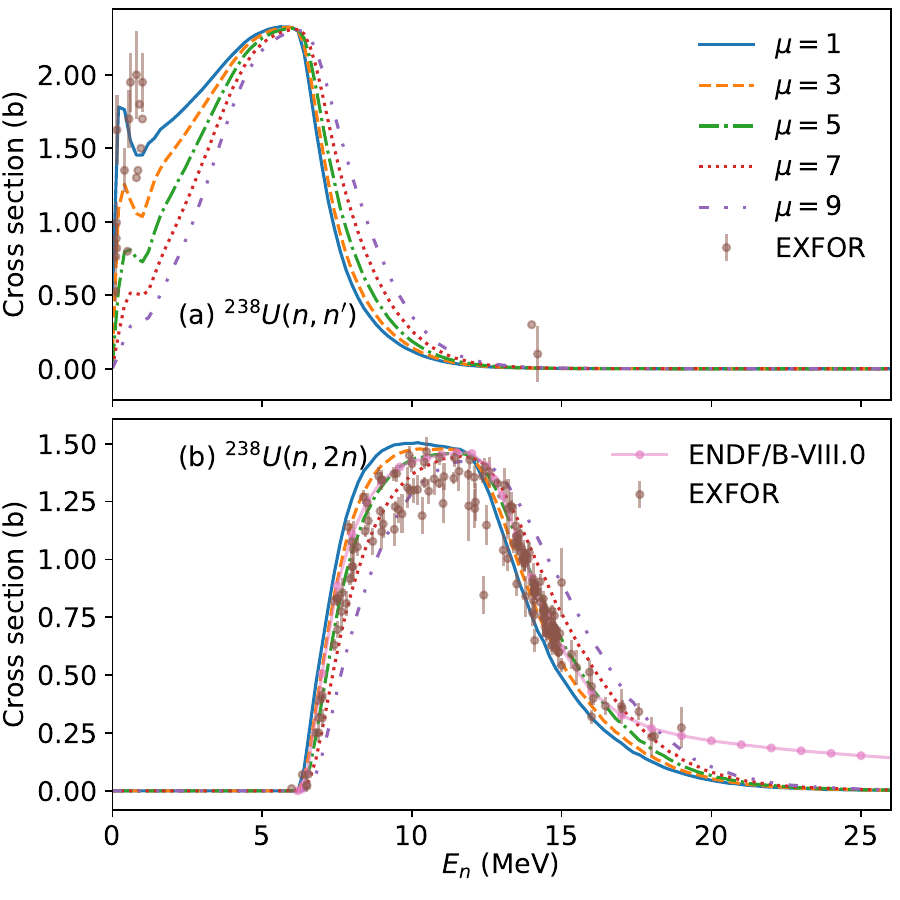}
\end{center} 
\caption[Simulated WE cross sections on U238]{
(Published in~\cite{gorton2023cross}.) Cross sections for (a) $^{238}$U$(n,n^{\prime})$ and (b) $^{238}$U$(n,2n)$,
obtained from simulated surrogate data, using the \we assumption and several
schematic spin-parity distributions. The $^{238}$U$(n,2n)$ results agree
reasonably well with the existing data~\cite{zerkin2018experimental}. For the inelastic case,
data is only available data for low energies, where direct reaction mechanisms
are known to contribute.}
\label{Fig_WE_uranium} 
\end{figure}

For the uranium case, shown in Figure~\ref{Fig_WE_uranium}, we observe a further
decrease in sensitivity to differences in spin. Even so, the shape of the
$^{238}$U$(n,n^{\prime})$ cross section cannot be reliably extracted at low
energies. With increasing energy, the \we approximation appears to become more
reliable.  In fact, the $^{238}$U$(n,2n)$ cross section obtained from the
simulated data are in good agreement with available directly-measured data. At
energies above 18 MeV, however, where no data exists, we see deviations from the
ENDF evaluation\cite{brown2018endf}. We attribute this to the neglect of
pre-equilibrium contributions, which are included in evaluations but neglected
in standard WE analysis.  We attribute the systematic discrepancy of the
simulated WE prediction relative to the evaluated cross section
\cite{brown2018endf} to pre-equilibrium contributions, which are not included in
the WE analysis. Overall, it appears that the \we approximation might provide a
reasonable estimate of the $(n,2n)$ cross section of an actinide nucleus if
pre-equilibrium can be taken into account.

Overall, we find that the \we approximation can provide rough first estimates
for the $(n,2n)$ cross sections of nuclei with large level densities, such as
rare earth and actinide nuclei, while the low-energy behavior is much less
reliable. Specifically, near thresholds there is clearly increased sensitivity
of the decay to the underlying spin-parity distribution in the compound nucleus.
As a result, the shape of the extracted cross sections do not reproduce the true
cross sections very well. Notably, the \we approximation fails at the onset of
one-neutron emission. This is in line with earlier findings about the
limitations of this approximation for neutron capture cross sections.

In addition, it should be stressed that we have focused on the compound
contributions to the $(n,n^{\prime})$ and $(n,2n)$ cross sections here. For
inelastic scattering, it is well known that direct (pre-equilibrium) mechanisms
provide significant additional contributions, which are not considered here.
These contributions are known to affect the spins populated in the target
nucleus \cite{dashdorj2007effect,kerveno2021measurement} and will exacerbate the
deficiencies of the WE approximation.
These have to be calculated separately and added to the cross section, similar
to what is done for the direct-reaction component in an evaluation.
Unfortunately, for many nuclei there is little data available for neutron
inelastic scattering, and the calculations are challenging, so this reaction
channel requires additional studies, both experimentally and theoretically.

\section{Outlook} \label{sec_outlook}

We have investigated the potential use of the \we approximation for determining
$(n,n^{\prime})$ and $(n,2n)$ cross sections from surrogate reaction data.
Earlier work for neutron-induced fission and radiative neutron capture
demonstrated that this approximation yields reasonable approximations for the
fission cross sections, but fails for capture, making it necessary to employ
more detailed theoretical modeling in the latter case.

We modeled the nuclear structure properties that determine the decay of a \cn
via $1n$ and $2n$ emission, as well as the combined effect of the nuclear
structure and the surrogate reaction mechanisms on the cross-section results
that one obtains from a \we analysis of the indirect data. We found that the
Weisskopf-Ewing approximation fails to give consistent cross section shapes in
the presence of a spin-parity mismatch between the desired and surrogate
reactions. The outcomes are worse for nuclei with low level density, \idest for
lighter nuclei and for those in regions near closed shells. While rough
estimates for the cross sections might be obtained for $(n,2n)$ reactions on
well-deformed rare-earth and actinide nuclei, we find that nuclei in the mass-90
region are more sensitive to the effects of spin and parity. Furthermore,
inelastic neutron scattering cross sections are found to be quite sensitive to
angular-momentum effects and thus require a detailed treatment of the reaction
mechanism, similar to that recently used for extracting capture cross sections
from surrogate data.

Suggestions to find a surrogate reaction that approximates the spin-parity
distribution relevant to the desired reaction are well-motivated, as the use of
the \we approximation greatly simplifies surrogate applications. However, not
enough is known about the angular momentum and parity of the compound states
that are populated in a surrogate reaction to plan an appropriate experiment.
Recent work has demonstrated that the surrogate reactions that produce a
compound nucleus at the high energies of interest involve higher-order reaction
mechanisms, which render inadequate the type of simple angular-momentum
estimates that are often used in traditional nuclear structure studies. It is
also not necessarily true that a surrogate reaction produces spins in a compound
nucleus that are higher than those relevant to neutron-induced reactions. This
means that in order to achieve cross section results with appropriate shapes and
errors less than about 30\%, surrogate reaction data will need to be combined
with full modeling of the reaction mechanism, as described in section
\ref{sec_formalism_full}.

In light of our findings that the \we approximation is insufficient for
determining $(n,n')$ and $(n,2n)$ cross sections, we believe that further
development of surrogate reaction theory is important for addressing existing
nuclear data needs. Inelastic scattering $(n,n')$ reactions in particular are
poorly constrained by direct measurement techniques. Alternative indirect
methods~\cite{larsen2011analysis} do not address $(n,n')$ and $(n,2n)$
reactions. Recent surrogate reaction applications to neutron capture have
demonstrated how to proceed to accurately extract cross sections from surrogate
data in situations where the \we approximation fails
\cite{escher2018constraining,ratkiewicz2019neutron,perezsanchez2020simultaneous}.
Given the limited utility of the \we approximation for neutron induced one- and
two- neutron emission reactions, we conclude that additional developments are
needed in order to describe the relevant reaction mechanisms, such as those
involved in the ($^{3}$He,$^{3}$He$^{\prime}$) scattering experiment described
in Figure \ref{Fig_n2nSurrogate}.


\chapter{Computational Model Monte Carlo Sampler (COMMCAS)}\label{ch:commcas}

Markov Chain Monte Carlo (MCMC) methods are a subset of Monte Carlo methods:
principally they are methods to sample probability distribution functions.  To
apply MCMC to the problem of fitting model parameters to data, the probability
distribution that is sampled is the posterior probability distribution for some
observable associated with the data. By defining a map between the observable
and the parameters, e.g. by some physical parametric model, each MCMC sample of
the observable posterior corresponds to a sample from the posterior on the
parameters.  

In this chapter I will introduce the probability theory necessary for parameter
inference and uncertainty quantification, then I will present a code I have
developed for performing such calculations with general computational models.
This code will be applied to practical problems in the chapters that follow.

\section{Forward and Inverse UQ Propagation}

Uncertainty propagation (UQ) with Monte Carlo sampling is a method to inform
uncertainty of one variable $y$ using uncertainty of another variable $\theta$.
This is simple if we assume some physics model $M$,
\begin{align}
    y=M(\theta|q),
\end{align} 
and that the probability distribution function (PDF) $p(\theta)$ is known. One
can simply draw independent samples $\theta_i\sim p(\theta)$ and evaluate
$y_i=M(\theta_i|q)$ in order to generate samples of $y$. The $q$ indicates that
$M$ could be a function of other variables which are held fixed.

If, on the other hand, we have a PDF for $y$ and want to find the corresponding
PDF for $\theta$, then we have an inverse problem. For `interesting'
relationships $y=M(\theta|q)$, determining the inverse is non-trivial. In such
cases, we can use Markov Chain Monte Carlo (MCMC) to sample some probability
distribution for $y$ via Bayes' Theorem (e.g. with a likelihood function defined
by experimental uncertainties of measured observables) and propagate that
uncertainty backwards into the probability distribution for a set of physics
model parameters $\theta$. 

\subsection{Bayes theorem}

Bayes' theorem defines a posterior probability distribution for a random
variable $y$ by relating some prior probability distribution $p$ to observations
$D$ of the random variable:
\begin{equation}
    P(y | D) = \frac{L(D | y) p(y)}{\int L(D | y) p(y) dy},
\end{equation}
where $L$ defines the likelihood of the observations given a certain value of
$y$.

In the context of a physical parameteric model, $y=M(\theta|q)$ for which we
wish to solve the inverse problem, Bayes theorem takes the form:
\begin{equation}
    P(\theta | D) = \frac{L(D | \theta) p(\theta)}{\int L(D | \theta) p(\theta) d\theta},
\end{equation}
where $D$ remains observations of the variable $y$, now related by
$y=M(\theta|q)$ to the variable of interest $\theta$, the model parameters. The
likelihood function is where the model enters:
\begin{equation}
    L(D | \theta) = \tilde{L}(D | M(\theta | q)).
\end{equation}

\subsection{Standard likelihood function}\label{stdL}

The likelihood function defines the probability of the observations $D$ given a
particular value of the random variable $y$. The experimental data we deal with
are typically reported in terms of a mean value, and an uncertainty: $d_i =
\mu_i \pm \sigma_i$. This uncertainty is taken to represent the diagonal matrix
element of a covariance matrix. Such a covariance encodes both statistical
uncertainty and irreducible systematic uncertainty due to experimental or
physical constraints.

Once a set of means and a covariance matrix is defined, we assume that they
correspond to a multivariate gaussian probability distribution:
\begin{align}
  P(\bm{y} | D: \bm \mu, \bm \Sigma) = \mathcal{N}(\bm y; \bm \mu, \bm \Sigma) \equiv \frac{\exp(-\frac{1}{2}\bm r^T \bm \Sigma^{-1} \bm
  r)}{\sqrt{(2\pi)^N\bm |\bm \Sigma|}},
\end{align}
where $\bm r = \bm y - \bm \mu$. We have made the switch to vector notation to
indicate that we are generally dealing with a set of observable data points.
Usually these are observables of the same quantity measured at different system
energies, e.g. a cross section at different incident energies. The covariance
matrix $\bm\Sigma$ describes how the various observations vary with respect to
one another. Until we have complete covariance data from experimental sources,
this is a diagonal matrix where the diagonals are the experimental errors,
$\delta_y^2$ ($\delta_y$ is the standard deviation: experimental error bar).
Note, however, that the underlying independent variable such as the incident
energy is not encoded in this framework. At best, observables adjacent in energy
are adjacent in the covariance matrix.

Once again, as we introduce a parametric model, we substitute $\bm y=\bm M(\bm
\theta|q)$, to define our standard inverse-problem (log) likelihood function as
the probability that a given model evaluation is consistent with the
experimental data $D$:
\begin{align}\label{eq:newll}
  \log L(D: \bm \mu, \bm\Sigma | \theta) = 
  -\frac{1}{2}(\bm{r}^T \bm{\Sigma}^{-1} \bm{r} 
  + \log |\bm{\Sigma}| + k\log 2\pi),
\end{align}
where $\bm r = \bm \mu - \bm M(\bm \theta|q)$ is the residual between the data
$\bm y$ and the model $\bm M$. The dimension-$N$ array $\bm r$ and
dimension-$N\times N$ array $\bm \Sigma$ include all data for all observables.
The parameter vector $\theta$ is dimension $k$.

\subsection{Including unaccounted for uncertainties}

There are two common approaches for dealing with inconsistent experimental
uncertainties by including other `unaccounted-for' sources of uncertainties. The
first is by adding a meta-parameter which may renormalize certain datasets or
observables with respect to one another. The second is to include meta-parameter
for each observable which models an unknown source of uncertainty. This is
discussed in \cite{pruitt2023uncertaintyquantified}. These ``unaccounted-for
uncertainty parameters'' (UAUP) $\delta_{\mathrm{uaup}}$ add-in-quadrature with
the experimental uncertainties $\delta_{\mathrm{exp}}$ in the covariance matrix:
\begin{equation}
    \Delta^2 = \delta_{\mathrm{exp}}^2 + \delta_{\mathrm{uaup}}^2,
\end{equation}
where $\Delta^2$ are the diagonal elements of the covariance matrix $\bm\Sigma$.
This approach may help soften issues coming from underestimated experimental
uncertainties, or equivalently, underestimated theoretical uncertainties.
However, it still does not address the issue of the relative weighting of
multiple data sets.

\subsection{Inverse to Forward UQ Propagation for the Surrogate Reaction Method}

This is an extension of the idea of simple inverse UQ propagation. In the
inverse-to-forward case, we assume that we have a complementary variable(s) 
\begin{align}
    z = G(\theta|q'),
\end{align}
where $G$ is some other physics model that depends on the same variables
$\theta$, which we now constrain with the inverse UQ propagation of
$y=F(\theta|q)$. Here, $q'$ could be the same or different from $q$. To obtain
samples of $z$, we first perform simple inverse UQ propagation to obtain
$p(\theta|q)$, then we sample $z_i = G(\theta_i\sim p(\theta|q)|q')$.

\subsection{Metropolis Hastings for Uncertainty Quantification}

In physics we often are concerned not only with a single value of a variable
$x$, but with the probability of observing an aribtrary value. This is best
described in the language of probability theory as the probability density
function (PDF) of the random variable $x$. Formally, 
\begin{equation}\label{probability}
  P(a < x < b) = \int_a^b f(x) dx
\end{equation}
gives the probability of observing a value of $x$ between $a$ and $b$. And so
$f(x)$ is the probability \textit{density} function. Still, it is common to
casually refer to $f(x)$ as the probability of a certain value of $x$.

For a sufficiently complex PDF, a closed functional form may not exist, and yet
it is still possible to generate samples from that distribution:
\begin{equation}\label{draw}
  X_i \sim f(x).
\end{equation}
And so, by generating a large number of samples $\{X_1, X_2, ..., X_n\}$, one
can generate a histogram approximation of the PDF $f(x)$. 

In this way, Monte Carlo methods can be used to approximately evaluate Bayes'
theorem even when the integral of the prior and likelihood functions may not
exist in closed form.

Markov Chain Monte Carlo (MCMC) is a Monte Carlo
method~\cite{kroese2013handbook} for generating samples $X_i$ of an unknown
distribution $f(x)$. It begins with a random number which initiates a chain of
random numbers stochastically generated by a Markov process. A Markov process
being one in which subsequent members of the chain generated depend only on the
previous sample. The usefulness of MCMC comes from the fact that it only
requires the ability to evaluate some probability density function which is
proportional to $f(x)$; we don't need to be able to draw samples directly from
$f$. This is ideal for drawing samples from a posterior distribution given by
Bayes' theorem:
\begin{equation}
  P(x | D) = \frac{L(D | x) p(x)}{\int L(D|x)p(x) dx},
\end{equation}
since it means we don't need to evaluate the integral for the normalization
constant (the denominator). Instead, we only need to be able to compute the
numerator given some data $D$ and a proposal for the random variable $x$.

The Metropolis Hastings algorithm is perhaps the simplest implementation of the
decision step.

\begin{algorithm}
\caption[Metropolis-Hastings algorithm]{Metropolis Hastings. To sample from a density $f(x)$ known up to a normalizing constant,
initialize with some $X_0$ for which $f(X_0)>0$.}\label{alg:mh}
\begin{algorithmic}
\For{$t = 0,...,T-1$}
    \State $Y \sim q(y|X_t)$ \Comment{Y is drawn from the proposal density}
    \State $U \sim \textrm{Uniform}(0,1)$
    \State $\alpha(a,b) = min\left( \frac{f(b)q(a,b)}{f(a)q(b,a)}, 1 \right)$
    \State $X_{t+1} \gets \begin{cases} Y, & U \le \alpha(X_t, Y) \\
    X_t, & \mathrm{otherwise}\end{cases}$
\EndFor
\end{algorithmic}
\end{algorithm}

This algorithm generates samples $X_t$ from the PDF $f(x)$, i,e, $X_t\sim f(x)$.
The PDF $\alpha(x,y)$ is the acceptance probability, determined from the ratio
of the target density $f$ evaluated at the current and proposal states, weighted
by $q$. An important requirement of the MH algorithm is that we know the form of
$f$ up to a constant, so that we can carry out this evaluation.  $q(x,y)$ is the
proposal density function, from which the proposal state $Y$ is drawn. This is a
local probability density function centered around the current state $X_t$. The
fact that the proposal state $Y$ is sampled from a PDF centered on the current
state $X_t$ is what results in a Markov Process.

\section{Computational Model Monte Carlo Sampler}

I have developed a code called the computational model Monte Carlo sampler
(COMMCAS) for the Nuclear Data and Theory group at Lawrence Livermore National
Laboratory (LLNL) over the past 5 years. In that time, there have been
contributions from two former graduate students (now graduated). The majority of
the machine learning work was conducted by graduate students Kirana Bergstrom
and Emily Shinkle. The more recent integration with Python computational models
is due to postdoc Simone Perrotta.
\begin{figure}[htb]
    \centering
    \includegraphics[width=.7\textwidth]{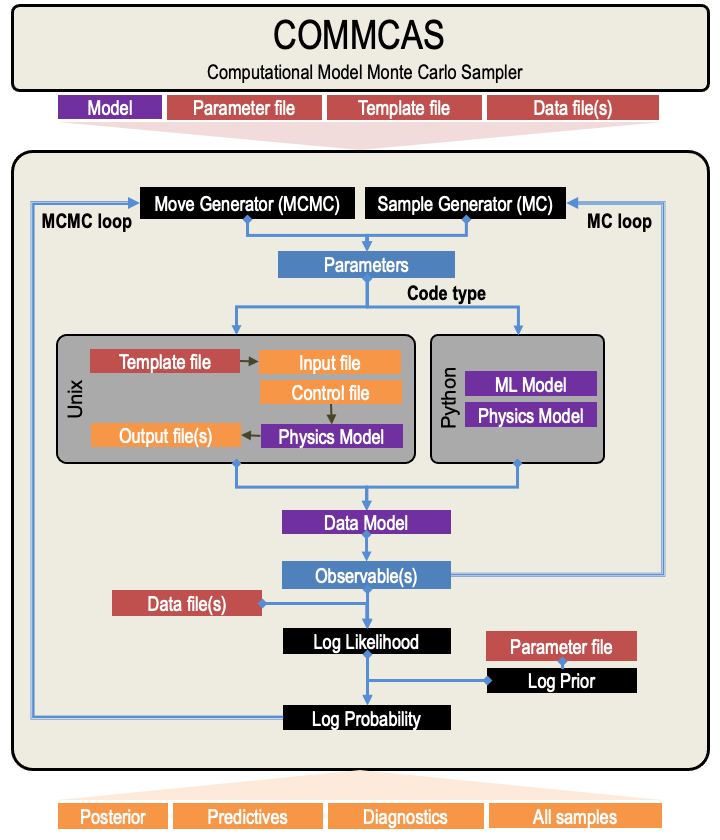}
    \caption[COMMCAS code flow diagram]{Data flow diagram of the COMMCAS code. Sampling of a prior distribution, and computing the predictive of a posterior distribution are done with the MC loop, while sampling of a posterior distribution are done with the MCMC loop.}
    \label{fig: commcas}
\end{figure}

COMMCAS is both a Monte Carlo sampler and a general computational model
Python-wrapper. It uses emcee~\cite{foreman-mackey2013emcee} to sample the input
space of parametric computational models and compare to experimental
measurements of model observables. 

It works with essentially any computational model that meets these criteria:
\begin{itemize}
    \item Runs on Linux
    \item Reads its input parameters from a file or Linux redirect
    \item Writes its results to one or more files in columnated format
\end{itemize}
or, is a Python function with the appropriate argument signature.

When dealing with linux programs, COMMCAS works by modifying a user-provided
template file, running the computational model with system calls, and reading
the specified output files.  Essentially, it acts as a Python wrapper for
generic computational models. With light modification, it can also work with any
model with a Python interface. 

COMMCAS can sample either a prior distribution of model parameters using Monte
Carlo (MC) sampling, or it can sample a Bayesian posterior distribution using
Markov chain Monte Carlo (MCMC). In the case of MC, one propagates the
uncertainty in the parameter space into uncertainty in the observable space. In
the case of MCMC, the likelihood function of Bayes' theorem is defined by
experimental uncertainties provided as part of the user-defined experimental
measurement data. 

It can therefore be used to "fit" a model to experimental data by sampling
posterior distribution of the model observables, thus propagating the observable
uncertainty into model parameter uncertainty.

A key feature of COMMCAS is the ability to track multiple observables
simultaneously. The idea being that a single model calculation generates
multiple observables of interest which may be correlated, but conceptually
distinct.

Additionally, COMMCAS has the option to train a neural network to serve as an
emulator for a unix model. This is ideal if the unix function is computationally
expensive and the parameter space is relatively narrow. Once trained, this
network can be called in place of the unix function to reduce runtime for other
types of sampling. This technique for accelerating MCMC has been employed
previously by others, for example Zou et al.~\cite{zhou2021markov}, Wang et
al.~\cite{wang2020facilitating}, and Park et al.~\cite{park2021sensitivity}.

\subsection{Log-likelihood function}

The log likelihood function used by COMMCAS is: $$ \log L(D: \bm \mu, \bm\Sigma
| \theta) = -\frac{1}{2}(\bm{r}^T \bm{\Sigma}^{-1} \bm{r} + \log |\bm{\Sigma}| +
k\log 2\pi), $$ where $\bm r = \bm \mu - \bm M(\bm\theta, x | q)$ is the
residual between the data means $\bm\mu$ and the parametric model $\bm M$. $D$
is the experimental data defined as pairs of means and standard deviations:
$(\mu_i, \sigma_i)$. These values make up the vector $\bm \mu$ and covariance
matrix $\bm \Sigma$. The covariance matrix is rescaled (and optionally shifted)
so that the diagonals are $$ \Sigma_{ii} = (k/N) (\sigma_i^2 + \delta_{ui}^2).
$$ Here $k$ is the number of parameters $\theta_i$ in the model and $N$ is the
number of data points $(\mu_i, \sigma_i)$. The unaccounted-for uncertainties
$\delta_u^2$, if UAUQ parameters $u_u$ are included, are $$ \delta_{ui} = u_u
(\mu_i + M(\theta, x_i))/2.  $$

\subsection{Python interface}

COMMCAS can be imported as a Python package and run from within your own Python
script. As of December 2022, this option has only been tested with MCMC sampling
of a Unix executable computational model.

Here is an example where we construct a COMMCAS run. First, we import the
necessary packages, including commcas by pointing to the directory where its
source code is located.
\begin{lstlisting}[language=Python]
import sys
sys.path.append("/usr/workspace/pints/shared/commcas/src")
import commcas
\end{lstlisting}
If you are using parallel computing resources, you should add the following line
directly after you import commcas:
\begin{lstlisting}[language=Python]
pool = commcas.readypool(num_threads=36)
\end{lstlisting}
Here, \lstinline{num_threads} is the number of multiprocessing threads to use.
If you are using MPI, this parameter is not used and instead an MPI Pool is
created automatically.

Next, we set the path to the computational model code to be executed:
\begin{lstlisting}[language=Python]
modelname = "~/bin/YAHFC.x"
\end{lstlisting}

The next step is to create `Observable` objects. These define the observables
which are computed by the model code. If one provides a corresponding
`datafile', then this observable is used to compute the likelihood function.  A
data file is not required for all observables -- those without will be tracked
but will not contribute to the likelihood function.
\begin{lstlisting}[language=Python]
observable1 = commcas.observables.Observable(
        name="Gamma_0719_2+2_2+1",
        outfile="96Mo/Pop/g/gammas/Channel_g_Gammas_i003f001_Egam_0.7196.dat",
        outcoly=6,
        datafile="./data/Z_Mo96_gam_prob_0719keV.g91",
        dataformat="1x2y",
        fitmin=None,
        fitmax=None,
        contributes=True,
        xsigma=0.08)
\end{lstlisting}

\subsubsection{commcas.observables.Observable Arguments}

{\tt name} (string) is the name of the observable. Any normal string without
spaces is allowed, but there are some constraints if you are using a Python
functional model rather than a Unix executable.

{\tt outfile} (string or None) file path/name generated by the executable model,
relative to template directory. None if using functional model.

{\tt outcoly} (integer) the number of the column (0-indexed) where the
observable can be found in the `outfile` file. None if using functional model.

{\tt outcolx} (integer) the number of the column (0-indexed) where the
observable's x values can be found in the `outfile` file. None if using
functional model.

{\tt datafile} (string or None) filename for existing data on this observable,
e.g.  experimental data. Path should be relative to current working directory.
None if no data; in that case this observable will not contribute to the
likelihood function.

{\tt dataformat} (string or None) specially formatted string chosen from:
`2x2y', `1x2y', `1x1y', `none', `xydxdy'. This string indicated the format of
the columns in `datafile`. For example, `2x2y' means there are 4 columns: x, dx,
y, dy. `1x2y' means there are 3 columns: x, y, dy.  This implies y = f(x), where
x has an uncertainty (standard deviation) dx, and y has an uncertainty dy. None
only if `datafile` is None.

{\tt fitmin} (float or None) minimum x value below which the data in  `datafile'
is not used for the likelihood calculation. None means {\tt fitmin = -inf}.

{\tt fitmax} is the maximum x value above which the data in `datafile' is not
used.  All data will still be plotted. None means {\tt fitmax = +inf}.

{\tt contributes} (bool) Flag to determine if this observable contributes to the
likelihood function. Default {\tt True}.

{\tt interpolate} (bool) Flag to determine if the model is interpolated to the
data or not. Default True. If False, the model must provide (x,y) pairs that
exactly match the x-values of the data.

{\tt interporder} (integer) Order of the spine used to interpolate the model. A
value of 1 would be linear interpolation.

{\tt xsigma} (float) Standard deviation of Gaussian smoothing for x values. This
value is used to account for Gaussian uncertainty in the x values of the
observable. After the model is computed, it is folded with a Gaussian kernel
with standard deviation xsigma.  Has units equal to those of x.

\subsubsection{Back to the example}

I created several other observables too, not shown. Once we have our
observables, we pack them into a dictionary to more easily pass around. 
\begin{lstlisting}[language=Python]
observable_dict = {}
observable_dict.update(
        {
                observable1.name : observable1,
                observable2.name : observable2,
                observable3.name : observable3,
                observable4.name : observable4,
                observable5.name : observable5,
                observable6.name : observable6,
                observable7.name : observable7
        }
)
\end{lstlisting}
Next is the main object for our calculations, the {\tt Job} object. This holds
all of the information necessary for a run. I also create a pool object for
parallel execution.
\begin{lstlisting}[language=Python]
job = commcas.jobs.Job(
        jobname = "example2",                
        modeltype='executable',
        executable=modelname
        sampletype="posterior",
        workdir="templates",
        template="mo95dpg.template",
        psetfile="mo95dpg.pset",
        backend_filename=None,
        nwalkers=36,
        iterations=10,
        burnin=0,
        thin_by=1,
        warmstartname=None,
        observable_dict=observable_dict)
\end{lstlisting}

\subsubsection{commcas.jobs.Job Arguments}

{\tt jobname} (string) Any string you want to name pre-pend output files with.
`debug' is a special option that will print extra information and save certain
files. `default' is a special option that will automatically generate a name
based on the time.

{\tt modeltype} (string) Must be from (`function', `proxy', `executable')
determining which type of computational model is to be used. If `executable',
user must provide `executable' argument.

{\tt executable} (string) This is the {\tt /path/name} of the executable model
to be used.  `proxy' is a special option that will use a Python functional model
instead.

{\tt sampleType} (string) choose the sample type from the options `posterior',
`prior', `prior', `sequential', `training', `density'.

{\tt workdir} (string) {\tt /path/} starting from the active directory to the
folder containing the template and other (optional) input files.

{\tt template} (string) filename of the template input file. This must be in
`workdir'.

{\tt psetfile} (string) filename of the parameter specification file.

{\tt backend\_filename} (string or None) {\tt /path/name} of the (optional)
backend file from which to continue a previous calculation, or, from which to
read parameters if using `sequential' sampling.

{\tt nwalkers} (integer) number of walkers used to sample. If using the
`stretchMove', this must be at least twice the number of model parameters. It's
a good idea to make this a multiple of the number of processes.

{\tt iterations} (integer) number of iterations to perform during sampling. If
you are sequentially sampling a backend file, entering a negative iterations
number will begin sampling from the end of the chain progress backwards.

{\tt burnin} (integer) number of samples to ignore from the beginning of the
sampling when computing posterior statistics. Samples before the burnin are
still saved to the backend.

{\tt thin\_by} (integer) factor by which the number of samples will be thinned.
e.g.  1 will keep all samples, 10 will keep only every tenth sample.

{\tt warmstartname} (string or None) {\tt /path/name} of file containing initial
vector from which to start sampling nearby. {\tt None} will start randomly from
the prior.

{\tt observable\_dict} (dict) dictionary of {\tt Observable} objects.

{\tt movetype} (emcee move) you can create and set a different `emcee` package
move type here.

{\tt scratch} (bool) option to write temporary executable folders to the system
scratch. This is often faster, and doesn't clutter the active directory. Default
is False.

\subsubsection{Back to the example}

We are ready to run. This will create a {\tt emcee} sampler object containing
our results which we can then process into preliminary plots and statistics:
\begin{lstlisting}[language=Python]
sampler = commcas.run(job,pool)
commcas.make_plots(job, sampler)
commcas.write_stats(job, sampler)
\end{lstlisting}

\subsection{Sampling options}

The sampling options are: posterior, prior, sequential, density, training.

`Posterior' uses MCMC. 

`Prior' uses MC. 

`Sequential' draws samples in order from an existing Markov chain stored in a
backend file. 

`Density' samples from a probability density generated from the kernel density
estimate (KDE) of a previously calculated Markov chain. The motivation here is
to more efficiently sample a known posterior using Monte Carlo sampling.

`Training' produces a neural network intended to emulate a more computationally
expensive function. This neural network can then easily be used in place of the
expensive function for any of the other sampling options listed above. More
information is provided in the following section.

There are a number of variables that determine the quality of the sampling.

\begin{table}
    \centering
    \caption{COMMCAS arguments for determining the extent of the sampling.}
    \label{tab:commcassteps}
    \begin{tabular}{p{1in}p{2.5in}p{2.5in}}
    \hline
        Variable & Description & Recommendation \\
        \hline
        nwalkers & Number of independent Markov chain samplers, each of which has a different initialization. & Must be at least 2 times the parameter dimension. More is better. \\
        iterations &  Number of MCMC/MC steps to take for each walker; total samples will be (nwalkers x iterations). (N+1 model evaluations will be performed if starting fresh). & This will depend on how good your starting point is. \\
        burnin & Number of iterations to throw away for plotting and statistics. The burnin iterations will still be saved in the backend. & You will have to monitor the convergence to determine a reasonable value. 
    \end{tabular}
\end{table}

The default move type is the Stretch Move (affine invariant sampler), which is
the default for emcee. To change the move type, you can pass a different move
from the emcee library to the jobs argument `movetype`.

If you have an acceptance fraction problem, the first thing to do is increase
the number of walkers, rather than change the move type.

\subsubsection{Additional information about training option}

If the `training' option is selected, COMMCAS will train a neural network
surrogate/proxy to emulate a unix function (e.g. {\sc YAHFC}). Once trained,
this network can be called in place of the unix function to reduce runtime for
other types of sampling.  This option runs a self-guided training loop which
alternates between running the unix function to generate training data and using
the generated data to train the neural network. This loop ends when one of the
three following conditions is met:
\begin{itemize}
    \item MSE goal is met
    \item loss is no longer decreasing
    \item max number of data generation steps has been reached
\end{itemize}
See more information about each condition below.

The user must specify some variables. Read carefully -- some variables will look
similar to those for different sampling types, but they are different.

\begin{table}[htb]
    \centering
    \caption{COMMCAS arguments for proxy model training.}
    \label{tab:argumentsproxy}
    \begin{tabular}{p{1in}p{2.5in}p{2.5in}}
    \hline
        Argument & Description & Recommendation \\
    \hline
        proxy\_name & A name for the neural network to distinguish it from any others you train &  You might select the jobname or a name describing the network architecture.  \\
        layer\_info & A list of list of positive integers indicating the number of nodes in hidden layer of the proxy model. The length of the list indicates the number of hidden layers. E.g. Entering '40, 60' will produce a neural network with two hidden layers with sizes 40 and 60. & This will depend on the number of parameters, the number of observables, the size of the parameter space, and complexity of the unix function. I suggest starting with a single hidden layer of size 60 and increasing if the loss is not low enough (see below).  \\
        mse\_goal & If the network achieves this MSE, the training will terminate. MSE indicates how different the proxy outputs are from the outputs of the unix function. A value of 1 indicates essentially random guessing. Enter -1 to elimate this stop condition. & The default is currently 1e-3. More work is needed to determine the best value for this parameter. Examine the training output files to judge what MSE seems best.\\
        nwalkers & This is the number of evaluations of the unix function that will be run in parallel. & The number of cores available. \\
        max\_iters & After the unix function has been evaluated (in parallel) this many times, the training will terminate. In this case, the total number of calls of the unix function is (nwalkers)(max\_iters). & I have found that it is good to have (nwalkers)(max\_iters) > 2000 
    \end{tabular}
\end{table}

For information about how to now use this neural network as a proxy for the unix
function with other sampling types, see below.

\subsection{Sampling with a proxy}

COMMCAS can be run with the sampling option `training' to generate a neural
network surrogate/proxy model for a unix function (eg. {\sc YAHFC}). Once a
sufficient proxy has been trained, the proxy can be used in place of the unix
function for faster sampling. 

For this option, enter `proxy' when prompted for the model to use. You will
later be asked to provide three additional pieces of information. You will need
to provide the 'proxy\_name' you chose when creating the proxy, as well as the
list of layer sizes.  Finally, you must provide the name of a directory
containing the following three files:
\begin{itemize}
    \item {\tt proxy\_name\_proxy.pt }
    \item {\tt proxy\_name\_observables\_helper.pkl}
    \item {\tt proxy\_name\_parameters\_helper.pkl}
\end{itemize}
  
When the proxy was trained, these files were deposited into a directory.  One
can simply provide this filename. Alternatively, one can transfer these three
files into the working directory or another directory and provide the name of
that directory instead. 

Everything else is identical to sampling with a unix function, just (hopefully)
much faster.

\subsection{Prior distribution and parameter specification file (.pset)}

This file specifies the parameters that will be fit, and establishes a prior
distribution from a range of options. This file ends in `.pset'.

This file should be in the working directory specified in the input file.

Here's an example .pset file `zr91wNorms.pset':

\begin{lstlisting}
# pnames: 
#   Parameters keywords which should appear in the template input files.
#   Spelling and case matter.
#
# prior:
#   The type of prior distribution to use for this parameter. The options are:
#       none : 
#           No prior is used. 
#           Initial state will be within 10% of arg1. arg2 is not used.
#       parity:
#           No prior is used, except that the sign of the parameter 
#           is not allowed to change. "normal conservation".
#           Initial state will be within 10% of arg1. arg2 is not used.
#       uniform:
#           Uniform prior, where p(x) = 1 if arg1 < x < arg2 and 0 otherwise.
#           Initial state will be drawn from U(arg1, arg2).           
#       normal:
#           Normal (Gaussian) prior, where p(x) = N(x, mu=arg1, sd=arg2).
#           Initial state will be drawn from p(x).
#       pnormal:
#           Normal (Gaussian) prior multiplied by the parity distribution.
#           I.E. a normal distribution that cannot change signs.
#       loguniform:
#           Log uniform distribution (parameter appears uniform on a log scale).
#
# arg1, arg2:
#   Arguments for the prior distribution functions. See above for how these are
#   used in each prior. 
# pname     prior    arg1      arg2
cnLDaa95      pnormal  12.5      6.0
cnLDla      pnormal   0.014     0.0042
cnLDdel95   pnormal   1.23      1.23
cnLDdW95     normal  -0.927    -0.927
cnLDgam     pnormal   0.096     0.0288
gSFeE1      pnormal  16.6       5.0
gSFeG1      pnormal   4.0       4.0
gSFeS1      pnormal  200.0      100.0
# Model normalizations
_NORM_Pg-Sr96-813   parity    1.0 1.0 
\end{lstlisting}

Each parameter can have its own prior type.

The parameters with the names \lstinline{_NORM-##_} are special keywords for
scaling the model predictions. The two-digit integer \#\# specifies which model
observable to scale. \lstinline{_NORM_-Pg-Sr96-813_} scales the observable named
`Pg-Sr96-813'.

\subsection{Parallel Computing}

COMMCAS has two parallel computing implementations: pool from multiprocessing
and MPIpool from schwimmbad.

By default, running COMMCAS will use Python multiprocessing with the number of
threads equal to half the number of detected processors. Half because I assume
the CPU has twice as many virtual CPUs as physical CPUs. Python multiprocessing
is limited to single-node compute.

To run COMMCAS with MPI, simply call it using srun, etc., and MPIpool will
automatically be used instead of multiprocessing pool, enabling multi-node
compute.

\subsection{Sequential sampling}

\begin{figure}[htb]
  \centering
  \includegraphics[width=0.5\textwidth]{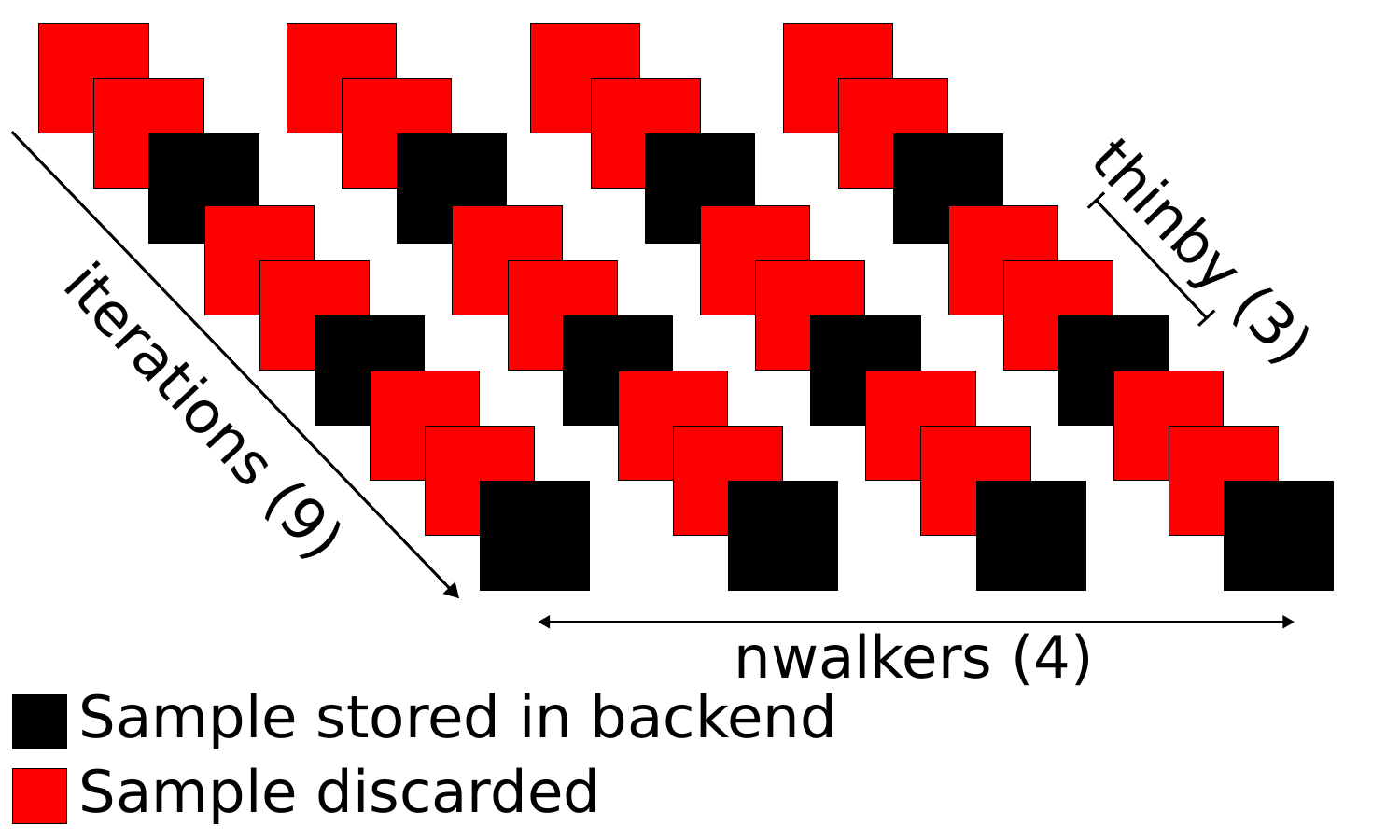}
  
  \caption[COMMCAS backend structure]{Graphical representation of a COMMCAS backend data structure
  generated from MCMC. In this example, iterations=9, nwalkers=4, thinby=3. As a
result, $(9\times4)/3=12$ net samples will be generated. With a nonzero burnin, only
plotting and reported statistics would differ.}
  \label{sample}
\end{figure}

Sequential sampling now properly samples backends in-order by requiring that the
user sets the same number of walkers. You can also now set a negative iterations
number to start sampling at the end of the sample set in the backend, and
progress backwards.  The meaning of the various parameters ({\tt nwalkers,
iterations, burnin, thinby}) should also be clarified. Figure \ref{sample} may
be useful for visualizing the Markov chains.

When creating a new Markov chain, nwalkers quasi-independent Markov chains are
generated. Each chain will take iterations number of steps, creating at most
$(\text{iterations}\times\text{nwalkers})$ samples. If thinby is nonzero, then
only every thinby samples will be stored; the rest discarded. Then, the final
Markov chain will have $(\text{iterations}\times\text{nwalkers})/\text{thinby}$
samples. 

The burnin parameter never effects how many samples are saved when generating a
new Markov chain. If nonzero, burnin determines how many samples at the
beginning of the final Markov chain will be ignored when computing statistics
and generating plots.

When sampling an existing Markov chain, nwalkers must match the number of
walkers in the backend. Then, the first burnin number of samples will be
ignored, and only every thinby samples will be used. 
\begin{figure}[ht!]
  \centering
  \includegraphics[width=0.5\textwidth]{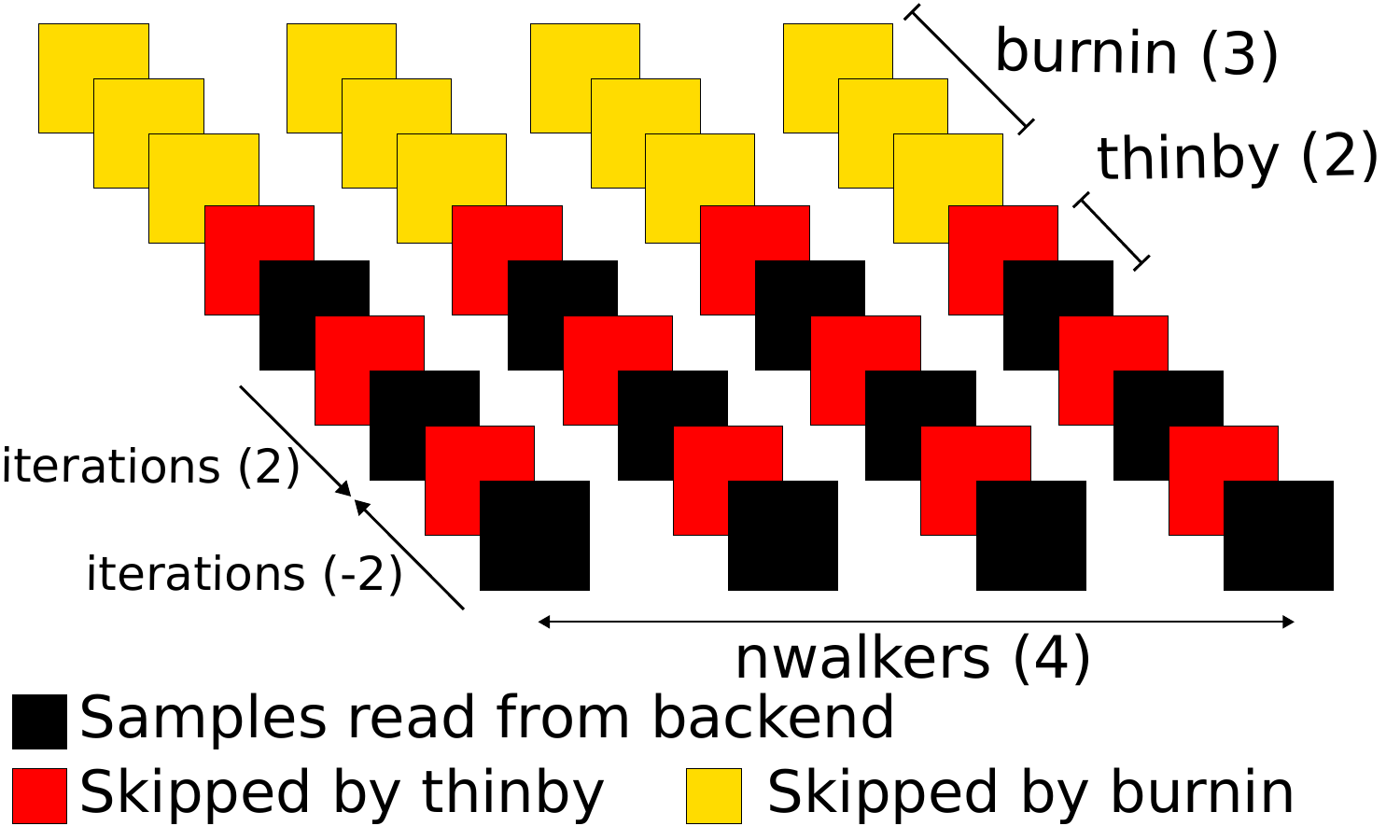}
  \label{resample}
  \caption[COMMCAS sequential sampling structure]{Graphical representation of a COMMCAS backend data structure
  being processed for resampling. In this example, nwalkers=4, thinby=2, and
  burnin=3, iterations=$\pm$2. As a result, $(2\times4)/2=8$ net (re)samples will
  be generated.  If iterations is positive, the sampling begins from the
  beginning of the pruned samples. If negative, it begins from the end. }
\end{figure}
The iterations number determines how many, and in what order the samples will be
resampled. If positive, sampling begins at the beginning of the chain and
proceeds forwards.  Each iteration computes one model evaluation for each
walker. If iterations is negative, then sampling begins at the end of the chain
and proceeds backwards.  In both cases, burnin and thinby are always relative to
the beginning of the chain; these pruning steps both occur before sampling
begins and iterations determines how the remaining samples are treated.

\subsection{Including unaccounted-for uncertainty parameters (UAUP)}

A new set of meta-parameters to account for unaccounted-for uncertainty, called
unaccounted-for uncertainty parameters (UAUPs) are included, up to one for each
observable type. Meta-parameters do not enter into the model itself: while all
parameters $\Theta = \{\theta, \theta_{\text{meta}}\}$ are treated equally for
MCMC-purposes, only the regular parameters are fed into the model: $\bm
M(\theta)$.

In this case, the meta-parameter is labeled $\delta_u$, and is enters into the
covariance matrix as an additional source of uncertainty:
\begin{align} 
  \Delta^2 = \delta_y^2 + \delta_u^2
\end{align}
where $\Delta^2$ are the diagonals of $\bm\Sigma$, and $\delta_y$ are the
uncertainties from experiment (one for each data point). The $\delta_u$
uncertainties are unique up to each observable type.

\subsection{Systematic handling of outliers (future work)}

An important remaining feature lacking from COMMCAS which Cole Pruitt explored
in his optical model work is systematic exclusion of outliers. By outliers we
mean data points which produce model residuals many standard deviations away
from the rest of the data, i.e. by having unusually small reported
uncertainties. In statistics this is called sigma clipping.

This feature is an important counter-measure to unaccounted-for uncertainty
parameters: an outlier in the reported uncertainty will tend to inflate the
UAUP.

\section{Future work: Regularized likelihood functions}

There are some problems when it comes to fitting theoretical models to nuclear
data:
\begin{enumerate}
    \item The data lack covariances
    \item Multiple data sets cover the same energy domain; covariances between data sets in the same energy domain are generally not well defined
    \item Data sets within the same energy region can have incompatible uncertainties 
    \item It is difficult to weigh the relative uncertainty of multiple observables, each of which has a variable number of experimental data sets constraining them
\end{enumerate}

Discrete covariances of observables at different energies within a given
experiment are important ingredients, but really what we want to say is that
many of these observables are smooth functions of energy (or angle, etc).
Discrete covariances can approximately encode that information within a single
data set. But when you add multiple data sets with their own reported
covariances, we can see conceptual problems arise. Is simply adding unaccounted
for uncertainties or renormalizing data sets or their covariances
\cite{pruitt2023uncertaintyquantified} the right approach?
 
I want to re-frame this problem to make the solution clear: when we have
observables which are smooth functions of an underlying variable X (energy,
angle), what is the correct way to deal with uncertainty per unit X? These
issues all meet when it comes time to define a likelihood function for an
inverse uncertainty quantification (UQ) solver.  I claim that Gaussian Processes
(GPs) \cite{rasmussen2006gaussian} are an ideal tool for addressing these
problem. This approach will mostly address problem 4, and to a lesser extent
problems 1 and 2. Problem 3 will likely persist.

\subsection{Datasize-weighted covariances}

The issue of the relative weighting of multiple data sets is summarized in the
following thought experiment: suppose we are fitting multiple observables
simultaneously: should an observable with more data points in a comparable
energy range contribute more to the likelihood function than an observable with
comparatively little measurements? Without covariances \textit{on uncertainties}
between experiments, there is no definite way to decide.

One approach for dealing with this issue, also discussed in
\cite{pruitt2023uncertaintyquantified} is to renormalize the covariance matrix,
or sub-blocks thereof, by a weight equal to the number of data points within
that block. For example, by a factor of $k/N_{\mathrm{block}}$, where $k$ is the
number of model parameters and $N_{\mathrm{block}}$ is the number of data within
a block of the covariance, associated with a particular observable or data set.
The problem with such an approach is that the covariance tends towards zero as
the number of data points becomes large. If the uncertainty were purely
statistical then this might be reasonable. However, this is not so for
experimental nuclear data.

\subsection{Generalized Least Squares}

This problem of interpreting multiple nuclear data sets is shared with nuclear
data evaluation. How do evaluators deal with this problem? Historically it has
been with generalized least squares (GLS), with the particular implementation
being the GMA (Gauss-Markov-Aitken) method and GMA code originally from Argonne
National Lab \cite{poenitz1997simultaneous,capote2010nuclear}.

The GMA equations give the optimal observable predictions $\bm p$ and their
covariances $\bm V_p$ on the new grid given a set of observations (data):
\begin{align}
    \bm p &= \bm V_p\bm A^T \bm V_y^{-1} \bm y\\
    \bm V_p &= (\bm A^T \bm V_y^{-1} \bm A)^{-1},
\end{align}
where $\bm y$ are measured values of the observables (containing multiple data
sets over the same energy domain), $\bm V_y$ is the corresponding experimental
covariance matrix, and $\bm A$ is called the design matrix. The design matrix
does the job of mapping (linearly) the measured observables to new values of the
observables on an arbitrary grid of points (the design space). The design matrix
may simply interpolate, for example. 

The great benefit of the GMA method is to `bin' multiple sets of data onto a
desired grid, while best preserving the information carried by the data about
the mean values and covariances. In fact, this is the discrete version of what I
will be proposing. It could be used instead.  A possible downside of GMA is the
large number of parameters (which scales with the size of the design space) and
that it sometimes leads to un-smooth and non-physical features
\cite{capote2010nuclear}.

\subsection{Proposal}

I propose using a Gaussian Process model to turn the collection of experimental
data sets into a single, fully co-variate probability distribution to be used as
part of the likelihood function in inverse UQ propagation. That GP model,
faithfully encoding the joint experimental probability distribution, will be
used in place of the data in our existing MCMC framework (obtaining the
posterior of the model parameters given the data). This addresses the problems
laid out in the introduction by regularizing the data vectors and reducing the
dimension of the covariance matrix.

\subsubsection{Regularization}

The purpose of creating a GP model for the multiple data sets of a single
energy-dependent observable is to regularize or `bin' the multivariate normal
distribution which describes it. Unlike the experimental covariance matrix, or
even one determined by a GMA method \cite{poenitz1997simultaneous}, the GP
covariance kernel is explicitly aware of the energy-dependence of the
covariances. A simple kernel is a Gaussian function \cite{ebden2015gaussian}:
\begin{equation}
    k(x,x'; \sigma_f, l) = \sigma_f \exp \left [ \frac{-(x-x')^2}{2l^2} \right ],
\end{equation}
where $\sigma_f$ and $l$ are parameters to be fit to the experimental data.

We assume that each data point of an observable $y$ occurs at some independent
variable (e.g. energy) $x$, 
\begin{equation}
    y = f(x),
\end{equation}
that experimental measurements of particular $y_i$ at $x_i$ are noisy,
\begin{equation}
    y_i = f(x_i) + \mathcal{N}(0, \bm \Sigma),
\end{equation}
but that experimental measurements can provide good approximations of that noise
(uncertainty). An experimental data set will provide a set of measured mean
values $\bm \mu_{\mathrm{exp}}$ and estimated covariances $\bm
\Sigma_{\mathrm{exp}} \approx \bm \Sigma$ for some set of $(y_i, x_i)$. 

The job of the kernel function $k$ of a GP is to estimate the covariance matrix
elements at energies on an arbitrary grid: a grid of prediction points $x_*$ for
which the GP will predict observable values $y_*$.

\subsubsection{Regularized likelihood}

Our new likelihood function is the multivariate Gaussian distribution defined on
the predictive (interpolated) grid of $q$ points with means
\cite{ebden2015gaussian,rasmussen2006gaussian}:
\begin{equation}
    \bm\mu_* = \bm K_*\bm K^{-1}\bm \mu_{\mathrm{exp}}.
\end{equation}
The matrix $\bm K$ is defined on the grid of experimental data points,
\begin{equation}
    \bm K = \bm \Sigma_{\mathrm{exp}} + \bm \Sigma_{\mathrm{GP}} + \bm \Sigma_{\mathrm{theory}}
\end{equation}
where $\bm\Sigma_{\mathrm{GP}}$ has matrix elements equal to the kernel
$k(x_i,x_j; \bm \kappa)$ evaluated on the experimental data grid $x_i$. The
theory covariance matrix may not be known, in which case it is omitted.
Similarly, $\bm K_*$ is a matrix of kernel values $k(x_*, x_j)$ at prediction
grid points $x_*$ against all data grid points $x_j$.  The GP predictive
covariance matrix is \cite{ebden2015gaussian,rasmussen2006gaussian}:
\begin{equation}
    \bm \Sigma_* = \bm K_{**}-\bm K_{*}\bm K^{-1}\bm K_{*}^T,
\end{equation}
where $\bm K_{**} = k(x_*,x_*)$. 

The probability function defined on the predictive-grid of energies $\bm x_*$ is
thus:
\begin{equation}
    P(\bm y_* | D: \bm \mu_{\mathrm{exp}}, \bm \Sigma_{\mathrm{exp}}) = \mathcal{N} (\bm y_*; \bm\mu_*, \bm \Sigma_*).
\end{equation}
Assuming a model $ \bm M(\bm\theta) = \bm y_*$, we define the regularized
likelihood as:
\begin{equation}
    \tilde{L}(D | \bm M(\bm\theta)) = \mathcal{N} (\bm M(\bm\theta); \bm\mu_*, \bm \Sigma_*).
\end{equation}
As a reminder, the crux of this new likelihood function is to be able find an
appropriate kernel function $k(x,x';\bm\kappa)$ and subsequently fit its
parameters $\bm\kappa$ to represent the experimental $\bm\mu_{\mathrm{exp}}$ and
$\bm\Sigma_{\mathrm{exp}}$.

\subsubsection{Dimension reduction}

In the standard likelihood function, our joint PDF is described by $n +
n(n+1)/2$ parameters provided by experiment: $n$ mean-values and $n(n+1)/2$
independent covariance elements. The regularized likelihood function, by
contrast, will have only $p$ parameters: the number of parameters describing the
kernel function $k(x,x')$.

Generally $p \ll n \ll n(n+1)/2$, so that in most cases we end up with far fewer
parameters required to describe the joint PDF describing the experimental data,
and therefore also of the likelihood function used in the inverse UQ problem. Of
course, the downside of this is that we risk losing information in the process.

\subsubsection{What this proposal is not}

This is not a proposal to use a Gaussian Process for nuclear data evaluation,
which amongst other requirements sets out to not only interpolate but to
extrapolate. In this application the goal of the GP is only to encode the joint
experimental uncertainty as a function of energy, thereby avoiding
over-prescription of certainty when adding multiple measurements of observables
in the same energy region.

\chapter{Surrogate Reactions II: Parameter Inference and Uncertainty Quantification}\label{ch:surrogates}

The general concept of the surrogate reaction method was already discussed in
the previous chapter on the Weisskopf-Ewing approximation of the surrogate
reaction method.  Earlier work demonstrated that cross sections for
neutron-induced fission and radiative neutron capture can be determined from a
combination of surrogate reaction data and theory. For the fission case, it was
shown that the Weisskopf-Ewing approximation can be employed, which
significantly simplifies the implementation of the surrogate method
\cite{escher2012compoundnucleara}. This is not true for neutron capture cross
sections, where a more sophisticated theoretical evaluation of the data is
required using the complete surrogate reaction
method~\cite{escher2018constraining,ratkiewicz2019neutron,perezsanchez2020simultaneous}.

The conclusions of Chapter~\ref{ch:weisskopfewing} are similar: while peak cross
sections can be estimated using the Weisskopf-Ewing approximation, the shape of
the $(n,n^{\prime})$ and $(n,2n)$ cross sections, especially for low neutron
energies, cannot be reliably determined without accounting for the
angular-momentum differences between the neutron-induced and surrogate reaction.
To obtain reliable $(n,n^{\prime})$ and $(n,2n)$ cross sections from surrogate
reaction data, a detailed description of the surrogate reaction mechanisms is
required. 

The full surrogate reaction method, as compared to the surrogate reacion method
with the Weisskopd-Ewing approximation, requires two additional ingredients. The
first is a model to predict the spin-parity distribution of the compound nucleus
following its formation in the surrogate reaction entrance channel. The second
ingredient is a means to do parameter inference on the model parameters
describing the statistical decay of the compound nucleus.  In this chapter, I
address the second need, and rely on the work of others to supply the first. In
particular I demonstrate the application of the COMMCAS code discussed in
Chapter~\ref{ch:commcas} to the full surrogate method by providing the framework
for parameter inference and uncertainty quantification.

\section{Theory for the desired reaction} \label{sec_formalism_desired}

The Hauser-Feshbach (HF) statistical reaction formalism properly accounts for
conservation of angular momentum and parity in compound-nuclear reactions. For a
reaction with entrance channel $\alpha = a+A$ that forms the CN $B^*$, which
subsequently decays into the exit channel $\chi = c+C$, 
\begin{equation*}
 a + A \to B^* \to c + C,
\end{equation*} 
the HF cross section can be written as
\begin{equation}\label{eq:DesReact}
 \sigma_{\alpha\chi}(E_a) = \sum_{J,\pi}
 \sigma_{\alpha}^{CN}(E_{ex},J^\pi)G_{\chi}^{CN}(E_{ex},J^\pi).
\end{equation}
Here $E_a$ and $E_{ex}$ are the kinetic energy of the projectile a and the
excitation energy of the compound nucleus $B^*$, respectively. They are related
to each other via $E_{a}=\frac{m_A}{m_a+m_A}(E_{ex}-S_{a})$, where $S_a$ is the
energy needed to separate the particle $a$ from the nucleus $B^*$. $m_a$ and
$m_A$ are the masses of the projectile and target, respectively. $J$ and $\pi$
are the spin and parity of the compound nucleus and
$\sigma_{\alpha}^{CN}(E_{ex},J^\pi)$ is the cross section for the forming the
\cn $B^*$ with spin and parity $J^\pi$ at energy $E_{ex}$. The
$\sigma_{\alpha}^{CN}(E_{ex},J^\pi)$ and their sum, the compound-formation cross
section $\sigma_{\alpha}^{CN} (E_{ex}) =$ $ \sum_{J,\pi}
\sigma_{\alpha}^{CN}(E_{ex},J^\pi)$, can be determined using an appropriate
optical model for the $a$-nucleus interaction.  Width fluctuation corrections
have been omitted to simplify the notation in Equation~\ref{eq:DesReact}, but
are included in the calculations.

$G_{\chi}^{CN}(E_{ex},J^\pi)$ is the probability that the CN decays via the exit
channel $\chi$. For reactions that emit one particle (neutron, proton, alpha,
etc.) it depends on the convolution of the transmission coefficient $T^J_{\chi
l_c j_\chi}$ with the level density $\rho_{j_C}(U) $ for the residual nucleus,
divided by analogous terms for all competing decay modes $\chi'$:
\begin{equation}\label{Eq:DecayBranching} 
 G_{\chi}^{CN}(E_{ex},J^\pi) = 
 \frac{ 
 \sum_{l_c j_\chi j_C} \int T^J_{\chi l_c j_\chi} \rho_{j_C}(U) dE_{\chi}
 } {
    \sum_{\chi' l_c' j_\chi' j_C'} \int T^J_{\chi' l_c' j_\chi'} (E_{\chi'}) 
    \rho_{j_C'} (U') dE_{\chi'}
}. 
\end{equation} 
The quantities $l_c$ and $l_c'$ are the relative orbital angular momenta in the
exit channels. $\vec{j_\chi} = \vec{j_c} + \vec{j_C}$ is the exit channel spin,
related to the total spin $\vec{J} = \vec{l_a} + \vec{j_\alpha} = \vec{l_c} +
\vec{j_\chi}$ by conservation of momentum with the entrance channel spin,
$\vec{j_\alpha} = \vec{j_a}+\vec{j_A}$. $\rho_C(U,j_C)$ is the density of levels
of spin $j_C$ at energy $U$ in the residual nucleus.

Contributions from decays to discrete levels and to regions described by a level
density have to be accounted for and are implicitly included in the integrals in
both the numerator and denominator of Eq.  \eqref{Eq:DecayBranching}. For
reactions that involve sequential decays, e.g.  the emission of two neutrons in
(n,2n), Eq. \eqref{Eq:DecayBranching} is repeatedly applied: First, to determine
the possible outcomes of the CN decay in the first step of the emission chain,
and second, to follow the subsequent decays of the intermediate compound nuclei
created. In HF calculations, the final cross sections are obtained by tracking
all possible decays in this manner. All sums over quantum numbers must respect
parity conservation, although this is not explicitly expressed here.

In this chapter, we focus on neutron-induced reactions, \idest $\alpha = n+A$.
For such reactions, the optical model potential, used to calculate the first
factor in Eq. \eqref{eq:DesReact}, is well approximated by a one-body
potential~\cite{gadioli1992preequilibrium}. By far the greatest source of
uncertainty comes from the decay probabilities, a fact that can be attributed to
uncertainties in the nuclear structure inputs. \textit{Ab initio} shell-model
calculations can provide nuclear structure information for nuclei with only a
dozen or so nucleons, and traditional shell-model calculations cover a limited
number of nuclei, primarily near closed shells, containing up to around 100
nucleons.  Mean-field and beyond-mean field approaches cover a wider range of
nuclei, but calculating the relevant structure quantities (level densities and
gamma-ray strength functions) is nontrivial. While much progress has been made
toward achieving microscopic nuclear structure inputs for HF calculations of
medium-mass and heavy nuclei, many isotopes needed for applications and for
simulating stellar environments are currently out of reach.

In the absence of microscopic predictions of structural properties,
phenomenological models are used for nuclear level densities and electromagnetic
transition strengths, with parameters that are fitted to available data. Much
effort has been devoted to generate global or regional parameter systematics
\cite{capote2009ripl} that can be utilized as to perform HF calculations and
build nuclear reaction
evaluations~\cite{koning2005talys,koning2015tendl2015,ormand2021monte,brown2018endf}.
Alternatively, it is possible to use surrogate reaction data to obtain
experimental constraints on the decay probabilities.

\begin{figure}
    \centering
    \includegraphics[width=0.5\textwidth]{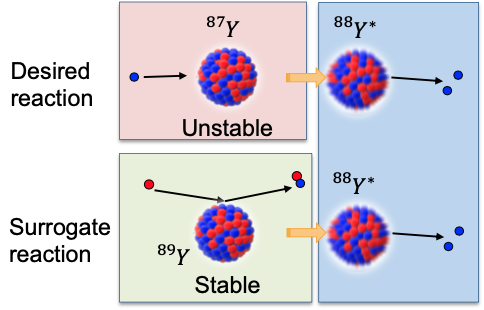}
    \caption[Example surrogate reaction]{In this example shown here, we form the \cn $^{88}Y$ by choosing
    the stable target $^{89}Y$ and performing a $(p,d)$ (proton-deuteron)
  reaction. This we call the surrogate reaction. Experiments can be conducted to
measure the coincidence probabilities $P_{d,p}(E_{ex})$, where emitted deuterons
are measured in coincidence with gamma rays emitted from the \cn with specific
energies, which identify the \cn formed.} \label{fig: surrogateY89}
\end{figure}

\section{Benchmark: Zr-90 neutron capture}

\textit{The following is a modified version of a conference proceedings from the
Compound Nuclear Reactions conference of 2018~\cite{gorton2020neutron}.}

Neutron capture cross sections can be measured by bombarding a sample of target
nuclei with neutrons and detecting decay products.  Such measurements cannot be
completed in the laboratory when the target isotopes have half-lives that are
short compared to timescales relevant to the experiment. This leaves critical
gaps in nuclear data libraries. To predict the missing data, nuclear cross
section calculations can, in principle, be carried out using statistical
Hauser-Feshbach (HF) models \cite{capote2009ripl}.  

In compound nuclear reactions, a compound nucleus (CN) is formed, which then
decays through the available decay channels. These channels and the probability
of each being taken depends on the nuclear level densities and $\gamma$-ray
strength functions of the CN.  The general lack of nuclear structure information
for medium to heavy mass nuclei leads to the need for indirect constraints on
the corresponding HF parameters.  The surrogate method
\cite{escher2012compoundnucleara} obtains these constraints using measurements
of the same CN decay observed in alternative reactions.

Specifically, in Ref.~\cite{escher2018constraining} the decay of the CN
$^{91}$Zr was modeled using parame\-trized (phenomenological) forms for the
level density and $\gamma$-ray strength function.  The parameters were fit to
measured $^{92}$Zr$(p,d\gamma)$ data from the surrogate experiment and
subsequently used to calculate the desired $^{90}$Zr$(n,\gamma)$ cross section.
A Bayesian Monte Carlo approach was employed which provided an average
$(n,\gamma)$ cross section, along with a variance, yielding an uncertainty band
that is symmetric around the mean.

In this section, we explore a Markov-Chain Monte Carlo approach to fitting the
parameters to the surrogate data. MCMC generates a probability distribution for
each parameter without visiting every combination of parameters. We chose to
implement a Metropolis-Hastings algorithm \cite{hastings1970monte} because it is
the most common variety of MCMC.  We present preliminary results for the
$^{90}$Zr$(n,\gamma)$ neutron capture cross section.  This reaction serves as a
benchmark case since direct experimental data is available for
$^{90}$Zr$(n,\gamma)$.  Earlier results \cite{escher2018constraining} for this
application of the surrogate method used Bayesian Monte Carlo sampling, which
has some disadvantages over the more robust MCMC approach.  We sample the HF
parameter to constrain five parameters in the composite Gilbert-Cameron level
density model, and nine parameters in the $\gamma$-ray strength function
description.  The prior distribution is a finite and flat distribution, centered
around recommended parameter values from RIPL-3 \cite{capote2009ripl}.

\begin{figure}
\centering
\includegraphics[width=.8\textwidth]{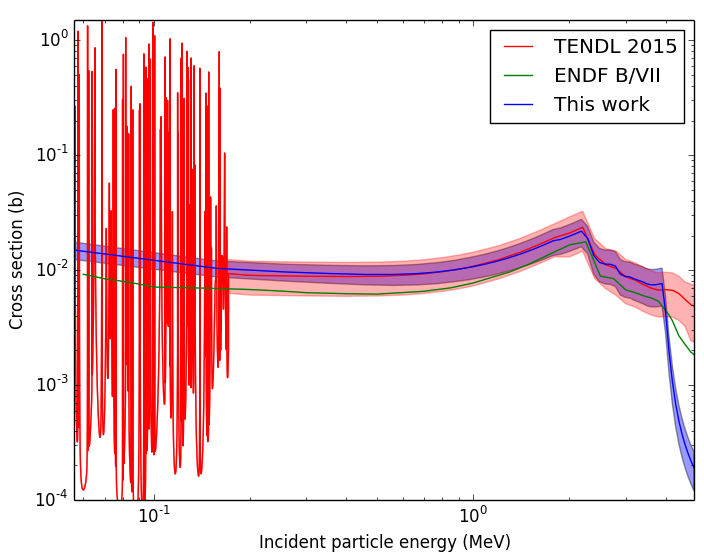}
\caption[$^{90}$Zr$(n,\gamma)$ cross section from surrogate analysis]{(Taken from~\cite{gorton2020neutron}.) $^{90}$Zr$(n,\gamma)$ cross section obtained indirectly from
  $^{92}$Zr$(p,d\gamma)$ data using the newly-developed MCMC approach. The thick
  solid (blue) curve is the mean value and the thin solid curves indicate the
  68\% confidence interval.  For comparison, the Talys Evaluated Nuclear Data
  Library (TENDL) \cite{koning2015tendl2015} and the Evaluated Nuclear Data File (ENDF)
  library results are shown as well \cite{chadwick2006endf}.}
\label{nccs}
\end{figure}

The posterior distribution of parameters is obtained by fitting to experimental
data for $^{92}$Zr$(p,d\gamma)$ from Ref.~\cite{escher2018constraining}.  We
then generate a HF prediction for the desired $^{90}$Zr$(n,\gamma)$ reaction at
each point in the posterior distribution of parameters.  The subsequent
distribution of $^{90}$Zr$(n,\gamma)$ cross sections is our constraint on the
neutron capture cross section.  The posterior parameter distribution we obtain
is sampled, yielding the $^{90}$Zr$(n,\gamma)$ cross section shown in
Figure~\ref{nccs}.  The result is in agreement with the TENDL 2015 and
ENDF/B-VII.x evaluations, both of which are based on directly-measured data.  In
future work we will investigate correlations among the model parameters.

\section{Benchmark: neutron capture on Mo-95}\label{test}

In this section I will demonstrate the application of COMMCAS to a specific
problem which has already been addressed in~\cite{ratkiewicz2019neutron} and
again in a conference proceeding improving on the statistical
methods~\cite{escher2023improving}. I contributed to the latter publication. 

The application in question is a surrogate reaction evaluation of the $^{96}$Mo
neutron capture cross section $(n,\gamma)$ using the reaction
$^{95}$Mo$(d,p\gamma)$ as a surrogate.  This case serves as a valuable benchmark
since direct measurements of this cross section are available to validate the
surrogate approach.  The desired neutron capture cross section is:
\begin{equation}
    n + ^{95}\text{Mo} \to ^{96}\text{Mo}^* \to\  ^{96}\text{Mo} + \gamma.
\end{equation}
The surrogate reaction is:
\begin{equation}
    d + ^{95}\text{Mo} \to ^{96}\text{Mo}^* + p \to\ ^{96}\text{Mo} + \gamma + p.
\end{equation}
We can see that both reactions form $^{96}$Mo$^{*}$ as an intermediate compound
nucleus, which is what allows us to use  $^{95}$Mo$(d,p\gamma)$ to constrain
$^{96}$Mo$(n,\gamma)$ indirectly - in particular, the decay branching ratios.  A
proton-gamma coincidence measurement is made for specific gamma transitions in
$^{96}$Mo. See~\cite{ratkiewicz2019neutron} for more experimental details. The
result is five $P_{p\gamma}(E_x)$, energy-dependent coincidence probability
measurements. 

The task of the surrogate evaluation is to use these measurements of the
surrogate reaction to constrain the desired neutron capture reaction. This
requires two UQ propagation steps. First, an inverse UQ propagation to constrain
Hauser-Feshbach model parameters using the measured coincidence probabilities
$P_{p\gamma}(E_x)$. This produces a distribution of model parameters describing
the decay of the compound nucleus shared by both reactions (the surrogate and
the desired reaction). Second, a forward UQ propagation to calculate the
distribution of $(n,\gamma)$ cross sections given the now constrained model
parameters. Both of these steps can be done with COMMCAS.

For this benchmark data I use the same five experimental data curves
$P_{p\gamma}(E_x)$ from the five best-measured gamma transitions between states
and with energies: $2^+_2\to2^+_1$ 7.17 MeV, $2^+_1\to0^+_1$ 7.78 MeV,
$6^+_1\to4^+_1$ 8.12 MeV, $4_2^+\to 2_1^+$ 1.091 MeV, $3^+_1\to2^+_1$ 1.20 MeV.
These are the five `observables' COMMCAS uses to compute its likelihood
function.

For the model parameters describing the decay of the compound nucleus, I focus
on the nuclear level densities and gamma-ray strength functions of the compound
nucleus $^{96}\text{Mo}$. I varied four level density parameters, and nine
gamma-ray strength function (GSF) parameters, focusing on the giant dipole
resonance of the E1 GSF. I also followed the procedure
of~\cite{ratkiewicz2019neutron} and included a normalization parameter for each
gamma transition channel, which corrects for limited knowledge of individual
gamma-decay branching ratios. This constitutes five parameters, one for each
coincidence probability. Finally, each observable was assigned its own
unaccounted-for uncertainty parameter (UAUQ). The total number of parameters was
23.

For the MCMC sampling, I used a large number of walkers (500), with a relatively
short sampling period of about 1000 samples. (This is acceptable because the
priors are close to the posterior solution.) All five observables were fit
simulaneously over the entire energy range of the available data. A Gaussian
smoothing was applied to all coincidence probabilities with a half-width of 0.08
MeV to account for the beam width of the experiment. 
\begin{figure}[htb]
    \centering
    \includegraphics[width=0.6\textwidth]{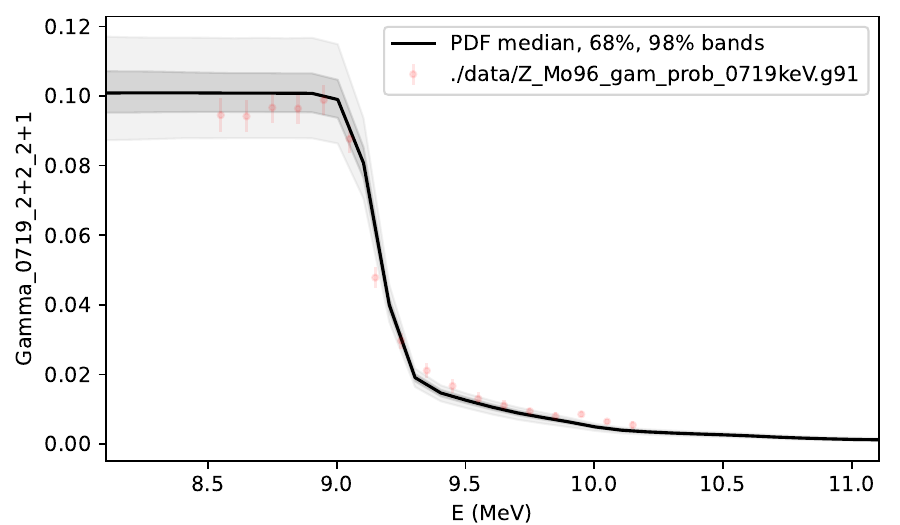}\\
    \includegraphics[width=0.45\textwidth]{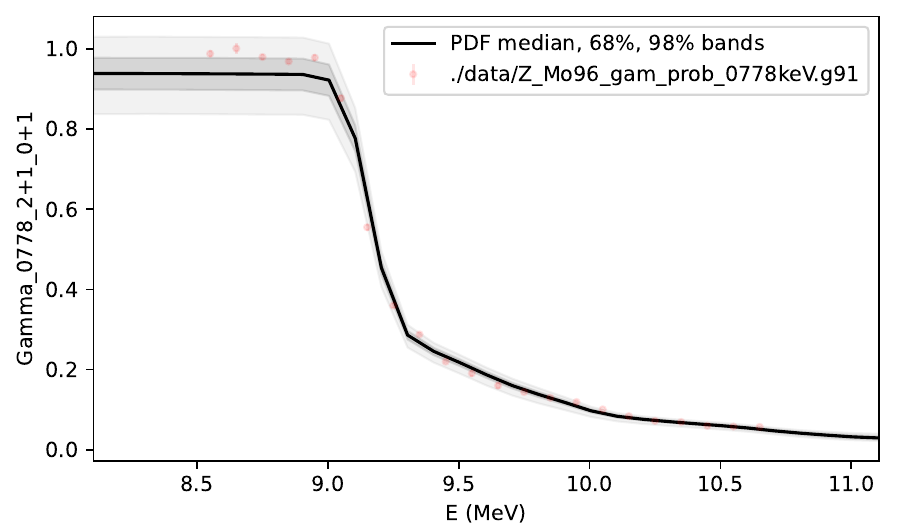}
    \includegraphics[width=0.45\textwidth]{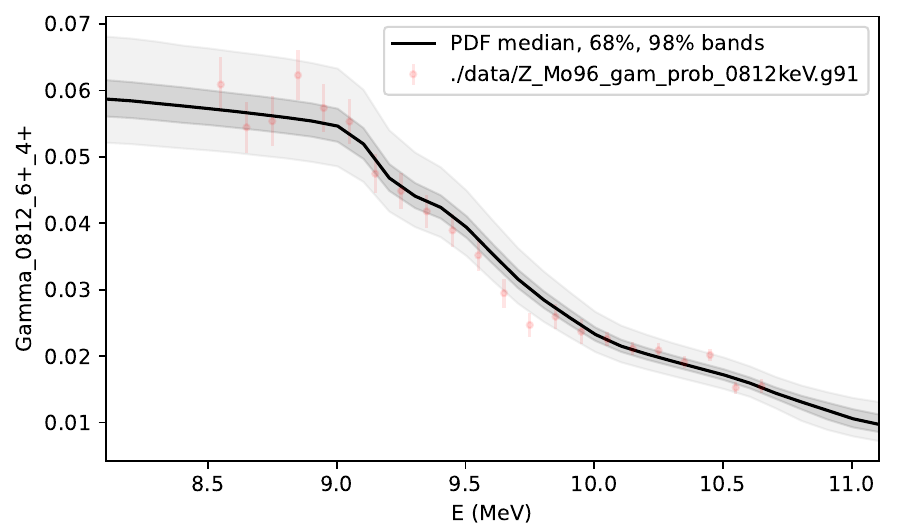}
    \includegraphics[width=0.45\textwidth]{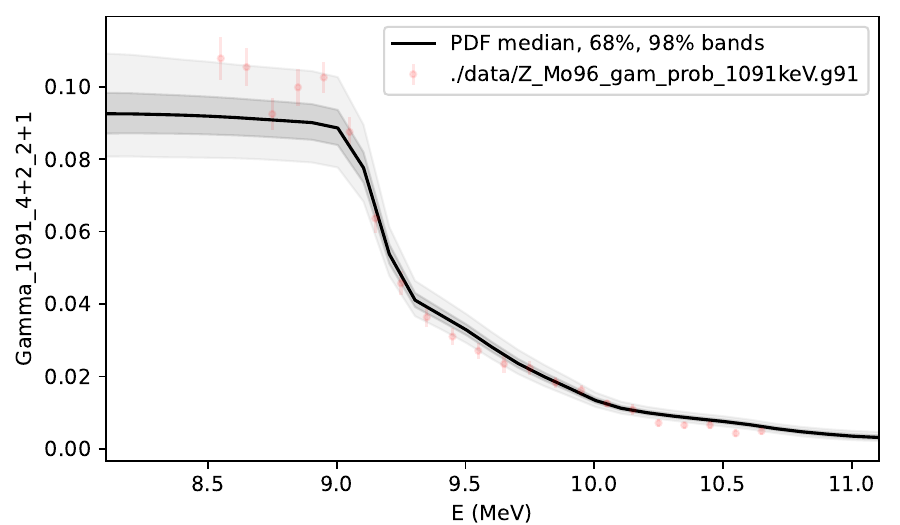}
    \includegraphics[width=0.45\textwidth]{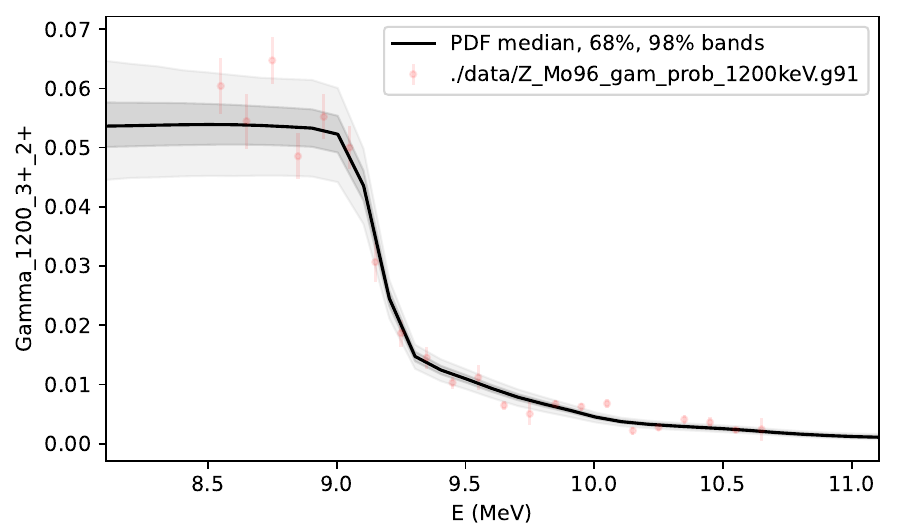}
    \caption[COMMCAS benchmark test: observables]{The five data sets for $P_{p\gamma}(E_x)$ coincidence probabilities from the five best-measured gamma transitions between states and with energies: $2^+_2\to2^+_1$ 7.17 MeV, $2^+_1\to0^+_1$ 7.78 MeV, $6^+_1\to4^+_1$ 8.12 MeV, $4_2^+\to 2_1^+$ 1.091 MeV, $3^+_1\to2^+_1$ 1.20 MeV. These are the five `observables' COMMCAS uses to compute its likelihood function. The gray bands are the model posteriors after sampling with MCMC: the black line is the 50-th percentile, the dark grey band is the 68-percent confidence interval, and the light grey band is the 98-percent confidence interval.}
    \label{fig:posterior}
\end{figure}
The posterior model predictions after sampling are are shown in
Figure~\ref{fig:posterior}. Two other observables were also tracked during the
sampling which did not contribute to the likelihood function, shown in
Figure~\ref{fig:secondaryobs}. These observables, the E1 gamma-ray strength
function and the M1 GSF, are tracked by COMMCAS during the fit, but do not
influence the posterior distribution of parameters. There are experimental
measurements available for the E1 photoabsorption cross section, which can
provide some indication as to the overall shape of the E1 strength function. We
see that the E1 GSF constraints obtained from fitting to the surrogate data
yield overall agreement with the data in the energy range where the data was
fit, below 11 MeV excitation energy of the compound nucleus $^{96}$Mo.
\begin{figure}[ht]
    \centering
    \includegraphics[width=0.7\textwidth]{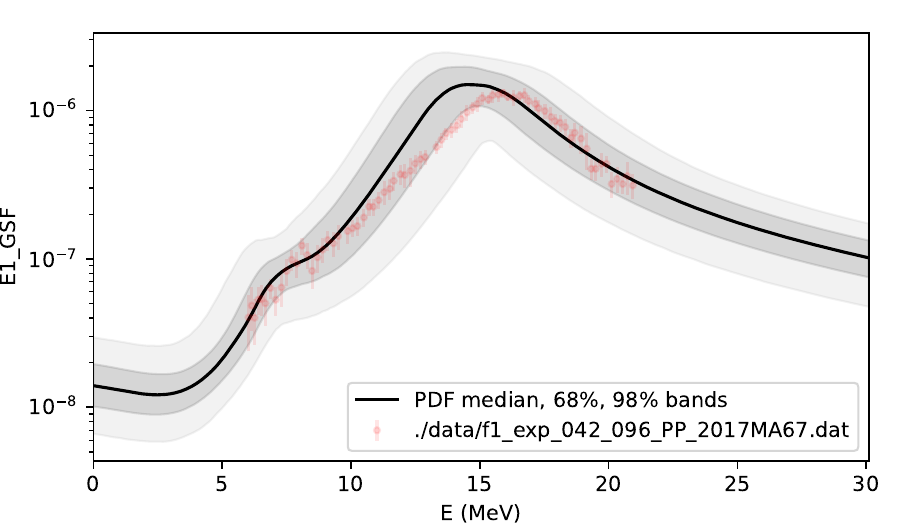}
    \caption[COMMCAS benchmark test: non-contributing observable]{This observable, the E1 gamma-ray strength function, was tracked by COMMCAS during the fit, but not included in the likelihood function. This is useful for understanding the properties of the posterior distribution in the context of a multi-physics model; auxiliary observables can be used to assess the sensibility of the posterior parameters.}
    \label{fig:secondaryobs}
\end{figure}
Once the surrogate data was fit and the decay parameters were constrained, I
conducted the second series of calculations: forward UQ propagation. Using the
last few parameter samples from the Markov Chain generated during sampling, I
computed the desired cross section $^{96}$Mo$(n,\gamma)$. The results are shown
in Figure~\ref{fig:predictive}. The uncertainty bands in this figure have a
specific interpretation: given the uncertainty in the measured surrogate data
from the $^{95}$Mo$(d,p\gamma)$ experiment, along with our prior limits on the
Hauser-Feshbach decay parameters, this is the confidence interval for the
$^{96}$Mo$(n,\gamma)$ neutron capture cross section. I find excellent agreement
with the directly measured data, and with the previously published surrogate
evaluation in~\cite{ratkiewicz2019neutron} using similar methods.
\begin{figure}[ht]
    \centering
    \includegraphics[width=0.8\textwidth]{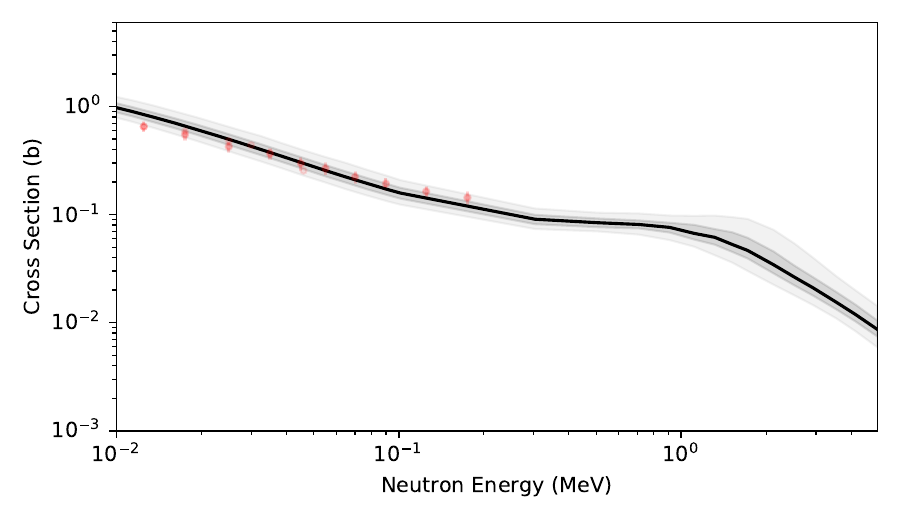}
    \caption[COMMCAS benchmark test: predictive model]{The predictive posterior of the desired observable: the $^{96}$Mo$(n,\gamma)$ neutron capture cross section obtained by fitting the compound nucleus decay parameters to the ${95}$Mo$(d,p\gamma)$ surrogate data shown in Figure~\ref{fig:posterior}. The experimental data (orange dots with error bars) were not used in the calculations. Our results show excellent agreement with those presented in~\cite{ratkiewicz2019neutron}, and with the experimental data (see~\cite{ratkiewicz2019neutron} for details).}
    \label{fig:predictive}
\end{figure}


\chapter{Constraints on \texorpdfstring{$(\gamma,p)$}{(g,p)} branch points for the \texorpdfstring{$\gamma$-process}{gamma-process}}
\label{ch:photodisintegration}

\textit{This chapter is based on a paper I co-authored, ``Measurements of proton
capture in the $A=100-110$ mass region: Constraints on the
$^{111}$In$(\gamma,p)/(\gamma,n)$ branching point relevant to the
$\gamma$-process'' by Orlando Olivas-Gomez, et
al.~\cite{olivas-gomez2020measurements}} Orlando and I met as graduate student
interns at LLNL in the summer of 2019, both working with Jutta Escher.  After
some lunchtime discussions, I realized from Orlando's description of his
experimental work that the UQ tool I was developing (which would later be called
COMMCAS) was perfect for analyzing his group's data.  This led to a
collaboration between Orlando and his Ph.D. advisor Anna Simon of Notre Dame,
Escher, and myself. Escher and I were fourth and third authors, respectively.

As a principally experimental physics paper, my contribution is mainly centered
around the improved interpretation of the results, in particular with respect to
quantifying the uncertainties. The contents of this chapter closely follow
sections from the original paper~\cite{olivas-gomez2020measurements}, with some
rewording and reorganization to emphasize my contribution and to avoid
discussion of the experimental aspects with which I was not involved.

\section{Overview}

The $\gamma$-process is an explosive astrophysical scenario, which is thought to
be the primary source of the rare, proton-rich stable p-nuclei.  However,
current $\gamma$-process models remain insufficient in describing the observed
p-nuclei abundances, with disagreements up to two orders of magnitude.  A
sensitivity study has identified \nuc{111}{In} as a model-sensitive
$(\gamma,p)/(\gamma,n)$ branching point within the $\gamma$-process.
Constraining the involved reaction rates may have a significant impact on the
predicted p-nuclei abundances. Here we report on measurements of the cross
sections for $^{102}$Pd$(p,\gamma)^{103}$Ag,$^{108}$Cd$(p,\gamma)^{109}$In, and
\nuc{110}{Cd}$(p,\gamma)$\nuc{111}{In} reactions for proton lab energies 3-8 MeV
using HECTOR and the $\gamma$-summing technique. These measurements were used to
constrain Hauser-Feshbach parameters used in TALYS 1.9, which constrains the
$^{111}$In$(\gamma,p)^{110}$Cd and $^{111}$In$(\gamma,n)^{110}$Ag reaction
rates. The newly-constrained reaction rates indicate that the $^{111}$In
$(\gamma,p)/(\gamma,n)$ branching point occurs at a temperature of $2.71 \pm
0.05$ GK, well within the temperature range relevant to the $\gamma$-process.
These findings differ significantly from previous studies, and may impact the
calculated abundances.

\textit{A key step in the analysis of this work is to take the experimentally
measured $(p,\gamma)$ cross section and to make an inference about the inverse
$(\gamma, p)$ cross section.} To do this requires some intermediate theoretical
model which can compute both of these. By constraining the model with the new
experimental data, we obtain new constraints on the inverse process via the
theoretical model. Before my involvement in this work, the group's plan was to
try the various pre-programmed statistical decay models in a popular reaction
code (TALYS), and choose the one that reproduced the experimental data. This
choice would then be used for the inference calculations of the inverse process.
My contribution was to improve on this method by first selecting a model, and
then using Bayesian statistics to constrain the model paramters using the data.
In the end, both Bayesian and non-Baysian methods were used and are compared in
this chapter.

\section{Introduction}

The p-nuclei are the proton-rich stable nuclei between \nuc{74}{Se} through
\nuc{196}{Hg}. As a group they are the rarest of all stable nuclei, with
abundances typically two to three orders of magnitude lower than other stable
isotopes of the same element \cite{anders1989abundances}. Unlike most nuclei
heavier than iron, which can be made through sequential neutron captures in the
s- and r- processes, the p-nuclei are shielded from $\beta$-decay by the valley
of stability, and thus it was determined that an alternative mechanism is needed
\cite{burbidge1957synthesis}. Presently, the origin of the p-nuclei remains a
mystery. 

\begin{figure}[tb]
\centering
\includegraphics[width=.7\columnwidth]{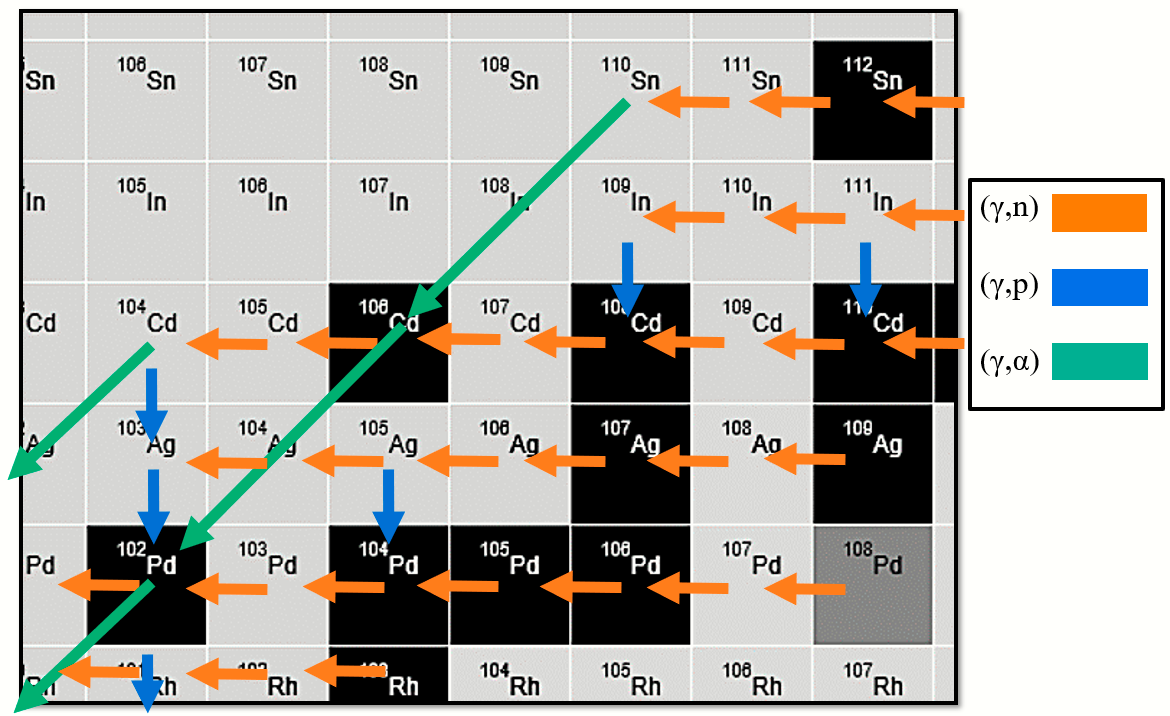}
\caption[Astrophysical $\gamma$-process near $A=100-110$]{(Taken from \cite{olivas-gomez2020measurements}) The $\gamma$-process reaction flow for the $A = 100-110$ mass region where photodisintegration reactions on seed nuclei can produce the p-nuclei (shown here \nuc{102}{Pd}, \nuc{106}{Cd}, \nuc{108}{Cd}, and \nuc{112}{Sn}). Colored arrows indicate the dominant photodisintegration reaction. Isotopes with two outgoing arrows are branching points; at a critical temperature, one reaction rate will become stronger than the other.}
\label{fig:pprocesspath}  
\end{figure}

The most favored and thoroughly investigated model for the production of the
p-nuclei is known as the $\gamma$-process \cite{woosley1978pprocess}. The
$\gamma$-process is based on explosive astrophysical scenarios, in which at
temperatures between 2.0-3.0 GK photodisintegration reactions, (i.e.,
$(\gamma,p)$, $(\gamma,n)$, and $(\gamma,\alpha)$), on preexisting r-, s-process
seed nuclei can produce most of the p-nuclei. This process is illustrated in
Fig. \ref{fig:pprocesspath} for the $A = 100-110$ mass region.

For many years, the primary astrophysical site for the $\gamma$-process was
thought to primarily occur within the oxygen-neon rich layers of a massive star
undergoing core-collapse type-II supernova \cite{arnould2003pprocess}. Type-II
supernova based $\gamma$-process models are mildly successful in predicting most
of the solar p-nuclei abundances within about a factor of three. However, there
are serious deficiencies, especially in the molybdenum-ruthenium region where
the solar abundances are underpredicted by up to two orders of magnitude
\cite{rayet1990pprocess}. Thus, there could be several independent astrophysical
scenarios contributing to the production of the p-nuclei (see
\cite{rauscher2013constraining} and the references therein). For example, recent
advances in simulations have demonstrated that the $\gamma$-process can also
occur within the carbon rich layers of a white dwarf undergoing type-Ia
supernova \cite{travaglio2011type}.

Therefore, although the $\gamma$-process may be the primary candidate for the
production of the p-nuclei, it is not clear to what extent each astrophysical
site contributes to the p-nuclei abundances. One of the major factors hindering
progress is due to uncertainties of the associated nuclear physics. To better
understand the $\gamma$-process, and the contributions coming from different
astrophysical sites, it is imperative to constrain the nuclear input, which is
the focus of this work.

Modeling of the $\gamma$-process requires input of thousands of nuclear reaction
rates, which requires knowledge of the cross section within the appropriate
Gamow energy window for each reaction. However, most of these cross sections
have not been experimentally measured and thus rely on theoretical calculations.
The calculations are done using the Hauser-Feshbach statistical reaction
formalism \cite{hauser1952inelastic}, which is implemented in reaction model
codes such as TALYS \cite{koning2008global} and NON-SMOKER
\cite{rauscher2000astrophysical, rauscher2001tables}. However, due to the lack
of experimental data, parameters inherent to the Hauser-Feshbach theory are
poorly constrained. For example, proton and neutron capture/emission reaction
rates calculated by NON-SMOKER have uncertainties of about a factor of two
\cite{rauscher2000astrophysical}.

This becomes an issue primarily when the $(\gamma,n)$ and $(\gamma,p)$ reaction
rates for an isotope are comparable in magnitude within the $\gamma$-process
temperature window. As illustrated in Fig. \ref{fig:pprocesspath}, the
$\gamma$-process proceeds through a sequence of $(\gamma,n)$ reactions, shifting
the abundances to the proton-rich side of stability. At some point along a chain
of isotopes, the $(\gamma,p)$ or $(\gamma,\alpha)$ rate becomes stronger than
that of neutron emission, and the mass flow branches into another isotopic
chain. These are known as branching points, and establishing their locations is
crucial for accurate modeling of the $\gamma$-process. However, due to the
reaction rate uncertainties, there is an ambiguity in the location of several
branching points, and consequently, in the reaction flow of several mass regions
which may have a significant impact on the predicted p-nuclei abundances.

\begin{figure}[htb]
  \centering
  \includegraphics[width=.6\columnwidth]{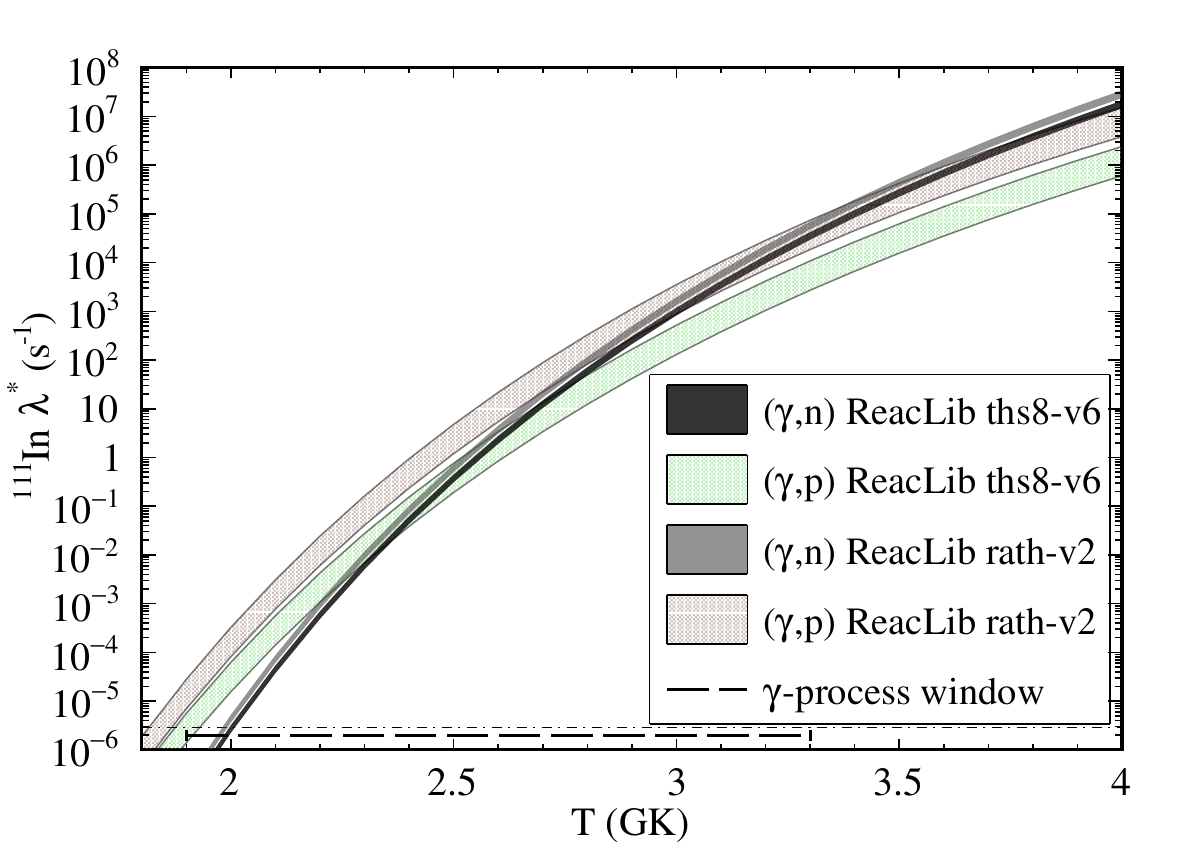}
  \caption[Stellar photodisintegration rates for \nuc{111}{In}]{(Taken from \cite{olivas-gomez2020measurements}) Stellar photodisintegration
    reaction rates for \nuc{111}{In}. The light shaded bands are $(\gamma,p)$
    rates taken from the JINA REACLIB database \cite{cyburt2010jina}. The labels refer
    to the version of NON-SMOKER used. The uncertainty of the reaction rates
    makes it unclear at what temperature $(\gamma,n)$ begins to dominate
    $(\gamma,p)$, which can have a significant impact on $\gamma$-process model
    predictions of p-nuclei abundances.}
  \label{fig:111InREACLIB}  
\end{figure}

In one particular case, a sensitivity study \cite{rauscher2006branchings} has
identified $^{111}$In as a potential $(\gamma,p)/(\gamma,n)$ model-sensitive
branching point within the $\gamma$-process. This is demonstrated in Figure
\ref{fig:111InREACLIB}, which shows the stellar photodisintegration rates for
\nuc{111}{In}, taken from the JINA REACLIB database \cite{cyburt2010jina}. These
$(\gamma,p)$ and $(\gamma,n)$ rates are based on two versions of the NON-SMOKER
code (labeled tsh8-v6 and rath-v2) \cite{rauscher2001tables, cyburt2010jina},
with tsh8-v6 being the more recent version. The $(\gamma,p)$ rates from these
two versions differ by about a factor of five. The inconsistencies between these
two rates, coupled with the uncertainty of the reaction rates, make it unclear
at what temperature $(\gamma,n)$ begins to dominate. If the ths8-v6 version is
correct, it could be between 2.3 GK to 3 GK. On the other hand, rath-v2 predicts
the branching point above 3 GK and possibly outside the $\gamma$-process window. 

Above the branch-point temperature, \nuc{111}{In}$(\gamma,n)$\nuc{110}In begins
to dominate, and the reaction flow would feed into \nuc{108}Cd through the
series of reactions:
\nuc{110}{In}$(\gamma,n)$\nuc{109}{In}$(\gamma,p)$\nuc{108}{Cd} (see Fig.
\ref{fig:pprocesspath}). Below the branch-point temperature however,
\nuc{111}{In}$(\gamma,p)$\nuc{110}{Cd} would dominate, feeding into
\nuc{110}{Cd}. So, if the branch-point temperature is determined to be within
the $\gamma$-process temperature window, the abundance ratio of \nuc{108}Cd to
\nuc{110}{Cd} would be sensitive to temperature, which would be a useful metric
in constraining the seed-distribution and/or astrophysical conditions necessary
for the $\gamma$-process.
Thus, the purpose of this work is to reduce the nuclear uncertainties of
$\gamma$-process models by constraining the
\nuc{111}{In}$(\gamma,n)$\nuc{110}{In} and
\nuc{111}{In}$(\gamma,p)$\nuc{110}{Cd} reaction rates. This constrains the
$^{111}$In $(\gamma,p)$/$(\gamma,n)$-temperature branching point, improving our
understanding of the reaction flow in this mass region.

To achieve this goal, the cross sections for
\nuc{108}{Cd}$(p,\gamma)$\nuc{109}{In}, and
\nuc{110}{Cd}$(p,\gamma)$\nuc{111}{In} were measured between lab energies 3-8
MeV, which covers most of the Gamow window for each reaction. By measuring
$(p,\gamma)$ cross sections of nuclei near \nuc{111}{In}, the measurements can
be used to constrain the Hauser-Feshbach parameters, and consequentially,
constrain the inverse reaction rates of interest. In addition, the
\nuc{102}{Pd}$(p,\gamma$) cross section was also measured throughout a similar
energy range. The inclusion of this reaction, being a lower mass relative to the
other two nuclei, helped limit the bias when constraining the set of
Hauser-Feshbach parameters used in describing similar reactions in the
$A=100-110$ mass region to be discussed later.

\textit{In the present dissertation, I will present only the discussion of the
constrained Hauser-Feshbach parameters, and constrained
$^{111}$In$(\gamma,n)^{110}$In and $^{111}$In$(\gamma,p)^{110}$Cd reaction
rates.}

\section{Bayesian modeling}

Each of the models underlying the Hauser-Feshbach cross sections, (i.e., the
OMP, $\gamma$SF, and NLD), has associated with it an uncertainty which
contributes to the overall uncertainty of the cross section. For
phenomenological models, there are several parameters which are typically fit to
nuclear data. For example, the Kopecky-Uhl generalized Lorentzian $\gamma$SF
(KU-$\gamma$SF) \cite{kopecky1990test}, which is a parameterization of a
Lorentzian representation of the giant dipole resonance (GDR), depends on the
strength, centroids, and widths of the E1 and M1 GDR. The Gilbert-Cameron NLD
model (GC-NLD), which is the combination of a constant-temperature model with a
Fermi-gas model at higher temperatures \cite{gilbert1965composite}, depends on
an energy-dependent level density parameter $a$. The values of these parameters
depend on the nuclear structure of the nuclei participating in the reaction;
when there is no experimental information, they are estimated from systematics
and/or extrapolated. 

Using the $(p,\gamma)$ cross sections measured in this work, statistical
parameter estimation within $\gamma$SF and NLD models were carried out using the
Hauser-Feshbach code TALYS, version 1.9. 

For the NLD, the GC-NLD was used. The internal parameters constrained were the
asymptotic level density parameter $\tilde{a}$, and the level density damping
parameter $\gamma$ of the three nuclei in the proton-entrance, neutron-exit, and
$\gamma$-exit channels of each reaction. For example, in the
\nuc{110}{Cd}$(p,\gamma)$\nuc{111}{In} reaction, \nuc{110}{Cd}, \nuc{110}{In},
and \nuc{111}{In} are considered.

For the $\gamma$SF, E1 transitions were calculated using the KU-$\gamma$SF. The
internal parameters constrained were the centroid, width, and strength of the E1
GDR. The M1 transition were calculated using the Brink-Axel Lorentzian
(BA-$\gamma$SF) \cite{brink1955aspects,axel1962electric}. Two M1 peaks were
considered, and the internal parameters constrained were the centroids,
strengths, and widths of these peaks. Higher-order transitions were left as the
TALYS default, which is discussed in \cite{koning2017talys1}. 

Regarding the OMP, the Koning and Delaroche OMP (KD-OMP)  \cite{koning2003local}
was used for protons and neutrons. For the $\alpha$ OMP --- the TALYS default
--- the alpha potential of Avrigeanu et al. \cite{avrigeanu2014further} was
chosen, which is consistent with the recommendation by
\cite{kelmar2020searching} for the same mass region.  The parameters within
these models were not varied and kept as the TALYS default.

In total, fifteen parameters for each reaction were constrained; these
parameters were found to be the dominant factors affecting the cross-section
predictions. The Hauser-Feshbach model, in this case TALYS, is represented as a
parametric model of the cross sections: $\sigma_{th}(\theta)$.  To constrain the
parameters $\theta$, a Markov Chain Monte Carlo (MCMC) algorithm was used to
sample the posterior probability distribution, which was found by combining
prior knowledge of the parameters with new knowledge given by the experimental
measurements described in this work. This is accomplished with Bayes' theorem:
\begin{equation}
    P(\theta | D) = \frac{L(D | \theta) p(\theta)}{\int L(D | \theta) p(\theta) d\theta},
\end{equation}
where $\theta$ is the set of model parameters ($\tilde{a}$, $\gamma$, etc.) and
$D$ is the set of experimental cross-section measurements (previous measurements
in the literature are not included). $p(\theta)$ is the joint prior probability
distribution of the parameters, which was taken to be uniform to obtain an
unbiased posterior.  $L(D|\theta)$ is the likelihood function, which is defined
to be a multivariate normal distribution, with means equal to the measured cross
sections $\sigma_{exp}$ and a diagonal covariance matrix with elements equal to
the square of the experimental uncertainties $d\sigma^2_{exp}$:
\begin{equation}\label{eq:likelyhood}
    L(D:\sigma, d\sigma|\theta) \propto \exp\left [-\sum_{i\in D} \left ( \frac{\sigma_{exp}-\sigma_{th}(\theta)}{d \sigma_{exp}}\right ) ^2 \right ].
\end{equation}

A Metropolis Hastings algorithm \cite{hastings1970monte} serves as the MCMC
sampler.  For each reaction, 15 independent chains of 1500 steps were computed.
The first 500 steps of each chain were considered ``burn in'', and discarded. In
total, the posterior distribution for each reaction contains 15000 samples. 

\begin{figure}[htb] 
  \centering
  \includegraphics[width=.45\columnwidth]{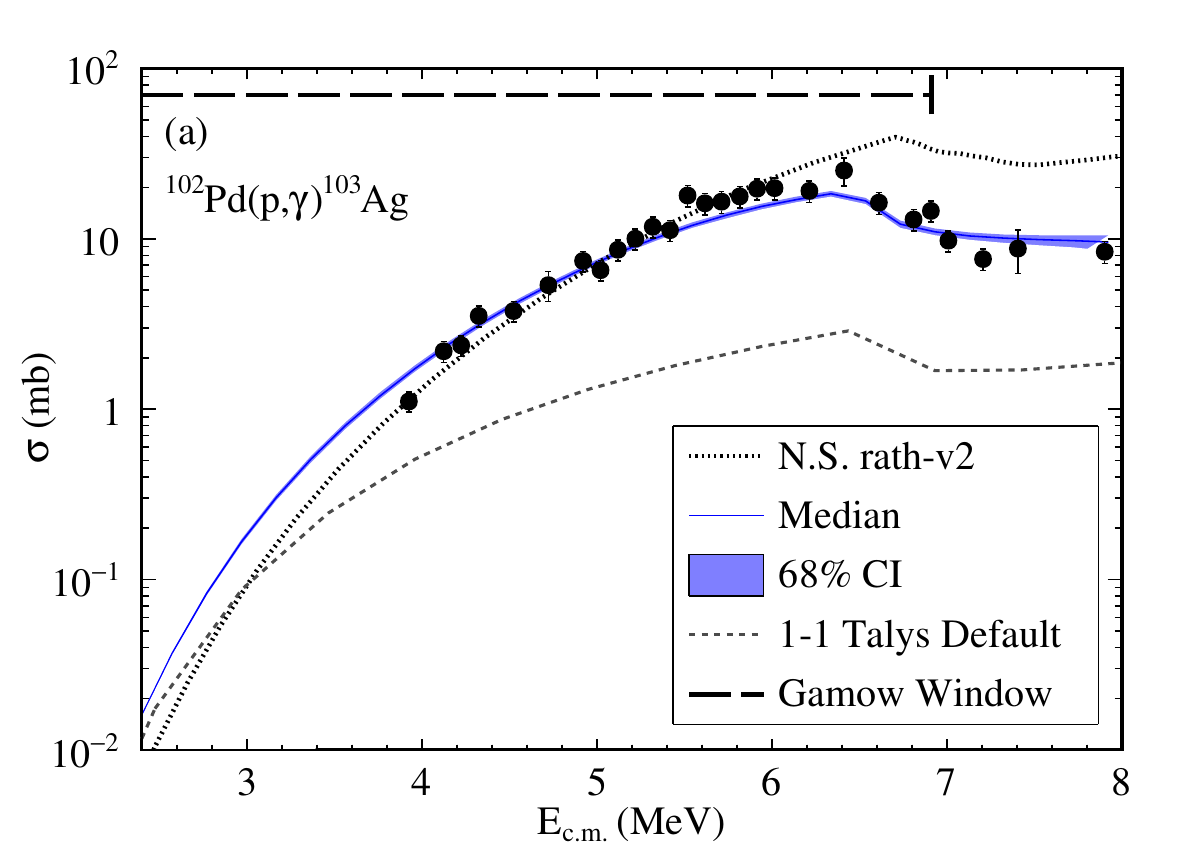}
  \includegraphics[width=.45\columnwidth]{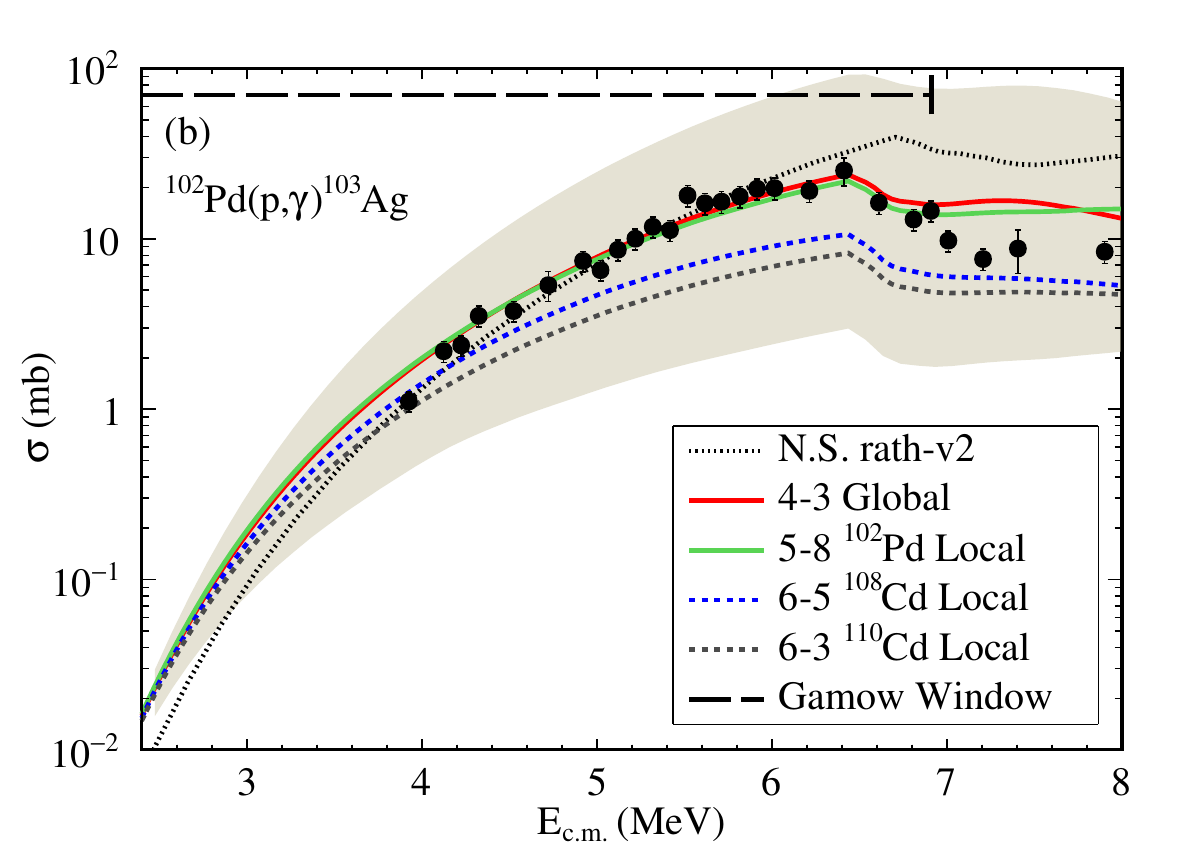}\\
  \label{fig:sub2}
  \includegraphics[width=.45\columnwidth]{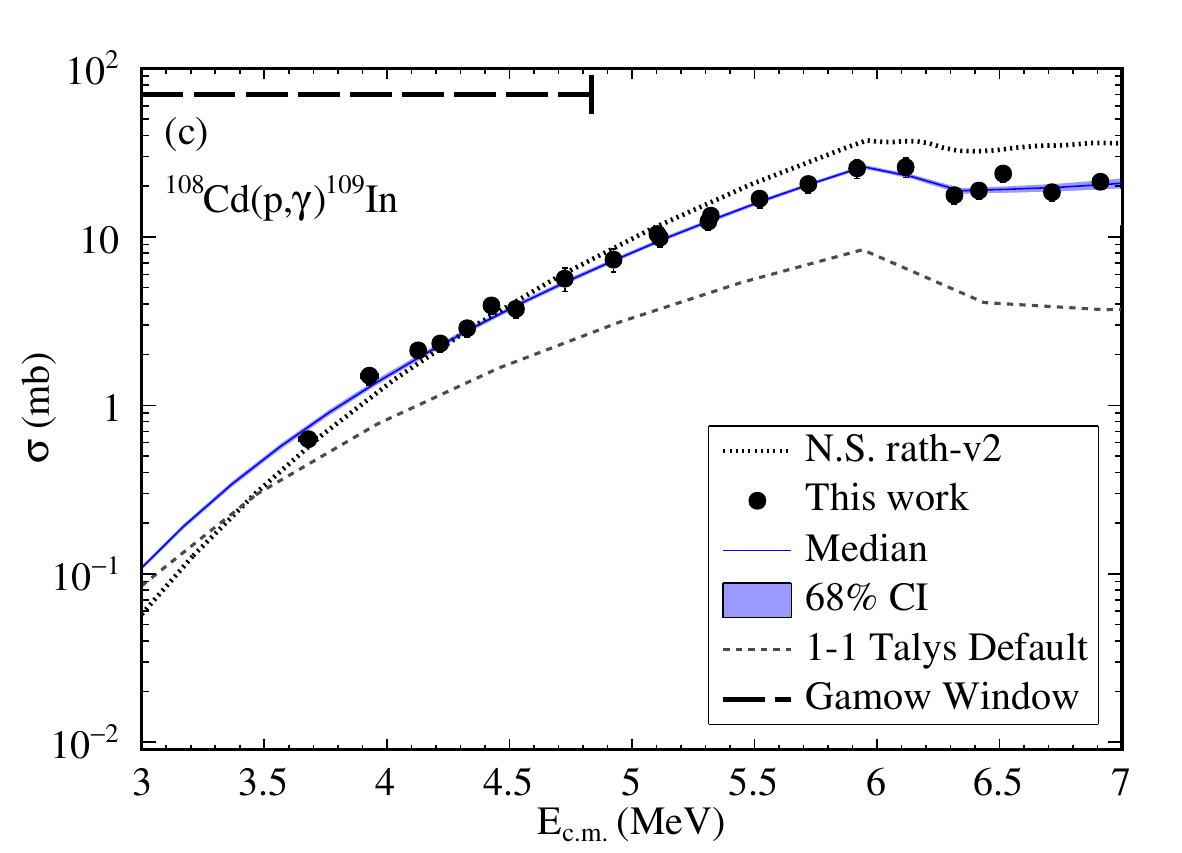}
  \includegraphics[width=.45\columnwidth]{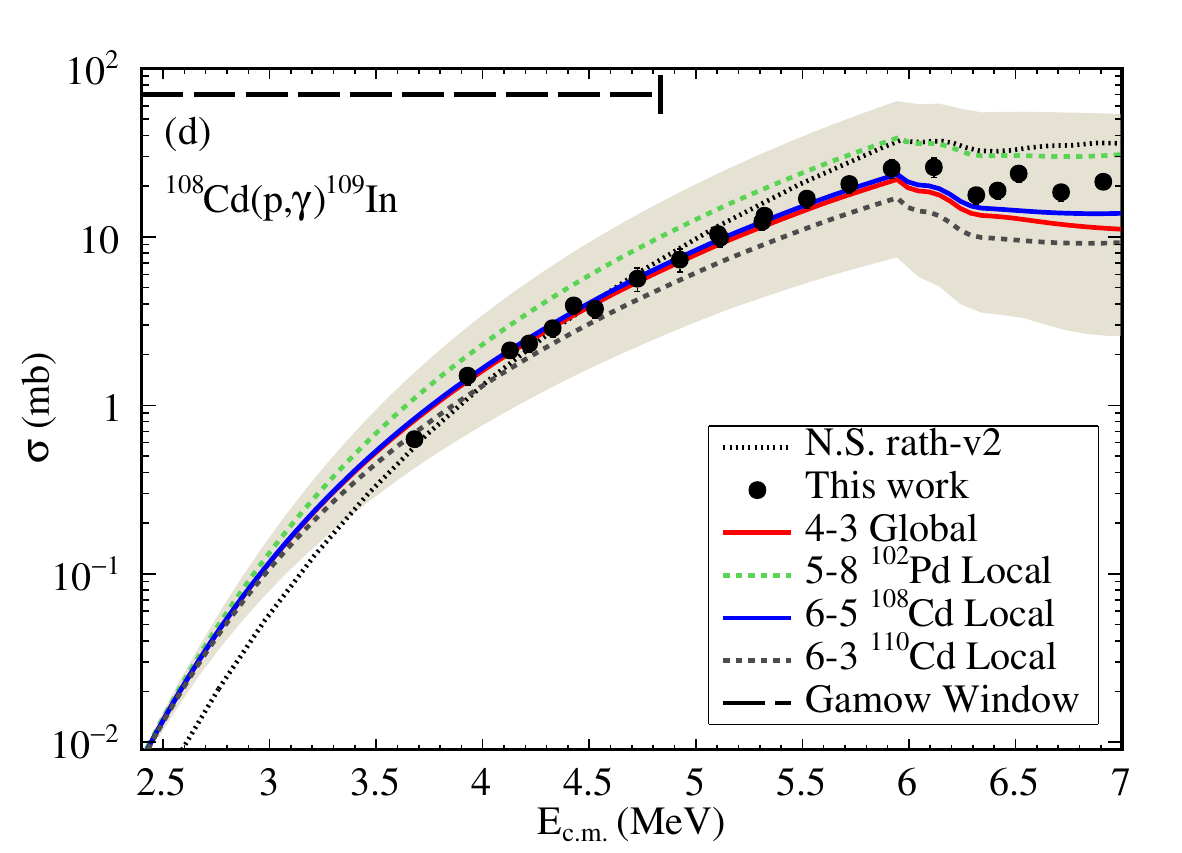}\\
  \includegraphics[width=.45\columnwidth]{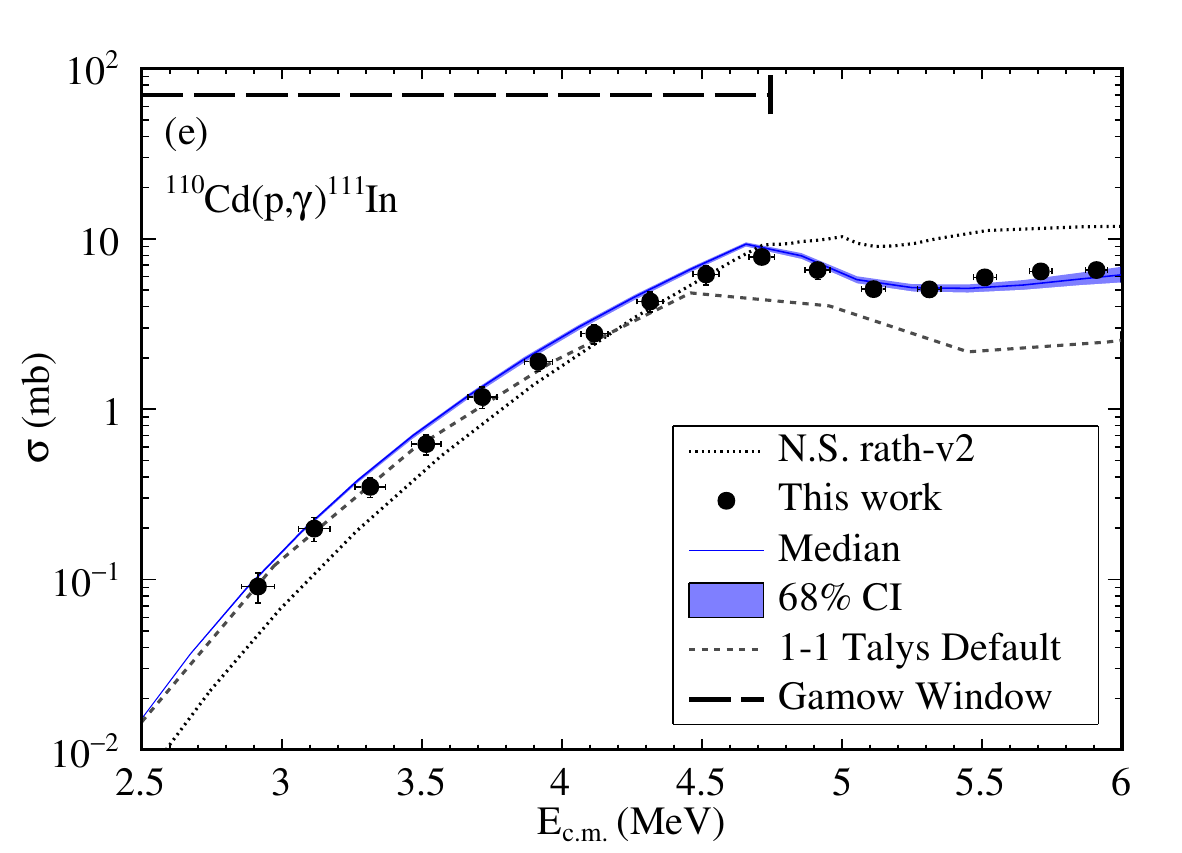}
  \includegraphics[width=.45\columnwidth]{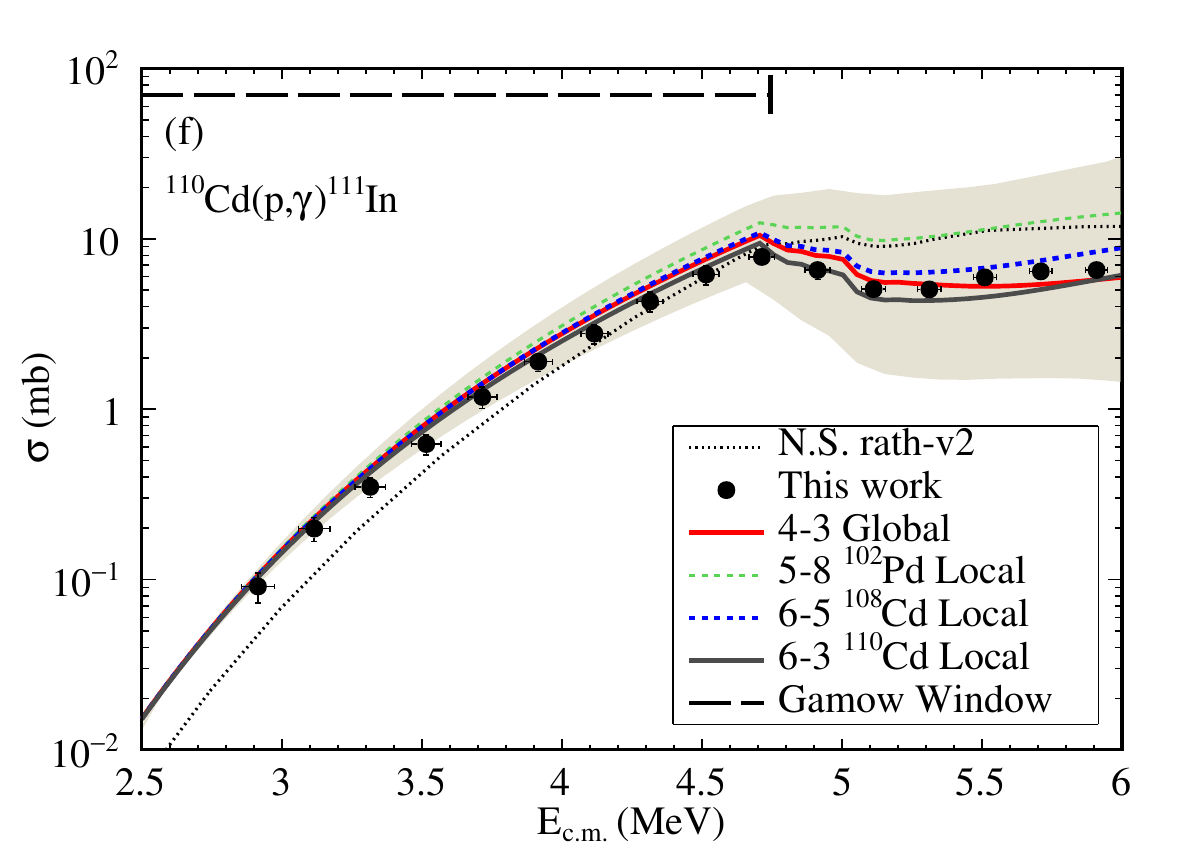}
\caption[Constrained proton-capture cross sections]{(Taken from \cite{olivas-gomez2020measurements}.) Constraining of Hauser-Feshbach
statistical parameters used to predict cross sections. The left panels show the
MCMC-fitted result based off constrained parameters within the KU-$\gamma$SF and
GC-NLD model. The solid blue line is the median prediction while the band
represents a 68\% confidence interval. For the panels on the right hand side,
predictions based off different combinations of microscopic NLD and $\gamma$SF
are shown. The shaded band represents the total range of predictions from all
microscopic model combinations available in TALYS 1.9. The combination that best
fits all three reactions from this work is labeled ``Global'' while the
combination that best fits a single reaction is labeled as ``Local''. The number
notation represents NLD and $\gamma$SF model number consistent with the notation
used in the TALYS 1.9 manual \cite{koning2017talys1}.} \label{fig:theoryfits}
\end{figure}

Once the joint posterior probability distribution $P(\theta | D)$ is obtained, a
distribution of cross-section predictions can be calculated by sampling from
$P(\theta | D)$. The results of this are shown in the left panels of Fig.
\ref{fig:theoryfits}. The band represents a 68\% confidence interval, while
central values are taken as the median. As a comparison, the TALYS 1.9
calculations using the default parameters values for the same NLD and $\gamma$SF
are shown as well. The results are a significant improvement over the TALYS 1.9
default and NON-SMOKER models, as the predictions are in good agreement with the
experimental data throughout the energy range measured. In a similar fashion,
the inverse cross section and reaction rates of interest can also be calculated
by sampling from $P(\theta | D)$.
\begin{figure}[htb] 
\centering
\includegraphics[width=.495\columnwidth]{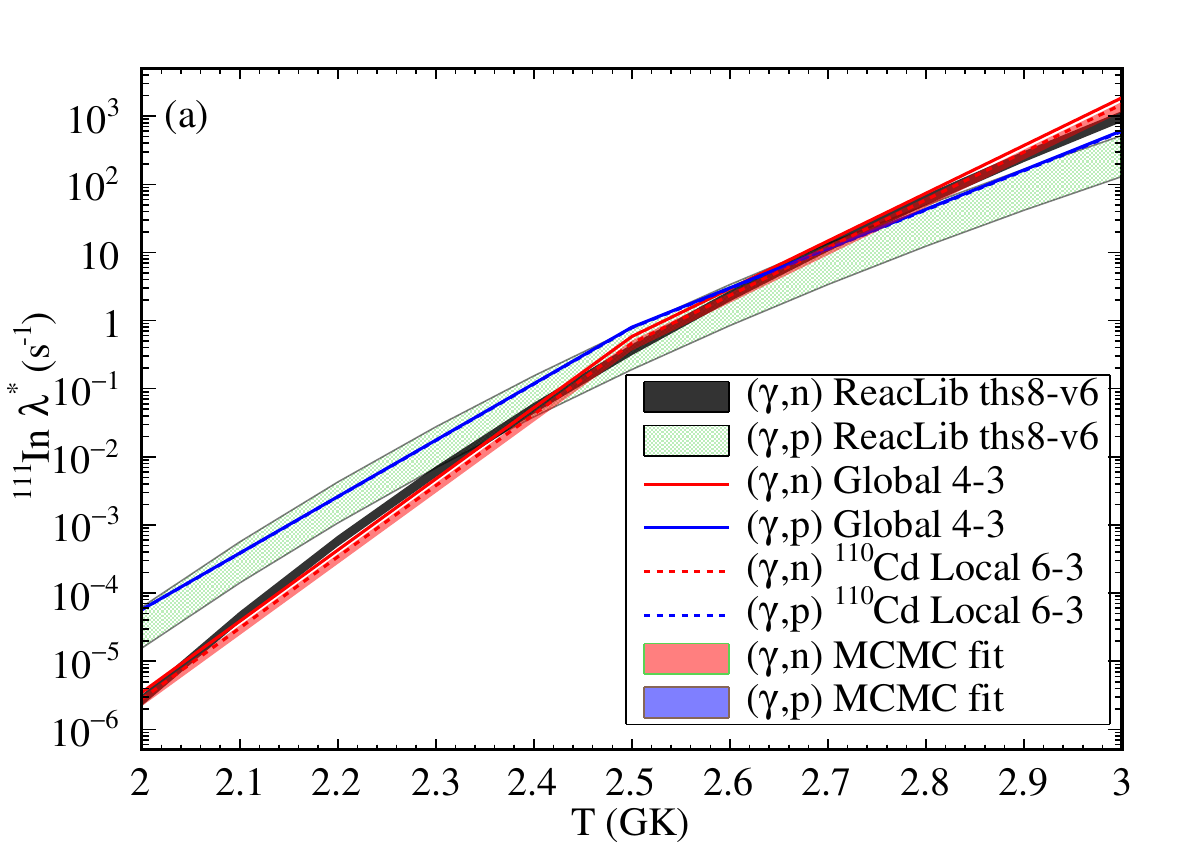}
\includegraphics[width=.495\columnwidth]{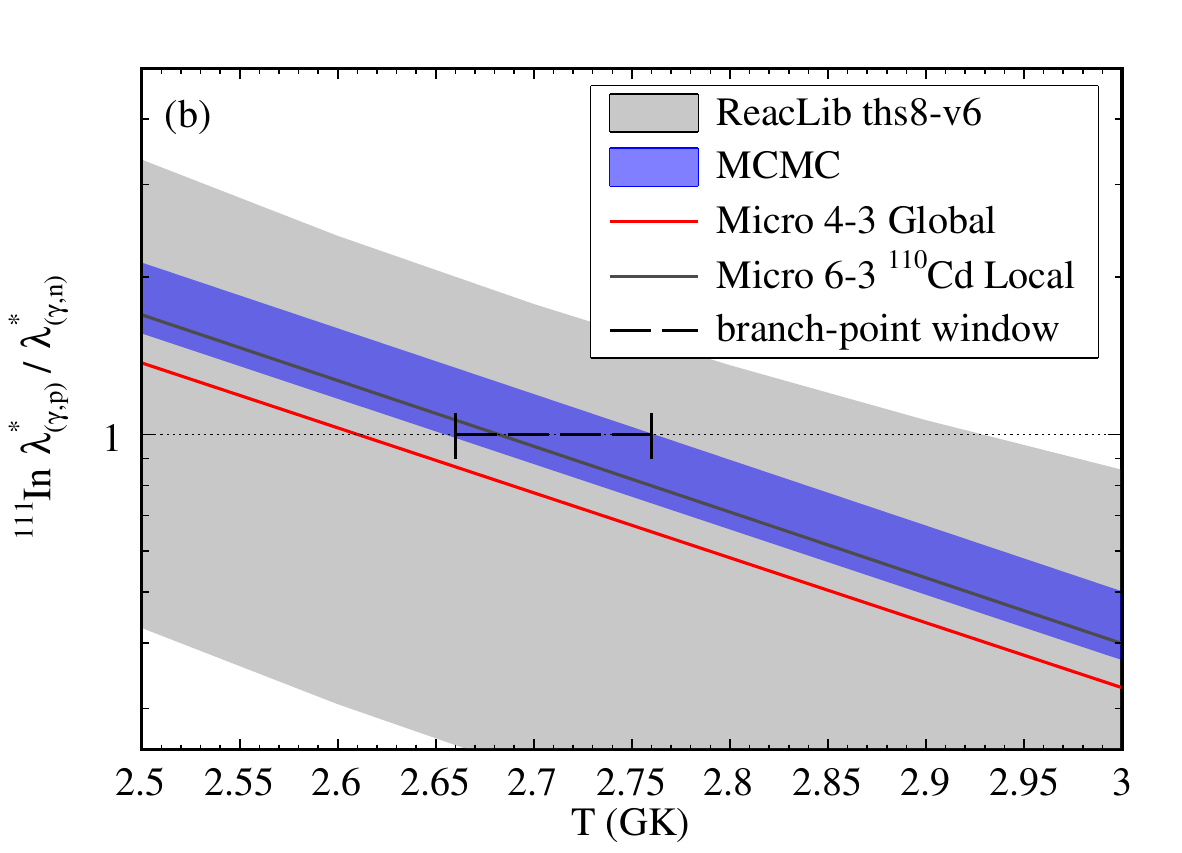}
\caption[Constrained stellar photodisintegration rate ratios]{(Taken from \cite{olivas-gomez2020measurements}.) Figure (a) shows predicted stellar photodissociation decay rates for \nuc{111}{In} based off MCMC fitted and microscopic $\gamma$SF and NLD models. The previous rates based off of ReacLib-V6 is plotted for comparison. Figure (b) plots the ratio of the $(\gamma,p)$/$(\gamma,n)$ stellar decay rates. Band thickness of the MCMC fitted (KU-$\gamma$SF and GC-NLD) reflects a 68\% confidence interval band.}
\label{fig:111InRate}
\end{figure}

\section{Pre-Bayesian modeling}

In the previous section, the internal parameters within phenomenological models
were constrained, resulting in predictions that agree well with experiment
within uncertainties. However, as previously mentioned, the uncertainties of the
internal parameters grow with extrapolation from experimental data. In addition
to determining the best constrained reaction rates, it is also beneficial to
develop a model for the mass region that can be used for nearby nuclei where
there is still little to no experimental data. For this, we turn to microscopic
$\gamma$SF and NLD models.

Microscopic models tend to be less accurate, but are more robust, capable of
describing a small mass region with less need for experimental data for
re-calibration of their internal parameters. However, there are many microscopic
$\gamma$SF and NLD available within TALYS, and it is unclear which combination
best describes the region of interest; random combinations of these models vary
the cross-section predictions by over a factor of ten.

Thus, every combination possible for microscopic $\gamma$SF and NLD models
available within TALYS 1.9 was tested. Within TALYS 1.9, there are three
microscopic NLDs and six microscopic $\gamma$SFs for a total of 18 combinations;
each model is listed in Table \ref{tab:models}. For the OMP, the KD-OMP and the
semi-microscropic Jeukenne-Lejeune-Mahaux OMP (JMP-OMP)
\cite{jeukenne1977opticalmodel} were tested for protons and neutrons. Like the
previous method, the $\alpha$ OMP remained as the TALYS default.

\begin{table}[htb]
\caption[GSF and LD models in TALYS]{Microscopic NLD and $\gamma$SF available within TALYS 1.9. The numbering notation is consistent with the TALYS 1.9. manual \cite{koning2017talys1}. The microscopic $\gamma$SFs calculate the dominant E1 transitions; M1 and all other higher order transitions are calculated using the BA-$\gamma$SF.}
\begin{tabular}{cl}
\noalign{\smallskip}\hline\hline\noalign{\smallskip}
\multicolumn{2}{c}{NLD} \\
\noalign{\smallskip}\hline\noalign{\smallskip}
ldmodel 4: & Skyrme force from Goriely’s tables \cite{goriely2001hartree}\\
ldmodel 5: & Skyrme force from Hilaire’s combinatorial tables \cite{goriely2008improved} \\
ldmodel 6: & Temperature dependent HFB, Gogny force from Hilaire’s
combinatorial tables \cite{hilaire2012temperature} \\
\noalign{\smallskip}\hline\noalign{\smallskip}\multicolumn{2}{c}{$\gamma$SF} \\ \noalign{\smallskip}
strength 3: &  Hartree-Fock BCS tables \cite{capote2009ripl} \\
strength 4: &  Hartree-Fock-Bolgubyubov (HFB) tables \cite{capote2009ripl} \\
strength 5: & Goriely's hybrid tables \cite{goriely1998radiative} \\
strength 6: & Goriely's temperature dependent HFB \cite{hilaire2012temperature} \\
strength 7: & temperature dependent relativistic mean field \cite{arteaga2008relativistic} \\
strength 8: & Gogny D1M HFB and quasiparticle random phase approximation \cite{martini2014improved} \\
\noalign{\smallskip}\hline\hline
\end{tabular}
\label{tab:models} \end{table}

The total number of combinations tested was then 36. From each combination,
theoretical cross sections for each energy measured in this work were calculated
and compared to the experimental values. Unlike the Bayesean modeling method
described in the previous section, the default parameters of the microscopic
models were not changed. In order to determine the best combination, the
chi-square value $\chi^{2}$ for each model was computed, which is equal to the
argument in the exponent of Eq. (\ref{eq:likelyhood}), taking $\sigma_{th}$ as
the model prediction, and $\sigma_{exp}$ as the experimental cross section for a
given energy.
\begin{figure}[htb]
  \centering
  \includegraphics[width=.495\columnwidth]{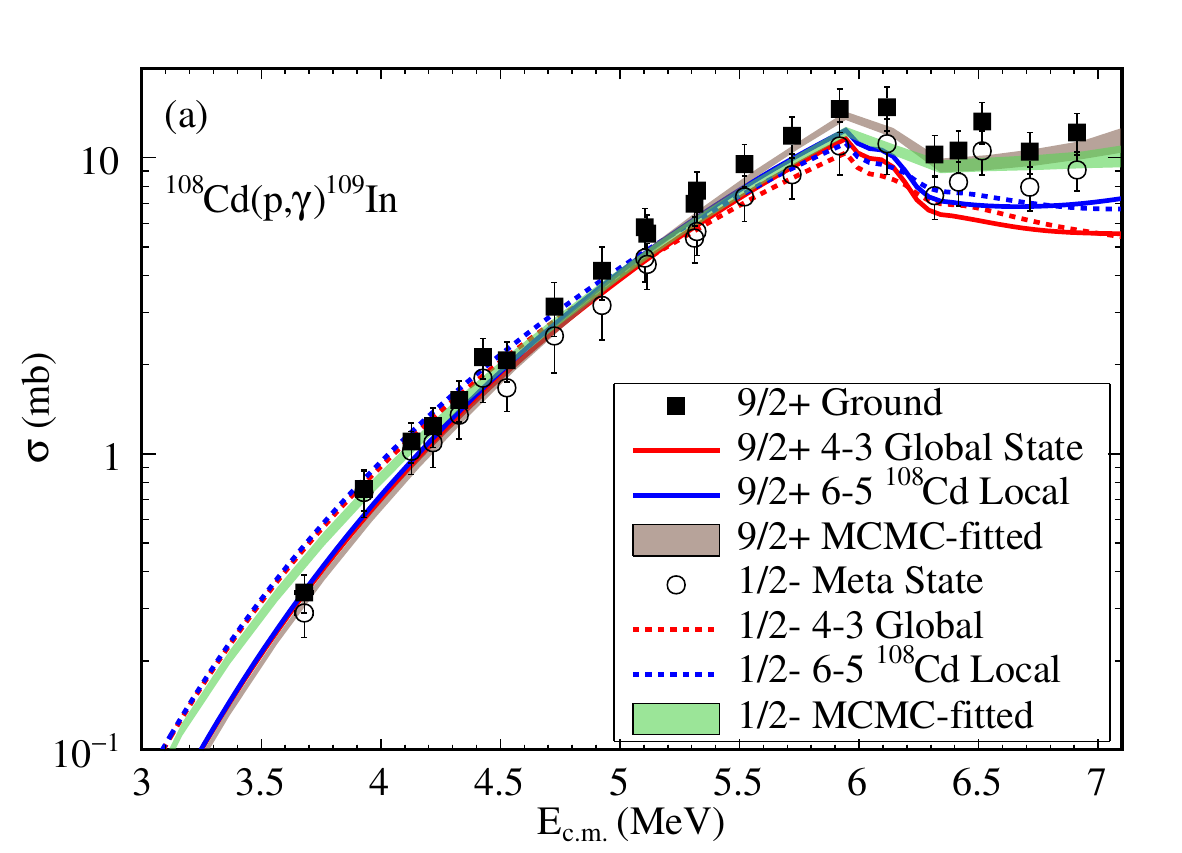}
  \includegraphics[width=.495\columnwidth]{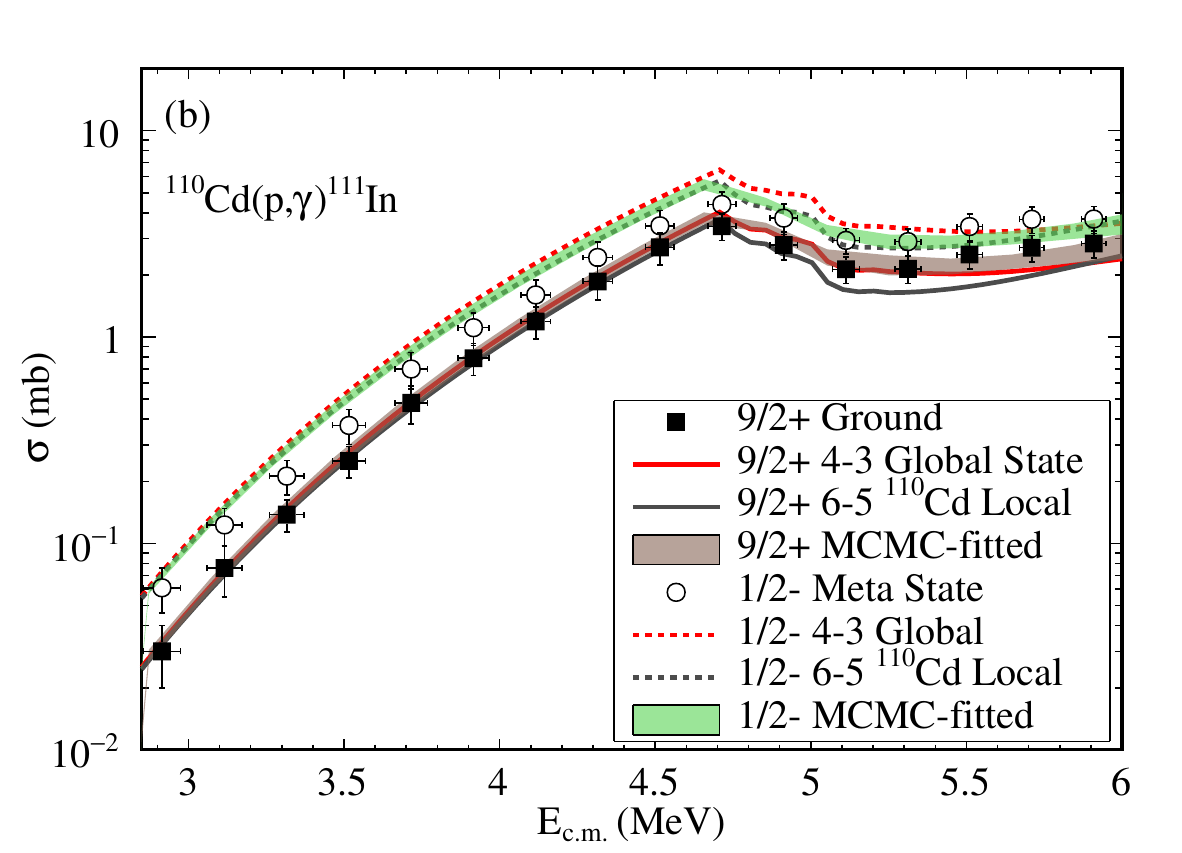}
\caption[Comparison of proton capture cross sections]{(Taken from \cite{olivas-gomez2020measurements}.) Comparison of the MCMC-fitted GC-NLD and KU-$\gamma$SF model, and microscopic models to the experimentally measured partial cross sections of \nuc{108}{Cd} (a) and \nuc{110}{Cd} (b).}
  \label{fig:CdPartialXs}
\end{figure}

The model combination with the smallest $\chi^{2}$ for each individual reaction
is labeled as ``Local'' and is plotted as a solid line on the right-hand panels
of Fig. \ref{fig:theoryfits} for that reaction. The other reactions are plotted
as a dashed line for comparison. From the 36 model combinations, the KD-OMP had
a lower $\chi^{2}$ compared to its JMP-OMP counterpart. From the 18 combinations
that used the KD-OMP, model 4-3 was found to have the smallest $\chi^{2}$ across
all three reactions. The two numbers correspond to the NLD-$\gamma$SF used. This
model combination is labeled as ``Global'', and is shown as a solid red line in
all three plots.

The microscopic and phenomenological models discussed in this section were also
compared to the experimental partial cross sections (capture to the ground state
and meta-stable state) for \nuc{108}{Cd} and \nuc{110}{Cd}, which is shown in
Fig. \ref{fig:CdPartialXs}. The models are in good agreement with the
measurements within the uncertainties.

\section{Photodisintegration reaction rates}

Calculation of the photodisintegration decay rates requires integration of the
cross section folded over the photon number density with respect to the incident
$\gamma$-ray energy: 
\begin{equation}
    \lambda_{(\gamma,\beta)}(T) = \frac{1}{\pi^{2}c^{2}\hbar^{3}} \int_{0}^{\infty}\frac{E_{\gamma}^{2}}{e^{E_{\gamma}/kT}-1}\,\sigma_{(\gamma,\beta)}(E_{\gamma})\,dE_{\gamma},
\end{equation}
where $E_{\gamma}$ is the energy of the incident $\gamma$ ray and
$\sigma_{(\gamma,\beta)}$ is the cross section for the photodisintegration
reaction to exit channel $\beta$. However, in stellar interiors, nuclei exist
not only in their ground states but also in excited states in thermal
equilibrium. Therefore, a calculation of the stellar photodisintegration decay
rate, which accounts for thermally accessible excited states, is needed. The
stellar photodisintegration rate is given by:
\begin{equation} 
    \lambda^{*}_{(\gamma,\beta)}(T) = \frac{\sum_{\mu}\lambda^{\mu}_{(\gamma,\beta)}(T)e^{-E^{\mu}_{x}/kT}}{\sum_{\mu}(2J^{\mu}+1)e^{-E^{\mu}_{x}/kT}}
\end{equation}
where $\lambda^{\mu}_{(\gamma,\beta)}$ is the photodisintegration rate of a nuclei in state $\mu$ with excitation energy $E^{\mu}_{x}$ and spin $J$. 

Using TALYS 1.9 the stellar $(\gamma,p)$ and $(\gamma,n)$ decay rates for the
inverse reactions measured in this work were calculated for temperatures between
0.001 - 10 GK. The rates are calculated based off the MCMC-fitted model, where
each calculation was done using parameters sampled from the posterior
distribution. Stellar decay rates below 1 GK in general were below TALYS'
precision, and therefore have been omitted from the table. The \nuc{111}{In}
stellar photodissociation decay rates based off the MCMC fitted model, along
with the global and local \nuc{110}{Cd} microscopic model are plotted in Fig.
\ref{fig:111InRate}. These rates are in good agreement, within uncertainties,
with the predictions from the REACLIB tsh8-v6.

Despite two different approaches used to constrain the Hauser-Feshbach theory,
the stellar $(\gamma,p)$ rates are in good agreement with one another. There is
however, some slight variation between model predictions of the stellar
$(\gamma,n)$ rates. This is to be expected, since the reactions were constrained
based off $(\gamma,p)$ cross-section measurements. Furthermore, the MCMC-fitted
approach alters the level density of the neutron exit channel.

In the bottom panel of Fig. \ref{fig:111InRate}, the ratios of the stellar
$(\gamma,p)$ to $(\gamma,n)$ decay rates are shown. The ratio of rates from the
REACLIB ths8-v6 has an uncertainty estimated at about a factor of three, which
is shown as a gray band. Within this uncertainty band, the MCMC-fitted
KU-$\gamma$SF, GC-NLD model constrains the branch-point temperature to $2.71 \pm
0.05$ GK. While the line thickness of the microscopic-model rate ratios are
aesthetic for easier distinguishing, the band of the MCMC-fitted model
represents a 68\% percentile of the posterior distribution. The \nuc{110}{Cd}
Micro model is in good agreement while the  Global model predicts the
branch-point temperature at around 2.6 GK. This discrepancy is somewhat expected
as in general the Global model will be less accurate, but serve as a better
estimation for other reaction rates in the $A=100-110$ mass region.

Based on our results, the branch-point temperature is indeed within the
$\gamma$-process temperature window, and the abundance ratio of \nuc{108}{Cd} to
\nuc{110}{Cd} will be temperature sensitive. In addition, it can be seen that
the global-microscopic model gives similar predictions to the MCMC-fitted model,
helping to validate it as a model useful in investigating other reaction rates
in the same mass region.

\section{Conclusion}

In an effort to better model the $\gamma$-process, and potentially mitigate
discrepancies of the predicted p-nuclei abundances, the
$^{111}$In$(\gamma,p)^{110}$Cd and $^{111}$In$(\gamma,n)^{110}$In reaction rates
were constrained, constraining the temperature of the
\nuc{111}{In}$(\gamma,p)$,$(\gamma,n)$ branching point. This was achieved by
measuring the cross sections for $^{102}$Pd$(p,\gamma)^{103}$Ag,
$^{108}$Cd$(p,\gamma)^{109}$In, and $^{110}$Cd$(p,\gamma)^{111}$In, and then
using the measurements to constrain $\gamma$SF and NLD models used in
Hauser-Feshbach theory within TALYS 1.9. In constraining these models we have
adopted two different approaches: in one approach parameters within
phenomenological models such as the KU-$\gamma$SF and GC-NLD were constrained
through a MCMC sampling algorithm; another approach investigated various
combinations of microscopic $\gamma$SF and NLD, identifying the combination
which best describes the experimental measurements. We recommend using the
global-microscopic combination for
estimating cross sections/reaction rates for proton and neutron reactions in the
$A=100-110$ mass region where there are no experimental measurements. Both
methods give similar predictions for the \nuc{111}{In}$(\gamma,p)$\nuc{110}{Cd}
and \nuc{111}{In}$(\gamma,n)$\nuc{110}{In} reaction rates.

In conclusion, with a few stable-target experiments, the
$^{111}$In$(\gamma,p)/(\gamma,n)$ branch-point temperature, for which previously
only the lower limit of 2.3 GK was established, has been constrained to $2.71
\pm 0.05$ GK; this is a reduction of over a factor of 30. However, the
uncertainties presented are only systematic, as there may be additional
uncertainties inherit to the TALYS code which are difficult to quantify. Based
on our results, above the branching-point temperature \nuc{108}{Cd} will be fed
through \nuc{109}{In}, while below \nuc{110}{Cd} will be fed through
\nuc{111}{In}. This may have an impact on the predicted abundances of these
isotopes, as well on the lighter p-nuclei, warranting further investigation.
Furthermore, future cross-section measurements to constrain other
model-dependant $\gamma$-process branching points are desirable, as constraining
the nuclear input will likely continue to provide further insight and
constraints into the astrophysical conditions necessary to produce the p-nuclei.


\part{BETA-DELAYED NEUTRON EMISSION}\label{part3}

\chapter{Introduction}\label{ch:betaintro}

\textit{Parts of the discussion in this chapter have already been published in a
conference proceeding~\cite{gorton2023problem} which I authored for the
15$^{th}$ International Conference on Nuclear Data for Science and Technology
(ND2022).}

In this chapter I will review the dissertation proposal, laying out the main
problem I am addressing in this final part of the dissertation.

Reaction measurements on fission products are being planned at both Argonne
National Lab and at the Facility for Rare Isotope Beams. These indirect
experiments produce specific short-lived nuclei via beta decay, and the
subsequent neutron and gamma emission are studied. Some initial experiments
found a surprising overabundance of gamma emission, which theory has yet to
explain \cite{tain2015enhanced, valencia2017total}. To remedy this, we are
developing an integrated nuclear data workflow that connects advanced nuclear
shell model codes for describing the beta decay with a contemporary nuclear
reaction model code.

\begin{figure}[ht]
    \centering
    \includegraphics[width=.75\columnwidth]{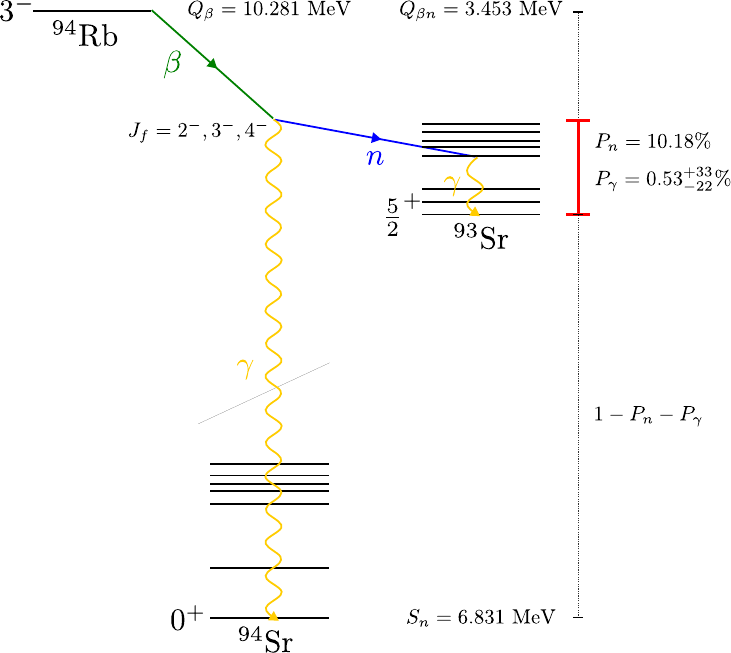}
    \caption[Beta delayed neutron emission of $^{94}$Rb]{Schematic depiction of beta-delayed neutron emission for the case
      of $^{94}$Rb. The distribution of states populated by beta decay can be
      predicted with a microscopic structure model like quasiparticle random-phase
      approximation or shell model. The decay of the neutron and gamma emitting
      nucleus ($^{94}$Sr) is historically described by a statistical model, assuming
      compound nuclear decay. }
    \label{fig:bdne}
\end{figure}

Beta decay is the  mechanism for element transmutation towards stability, and
plays an important role in competition with neutron-capture in the formation of
heavy elements: Understanding this is one of the central tasks of the nuclear
theory community and the new Facility for Rare Isotope Beams (FRIB)
\cite{arcones2017white,schatz2022horizons}. A less common, yet important
\cite{mumpower2016impact} process is the emission of one or more neutrons
immediately following beta decay in a process called beta-delayed neutron
emission (BDNE), depicted in Figure \ref{fig:bdne}.  

\section{The discrepancy: the statistical model versus the measurement}

Theoretical description of BDNE has been an ongoing challenge since the late
1970's \cite{franz1974delayedneutron, prussin1979does, hoff1981population}.
The idea of \textit{selectivity} \cite{franz1974delayedneutron} of states
populated by beta decay, leading to non-statistical neutron emission, was
proposed to explain peak-features seen in delayed neutron spectra. These effects
were almost explained away by the \textit{Pandemonium effect}
\cite{hardy1977essential}, which indicated that such peaks were artifacts due to
detector limitations. Others showed that in some cases, (a) statistical models
of BDNE could reproduce the peaks if excited states in the residual nucleus were
included \cite{prussin1979does}, and (b) that states populated in beta decay
could be strongly connected to excited states in the final nucleus
\cite{shihab-eldin1977nonstatistical}, supporting selectivity. At the close of
the decade, the nuances were better understood, including the importance
beta-decay strength function shape and nuclear level densities
\cite{hoff1981population,raman1983overlapping}.

With the development of total absorption gamma-ray spectroscopy (TAGS)
\cite{algora1999gt,hu1999decay} and its application to the study of BDNE
\cite{tain2015enhanced,valencia2017total, guadilla2019total}, the Pandemonium
effect can be avoided. Even so, the statistical description in some cases
significantly under-predicts the intensity of emitted photons from TAGS
experiments, e.g. in \cite{valencia2017total}. Thus, BDNE remains an important
and unresolved modeling challenge.  There are three hypotheses which may explain
this.

\section{The three hypotheses}

I propose three hypotheses which may explain the discrepancy between the
statistical reaction model and the observed emission of beta-delayed gammas and
neutrons. These will be reffered back to throughout the rest of the
dissertation.

\textit{Hyp. 1: Gamma-ray strength function is stronger than assumed.} This
is the simplest explanation: if the photon-strength function is enhanced, the
nucleus formed by beta decay will de-excite below the neutron separation energy
before delayed neutrons are emitted. If this is the explanation, then many
neutron capture rates will also have to be re-evaluated, especially for
astrophysical interests.

\textit{Hyp. 2: Forbidden beta decay is stronger than assumed, blocking high-$l$
neutron emission.} If forbidden transitions play a significant role in these
neutron-rich cases, then higher angular momentum states populated by beta decay
would block this emission of neutrons to available states in the neighboring
nucleus.

\textit{Hyp. 3: Beta decay does not lead to a compound nucleus.} Essentially,
selectivity. This explanation requires the greatest change in our description of
beta-delayed neutron emission. It would also have significant implications for
the use of beta-decay as a means of indirect cross section measurements such as
the beta-Oslo method \cite{spyrou2014novel}.

In the following chapters, I will address each of these.

\section{Shell model approach}

Some BDNE studies have made progress combining quasiparticle random-phase
approximation (QRPA)-type descriptions of beta decay with HF calculations to
reasonable effect \cite{kawano2008calculation,hall2021vdelayed}. We are also
aware of recent efforts with the shell model \cite{grzywacz2022evidence}.  We
want to continue along these lines to incorporate modern shell model methods
into HF codes in a self-consistent way, including level densities and gamma-ray
strength functions derived from the shell model.

Shell model calculations, treating nuclei at the nucleon-degree-of-freedom,
offer the largest model spaces to capture the physics of complex nuclei. Energy
levels, binding energies, nuclear level densities, gamma-ray strength functions,
and beta-decay strength functions can all be computed from the same wave
functions generated from phenomenological interactions.  Even after restricting
configurations to a finite valence space, nuclei of interest to BDNE generate
basis dimensions several orders of magnitude larger than current computational
limits, $O(10^{10})$.

To make these models tractable without discarding important orbitals, we apply
an importance truncation in the many-body configuration space.  We assign
configuration importance, in explicit proton-neutron formalism based, based on
the eigenvalues of the "separable" proton and neutron parts of the Hamiltonian.
This approach is motivated by the empirical fact that eigenstates of the nuclear
Hamiltonian $\h H = \h H^{(p)} + \h H^{(n)} + \h H^{(pn)}$ are well approximated
by simple products of eigenstates of the proton-only and neutron-only
interactions, $\h H^{(p)}$ and $\h H^{(n)}$ \cite{papenbrock2003factorization,
papenbrock2004solution}, with fidelity increasing exponentially with the number
of extremal states taken in combination.

Our code, PANASh (proton and neutron approximate shell-model, unpublished),
implements this importance truncation scheme (see Chapter~\ref{ch:panash}).
Basis states are constructed by coupling together eigenstates of $\h H^{(p)}$
and $\h H^{(n)}$, up to fixed total angular momentum and parity. The basis is
then truncated by using only some fraction of all states, taking the lowest
excitations from each subspace.  PANASh has been designed and simplified for our
purpose, and is ready for extensive application.


\chapter{Theory of Beta Decay}\label{ch:betatheory}

This chapter covers the theory necessary for calculating shell model inputs for
modeling the of beta-delayed neutron emission. Nuclear level densities,
gamma-ray strength functions, and leading order beta decay strength functions
are all discussed in previous chapters. What remains is the calculation of
beta-decay transitions. A good introductory text is chapter 7 of
Suhonen~\cite{suhonen2007nucleons}. A complete treatment of the subject,
however, is beyond the scope of most textbooks. This is especially true for
higher-order beta decay transitions and proper treatment of the interaction of
the electron and nuclear wave functions. For the complete treatment, \BB is the
definitive reference.

\section{Beta decay transition probabilities}

Beta decay is a weak-nuclear process wherein a neutron decays into a proton
($\beta^-$ decay), which for a nucleus with $Z$ protons and $N$ neutrons is:
\begin{equation}
    (Z, N) \overset{\beta^-}{\to} (Z+1,N-1) + \mathrm{e}^- + 
    \bar{\nu}_\mathrm{e}.
\end{equation}
Alternatively, a proton may decay into a neutron ($\beta^+$ decay),
\begin{equation}
    (Z, N) \overset{\beta^+}{\to} (Z-1,N+1) + \mathrm{e}^+ +
    \nu_\mathrm{e}
\end{equation}
(There is also electron capture (EC).) 

Beta decay transitions emitting leptons with a total $L=0$ are called
\textit{allowed transitions}, otherwise they are called \textit{forbidden}.
Allowed transitions are further categorized into:
\begin{itemize}
    \item \textit{Fermi} (F) transitions if the emitted electron (positron) and
        anti-neutrino (neutrino) couple to total spin $S=0$ (thus the nucleus
        changes total angular momentum $\Delta J = 0$), and 
    \item \textit{Gamow-Teller} (GT) if the emitted particles couple to $S=1$ (thus the
        nucleus changes $\Delta J = 0, 1$).
\end{itemize}

To do beta decay calculations as part of nuclear reaction theory, the quantity
we need is the transition rate, or half-life, of nuclear states. In the usual
way:
\begin{equation}
t_{1/2} = \frac{\ln 2}{T_{fi}},
\end{equation}
where $T$ is the transition probability. For reporting beta decay rates in
literature, the log$ft$ values are typically presented:
\begin{equation}
f_0t_{1/2} = \frac{\kappa}{B_F + B_{GT}},
\end{equation}
where $f_0$ is the energy-independent phase-space integral and $B_F$ and
$B_{GT}$ are the reduced transition probabilities:
\begin{align}
B_F &= \frac{g_v^2}{2J_i+1}|M_F|^2,\\
B_{GT} &= \frac{g_A^2}{2J_i+1}|M_{GT}|^2.
\end{align}
$\kappa$ is a collection of constants:
\begin{equation}
    \kappa = \frac{2\pi^3\hbar^7 \ln(2)}{m_e^5c^4G_F^2} \approx 6289 \text{ s}.
\end{equation}

From \cite{suhonen2007nucleons}, here is the Fermi beta decay matrix element:
\begin{equation}\label{eq:mf}
M_F = \delta_{J_fJ_i} \sum_{ab}M_F(ab) \bra{\Psi^f}|[\pi_a^\dagger
\tilde{\nu_b}]_{\Delta J=0}|\ket{\Psi^i},
\end{equation}
with 
\begin{equation}
    M_F(ab) = \bra{a}|\bm 1 \bm \tau^\pm|\ket{b} = \delta_{ab}\hat{j}_a. 
\end{equation}
The indices $a$ and $b$ label the single-particle orbitals from which the
many-body states $\ket{\Psi}$ are constructed. $\pi^\dagger_a$ is a proton
single-particle state creation operator. $\tilde{\nu}_b$ is the time-reversed
destruction operator for neutron single-particle states. Recall that:
\begin{equation}
\tilde{c}_{j,-m} = (-1)^{j-m}c_{j,m}.
\end{equation}
The Fermi operator changes only the isospin of the wave function - all other
quantum numbers are unchanged; the delta function $\delta_{ab}$ enforces this
sending a neutron in orbit $b$ to the same proton orbit $a=b$.

The Gamow-Teller (GT) (allowed) beta decay matrix element is:
\begin{equation}\label{eq:mgt}
M_{GT} = \bra{\Psi^f}|\boldsymbol{\sigma}\bm \tau^\pm|\ket{\Psi^i} = \sum_{ab}M_{GT}(ab)\bra{\Psi^f}|[\pi_a^\dagger
 \tilde{\nu_b}]_{\Delta J=1}|\ket{\Psi^i},
\end{equation}
where in the second equality the $\bm\tau^-$ operator is selected for $\beta^-$
transitions.  Here,
\begin{equation}
M_{GT}(ab) = \frac{1}{\sqrt{3}}\bra{a}|\boldsymbol{\sigma}\bm \tau^-|\ket{b} =
\sqrt{2}\delta_{n_a,n_b}\delta_{l_a,l_b}\hat{j}_a\hat{j}_b(-1)^{l_a+j_a+\frac{3}{2}}
\begin{Bmatrix}
\frac{1}{2} & \frac{1}{2} & 1 \\
j_a & j_a & l_a
\end{Bmatrix}.
\end{equation}
The Gamow-Teller operator acts on the isospin and the intrinsic spin of the
nucleons, while the principle quantum number $n$ and orbital angular momentum
$l$ remain unchanged.

\section{Beta decay matrix elements with PANASh}

Next we need expressions for the beta decay B-values using PANASh. To compute
equations the transition matrix elements for Fermi and Gamow-Teller
transitions~\eqref{eq:mf} and~\eqref{eq:mgt} (and all other types of
transitions), PANASh will need to supply one-body charge-changing transition
matrix elements. These are a simple generalization of one-body transition matrix
elements and were defined in section~\ref{sec:ccme} for the PANASh basis:
\begin{equation}
\begin{split}
\langle \Psi^f||[\h \pi^\dagger_a \otimes \tilde{\nu}_b]_K||\Psi^i\rangle = 
(-1)^{j_{n_f}-j_b-j_{n_i}}[J_f][K][J_i]
    \sum_{p_fn_fp_in_i}
    \psi^f_{p_fn_f}\psi^i_{p_in_i}\\
    \times
    [j_{p_f}][j_{n_i}]
    \begin{Bmatrix}
      j_{p_f} & j_{p_i} & j_a \\
      j_{n_f} & j_{n_i} & j_b \\
      J_f     & J_i     & K
    \end{Bmatrix}
    S_{p_fn_i; a}
    S_{n_in_f; b},
\end{split}
\end{equation}
where $\psi^i_{p_in_i}$ are the wave function coefficients in the PANASh basis,
and $S_{p_fn_i; a}$, $S_{n_in_f; b}$ are the proton, neutron spectroscopic
amplitudes of the PANASh basis factors. The program {\tt RHODIUM}, a companion
code to {\tt BIGSTICK} takes as input the proton and neutron basis factors used
to construct the PANASh basis to compute these spectroscopic amplitudes.

\begin{figure}[ht]
\centering
\includegraphics[width=\textwidth]{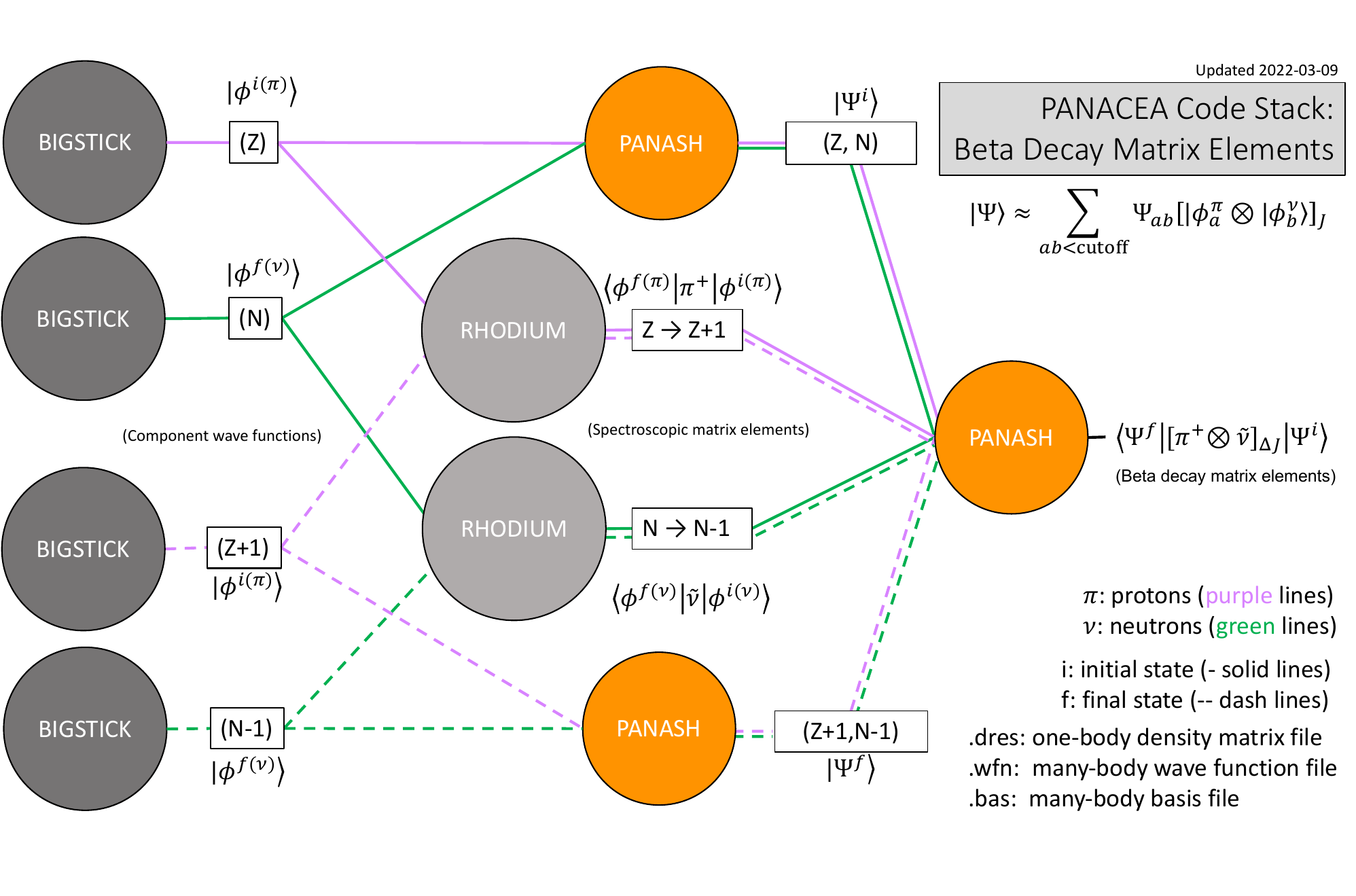}
\caption[PANASh beta decay code stack]{Interplay between {\tt BIGSTICK}, {\tt RHODIUM} and PANASh codes. Many-proton and
    many-neutron wave functions generated with the full configuration
    interaction (FCI) code, {\tt BIGSTICK}. These proton and neutron factors
    are used to construct the many-nucleon, truncated basis used by PANASh.  The
    beta decay matrix elements are computed with PANASh using its
    own approximate wave functions and spectroscopic amplitudes (generalized
    one-body density matrices) from the utility code {\tt RHODIUM}.}
\label{code-stack}    
\end{figure}

There is a somewhat complicated pipeline connecting these three codes, {\tt
BIGSTICK}, {\tt RHODIUM}, and PANASh. In summary (See Figure \ref{code-stack}):
\begin{enumerate}
\item {\tt BIGSTICK} computes the proton and neutron wave functions which become the PANASh basis factors
\item {\tt RHODIUM} computes the proton spectroscopic amplitudes and the neutron
   spectroscopic amplitudes
\item PANASh computes the nuclear wave functions using the proton and neutron
   wave functions from {\tt BIGSTICK} (actually, it just needs the one-body
   transition matrix elements)
\item PANASh computes the beta decay matrix elements using
   its nuclear wave functions and the spectroscopic amplitudes from {\tt RHODIUM}
\end{enumerate}  

\section{The electron and the neutrino}

So far we have described how to calculate the $\log f_0t$ value for beta decays
by rearranging the relation:
\begin{equation}
    t_{1/2} = \frac{\kappa}{f(Q)} = \frac{\kappa}{f_0(B_F+B_{GT})}= \frac{\ln(2)}{T_{fi}},
\end{equation}
where $f(Q)$ is the phase-space factor which depends on the energy of the
transition $Q$. This is done to avoid treatment of the phase-space factor. But
our principle quantity of interest is this total transition probability:
\begin{equation}
    T_{fi} = \frac{\ln(2)}{\kappa} f,
\end{equation}
so we must calculate the phase space factor.  In general, the phase space factor
depends not only on the nuclear structure of the decaying nucleus and its
products, but also on the interaction between the emitted electron and the
residual nucleus.  In this section, I will discuss the details required for us
to calculate the beta decay transition probability by taking into account the
physics of the emitted electron and antineutrino. 

We will assume that the initial and final nuclear states are very heavy compared
to the Q-value of the beta decay, so that the three body decay $(Z,N) \to (Z+1,
A) + e^- + \bar \nu_e$ can be treated mostly non-relativistically. In
particular, we assume we can work in the brick-wall frame of reference, where
the nuclear mass is infinite and drops out of the kinematics. In terms of the
electron energy (in units of $m_ec^2$), the phase space factor is an integral:
\begin{equation}\label{pspacefac}
    f(W_0) = \int_1^{W_0} 
    C(W) (W^2-1)^{1/2}W(W_0-W)^2F_0(Z,W)dW.
\end{equation}
The integrand is proportional to the differential electron energy distribution:
\begin{equation}
       P(W)dW = \frac{G_F^2}{(\hbar c)^6}\frac{1}{2\pi^3\hbar} C(W) p_e c W(W_0-W)^2
  F_0(Z, W)dW,
\end{equation}
\begin{itemize}
  \item $C(W)$ is a shape factor which contains the nuclear structure content
  \item $p_e$ is the momentum of the out-going electron
  \item $W=(p_e^2+1)^{1/2}$ is the outgoing electron energy in units of $m_ec^2$ ($W = E_e/(m_ec^2)$)
  \item $W_0\approx M_i-M_f$ is the maximum electron energy
  \item $F_0(Z,W)$ is the Fermi function; the effect of the Coulomb interaction
    between the electron and nucleus
\end{itemize}

In this way we can see that the partial half-life is just:
\begin{equation}
    t_{1/2} = \ln(2) \left (\int P(W)dW  \right )^{-1}.
\end{equation}
More usefully, the transition probability from a state $i$ in the precursor
nucleus to a state $f$ in the residual nucleus is
\begin{equation}\label{eq:betadecaytransprob}
    T_{fi} = \frac{G_F^2}{(\hbar c)^6}\frac{1}{2\pi^3\hbar} \int_1^{W_0} C(W) p_e c W(W_0-W)^2
  F_0(Z, W)dW.
\end{equation}
When the nuclear shape factor $C(W)$ is energy-independent, it is common to
denote the phase-space factor as the statistical phase-space factor:
\begin{equation}
    f_0(W_0) = \int_1^{W_0} 
    (W^2-1)^{1/2}W(W_0-W)^2F_0(Z,W)dW,
\end{equation}
since it depends only on the kinematics of the outgoing leptons. The
energy-independent form factor $C$ is nothing but the B-values of the
transition. In the case of allowed decay, 
\begin{equation}
T_{fi} = \frac{G_F^2}{(\hbar c)^6}\frac{1}{2\pi^3\hbar} \delta(W_0 - (E_i - E_f)/m_ec^2) f_0(W_0) (B_F(i\to f) + B_{GT}(i\to f)).
\end{equation}
The delta function is included to point out the relation between the maximum
electron energy and the energy of the nuclear transition.  In the following
subsections I will explain each term.

\subsection{Energy and momentum relations}

The kinematic quantities of interest are the energies and momenta of the
nucleus, electron, and neutrino before and after the beta decay. The momentum
transfer of the processes is
\begin{equation}
    \vec q = \vec p_f - \vec p_i = - (\vec p_e + \vec p_\nu).
\end{equation}
The initial nucleus is usually at rest, so that $\vec q = \vec p_f$, and $q^2 =
p_f^2 = 2M_fE_R$, where $E_R$ is the kinetic energy of the recoiled nucleus.
The limits on the three and four momentum transfer are:
\begin{align}
    0 \leq  & \bm{q}^2 \leq \Delta^2 - m_e^2 \\
    -\Delta^2 \leq & q^2 \leq - m_e^2,
\end{align}
where $\Delta = - (M_f - M_i)$ is the mass defect.  The maximal energy $W_0$ of
the beta particles is
\begin{equation}
    W_0 = - (W_f - M_i) = \Delta - |E_R|_{W_\nu=0} 
    = \Delta \left ( 1 - \frac{\Delta^2 - m_e^2}{2M_f\Delta} \right ).
\end{equation}
Since the second term (nuclear recoil energy) is of the order $0.01/A$, 
\begin{equation}
    W_0 \simeq \Delta. 
\end{equation}
Note that we are working in units of $m_ec^2$ with $c=1$.

The rest masses here naturally include the binding energy, not just the bare
nucleon masses. Since the particle numbers in the nucleus doesn't change, the
$Q$ value here is just the difference in the energies of the nuclear states
minus the rest energy of the leptons (we will ignore the neutrino). Assuming we
are always decaying from the ground state of the initial nucleus,
\begin{equation}
    Q = BE(\Psi_i) - (BE(\Psi_f) + E_{Ex}(\Psi_f)) - m_ec^2,
\end{equation}
where $BE$ are the ground-state binding energies of the initial and final
nuclei, and $E_f$ is the excitation energy of the final state. We can write this
as $Q = E_i - E_f - m_ec^2$, where $E = BE_{\text{gs}} + E_{Ex}$.  If $E_i$ and
$E_f$ of the nuclear states are in MeV, then,
\begin{equation}
    W_0 = M_i-M_f
    = \frac{E_i}{m_ec^2} - \frac{E_f}{m_ec^2}
    = \frac{Q}{m_ec^2} + 1.
\end{equation}
This hopefully makes the limits of the phase space integral $(1,W_0)$ clearer;
we can think of this as an integral from zero Q-value to the maximum Q value
when $E_f$ is the ground state of the residual nucleus.

\subsection{Phase space factor}

How does this phase space factor arise? The staring point is the basic relation
between the total decay probability for a state $i\to f$ in terms of an S-matix:
\begin{equation}
    P_{fi} = S_{if}^\dagger S_{fi},
\end{equation}
where
\begin{equation}
    S_{fi} = \delta_{fi} + i(2\pi)^4\delta^4(p_f-p_i)NT_{fi},
\end{equation}
for a T-matrix $T_{fi}$ and normalization $N$, depending on the plane wave
initial and final states. Taking into account the various conservations of
energy and momentum, and in the rest-frame of the initial nucleus ($\vec
p_i=0$), the decay probability per unit time can be written,
\begin{equation}
    \frac{dW}{dt} = \frac{1}{(2\pi)^5}\sum_{fs}\int T^\dagger_{if}T_{fi}
    \delta^3(\vec p_f + \vec p_e + \vec p_\nu)\delta(W_f+W+W_\nu-M_i)d^3p_fd^3p_ed^3p_\nu.
\end{equation}
The sum is over all final states $f$ and spins $s$.  We chose the rest frame of
the initial nucleus because by also assuming the initial nucleus is infinitely
massive compared to the others, we can omit its energy contribution.  The
T-matrix is connected to the beta decay Hamiltonian through first-order
perturbation theory:
\begin{equation}
    T_{fi} = -\frac{1}{(2\pi)^4\delta^4(p_f-p_i)} 
    \bra{f} \int H_\beta(x)d^4x \ket{i}.
\end{equation}

It's useful to look at the case where the T-matrix is energy-independent
(constant). This is the case for allowed transitions, for example. In such
cases, the transition probability is dictated by the number of available states.
The transition probability density becomes
\begin{equation}
  \frac{dW}{dt} \propto \frac{1}{(2\pi)^5} \int \delta^3 (\vec p_f + \vec p_e +
  \vec p_\nu)\delta(W_f+W+W_\nu-M_i)d^3p_fd^3p_ed^3p_\nu = \frac{R}{(2\pi)^5}.
\end{equation}
$R$ is the phase space integral due to the kinematic effects only, and not the
dynamics of the decay process. $R$ can be simplified by integrating out the
neutrino momentum $\vec p_\nu$, and, after a change to spherical variables, also
integrating over $d\phi_e$, $d\Omega_f$, and $d(cos \Theta_{fe})$:
\begin{equation}\label{eq:dR}
\begin{split}
    dR &= 8\pi^2 \int (W_f+W-M_i)p_fdp_fWdW \\
    &= 16\pi^2p_e W(W_0 - W)^2dW
\end{split}
\end{equation}
with $W_0 = M_i-M_f$. For details on the other physically-motivated
substitutions and limits of integration used, see the full discussion in chapter
5 of \BB. This is the probability, under the constant-T-matrix assumption, that
the electron is emitted with energy between $W$ and $W+dW$. 

\begin{figure}
    \centering
    \includegraphics[width=.5\textwidth]{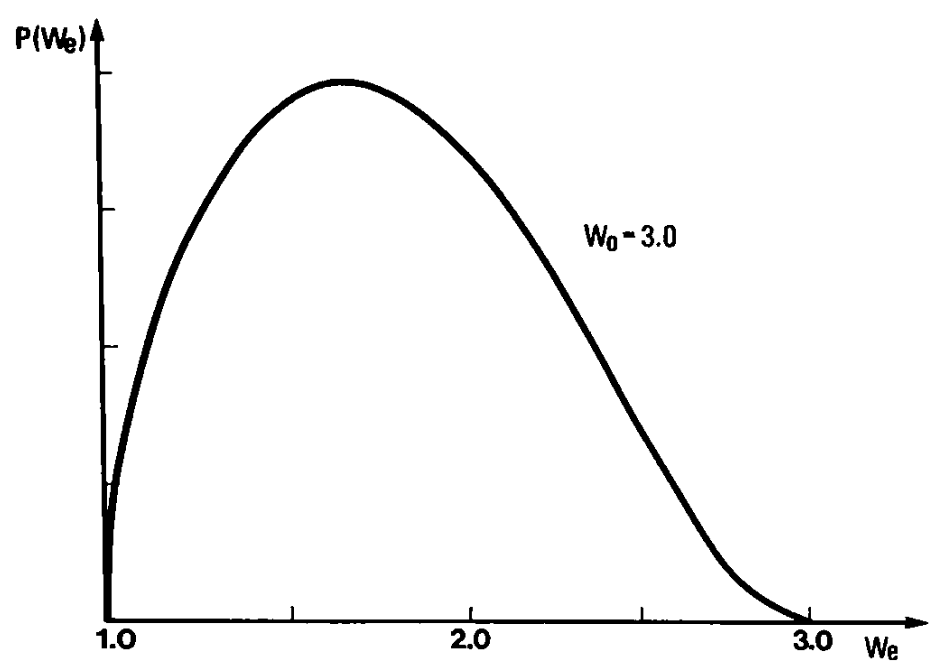}
    \caption[The statistical shape factor]{The statistical shape factor $P(W)=p_e W(W_0 - W)^2dW$ for beta decay. Taken from \BB chapter 5.3.}
    \label{fig: statshape}
\end{figure}

The statistical shape factor,
\begin{equation}\label{eq:statisticalshape}
    P_0(W) = p_e W(W_0 - W)^2
\end{equation}
is shown in Figure \ref{fig: statshape}. Restoring the possible energy
dependence of the T-matrix, we obtain:
\begin{equation}
    P(W)dW = \frac{1}{2\pi^3}\sum_{fs}|T|^2p_e W(W_0 - W)^2dW.
\end{equation}
All that's missing from this expression now is the Coulomb correction $f(Z,W)$
scaling factor.

\subsection{Statistical phase factor with no Fermi factor}

If we assume an energy-independent nuclear form factor so that only the
statistical phase space factor is considered, and the integral can be carried
out \textit{a priori}. Assuming a statistical shape~\eqref{eq:dR} and a
negligible Coulomb correction, one can obtain~\cite{behrens1982electron}:
\begin{equation}\label{eq:statanalytic}
\begin{split}
    f_{00}(W_0)
    &= \int_1^{W_0} (W^2-1)^{1/2}W(W_0-W)^2 dW\\
    &= \frac{1}{60}[(2W_0^4-9W_0^2-8)\sqrt{W_0^2-m_e^2}+15W_0\ln(W_0+\sqrt{W_0^2-m_e^2})].
\end{split}
\end{equation}
Recall that the maximum electron energy is $W_0=(E_i-E_f)/(m_ec^2)$. At the
lower limit, $f(1)=0$, and for large $W_0$, goes like $W_0^5$. On a plot the
function resembles an exponential function (although it is much slower). This
means that the phase space factor suppresses low-energy transitions and greatly
enhances higher energy transitions.

\subsection{Fermi factor (static Coulomb correction)}

In addition to the weak interaction leading to the beta decay, there is also the
electrostatic interaction between the outgoing electron and the nuclear charge.
This distorts the outgoing electron wave function in a complicated way and is
the subject of the first half of the \BB text. We can also see that that will
effect the electron energy spectrum. For $\beta^-$ decay, the outgoing electron
will feel an attractive potential from the nucleus. In some approximation, this
effect can be factored into the so-called Fermi function $F_0(Z,W)$. The
differential electron spectrum is then:
\begin{equation}\label{eq:integrand}
      P(W)dW = \frac{G_F^2}{(\hbar c)^6}\frac{1}{2\pi^3\hbar} C(W) p_e c W(W_0-W)^2
  F_0(Z, W)dW.
\end{equation}
$F_0(Z,W)$ comes from a ratio of distorted and free electron radial wave
functions~\cite{suhonen2007nucleons}. (See \cite{behrens1982electron}, p 105.)
The standard definition of the Fermi factor is:
\begin{equation}\label{eq:fermifunction}
    F_0(W, Z) = 4(2p_eR/\hbar)^{2(\gamma-1)}e^{\pi y}
    \left ( \frac{|\Gamma(\gamma+iy)|}{\Gamma(1+2\gamma)} \right )^2,
\end{equation}
where the $\gamma = \gamma_1$ function is $\gamma = \sqrt{1-(\alpha Z)^2}$
($\approx 1$ for small Z). The argument $y(W) = (\alpha Z W)/(p_e c)$. The
radius $R$ is~\cite{schopper1969numerical} $R \approx 1.2 A^{1/3} \text{fm}$.
The Fermi function is order unity, and has been tabulated approximately in
\cite{gove1971logf} and less approximately in \cite{schopper1969numerical}.

Since numerical evaluation of the Fermi function has historically been tedious,
there have been several attempts at approximations,
e.g.~\cite{venkataramaiah1985simple}. As a historical note, Suhonen's text
~\cite{suhonen2007nucleons} attributes the following non-relativistic
approximation:
\begin{equation}\label{eq:ferminonrel}
    F_0(W,Z) \approx \frac{W}{p_e}\frac{2\pi\alpha Z}{1-e^{-2\pi\alpha Z}},
\end{equation}
to Primakoff and Rosen~\cite{primakoff1959double}; the ``Primakoff-Rosen
approximation''. However, that paper on double beta decay specifically
attributes the same expression as a ``very approximate'' form from Blatt and
Weisskopf~\cite{blatt1991theoretical}. An even more true attribution,
following~\cite{venkataramaiah1985simple}, would be from Mott and Massey
1933~\cite{mott1933theory}. In any case,
Venkataramaiah~\cite{venkataramaiah1985simple} points out that for small Z this
has the form
\begin{equation}
    F_0(W,Z) \approx 1+\pi\alpha Z W/p_e.
\end{equation}
The nonrelativistic equation~\eqref{eq:ferminonrel} can be improved to within
one-percent error for large-Z up to Z=84 by multiplying by the
factor~\cite{venkataramaiah1985simple}:
\begin{equation}
    [W^2(1+4(\alpha Z)^2)-1]^{\sqrt{1-(\alpha Z)^2}-1}.
\end{equation}

In this work we will use the relativistic formula~\eqref{eq:fermifunction}.

\subsection{Finite neutrino mass}

As we now know, neutrinos have a nonzero rest mass. This has an effect on the
spectrum. I will now revisit the kinematics integral in more detail to show its
effect. I follow the development in DeBenedetti~\cite{debenedetti1964nuclear}.

The most general statistical factor for the number of final (momentum) states of
a reaction is the product of the differential momentums of each particle:
\begin{equation}
  \rho_f = \frac{1}{dW_0} \prod_{i=1}^{N-1}\frac{d^3p_i}{(2\pi \hbar)^3},
\end{equation}
where the energy and momentum satisfy:
\begin{align}
  E_0 = \sum_{i=1}^NE_i, \text{ and }
  0 = \sum_{\alpha=1}^N p_\alpha.
\end{align}
We are dealing with a particle decay rection where the initial nuclear is many
orders of magnitude more massive than the emitted electron and neutrino. Working
in the rest frame of the initial particle then, 
\begin{equation}
  dE_0 = \sum_{\alpha=1}^{N-1}dE_\alpha.
\end{equation}
To obtain the differential momentum distribution of the electron (which is
historically what is observed rather than the elusive neutrino), we integrate
over all other degrees of freedom. In general, for particle `1' this takes the
form:
\begin{equation}
  \rho_f(p_1)dp_1 = \frac{d^3p_1}{(2\pi\hbar)^3} \frac{d}{dE_0}
  \prod_{\alpha=2}^{N-1} \int_0^{E_\alpha/c} \frac{d^3p_\alpha}{(2\pi\hbar)^3}.
\end{equation}
In this case, there is only the neutrino to integrate over. The energy available
to the neutrino is the energy available for the reaction ($E_0$) minus the
electron energy:
\begin{equation}
E_\nu^2 = (E_0-E_e)^2 - m_\nu^2c^4.
\end{equation} 
Substituting spherical coordinates ($d^3p = p^2 dp d\Omega$) with rotational
symmetry,
\begin{align}
  \rho_f(p_e)dp_e &= \frac{4\pi p_e^2 dp_e}{(2\pi\hbar)^6} \frac{d}{dE_0}
  \int_0^{[(E_0-E_e)^2 - m_\nu^2c^4]^{1/2}/c} 4\pi p_\nu^2 dp_\nu \\
            &= \frac{16\pi^2 p_e^2dp_e}{(2\pi\hbar)^6}
            \frac{1}{3c^3}\frac{1}{dE_0}[(E_0-E_e)^2 - m_\nu^2c^4]^{3/2} \\
            &= \frac{16 \pi^2}{(2\pi\hbar)^6c^3}
            p_e^2 [(E_0-E_e)^2 - m_\nu^2c^4]^{1/2} dp_e.
\end{align}

Recent measurements put the neutrino mass $< 0.8 \text{ ev}/c^2$ from beta decay
measurements~\cite{KATRIN2022direct} or $<0.2-0.4\text{ ev}/c^2$ from
astronomical measurements~\cite{goobar2006neutrino}. This is at least three
orders of magnitude smaller than the first term. We ignore its effects in this
work.

\subsection{Numerical phase space factor}

Today it is a trivial task to integrate the phase space integral without any
approximation to the Fermi factor~\eqref{eq:fermifunction}. I have implemented
such a routine and plotted a comparison in the following figures. Note that
these calculations assume an energy-independent nuclear shape factor $C(W)$,
which is the case for Fermi and Gamow-Teller allowed transitions.

\begin{figure}[ht]
    \centering
    \includegraphics[width=0.6\textwidth]{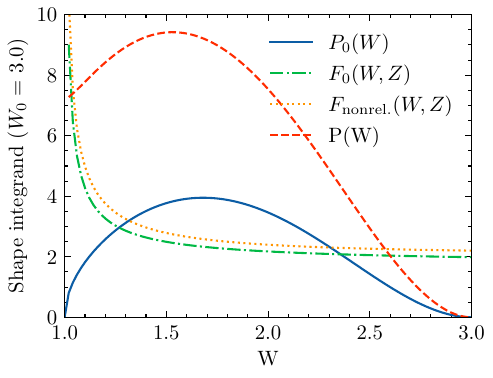}
    \caption[Numerical phase space integrand]{Integrand of the phase space integral equation~\eqref{eq:integrand}, which gives the probability density of emitting electrons with energy $W$ (unitless), and its Fermi-factor contribution. The total integrand $P(W)$ is the product of the statistical shape $P_0(W)$ and the Fermi factor $F_0(W,Z)$.}
    \label{fig:shapeintegrand}
\end{figure}

First, it is useful to visualize the relative contributions of the statistical
shape~\eqref{eq:statisticalshape} and the Fermi factor~\eqref{eq:fermifunction}.
Figure~\ref{fig:shapeintegrand} shows the integrand of the phase space factor
$f$ and the individual contributions from the statistical shape and Fermi
function $F_0(W,Z)$. The integrand is essentially the probability density
function for the number of emitted electrons as a function of the electron
energy $W$~\cite{suhonen2007nucleons}. This plot is for a maximum electron
energy of $W_0=3.0$, which corresponds to a $Q$-value of 1.02 MeV. 

\begin{figure}[ht]
    \centering
    \includegraphics[width=0.6\textwidth]{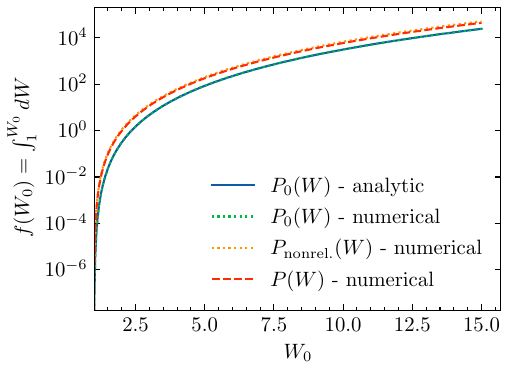}
    \caption[Numerical phase space factors]{Integrated phase space factor as a function of the maximum electron kinetic energy $W_0$, with ($P(W)$) and without ($P_0(W)$) the Fermi factor $F_0(W,Z)$ correcting the bare statistical shape $P_0(W)$.}
    \label{fig:phasefactor}
\end{figure}

Next, I numerically integrate both the bare statistical factor and the
Fermi-corrected phase space integrands. There is perfect agreement with the
analytic integral of the statistical factor given by
equation~\eqref{eq:statanalytic}. The results are shown in
Figure~\ref{fig:phasefactor}. The values of $W_0$ range from 1 (zero Q-value) to
around 30, which corresponds to a Q-value of 15 MeV. The enhancement of the
phase space factor from the Fermi term is significant except for at very low
transition energies.

Finally, I have also shown in both Figures \ref{fig:shapeintegrand} and
\ref{fig:phasefactor} the nonrelativistic approximation to the Fermi function
from equation~\eqref{eq:ferminonrel}. Over the range of $W_0$s in
Figure~\ref{fig:phasefactor}, the non-relativistic formula over-estimates the
phase space integral by about 17\%.

\section{Spin-parity distribution of the residual
nucleus}\label{sec:spinparbeta}

Before we can run our statistical reaction code, we need to know which states
will be populated in the residual nucleus. Assuming a fixed excitation energy,
the remaining degrees of freedom (as far as the reaction code is concerned) are
the spins and parities of the states populated.  This is what our shell model
calculations must provide.

We can compute the spin parity distribution of the residual nucleus as a ratio
of transition probabilities. At each excitation energy $E_x = E_f -
BE_{\text{gs}f}$ of the residual nucleus, we want to know what fraction of
states will be populated with a given spin $J$, and parity $\pi$:
\begin{equation}\label{eq:betaspinparitydist}
    F(E_{x}, J, \pi) = \frac{
    \sum_{f} \delta_{J_fJ}\delta_{\pi_f\pi}\delta(E_x-E_f+BE_{\text{gs}f})T_{fi}
    }
    {
    \sum_{f'}\delta(E_x-E_{f'}+BE_{\text{gs}f})T_{f'i},
    }
\end{equation}
The state $i$ is always the ground state of the initial nucleus. Note also that
$T_{fi}$ has its own restrictions regarding conservation of energy, and spin and
parity depending on the type of transition.  Since we are taking a ratio, a
number of constants drop out. For allowed transitions, we obtain:
\begin{equation}\label{eq:allowedspinparitydist}
    F(E_{x}, J, \pi) = \frac{
    \sum_{f} \delta_{J_fJ}\delta_{\pi_f\pi}\delta(E_x-Q_0-m_ec^2W_0)f_0(W_0) [B_F(i\to f) + B_{GT}(i\to f)]
    }
    {
    \sum_{f'}\delta(E_{f'}-E_f)f_0(W_0)[B_F(i\to f') + B_{GT}(i\to f')],
    }
\end{equation}
where $Q_0\equiv BE_{\text{gs}i}-BE_{\text{gs}f}$ is the difference in ground
state binding energies. 

In the shell model where all of the states are discrete,
\eqref{eq:betaspinparitydist} will either be 1 where there is a state, or 0
where there is not. This is evident from the delta functions on $E_x$. In
reality what we are describing are neutron unbound states, i.e. resonances,
which are not actually discrete. In fact, for the statistical decay description
to be valid, these resonances must be densely packed and overlapping. To model
this we can convolute our function~\eqref{eq:allowedspinparitydist} (or
~\eqref{eq:betaspinparitydist}) with a Lorentzian as
in~\cite{utsuno2015photonuclear}, or Gaussian as in~\cite{caurier2007shell}.

\section{Summary}

I have presented the theory required to describe the beta decay process and the
probabilities with which it populates particular states in the residual nucleus.
This can be calculated for individual states in the final nucleus using
equation~\eqref{eq:betadecaytransprob}, which takes into account the phase space
of the outgoing electron and antineutrino and depends on the energy of the
transition $Q=E_i-E_f-m_ec^2$. If we are interested in statistically averaged
quantities, we can instead use equation~\eqref{eq:betaspinparitydist} to
determine the distribution of spin-parity combinations populated in the residual
nucleus as a function of its excitation energy $E_x$. This is what is required
as input for a statistical reactions description of beta-delayed neutron
emission, which is the subject of the next two chapters.

\chapter{The Decay of \texorpdfstring{$^{94}$Rb}{Rb-94}: Statistical Reactions}\label{ch:results}

The primary case study of this work is the beta-delayed neutron emission of
$^{94}$Rb and its competition with beta-delayed gamma emission. It has been
shown that a standard statistical treatment of the decay with existing models
does not reproduce the experimentally observed channel branching
ratios~\cite{valencia2017total}. In this chapter I will use the methods
presented earlier in the dissertation to to provide an integrated shell model
and statistical reaction description of the beta-delayed neutron emission of
$^{94}$Rb. The goal is to correctly predicts the competition between the gamma
and neutron emission channels, or to explain why the statistical treatment is
not sufficient.

\section{Reviewing the experimental literature}

\begin{figure}[ht]
  \centering
  \includegraphics[width=\textwidth]{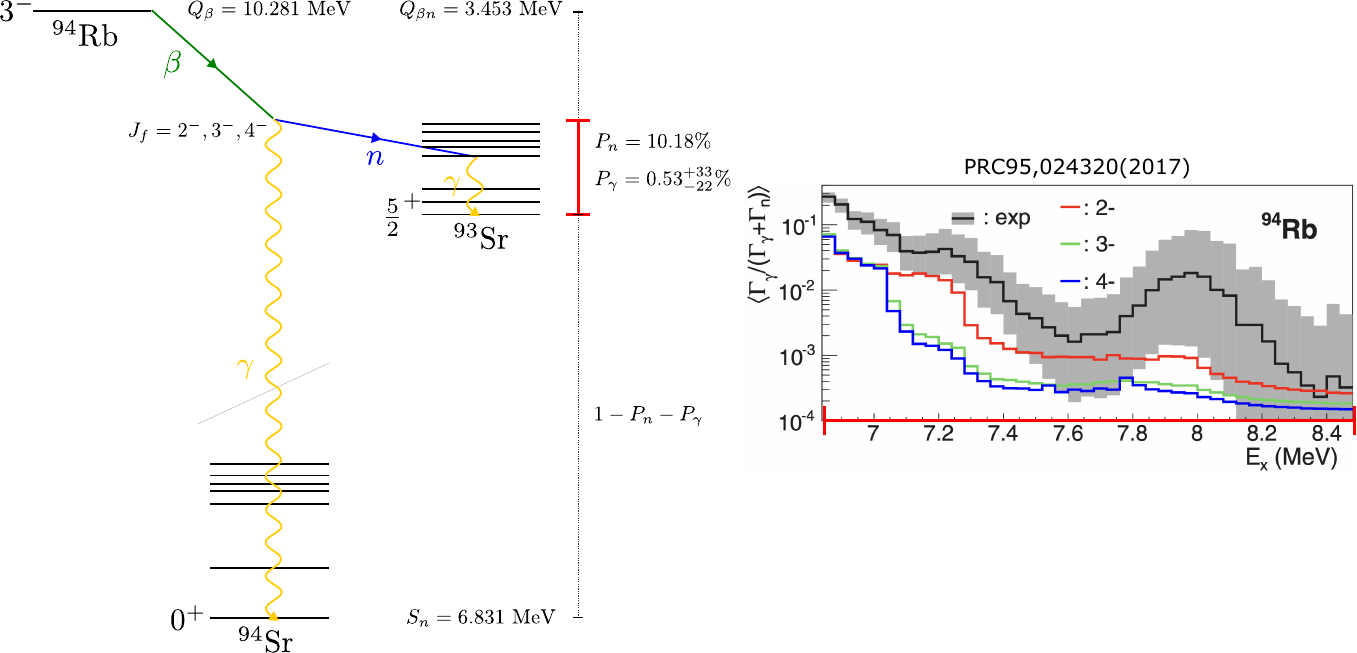}
  \caption[Measured gammas from BDNE of $^{94}$Rb]{The discrepancy between the
  measured and predicted beta delayed gamma-neutron branching ratios. The
  diagram on the left depicts the process leading to the measurement. The solid
  red line in the diagram corresponds to the horizontal axis $E_{x}$ in the
  graph on the right (taken from~\cite{valencia2017total}), which is the excitation energy of $^{94}$Sr. See text
  for discussion.}
  \label{fig:valenciarb}
\end{figure}

The relevant experimental results from a 2017 paper by Valencia et al.
\cite{valencia2017total} are shown in Figure~\ref{fig:valenciarb}. 
In this experiment, $^{94}$Rb spontaneously beta decayed from its ground state,
forming $^{94}$Sr with excitation energies between zero and the beta-decay
Q-value of 10.281 MeV. Since $Q_\beta > S_n$, the neutron separation energy of
$^{94}$Sr, both gammas and neutrons were observed. The competition between the
emitted gammas and neutrons above the neutron separation energy was studied. In
this work, the quantity of interest is the average total-gamma-width as a ratio
of the total decay width of $^{94}$Sr:
\begin{equation}\label{eq:qoi}
    \left \langle \frac{\Gamma_{\gamma: i}}{\Gamma_{\gamma:i}+\Gamma_{n:i}}\right \rangle
    = 
    \left \langle \frac{\sum_{f=1}^{n_\gamma}\Gamma_{\gamma: fi}}
    {\sum_{f=1}^{n_\gamma}\Gamma_{\gamma: f'i}+\sum_{f=1}^{n_n}\Gamma_{n: fi}}\right \rangle,
\end{equation}
where $\Gamma_{\gamma: fi}$ is the partial decay width for a gamma transition
from a level $i\to f$, and similarly for the partial neutron decay widths
$\Gamma_{n: fi}$. ($\Gamma = \hbar T$ for a transition probability $T$.) The
sums extend over all final states allowed by energy, angular momentum, and
parity rules. The averages extend over all initial states in some initial energy
bin. 

In principle, equation~\eqref{eq:qoi} can be calculated with a Hauser-Feshbach
(HF) reaction code. However, HF theory assumes that:
\begin{equation}
    \left \langle \frac{\Gamma_{\gamma: i}}{\Gamma_{\gamma:i}+\Gamma_{n:i}}\right \rangle
    \approx \frac{\langle\Gamma_{\gamma: i} \rangle}{\langle \Gamma_{\gamma:i}\rangle+\langle\Gamma_{n:i}\rangle}.
\end{equation}
The authors of~\cite{valencia2017total} found that this greatly under-predicts
the data and that a significant improvement is obtained by including the effects
of Porter-Thomas fluctuations, by assuming that the partial decays widths are
random numbers distributed according to a Porter-Thomas (PT) distribution (a
chi-squared distribution with 1 degree of freedom). Still, the statistical model
based on these PT distribution results in the solid lines plotted in the right
side of Figure~\ref{fig:valenciarb} -- under-predicting the experimentally
measured values.

My goal in this chapter is to shed light on the remaining discrepancy between
the statistical model and the experimental measurement by testing the three
hypotheses laid out in Chapter~\ref{ch:betaintro}. I begin by first reproducing
the results of~\cite{valencia2017total} using the tools available to me. This is
discussed in the next section.

\section{Initial statistical reaction calculations}\label{sec:fitgsf}

The first thing to check is that we can reproduce the published results. This is
essentially a nuclear data evaluation task. I first checked the RIPL-3 library
\cite{capote2009ripl} to source reasonable priors for the gamma-ray strength
function parameters. These are shown in Tables~\ref{tab:srgsf}
and~\ref{tab:srm1}. There is no experimental data in the database for our
specific nucleus $^{94}$Sr, but there are systematic theoretical predictions
from a simple model \cite{goldhaber1948nuclear}, as well as experimental data
for nearby nuclei. 
\begin{table}[ht]
  \centering
  \caption[GSF Parameters for $^{94}$Sr]{Giant dipole resonance
  parameters for $^{93,94}$Sr. Assuming a Lorentzian (RIPL-3) or enhanced
generalized Lorentzian ({\sc YAHFC}) shape with one or two peaks with energies E,
width G, and strength S.}\label{tab:srgsf}
  \begin{tabular}{c c c c c c c}
    \hline
    Nucleus & E1 (MeV) & G1 (MeV) & S1 (mb) & E2 (MeV) & G2 (MeV) & S1 (mb) \\
    \hline
    \multicolumn{7}{c}{RIPL-3}\\
    $^{93}$Sr & 17.54 & 7.48 & - & 15.25 & 4.43 & \\
    $^{94}$Sr & 17.64 & 6.99 & - & 14.89 & 4.10 & \\
    \multicolumn{7}{c}{YAHFC Default}\\
    $^{93}$Sr & 16.84 & 4.5 & 206 & - & - & - \\
    $^{94}$Sr & 16.84 & 4.5 & 206 & - & - & -
  \end{tabular}
\end{table}  
\begin{table}[ht]
  \centering
  \caption[MGSF Parameters for $^{94}$Sr]{Magnetic strength function
  parameters for $^{93,94}$Sr.}\label{tab:srm1}
  \begin{tabular}{c c c c}
    \hline
    Nucleus & E (MeV) & G (MEV) & S (mb) \\
    \hline
    \multicolumn{4}{c}{YAHFC Default}\\
    $^{93}$Sr & 9.05 & 4.0 & 0.48  \\
    $^{94}$Sr & 9.01 & 4.0 & 0.47
  \end{tabular}
\end{table}

\begin{figure}[htb]
  \centering
  \includegraphics[width=0.8\textwidth]{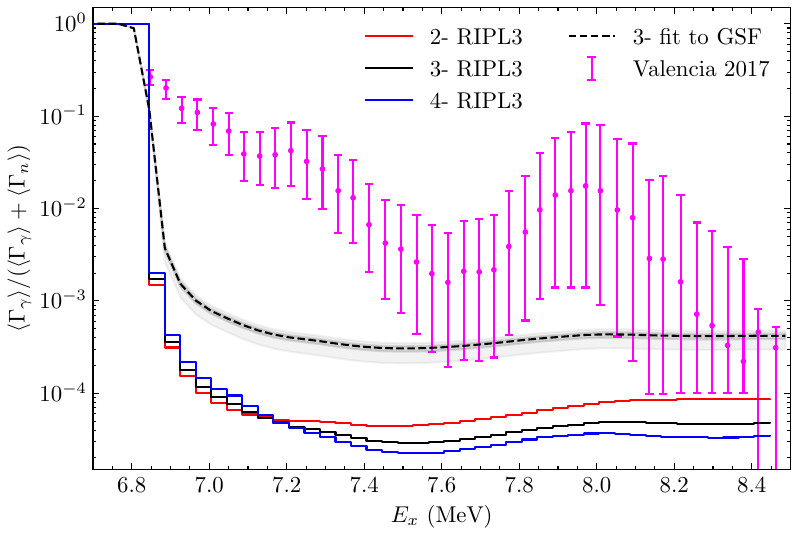}
  \caption[Rb94 initial analysis]{Comparison of the initial statistical
    calculations of the beta-delayed neutron emission of $^{94}$Rb compared to
    the experimental data of Valencia 2017~\cite{valencia2017total}. The data from the paper was
    estimated using graphical software. The solid lines show decays from a
    $^{94}$Sr nucleus populated by allowed decay and using the RIPL-3~\cite{capote2009ripl} parameters used by default in the {\sc YAHFC} Hauser-Feshbach code. The grey bands show the
    decay from $3^-$ states in $^{94}$Sr using GSF parameters fit to available experimental data and systematic models.}
  \label{fig:rb94bdne}
\end{figure}

I used the default settings for the Gilbert and Cameron level density
parameters, and all other parameters for the {\sc YAHFC} calculation.  Then, I
populated $^{94}$Sr with each of the possible spins for allowed, then forbidden,
beta decay from $^{94}$Rb. This leads to a decay with competition between gammas
and neutrons above the neutron separation energy of $S_n = 6.832$ MeV. Since the
ground state of $^{94}$Rb is accepted to be $3^-$ \cite{valencia2017total},
allowed beta decays ($\Delta J=0,1$) will result in $^{94}$Sr nuclei with $2^-$,
$3^-$, and $4^-$. Figure~\ref{fig:rb94bdne} shows the results of this using the
{\sc YAHFC} defaults for the GSF. I find that the agreement with the
experimental data is worse than reported by \cite{valencia2017total}. 

\begin{figure}[htb]
  \centering
  \includegraphics[width=.80\textwidth]{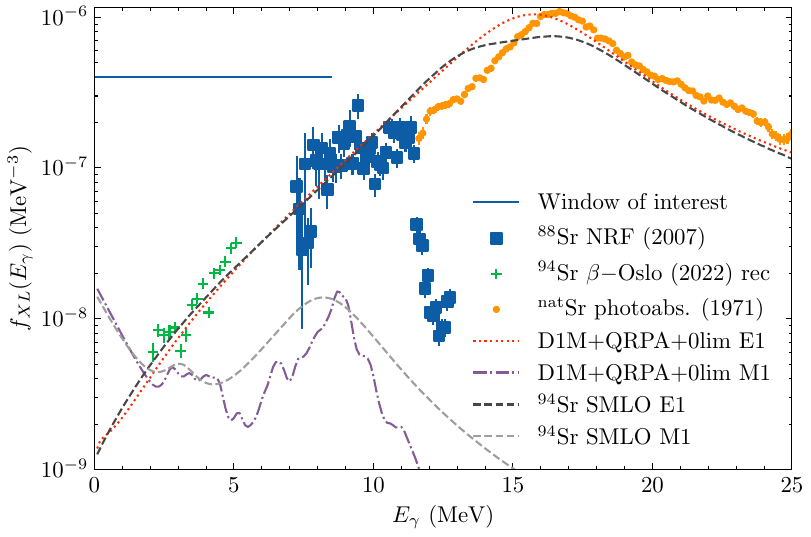}
  \caption[Models for Strontium gamma-ray strength functions]{Gamma-ray strength functions for Strontium isotopes from various
  experimental and theoretical models. The window of interest indicates the energies relevant for gamma emission from $^{94}$Sr. Nuclear resonance florescence (NRF) data from~\cite{schwengner2007dipole}. $\beta$-Oslo data from database~\cite{goriely2019reference} sourced from unpublished data from A. Sweet. Photo-absorption data on natural strontium from~\cite{lepretre1971giant}. D1M plus quasiparticle random phase approximation (QRPA) plus emperical low-energy enhancement from~\cite{goriely2019reference, goriely2018gognyhfb}. Simple modified Lorentzian (SMLO) from global fits from the same database.}\label{fig:sr-gsf-data}
\end{figure}

There are a few measurements of some strontium gamma-ray strength functions
using various different methods for different isotopes. These are compared in
Figure~\ref{fig:sr-gsf-data} with some theoretical models from systematic
studies of gamma-ray strength functions across the nuclear chart.

In order constrain our GSF model using this data while accounting for
uncertainty in the model, I used COMMCAS to fit the GSF parameters in the
statistical reaction code {\sc YAHFC} to the data. I assumed an enhanced
generalized Lorentzian (EGLO) model with two peaks: the standard dominant GDR
around 17 MeV, plus another peak around 10 MeV to reproduce the structure seen
in the NRF data. I included all three data sets in the fit, excluding the
anomalous data in the NRF data set (measurements taken above the neutron
separation energy, see~\cite{schwengner2007dipole} for discussion). 

It is well known that neutron capture is sensitive to the low-energy part of the
gamma ray strength function, and that experimental and theoretical evidence
suggests that the low energy part of the GSF may be enhanced by M1
electromagnetic transitions. The same will be true for BDNE; a low energy
enhancement of the GSF from the M1 component may contribute to the enhanced
gamma emission probability. I therefore included a simple M1 model with two
peaks: one primary and the second placed near zero energy to model possible
low-energy components.  I fit M1 GSF to the SMLO systematic model
of~\cite{goriely2019reference} to which I assigned an arbitrary 10\%
uncertainty. Both models were assigned an un-accounted for uncertainty parameter
(see Chapter~\ref{ch:commcas}).  Since none of the data used polarized beams to
excite the nucleus, the polarization of the transitions in each data set is
unknown. As a rough approximation, I assume that the data are dominated by E1
transitions, although this is possibly wrong below 5 MeV where the M1 and E1 of
the systematic models predict roughly equal magnitude from M1 and E1.

\begin{figure}[htpb]
  \centering
  \includegraphics[width=0.8\textwidth]{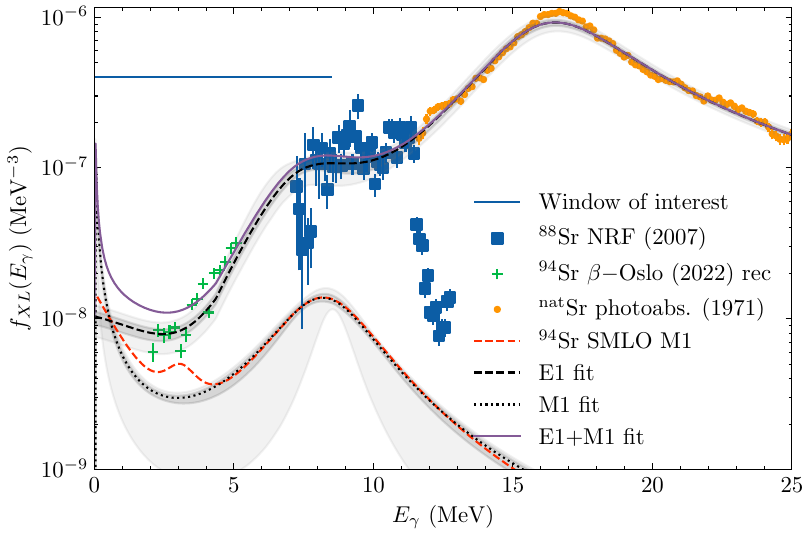}
  \caption[Fitted strontium gamma-ray strength functions]{Gamma-ray strength functions fit to experimental data and models using COMMCAS markov chain monte carlo sampling. }
  \label{fig:sr-gsf-fit}
\end{figure}

The results of the fit are shown in Figure~\ref{fig:sr-gsf-fit}. The assumptions
described above result in a reasonable total GSF. Examining
Figure~\ref{fig:rb94bdne}, we can see that this fit significantly increases the
gamma channel in the BDNE of $^{94}$Rb. The gray band shows calculations of the
normalized $\Gamma_\gamma$ from $3^-$ states in $^{94}$Sr.

In summary, by improving the phenomonological GSF's using available measurements
and global systematic models, I was able to greatly increase the agreement with
the data compared to the default parameterizations.  This used the parameter
inference and uncertainty quantification tools developed in Part~\ref{part2}.
Second, this improvement is not sufficient. Following the investigation of
Valencia 2017~\cite{valencia2017total}, this is likely due to contributions from
random fluctuations in the neutron partial widths. This will be addressed in the
next section.

\section{Porter-Thomas fluctuations}

The calculations performed in the previous section do not match the results from
Valencia et al.~\cite{valencia2017total}. The missing gamma strength in our
statistical calculations can be partly attributed to the effects of
Porter-Thomas (PT) width fluctuations. Put simply, the distribution of
individual-level gamma-decay widths has a long tail: a small number of very
strong transitions (from the tail of a PT distribution of decay widths) dominate
the statistics and the energy averaged Hauser-Feshbach calculation does not
reproduce the correct decay pattern. In terms of the average ratio of widths,
this means that
\begin{equation}
    \left \langle \frac{\Gamma_\gamma}{\Gamma_\gamma+\Gamma_n}\right \rangle
    \neq
    \frac{\langle\Gamma_\gamma\rangle}{\langle\Gamma_\gamma\rangle+\langle\Gamma_n\rangle}.
\end{equation}

The classic paper on the topic of this effect is by Porter and
Thomas~\cite{porter1956fluctuations}. A review of evidence for and against this
model can be found in the proceedings by
Weidenmuller~\cite{weidenmuller2017limitations}. More recent work has reinforced
the evidence that neutron resonances indeed follow a Porter-Thomas
distribution~\cite{fanto2018neutron}. Shell model calculations have provided
evidence that M1 and E2 transition intensities (specifically, the reduced
B-values) follow a PT distribution~\cite{adams1997distribution,
hamoudi2002statistical}. And successful application to compound nucleus
decay~\cite{valencia2017total, tain2007influence} (e.g. see {\tt
DICEBOX}~\cite{becvar1998simulation} or {\tt RAINIER}~\cite{kirsch2018rainier})
has provided further justification.

The authors of the Valencia paper~\cite{valencia2017total} addressed this effect
with a custom program similar to {\tt DICEBOX}~\cite{becvar1998simulation} or
{\tt RAINIER}~\cite{kirsch2018rainier}, but including the effects of neutron
width fluctuations (e.g. {\tt DICEBOX} handles only gamma width fluctuations).
In this section I will attempt to avoid such a step, and instead seek a novel
solution inspired by the Hauser-Feshbach solution to width fluctuation
corrections (WFCs) for correlations between the entrance channel and all
outgoing decay channels~\cite{ormand2021monte, moldauer1980statistics}. This
will enable us to take into account this effect without a single-purpose code
while maintaining the full suite of capabilities of a complete Hauser-Feshbach
code.

\subsection{Random partial widths}

The basic theory of Porter-Thomas fluctuations goes like this: the partial
widths (whether electromagnetic or neutron) are proportional to squared matrix
elements,
\begin{equation}
    \Gamma_{fi} \propto | \langle \Psi_f | \hat{\mathcal{O}} | \Psi_i \rangle |^2,
\end{equation}
for some transition operator $\hat{\mathcal{O}}$. The total decay width for the
initial level $i$ is the sum:
\begin{equation}
    \Gamma_i = \sum_{f=1}^n \Gamma_{fi}.
\end{equation}
Now, we consider the matrix elements to be random numbers following a Gaussian
distribution (more specifically, a Gaussian orthogonal ensemble,
viz.~\cite{zelevinsky1996nuclear}).  A sum of $n$ squared-Gaussian random
variables is a chi-squared distribution with $n$ degrees of freedom. The
probability density function for such a variable is:
\begin{equation}
    P(x, n) = \Gamma(r)^{-1}r(rx)^{r-1}e^{-rx},
\end{equation}
where $\Gamma$ here is the gamma-function, $r=n/2$,  and in our context $x =
\Gamma_{fi}/\bar{\Gamma}_{fi}$ is a dimensionless quantity in terms of the
average partial width. (Note that this differs from the common definition
$\chi^2_n = 2^{-r}\Gamma(r)^{-1}x^{r-1}e^{-x/2}$ which has a mean of $n=2r$.)
So if we assume that the matrix elements have a Gaussian distribution, the
individual partial widths will have a chi-squared distribution with $n=1$. In
nuclear physics this is called the Porter-Thomas (PT) distribution:
\begin{equation}
    P_{\text{PT}}(x)  = P(x, n=1) = \frac{ e^{-x/2}}{\sqrt{2\pi x}}.
\end{equation}
The physical implications of this analysis is that the individual level widths
$\Gamma_i$ will fluctuate around their mean value $\bar{\Gamma}_{fi}$ with a
distribution given by a PT distribution. 

\begin{figure}
    \centering
    \includegraphics[width=0.6\textwidth]{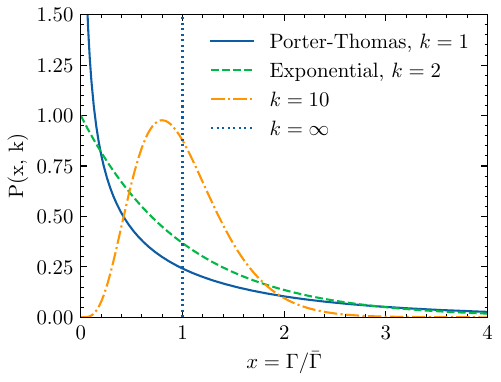}
    \caption[Porter-Thomas distribution]{The Porter-Thomas distribution and related distributions which approach a delta function at $x=1$ as $n\to\infty$.}
    \label{fig: ptdist}
\end{figure}

Continuing the assumption of Gaussian matrix elements, the total level widths
are also chi-squared distributions, but now with $n$ degrees of freedom. As $n$
increases, the variance of the total width of the resonance tends to decrease
($P(x; n)$ approaches a delta function as $n\to\infty$, see Figure~\ref{fig:
ptdist}). In other words, the total width approaches a constant (the average).
This mean that the effects of PT distributed widths are only significant when
there are a small number of final states (small $n$). Otherwise, all widths
behave the same.

On a related note, PT fluctuations are not sufficient to explain other instances
of apparent non-statistical decay. For examples, see the work by Koehler et
al.~\cite{koehler2013extreme} and Fanto et al.~\cite{fanto2020statistical}
concerning the case of neutron capture on $^{96}$Mo. So the remaining
discrepancy of ~\cite{valencia2017total} is not a new trouble.

In our specific case of beta-delayed neutron emission, we are interested in
decays near the neutron separation energy. In this regime, there is a large
number of final states for the gamma decay, and a small number of final states
for the neutron decay. This means that the total neutron widths will follow a
low-$n$ chi-squared distribution, while the total gamma decay widths will be
roughly constant. I therefore focus on implementing PT fluctuations of the
neutron partial widths only.

\subsection{Porter-Thomas numerical experiment}

It is not at all obvious that including Porter-Thomas fluctuations will increase
the average gamma widths with respect to the neutron widths. Although one would
expect that as the number of neutron partial widths (i.e. the number of
accessible excited states in the neighboring nucleus) increases, the effect
should disappear and return the Hauser-Feshbach prediction. To illustrate, I
conducted a numerical experiment to analyze the effects of assuming PT neutron
widths on the quantity $\langle \Gamma_\gamma / \Gamma_t \rangle$, where
$\Gamma_t = \Gamma_\gamma + \Gamma_n$. 

I assume standard normal matrix elements for both types of transitions and work
in units of the mean so that $\Gamma_n = x$. Equivalently, $P(\Gamma_n) = P(x,
k)$.  I further assume the gamma total widths include many terms, so that
$P(\Gamma_\gamma) \approx \delta(\Gamma_\gamma-1)$. Thus, the purely
Hauser-Feshbach estimate of $\langle \Gamma_\gamma / \Gamma_t \rangle$ for any
$k$ neutron partial widths is exactly 1/2:
\begin{equation}
    \frac{\langle\Gamma_\gamma\rangle}{\langle\Gamma_\gamma\rangle+\langle\Gamma_n\rangle} 
    = \frac{1}{1+\langle P(\Gamma_n, k) \rangle } = \frac{1}{2}.
\end{equation} 
In other words, equal odds for either channel regardless of the number of
neutron partial widths.  Next, I numerically simulate the ``true'' ratio
assuming randomly distributed neutron widths. I generate random samples of the
ratio,
\begin{equation}
    \frac{\Gamma_\gamma}{\Gamma_t} 
    = \frac{1}{1 + \Gamma_n},
\end{equation}
by generating random values of $\Gamma_n$ from the appropriate chi-squared
distribution $P(x, k)$ for the desired number of neutron partial widths $k$. To
generate one sample, $k$ random numbers are drawn $y_i\sim N(0,1)$, $i=1,...,k$,
then I compute $\Gamma_n = \sum_{i=1}^k y_i^2/\langle y_i^2\rangle$, where
$\langle y^2 \rangle$ is the sample mean of $y_i^2$.  After sampling, I compute
the mean ratio $\langle \Gamma_\gamma/\Gamma_t\rangle$ of all the samples.

\begin{figure}[htb]
    \centering
    \includegraphics[width=0.45\textwidth]{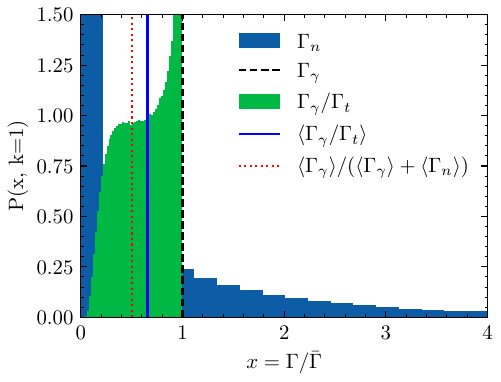}
    \includegraphics[width=0.45\textwidth]{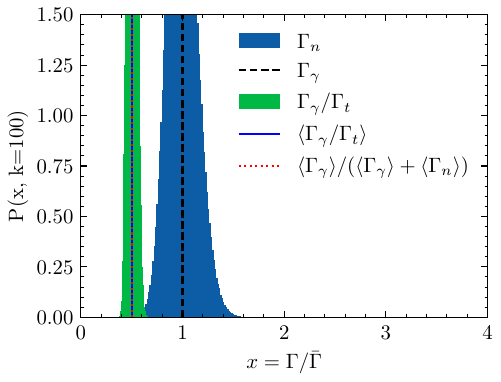}
    \caption[Porter-Thomas fluctuation toy model]{Porter-Thomas fluctuation toy model wherein the average neutron and gamma widths are equal. See text for discussion.}
    \label{fig:ptsim1}
\end{figure}

I generated $10^6$ samples representing the initial states of the compound
nucleus in some fixed energy bin. The final results are fairly insensitive to
the number of samples, but I generated a large number to produce smooth
histograms. The results of the numerical simulations for $k=1$ and $k=100$ are
shown in Figure~\ref{fig:ptsim1}.  The gamma total widths are constant (black
dashed line) while the neutron total widths are randomly distributed (blue
histograms). The resulting distribution of width ratios are shown in the narrow
green histograms.

The left panel of Figure~\ref{fig:ptsim1} shows a simulation with one neutron
partial width. The total neutron width $\Gamma_n$ follows a PT distribution. The
ratio of the gamma total width to the combined total width is shown in the green
histogram with thin bars. The average of these width ratios (blue solid line) is
enhanced with respect to the HF estimate (red dotted line). 

The right panel of Figure~\ref{fig:ptsim1} shows a simulation with 100 neutron
partial widths. The neutron total widths are centered around 1.0 (broad, blue
histogram). The distribution of neutron total widths is narrow and centered
around the average near 0.5. The average of these width ratios (solid blue line)
is indistinguishable from the HF prediction (red dotted line).

At $k=1$ we observe the maximum effect of PT fluctuations. I obtain $\langle
\Gamma_\gamma/\Gamma_t\rangle=0.66$. As anticipated, the gamma width is enhanced
with respect to the HF prediction of 0.5. The increase is about 33 percent. 

For the $k=100$ simulation, $\langle \Gamma_\gamma/\Gamma_t\rangle=0.50(3)$,
which is close to the HF prediction. As expected, the PT fluctuations are
strongly suppressed as the number of partial widths increases.

\subsection{Porter-Thomas enhancement factor}\label{sec:ptwfc}

\begin{figure}[ht]
    \centering
    \includegraphics[width=0.46\textwidth]{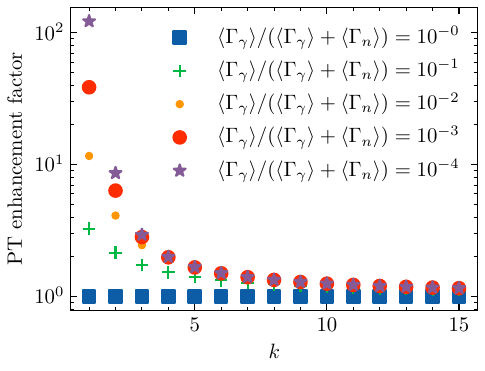}
    \includegraphics[width=0.46\textwidth]{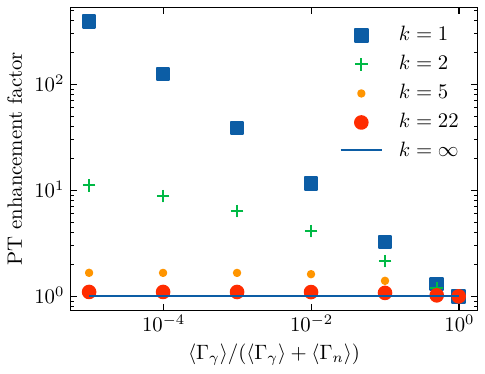}
    \caption[Porter-Thomas fluctuation enhancement factors]{Reduction of the Porter-Thomas (PT) enhancement factor as a function of increasing number of neutron partial widths $k$ and for different Hauser-Feshbach width ratios $\langle\Gamma_\gamma\rangle/(\langle\Gamma_\gamma\rangle+\langle\Gamma_n\rangle)$. The vertical axis is the factor by which PT fluctuations of the neutron partial widths increase the average relative gamma total widths with respect to the Hauser-Feshbach approximation.}
    \label{fig:pttherm}
\end{figure}

We have shown how Porter-Thomas fluctuations of the neutron partial widths can
enhance the average gamma total width. But how many partial widths are required
before the PT result reduces to the HF approximation? And how strong can the PT
enhancement be when it is ignored?  To answer these questions, I varied the
number of neutron partial widths from $k=1$ to $k=100$ and repeated the above
experiment for each. For each $k$, I computed $\langle
\Gamma_\gamma/\Gamma_t\rangle$ and divided by the HF prediction to compute a PT
enhancement factor:
\begin{equation}
    W_{PT} = \text{PT enhancement factor} 
    = \frac{\langle \Gamma_\gamma/\Gamma_t\rangle}
           {\langle\Gamma_\gamma\rangle/(\langle\Gamma_\gamma\rangle+\langle\Gamma_n\rangle)}.
\end{equation}
Figure~\ref{fig:pttherm} shows the smooth decay of the PT enhancement factor
from its maximum at $k=1$. 

Finally, I repeat the whole experiment for different values of the fixed total
gamma width. Recall that so far the gamma width was a constant equal to the
average neutron width, 1.0. Now I vary $P(\Gamma_\gamma) =
\delta(\Gamma_\gamma-g)$ for some variable constant $g$. The sampled ratios are
now given by:
\begin{equation}
    \frac{\Gamma_\gamma}{\Gamma_t} 
    = \frac{g}{g + \Gamma_n}.
\end{equation}
Since $\langle \Gamma_n\rangle = 1$ by construction, changing $g$ is equivalent
to changing the ratio
\begin{equation}\label{eq:relwidth}
    h \equiv \frac{\langle \Gamma_\gamma \rangle}{\langle\Gamma_\gamma\rangle+\langle \Gamma_n\rangle}
    = \frac{g}{g+1},
\end{equation}
which is the HF estimate of the width ratio and is the denominator of the PT
enhancement factor.  In all previous simulations we had $g=1$, which is $h=1/2$.
Now I include ratios of $h=10^0$, $10^{-1}$, $10^{-2}$, $10^{-3}$, and
$10^{-4}$. This spans the range of values of the Hauser-Feshbach ratios in
Figure~\ref{fig:rb94bdne}. 

Figure~\ref{fig:pttherm} shows that for $k=1$, the PT enhancement can be up to
two orders of magnitude. By $k=5$, all curves are below an enhancement of 2. For
all curves to be below an enhancement of 1.1, one requires $k>22$.

To summarize these numerical experiments, we have learned that fluctuations of
the neutron partial widths from highly excited states to low-lying levels in the
neighboring nucleus produce a strong enhancement of the gamma width. This
assumes that we have many available partial gamma widths. This effect is
independent of any energy dependence of the neutron partial widths (which are
known to have an approximately $\sqrt{E}$
dependence~\cite{weidenmuller2010distribution, fanto2018neutron,
fanto2020statistical}) and depends only on the number of neutron partial widths
$k$ and the ratio of average widths $h$ (eq.~\eqref{eq:relwidth}). Normalizing
to the ratio $h$ removes the energy dependence from our simulations. We can
therefore compute a correction factor $W_{PT}(k, h)$ relating the
Hauser-Feshbach estimate to the true ratio $\langle \Gamma_\gamma/\Gamma_n
\rangle$:
\begin{align}\label{eq:ptwf}
    \langle \Gamma_\gamma/\Gamma_t\rangle
    = W_{PT}(k, h)  
    \frac{\langle \Gamma_\gamma \rangle}
    {\langle \Gamma_\gamma \rangle 
    + \langle \Gamma_n\rangle.
    }
\end{align}
There are publicly available codes to model the effects of PT fluctuations for
gamma cascades. The same is not true for neutron decays where Hauser-Feshbach
models are assumed to be sufficient. However, it may be possible that including
the PT enhancement factor is sufficient.

\begin{figure}[htb]
  \centering
  \includegraphics[width=.8\textwidth]{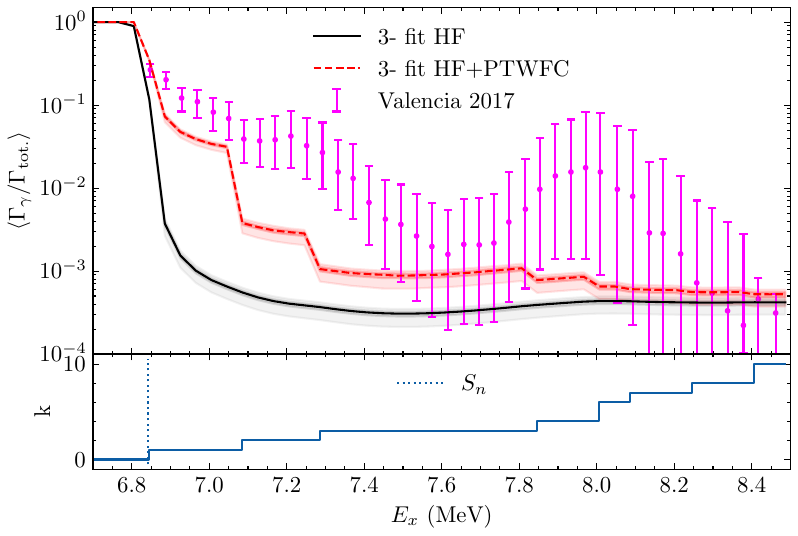}
  \caption[PTWF-corrected analysis of $^{94}$Rb beta delayed neutron emission]{Same as Figure~\ref{fig:rb94bdne} with and without the Porter-Thomas width fluctuation correction (PTWFC) factor. The lower panel shows the number of partial widths $k$ available for neutron emission (neutron decay to $^{93}$Sr). The discontinuities in the HF+PTWFC calculation line up with changes in $k$.}\label{fig:rb94bdne-corrected}
\end{figure}

Figure~\ref{fig:rb94bdne-corrected} shows the calculations from
Figure~\ref{fig:rb94bdne} with the PT width fluctuation corrections applied. At
each energy bin of the HF calculation, I apply equation~\eqref{eq:ptwf}. $k$ at
each energy is calculated according to the discrete levels used by the HF code.
It is equal to the cumulative number of levels in the residual nucleus available
for neutron emission. $h$ is equal to the original HF ratio of average widths.

I believe this is the first time a correction factor for Porter-Thomas width
fluctuations has been applied within the framework of a Hauser-Feshbach code.
However, the basic idea is conceptually equivalent to width-fluctuation
corrections~\cite{moldauer1975why} for particle-induced reactions. These types
of width fluctuations are usually only applied to account for correlations
between two competing channels, but Moldauer~\cite{moldauer1976evaluation}
pointed out the ``second and less widely discussed'' enhancement due to
fluctuations of the total widths. 

In future studies, one should generalize the assumptions made in this study to
test the sensitivity to those assumptions. For example, the gamma partial widths
could also be modeled as random numbers, with a large $k$ value which could be
estimated based on the level density or from shell model calculations.
Additionally, distributions of the partial widths with different degrees of
freedom ($n\neq 1$) could be tested.

Summarizing the findings so far, we have shown that improvements to the
gamma-ray strength functions using existing measurements combined with a
correction factor for (neutron) Porter-Thomas width fluctuations significantly
improves the statistical model's agreement with the data. In agreement with the
conclusions of Valencia~\cite{valencia2017total}, we have independently verified
that the current statistical model is not sufficient to explain the strong gamma
emission observed in the measurements of~\cite{valencia2017total}.  In the final
section of this chapter, we will continue to work within the framework of
statistical nuclear reactions to test one of the hypotheses for this discrepancy
proposed in Chapter~\ref{ch:betaintro}.

\section{Forbidden decays}\label{sec:forbiddenWE}

Let us restate the second hypothesis presented in Chapter~\ref{ch:betaintro} for
explaining the model discrepancy:

\textit{Hyp. 2: Forbidden beta decay is stronger than assumed, blocking high-$l$
neutron emission.} If forbidden transitions play a significant role in these
neutron-rich cases, then higher angular momentum states populated by beta decay
would block this emission of neutrons to available states in the neighboring
nucleus.

In theory, we can compute the relative strength of forbidden decays from
$^{94}$Rb into $^{94}$Sr using a microscopic model such as the shell model. The
method for such a calculation is shown in section~\ref{sec:spinparbeta}. Prior
to such an undertaking, however, we can test the plausibility of this hypothesis
by modeling the decay of $^{94}$Sr from artificial spin populations with a fixed
$J^\pi$. This is completely analogous to the study performed in
Chapter~\ref{ch:weisskopfewing}: Surrogate Reactions I: Weisskopf-Ewing
Approximation. If the decay of $^{94}$Sr shows only weak dependence on the spin
and parity $J^\pi$ of the decaying states, then it would not matter whether the
beta decay populating those states were allowed with transitions $\Delta
J^\pi=0^+, 1^+$, or first-forbidden with transitions $\Delta J^\pi = 0^-, 1^-,
2^-$.  This is equivalent to the Weisskopf-Ewing approximation.

I performed such a study by simulating the decay of $^{94}$Sr from three sets of
single-$J^\pi$ spin-parity populations. The possible spin-parity combinations
populated in $^{94}$Sr following the beta decay of the $3^-$ ground state of
$^{94}$Rb are summarized in Table~\ref{tab:spinpops}.
\begin{table}[htb]
    \centering
    \caption[Possible spin-parity combinations populated in $^{94}$Sr]{Possible spin-parity combinations populated in $^{94}$Sr following the beta decay of the $3^-$ ground state of $^{94}$Rb.}
    \label{tab:spinpops}
    \begin{tabular}{l r r}
       \hline
       Type of beta decay  & $\Delta J^\pi$ & $J^\pi$ populated in $^{94}$Sr \\
       \hline
        Allowed, Fermi             & $0^+$      & $3^-$\\
        Allowed, Gamow-Teller      & $0^+, 1^+$ & $2^-, 3^-, 4^-$\\
        First-forbidden, non-unique & $0^-, 1^-$ & $2^+, 3^+, 4^+$\\
        First-forbidden, unique     & $2^-$      & $1^+,5^+$\\
    \end{tabular}
\end{table}

\begin{figure}[htb]
    \centering
    \includegraphics[width=0.7\textwidth]{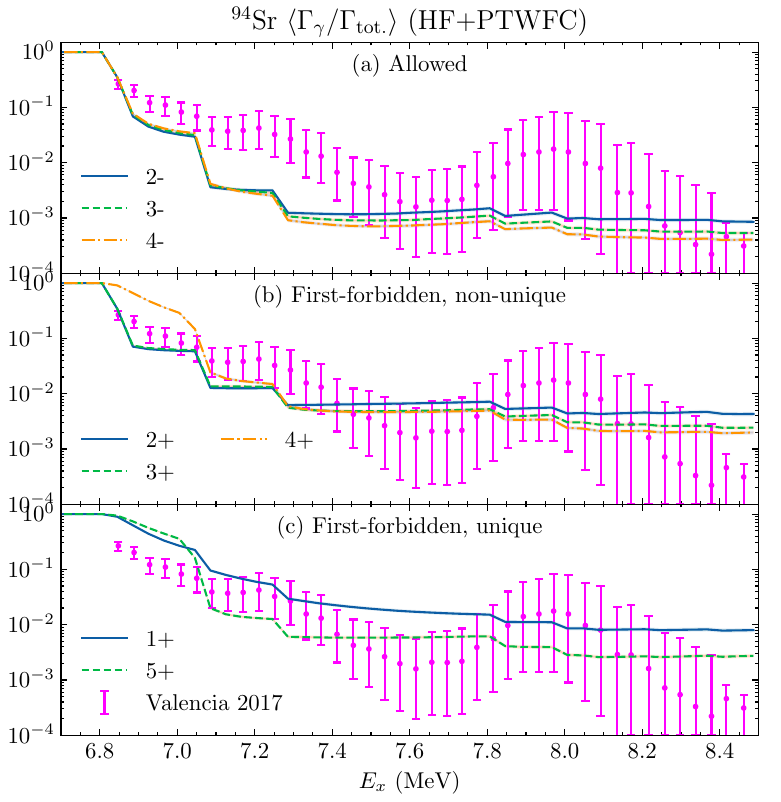}
    \caption[Forbidden decay Weisskopf-Ewing test]{Each panel shows the HF+PTWFC calculations for decays from states populated by a different beta-decay mode: (a) allowed (Fermi and Gamow-Teller), (b) first-forbidden, non-unqie, and (c) first-forbidden, unique. Without any other modifications, decays from allowed state cannot explain the data. However, some energy-dependent combination of contributions from (a), (b), and (c) may provide a solution.}
    \label{fig:singleforb}
\end{figure}

I used the gamma-ray strength function parameters obtained by fitting to the
available data, as described in section~\ref{sec:fitgsf}. I also applied PTWFC
factors, as described in section~\ref{sec:ptwfc}.  The results are shown in
Figure~\ref{fig:singleforb}.
What is clear from panel (a) of Figure~\ref{fig:singleforb} is the conclusion
reached by~\cite{valencia2017total}, that the present statistical model, even
including the effects of Porter-Thomas flucuations, cannot account for the
observed gamma-width ratio. Panels (b) and (c), however, indicate that an
appropriate combination of the effects of first-forbidden decay may in fact
account for the missing gamma strength. Recall that in the real beta decay from
$^{94}$Rb to $^{94}$Sr, there is some mix of allowed and forbidden decays, and
the assumption so far has been the the allowed decays dominate. But recent work
in the field of reactor anti-neutrino monitoring has shown that nuclei in this
region can have a nontrivial forbidden decay contribution~\cite{fang2015effect,
hayen2019firstforbidden}. The true spin-parity distribution will be energy
dependent, as indicated by equation~\eqref{eq:betaspinparitydist}.

With this simple study, I have shown that \textit{hypothesis 2} is feasible:
statistical calculations akin to a Weisskopf-Ewing test show that nonzero
forbidden decays are a viable explanation of the discrepancy.  What remains is
to use our theoretical models to assess the likelihood that these forbidden
decays have sufficient strength. In principle, this can be done using the shell
model. In the following chapter I will recount progress towards this goal.

\chapter{The Decay of \texorpdfstring{$^{94}$Rb}{Rb-94}: Shell
Model}\label{ch:results2}

I call the reader's attention back to the three hypotheses proposed in
Chapter~\ref{ch:betaintro}:

\textit{Hyp. 1: Gamma-ray strength function is stronger than assumed.} 

\textit{Hyp. 2: Forbidden beta decay is stronger than assumed, blocking high-$l$
neutron emission.}

\textit{Hyp. 3: Beta decay does not lead to a compound nucleus.} 

In Chapter~\ref{ch:results} we used statistical reactions calculations to show
that hypothesis 2 is at least plausible. In this chapter I will lay the
groundwork to test all three hypotheses using the shell model. First, by
providing a microscopic calculation of both the gamma-ray strength functions
(hyp. 1). Using the methods developed in Chapter~\ref{ch:statistical}, we will
be able to propose a new statistical reaction prediction using modified
gamma-ray strength functions. Then, I will explain what next steps are necessary
to test the forbidden beta decay strength (hyp. 2), and finally the possibility
of non-statistical decay by analyzing the correlations between the
electromagnetic and electroweak transition probabilities (hyp. 3).

All three investigations can be carried out with the nuclear shell model. But
because the nuclei involved $^{94}$Rb and $^{94}$Sr require large model spaces,
we will have to employ the basis reduction methods developed in Part~\ref{part1}
of this dissertation. 

The first section will cover an initial analysis of the shell model interaction
to be used for our calculations, followed by calculations of the shell model
gamma-ray strength function.  The reduced-basis provided by our PANASh code will
be crucial for testing this hypothesis since the dimensions for $^{94}$Sr are
too large for the number of states we require for computing the gamma-ray
strength function.  I begin this section with both full configuration
interaction (FCI) calculations with {\tt BIGSTICK} and truncated shell model
calculations with PANASh, with the former being important for testing the
phenomenological interaction we will be using.

\section{Validating the interaction}

I validated the shell model interaction \textit{glepn} defined in 1990 by Mach
et al.~\cite{mach1990mesonexchange} against published results to make sure it
behaved in {\tt BIGSTICK} (and by extension PANASh) as expected. 

The \textit{glepn} interaction was developed for a shell model description of
the beta decay of $^{96}$Y to $^{96}$Zr. The authors also evaluated their
results against other zirconium isotopes. It's worth noting that the paper
concludes saying that a major goal should be obtaining a better interaction for
the spectroscopy in the $A=96$ region, and one which better describes both
allowed and forbidden transition rates. Despite this, it has been applied in
recent literature to a broad range of nuclei in a systematic study of allowed
and forbidden beta decay~\cite{hayen2019firstforbidden}. It will be used here
until a better interaction can be created in future work.

The single particle space involves orbits from the $N=3$ and $N=4$ major shells.
The frozen core is $^{56}$Ni, and seven active orbits are included from the $pf$
and $gds$ shells: $2p3/2$, $1f5/2$, $2p1/2$, $1g9/2$, $2d5/2$, $3s1/2$, and
$2d3/2$. The Mach paper~\cite{mach1990mesonexchange} indicates that the $1f7/2$
orbit is included, but in available implementations of the interaction, the
$1f7/2$ orbit is omitted. This valence space can fit up to 34 protons and 34
neutrons. I will use this notation to descibe the full single-particle valence
space which couples together the proton $\pi$ and neutron $\nu$ single particle
spaces:
\begin{equation}\label{eq:glepn}
\begin{split}
    glepn77 = 
    \pi^{Z_v}(
    2p_{3/2}, 1f_{5/2}, 2p_{1/2}, 1g_{9/2}, 2d_{5/2}, 3s_{1/2}, 2d_{3/2}
    )
    \\
    \otimes 
    \nu^{N_v}(
    2p_{3/2}, 1f_{5/2}, 2p_{1/2}, 1g_{9/2}, 2d_{5/2}, 3s_{1/2}, 2d_{3/2}
    ),
\end{split}
\end{equation}
where $Z_v$ and $N_v$ are the number of protons and neutrons in each valence
subspace. I decorated the \textit{glepn} model space name with ``77'' to
indicate 7 proton orbits and 7 neutron orbits, which will be reduced in later
calculations.

The interaction itself consists of 14 single particle energies
$\epsilon^{x=p,n}_{i=1,..,7}$, and 1621 two-body matrix elements. The
single-particle energies are given in Table~\ref{tab:sr92wtrunc}.

The model space truncation described in the original paper for \textit{glepn} is
not easily implemented in modern large-scale shell model codes such as {\tt
BIGSTICK}. (Essentially, it took only a small number of possible configurations
within the selected single-particle space, e.g. a single 1p-1h configuration
relative to a frozen core.) Instead, I used results from a more recent
paper~\cite{ramalho2022analysis} to validate usage of the interaction. 

The nucleus used for validation was $^{92}$Sr, which has 10 valence protons and
26 valence neutrons. The calculation done in~\cite{ramalho2022analysis} blocked
protons from exciting to the $2d$ orbits ($2d_{3/2}$ and $2d_{5/2}$), and forced
the neutron orbits up to $1g_{9/2}$ ($2p_{3/2}$, $1f_{5/2}$, $2p_{1/2}$,
$1g_{9/2}$) to remain filled. This restriction on the neutrons means that there
is effectively an additional soft core with 22 frozen neutrons. The model space
is 
\begin{equation}\label{eq:sr92ms}
    glepn53 = \pi^{10}(
    2p_{3/2}, 1f_{5/2}, 2p_{1/2}, 1g_{9/2}, 3s_{1/2}
    ) \otimes \nu^4(
    2d_{5/2}, 3s_{1/2}, 2d_{3/2}
    ).
\end{equation}
I implemented this space in {\tt BIGSTICK} using the weight-factor truncation
method described in section~\ref{sec:wfactor}. The $w$-truncation used is shown
in Table~\ref{tab:sr92wtrunc} with $W_{\text{max}} = 0$. This leads to M-scheme
dimensions of more than 33 million.

\begin{table}[ht]
    \centering
    \caption[$^{92}$Sr model space]{The single-particle energies $\epsilon^{x=p,n}$ of the \textit{glepn} model space and the w-truncation scheme used to implement the model space given in equation~\eqref{eq:sr92ms}. }
    \label{tab:sr92wtrunc}
    \begin{tabular}{c c c c c}
    \hline
       Orbit  & $\epsilon^p$ & $w^p$ & $\epsilon^n$ & $w^n$\\
       \hline
       $2p3/2$ &-0.387 & 0 &-6.032 & 0 \\
       $1f5/2$ &-3.090 & 0 &-7.882 & 0 \\
       $2p1/2$ &-1.078 & 0 &-4.809 & 0 \\
       $1g9/2$ &-0.647 & 0 &-4.156 & 0 \\
       $2d5/2$ & 8.742 & 1 & 3.983 & 1 \\
       $3s1/2$ & 8.780 & 0 & 4.721 & 1 \\
       $2d3/2$ & 9.815 & 1 & 8.471 & 1 
    \end{tabular}
\end{table}

Using the model space~\eqref{eq:sr92ms} and the \textit{glepn} interaction, I
was able to reproduce the energies of the first several states in $^{92}$Sr to
at least the first three decimal places. To reproduce the energies of
Ramahlo~\cite{ramalho2022analysis} I had to assume two-body matrix elements
(TBMEs) were in un-normalized (upn) format:
\begin{equation}
    V^{\text{xpn}}_{abcd;J} = \frac{1}{2}
    \sqrt{(1+\delta_{ab})(1+\delta_{cd})}
    V_{abcd;J}^{\text{upn}}.
\end{equation}
See {\tt BIGSTICK} manual~\cite{johnson2018bigstick} for discussion of
normalized and unnormalized TBME conventions. Further, the TBME's were not
re-scaled by any factor of $A$, as is the case for some interactions.
\begin{table}[htb]
    \centering
    \caption[$^{92}$Sr benchmark calculation]{Low lying excitation energies of $^{92}$Sr from experiment and the shell model calculations described in the text. This work is shown in columns UPN, assuming un-normallized TBMEs, and XPN, assuming normalized TBMEs.}
    \label{tab:sr92benchmark}
    \begin{tabular}{c c c c c}
    \hline
        State & Ramahlo 2022~\cite{ramalho2022analysis} & UPN & Exp. & XPN \\
    \hline
        $0^{+}_{1}$ & 0     & 0     &  0     & 0\\
        $2^{+}_{1}$ & 0.848 & 0.848 &  0.815 & 0.813\\
        $2^{+}_{2}$ & 1.793 & 1.793 &  1.385 & 1.693\\
        $2^{+}_{3}$ & 2.074 & 2.074 &  1.778 & 1.844\\
        $0^{+}_{2}$ & *     & 1.657 &  2.088 & 1.294\\
        $1^{+}_{1}$ & 2.552 & **    &  2.141 & 1.788
    \end{tabular}\\
    \flushleft
    *Not reported\\
    **Did not converge
\end{table}

\section{\texorpdfstring{$^{94}$Rb}{Rb-94} low-lying structure with \textit{glepn}53 FCI}

For beta-delayed neutron emission, we need only the ground state information for
$^{94}$Rb. The nuclear data sheets evaluated spin assignment for the ground
state is $3^-$~\cite{abriola2006nuclear}. The experiment responsible for the
spin assignment was a beta decay detected optical pumping
method~\cite{bonn1978determination}. The parity was assumed based on shell model
calculations~\cite{abriola2006nuclear}. 

With such a high level density it's expected that our model may not correctly
predict the order of the states, and indeed this is the case. We will therefore
compute the first few states and take the lowest $3^-$ to be our ground state. 

We begin with the same model space used for the benchmark calculation of
$^{92}$Sr, since $^{94}$Rb is not too far away with one fewer proton and three
extra neutrons. Rubidium-94 has $(Z,N) = (37, 57)$. With a $^{56}$Ni core, this
leaves $(9, 29)$ valence particles, and with the soft 22-neutron core due to the
truncation, an effective valence count of $(9, 7)$. The model space is: 
\begin{equation}\label{spsrb941}
    glepn53 = \pi^9(
    2p_{3/2}, 1f_{5/2}, 2p_{1/2}, 1g_{9/2}, 3s_{1/2}
    ) \otimes 
    \nu^7(
    2d_{5/2}, 3s_{1/2}, 2d_{3/2}
    ).
\end{equation}
The M-scheme dimension for the negative parity states in this model space is
35,673,448.

The results of the calculation for the first few levels is shown in
Table~\ref{tab:rb94glepn}. The spin assignments of the experimentally observed
levels are not well constrained. The parenthesis around the parity assignments
indicate that the parity is assumed, but not confirmed. The first $3^-$ state in
the \textit{glepn} calculation is 354 keV above the predicted ground state. This
is large compared to the `rule of thumb' shell model error of 100 keV. 
\begin{table}[ht]
    \centering
    \caption[$^{94}$Rb \textit{glepn} low-lying states]{Low lying excitation energies and spin assignments of $^{94}$Rb from experiment and the shell model calculation described in the text. The $3^-$ ground state is in bold font.}
    \label{tab:rb94glepn}
    \begin{tabular}{ c c c c c c c}
    \hline
        Excitation & \multicolumn{2}{c}{Experiment} & \multicolumn{2}{c}{UPN} & \multicolumn{2}{c}{XPN}\\
        & $J^\pi_i$ & $E_{x}$ & $J^\pi_i$ & $E_{x}$ & $J^\pi_i$ & $E_{x}$\\
        \hline
        1 & $\bm 3^{(-)}_{1}$&\textbf{0.000} &$2^{-}_{1}$&0.000 & $2^{-}_{1}$&0.000\\
        2 & *            & 0.005 & $2^{-}_{2}$ &0.229 & $\bm3^{-}_{1}$ & \textbf{0.060} \\
        3 & *            & 0.191 & $\bm3^{-}_{1}$ &\textbf{0.354} & $0^{-}_{1}$ & 0.133 \\
        4 & ($4^{-}$)    & 0.217 & $1^{-}_{1}$ &0.447 & $1^{-}_{1}$ & 0.691\\
        5 & *            & 0.223 & $0^{-}_{1}$ &0.653 & $2^{-}_{2}$ & 0.769\\
        6 & *            & 0.293 & $1^{-}_{2}$ &0.927 & $4^{-}_{1}$ & 0.832\\
        7 & ($5^{-}$)    & 0.328 & $4^{-}_{1}$ &0.950 & $2^{-}_{3}$ & 0.837
    \end{tabular}
    \flushleft
    *Unknown spin assignment
\end{table}

\begin{figure}[ht]
    \centering
    \includegraphics[width=0.6\textwidth]{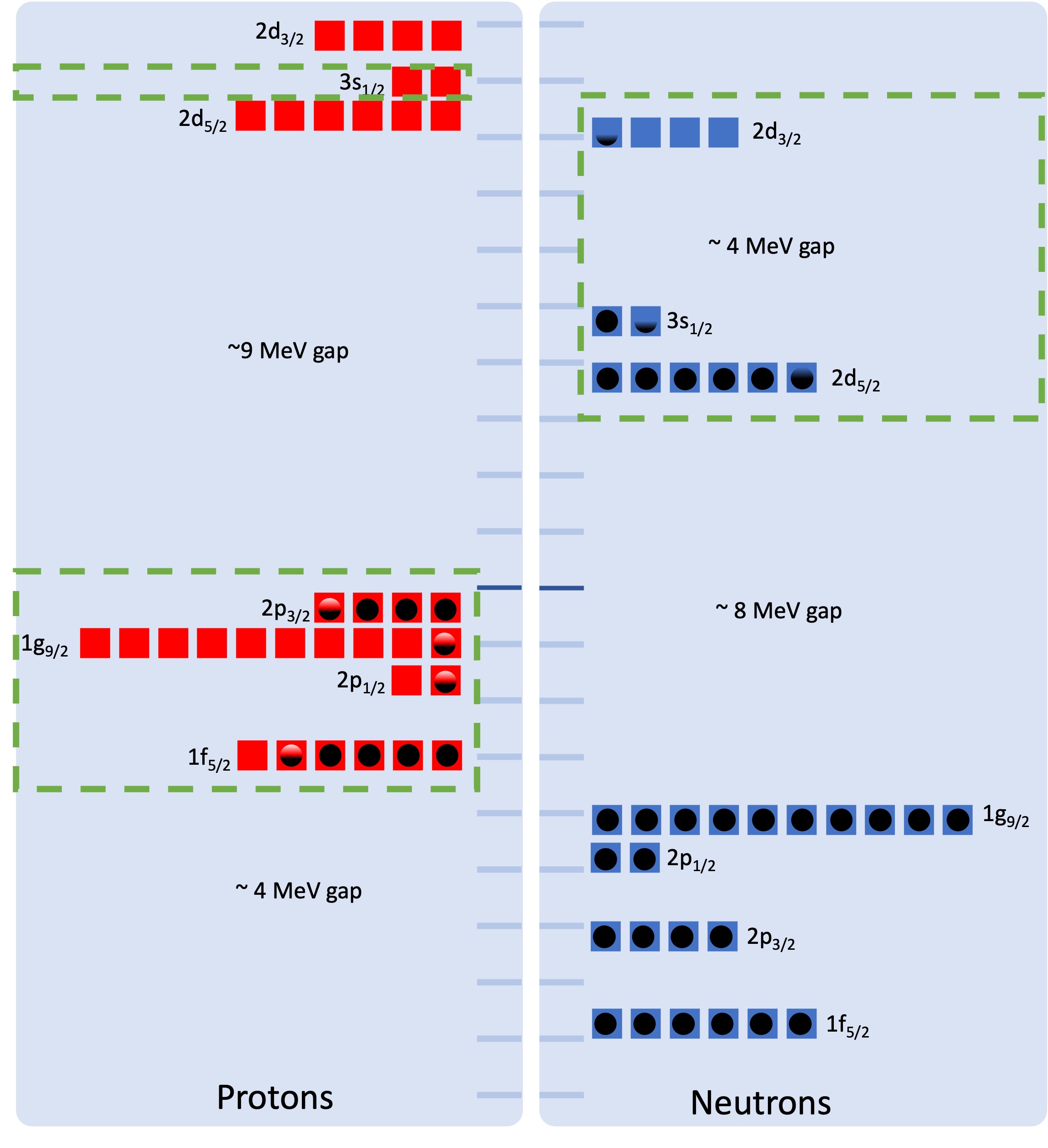}
    \caption[Ground state single-particle occupancy of $^{94}$Rb]{Ground state single-particle occupancy of $^{94}$Rb resulting from the FCI calculation described in the text and given by equations~\eqref{rb94occp} and \eqref{rb94occn}. The green dashed boxes indicate the active orbits in the \textit{glepn53} truncation. The order and spacing of the orbits in the figure are based on the effective single-particle energies (SPEs) of the interaction, and differ from the usual order. We can see that the $2p_{3/2}$ orbit fills before the $1g_{9/2}$ despite its higher SPE - this is in line with the expected ordering of the orbits and is realized by the residual two-body interaction.}
    \label{fig:rb94glepn3-occ}
\end{figure}

Calculating the single particle occupancies shows that the $3^-$ state has zero
occupation of the $3s_{1/2}$ orbit:
\begin{align}\label{rb94occp}
    \hat N[\pi^9(
    2p_{3/2}, 1f_{5/2}, 2p_{1/2}, 1g_{9/2}, 3s_{1/2}
    )]=(
    3.4, 4.7, 0.4, 0.5, 0.0
    )\\
    \hat N[\nu^7(
    2d_{5/2}, 3s_{1/2}, 2d_{3/2}
    )]=
    (5.7, 1.1, 0.2)\label{rb94occn}.
\end{align}
An approximate diagram of these single-particle occupancies is shown in
Figure~\ref{fig:rb94glepn3-occ}.  This is not surprising since the single
particle energy of the $3s_{1/2}$ orbit is 9 MeV higher in single-particle
energy (see Table~\ref{tab:sr92wtrunc}). As a check, I also ran another
calculation with the $3s_{1/2}$ removed from the proton space:
\begin{equation}\label{glepn43}
    glepn43 = \pi^9(
    2p_{3/2}, 1f_{5/2}, 2p_{1/2}, 1g_{9/2}
    ) \otimes 
    \nu^7(
    2d_{5/2}, 3s_{1/2}, 2d_{3/2}
    ).
\end{equation}
The dimension was reduced to 13.4 million, and the low-lying energies were
unchanged to the third digit. 

\section{\texorpdfstring{$^{94}$Sr}{Sr-94} low-lying structure with \textit{glepn53} FCI}

The M-scheme dimension of $^{94}$Sr in the \textit{glepn53} model space is
122,689,148 ($1.2 \cdot 10^{8}$). The low-lying spectra of this model can be
extracted with commodity resources. {\tt BIGSTICK} obtained the lowest 10 states
in about 1.5 hrs on 1 HPC node with 36 cores.
\begin{table}[ht]
    \centering
    \caption[$^{94}$Sr \textit{glepn} low-lying states]{Low lying excitation energies and spin assignments of $^{94}$Sr from experiment and the \textit{glepn}53 FCI shell model calculation described in the text.}
    \label{tab:sr94glepn}
    \begin{tabular}{ c c c | c c | c c}
    \hline
        Excitation & \multicolumn{2}{c}{Experiment} & \multicolumn{2}{c}{UPN} & \multicolumn{2}{c}{XPN}\\
        & $J^\pi_i$ & $E_{x}$ & $J^\pi_i$ & $E_{x}$& $J^\pi_i$ & $E_{x}$\\
        \hline
        1 & $0^{+}_{1}$  & 0.000 & $0^{+}_{1}$&0.000 &$0^{+}_{1}$&0.000\\
        2 & $2^{+}_{1}$  & 0.837 & $2^{+}_{1}$&1.280 &$2^{+}_{1}$&1.087\\
        3 & $(3^{-}_{1})$& 1.926 & $0^{+}_{2}$&2.020 &$0^{+}_{2}$&1.903\\
        4 & $4^{+}_{1}$  & 2.146 & $3^{+}_{1}$&2.233 &$2^{+}_{1}$&2.314\\
        5 & $(2^{+}_{2})$& 2.271 & $2^{+}_{3}$&2.498 &$5^{-}_{3}$&2.494\\
        6 & $(3^{-}_{2})$& 2.414 & $0^{+}_{3}$&2.638 &$6^{-}_{3}$&2.542\\
        7 & $(4^{-}_{1})$& 2.614 & $5^{-}_{1}$&2.648 &$4^{-}_{1}$&2.566\\
        8 &   *          & 2.650 & $2^{+}_{3}$&2.663 &$4^{+}_{3}$&2.674\\
        9 & $4^{(+)}_{2}$& 2.704 & $4^{+}_{1}$&2.779 &$3^{+}_{1}$&2.757\\
        10&   *          & 2.711 & $4^{-}_{1}$&2.836 &$2^{+}_{1}$&2.788
    \end{tabular}
    \flushleft
    *Unknown spin assignment
\end{table}
The proton and neutron spaces and their dimensions in the \textit{glepn}53 model
space are:
\begin{align}
    &\pi^{10}(
    2p_{3/2}, 1f_{5/2}, 2p_{1/2}, 1g_{9/2}, 3s_{1/2}
    )_{146,144}
    \\
    &\nu^{6}(
    2d_{5/2}, 3s_{1/2}, 2d_{3/2}
    )_{142}.
\end{align}

\section{Applying PANASh}

Next, we can apply PANASh. There are two distinct strategies we can take. First,
we can use the same truncated model space described above~\eqref{eq:sr92ms}, and
use the PANASh truncation to further reduce the dimension. For example, for
$^{94}$Rb the $Z_v=9$ proton factors are computed in the proton-only part of the
single particle space~\eqref{spsrb941} with dimension 98,775. The $N_v=7$
neutron factors are computed in the neutron-only space with dimension 119.  The
advantage of this is we will reach a much higher excitation level under the same
computational limits. This strategy is not so useful for our needs since we only
need the $3^-$ ground state.  For the beta decay product $^{94}$Sr we need
levels up to around $8.5$ MeV, thousands of levels.

The second strategy is to calculate the proton and neutron factors in the
untruncated \textit{glepn}77 model space~\eqref{eq:glepn}, and to rely entirely
on the PANASh truncation. The main advantage of this approach is to include the
higher orbits which are fairly close in single-particle energy. The untruncated
M-scheme dimension of the full \textit{glepn} model space for $^{94}$Rb is
442~billion. The proton and neutron spaces and their dimensions are:
\begin{align}\label{eq:rb94facs}
    &\pi^9(
    2p_{3/2}, 1f_{5/2}, 2p_{1/2}, 1g_{9/2}, 2d_{5/2}, 3s_{1/2}, 2d_{3/2}
    )_{4,014,532}
    \\
    &\nu^{29}(
    2p_{3/2}, 1f_{5/2}, 2p_{1/2}, 1g_{9/2}, 2d_{5/2}, 3s_{1/2}, 2d_{3/2}
    )_{26,566}.
\end{align}

The M-scheme dimension of $^{94}$Sr in the \textit{glepn}77 model space is
10,177,374,468,286, or about $1.0 \cdot 10^{13}$. The proton and neutron factor
spaces and their dimensions are:
\begin{align}
    &\pi^{10}(
    2p_{3/2}, 1f_{5/2}, 2p_{1/2}, 1g_{9/2}, 2d_{5/2}, 3s_{1/2}, 2d_{3/2}
    )_{9,757,466}
    \\
    &\nu^{28}(
    2p_{3/2}, 1f_{5/2}, 2p_{1/2}, 1g_{9/2}, 2d_{5/2}, 3s_{1/2}, 2d_{3/2}
    )_{119,994}.
\end{align}

\begin{figure}[htb]
    \centering
    \includegraphics[width=0.8\textwidth]{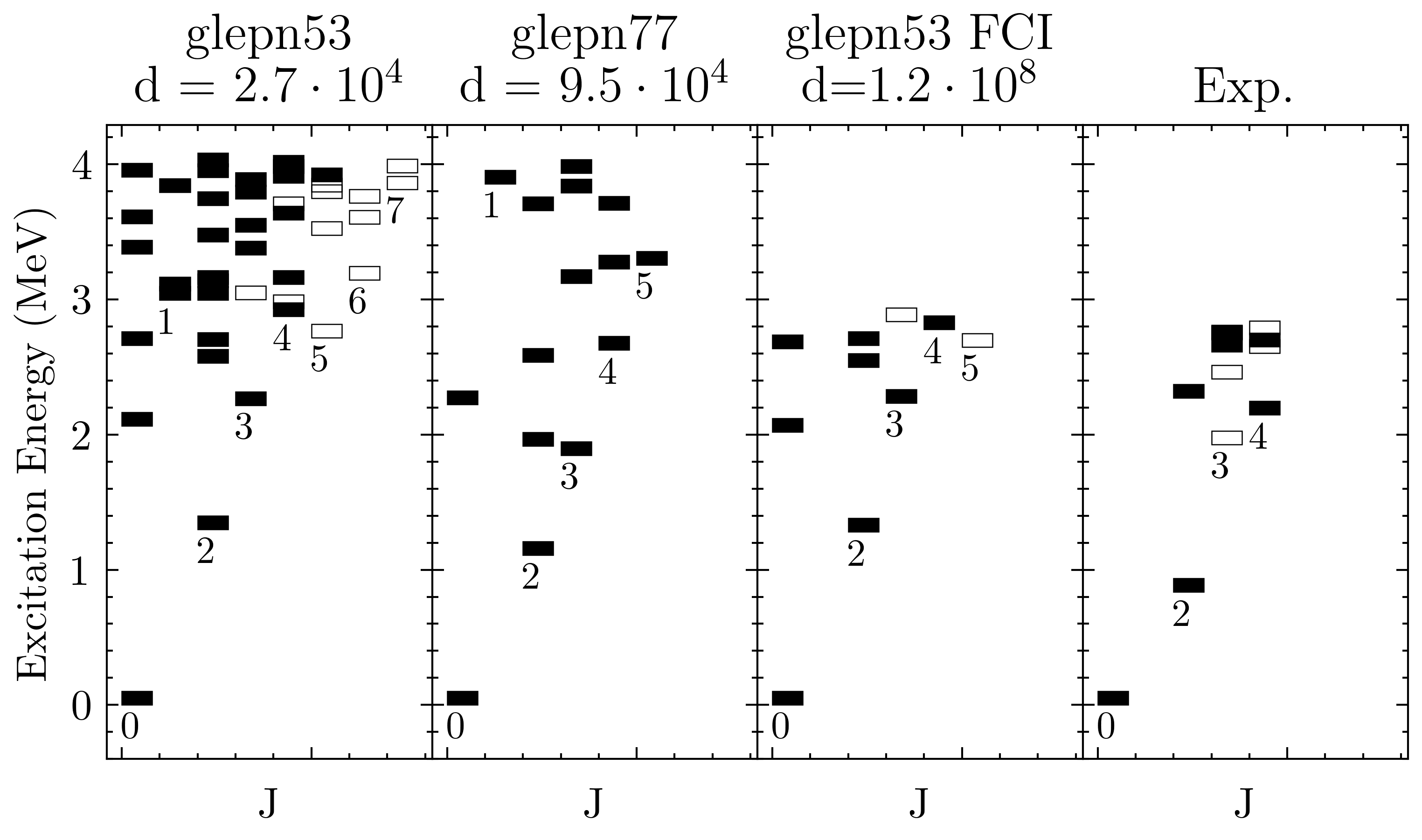}
    \caption[$^{94}$Sr levels from three different truncations]{Low-lying evels in $^{94}$Sr computed with three different truncation schemes, and compared to experiment. From left to right, the first two panels are PANASh calculations. \textit{glepn}53 uses 500 of 146k proton components and 142 of 142 neutron components. glepn77 uses 500 of 9.8 M proton components and 500 of 120k neutron components. Finally, \textit{glepn}53 FCI (untruncated model) uses the equivalent of all components for both protons and neutrons.}
    \label{fig:sr94levels}
\end{figure}

Figure~\ref{fig:sr94levels} shows a comparison of the low-lying states of
$^{94}$Sr computed with three different shell model truncations: (1) a PANASh
calculation with \textit{glepn}53 using 500 of 146k proton components and 142 of
142 neutron components, (2) a PANASh calculation with $glepn$77 using 500 of 9.8
M proton components and 500 of 120k neutron components, and finally (3) a FCI
calculation \textit{glepn}53 using the equivalent of all components for both
protons and neutrons. Also shown are the limited number of experimentally
observed levels. 
All three calculations reproduce the $2^+$ first excited state, and show some
variation of a deformed rotational spectra. All three predict a low-lying $3^+$
state where the experiment asigns a $3^-$ state. The experiment reporting the
parity of that state should be re-examined to investigate this discrepancy.
Between the two PANASh calculations, the \textit{glepn}53 model is showing a
much higher level density below 4 MeV. This could be an indication that the
space is more converged with the given fraction of basis components used in each
calculation.

We can use the methods of Chapter~\ref{ch:statistical} to compute the nuclear
level density (NLD) and gamma-ray strength functions (GSF) of $^{94}$Sr. In
principle these can both be used as inputs to our Hauser-Feshbach calculations.
However, the nuclear level densities obtained in our basis-reduced method do not
perform as well as other methods such as the Lanczos moments
method~\cite{ormand2020microscopic}. Instead, the real utility of our weak
entanglement approximation and the PANASh code is to calculate the gamma-ray
strength functions, which appear to be much more robust to basis reduction (see
Figure~\ref{figgsfld}). 

\begin{figure}[htb]
    \centering
    \includegraphics[width=0.8\textwidth]{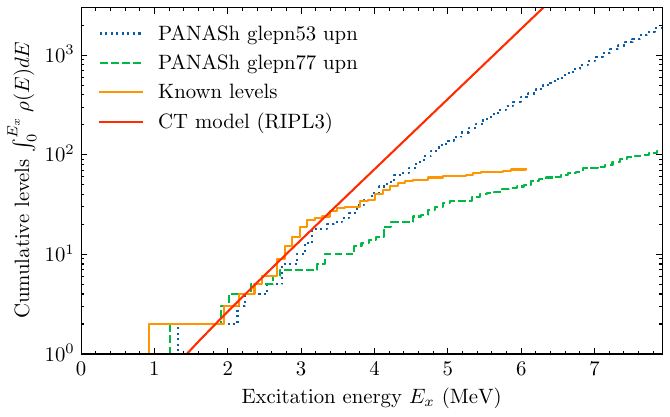}
    \caption[$^{94}$Sr shell model level density]{Cumulative number of levels in $^{94}$Sr as computed by the nuclear shell model calculations described in the text. \textit{glepn}53 uses 500 of 146 k proton components and 142 of 142 neutron components. \textit{glepn}77 uses 500 of 9.8 M proton components and 500 of 120 k neutron components. The constant temperature (CT) model was computed using recommended parameters from the RIPL-3 database~\cite{capote2009ripl}, which were fit to the known (measured) levels.}
    \label{fig:sr94leveldensity}
\end{figure}

We can still use the cumulative level density produced by our calculations as an
indicator of the convergence of many states by comparing to experimentally
measured levels. Figure~\ref{fig:sr94leveldensity} shows the nuclear level
densities for our PANASh \textit{glepn}53 with $m_p=500$, $m_n=142$ and
\textit{glepn}77 calculations with $m_p=500$, $m_n=500$.
Also plotted are the cumulative number of known (experimentally measured)
levels, and a constant temperature (CT) model with RIPL-3 parameters fit to the
same data~\cite{capote2009ripl}. Since the CT model agrees well with the data,
and we have reason to believe the truncated models will under-predict the level
density, we use the CT model as a reference. Both of our PANASh models agree
quite well with the data up to about 2.8 MeV, and then begin to deviate. 

\begin{figure}[htb]
    \centering
    \includegraphics[width=0.7\textwidth]{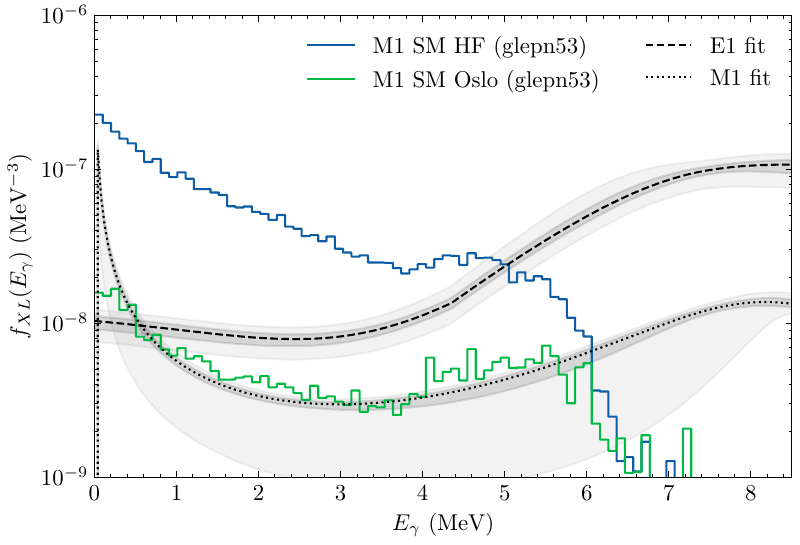}
    \caption[$^{94}$Sr shell model GSF]{Gamma-ray strength functions for $^{94}$Sr as computed by the nuclear shell model calculations described in the text. The shell model (SM) M1 gamma-ray strength functions are computed using the methods described in Chapter~\ref{ch:statistical}. In particular, I show both the Oslo-experiment formula from recent literature~\cite{frauendorf2022evolution,naqvi2019nuclear,larsen2018enhanced,brown2014large,schwengner2013lowenergy} and our proposed Hauser-Feshbach formula proposed in section~\ref{sec:newgsf}. The grey bands are the same calculations from Figure~\ref{fig:sr-gsf-fit} from the MCMC fit to experimental E1 data and M1 models.}
    \label{fig:sr94smgsf}
\end{figure}

Figure~\ref{fig:sr94smgsf} presents the shell model M1 gamma-ray strength
functions I calculated using the lowest 4,000 states of $^{94}$Sr in the
$glepn$53 model space with $f_p = 500/146k = 10^{-3}$ and $f_n = 142/142 = 1$.
This generated more than 1.3 million downward transitions, which were processed
into gamma-ray strength functions according to the methods of
Chapter~\ref{ch:statistical}. Also included are the phenomenological GSF models
(E1 and M1) which were fit to available data and global models in
section~\ref{sec:fitgsf}.
Two shell model gamma ray strength functions (M1) are shown. These are the two
formulas for the GSF discussed in~\ref{ch:statistical}: the Oslo-experiment
formula (M1 SM Oslo ($glepn$53)), and the proposed Hauser-Feshbach formula (M1
SM HF ($glepn$53)). Both use exactly the same set of shell model transition
probabilities, and the only difference lies in the formula used to take the sums
and averages.

The shell model GSF calculated using the Oslo-experiment formula
(equation~\eqref{eq:oslo}) shows excellent agreement with the phenomenological
model fit to agree with the global SMLO and D1M+QRPA models shown in
Figure~\ref{fig:sr-gsf-data}. This is expected because those models were
modified with a low-energy enhancement to match established M1 shell model
calculations~\cite{goriely2018gognyhfb}. As discussed in
Section~\ref{sec:newgsf}, however, this may not be the correct form of the GSF
to use in Hauser-Feshbach calculations. If our proposed
formula~\eqref{eq:gsfhf}, plotted as ``M1 SM HF $glepn$53'' turns out to be the
correct one, then Figure~\ref{fig:sr94smgsf} shows how significant the
modification to the GSF could be. 

\begin{figure}[htb]
    \centering
    \includegraphics[width=0.7\textwidth]{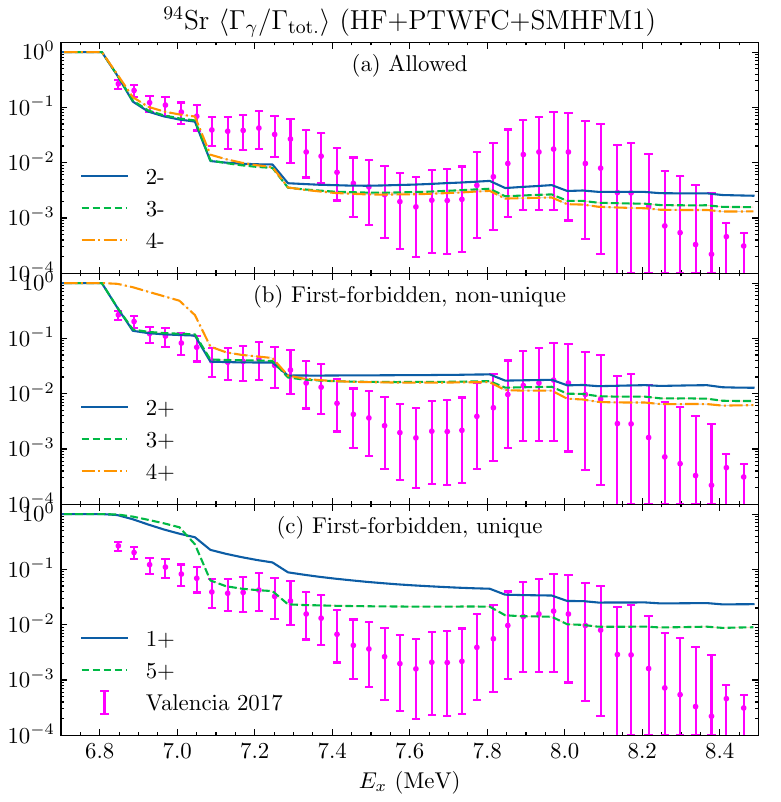}
    \caption[BDNE with shell model GSF]{Same as Figure~\ref{fig:singleforb} except the M1 GSF is replaced with the shell model GSF ``M1 SM HF ($glepn$53)'' shown in Figure~\ref{fig:sr94smgsf}. Compared to calculations performed with the published M1 GSF based on the Oslo-measurement formula, calculations performed with the proposed GSF greatly enhance the gamma emission in $^{94}$Sr.}
    \label{fig:forbsm}
\end{figure}

The next step is to use this M1 SM GSF in the Hauser-Feshbach calculation to see
how it affects the BDNE of $^{94}$Rb. I repeated the calculations described in
section~\ref{sec:forbiddenWE}: I use the same E1 GSF parameters as before, but
replace the phenomonological M1 GSF with the microscopic M1 GSF computed with
the shell model. I run the HF decays from each group of spin-parity combinations
for allowed and forbidden decay, and finally I apply the PTWFC factors. The
results are shown in Figure~\ref{fig:forbsm}.
The results are promising. The allowed decays are now consistent with the
experimental error bars everywhere except between 7.1 MeV and 7.4 MeV, whereas
with the previous GSF the discrepancy was between 6.9 MeV and 7.5 MeV
(Figure~\ref{fig:singleforb}). The agreement for the allowed decays is also
improved across the entire energy range. Overall, the effect is to increase the
agreement of the statistical model with the data, and to reduce the need for
changes to the forbidden decay contribution.

In summary, a change to the definition of the shell model gamma ray strength
function proposed in Chapter~\ref{ch:statistical}, if validated, explains most
of the remaining discrepancy between the statistical model and the measured
beta-delayed gamma emission. This would support hypothesis 1 given in
Chapter~\ref{ch:betaintro} and would reduce the contributions required from
forbidden decays to make up the difference (hypothsis 2). Further investigation
is needed on both fronts: a rigorous test of microscopic gamma-ray strength
functions for or against the proposed modification, and a microscopic
calculation of the contribution from forbidden beta decays. These are beyond the
scope of this dissertation, but a path forward is discussed in the next chapter.

\chapter{Summary and Outlook}\label{ch:conclusion}

The objective of this final part of the dissertation has been to improve our
understanding of beta-delayed neutron emission, using the decay of $^{94}$Rb as
a case study. 

I have successfully combined the nuclear shell model methods from
Part~\ref{part1} with the statistical nuclear reaction methods from
Part~\ref{part2}. This has enabled a treatment of beta delayed neutron emission
by directly interfacing shell model structure calculations with a
Hauser-Feshbach reaction code. Along the way, I introduce a new method for
implementing Porter-Thomas width fluctuations of neutron widths, which to my
knowledge is a unique approach and generally applicable. This effect is
important for proper treatment of gamma emission above the neutron emission
threshold and can increase the gamma emission probability by two order of
magnitude. I intent to work with developers of the {\tt YAHFC} HF code to
implement these corrections in their code.

Additionally, the newly proposed form of the microscopic gamma-ray strength
function from Chapter~\ref{ch:statistical} greatly improves the statistical
model's ability to reproduce the data of Valencia et
al.~\cite{valencia2017total}. Further work is required to test this new proposal
before a final conclusion can be made. If this new method for determining gamma
ray strength functions turns out to be valid, it will have significant impact on
other areas of nuclear reactions. In particular, neutron capture reactions will
be greatly enhanced, with important implications for astrophysical simulations.
These findings support hypothesis 1: that the gamma-ray strength function is
stronger than previously assumed. However, this does not completely resolve the
discrepancy. The analysis presented in Chapter~\ref{ch:results2} suggests that
it must be combined with hypothesis 2: that there is some forbidden decay
strength, which I have shown would enhance the emission of beta-delayed gammas
and reduce the model discrepancy. To make a final conclusion on this, further
investigation is required.

These developments and the case study of beta-delayed neutron emission of
$^{94}$Rb have demonstrated the potential for a unified approach combining
nuclear structure and statistical nuclear reactions relying on advanced shell
model basis reduction methods. The shell model calculations performed for these
nuclear structure inputs were made possible using basis-reduction techniques in
Part~\ref{part1}, and I have made significant progress towards a fully
microscopic description of the relevant nuclear structure.  In the rest of this
chapter, I will detail ongoing and future work that will continue this effort,
including thorough investigations of hypotheses 2 and 3.

\section{\texorpdfstring{$^{94}$Rb}{Rb-94} to \texorpdfstring{$^{94}$Sr}{Sr-94} beta decay distribution}

All calculations of the $\gamma$ and neutron total widths in the previous
chapters have assumed that the compound nucleus ($^{94}$Sr) is populated by beta
decay with states of energy $E_x$, spin $J$, and parity $\pi$. We selected
specific $J,\pi$ combinations to model corresponding to particular types of beta
decay transitions (allowed, forbidden, etc.). This dependence can be expressed
as $\Gamma(E_x, J, \pi)$. In an actual beta decay, the distribution of the
states populated, $F(E_x, J, \pi)$, will determine the actual total widths by
the relation:
\begin{equation}
    \Gamma(E_x) = \sum_{J,\pi} F(E_x, J, \pi) \Gamma(E_x, J, \pi),
\end{equation}
where $\sum_{J,\pi} F(E_x, J, \pi) =1$.  To calculate the distribution of spins
and parities $F(E_x, J, \pi)$ populated in $^{94}$Sr following the beta decay of
$^{94}$Rb, one would use the formalism discussed in
section~\ref{sec:spinparbeta}.  We have left this to future work for two
reasons.

First, the distribution of spin-parity combinations accessible by allowed decays
(Fermi and Gamow-Teller) shows very little dependence on the spins. This means
that determining the exact distribution of the allowed decays will not provide
any additional insight. However, if we wanted to calculate this distribution, we
would also need to expand the single-particle model space beyond $glepn$53.
Essentially, the $glepn$53 proton and neutron single particle states are
orthogonal below 9 MeV. The only orbital shared between the proton and neutron
subspaces is the $3s_{1/2}$. (See Figure~\ref{fig:rb94glepn3-occ}.) A neutron
can only transfer to this orbit by allowed decay if the transition is Fermi
($\Delta J=0$ and no spin change). Our shell model calculations show very little
occupation of this orbit in $^{94}$Sr in the window of interest up to 8.5 MeV,
which is not surprising considering the 9 MeV gap between the $2p_{3/2}$ and
$2d_{5/2}$ proton single particle states. 

The most straightforward remedy would be to use the full $glepn$77 space. But if
this turns out to be too costly even with the PANASh basis reduction, $glepn$57
may also prove fruitful. This model space would keep the proton space unchanged
and open up the lower 4 neutron orbits. The approach is supported by evidence
that Gamow-Teller transitions in this region proceed through the decay of a
neutron in the $^{78}$Ni-core~\cite{madurga2016evidence}.

The second reason for postponing this calculation is that the formalism required
to properly treat forbidden decays is beyond the scope of this work. It requires
implementation of:
\begin{enumerate}
    \item additional momentum-dependent electroweak operators
    \item modification of some operators by perturbation from the charge-distribution of the nucleus
    \item careful treatment of the small parameters which are, in addition to the lepton momenta, the electron rest mass, the electron kinetic energy, and $\alpha Z$, which for rubidium is $37/137\approx0.27$
\end{enumerate}
Nonetheless, in Chapter~\ref{ch:forbidden} I have aggregated the necessary
formalism, constants, and approximations. Importantly, I have expressed the
general energy-dependent shape factor $C(W)$ in terms of electroweak operators
from Chapter~\ref{ch:darkmatter}. This means that the core subroutiens from the
{\tt dmscatter} can be reused in a new code capable of computing high-precision
beta decay transition probabilities for medium to heavy mass nuclei.

\section{Beta decay selectivity: compound nuclear versus direct reactions}

The final \textit{hypothesis. 3: Beta decay does not lead to a compound nucleus}
can be tested within the framework of the nuclear shell model by analyzing
correlations between states populated by beta decay and their electromagnetic
decay properties. 

In order for a compound nucleus to form, it must evolve from some asymptotic
initial state with special structure (e.g. a nuclear ground state plus a plane
wave projectile, or simply a nuclear ground state in the case of beta decay) to
a randomized, statistical state with very low probability for one particular
nuclear configuration.  When this is not the case, and only a small number of
degrees of freedom are excited in the target nucleus, we are dealing with a
direct reaction process. This can be the case if there is a strong overlap
between the asymptotic initial state and (through an electromagnetic transition)
a low-lying state in the $A+1$ system~\cite{xu2012systematic}.  Statistical
reaction codes describe the intermediate process between direct and compound
nucleus processes in the context of pre-equilibrium
decay~\cite{gadioli1992preequilibrium}. This process is modeled using an exiton
model~\cite{ribansk1973preequilibrium, gadioli1992preequilibrium,
ormand2021monte}: the first configurations of neutron capture are imagined as a
one-particle excitation of the $A+1$ system. Two-body interactions then evolve
this state adiabatically to configurations with more and more $n+1$-particle
$n$-hole configurations, until the energy of the incoming neutron is evenly
spread amongst all nucleons. There is a chance for one nucleon to escape at each
step in the process, hence ``pre-equilibrium emission'', with the probability
declining as the energy is distributed amongst the nucleons  At the end of the
pre-equilibrium process, the system reaches equilibrium: a compound nuclear
state. 

By using Hauser-Feshbach theory to describe beta-delayed neutron emission, and
decay of beta decay products in general, we are implicitly assuming this
transition from the special structure of the asymptotic initial state to a
statistical, equilibrated compound nucleus. In the case of beta decay, the
initial state is even simpler than the asymptotic state of neutron capture: it
is a nuclear ground state. The beta decay transition operators also have
relatively simple structure, and can appear as one-particle one-hole excitations
in the final state nucleus. This raises the possibility that (1) beta decay may
selectively populate states with simple particle-hole structure, (2) these
states may have especially strong electromagnetic character, so that (3) the
beta decay products may decay by a process more analogous to direct reactions
than to compound nuclear reactions.  If this is the case, then it would point to
a non-statistical nature of beta-delayed neutron emission. This is known to be
the case for at least some systems near closed
shells~\cite{grzywacz2022evidence, heideman2023evidence}.

The shell model can test this idea. The beta decay transition probabilities can
be represented as a transition matrix $F_{f i}$ where $i$ is the ground state in
$^{94}$Rb and $f$ are all possible final states in $^{94}$Sr. The matrix
elements $F_{f i}$ are simply the transition probabilities given by
equation~\eqref{eq:betadecaytransprob}. We would then matrix multiply this with
the matrix $G_{f' i'}$ of gamma-decay transition probabilities given by
equation~\eqref{eq:emtransprob} to obtain the total probability of beta-delayed
gamma decay to final states $f'$ in $^{94}$Sr:
\begin{equation}\label{eq:bdgeprob}
    P_{f' i}^{(\gamma)} = \sum_f\delta_{i'f} G_{f' i'}  F_{f i}.
\end{equation}
This is the probability of beta-delayed gamma emission in the absence of other
decay channels. Most notably it omits competition with neutron emission.
However, if $P_{f' i}^{(\gamma)}$ is highly localized to a small number of final
states $f'$, that would indicate strong correlations between states populated by
beta decay and states with strong electromagnetic collectivity. This alone would
support the possibilities (1) and (2) from the previous paragraph.  To
investigate point (3), one could estimate the mixing of these selective states
with nearby states via the Hamiltonian two-body matrix elements $\hat
V_{\text{2b}}$:
\begin{equation}
    \text{two-body mixing} = \rho(E_{f'} + \delta E)|\langle (\Psi_{f'} + \delta E) | \hat V_{\text{2b}} | \Psi_{f'} \rangle |^2 ,
\end{equation}
where $\rho(E_{f'} + \delta E)$ is the density of states that can be reached by the two-body matrix elements.
If these two-body mixing amplitudes are strong compared to the $P_{f' i}^{(\gamma)}$ matrix elements, then formation of compound nuclear states is likely.

\section{Shell model uncertainty quantification}

Another avenue to improve this analysis is to account for the uncertainty in the
nuclear shell model. Efforts to do uncertainty quantification (UQ) with the
nuclear shell model is a relatively new
venture~\cite{fox2020uncertainty,fox2023uncertainty}. I expect the future of
shell model uncertainty quantification will begin at interaction creation. For
example, MCMC methods could be applied when fitting phenomenological
interactions to observables, whether that be with direct shell model methods or
model emulators. Having an uncertainty quantified shell model interaction would
make UQ of observables like the GSF straightforward.

\section{Discrete branching ratios}

Our approach so far has been to use the shell model to compute the statistical
behaviour of the decaying nucleus by computing averages over many branching
ratios. This inevitably introduces some approximation because it ignores
correlations and the distribution of individual widths that give rise to
Porter-Thomas fluctuations. Furthermore, it is an artificial restriction within
the framework of the nuclear shell model.

An alternative approach is to use the shell model to compute the branching
ratios of all levels (simply a matter of normalizing the transition
probabilities). This would allow seamless integration with a Monte Carlo Hauser
Feshbach codes like {\tt YAHFC} which can read-in discrete levels and branching
ratios. From the HF code perspective, we would treat the shell model levels and
branching ratios as if they were experimentally measured levels. Of course,
known levels and branching ratios should be used first where available.

\chapter{Future work: Higher Order Corrections to Beta Decay}\label{ch:forbidden}

This chapter reviews and aggregates the theory necessary for calculating higher
order corrections to nuclear beta decay using the shell model. 

The definitive text on beta decay formalism is the book by Behrens and Burhing
\cite{behrens1982electron}, a 600-page treatise on the subject. For some time,
the only competing formalism was that of Holstein
\cite{holstein1974electromagnetic}. In a recent review of the subject by Hayen
et al. \cite{hayen2018high}, the two formalisms are compared. To summarize,
Behrens and Buhring provide the more complete and rigorous treatment, while
Holstein's treatment benefits from its more transparent presentation of
different terms - yet is ultimately hindered by its approximations. Some effects
like Coulomb corrections need to be added back in, which confuses the
interaction of various small terms. I therefore adopt the formalism of Behrens
and Buhring. 

In this chapter I (1) present the main results relevant for first forbidden
decay of medium-mass nuclei to first order, and (2) express the relevant nuclear
operators in terms of those of Chapter~\ref{ch:darkmatter}: the search for dark
matter. In this way, I have prepared the way for implementation of a new code to
calculate forbidden bet decay transition probabilities using our existing shell
model framework.

\section{Weak interaction}

Assuming a pure vector plus axial-vector current, the beta decay Hamiltonian
density can be written as \cite{behrens1982electron}:
\begin{equation}
    H_\beta = -\frac{G_\beta}{\sqrt{2}}
      \left [ J^\dagger_\mu(x)L_\mu(x) + h.c. \right ],
\end{equation}
where $G_\beta$ is the coupling constant of a single nucleon, $J_\mu(x)$ is the
nuclear current,
\begin{equation}
    J^\dagger_\mu(x) = i\bar \psi_p(x)\gamma_\mu(1+g_A \gamma_5)\psi_n(x),
\end{equation}
and the lepton current is:
\begin{equation}
    L_\mu(x) = i\bar \psi_{\nu_e}\gamma_\mu (1+\gamma_5)\psi_e(x).
\end{equation}
$\gamma_\lambda$ are Dirac matrices. The field operators $\psi(x)$ can be
written in terms of plane waves of momentum creation and annihilation operators.

The nuclear current must recieve special treatment due to a number of
theoretical challenges due to the strong force:
\begin{enumerate}
    \item The nucleons in a nucleus are not plane waves, but bound states
    \item Many body effects complicate the Hamiltonian, adding additional terms 
\end{enumerate}
The following generalization is therefore adopted:
\begin{equation}
    J^\dagger_\mu(x) = \bra{f} V_\mu(x) + A_\mu(x) \ket{i}
    = e^{i(p_i-p_f)x}\bra{f} V_\mu(0) + A_\mu(0) \ket{i},
\end{equation}
where the second equality is due to translational invariance of the interaction. 

The next development is to make a multipole expansion of the interaction.

\section{Multipole expansion}

A well known expansion is a plane wave in terms of spherical functions:
\begin{equation}
    e^{i\bm q \cdot \bm r}
      = 4\pi \sum_{LM} (i)^Lj_L(\bm q \cdot \bm r) Y_L^{M*}(\hat q)Y_L^M(\hat r).
\end{equation}
The spherical Bessel functions have the expansion:
\begin{equation}
    j_L(qr) = \frac{(qr)^L}{(2L+1)!!}
    \sum_{n=0} \frac{(-1)^n(2L+1)!!}{(2n)!!(2L+2n+1)!!}(qr)^{2n}.
\end{equation}
The first two terms are:
\begin{equation}
    j_L(qr) = \frac{(qr)^L}{(2L+1)!!}
    \left(1 - \frac{(qr)^2}{2(2L+3)}+...\right ).
\end{equation}
I have included a plot of the spherical Bessel functions in figure \ref{fig:
jn}.

\begin{figure}
    \centering
    \includegraphics[width=.5\textwidth]{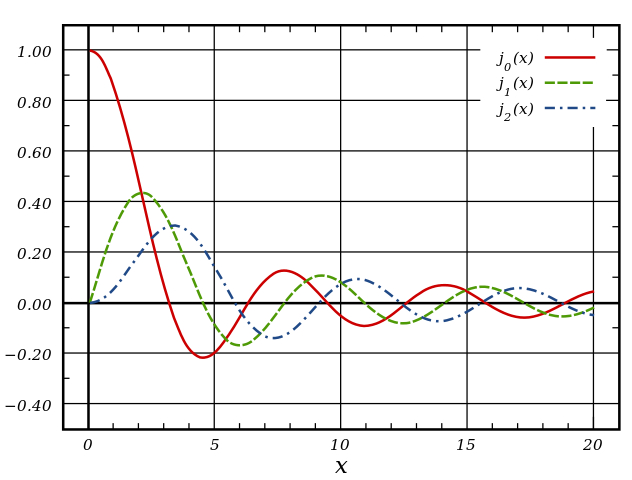}
    \caption{The first few spherical Bessel functions $j_L(x)$. }
    \label{fig: jn}
\end{figure}

Stech and Schulke \cite{stech1964nuclear, schulke1964nuclear} first introduced
such an expansion for beta decay:
\begin{align}
        \bra{i}V_0(0)+A_0(0)\ket{i} &= 
          \sum_{LM}(-1)^{J_f-M_f}[J_i]\sqrt{4\pi}\\
          &\times
          \begin{pmatrix}
              J_f & L & J_i \\
              -M_f & M & M_i
          \end{pmatrix}
          Y_{L}^{*M}(\hat q) \frac{(qR)^L}{(2L+1)!!} F_{L}(q^2)\\ \bra{i}\vec
        V(0)+ \vec A(0)\ket{i} &= \sum_{KLM}(-1)^{J_f-M_f}[J_i]\sqrt{4\pi}\\
                               &\times \begin{pmatrix}
              J_f & K & J_i \\
              -M_f & M & M_i
          \end{pmatrix}
          \vec Y_{KL}^{*M}(\hat q) \frac{(qR)^L}{(2L+1)!!} F_{KL}(q^2),
      \end{align} where the form factors $F_L(q^2)$ and $F_{KL}(q^2)$ are
      related to reduced matrix elements of the interaction. They have the form:
\begin{equation}\begin{split}
    F_L(q^2) &= \sqrt{4\pi}[J_i]^{-1}\frac{(2L+1)!!}{(qR)^L}
    \\&\times \bra{\Psi_f}|\sum_k i^Lj_L(qx_k)Y_L(\hat x_k)
    \left [1+\frac{g_A}{2m_pi}\vec \nabla_k\cdot\vec\sigma_k\right ]\tau^k_+|\ket{\Psi_i},
\end{split}\end{equation}
\begin{equation}
    \begin{split}
        F_{KL}(q^2) &= \sqrt{4\pi}[J_i]^{-1}\frac{(2L+1)!!}{(qR)^L}
        \\&\times  
        \bra{\Psi_f} | \Bigg \{ 
        \sum_k i^Lj_L(qx_k)\vec Y_{KL}(\hat x_k) 
        \left[\frac{1}{2m_pi}\vec\nabla_k+g_A\vec\sigma_k\right]\tau^k_+
        \\ & + i\sqrt{6}\sum_j (-1)^{L-K}[j]C(1jL|00)
        \begin{Bmatrix}
            1 & 1 & 1\\
            j & L & K
        \end{Bmatrix}
        \\ &\times \sum_k q j_j(qx_k)(i)^j\vec Y_{Kj}(\hat x_k)\cdot
        \Big( \frac{\mu}{2m_pi}\sigma_k\Big)\tau^k_+
        \Bigg \} | \ket{\Psi_i}.
    \end{split}
\end{equation}
By an intermediate step not shown, irreducible tensor operators are substituted,
adding an index to the form factors:
\begin{equation}
    F_{KLs} = \begin{cases}
        F_L\delta_{KL}, & s=0\\
        F_{KL}, & s=1.
    \end{cases}
\end{equation} The form factor coefficients can be then expanded in power of
(qR) as:
\begin{equation}
    F_{KLs}(\bm q^2) = 
    \sum_n \frac{(-1)^n(2L+1)!!}{(2n)!!(2L+2n+1)!!} (qR)^{2n}F^{(n)}_{KLs}.
\end{equation}
Usually $qR << 1$, and so one can truncate the series:
\begin{equation}
    F_{KLs}(\bm q^2) = F_{KLs}^{(0)}
    - \frac{(qR)^2}{2(2L+3)}F^{(1)}_{KLs} + ...
\end{equation}
For light cases, only the first term need be retained. But for large-Z systems
\cite{stech1964nuclear}, 
\begin{equation}
    qR \sim W_0R + \frac{3}{2}{\alpha Z},
\end{equation}
and so the second term in the expansion may also be needed.

\section{Behrens and Buhring \texorpdfstring{$M_K(k_e,k_\nu)$}{Mkkekn} and
\texorpdfstring{$m_K(k_e,k_\nu)$}{mkkekn}}

The shape factor $C(W)$ is a sum of terms $M_K(k_e,k_\nu)$ and $m_K(k_e,k_\nu)$,
which I denote as $M_{K,k_e,k_\nu}$ and $m_{K,k_e,k_\nu}$:
\begin{equation}
    C(W) = \sum_{k_e,k_\nu,K}\lambda_{k_e}
    \left[ M_{K,k_e,k_\nu}^2+m_{K,k_e,k_\nu}^2-\frac{2\gamma_{k_e}}{k_eW}M_{K,k_e,k_nu}m_{K,k_e,k_\nu}\right].
\end{equation}
These $M_{K,k_e,k_\nu}$ and $m_{K,k_e,k_\nu}$ quantities are functions of the
(shape) form factors $F_{KLs}^{(N)}$.  The indices $k_e$ and $k_\nu$
($k=1,2,3,...)$ are for the momentum expansions of the electron and neutrino,
respectively. The index $K$ is the order of forbiddeness of the transition. The
most dominant terms are those with the lowest $K = K_{min}, K_{min}+1$; $K_{min}
= \Delta J$, and the lowest $k_e$ and $k_\nu$:
\begin{align}
    k_e + k_\nu = K + 1, K+2.    
\end{align}
The leading order terms are the well-known Fermi ($J^{\Delta \pi} = 0^+$), 
\begin{equation}
    M_{0,1,1} = \ ^VF^{(0)}_{000};
\end{equation}
Gamow-Teller ($J^{\Delta \pi} = 0^+,1^+$):
\begin{equation}
    M_{1,1,1} = - ^AF_{101}^{(0)};
\end{equation}
first-forbidden non-unique ($J^{\Delta \pi} = 0^-, 1^-$):
\begin{align}
    M_{0,1,1} &= \ ^AF_{000}^{(0)} - \frac{1}{3}\alpha Z
    \ ^AF_{011}^{(0)}(1,1,1,1) 
    -\frac{1}{3}W_0R\ ^AF_{011}^{(0)}\\
    m_{0,1,1} &= -\frac{1}{3}m_eR\ ^AF_{011}^{(0)}
\end{align}
and first-forbidden unique ($J^{\Delta \pi} = 2^-$):
\begin{align}
  M_{2,1,2} &= -\frac{1}{3}p_\nu R\ ^AF_{211}^{(0)} \\    
  M_{2,2,1} &= -\frac{1}{3}p_e R\ ^AF_{211}^{(0)}.
\end{align}
We have the Coulomb function ratio:
\begin{equation}
    \lambda_{k_e} = \frac{f_{k_e-1}(Z,W)}{f_0(Z,W)},
\end{equation}
as a function of the generalized Fermi function:
\begin{equation}
\begin{split}
    f_{k_e-1}(Z,W) = 4^{k_e-1}(2k_e)(k_e+\gamma_{k_e})
    [(2k_e-1)!!]^2(2(W^2-1)^{1/2}R/\hbar)^{2(\gamma_{k_e}-k_e)}\\
    \times
    \left(\frac{|\Gamma(\gamma_{k_e}+iy)|}{\Gamma(1+2\gamma_{k_e})} \right)^2
\end{split}
\end{equation} The helper functions used are $\gamma_{k_e} = [k_e^2-(\alpha
Z)^2]^{1/2}$ and $y = \frac{\alpha Z W}{pc}$.  Besides
\cite{behrens1971nuclear,behrens1982electron}, the full expressions for $M$ and
$m$ are reproduced in \cite{haaranen2017spectrumshape}.

The general approach to calculations using the BB formalism is to identify the
relevant approximations one can take for the nucleus of interest (e.g. infinite
mass, or small Z approximations), then throw out the corresponding small terms.

\subsection{Form factor integral forms}

Additional notation is used to as a shorthand for integrals correcting the
nuclear form factors for the nuclear charge distribution. We define form factor
coefficients \cite{behrens1971nuclear}: 
\begin{equation}\label{eq: Ftransform}
    F_{KLs}^{(N)}(k_e,m,n,\rho)
    =\int_0^\infty J(q)F_{KLs}(q^2)q^2dq,
\end{equation}
where
\begin{equation}
    J(q) = \frac{2}{\pi}\frac{(qR)^L}{(2L+1)!!}
    \int_0^\infty \left ( \frac{r}{R}\right )^{L+2N} I(k_e, m, n, \rho, r)j_L(qr)r^2dr.
\end{equation}
The quantities $I(k_e, m, n, \rho; r)$ are lengthy functions of the radial
coordinate $r$ and the nuclear radius parameter $R$.  When $\rho=0$
(equivalently $Z=0$), $I(k_e, m, n, \rho=0; r)=1$. As an example of the type of
functions $I$ take, in the case of a uniform charge distribution, 
\begin{equation}
    I(k,1,1,1; r) = 
    \begin{cases}
        \frac{3}{2}-\frac{2k+1}{2(2k+3)}\left(\frac{r}{R}\right )^2, & 0\leq r \leq R \\
        \frac{2k+1}{2k}\frac{R}{r}- \frac{3}{2k(2k+3)}\left(\frac{R}{r}\right )^{2k+1} & R \leq r.
    \end{cases}
\end{equation} BB tabulate these functions for various charge distribution
models.

\subsection{Relation between Behrens and Buhring and CLEM operators} \label{sec:
BBtoCLEM}

Modern EFT theories interested in electroweak forces (e.g.
\cite{gorton2023dmscatter}) have used the formalism following Walecka (e.g. see
\cite{donnelly1979multipole}), which I refer to as the CLEM (Coulomb,
longitudinal, transverse-electric, and transverse-magnetic) operators.  Behrens
and Buhring (BB) \cite{behrens1982electron} provide the relation between the two
multipole expansions, which I will repeat here in the notation of
\cite{donnelly1979multipole}.

The BB form factors with the impulse approximation in terms of nuclear matrix
elements is expressed as: \begin{equation}
    F_{JLs}(\bm q^2) = (-1)^{J-L}\mathcal{M}_{JLs}(\bm q^2).
\end{equation}

The multipole operators of Walecka being the Coulomb, longitudinal,
transverse-electric, and transverse-magnetic are all defined in terms of the
spherical Bessel functions, spherical harmonics, and vector spherical harmonics
\cite{donnelly1979multipole}:
\begin{align}
    M_J^{M_J}(q\bm x) &\equiv j_J(qx)Y_J^{M_J}(\Omega_x),\\
    \bf M_{JL}^{M_J}(q\bf x)&\equiv j_L(qx)\bm Y_{JL1}^{M_J}(\Omega_x).
\end{align}
We have, in terms of the vector and axial-vector currents
$\hat{\bm{\mathcal{J}}}=\bm{\hat{V}}+\bm{\hat{A}}$ \cite{behrens1982electron},
with $q=|\bm q|$,
\begin{align}
\hat C_J^M(q) &= 
  \int d\bm x M_J^{M_J}\hat{\mathcal{J}}_0(\bm x)\\
\hat L_J^{M_J}(q) &= 
  \int d\bm x [\frac{i}{q}\nabla M_J^{M_J}(q\bm x)]\cdot\hat{\bm{\mathcal{J}}}(\bm x) \\
\hat E_J^{M_J}(q) &= 
  \int d\bm x [\frac{1}{q}\nabla\times\bm M_{JJ}^{M_J}(q\bm x)]\cdot \hat{\bm{\mathcal{J}}}(\bm x) \\
\hat M_J^{M_J}(q) &= 
  \int d\bm x \bm M_{JJ}^{M_J}(q\bm x)\cdot \hat{\bm{\mathcal{J}}}(\bm x).
\end{align}
The relations to the BB form factors $F_{JLs}(\bm q^2)$ are (Eqs. (9.74) -
(9.77) in \cite{behrens1982electron}):
\begin{align}\label{waleckatransorm}
    \bra{J_f} |i^J \hat C_J | \ket{J_i} &= 
      \sqrt{\frac{2J_i+1}{4\pi}}
      \frac{(qR)^J}{(2J+1)!!} F_{JJ0}(\bm q^2) \\
    \bra{J_f}|i^J\hat L_{J} |\ket{J_i} &= 
      -\sqrt{\frac{2J_i+1}{4\pi}}
      \Bigg \{ \frac{(qR)^{J-1}}{(2J-1)!!} \sqrt{\frac{J}{2J+1}}F_{J,J-1,1}(\bm q^2) \\
      &\ \ - \frac{(qR)^{J+1}}{(2J+3)!!} \sqrt{\frac{J+1}{2J+1}}F_{J,J+1,1}(\bm q^2)\Bigg\} \\
    \bra{J_f}|i^J\hat E_J|\ket{J_i} &=
      -\sqrt{\frac{2J_i+1}{4\pi}}\Bigg\{ \frac{(qR)^{J-1}}{(2J-1)!!}\sqrt{\frac{J+1}{2J+1}}F_{J,J-1,1}(\bm q^2)\\
      & + \frac{(qR)^{J+1}}{(2J+3)!!}\sqrt{\frac{J}{2J+1}}F_{J,J+1,1}(\bm q^2)\Bigg \} \\
    \bra{J_f}|i^J \hat M_J | \ket{J_i} &= 
      \sqrt{\frac{2J_i+1}{4\pi}}\frac{(qR)^J}{(2J+1)!!}F_{JJ1}(\bm q^2).
    \label{waleckatransormend}
\end{align}
Note that the $i^J$ and $i^{K-1}$ factors on the LHS is needed if single
particle wave functions on both sides are used.

To use the single-particle matrix elements from Donnelly and Haxton
\cite{donnelly1979multipole}, we will want to invert the relations of
\eqref{waleckatransorm}-\eqref{waleckatransormend}.

\begin{align}\label{FtoCLEM}
F_{JJ0}(\bm q^2) & = \sqrt{4\pi} [J_i]^{-1} \frac{(2J+1)!!}{(qR)^J} 
    \bra{J_f} |i^J \hat C_J | \ket{J_i}  \\
F_{J,J-1,1} (\bm q^2) & =
    - \sqrt{4\pi}[J_i]^{-1}\frac{(2J+1)!!}{(qR)^{J-1}}
    \Big[ \sqrt{\frac{J}{2J+1}}\bra{J_f}|i^J\hat L_{J} |\ket{J_i} \\
    &\quad + \sqrt{\frac{J+1}{2J+1}}\bra{J_f}|i^J\hat E_J|\ket{J_i} \Big]\\
F_{J,J+1,1} (\bm q^2) & =
    - \sqrt{4\pi}[J_i]^{-1}\frac{(2J+1)!!}{(qR)^{J+1}}
    \Big[ \sqrt{\frac{J+1}{2J+1}}\bra{J_f}|i^J\hat L_{J} |\ket{J_i} \\
    &\quad - \sqrt{\frac{J}{2J+1}}\bra{J_f}|i^J\hat E_J|\ket{J_i} \Big]\\    
F_{JJ1}(\bm q^2) &= \sqrt{4\pi} [J_i]^{-1} \frac{(2J+1)!!}{(qR)^J}  
    \bra{J_f}|i^J \hat M_J | \ket{J_i}.
\end{align}

\section{Matrix elements of the CLEM operators}

The seven basic electroweak operators $M$, $\Delta$, $\Delta'$, $\Sigma$,
$\Sigma'$, $\Sigma''$, and $\Omega$ can be used in a harmonic oscillator basis
to obtain closed-form matrix elements of such transitions.  And, since the weak
interaction density is related to the electromagnetic interaction density, a
common choice is to use the Coulomb, Longitudinal, Electric, and Magnetic
operators from standard multipole analysis of, e.g. electron scattering on
nuclei \cite{donnelly1975electron}. (Conserved-vector-current (CVC) theory tells
us that the matrix elements in the weak processes due to vector current are
identical to those in the electromagnetic process.) In this section I will
restate these expressions, while realizing them with relevant values to this
study.

The relevant equations from Donnelly and Haxton \cite{donnelly1979multipole} are
(20a-g), which I will first list, and then digest. Other references are
\cite{oconnell1972semileptonic,donnelly1979multipole}.

\subsubsection{Vector (General)}

\begin{align}
    C_{JM_J;TM_T}(qr) &=
        F_1^{(T)}M_J^{M_J}(qr)I_T^{M_T}\\
    L_{JM_J;TM_T}(qr) &= 
        \frac{q_0}{q}C_{JM_J;TM_T}(qr) \\
    E_{JM_J;TM_T}(qr) &= 
        \frac{q}{m_N} \left[F_1^{(T)}\Delta_J^{\prime M_J}(qr) 
        + \frac{1}{2}\mu^{(T)}\Sigma_J^{M_J}(qr)\right]
        I_T^{M_T} \\
    iM_{JM_J;TM_T}(qr) &=
        \frac{q}{m_N} \left[F_1^{(T)}\Delta_J^{ M_J}(qr) 
        - \frac{1}{2}\mu^{(T)}\Sigma_J^{\prime M_J}(qr)\right]
        I_T^{M_T}
\end{align}
where, besides the coupling constants $F_X^{(T)}$, we have used the isospin
operator:
\begin{equation}
    I_T^{M_T} \equiv \frac{1}{2}
        \begin{cases}
            1 & T=0, M_T=0 \\
            \tau_0=\tau_3 & T=1, M_T=0\\
            \tau^{\pm 1} = \pm \frac{1}{\sqrt{2}}(\tau_1\pm i\tau_2) & T=1, M_T=\pm 1
        \end{cases}.
\end{equation}

\subsubsection{Axial-vector (General)}

\begin{align}
    iC_{JM_J;TM_T}(qr) &=
        \frac{q}{m_N} \left[F_A^{(T)}\Omega_J^{\prime M_J}(qr) 
        + \frac{1}{2}q_0F_P^{(T)}\Sigma_J^{\prime\prime M_J}(qr)\right]
        I_T^{M_T} \\
    -iL_{JM_J;TM_T}(qr) &=
        \left(F_A^{(T)}-\frac{q^2}{2m_N}F_P^{(T)}\right)
        \Sigma_J^{\prime\prime M_J}(qr)I_T^{M_T} \\
    -iE_{JM_J;TM_T}(qr) &=
        F_A^{(T)}\Sigma_J^{\prime M_J}(qr)I_T^{M_T}\\
    M_{JM_J;TM_T}(qr) &=
        F_A^{(T)}\Sigma_J^{ M_J}(qr)I_T^{M_T}
\end{align}
The $q_0=-E$ factor is the time-component of the momentum transfer four-vector
\cite{donnelly1979multipole}.  The expression for the Coulomb operator, taken
from Donnely and Haxton \cite{donnelly1979multipole}, differs in convention from
the expression of both Connell \cite{oconnell1972semileptonic} and Glick and
Magic \cite{glick-magid2022formalism}. The above uses $\Omega' = \Omega +
\frac{1}{2}\Sigma^{\prime \prime}.$ I will switch to the convention of the
latter, leading to:
\begin{equation}
    iC_{JM_J;TM_T}(qr) =
        \frac{q}{m_N} \left[F_A^{(T)}\Omega_J^{ M_J}(qr) 
        + \frac{1}{2}(F_A^{(T)} + q_0F_P^{(T)})\Sigma_J^{\prime\prime M_J}(qr)\right]
        I_T^{M_T}.
\end{equation}
Another difference between the sources is conventional: whether the isospin
operator is included in the definition of the CLEM operators.

\subsection{Coupling constants}

For the coupling constants $F_X^{(T)}$ and $\mu^{(T)}=F_1^{(T)}+2m_NF_2^{(T)}$,
Donnely and Haxton \cite{donnelly1979multipole} refer us to Connell
\cite{oconnell1972semileptonic}. There is also a discussion of these coupling
constants in \cite{donnelly1975electron}. Each coupling constant has momentum
dependence:
\begin{equation}
    F_X^{(T)}(q^2) \propto \left [1+\frac{q^2}{(855 \mathrm{ MeV})^2}\right]^{-2},
\end{equation}
which is essentially constant for any momentum we will be interested in.  For
the axial-vector coupling,
\begin{equation}
    F_A^{(T)} = g_A \approx -1.276.
\end{equation}
The vector coupling constants are equal to their electromagnetic counterparts
\cite{donnelly1975electron,donnelly1979multipole, oconnell1972semileptonic}:
\begin{align}
    F_{1}^{(T=0,1)} &= g_V = 1\\
    \mu^{(0)} &= F_1^{(0)}+2m_NF_2^{(0)} = \mu_p+\mu_n = 0.890\\
    \mu^{(1)} &= F_1^{(1)}+2m_NF_2^{(1)} = \mu_p-\mu_n = 4.706.
\end{align}
In the above, $\mu_p$ and $\mu_n$ are the proton and neutron magnetic moments.
From early experiments \cite{blatt1991theoretical},
\begin{align}
    \mu_p &= (2.7934 \pm 0.0003)\frac{e\hbar}{2m_pc}\\
    \mu_n &= (-1.9135 \pm 0.0003)\frac{e\hbar}{2m_pc}.
\end{align}
From Connell \cite{oconnell1972semileptonic}, the pseudoscalar coupling constant
is
\begin{equation}
    F_P(q^2) = \frac{2m_NF_A(q^2)}{q^2+m_\pi^2} = g_P,
\end{equation}
which, according to contemporary measurements \cite{gonzalez-alonso2014isospin},
is estimated to be 
\begin{equation}
    g_P=349(9).
\end{equation}

\subsection{Reduced matrix operators}

I now write down the reduced and simplified matrix elements, assuming a sum over
all single-particle states, and ignoring orientation in space to drop the $M_J$
dependence ($J_z$ reduced matrix elements will be used, summing over all
orientations). I also use the assumptions about the coupling constants discussed
in the previous sections to express the operators in terms of the well-known
coupling constants $g_V$, $g_A$, $g_P$, $\mu$.

\subsubsection{Vector (Simplified)}

Under CVC theory, the vector-longitudinal operator can be expressed in terms of
the Coulomb operator.
\begin{align}
    C_{JM}(qr) &=
        g_V M_J^{M_J}(qr)\tau^{\pm}\\
    L_{JM}(qr) &= 
        -\frac{E}{q}C_{JM}(qr) \\
    E_{JM}(qr) &= 
        \frac{q}{m_N} \left[g_V\Delta_J^{\prime M_J}(qr) 
        + \frac{1}{2}\mu \Sigma_J^{M_J}(qr)\right]
        \tau^{\pm} \\
    M_{JM}(qr) &=
        -i \frac{q}{m_N} \left[g_V \Delta_J^{ M_J}(qr) 
        - \frac{1}{2}\mu \Sigma_J^{\prime M_J}(qr)\right]
        \tau^{\pm}
\end{align}

\subsubsection{Axial-vector (Simplified)}

\begin{align}
    C_{JM}(qr) &=
        -i\frac{q}{m_N} \left[g_A \Omega_J^{ M_J}(qr) 
        + \frac{1}{2}(g_A+q_0g_P)\Sigma_J^{\prime\prime M_J}(qr)\right]
        \tau^{\pm} \\
    L_{JM}(qr) &=
        i\left(g_A-\frac{q^2}{2m_N}g_P\right)
        \Sigma_J^{\prime\prime M_J}(qr)
        \tau^{\pm} \\
    E_{JM}(qr) &=
        ig_A\Sigma_J^{\prime M_J}(qr)
        \tau^{\pm}\\
    M_{JM}(qr) &=
        g_A\Sigma_J^{ M_J}(qr)
        \tau^{\pm}
\end{align}

\subsection{Nuclear electroweak operators}

There are six basic operators, $M_J, \Delta_J,
\Sigma_J', \Sigma_J'', \tilde{\Phi}_J', \Phi_J''$, describing the electro-weak
coupling of the WIMPs to the nucleon degrees of freedom.  These are constructed
from Bessel spherical and vector harmonics \cite{donnelly1979multipole}:
\begin{align}
    M_{JM}(q\vec{x})&\equiv j_J(qx)Y_{JM}(\Omega_x)\\
    \vec{M}_{JLM}(q\vec{x}) &\equiv j_L(qx) \vec{Y}_{JLM}(\Omega_x),
\end{align}
where, using unit vectors $\vec{e}_{\lambda = -1, 0, +1}$, 
\begin{align}
    Y_{JLM}(\Omega_x) = \sum_{m\lambda} \bra{Lm1\lambda}\ket{(L1)JM_J} Y_{Lm}(\Omega_x)\vec{e}_\lambda.
\end{align}
The multipole operators are defined as:
\begin{align}
    \label{oplist2}
M_{JM}\quad &\\
\Delta_{JM} \equiv& 
    \vec{M}_{JJM}\cdot \frac{1}{q}\vec{\nabla}\\
\Delta_{JM}^{\prime} \equiv&
    -i \left[ \frac{1}{q}\vec\nabla\times\vec M_{JJM} \right]
    \cdot \frac{1}{q}\vec\nabla\\
\Sigma_{JM} \equiv &
    \vec M_{JJM}\cdot\vec\sigma \\
\Sigma'_{JM} \equiv& 
    -i \left (\frac{1}{q}\vec{\nabla}\times \vec{M}_{JJM}  \right)\cdot \vec{\sigma} \\ 
\Sigma''_{JM} \equiv& 
    \left ( \frac{1}{q}\vec{\nabla}M_{JM} \right )\cdot \vec{\sigma}\\
\Omega_{JM} \equiv &
    M_{JM}\vec\sigma\cdot\frac{1}{q}\vec\nabla\\
\tilde{\Phi}'_{JM} \equiv& 
    \left( \frac{1}{q} \vec{\nabla} \times \vec{M}_{JJM}\right)\cdot \left(\vec{\sigma}\times \frac{1}{q}\vec{\nabla} \right) + \frac{1}{2}\vec{M}_{JJM}\cdot \vec{\sigma}\\
\Phi''_{JM}\equiv& 
    i\left(\frac{1}{q}\vec{\nabla}M_{JM} \right)\cdot \left(\vec{\sigma}\times \frac{1}{q}\vec{\nabla} \right)
\end{align}
The last two are not used for beta decay.  Some of these can be calculated as
combinations of the others. First, the $\Delta^{\prime}$ operator:
\begin{equation}
    \Delta^{\prime}_{JM} =
        \left[-\left( \frac{J}{2J+1}\right)^{1/2}\vec M_{J,J+1,M} + \left( \frac{J+1}{2J+1}\right)^{1/2}\vec M_{J,J-1,M} \right]\cdot \frac{1}{q}\vec\nabla.
\end{equation}
The first factor being identical in form, the $\Sigma^{\prime}$ operator:
\begin{equation}
    \Sigma^{\prime}_{JM} =
        \left[-\left( \frac{J}{2J+1}\right)^{1/2}\vec M_{J,J+1,M} + \left( \frac{J+1}{2J+1}\right)^{1/2}\vec M_{J,J-1,M} \right]\cdot \vec\sigma.
\end{equation}
Similar in form, the $\Sigma^{\prime\prime}$ operator:
\begin{equation}
    \Sigma^{\prime\prime}_{JM} =
        \left[\left( \frac{J+1}{2J+1}\right)^{1/2}\vec M_{J,J+1,M} + \left( \frac{J}{2J+1}\right)^{1/2}\vec M_{J,J-1,M} \right]\cdot \vec\sigma.
\end{equation}

\subsection{Nuclear electroweak matrix elements}

The matrix elements of the nuclear electroweak operators can be calculated for
standard wave functions from second-quantized shell model calculations:
\begin{equation}
    \bra{\Psi_f} | X_J| \ket{\Psi_i} 
 = \sum_{a,b}
     \bra{a} |X_J| \ket{b} 
     \rho^{fi}_J(ab),
\end{equation}
where single-particle orbital labels $a$ imply shell model quantum number $n_a,
l_a, j_a$, and the double-bar $||$ indicates reduced matrix
elements~\cite{edmonds1957angular}. For elastic collisions, only the ground
state is involved, i.e. $\Psi_f=\Psi_i=\Psi_{g.s.}$. 

We will need explicit representations of the matrix elements. In this section, I
mostly just reproduce results from old papers for convenience. The important
original papers are
\cite{donnelly1975electron,donnelly1979multipole,oconnell1972semileptonic}, and
for a recent review with a modern Mathematica implementation, see
\cite{haxton2008sevenoperators}. 

First I will state the operator matrix elements in terms of spherical Bessel
functions and related single-particle operators, and then present the explicit
expressions for those single-particle matrix elements in a harmonic oscillator
basis. The single particle states have labels $n$, $l$, and $j$, as per usual.
The matrix elements are reduced, using the Wigner-Eckart theorem to remove $M_J$
dependence \cite{edmonds1957angular},
\begin{equation}
    \bra{j'm'}T_{JM}\ket{jm}
    = (-1)^{j'-m'}
    \begin{pmatrix}
        j' & J & j\\
        -m' & M & m
    \end{pmatrix}
    \bra{j'}|T_J|\ket{j}.
\end{equation}
The coupling symbol here is the 3-$j$ symbol.

The $M_{J}$ reduced matrix elements are \cite{donnelly1979multipole}:
\begin{equation}
    \bra{a}|M_J(y)|\ket{b} =
    \frac{1}{\sqrt{4\pi}}
    (-1)^{J+j+1/2}[l'][l][j'][j][J]
    \begin{Bmatrix}
        l' & j' & \frac{1}{2} \\
        j  & l  & J
    \end{Bmatrix}
    \begin{pmatrix}
        l' & J & l \\
        0  & 0  & 0
    \end{pmatrix}    
    \bra{a}j_J(y)\ket{b},
\end{equation}
where $y=qx$, $\ket{a}=\ket{n'l'j'}$ and $\ket{b}=\ket{nlj}$.

Next are the matrix elements related to the $\Sigma_{JM}$ operator, in terms of
the general $\vec M_{JLM}$ vector function (which in $\Sigma_{JM}$ has $L=J$):
\begin{equation}
    \bra{a}|\vec M_{JL}(y)\cdot \vec\sigma|\ket{b} =
    \frac{1}{\sqrt{4\pi}}
    (-1)^{l'}\sqrt{6}[l'][l][j'][j][J][L]
    \begin{Bmatrix}
        l' & l & L \\
        \frac{1}{2}  & \frac{1}{2}  & 1\\
        j' & j & J
    \end{Bmatrix}
    \begin{pmatrix}
        l' & L & l \\
        0  & 0  & 0
    \end{pmatrix}    
    \bra{a}j_J(y)\ket{b}. 
\end{equation}
The next matrix elements are related to the $\Delta_{JM}$ operator:
\begin{equation}
    \begin{split}
        \bra{a}|\vec M_{JL}(y)\cdot\frac{1}{q}\vec\nabla|\ket{b} &= 
        \frac{1}{\sqrt{4\pi}}
        (-1)^{L+j+1/2}[l'][j'][j][J][L]
        \begin{Bmatrix}
        l' & j' & \frac{1}{2} \\
        j  & l  & J
        \end{Bmatrix}\\
        &\quad \Big[ 
          -(l+1)^{1/2}[l+1] 
          \begin{Bmatrix}
            L & 1 & J \\
            l  & l'  & l-1
          \end{Bmatrix}
          \begin{pmatrix}
            l' & L & l+1 \\
            0  & 0  & 0
          \end{pmatrix} \\&\quad\quad \times
          \bra{a}j_L(y)\left(\frac{d}{dy}+\frac{l+1}{y}\right)\ket{b}
        \Big]
    \end{split}
\end{equation}
The matrix elements related to the $\Omega_{JM}$ operator:
\begin{equation}
    \begin{split}
        \bra{a}| M_{J}(y)\vec\sigma\cdot\frac{1}{q}\vec\nabla|\ket{b} &= 
        \frac{1}{\sqrt{4\pi}}
        (-1)^{l'}[l'][j'][j][2j-l][J]
        \begin{Bmatrix}
        l' & j' & \frac{1}{2} \\
        j  & 2j-l  & J
        \end{Bmatrix}
        \begin{pmatrix}
        l' & J & 2j-l \\
        0  & 0  & 0
        \end{pmatrix}\\
        &\quad \times\Big[ 
          -\delta_{j,l+1/2}
          \bra{a}j_L(y)\left(\frac{d}{dy}-\frac{l}{y}\right)\ket{b}\\ &\quad\quad 
          +\delta_{j,l-1/2}
          \bra{a}j_L(y)\left(\frac{d}{dy}+\frac{l+1}{y}\right)\ket{b}
        \Big].
    \end{split}
\end{equation}

\subsection{Bessel function harmonic oscillator matrix elements}

To compute the matrix elements of the basic electroweak operators, we need the
matrix elements of the spherical Bessel function, and related operators, in a
basis of harmonic oscillator states $\ket{b} = \ket{nlj}$. These are listed
below, taken from \cite{donnelly1979multipole, haxton2008sevenoperators}. In the
following, the definition of $y$ differs from that in previous sections. Here,
$y=(qb/2)^2$, where $b=\sqrt{\hbar/m\omega}$ is the harmonic oscillator length
scale.

The confluent hyper-geometric functions $_1F_1$ are described in the Appendix.

\begin{equation}\begin{split}
&\bra{a} j_L(y) \ket{b} \\
  &= \frac{2^L}{(2L+1)!!} y^{L/2} e^{-y}
    \sqrt{(n'-1)!(n-1)!}
    \sqrt{\Gamma(n'+l'+1/2)\Gamma(n+l+1/2)}\\
    &\quad\times
    \sum_{m=0}^{n-1}\sum_{m'=0}^{n'-1}
    \frac{(-1)^{m+m'}}{m!m'!(n-m-1)!(n'-m'-1)!} \\
    &\quad\times
    \frac{\Gamma[(l+l'+L+2m+2m'+3)/2]}{\Gamma(l+m+3/2)\Gamma(l'+m'+3/2)}
    \ _1F_1[(L-l'-l-2m'-2m)/2; L+3/2; y].
\end{split}\end{equation}
\begin{equation}\begin{split}
&\bra{n'l'j'} j_L(y) (\frac{d}{dy}-\frac{l}{y}) \ket{nlj} \\
    &= \frac{2^(L-1)}{(2L+1)!!} y^{(L-1)/2} e^{-y}
    \sqrt{(n'-1)!(n-1)!}
    \sqrt{\Gamma(n'+l'+1/2)\Gamma(n+l+1/2)} \\
    &\quad\times
    \sum_{m=0}^{n-1}\sum_{m'=0}^{n'-1}
    \frac{(-1)^{m+m'}}{m!m'!(n-m-1)!(n'-m'-1)!}
    \frac{\Gamma[(l+l'+L+2m+2m'+2)/2]}{\Gamma(l+m+3/2)\Gamma(l'+m'+3/2)} \\
    &\quad\times
    \Big\{ -\frac{1}{2}(l+l'+L+2m+2m'+2)\ _1F_1[(L-l'-l-2m'-2m-1)/2; L+3/2; y]\\
    &\quad\quad+ 2m\ _1F_1[(L-l'-l-2m'-2m+1)/2; L+3/2; y] \Big\}.
\end{split}\end{equation}
\begin{equation}\begin{split}
&\bra{n'l'j'} j_L(y) (\frac{d}{dy}+\frac{l+1}{y}) \ket{nlj}\\
    &= \frac{2^{L-1}}{(2L+1)!!} y^{(L-1)/2} e^{-y}
    \sqrt{(n'-1)!(n-1)!}
    \sqrt{\Gamma(n'+l'+1/2)\Gamma(n+l+1/2)} \\
    &\quad\times
    \sum_{m=0}^{n-1}\sum_{m'=0}^{n'-1}
    \frac{(-1)^{m+m'}}{m!m'!(n-m-1)!(n'-m'-1)!}
    \frac{\Gamma[(l+l'+L+2m+2m'+2)/2]}{\Gamma(l+m+3/2)\Gamma(l'+m'+3/2)} \\
    &\quad\times
    \Big\{ -\frac{1}{2}(l+l'+L+2m+2m'+2)\ _1F_1[(L-l'-l-2m'-2m-1)/2; L+3/2; y]\\
    &\quad\quad+ (2l+2m+1)\ _1F_1[(L-l'-l-2m'-2m+1)/2; L+3/2; y] \Big\}.
\end{split}\end{equation}

\section{Special formulas}

\subsection{First forbidden non-unique to first order}

In most applications of BB formalism, only a select number of terms are relevant
for a given set of approximations and required precision. To see an example of a
reduction of the full theory, see the 1972 paper \cite{behrens1972first} in
which Behrens et al. apply the BB formalism to the first forbidden decay of
$^{209}$Pb.  

In a first forbidden non-unique decay, the nuclear angular momentum and parity
change by $\Delta J^\pi = 0^-, 1^-$.  The shape factor for first forbidden
decays is found in BB \cite{behrens1982electron} section 14.3, which highest
order coefficients given (in slightly opaque notation) in equations (14.452 -
14.460). An expanded version is given in Table 4 of \cite{behrens1971nuclear},
and in equation (5) of \cite{behrens1972first}. Both provide:
\begin{align}
    C(W) &= M^2_{011} + m_{011}^2 - 2\frac{\mu_1\gamma_1}{W}M_{011}m_{011}
    + M_{111}^2 + m_{111}^2 - 2\frac{\mu_1\gamma_1}{W}M_{111}m_{111} \\
    &+ M_{112}^2 + \lambda_2M_{121}^2 + M_{212}^2 + \lambda_2 M_{221}^2,
\end{align}
where $\mu_1$ and $\lambda_2$ are Coulomb functions, and
$\gamma_1=\sqrt{1-(\alpha Z)^2}$. The $M_{Kk_ek_\nu}$ and $m_{Kk_ek_\nu}$
quantities are, to first order in the expansion of small parameters
\cite{behrens1971nuclear}, $\alpha Z$, $WR$, $m_eR$ ($\alpha Z$, $WR/\hbar c$,
$m_ecR/\hbar$ in SI units):
\begin{align}
    M_{011} &= 
        \ ^AF_{000} - \frac{1}{3}\alpha Z\ ^AF_{011}(1,1,1,1)-\frac{1}{3}W_0R\ ^AF_{011}\\
    m_{011} &= 
        -\frac{1}{3}R\ ^AF_{011}\\
    M_{111} &= 
        -\ ^VF_{101}-\frac{1}{3}\alpha Z\sqrt{\frac{1}{3}}\ ^VF_{110}(1,1,1,1) 
        - \frac{1}{3}W_0R\sqrt{\frac{1}{3}}\ ^VF_{110}\\
        &\quad -\frac{1}{3}\alpha Z \sqrt{\frac{2}{3}}\ ^AF_{111}(1,1,1,1) - \frac{1}{3}(W-q)R\sqrt{\frac{2}{3}}\ ^AF_{111}\\
    m_{111} &=
        -\frac{1}{3}R\left[\sqrt{\frac{1}{3}}\ ^VF_{110}
        + \sqrt{\frac{2}{3}}\ ^AF_{111} \right] \\
    M_{112} &=
        \frac{1}{3}qR\left[ \sqrt{\frac{2}{3}}\ ^VF_{110} + \sqrt{\frac{1}{3}}\ ^AF_{111} \right]\\
    M_{121} &= 
        \frac{1}{3}pR\left[ \sqrt{\frac{2}{3}}\ ^VF_{110} - \sqrt{\frac{1}{3}}\ ^AF_{111} \right]\\
    M_{212} &= 
        -\frac{1}{3}qR\ ^AF_{211}\\
    M_{221} &= 
        -\frac{1}{3}pR\ ^AF_{211}.
\end{align}
We have:
\begin{itemize}
    \item[] $\alpha =$ fine structure constant 
    \item[] $q=(W_0-W)=$ neutrino momentum
    \item[] $R\approx r_0 A^{1/3}$ nuclear radius
    \item[] $Z=$ proton number of the daughter
\end{itemize}
Furthermore, terms with $qR$ and $pR$ are small (on the order of 0.04 in natural
units) and only their squares enter $C(W)$; these terms can be dropped
\cite{behrens1972first}. We are left with:
\begin{align}
    C(W) &= M^2_{011} + m_{011}^2 - 2\frac{\mu_1\gamma_1}{W}M_{011}m_{011}
    + M_{111}^2 + m_{111}^2 - 2\frac{\mu_1\gamma_1}{W}M_{111}m_{111}; \\ 
    M_{011} &= 
        \ ^AF_{000} - \frac{1}{3}\alpha Z\ ^AF_{011}(1,1,1,1)-\frac{1}{3}W_0R\ ^AF_{011}\\
    m_{011} &= 
        -\frac{1}{3}R\ ^AF_{011}\\
    M_{111} &= 
        -\ ^VF_{101}-\frac{1}{3}\alpha Z\sqrt{\frac{1}{3}}\ ^VF_{110}(1,1,1,1) 
        - \frac{1}{3}W_0R\sqrt{\frac{1}{3}}\ ^VF_{110}\\
        &\quad -\frac{1}{3}\alpha Z \sqrt{\frac{2}{3}}\ ^AF_{111}(1,1,1,1) - \frac{1}{3}(W-q)R\sqrt{\frac{2}{3}}\ ^AF_{111}\\
    m_{111} &=
        -\frac{1}{3}R\left[\sqrt{\frac{1}{3}}\ ^VF_{110}
        + \sqrt{\frac{2}{3}}\ ^AF_{111} \right].
\end{align}
These expressions require the following form factor coefficients $F_{KLs}^N$
which can be related to standard CLEM operators:
\begin{equation}
    ^AF_{000},\ ^AF_{011},\ ^AF_{111},\ ^VF_{101}\, ^VF_{110},
\end{equation}
as well as the following shape form factor coefficients
$F_{KLs}^N(k_e,m,n,\rho)$ which require special integrals to compute:
\begin{equation}
    ^AF_{011}(1,1,1,1),\ ^AF_{111}(1,1,1,1),\ ^VF_{110}(1,1,1,1). 
\end{equation}
Since we are only computing to leading order, I have dropped the $N$ label in
$F^N_{KLs}$; where needed it is set to zero.  If the nucleus is sufficiently
small, the small Z approximation may apply, in which case
\begin{equation}
    \alpha Z << 1,
\end{equation}
so that the shape form factors may be neglected. For our nuclei of interest,
however, $Z = 35 - 40$, so
\begin{equation}
    0.26 \leq \alpha Z \leq 0.29.
\end{equation}

Using the relations from section \ref{sec: BBtoCLEM}, we can express the
operators not requiring special integrals in terms of the standard CLEM
operators.  For both of the following, we set $J=0$ and obtain:
\begin{align}
    ^AF_{000} &= \sqrt{4\pi} [J_i]^{-1} \bra{J_f} |\hat C_0^A | \ket{J_i}, \\
    ^AF_{011} &= - \sqrt{4\pi}[J_i]^{-1}\frac{1}{qR}
    \Big[ \bra{J_f}|i^J\hat L_{0}^A |\ket{J_i}  \Big].
\end{align}
For the next three relations, we set $J=1$:
\begin{align}
    ^VF_{110} &= F_{JJ0}(\bm q^2) = \sqrt{4\pi} [J_i]^{-1} \frac{3}{qR} 
    \bra{J_f} |i \hat C_1^V | \ket{J_i},\\
    ^VF_{101} &= F_{J,J-1,1} (\bm q^2) =
    - \sqrt{4\pi}[J_i]^{-1}3
    \Big[ \sqrt{\frac{1}{3}}\bra{J_f}|i\hat L_{1}^V |\ket{J_i}  + \sqrt{\frac{2}{3}}\bra{J_f}|i\hat E_1^V|\ket{J_i} \Big],\\
    ^AF_{111} &= F_{JJ1} = \sqrt{4\pi} [J_i]^{-1} \frac{3}{qR}
    \bra{J_f}|i \hat M_1^A | \ket{J_i}.
\end{align}
The shape form factor coefficients $F_{KLs}^N(k_e,m,n,\rho)$ can be calculated
as integral transforms of the previously listed formulas via the relation
\eqref{eq: Ftransform}. For the order we are computing, we only need $N=0$ and
$L=1$ terms:
\begin{equation}
    F_{K1s}^{(0)}(1,1,1,1)
    =\int_0^\infty J_{L=1}^{(N=0)}(q)F_{KL=1s}(q^2)q^2dq.
\end{equation}
We can write down the geometric factor for the specific case of $I(k=1,1,1,1)$:
\begin{equation}
    I(1,1,1,1; r) = 
    \begin{cases}
        \frac{3}{2}-\frac{3}{10}\left(\frac{r}{R}\right )^2, & 0\leq r \leq R \\
        \frac{3}{2}\frac{R}{r}- \frac{3}{10}\left(\frac{R}{r}\right )^{3} & R \leq r.
    \end{cases}
\end{equation}
Then the kernel simplifies to:
\begin{equation}\begin{split}
    J_{L=1}^{(N=0)}(q) &= \frac{2}{\pi}\frac{qR}{3}
    \int_0^\infty \left ( \frac{r}{R}\right ) I(1, 1, 1, 1; r)j_{L=1}(qr)r^2dr.
\end{split}\end{equation}
Note that we cannot use the small-$qr$ expansion of the spherical Bessel
function here because we are integrating $r\to \infty$. The asymptotic form of
the Bessel functions for all $L$ are some phase shift of $\cos(qr)/(qr)$. $I(1,
1, 1, 1; r)$ goes like $1/r$. Thus, the integrand appears to have asymptotic
behaviour as $r\cos(x)$, which would not converge. However, \BB claim (BB 6.162)
that in fact the integral $J(q)$ is equivalent to $q$-derivatives of
\begin{equation}
    \tilde J (q) = \frac{2}{\pi}q\int_0^\infty I(k_e, m, n, \rho; r)j_0(qr)r^2dr,
\end{equation}
which, by a similar argument as above, does converge.

\subsection{First forbidden unique to first order}

In a first forbidden unique decay, the nuclear angular momentum and parity
change by $\Delta J^\pi = 2^-$. The shape factor in this case is, to a first
approximation, of the `normal' unique shape \cite{behrens1975unique}:
\begin{equation}
    C(W) = M^2_{212} + \lambda_2 M^2_{221},
\end{equation}
where the dominant terms are:
\begin{align}
    M_{212} &= -\frac{1}{3}p_\nu R \ ^AF_{211}\\
    M_{221} &= -\frac{1}{3}p_e R \ ^AF_{211}
\end{align}
so that
\begin{equation}
    C(W) = \frac{1}{9}R^2(\ ^AF_{211})^2(p_\nu^2 + \lambda_2 p_e^2).
\end{equation}
The next leading corrections to the normal shape scale like $W_0R$ and $\alpha
Z$ and include the form factors and shape form factors $^AF_{220}$ and
$^VF_{221}$.

Using equations \eqref{FtoCLEM} and setting $J=2$, we obtain the expression for
$^AF_{211}$:
\begin{equation}
    \begin{split}
        ^AF_{2,1,1} (\bm q^2) & =
         \sqrt{4\pi}[J_i]^{-1}\frac{15}{qR}
          \Big[ \sqrt{\frac{2}{5}}\bra{J_f}|\hat L_{2}^A |\ket{J_i} 
           + \sqrt{\frac{3}{5}}\bra{J_f}|\hat E_2^A|\ket{J_i} \Big].
    \end{split}
\end{equation}

\subsection{As a correction to allowed shape}

A common approximation for computing first forbidden decays is by approximating
the energy spectrum $C(W)$ as a correction to the allowed-shape spectrum. In
this way, the form is:
\begin{equation}
    C(W) = k \left[ 1 + aW + \frac{b}{W} + cW^2 \right],
\end{equation}
where the coefficients are related to the nuclear matrix elements. Some papers
like \cite{millener1982decay, zhi2013shellmodel} attribute the following
definition to a Behrens and Buhring 1971 paper \cite{behrens1971nuclear} (which
does not appear to contain that definition), but a paper by Towner and Hardy
(1972) \cite{towner1972firstforbidden} indicates that the definition is from the
text by Schopper (1966) \cite{schopper1966weak}. There is a footnote in BB
\cite{behrens1982electron} on page 594 which briefly mentions this notation. The
formulas are:
\begin{align}
    k &= (\zeta_0^2+\frac{1}{9}w^2)
      +(\zeta_1^2 + \frac{1}{9}(x+u)^2-\frac{4}{9}\mu_1\gamma_1u(x+u)\\
      &+\frac{1}{18}W_0^2(2x+y)^2-\frac{1}{18}\lambda_2(2x-u)^2]
      +\frac{1}{12}z^2(W_0^2-\lambda_2),\\
    ka &= -\frac{4}{3}uY-\frac{1}{9}W_0(4x^2+5u^2)-\frac{1}{6}z^2W_0,\\
    kb &= \frac{2}{3}\mu_1\gamma_1[-\zeta_0w+\zeta_1(x+u)],\\
    kc &= \frac{1}{18}[8u^2+(2x+u)^2+\lambda_2(2x-u)^2]+\frac{1}{12}z^2(1+\lambda_2)
\end{align}
\begin{itemize}
    \item $\zeta_0=V+\frac{1}{3}wW_0$
    \item $\zeta_1=Y+\frac{1}{3}(u-x)W_0$
    \item $V = \xi'v + \xi w'$
    \item $Y = \xi'y-\xi(u'+x')$
    \item $\xi = \frac{\alpha Z}{2R}$
\end{itemize}
The functions $\gamma_{k=1}$, $\mu_{k=1}$, and $\lambda_2$ are Coulomb
functions, and for sufficiently light nuclei, $\gamma_1=\mu_1=\lambda_2=1$.

The factors $w$, $x$, $u$, $z$ are non-relativistic electroweak matrix elements,
which are expressed in terms of operators like the isospin operator $\bm\tau$,
the spin operator $\bm\sigma$, and the vector spherical harmonic,
\begin{equation}
    \bm C_{lm}=\sqrt{\frac{4\pi}{2l+1}}\bm Y_{lm}.
\end{equation}
From \cite{zhi2013shellmodel}, using the Condon and Shortley phase convention
and reduced matrix elements (assumed sum over all nucleons):
\begin{align}
    w 
      = -R\ ^AF_{011}^0
      &= -g_A \sqrt{3} [J_i]^{-1} 
      \langle f || r[\bf C_1\times\bf\sigma]^0\bf\tau||i\rangle C\\
    x 
      = -\frac{1}{\sqrt{3}}R\ ^VF_{110}^0 
      &= -[J_i]^{-1}\langle f || r\bf C_1 \bf \tau || i\rangle \\
    u 
      = -\sqrt{\frac{2}{3}}R\ ^AF_{111}^0
      &= -g_A\sqrt{2}[J_i]^{-1}\langle f || r[\bf C_1\times\bf\sigma]^1\bf\tau||i\rangle\\
    z
      = \frac{2}{\sqrt{3}}R\ ^AF_{211}^0 
      &= 2g_A[J_i]^{-1}\langle f||[\bf C_1\times\bf\sigma]^2\bf\tau||i\rangle.
\end{align}
In the above and below, $[J] = \sqrt{2J+1}$ and the axial-vector coupling
constant is approximately $g_A=-1.27$. $M$ is the nucleon mass. The necessary
primed expressions (derivatives with respect to r) in terms of the nuclear
charge distribution (uniform sphere),
\begin{equation}
    I(1,1,1,1,r) = \frac{3}{2}
    \begin{cases}
        1-\frac{1}{5}\left(\frac{r}{R}\right)^2,& 0 \leq r \leq R\\
        \frac{R}{r} - \frac{1}{5}\left(\frac{R}{r}\right)^3,& r \geq R
    \end{cases},
\end{equation}
are given by:
\begin{align}
    w' 
      = -\frac{2}{3}R\ ^AF_{011}^0(1,1,1,1)
      &= -g_A \sqrt{3} [J_i]^{-1} 
      \langle f || \frac{2}{3}rI(1,1,1,1,r)[\bf C_1\times\bf\sigma]^0\bf{\tau}||i\rangle C\\
    x' 
      = -\frac{2}{3\sqrt{3}}R\ ^VF_{110}^0 (1,1,1,1)
      &= -[J_i]^{-1}\langle f || \frac{2}{3} rI(1,1,1,1,r)\bm C_1 \bm{\tau} || i\rangle \\
    u' 
      = -\frac{2}{3}\sqrt{\frac{2}{3}}R\ ^AF_{111}^0(1,1,1,1)
      &= -g_A\sqrt{2}[J_i]^{-1}\langle f || \frac{2}{3}rI(1,1,1,1,r)[\bm C_1\times\bm\sigma]^1\bm{\tau}||i\rangle
\end{align}
Finally, $\xi'v$ and $\xi'y$ are relativistic operators with non-relativistic
reductions:
\begin{align}
    \xi'v &= ^AF_{000}^0 = \frac{1}{M}g_A\sqrt{3}[J_i]^{-1}
      \langle f ||[\bm\sigma\times\bm\nabla]^0\bm\tau||i\rangle\\
    \xi'y &= ^VF_{101}^0=-\frac{1}{M}[J_i]^{-1}\langle f || 
      \bm\nabla\bm\tau||i\rangle.
\end{align}

\subsubsection{Large Z ($\xi$) approximation; allowed shape}

Following the arguments retold in Towner \cite{towner1972firstforbidden}, we can
neglect certain terms in the above expansion when 
\begin{equation}
    \xi=\frac{\alpha Z}{2R} >> W_0,
\end{equation}
where $W_0$ is the maximum electron energy and $R$ is the nuclear charge radius.
It can be shown that in this limit, 
\begin{itemize}
    \item $k \sim O(\xi^2)$
    \item $ka \sim O(\xi)$
    \item $kb \sim O(\xi)$
    \item $kc \sim O(1)$
\end{itemize}
Thus, keeping only the leading term in $\xi$,
\begin{equation}
    C(W) \sim  k.
\end{equation}

BB mention the large-Z approximation in a footnote on page 594 in the context of
this `historical' notation: for large Z (and if cancellations do not occur), the
quantities V and Y are approximated by:
\begin{align}
    V \approx A_0\\
    Y \approx -C_0,
\end{align}
which, expanding using BB formalism to leading order, is equivalent to:
\begin{align}
    V &\approx \ ^AF_{000} \mp \frac{1}{3}\alpha Z\ ^AF_{011}(1,1,1,1) - \frac{1}{3}W_0R\ ^AF_{011} \\
    Y &\approx -\Big(-^VF_{101}\mp \frac{1}{3}\alpha Z\sqrt{\frac{1}{3}}\ ^VF_{110}(1,1,1,1)\\
    &-\frac{1}{3}W_0R\sqrt{\frac{1}{3}}\ ^VF_{110}\mp \frac{1}{3}\alpha Z\sqrt{\frac{2}{3}}\ ^AF_{111}(1,1,1,1)\\
    &+\frac{1}{3}W_0R\sqrt{\frac{2}{3}}\ ^AF_{111}\Big).
\end{align}

\section{Coulomb correction}

Because the electron (lepton) emitted during beta decay will interact with the
residual nuclear charge, the beta decay interaction must include weak and
electromagnetic terms.  Since the electromagnetic interaction is strong compared
to the weak interaction, it cannot be included as a simple perturbation. There
are two main effects of the Coulomb correction, static and radiative:
\begin{enumerate}
    \item Static distortion of the electron wave functions, modifying the beta spectrum by an overall scaling factor (i.e. the Fermi function $f(Z,E)$) 
    \item Radiative correction terms (things like bremsstrahlung) which alter the normalization of the shape function as well as the form of the multipole operators
\end{enumerate}

\subsection{Static corrections}

\begin{figure}[ht]
    \centering
    \includegraphics[width=\textwidth]{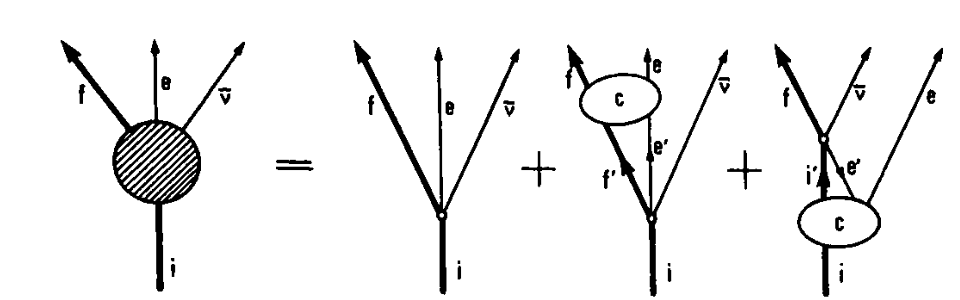}
    \caption[Coulomb correction to nuclear beta decay]{Figure from Behrens and Buhring \cite{behrens1982electron} showing the (static) electromagnetic interaction (c) correction to nuclear beta decay.}
    \label{fig: coulomb}
\end{figure}

The static effects are the main concern of Behrens and Buhring
\cite{behrens1982electron}, and is fully incorporated into their treatment of
the electron radial wave functions.  A schematic Feynman diagram is shown in
Figure \ref{fig: coulomb} for the dominant terms static terms.

The physical interpretation of static corrections is that the electron radial
wave functions are distorted by the presence of the nuclear charge from simple
plane waves to Coulomb wave functions. We will see in the following sections
covering the Behrens and Buhring (BB) formalism that a number of functions are
needed which encode this distortion in the calculation of beta decay form
factors.  These are called the Coulomb functions: $\mu_k$, $\gamma_k$,
$\lambda_k$, which to leading order are close to unity.

First, we have the Fermi function $\gamma_k$:
\begin{equation}
    \gamma_{k_e} = \sqrt{k_e^2-(\alpha Z)^2},
\end{equation}
where $Z$ is the atomic number of the residual nucleus, and $k_e=k$ is the wave
number of the outgoing electron. $\alpha$ is the fine structure constant.
\begin{align}
    \mu_{k_e} &= \frac{k_e W}{\gamma_{k_e}m}\frac{\alpha_{-k_e}^2-\alpha_{k_e}^2}{\alpha_{-k_e}^2+\alpha_{k_e}^2},\\
    \lambda_{k_e} &= \frac{\alpha_{-k_e}^2+\alpha_{k_e}^2}{\alpha_{-1}^2+\alpha_{1}^2},
\end{align}
where $\alpha_{k_e}$ are called the Coulomb-amplitudes, which are solutions to
the electron radial wave function equations in the presence of a uniform nuclear
charge. They generally have the form (to leading order in $WR<<1$):
\begin{equation}
    \alpha_k \simeq (2W)^{-1/2}(2p)^\gamma e^{(\pi/2)y} |E^{-1}| \frac{|\Gamma(\gamma+iy)|}{\Gamma(1+2\gamma)},
\end{equation}
where $y = \frac{\alpha Z W}{pc}$ and $E$ is a normalization factor. This can be
expressed in terms of the generalized Fermi function, introduced elsewhere,
which has the form $f_{k-1} \sim 1 + O(\alpha Z)$ when $\alpha Z \to 0$. With
this shorthand,
\begin{equation}
    \alpha_\kappa \simeq \frac{p}{k\sqrt{2W}}\sqrt{f_{k-1}}
    \begin{cases}
        \sqrt{(k+\gamma)(kW-\gamma m)},& \kappa=k \\
        \sqrt{(k+\gamma)(kW+\gamma m)},& \kappa=-k.
    \end{cases}
\end{equation}
Using
\begin{align}
    \alpha_{-k_e}^2+\alpha_{k_e}^2 &\simeq f_{k-1}p^2\frac{k+\gamma}{k} \\
    \alpha_{-k_e}^2-\alpha_{k_e}^2 &\simeq f_{k-1}p^2\frac{(k+\gamma)\gamma}{k^2}\frac{m}{W},
\end{align}
we find
\begin{align}
    \gamma_{k_e} &= \sqrt{k_e^2-(\alpha Z)^2} \\
    \mu_{k_e} &\simeq  1\\
    \lambda_{k_e} &= \frac{f_{k_e-1}}{f_0}\frac{k_e+\gamma_{k_e}}{k_e(1+\gamma_1)} \approx 1 + O\{ (\alpha Z)^2 \}.
\end{align}

Tabulated values for the Fermi functions, as a function of $Z$, $r_0$
($R=r_0A^{1/3}$), and $p$, can be found in \cite{schopper1969numerical}. I
include some of the relevant values in Table \ref{tab: coulombfunctions}. As a
reminder, the relation between the important quantities are:
\begin{align}
    W = \sqrt{p^2 + 1} \\
    E = (W-1)m_e c^2 \\
    m_e c^2 = 511.006 \mathrm{ keV}.
\end{align}

\begin{table}[ht]
    \centering
    \caption[Coulomb function values]{Coulomb functions as a function of $Z$ and the electron momentum $p$ (in units of $m_e c$) for $r_0=1.2$ fm reported by \cite{schopper1969numerical}. $p=1$ corresponds to $E\approx 0.21$ MeV and $p=20$ to $E\approx 9.7$ MeV. The underlying Coulomb amplitudes $\alpha_k$ and Coulomb phases $\Delta_k$ were computed by solving the 
    equation for a nucleus with a uniform charge distribution and without screening effects. }
    \label{tab: coulombfunctions}
    \begin{tabular}{ c | c c}
       \hline
       $\mu_1$& $p=1$  & $p=20$ \\
        \hline
       $Z=20$ & 0.9994 & 0.9832 \\
       $Z=50$ & 0.9971 & 0.9297 \\
       $Z=80$ & 0.9893 & 0.8376 \\
        \hline
       $\lambda_2$& $p=1$  & $p=20$ \\
        \hline
       $Z=20$ &  0.9804 & 1.0099 \\
       $Z=50$ &  0.8880 & 1.0486 \\
       $Z=80$ &  0.7201 & 1.1859 
    \end{tabular}
\end{table}

\subsection{Radiative corrections}

\begin{figure}[ht]
    \centering
    \includegraphics[width=.6\textwidth]{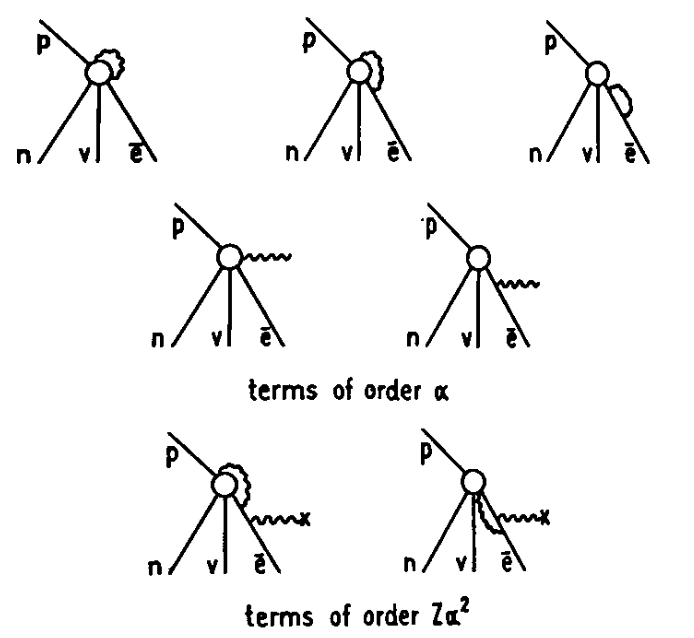}
    \caption[Higher order electromagnetic corrections to beta decay]{Figure from Behrens and Buhring \cite{behrens1982electron} showing the (radiative) electromagnetic corrections to nuclear beta decay for the first few orders in the smallness parameters: $\alpha$, $Z\alpha^2$. The final two order $\alpha$ diagrams show inner bremsstrahlung corrections \cite{hayen2018high}.}
    \label{fig: radiative}
\end{figure}

Radiative corrections can further be categorized into `inner' and `outer'
radiative corrections, depending on whether the correction deals with the
structure of the strong interaction. Inner radiative corrections are typically
incorporated into effective coupling constants, while the outer corrections are
energy dependent \cite{hayen2018high, behrens1982electron}. The first few orders
of radiative corrections are shown in Figure \ref{fig: radiative}.

In light nuclei and for low-precision applications, the effect of the static
Coulomb interaction can be ignored. The smallness parameter is of the order:
\begin{equation}
    \epsilon_C \sim \alpha Z_f = \frac{1}{4\pi \epsilon_0}\frac{e^2}{\hbar c} Z_f\approx\frac{1}{137}Z_f,
\end{equation}
where $Z_f$ is the nuclear charge of the residual nucleus.

The correction to the spectrum shape has the form
\begin{equation}
    C_R(W) = C(W)(1 + \Delta_R^{V/A})(1+\delta_R(W,W_0)),
\end{equation}
where $\Delta_R^{V/A}$ ($\approx 2.4\%$ \cite{marciano2006improved}) is the
inner radiative correction term, and $\delta_R(W,W_0)$ is the outer. For
$\Delta_R^{V} \approx 2.4\%$ \cite{marciano2006improved}, while the axial-vector
component is incorporated into $g_A$ \cite{hayen2018high}.  The energy-dependent
outer radiative correction has scaling factors of $\alpha$, $Z\alpha^2$, and
$Z^2\alpha^3$. The effect is of the order of a percent, at least for
super-allowed transitions \cite{behrens1982electron}.

\section{Glick-Magid and Gazit Formalism}

Glick-Magid and Gazit \cite{glick-magid2022formalism} have renewed the beta
decay formalism, providing an alternative to the formalisms by Behrenes and
Burhing \cite{behrens1971nuclear,behrens1982electron} and Holstein
\cite{holstein1974electromagnetic}. The GD formalism is essentially equivalent
to the formalism of Connel, Donnelly, and Walecka
\cite{oconnell1972semileptonic} and related work in terms of the Walecka
operators. In this section, I restate the important results from their paper. In
each case, I reduce to the leading order for the cases we are interested in:
medium-to-heavy mass nuclei.

An important note is that the formalism in this section ignores corrections due
to the Coulomb force between the nucleus and the $\beta$ particle, which is
dominated by a factor \cite{glick-magid2022formalism}:
\begin{equation}
    \epsilon_c \sim \alpha Z_f.
\end{equation}
However, this term may become important for the nuclei we are interested in here.

\subsubsection{Spectra}

Switching now to the notation of \cite{glick-magid2022formalism}, where the
spectrum remains differential in the electron and neutrino momenta, we begin
with:
\begin{equation}
    \frac{d^5 \omega}{dE \frac{d\hat{k}}{4\pi}\frac{d\hat \nu}{4\pi}} = \frac{4}{\pi^2} kE(E_0-E)^2 F^{\mp}(Z_f,E) C_{\mathrm{corr}}\frac{1}{2J_i+1} \Theta (q, \vec{\beta}\cdot \vec{\nu}),
\end{equation} 
\begin{itemize}
    \item $E$, $\vec{k}$, $\vec{\beta}=\vec{k}/E$ are the energy, momentum, direction of the emitted electron with $E_0=$
    \item $\nu$, $\vec{\nu}$ are the energy and momentum of the emitted neutrino
    \item $(E_0,\vec{q}) = (E,\vec{k}) + (\nu, \vec{nu})$ is the momentum transfer
    \item $C_{\mathrm{corr}}$ contains corrections such as: radiative corrections, finite-mass and electrostatic finite-size effects, atomic and chemical effects
    \item $F^\mp(Z_f,E)$ is the Fermi function describing the interaction of the residual nucleus with the emitted electron 
    \item $\Theta(q,\vec{\beta}\cdot \vec{\nu})$ contains the nuclear form factors
\end{itemize}
At leading order, the (point-charge) Fermi function is taken to be
\cite{hayen2018high}:
\begin{equation}
    F^\mp (Z_f,E) = 4 (2k R_f)^{2(\gamma_0-1)}
    \frac{|\Gamma(\gamma_0+iy)|^2}{\Gamma^2(2\gamma_0+1)} e^{\pi y},
\end{equation} 
\begin{itemize}
    \item $\gamma_0 = \sqrt{1 - (\alpha Z_f)^2}$
    \item $y = \pm \alpha Z_f E / k$
    \item $\Gamma(z)$ is the complex gamma function
\end{itemize}

\subsubsection{Small parameters}

The formalism proceeds by expanding the nuclear form factors in a number of
small parameters, which can be used to determine which terms are important for a
given situation. I collected those terms in the Table \ref{tab: smallterms},
along with their approximate sizes depending on the system.

\begin{table}[htb]
    \centering
    \caption{Small parameters and their sizes in the Glick-Magid and Gazit formalism}
    \label{tab: smallterms}
    \begin{tabular}{l c r}
        \hline
        Small parameter & Scaling & Approximate size  \\
        \hline
        $\epsilon_{NR}$: non-relativistic expansion & $P_\mathrm{Fermi}/m_N$  &  0.2\\
        $\epsilon_{qr}$: leptonic wavefunction expansion & $qR$   & $0.02 A^{1/3}$ \\
        $\epsilon_{\mathrm{recoil}}$        & $\frac{q}{m_N}$   & 0.003 \\
        $\epsilon_{M_\pi}$: pion correction & $\frac{q}{m_\pi}$ & 0.02 \\
        $\epsilon_{M}$: nuclear recoil & $\frac{\Delta M}{M_{min}}$ &  $0.003A^{-1}$  \\
        $\epsilon_{c}$: Coulomb correction & $\alpha Z_f$ & $Z_f/137$ \\
        $\epsilon_{NM}$: nuclear model & $Q/\Lambda_b$ &  
    \end{tabular}
\end{table}

\subsubsection{$\beta$-decay multipole expansion}

Within the standard model, only vector (V) and axial-vector (A) couplings
contribute to the weak force. By assuming an infinitely massive nucleus, the
form factors can be written in the expansion:
\begin{equation}\label{currentoperators}
    \begin{split}
        \Theta (q, \vec{\beta}\cdot \hat \nu) &= \sum_{J=1}^\infty
        \Big [ (1-(\hat \nu \cdot \hat q)(\vec \beta \cdot \hat q))
        (|\langle || \hat E_J || \rangle |^2 + |\langle || \hat M _J || \rangle | ^2) \\
        &\pm \hat q \cdot (\hat \nu - \vec \beta)
        2 \Re \left( \langle || \hat E_J || \rangle \langle || \hat M _J || \rangle ^* \right )
        \Big ] \\
        &+ \sum_{J=0}^\infty \Big [
        (1 - \vec\beta \cdot\hat\nu + 2(\hat\nu\cdot\hat q)(\vec\beta\cdot\hat q))
        |\langle||\hat L_J||\rangle|^2\\
        &+ (1+\vec\beta\cdot\hat\nu)|\langle||\hat C_J||\rangle |^2
        - \hat q \cdot(\hat\nu + \vec \beta)
        2\Re \left( \langle || \hat L_J || \rangle \langle || \hat C_J || \rangle ^* \right ) \Big ],
    \end{split}
\end{equation}
in terms of the multipole operators, i.e. the Coloumb, longitudinal, electric,
and magnetic operators:
\begin{align}
    \hat C_J(q) &= 
        \int d^3r\ j_J(qr)Y_J(\hat r)\mathcal{J}_0(\vec r) \\
    \hat L_J(q) &= 
        \frac{i}{q}\int d^3r\ \left[ \vec \nabla(j_J(qr)Y_J(\hat r))\right ]\cdot \vec{\mathcal{J}}(\vec r) \\
    \hat E_J(q) &= 
        \frac{1}{q}\int d^3r\ \left[ \vec \nabla \times (j_J(qr)\vec Y_{JJ1}(\hat r))\right ] \cdot \vec{\mathcal{J}}(\vec r) \\
    \hat M_J(q) &= 
        \int d^3r\ j_J(qr)\vec Y_{JJ1}(\hat r)\cdot\vec{\mathcal{J}}(\vec r).
\end{align}
\begin{itemize}
    \item $j_J(qr)$ are spherical Bessel functions
    \item $Y_J(\hat r)$, $\hat Y_{Jl1}$ are spherical harmonics, vector spherical harmonics
    \item $\vec{\mathcal{J}}(\vec r)$, ${\mathcal{J}_0}(\vec r)$ is the nuclear current, nuclear charge
\end{itemize}
These correspond to equations (13a-d) in \cite{donnelly1979multipole}, which
Behrens and Burhing point out in Section 9.3 of their text comparing different
formalisms \cite{behrens1982electron}.

\subsubsection{Impulse approximation, leading order multipole operators}

The next solidifying step in the formalism is to express the multipole expansion
of the operators in terms of single-particle matrix elements of well known
operators, namely those of \cite{donnelly1979multipole}. For that to happen, one
has to apply the impulse approximation to the nuclear currents; writing the
current density operator as one body currents. A non-relativistic expansion is
made, taking the low-momentum limit of nucleonic motion within the nucleus, and
the current density operator is written as a sum of first-quantization,
location-independent operators \cite{glick-magid2022formalism}:
\begin{equation}
    \mathcal{J}(\vec r) = \sum_{j=1}^{A}
    \hat{\mathcal{J}}^{(1)}(j)  \delta^{(3)}(\vec r - \vec r_j)
\end{equation}
There are separate expressions for the V and A currents, listed in equations
(A3a - A.3d) of \cite{glick-magid2022formalism}. The operators from equations
\eqref{currentoperators}, now with the non-relativistic and impulse-approximated
currents, become:

\textbf{Vector}:
\begin{align}
    \hat C_J^V(q) & =
        g_V \sum_{j=1}^A M_J(q \vec r_j)\tau^\pm_j 
        + \mathcal{O}(\epsilon_{qr}^J\epsilon_{NR}^2)\\
    \hat L_J^V (q) &= 
        - \frac{q}{2m_N}g_V \sum_{j=1}^A
        \Big \{ M_J(q\vec r_j)-2\left[\frac{1}{q}\vec\nabla M_J(q\vec r_j)\right ]\cdot \frac{1}{q}\vec\nabla \Big \}\tau^\pm_j 
        +\mathcal{O}(\epsilon_{qr}^{J-1}\epsilon^2_{NR})\\
    \hat E_J^V(q) &= 
        \frac{q}{m_N}\sum_{j=1}^A\Big\{ -ig_V\left[\frac{1}{q}\vec\nabla\times\vec M_{JJ1}(q\vec r_j)\right]\cdot\frac{1}{q}\vec\nabla\\
        &+ \frac{g_V+\tilde g_{T(V)}}{2}\vec M_{JJ1}(q\vec r_j)\cdot \vec\sigma_j\Big\}
        \tau_j^\pm + \mathcal{O}(\epsilon_{qr}^{J-1}\epsilon_{NR}^2)\\
    \hat M_J^V(q) &= 
        - \frac{iq}{m_N}\sum_{j=1}^A \Big\{ g_V\vec M_{JJ1}(q\vec r_j) \cdot \frac{1}{q} \vec \nabla \\ &+ i \frac{g_V+\tilde g_{T(V)}}{2} \left[ \frac{1}{q}\vec\nabla\times\vec M_{JJ1}(q\vec r_j) \right] \cdot \vec \sigma_j \Big\} \tau_j^\pm 
        + \mathcal{O}(\epsilon_{qr}^J\epsilon_{NR}^2).
\end{align}

\textbf{Axial-vector:}
\begin{align}
    \hat C_J^A(q) &= 
        - \frac{iq}{m_N}\sum_{j=1}^A 
        \Big\{ g_AM_J(q\vec r_j)\vec\sigma_j\cdot\frac{1}{q}\vec\nabla
        + \frac{1}{2}\left[ g_A-\frac{\tilde g_P}{2m_N}(E_0\pm\Delta E_c)\right] \\
        &\times [\frac{1}{q}\vec\nabla M_J(q\vec r_j)]
        \cdot \vec\sigma_j\Big\} \tau_j^\pm
        + \mathcal{O}(\epsilon_{qr}^J\epsilon_{NR}^2)\\
    \hat L_J^A(q) &=
        i\left(g_A + \frac{q^2}{(2m_N)^2}\tilde g_P\right) 
        \sum_{j=1}^A[\frac{1}{q}\vec\nabla M_J(q\vec r_j)]\cdot \vec\sigma_j\tau_j^\pm 
        + \mathcal{O}(\epsilon_{qr}^{J-1}\epsilon_{NR}^2)\\
    \hat E_J^A(q) &= 
        \left(g_A + \frac{q^2}{(2m_N)^2}\tilde g_P\right) \sum_{j=1}^A 
        [\frac{1}{q}\vec\nabla \times \vec M_{JJ1}(q\vec r_j)]\cdot \vec\sigma_j\tau_j^\pm 
        + \mathcal{O}(\epsilon_{qr}^{J-1}\epsilon_{NR}^2)\\
    \hat M_J^A(q) &=
        \left(g_A + \frac{q^2}{(2m_N)^2}\tilde g_P\right) \sum_{j=1}^A 
        \vec M_{JJ1}(q\vec r_j) \cdot \vec\sigma_j\tau_j^\pm 
        + \mathcal{O}(\epsilon_{qr}^{J}\epsilon_{NR}^2)
\end{align}
\begin{itemize}
    \item $M_J(q\vec r) = j_J(qr)Y_J(\hat r)$
    \item $\vec M_{JL1}(q\vec r) = j_L(qr)\vec Y_{JL1}(\vec r)$
\end{itemize}

\subsubsection{Fermi Transition $J^{\Delta \pi} = 0^+$}

The operator for the Fermi transition, i.e. for $J^{\Delta \pi} = 0^+$, to
leading order is
\begin{equation}
\begin{split}
    \Theta^{0^+}(q,\vec\beta\cdot\vec\nu) =
    (1+\vec\beta\cdot\hat\nu)|\langle||\hat C_0^V||\rangle | ^2\\
    =(1+\vec\beta\cdot\hat\nu)|\langle||\hat 1||\rangle | ^2,
\end{split}    
\end{equation}
where I have taken the NLO shape-correction term $\delta_1^{0^+}\approx 0$, the
nuclear-structure-depednent factor $b^{0^+}\approx 0$, and the recoiled-nucleus
correction $a^{0^+}\approx 1$.

\subsubsection{Gamow-Teller $J^{\Delta \pi} = 1^+$}

The operator for the Gamow-Teller transition, i.e. for $J^{\Delta \pi} = 1^+$,
to leading order is
\begin{equation}
\begin{split}
    \Theta^{1^+}(q,\vec\beta\cdot\vec\nu) =
    3|\langle||\hat L^A_{1} || \rangle |^2\\
    = 3 |\langle||\hat{\bm{\sigma}} || \rangle |^2.
\end{split}    
\end{equation}

\subsubsection{Non-unique first-forbidden transition $J^{\Delta \pi}=0^-$}

We are interested in medium-to-heavy mass nuclei, so I set the recoil terms to
zero: $\delta_1^{0^-}=0$, $\delta_{\beta^2}^{0^-}=0$, and
$\delta_{(\beta\nu)^2}^{0^-}=0$.  The angular correlation coefficient is
likewise negligible, so $a^{0^-}=1$. Finally, the Fierz term is ignored,
$b^{0^-}=0$.  The operator for non-unique first-forbidden transitions is then:
\begin{equation}
  \begin{split}
    \Theta^{0^-}(q,\vec\beta\cdot\hat{\nu}) 
      = (1+\vec\beta\cdot\hat\nu)
      \left[|\langle||\hat C_0^A||\rangle|^2 - \frac{E_0}{q}2\Re(\langle||\hat L_0^A||\rangle \langle ||\hat C_0^A||\rangle ^*)+|\langle||\hat L_0^A||\rangle^2 \right]\\
      + 2\frac{E(E_0-E)}{q^2}[\beta^2-(\vec\beta\cdot\hat\nu)^2]|\langle||\hat L_0^A ||\rangle^2.
  \end{split}
\end{equation}

\ChapterisTopLevel

\clearpage
\phantomsection
\bibliographystyle{abbrv}
\bibliography{library}

\captionsetup[figure]{list=no}
\captionsetup[table]{list=no}
\begin{appendices}
\chapter{Functions and Algorithms}

This appendix goes over some functions used in the text, but whose
details aren't necessary to understand on a first pass.

\section{Matrix elements of Bessel functions in a harmonic oscillator basis}

To compute the matrix elements of the electroweak operators in a harmonic
oscillator basis, we use the derivations from \cite{donnelly1979multipole}.
Namely, equations (1a) - (1f) and (3a) - (3d), which express the necessary
geometric matrix elements in terms of matrix elements of the spherical Bessel
functions.  Here, we write out the remaining explicit formulas for obtaining
matrix elements of the Bessel functions $j_L(y)$ in a harmonic oscillator basis
in terms of the confluent hyper-geometric function:
\begin{align}
    _1F_1(a,b,z) = \sum_{n=0}^\infty \frac{a^{(n)}z^n}{b^{(n)}n!},
\end{align}
which makes use of the rising factorial function:
\begin{align}
    m^{(n)} = \frac{(m+n-1)!}{(m-1)!}.
\end{align}
The first additional relation is for the matrix elements of the Bessel function:
\begin{equation}
  \begin{split}
\bra{n'l'j'} j_L(y) \ket{nlj} = \frac{2^L}{(2L+1)!!} y^{L/2} e^{-y}
    \sqrt{(n'-1)!(n-1)!}\\\times
    \sqrt{\Gamma(n'+l'+1/2)\Gamma(n+l+1/2)}
    \sum_{m=0}^{n-1}\sum_{m'=0}^{n'-1}
    \frac{(-1)^{m+m'}}{m!m'!(n-m-1)!(n'-m'-1)!} \\
    \times
    \frac{\Gamma[(l+l'+L+2m+2m'+3)/2]}{\Gamma(l+m+3/2)\Gamma(l'+m'+3/2)}
    \ _1F_1[(L-l'-l-2m'-2m)/2; L+3/2; y].
\end{split}
\end{equation}
The two additional relations are needed:
\begin{equation}
  \begin{split}
\bra{n'l'j'} j_L(y) (\frac{d}{dy}-\frac{l}{y}) \ket{nlj}
    = \\\frac{2^(L-1)}{(2L+1)!!} y^{(L-1)/2} e^{-y}
    \sqrt{(n'-1)!(n-1)!}
    \sqrt{\Gamma(n'+l'+1/2)\Gamma(n+l+1/2)} \\
    \times
    \sum_{m=0}^{n-1}\sum_{m'=0}^{n'-1}
    \frac{(-1)^{m+m'}}{m!m'!(n-m-1)!(n'-m'-1)!}
    \frac{\Gamma[(l+l'+L+2m+2m'+2)/2]}{\Gamma(l+m+3/2)\Gamma(l'+m'+3/2)} \\
    \times
    \Big\{ -\frac{1}{2}(l+l'+L+2m+2m'+2)\ _1F_1[(L-l'-l-2m'-2m-1)/2; L+3/2; y]\\
    + 2m\ _1F_1[(L-l'-l-2m'-2m+1)/2; L+3/2; y] \Big\}.
  \end{split}\end{equation}
And finally:
\begin{equation}\begin{split}
\bra{n'l'j'} j_L(y) (\frac{d}{dy}+\frac{l}{y}) \ket{nlj}
    = \\\frac{2^(L-1)}{(2L+1)!!} y^{(L-1)/2} e^{-y}
    \sqrt{(n'-1)!(n-1)!}
    \sqrt{\Gamma(n'+l'+1/2)\Gamma(n+l+1/2)} \\
    \times
    \sum_{m=0}^{n-1}\sum_{m'=0}^{n'-1}
    \frac{(-1)^{m+m'}}{m!m'!(n-m-1)!(n'-m'-1)!}
    \frac{\Gamma[(l+l'+L+2m+2m'+2)/2]}{\Gamma(l+m+3/2)\Gamma(l'+m'+3/2)} \\
    \times
    \Big\{ -\frac{1}{2}(l+l'+L+2m+2m'+2)\ _1F_1[(L-l'-l-2m'-2m-1)/2; L+3/2; y]\\
    + (2l+2m+1)\ _1F_1[(L-l'-l-2m'-2m+1)/2; L+3/2; y] \Big\}.
  \end{split}\end{equation}
All remaining electroweak matrix elements can be computed in terms of these
Bessel elements, combined with vector coupling coefficients, etc., as set forth
in the aforementioned reference.

\section{Vector coupling coefficients}

\subsection{Basic Computation}

I implemented a standard set of functions and subroutines for computing the
vector-coupling 3-j, 6-j, and 9-j symbols using the Racah algebraic expressions
found in Edmonds \cite{edmonds1957angular}.

For an analysis of relative error compared to more modern methods, see Johansson
and C. Forssen \cite{johansson2016fast}. A more accurate but slower method
involves prime factorization of integers. In old Fortran, see work by Wei
(1999)~\cite{wei1999unified}

For the 3-j symbol, we use the relation to the Clebsh-Gordon vector-coupling
coefficients: 
\begin{align}
    \begin{pmatrix}
        j_1 & j_2 & J\\
        m_1 & m_1 & M
    \end{pmatrix}
    = (-1)^{j_1-j_2-M}(2J+1)^{-1/2}
    (j_1j_2m_1m_2 | j_1 j_2; J, -M).
\end{align}
The vector coupling coefficients are computed as:
\begin{align}
    (j_1j_2 & m_1m_2 | j_1 j_2; J, M) = \delta(m_1+m_1,m) (2J+1)^{1/2}\Delta(j_1j_2J)\\
    & \times[(j_1+m_1)(j_1-m_1)(j_2+m_2)(j_2-m_2)(J+M)(J-M)]^{1/2}\sum_z (-1)^z \frac{1}{f(z)},
\end{align}
where 
\begin{align}
    f(z) &= z!(j_1+j_2-J-z)!(j_1-m_2-z)!\\
    & \times(j_2+m_2-z)!(J-j_2+m_1+z)!(J-m_1-m_2+z)!,
\end{align}
and 
\begin{align}
    \Delta(abc) = \left[\frac{(a+b-c)!(a-b+c)!(-a+b+c)!}{(a+b+c+1)!} \right]^{1/2}.
\end{align}
The sum over $z$ is over all integers such that the factorials are well-defined
(non-negative-integer arguments).

Similarly, for the 6-j symbols:
\begin{align}
    \begin{Bmatrix}
        j_1 & j_2 & j_3\\
        m_1 & m_1 & m_3
    \end{Bmatrix}
    &= \Delta(j_1j_2j_3)\Delta(j_1m_2m_3)\Delta(m_1j_2m_3)
     \Delta(m_1m_2j_3) \sum_z (-1)^z\frac{(z+1)!}{g(z)},
\end{align}
with 
\begin{align}
    g(z) &= (\alpha - z)!(\beta-z)!(\gamma-z)! (z-\delta)!(z-\epsilon)!(z-\zeta)!(z-\eta)!
\end{align}
\begin{align}
    \alpha &= j_1+j_1+m_1+m_2 & \beta  &= j_2+j_3+m_2+m_3\\
    \gamma &= j_3+j_1+m_3+m_1 \\
    \delta &= j_1+j_2+j_3 & \epsilon &= j_1+m_2+m_3 \\
    \zeta &= m_1+j_2+m_3 & \eta &= m_1+m_2+j_3.
\end{align}

For the 9-j symbol, we use the relation to the 6-j symbol:
\begin{align}
        \begin{Bmatrix}
        j_1 & j_2 & j_3\\
        j_4 & j_5 & j_6\\
        j_7 & j_8 & j_9
    \end{Bmatrix}
    &= \sum_k (-1)^{2k} (2k+1)  \begin{Bmatrix}
        j_1 & j_4 & j_7\\
        j_8 & j_9 & k
        \end{Bmatrix}
        \begin{Bmatrix}
        j_2 & j_5 & j_8\\
        j_4 & k & j_6
        \end{Bmatrix}
        \begin{Bmatrix}
        j_3 & j_6 & j_9\\
        k & j_1 & j_2
        \end{Bmatrix}.        
\end{align}
The 6-j symbols used to calculate the 9-j symbol are first taken from any
tabulated values. Otherwise, they are computed as previously described.

\section{Array spooling}\label{sec:spooling}

\subsection{Spooling}

A sewing machine bobbin is a cylindrical object onto which thread is
\textit{spooled} before the machine is operated.

In computing, there are many cases where your data is multi-dimensional. But
multi-dimensional arrays are unwieldy, especially in distributed memory systems.
One dimensional arrays are best.

If you choose to \textit{spool} your data into a one-dimensional array, you
ought to know where your data ends up, and ideally, be able to access it
efficiently.  These notes help me do that.

Note that the term spooling, which I might have been the first to apply in the
context of arrays, is array \textit{flattening} with the additional feature that
the mapping of indices is chosen to optimize data locality. Of course, high
performance computing eventually reduces to understanding the layout of data in
memory, so this is not a novel concept.

To spool an n-dimensional array into a 1-d array, we need to map an arbitrary
number of indices into a single index $y$:
\begin{align}
    \mathrm{spool}(y) \leftarrow \mathrm{array}[i,j,k,l,m,n,o,p,...],
\end{align}
To create a one-to-one correspondence, we have to assign an order to the $n$
indices:
\begin{align}
    x_n > x_{n-1} > ... > x_1.
\end{align}
This ordering, or hierarchy, is arbitrary; it doesn't have anything to do with
the meaning of the indices or their ranges, but it does have consequences,
discussed later.

Let's further suppose that each index $x$ runs from $x^{min}$ to $x^{max}$.
With these constraints, we can use the following mapping:
\begin{align}
    y = x_n + \sum_{i<n} (x_i - x_i^{min})\prod_{j>i}(x_j^{max}-x_j^{min}+1).
\end{align}
The inequalities under the sum and product symbols are with respect to the
ordering. For example, $i < n$ means "those indices $x_i$ with lesser order
than $x_n$".

With this mapping, incrementing $x_n$ will change $y$ by the least amount. In
fact, it will be incremented by one. Going up one index in the ordering we have
defined will increase the amount $y$ is incremented.

Our choice of ordering should therefore be informed by the \textit{access
pattern} we expect for this array.  Indices which will be incremented more
frequently (e.g. deeper inside a nested-loop structure) should appear higher in
the ordering.

\subsubsection{2-d example}

Let's take a two dimensional array $\mathrm{array}[x_2, x_1]$ where $x_1 =
1, ..., m$, and $x_2 = 0, ..., n-1$. We have to choose an ordering, so let's
take $x_2 > x_1$.

Applying the formula, we have
\begin{align}
    y = x_2 + (x_1-x_1^{min}) \times (x_2^{max}-x_2^{min}+1)
\end{align}
Substituting our particulars we have:
\begin{align}
    y &= x_2 + (x_1 - 1)(n-1-0+1)\\
    &=x_2 + (x_1-1)n.
\end{align}

If instead we take $x_1 > x_2$ then,
\begin{align}
    y = x_1 + (x_2 - x_2^{min})\times (x_1^{max}-x_1^{min}+1),
\end{align}
which is:
\begin{align}
    y &= x_1 + (x_2-0)(m-1+1)\\
    &=x_1 + x_2m.
\end{align}

\subsubsection{3-d example}

Suppose a three dimensional array $\mathrm{array}[x_1, x_2, x_3]$ where $x_1 =
1, ..., r$, $x_2 = 0, ..., s$, and $x_3 = 1, ..., 2t$. We take the ordering $x_2
> x_3 > x_1$.
\begin{align}
    y &= x_2 + (x_3-1)(s-0+1) + (x_1-1)(2t-1+1)(s-0+1)\\
    &= x_2 + (x_3-1)(s+1) + (x_1-1)2t(s+1).
\end{align}

Again, changing the ordering will change the expression. This ordering would be
most efficient for a nested loop such as:
\begin{verbatim}
do x1 = 1, r:
  do x3 = 1, 2t:
    do x2 = 0, s:
      y = x2 + (x3-1)(s+1) + (x1-1)*2*t*(s+1)
      access spool[y]
\end{verbatim}
This requires $10(s+1)(2t)r$ integer operations to compute.

\subsubsection{Sectors}

The 3-d example in the previous section can be improved by pre-computing parts
of the index further up in the loop hierarchy.
\begin{align}
    y = x_n + \mathrm{sector}(x_{n-1},...,x_1),
\end{align}
where
\begin{align}
  \text{sector}(x_{n-1},...,x_1) \equiv
  \sum_{ i < n } (x_i - x_i^{min})\mathrm{sectorsize}(i).
\end{align}

The sectorsize quantities do not depend on the loop variable $x_i$, and can
therefore be pre-computed beforehand:
\begin{align}
   \mathrm{sectorsize}(i) \equiv \prod_{j>i}(x_j^{max}-x_j^{min}+1).
\end{align}
Or, recursively:
\begin{align}
    \mathrm{sectorsize}(i) = (x_i^{max}-x_i^{min}+1) \mathrm{sectorsize}(i-1),
\end{align}
with sectorsize$(1)$ = 1.

\subsubsection{Improved 3-d example}

Taking the same 3-d example as before, we can improve the performance by
computing sectors in shallower loops and by pre-computing sector sizes.
Recall that:
\begin{align}
    y = x_2 + (x_3-1)(s+1) + (x_1-1)2t(s+1).
\end{align}
In this case:
\begin{verbatim}
secsize1 = 1
secsize2 = (s+1) # * secsize1
secsize3 = (2*t) * secsize2

do x1 = 1, r:
  sector1 = (x1 - 1) * secsize3
  do x3 = 1, 2t:
    sector31 = (x3 - 1) * secsize2 + sector1
    do x2 = 0, s:
      y = x2 + sector31
      access spool[y]
\end{verbatim}
This requires $(2t)(s+1)r + 3(2t)r + 2r + 3$ operations to compute. Assuming
$2t$, $s$, and $r$ are all similarly large, this is a speedup of approximately
$\frac{20str}{2str}=10$.

\subsubsection{Upper-triangular}

Suppose we have some symmetry which allows us to only store the upper triangular
part of a two-dimensional array. I.e. $i<=j$ for all rows $i$ and columns $j$.
Then the access pattern of the array might look like the following:
\begin{verbatim}
  column j
r  1  2  4  7 11
o     3  5  8 12
w        6  9 13
           10 14
i             15
\end{verbatim}
and so on. In this case, the spooling is different. Importantly, we no longer
need to know the size of the array, because the number of labeled rows in each
column is always equal to the column number. Further, we always know that the
largest index in the previous column $j'=j-1$ is the sum of all integers up to
$j'$, which is $j'(j'+1)/2$. Thus:
\begin{align}
y = i + j(j-1)/2.
\end{align}
This can be combined with higher dimensional square blocks.

\subsection{Un-spooling}

Suppose we have a single do-loop which addresses a two-dimensional array. How do
we invert the map?

It depends on the access pattern. We could have a row-major access pattern:
```
1 4 7
2 5 8
3 6 9
```
In which case the mapping is
\begin{align}
x_1 &= (y - 1)/s_{x_1} + 1 \\
x_2 &= \mod(y-1,s_{x_1}) +1
\end{align}

\subsubsection{Upper triangular}

Suppose the desired access pattern is upper triangular:
\begin{verbatim}
1 2 4 .
  3 5 .
    6 .
      .
\end{verbatim}
Then the mapping is:
\begin{align}
j &= \text{ceiling}((\sqrt{8y+1}-1)/2)\\
i &= y - j(j-1)/2
\end{align}
Here, $i$ is fast and $j$ is slow. A nice aspect of this layout is that the
mapping does not depend on the size of the array. However, it does rely on
real-type arithmetic (but there's a way around that).

The compute cost of the $j$ index is at least 5 FLOPS plus the cost of the
ceiling function. The cost of the $i$ index is 4 FLOPS. The former is reduced to
4 FLOPS with:
\begin{align}
j &= \text{ceiling}(\sqrt{2y+0.25}-0.5)\\
i &= y - j(j-1)/2
\end{align}

To see why this seemingly arbitrary map works, notice from the label pattern above
that we are trying to map the first $N$ integers onto the first $n$ columns, where
the $j$-th column has $j$ consecutive labels. The maximum label which $n$ rows
can support is:
\begin{align}
\sum_{j=1}^n j = \frac{n(n+1)}{2}.
\end{align}
The index $y$ maps to the column with at least as many labels:
\begin{align}
y \le \frac{j(j+1)}{2}.
\end{align}
The positive solution for $j$ is:
\begin{align}
j \le \frac{\sqrt{8y+1}-1}{2}.
\end{align}
Finally, by demanding that $j$ be an integer, we find the first part of the mapping:
\begin{align}
j = \text{ceiling}\left (\frac{\sqrt{8y+1}-1}{2}\right ).
\end{align}

Since the label $y$ increases by one when increasing the row index $i$, all we
need is to subtract the maximum label from the previous column from $y$ to get
$i$.  But this is just the sum of all integers up to the previous column number
$j' = j-1$. A simple substitution gives us the final result for the row $i$:
\begin{align}
i = y - \frac{j(j-1)}{2}.
\end{align}

A word of caution: Since this map relies on real numbers, it is susceptible to
rounding errors. In particular, if $1/j$ is small compared to the precision of
the real data type, then the ceiling function may go the wrong way.


\chapter{Shell Model Supplemental}

\section{Nucleon-nucleon interaction}

The nuclear strong force is a screened version of the full strong force between
quarks within a nucleon. The residual force between nucleons is what matters for
nuclear physics. Fetter and Walecka's book \cite{fetter2012quantum} has a
succinct summary of the main features this force has, from empirical
investigation: (1) attractive and short range (a few fermi fm$= 10^{-15}$m), (2)
hard core (repulsive at short distances 1/2 fm), (3) spin dependent, (4)
non-central (has a tensor component), (5) spin-orbit force, (6)
charge-independent.  The potential with these properties is called the
nucleon-nucleon (NN) potential. As a Hamiltonian invariant under translation,
rotation, and reflection, whatever operators are combined must result in a
scalar valued operator. The seven possible base operators
are~\cite{wiringa1995accurate, mihaila2011matrix}: 
\begin{align}
  &1 & \text{purely central} \\
  &\bm \sigma_i \cdot \bm \sigma_j & \text{spin dependent} \\
  &S_{ij} = 3(\bm \sigma_i\cdot \bm r)(\bm \sigma_j\cdot \bm r)-\bm
  \sigma_i\cdot\bm\sigma_j & \text{tensor force (non-central)}\\
      &\bm l \cdot \bm S & \text{spin-orbit}\\
      &\bm l^2 & \text{quadratic in momentum} \\
  &\bm l^2 (\bm \sigma_i \cdot \bm \sigma_j)\\
  &(\bm l\cdot \bm S)^2,
\end{align}
where $\bm\sigma$ are the Pauli spin matrices, $\bm l = \bm r \times \bm p$ is
the orbital angular momentum of the two particles, $\bm r = \bm r_i - \bm r_j$
is their relative position, and $\bm S = (\hbar/2) \bm \sigma$.

If we include isospin dependence, the most general NN potential with constant
and linear terms in momentum takes the form: 
\begin{equation}
  V_{NN}(r) = 
  [V_0(r) 
  + V_s(r) \bm \sigma_1 \cdot \bm \sigma_2 
  + V_{ls}(r)\bm l \cdot \bm S
  + V_T(r) S_{12}](1 + \bm \tau_1\cdot\bm\tau_2).
\end{equation}
To fit experimental data, its common to also include terms quadratic in
momentum~\cite{wiringa1995accurate}.

\section{Simple models}

\subsection{Extreme single-particle model}

The so-called extreme single-particle model is the simplest possible shell model
wherein we consider filling the lowest energy single-particle states first and
taking no other combinations. The approximate wave function is a single Slater
determinant (product wave function) consisting of the occupation of the lowest
energy single-particle states only.  Assuming some set of single-particle
energies $\epsilon_i$, the Hamiltonian would be:
\begin{equation}
  H_{\text{ESP}} = \sum_i \epsilon_i \hat a_i^\dagger \hat a_i
\end{equation}
which essentially just counts up the number of particles in each orbit with
weights equal to the single-particle energies.

\subsection{Mean field models}

General mean field models extend the idea of the extreme single-particle model
from a non-interacting set of particles with a constant potential, to a
non-interacting set of particles with a central potential. The usual development
is to start with a 1+2 body Hamiltonian, and to shift by a constant central
potential until the Hamiltonian looks like a strong mean field plus a weak
residual two-body interaction:
\begin{equation}        
  H = H_{MF} + H_{RES},
\end{equation}
where we then solve just the mean field part:
\begin{equation}
  H_{MF} = \sum_i h(\bf r),
\end{equation}
which is a model in which each particle $i$ experiences only a mean-field,
central potential $h(\bm r)$ from the rest of the particles.

The most well-known mean field method is the Hartree-Fock method wherein the
approximate wave functions are pure Slater determinants. The single-particle
wave functions composing the product are varied until a minimum in the energy is
found.

\subsection{Mean field Hamiltonian}

Here I follow the material of Suhonen's textbook \cite{suhonen2007nucleons}, but
the material can be found in any introductory text on the nuclear many-body
physics.

The single particle Hamiltonian is a mean-field Hamiltonian, that is, it
approximates the central potential felt by any given nucleon due to the effects
of all other nucleons in its vicinity. In terms of a nucleon mass $m_N c^2
\approx 940$ MeV, it has the form:
\begin{equation}
  h(r) = -\frac{\hbar^2}{2m_N}\nabla^2 
  + v(r) 
  + v_C(r)
  + v_{LS}(r)\bm L\cdot\bm S
\end{equation}
where $v(r)$ is some suitable central potential for the nuclear force. Typically
either a Harmonic oscillator (HO) or Woods-Saxon potential (WS) it considered.
In the rest of this section a WS will be used for illustration. The WS potential
performs better than a HO potential at reproducing single-particle energies, but
usually HO basis functions are assumed when computing analytic single-particle
operator matrix elements.

The mean field potential has three major terms. The first is the
spin-independent WS potential already discussed. To improve this model, one also
includes a Coulomb repulsion term for the protons,
\begin{equation}
    v_C(r) = \frac{Ze^2}{4\pi \epsilon_0}\begin{cases}
        \frac{3-(r/R)^2}{2R}, & r \le R \\
        \frac{1}{r}, & r > R,
    \end{cases}
\end{equation}
which is just the static Coulomb force from a uniformly charged sphere of
charge.

\begin{figure}[ht]
    \centering
    \includegraphics[width=0.65\textwidth]{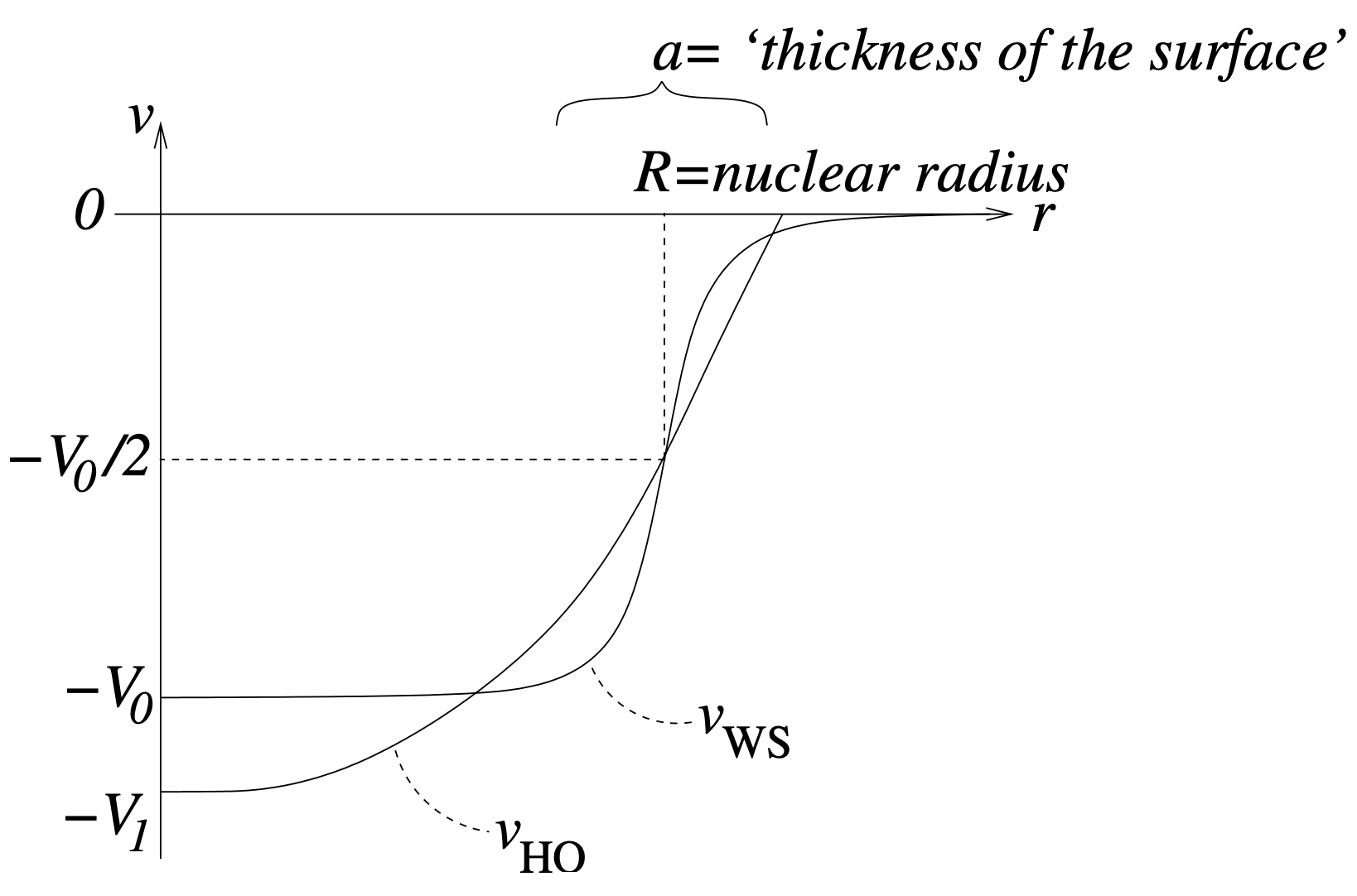}
    \caption[Nuclear Single-Particle Potential]{Suhonen's \cite{suhonen2007nucleons}
    drawing of a Woods-Saxon and Harmonic oscillator potential with similar
  integrated energies. Typical values for the parameters are ($^{40}$Ca)
$a=0.67$fm, $R=4.3$fm, $V_0=51$ MeV.} 
    \label{fig: wsho}
\end{figure}

The Woods-Saxon potential has the form:
\begin{equation}
    v_{WS}(r) = \frac{-V_0}{1+e^{(r-R)/a}},
\end{equation}
with parameters describing the potential well depth, surface diffuseness, and
nuclear radius: 
\begin{align}
    V_0 &= \left(51 \pm 33\frac{N-Z}{A}\right) \mathrm{MeV},\\
    a &= 0.67 \mathrm{ fm},\\
    R &= r_0A^{1/3} \mathrm{ fm} = 1.27 A^{1/3}.
\end{align}
A drawing of this function is shown in comparison to a similar Harmonic
oscillator potential in Figure \ref{fig: wsho}.


To obtain the experimentally observed magic numbers, one has to include a
spin-orbit interaction. This is an attractive, spin-dependent interaction of the
form:
\begin{equation}
    v_{LS}(r) \vec L \cdot \vec S, 
\end{equation}
where $\vec L$ is the orbital angular momentum of the nucleon, and $\vec S$ is
its spin vector. This force will break the degeneracy of levels of a given $n$
and $l$ into states with total angular momentum $j$. The total angular momentum
of a particle is $\vec J = \vec L + \vec S$. This central potential peaks at the
nuclear surface,
\begin{equation}
    v_{LS}(r) = -v_{LS}^{(0)}\left( \frac{r_0}{\hbar}\right)^2\frac{1}{r} \frac{d}{dr}v_{WS}(r),
\end{equation}
with $v_{Ls}^{(0)} = 0.44$. The spin-orbit operator $\vec L\cdot \vec S$
satisfies
\begin{equation}
    \vec L\cdot \vec S \ket{l \frac{1}{2}j m} = \frac{1}{2}[j(j+1) - l(l+1)-\frac{3}{4}]\hbar^2 \ket{l \frac{1}{2}j m},
\end{equation}
which shows us the $j$-dependence: states with higher $j$ are more-strongly
bound. 

The solution to the single-particle Hamiltonian would be the single-particle
wave functions $\psi_i$ with energies $\epsilon_i$. In this context of the
configuration interaction model, these $\epsilon_i$ are the single-particle
energies.

\clearpage 

\section{Phenomenological interactions}\label{sec:interactions}

Here I include some practical information about a number of phenomenological
interactions used in this work.

{ \singlespacing

\begin{tabular}{l r}
\hline\hline
Model space & $0d_{3/2},\ 0d_{5/2},\ 1s_{1/2}$\\
.int & usdb \\
.spo & sd \\
$Z_0=N_0$ & 8 \\
Core & $^{16}$O \\
Max occ. & 12\\
Largest nucleus & $^{40}$Ca\\
xspe, A, B, X & 1.0 18.0 A 0.3 \\
Single particle orbits (3):\\
&\begin{tabular}{| l l l l l l |}
    \hline
    $n$ & $l$ & $\pi$ & $j$ & E (MeV) & max occ. \\
    \hline
    0 & 2 & +1 & 3/2 & 2.1117 & 4 \\
    0 & 2 & +1 & 5/2 & -3.9257 & 6\\
    1 & 0 & +1 & 1/2 & -3.2079 & 2\\
    \hline
\end{tabular}\\
Authors & Brown, Richter (2006)\\
Citation~\cite{brown2006new} & \url{https://doi.org/10.1103/PhysRevC.74.034315}
\end{tabular}

\begin{tabular}{l r}
\hline\hline
Model space & $0f_{7/2},\ 1p_{3/2},\ 0f_{5/2},\ 1p_{1/2}$\\
.int &  gx1a\\
.spo &  fp\\
$Z_0=N_0$ & 20 \\
Core & $^{40}$Ca \\
Max occ. & 20\\
Largest nucleus & $^{80}$Zr\\
xspe, A, B, X & 1.0 42.0 A 0.3 \\
Single particle orbits (4):\\
&\begin{tabular}{| l l l l l l |}
    \hline
    $n$ & $l$ & $\pi$ & $j$ & E (MeV) & max occ. \\
    \hline
    0 & 3 & -1 & 7/2 & -8.6240 & 8 \\
    1 & 1 & -1 & 3/2 & -5.6793 & 4\\
    0 & 3 & -1 & 5/2 & -1.3829 & 6\\
    1 & 1 & -1 & 1/2 & -4.1370 & 2\\
    \hline
\end{tabular}\\
Authors & Honma, Otsuka, Brown, Mizusaki (2004)\\
Citation~\cite{honma2004new}  & \url{https://doi.org/10.1103/PhysRevC.69.034335}
\end{tabular}

\begin{tabular}{l r}
\hline\hline
Model space & $0f_{5/2},\ 1p_{3/2},\ 1p_{1/2},\ 0g_{9/2}$\\
.int &  jun45\\
.spo &  jj44\\
$Z_0=N_0$ & 28 \\
Core & $^{56}$Ni \\
Max occ. & 22\\
Largest nucleus & $^{100}$Sn\\
xspe, A, B, X & 1.0 58.0 A 0.3 \\
Single particle orbits (4):\\
&\begin{tabular}{| l l l l l l |}
    \hline
    $n$ & $l$ & $\pi$ & $j$ & E (MeV) & max occ. \\
    \hline
	0 & 3 & -1& 5/2 & -8.7087 & 6\\
	1 & 1  & -1& 3/2 & -9.8280 & 4\\
	1 & 1 & -1 & 1/2 & -7.8388 & 2\\
	0 & 4 & +1 & 9/5 & -6.2617 & 10\\
    \hline
\end{tabular}\\
Author(s) & Honma, Otsuka, Mizusaki, Hjorth-Jensen (2009) \\
Citation~\cite{honma2009new} & \url{https://doi.org/10.1103/PhysRevC.80.064323} \\
\end{tabular}

\begin{tabular}{l r}
\hline\hline
Model space & $0g_{7/2},\ 1d_{5/2},\ 1d_{3/2},\ 2s_{1/2},\ 0h_{11/2}$\\
.int &  GCN5082\\
.spo &  GCN5082\\
$Z_0=N_0$ & 50 \\
Core & $^{100}$Sn \\
Max occ. & 32\\
Largest nucleus & $^{164}$Pb\\
xspe, A, B, X & 1.0 1.0 1.0 1.0 \\
Single particle orbits (5):\\
&\begin{tabular}{| l l l l l l l |}
    \hline
    $n$ & $l$ & $\pi$ & $j$ & x & E (MeV) & max occ. \\
    \hline
	0 & 4 & +1 & 7/2 & 4 &-10.416450 & 8\\
	1 & 2 & +1 & 5/2 & 4 &-10.602300 & 6\\
	1 & 2 & +1 & 3/2 & 4 &-8.915810 & 4\\
	2 & 0 & +1 & 1/2 & 4 &-9.057190 & 2\\
	0 & 5 & -1 & 11/2 & 5&-8.205680 & 12\\
    \hline
\end{tabular}\\
Author(s) &  Brown, Stone, Stone, Towner, Hjorth-Jensen\\
Citation~\cite{brown2005magnetic} & (Unpublished.) \\
\end{tabular}

\begin{tabular}{l r}
\hline\hline
Model space & $0f_{5/2},\ 1p_{3/2},\ 1p_{1/2},\ 0g_{9/2},\ 1d_{5/2},\ 1d_{3/2},\ 2s_{1/2}$\\
.int &  glepn\\
.spo &  glepn\\
$Z_0=N_0$ & 28 \\
Core & $^{56}$Ni \\
Max occ. & 34\\
Largest nucleus & $^{124}$Gd\\
xspe, A, B, X & 1.0 1.0 1.0 1.0 \\
Single particle orbits (5):\\
&\begin{tabular}{| l l l l l l l |}
    \hline
    $n$ & $l$ & $\pi$ & $j$ & x & E (MeV) & max occ. \\
    \hline
	0 & 4 & +1 & 7/2 & 4 &-10.416450 & 8\\
	1 & 2 & +1 & 5/2 & 4 &-10.602300 & 6\\
	1 & 2 & +1 & 3/2 & 4 &-8.915810 & 4\\
	2 & 0 & +1 & 1/2 & 4 &-9.057190 & 2\\
	0 & 5 & -1 & 11/2 & 5&-8.205680 & 12\\
    \hline
\end{tabular}\\
Author(s) &  Mach, Warburton, Gill, Casten, Becker, Brown, Winger\\
Citation~\cite{mach1990mesonexchange} & \url{https://doi.org/10.1103/PhysRevC.41.226} \\
\end{tabular}

}

\section{BIGSTICK OBTD format specification}
\label{sec:obtdfmt}

This document specifies the format of the one-body density matrix files produced
by the many-body code {\tt BIGSTICK}.

\begin{lstlisting}
  State      E        Ex         J       T
    1   -330.17116   0.00000     1.500  11.500
  Single particle state quantum numbers
ORBIT      N     L   2 x J
     1     0     2     3
     2     0     2     5
     3     1     0     1
 Initial state #    1 E = -330.17117 2xJ, 2xT =    3  23
 Final state   #    1 E = -330.17117 2xJ, 2xT =    3  23
 Jt =   0, proton      neutron
    1    1   1.55844   5.40558
\end{lstlisting}

\subsection{Definition}

One-body density matrices between many-body eigenstates $\ket{\Psi}$ are defined
as
\begin{equation}\label{dres}
\rho^{fi}_{K}(ab) = \frac{1}{\sqrt{2K+1} }\langle \Psi_f || [ \hat{c}^\dagger_a \otimes \tilde{c}_b ]_K 
|| \Psi_i \rangle,
\end{equation}
where $\hat{c}^\dagger_a$ is the fermion-creation operator (with good angular
momentum quantum numbers), $\tilde{c}_b$ is the time-reversed
fermion-destruction operator. The creation/destruction operators refer to
single-particle states in a harmonic oscillator basis.

Each state $\ket{\Psi_i}$ and has an energy eigenvalue and two quantum numbers:
total angular momentum $J_{i}$ and total isospin $T_{i}$. The angular momentum
$K$ of the density matrix operator $\rho_K(ab)$ must satisfy conservation of
angular momentum according to the triangle inequality rule for both the
many-body states and the single-particle states: 
\begin{equation}
    |J_f - J_i| \leq K \leq |J_f + J_i|,
\end{equation}
\begin{equation}
    |j_a - j_b| \leq K \leq |j_a + j_b|.
\end{equation}

\subsection{Symmetry}

Two space saving measures may be taken in the storage of these matrix elements
which must be taken into account. The first is trivial: matrix elements equal to
zero are not stored in the file. The second is more subtle and can be confused
with the first measure. One-body density matrices obey the following symmetry
relation:
\begin{equation}
    \rho_{K,T}^{i,f}(ba) = (-1)^{j_a-j_b+J_i-J_f+T_i-T_f}\rho_{K,T}^{f,i}(ab),
\end{equation}
only matrix elements with $a<b$ (or $a>b$) need to be stored in order fully
specify the nonzero matrix elements.

\subsection{Filename} The density matrix file ends in ".dres".

\subsection{Format} The file is written with standard plain text.

\subsection{Three blocks} The density matrix file has three consecutive blocks:
(1) many-body state information, (2) single-particle state quantum numbers, (3)
density matrix element blocks. 

\subsection{First block: States} The $f$ and $i$ indices on the
$\rho_J^{f,i}(ab)$ object refer to the many-body states involved. 

The states section of the file is identified by the following line:
\begin{lstlisting}
  State      E        Ex         J       T
\end{lstlisting}
This line begins with exactly two blank spaces.  Each state is specified by 5
numbers: 
\begin{enumerate}
    \item State number (i.e, 1, 2, 3, 4. 1 is the ground state.)
    \item State eigenvalue/energy in MeV
    \item State excitation energy (eigenvalue/energy minus the ground state (1st state) eigenvalue/energy)
    \item State total angular momentum quantum number
    \item State total isospin quantum number
\end{enumerate}
Each number should be in its own column separated by one or more spaces.

Example with five states:
\begin{lstlisting}
  State      E        Ex         J       T
    1   -330.17116   0.00000     1.500  11.500
    2   -330.13419   0.03697     0.500  11.500
    3   -329.77492   0.39624     2.500  11.500
    4   -329.70014   0.47102     1.500  11.500
    5   -329.42771   0.74346     3.500  11.500    
\end{lstlisting}

\subsection{Second block: Single particle state quantum numbers}

The single particle state quantum numbers section begins with the following two
lines:
\begin{lstlisting}
  Single particle state quantum numbers
ORBIT      N     L   2 x J    
\end{lstlisting}
Each single particle state (SPS) is specified by 4 numbers:
\begin{enumerate}
    \item SPS number (i.e. 1, 2, 3, ...)
    \item SPS nodal quantum number
    \item SPS orbital angular momentum
    \item SPS twice the total angular momentum
\end{enumerate}
Each number should be in its own column separated by one or more spaces.

Example with five SPS:
\begin{lstlisting}
  Single particle state quantum numbers
ORBIT      N     L   2 x J
     1     0     4     7
     2     1     2     5
     3     1     2     3
     4     2     0     1
     5     0     5    11    
\end{lstlisting}

\subsection{Third block: Density matrix element blocks}

Density matrix blocks have three nested sub-blocks: 
\begin{enumerate}
    \item States involved
    \item Transition angular momentum value
    \item SPS labels and matrix elements
\end{enumerate}
\subsubsection{States involved}
The states involved in a block are specified by two lines. The first specifies
the initial (ket) state and the second specifies the final (bra) state.

By example:
\begin{lstlisting}
 Initial state #    1 E = -330.17117 2xJ, 2xT =    3  23  
 Final state   #    1 E = -330.17117 2xJ, 2xT =    3  23
\end{lstlisting}
Both lines are preceded by a space. "Initial" and "Final" are capitalized.

\subsubsection{Transition angular momentum (operator momentum)}

The operator connecting a given initial and final states is constrained by
conservation of angular momentum, but can otherwise take any integer value. The
line specifying this sub-block is as follows:
\begin{lstlisting}
 Jt =   1, proton      neutron
\end{lstlisting}
The line begins with one space. The two strings at the end of the line indicate
the coupling of the second two columns of density matrix elements that follow.
For isospin format density matrix files, this line would be:
\begin{lstlisting}
 Jt =   1, Tt = 0        1
\end{lstlisting}

\subsubsection{Single particle state labels and matrix elements}

The inner-most block of data store the actual one-body density matrix elements
for each allowed combination of single-particle states. There are four numbers
per line in the inner-most block:
\begin{enumerate}
    \item Creation SPS label (a)
    \item Destruction SPS label (b)
    \item Proton (isospin-0) coupling one-body density matrix element $\rho_{K,(p)}^{f,i}(a,b)$ (if isospin format then $\rho_{K,T=0}^{f,i}(a,b)$)
    \item Neutron (isospin-1) coupling one-body density matrix element $\rho_{K,(n)}^{f,i}(a,b)$ (if isospin format then $\rho_{K,T=1}^{f,i}(a,b)$)
\end{enumerate}

For example:
\begin{lstlisting}
    1    1   1.55844   5.40558
    2    2   0.82990   4.64991
    3    3   0.33371   2.66182
    4    4   0.15089   2.19140
    5    5   0.19585   5.45541
\end{lstlisting}
Matrix elements which are identically zero are not stored in the file to save
space.

\subsection{Example density matrix file with one state}

From the following example file one should be able to find that (examples):
\begin{align}
    \rho_{K=0,(p)}^{f=1,i=1}(a=3,b=3) &= 0.33371\\
    \rho_{K=2,(n)}^{f=1,i=1}(a=2,b=1) &= -0.00432
\end{align}
\begin{lstlisting}
  State      E        Ex         J       T
    1   -330.17116   0.00000     1.500  11.500
  Single particle state quantum numbers
ORBIT      N     L   2 x J
     1     0     4     7
     2     1     2     5
     3     1     2     3
     4     2     0     1
     5     0     5    11
 Initial state #    1 E = -330.17117 2xJ, 2xT =    3  23
 Final state   #    1 E = -330.17117 2xJ, 2xT =    3  23
 Jt =   0, proton      neutron
    1    1   1.55844   5.40558
    2    2   0.82990   4.64991
    3    3   0.33371   2.66182
    4    4   0.15089   2.19140
    5    5   0.19585   5.45541
 Jt =   1, proton      neutron
    1    1   0.01905   0.02637
    1    2  -0.00378   0.01404
    2    1   0.00378  -0.01404
    2    2   0.01022   0.00476
    2    3   0.00387   0.00942
    3    2  -0.00387  -0.00942
    3    3  -0.00075   0.82318
    3    4   0.00046   0.01952
    4    3  -0.00046  -0.01952
    4    4  -0.00194  -0.01399
    5    5   0.00030   0.00399     
\end{lstlisting}

\end{appendices}

\end{document}